\documentclass[a4paper,11pt,oneside]{article}
\usepackage[T1]{fontenc}
\usepackage[utf8]{inputenc}
\usepackage[paper=a4paper,left=25mm,right=25mm,top=24mm,bottom=25mm,
            headheight=24pt,headsep=5mm,footskip=12mm]{geometry}
\usepackage{amsmath,amsthm,mathtools}
\usepackage{newtxtext,newtxmath}
\usepackage[scale=.91]{sourcesanspro}
\usepackage[table]{xcolor}
\usepackage{microtype,graphicx,array,booktabs,ragged2e}
\usepackage{adjustbox,float}
\usepackage{enumitem,fancyhdr,needspace}
\usepackage{hyperref,bookmark,longtable}
\definecolor{ink}{HTML}{182636}
\definecolor{teal}{HTML}{204F76}
\definecolor{faint}{HTML}{F0F6F5}
\definecolor{bluegray}{HTML}{425E66}
\hypersetup{pdftitle={Optimal Time-Space Tradeoffs for Dynamic Dictionaries and the Limits of Randomization},
 pdfsubject={Data structures and algorithms},
 pdfauthor={Mingmou Liu},colorlinks=true,linkcolor=teal,urlcolor=teal,
 bookmarksopen=true,bookmarksopenlevel=1,bookmarksnumbered=true,citecolor=teal,
 pdfstartview=FitH,hypertexnames=false,unicode=true}
\setlist{noitemsep,parsep=3pt,topsep=3pt,leftmargin=1.65em,partopsep=1pt}
\setlist[itemize]{label=\textcolor{teal}{\small\textbullet}}
\setlist[enumerate]{label=\color{teal}\sffamily\bfseries\arabic*.}
\allowdisplaybreaks[1]
\newcommand{\runname}{Contents}
\newcommand{\partnamehere}{Dynamic dictionaries}
\renewcommand{\headrule}{\hbox to\headwidth{\color{teal}\leaders\hrule height .4pt\hfill}}
\pdfglyphtounicode{barex}{007C}
\pdfglyphtounicode{braceex}{23AA}
\pdfglyphtounicode{braceleftBig}{007B}
\pdfglyphtounicode{braceleftBigg}{007B}
\pdfglyphtounicode{braceleftbig}{007B}
\pdfglyphtounicode{braceleftbigg}{007B}
\pdfglyphtounicode{braceleftbt}{23A9}
\pdfglyphtounicode{braceleftmid}{23A8}
\pdfglyphtounicode{bracelefttp}{23A7}
\pdfglyphtounicode{bracerightBig}{007D}
\pdfglyphtounicode{bracerightBigg}{007D}
\pdfglyphtounicode{bracerightbig}{007D}
\pdfglyphtounicode{bracerightbigg}{007D}
\pdfglyphtounicode{ceilingleftBig}{2308}
\pdfglyphtounicode{ceilingleftBigg}{2308}
\pdfglyphtounicode{ceilingleftbig}{2308}
\pdfglyphtounicode{ceilingleftbigg}{2308}
\pdfglyphtounicode{ceilingrightBig}{2309}
\pdfglyphtounicode{ceilingrightBigg}{2309}
\pdfglyphtounicode{ceilingrightbig}{2309}
\pdfglyphtounicode{ceilingrightbigg}{2309}
\pdfglyphtounicode{circleplusdisplay}{2A01}
\pdfglyphtounicode{circleplustext}{2A01}
\pdfglyphtounicode{floorleftBig}{230A}
\pdfglyphtounicode{floorleftBigg}{230A}
\pdfglyphtounicode{floorleftbig}{230A}
\pdfglyphtounicode{floorleftbigg}{230A}
\pdfglyphtounicode{floorrightBig}{230B}
\pdfglyphtounicode{floorrightBigg}{230B}
\pdfglyphtounicode{floorrightbig}{230B}
\pdfglyphtounicode{floorrightbigg}{230B}
\pdfglyphtounicode{hatwide}{005E}
\pdfglyphtounicode{parenleftBig}{0028}
\pdfglyphtounicode{parenleftBigg}{0028}
\pdfglyphtounicode{parenleftbig}{0028}
\pdfglyphtounicode{parenleftbigg}{0028}
\pdfglyphtounicode{parenrightBig}{0029}
\pdfglyphtounicode{parenrightBigg}{0029}
\pdfglyphtounicode{parenrightbig}{0029}
\pdfglyphtounicode{parenrightbigg}{0029}
\pdfglyphtounicode{productdisplay}{220F}
\pdfglyphtounicode{producttext}{220F}
\pdfglyphtounicode{summationdisplay}{2211}
\pdfglyphtounicode{summationtext}{2211}
\pdfglyphtounicode{tildewide}{007E}
\pdfglyphtounicode{uniondisplay}{22C3}
\pdfglyphtounicode{uniontext}{22C3}
\usepackage{tikz,titlesec,caption}
\usetikzlibrary{arrows.meta,positioning}
\definecolor{navy}{HTML}{182F48}
\definecolor{azure}{HTML}{C8E3FF}
\definecolor{mint}{HTML}{B7EFDA}
\definecolor{lilac}{HTML}{E0D5FF}
\definecolor{rust}{HTML}{B34913}
\definecolor{plum}{HTML}{7147AA}
\definecolor{deep}{HTML}{1A578B}
\hypersetup{bookmarksdepth=4}
\titleformat{\section}{\raggedright\bfseries\color{navy}\fontsize{19}{22}\selectfont}{\thesection}{.55em}{}
\titleformat{\subsection}{\raggedright\bfseries\fontsize{14}{16}\selectfont}{\thesubsection}{.6em}{}
\titleformat{\subsubsection}{\raggedright\bfseries\fontsize{12}{14}\selectfont}{\thesubsubsection}{.65em}{}
\titlespacing*{\section}{0pt}{0pt}{9pt}
\titlespacing*{\subsection}{0pt}{13pt plus 3pt minus 2pt}{4pt}
\titlespacing*{\subsubsection}{0pt}{10pt}{2pt}
\newcommand{\unitlevel}{subsubsection}
\newcommand{\startsec}[2]{\def\unitlevel{subsubsection}\section{#1}\label{s:\thesection}\def\runname{\thesection\quad #2}}
\newcommand{\unithead}[3]{\par\Needspace{5\baselineskip}\addvspace{.65\baselineskip}%
 \phantomsection\label{sec:#1}\addcontentsline{toc}{\unitlevel}{#2}%
 {\raggedright\bfseries\fontsize{12}{14}\selectfont\color{navy}#3\par}\nobreak}

\newcolumntype{I}[1]{>{\RaggedRight\arraybackslash}p{#1}}

\theoremstyle{definition}
\newtheorem{theorem}{Theorem}

\newtheorem{lemma}{Lemma}[section]
\newcommand{\markterm}[2]{\begingroup\setlength\fboxsep{1.6pt}\colorbox{#1}{\(\vphantom{\log^*n}\smash{#2}\)}\endgroup}
\newcommand{\lbline}[1]{\textcolor{rust}{\underline{\textcolor{black}{#1}}}}
\newcommand{\dcost}{\Theta\bigl(\markterm{azure}{\log\log n}+\lbline{\markterm{azure}{\log(n/R)}}\bigr)}
\newcommand{\rcost}[1]{\Theta\bigl(\lbline{\markterm{#1}{\log^*n}+\markterm{azure}{\log(n/R)}}\bigr)}
\newcommand{\sect}[1]{\hyperref[s:#1]{\S#1}}
\newcommand{\proofref}[1]{\hyperref[sec:#1]{#1}}

\title{Optimal Time-Space Tradeoffs for\\Dynamic Dictionaries and the\\Limits of Randomization}
\author{Mingmou Liu\\[3pt]\normalsize School of Intelligent Software and Engineering, Nanjing University\\[1pt]\small\texttt{lmm@nju.edu.cn}}
\date{December 31, 2026}
\makeatletter
\renewcommand\maketitle{%
\begin{center}\vspace*{1.5em}
{\fontsize{24}{27}\selectfont\bfseries\color{navy}\@title\par}
\vspace{1.5em}
{\large\begin{tabular}{c}\@author\end{tabular}\par}
\vspace{.5em}{\small\@date\par}
\end{center}\vspace{1.25em}}
\makeatother
\renewenvironment{abstract}{\begin{center}\large\bfseries Abstract\end{center}\setlength{\parskip}{.65\baselineskip}}{\par}

\newcommand{\smallhead}[2]{\par\Needspace{4\baselineskip}\addvspace{.4\baselineskip}\phantomsection\label{sec:#1}{\bfseries #2\par}\nobreak}
\hypersetup{bookmarksdepth=2}
\begin{document}
\thispagestyle{empty}\maketitle
\begin{abstract}
How fast can a deterministic dynamic dictionary be if it stores up to \(n\) keys in a linear number of words? On the word RAM we achieve \(O(\log\log n)\) worst-case time per operation, matching the known amortized lower bound.

One extra bit per key suffices. Even a linear number of additional words cannot improve this time. Let \(R\) be the dynamic space in bits beyond the information-theoretic minimum. For \(1\le R\le n\), the optimal deterministic worst-case time is \(\Theta(\log\log n+\log(n/R))\). Doubly logarithmic time persists down to \(R=n/(\log n)^c\) for any fixed \(c>0\). With one extra bit in total, the optimum is \(\Theta(\log n)\). We use \(o(n^\epsilon)\) bits of shared read-only data for any fixed \(\epsilon>0\), including tables that speed up word RAM computations. These data are independent of the operation sequence and counted separately.

For randomized dictionaries, optimal worst-case time was unknown for all sublinear redundancies. At low redundancy, even optimal expected time was unknown. We close both gaps. For \(1\le R\le n\), the optimal time per operation is \(\Theta(\log^*n+\log(n/R))\), both in the worst case with rare crashes and in expectation without crashes. Here \(\log^*n\) counts the binary logarithms needed to reduce \(n\) to at most one.

At \(R=n\), randomization improves the optimum from \(\Theta(\log\log n)\) to \(\Theta(\log^*n)\). For \(R\le n/(\log n)^{\Omega(1)}\), this advantage disappears. Our deterministic worst-case bound then matches even the randomized expected amortized lower bound with rare crashes.

The Las Vegas dictionary uses only \(O(\log n)\) random bits at setup and none thereafter. We also give tight amortized bounds under two crash guarantees. At \(R=n\), a logarithmic seed suffices for optimal worst-case time under the weaker guarantee. Under the stronger one, updates must sometimes draw fresh random bits regardless of the initial seed length.

\end{abstract}
\clearpage\phantomsection\label{contents}
\begingroup\small\setlength{\parskip}{0pt}\setcounter{tocdepth}{2}\tableofcontents\endgroup

\clearpage
\startsec{Introduction}{Introduction}
\subsection{Optimal Deterministic Time in Linear Space}

How fast can a deterministic dynamic dictionary be in linear space? Research on hashing and dictionaries dates back to the 1950s \cite{r0,r1,r2,r3,r4}. A dictionary maintains a map on at most \(n\) keys under insertions, deletions, and changes of value. A lookup returns the value of a key or reports that it is absent. We seek the optimal time per operation using \(O(n)\) words of space.

For a fixed set, \href{https://www.cs.umd.edu/~gasarch/BLOGPAPERS/FKS.pdf}{Fredman, Komlós, and Szemerédi}~\cite{r5} achieved constant worst-case lookup time in linear space. For a changing set, \href{https://www.cs.umd.edu/~gasarch/BLOGPAPERS/DynPerfHash.pdf}{dynamic perfect hashing}~\cite{r6} gives constant worst-case lookup time and constant expected amortized update time using randomization. Can a deterministic dictionary support both lookups and updates in constant worst-case time?

Early lower bounds applied to restricted models \cite{r6,r7}. In 2013, \href{https://bulletin.eatcs.org/index.php/beatcs/article/download/22/17\#page=4}{Thorup}~\cite{r8} listed deterministic dictionaries first among the problems he discussed with Mihai Pătraşcu. Apart from whether \(\mathsf{RP}=\mathsf{P}\), they considered it

\begin{quote}\itshape “the most important derandomization problem left in theoretical computer science.”\end{quote}

\href{https://arxiv.org/pdf/2612.15100\#page=2}{Yingchareonthawornchai and Zuzic}~\cite{r9} ruled out constant amortized time for deterministic dictionaries in linear space, even for membership on a universe of about \(n^2\) keys. This settles the qualitative question. What is the precise cost of eliminating randomization? \href{https://arxiv.org/pdf/2612.29784\#page=4}{Hu et al.}~\cite{r10} subsequently gave a deterministic dictionary with worst-case time \((\log \log n)^{1+o(1)}\) per operation on the word RAM for polynomial-size universes. For a universe of \(n^2\) keys, \href{https://arxiv.org/pdf/2612.29784\#page=69}{Theorem B.1 of Hu et al.}~\cite{r10} gives an \(\Omega(\log \log n)\) lower bound on amortized time per operation, even for sequences consisting only of insertions and lookups.

\textbf{We close the gap with a deterministic dictionary that supports every operation in \(O(\log \log n)\) worst-case time.} Together with the lower bound of Hu et al., this determines the optimal worst-case time for dictionaries using \(O(n)\) logarithmic words over polynomial-size universes of at least \(n^2\) keys.

\textbf{One extra bit per key suffices.} At full capacity our dictionary uses just \(n\) bits beyond the information-theoretic minimum. Even a linear number of additional words cannot improve the asymptotic time bound. How far can we reduce the redundancy below \(n\) bits while preserving \(O(\log \log n)\) worst-case time per operation?

\subsection{From Linear Space to Succinct Dictionaries}

A space bound of \(O(n)\) words cannot distinguish between a dictionary that uses one extra word per key and one that uses a single extra bit for the entire set. To capture this difference, we measure space in bits and subtract the number of bits needed to specify the map.

All logarithms are binary unless indicated otherwise. Let \(U\) and \(V\) be the sizes of the key and value alphabets. There are \(\binom Ui V^i\) maps with exactly \(i\) keys. Thus the information-theoretic minimum for capacity \(n\) is

\[B=\log_2\left(\sum_{i=0}^n\binom Ui V^i\right).\]

The dictionary may use at most \(B+R\) bits of dynamic space, including temporary arrays and all information about the stored keys and values. We allow a constant number of temporary registers. We call \(R\) the redundancy. It can exceed \(n\), whereas \(R = 1\) allows just one extra bit for the entire dictionary.

We account separately for \(o(n^\epsilon)\) bits of shared read-only data for any fixed \(\epsilon>0\). These data are prepared independently of the operation sequence. In particular, we tabulate functions of short bit strings so that a word RAM can evaluate them in constant time. If local computation is free, one can evaluate these functions directly and dispense with those tables. Randomized constructions may also store an initial seed in the read-only data. New random bits and tables saved during execution count toward \(B+R\).

A long line of work seeks to minimize redundancy in static and dynamic dictionaries \cite{r11,r12,r13,r14,r15}. \href{https://arxiv.org/pdf/2111.00602\#page=36}{Bender et al. (STOC 2022, Theorem 21)}~\cite{r16} showed that each constant increase in update time can reduce the redundancy per key exponentially. At \(O(1)\) extra bits per key, they achieve \(O(\log^* n)\) update time and constant query time. Their update and space guarantees hold with high probability. The iterated logarithm \(\log^*n\) counts the applications of \(\log_2\) needed to reduce \(n\) to at most one. For example, \(\log^*16=3\) since \(16\mapsto4\mapsto2\mapsto1\). \href{https://arxiv.org/pdf/2306.02253\#page=2}{Li, Liang, Yu, and Zhou}~\cite{r17} proved lower bounds of the same asymptotic order on expected amortized time across these regimes for dictionaries that always complete their operations.

Below linear redundancy, \href{https://arxiv.org/pdf/2306.02253\#page=2}{Li et al. (FOCS 2023, Theorems 1.1 and 1.2)}~\cite{r17} proved an \(\Omega(\log^* n + \log (n/R))\) lower bound on expected amortized time per operation for randomized dictionaries that always complete every operation correctly. \href{https://arxiv.org/pdf/2310.20536\#page=2}{Li et al. (SODA 2024, Theorem 1.1)}~\cite{r18} matched this bound in expectation on the word RAM for \(R \ge n/(\log n)^{O(1)}\). For \(R < n/(\log n)^{\omega(1)}\), no matching upper bound was known even in expectation.

\textbf{The gap was wider for worst-case time.} For \(R = o(n)\) in the universe range of Section~1.3, we know of no prior construction achieving \(O(\log^* n + \log (n/R))\) worst-case time per operation, even allowing a small probability of a crash. Moreover, the lower bound of Li et al. assumes successful completion. A dictionary allowed to crash might stop before an expensive operation.

To quantify the benefit of randomization, we must determine both tradeoffs. How much redundancy is necessary to preserve the optimal deterministic time? When does randomization improve the optimal time-space tradeoff?

\subsection{Our Results}

All constructions run on a word RAM with \(w=\Theta(\log n)\). Each key and value fits in one word. We state the main tradeoffs for \(1\le R\le n\) and \(U\ge n^{1+\sigma}\) for any fixed \(\sigma>0\). Sections~\ref{sec:main-main-result} and~\ref{sec:lbs} give the formal upper and lower bounds.

\subsubsection{Optimal Deterministic Dynamic Dictionaries}

\textbf{Deterministic tradeoff.} With \(R\) redundant bits, the optimal deterministic worst-case time per operation is

\[\Theta\bigl(\log\log n+\log(n/R)\bigr).\]

The upper bound holds for every operation. The lower bound holds even for amortized time.

\textbf{How much redundancy is necessary?} The two terms have different origins. For \(U\ge n^2\), the first is unavoidable even with a linear number of words. The second measures the cost of compression. In particular, doubly logarithmic time is optimal precisely when

\[R\ge n/(\log n)^{O(1)}.\]

Thus we can reduce the redundancy per key from one bit to the reciprocal of any fixed power of \(\log n\) without increasing the asymptotic time per operation. At the other extreme, with a single extra bit for the entire dictionary, the optimal worst-case time is \(\Theta(\log n)\).

\textbf{Additional space does not help.} For \(U\ge n^2\) and \(R>n\), our construction can simply leave the additional space unused. Its \(O(\log \log n)\) worst-case time remains optimal as long as the dictionary uses \(O(n)\) words.\footnote{See \href{https://arxiv.org/pdf/2612.29784\#page=69}{Theorem B.1 of Hu et al.}~\cite{r10}. For a universe of \(n^2\) keys and a word size of \(2 \log n\) bits, their theorem gives an \(\Omega(\log \log n)\) lower bound for deterministic membership dictionaries using \(O(n)\) words. For \(U \ge n^2\), we can restrict all operations to \(n^2\) keys and assign every inserted key the same value. Since the two word sizes differ by at most a constant factor, this reduction preserves linear space and changes the time per operation by at most a constant factor.}

\subsubsection{Optimal Randomized Dynamic Dictionaries}

\textbf{We close both gaps for randomized dictionaries.} We obtain optimal worst-case time throughout the range of sublinear redundancy and optimal expected time even at the lowest redundancies. For \(1\le R\le n\), the optimum in both cases is
\[
 \Theta\bigl(\log^* n+\log(n/R)\bigr).
\]
The worst-case guarantee allows a crash probability of at most \(n^{-\gamma}\) per update under either definition in Section~1.4, for any fixed \(\gamma>1\). The expected guarantee holds for each prescribed operation without crashes. The Las Vegas dictionary uses only \(O(\log n)\) independent fair bits, all drawn before the first operation.

\textbf{How much redundancy is necessary?} Within \(1\le R\le n\), the optimal randomized time stays at \(\Theta(\log^* n)\) precisely for
\[
 R\ge n/2^{O(\log^* n)}.
\]
At \(R=n/2^{c\log^* n}\) for fixed \(c>0\), compression adds only \(c\log^* n\) to the time bound. Increasing the redundancy from one bit per key to any fixed number of bits per key cannot improve the asymptotic time either. Section~\ref{sec:succinctness} proves the lower bound above \(n\) bits.

\begin{figure}[H]
\centering
\begin{tikzpicture}[x=.96cm,y=.70cm,font=\small]
\fill[lilac!42] (5,2.4)--(8.95,.85)--(12.15,.85)--(12.15,2.4)--cycle;
\draw[navy!36,densely dashed] (0,4.65)--(12.15,4.65) (0,2.4)--(5,2.4)--(5,0) (8.95,.85)--(8.95,0) (0,.85)--(8.95,.85) (12.15,2.4)--(12.15,0);
\draw[navy,thin,-{Stealth}] (0,0)--(12.8,0) node[below=4pt] {\(R\)};
\draw[navy,thin,-{Stealth}] (0,0)--(0,5.15) node[above right] {\sffamily Time per operation};
\foreach \y/\t in {4.65/{\log n},2.4/{\log\log n},.85/{\log^* n}}
\node[left=3pt] at (0,\y) {\(\t\)};
\draw[deep,line width=1.55pt] (0,4.65)--(5,2.4)--(12.15,2.4);
\draw[plum,dash pattern=on 4pt off 3pt,line width=1.35pt] (0,4.65)--(5,2.4)--(8.95,.85)--(12.15,.85);
\node[below=4pt] at (0,0) {\(1\)};
\node[below=4pt] at (5,0) {\(n/\log n\)};
\node[below=4pt] at (8.95,0) {\(n/2^{\log^*n}\)};
\node[below=4pt] at (12.15,0) {\(n\)};
\node[deep,above left,font=\sffamily\small\bfseries] at (12.15,2.47) {Deterministic};
\node[plum,above left,font=\sffamily\small\bfseries] at (12.15,.92) {Randomized};
\node[navy,font=\sffamily\small] at (2,1.38) {Same order};
\end{tikzpicture}
\caption{Optimal time per operation as redundancy increases. The axes are schematic. Shading shows the gain from randomization. The randomized curve gives both the expected time without crashes and the worst-case time with rare crashes. The marked interior points illustrate the two thresholds up to constant factors in the exponents.}\label{fig:comparison}
\end{figure}
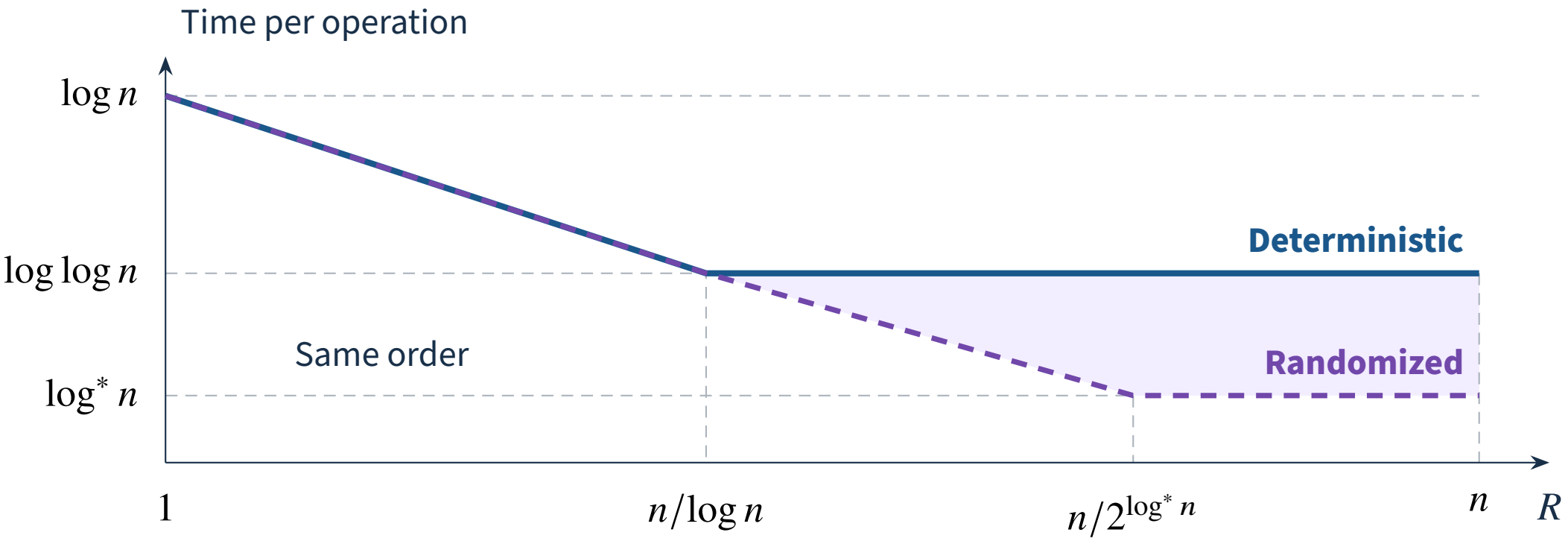

\textbf{When does randomization save time?} Figure~\ref{fig:comparison} compares the two optima. Randomization reduces the \(\log\log n\) term to \(\log^*n\) and leaves the \(\log(n/R)\) term unchanged. It improves the asymptotic order precisely for \(R=n/(\log n)^{o(1)}\). At \(R=n\) the optimum falls from \(\Theta(\log\log n)\) to \(\Theta(\log^*n)\). As \(R\) decreases, randomization continues to save time even after the redundancy becomes too small to sustain iterated logarithmic time.

\textbf{For \(R\le n/(\log n)^{\Omega(1)}\), the deterministic dictionary already attains the randomized optimum.} Its \(O(\log(n/R))\) worst-case time matches even the expected amortized lower bound of \href{https://arxiv.org/pdf/2306.02253\#page=3}{Li et al.}~\cite{r17}, supplying the upper bound previously missing at low redundancy. At \(R=1\), the optimal time is \(\Theta(\log n)\). Even allowing randomization, amortization and rare crashes together cannot improve on the worst-case time of our deterministic dictionary. We prove this by extending the lower bound to executions that may stop early.

\clearpage
\subsection{A Complete Characterization Across Time and Crash Guarantees}

The twelve combinations of four time guarantees and three crash guarantees yield just two optimal tradeoffs. The deterministic curve governs worst-case and pathwise amortized time without crashes. The randomized curve governs all ten other cases. Table~\ref{tab:summary} shows the optimal time per operation in each case. Section~\ref{sec:twelve} gives the formal result and derives every entry from the main theorems.

\begin{table}[H]
\caption{Optimal time per operation up to constant factors for \(1\le R\le n\) and fixed \(\gamma>1\). Only the two pathwise guarantees without crashes require the doubly logarithmic term.}\label{tab:summary}
\centering\small
\setlength{\tabcolsep}{3pt}\renewcommand{\arraystretch}{1.32}
\begin{tabular}{@{}lccc@{}}
\toprule
Time guarantee & No crash & Unconditional risk & Conditional risk\\\midrule
Worst case & \( \log\log n+\log(n/R)\)& \( \log^*n+\log(n/R)\)& \( \log^*n+\log(n/R)\)\\
Amortized on every path & \( \log\log n+\log(n/R)\)& \( \log^*n+\log(n/R)\)& \( \log^*n+\log(n/R)\)\\
Expected given arrival & \( \log^*n+\log(n/R)\)& \( \log^*n+\log(n/R)\)& \( \log^*n+\log(n/R)\)\\
Expected amortized & \( \log^*n+\log(n/R)\)& \( \log^*n+\log(n/R)\)& \( \log^*n+\log(n/R)\)\\
\bottomrule
\end{tabular}
\end{table}

Two longstanding goals in hashing are to bound the time of every operation with high probability \cite{r14,r19,r20} and to drive down the failure probability \cite{r21,r22}. We ask how the optimal time depends on the precise probability guarantee.

Fix a finite legal operation sequence independently of the random choices. An update may signal a crash, at which point we stop the execution. Lookups never crash, and every completed operation must be correct. For every outcome of the random choices, all persistent state must fit in \(B + R\) bits. For each prescribed update \(i\), we consider two ways to limit the probability of a crash.

\textbf{Unconditional crash probability.} For each update \(i\), we require

\[\Pr[\text{the first crash occurs at update }i]\le n^{-\gamma}.\]

\textbf{Conditional crash probability.} For each update \(i\) reached with positive probability, we require

\[\Pr[\text{the first crash occurs at update }i\mid\text{the execution reaches update }i]\le n^{-\gamma}.\]

The conditional bound implies the unconditional one. Multiply the conditional probability by the probability of reaching the update. An unreached update contributes zero.

\textbf{Example.} Take \(\gamma = 2\) and a sequence with at least \(n^2\) updates. Choose one of the first \(n^2\) updates uniformly at random and crash at that update. Each of these updates has unconditional crash probability \(1/n^2\), so the first requirement holds. But if the execution reaches the last of these \(n^2\) updates, it must crash there. The conditional probability is 1, violating the second requirement.

The de-amortized rebuilding techniques of \href{https://arxiv.org/pdf/2111.00602\#page=31}{Bender et al., §5.2}~\cite{r16} allow a dictionary to continue operating after a rare failure. We analyze the execution through the first crash.

We count all attempted operations, including the one that crashes. An amortized bound on every execution limits total time in proportion to the number of attempts on that execution, up to constant initialization time. An expected amortized bound instead compares expected total time with the expected number of attempts. Both apply to every prescribed prefix. An individual expected time bound is conditional on reaching the prescribed operation.

\textbf{Same time, different randomness.} The two crash guarantees yield identical optimal times for every \(R\), yet their randomness requirements can differ fundamentally. Consider attaining \(\Theta(\log^*n)\) worst-case time at \(R=n\). Under unconditional risk a logarithmic seed suffices. Under conditional risk no fixed seed length suffices, even though the expected total number of fresh bits can be smaller than any prescribed inverse polynomial. Section~\ref{s:6} explains why.

\Needspace{9\baselineskip}\subsection{Technical Overview}\label{ch:README}
\textbf{Two terms in the time bound.} At \(R=n\) we pay \(\Theta(\log\log n)\) deterministically and \(\Theta(\log^*n)\) with randomization. Reducing the redundancy adds the same \(\Theta(\log(n/R))\) term to both orders. Why does compression cost both algorithms the same amount of time? Why does determinism cost doubly logarithmic time, and how does randomization reduce that cost to an iterated logarithm? We begin with the choice that sets the time scale in the deterministic construction. Each local problem must be large enough to spread the cost of its index over many records. The fewer extra bits we have, the larger this problem must become.

\textbf{Choosing the size of a block.} Start by imagining a dictionary on blocks that takes logarithmic time in the nominal size of a block. At one redundant bit per key, blocks of polylogarithmic size would give doubly logarithmic time. Even several words of extra space per block would then fit. When the redundancy shrinks we make the blocks larger. In the many-block construction the nominal size is a fixed power of \(\max\{\log n,n/R\}\). Its logarithm has order
\[
 \log\!\left(\max\{\log n,n/R\}\right)
   =\Theta\!\left(\log\log n+\log(n/R)\right).
\]
At \(R=n/\log^2n\), for example, the block size is still polylogarithmic. When the required blocks become too large to pay for their unused capacity, we switch to a single block. At that point \(\log(n/R)=\Theta(\log n)\), so a logarithmic-time solution using only one extra bit suffices.

\textbf{Finding the right block.} A binary search among the blocks could already cost logarithmic time. We index the starts of the intervals they own. A split inserts a new start, but deleting a key never forces us to remove one. Even an empty interval can keep its place in the order. This lets us use a deterministic index supporting just insertions and neighbor searches in doubly logarithmic worst-case time. We periodically replace the index to discard obsolete boundaries, doing a bounded amount of the migration on each edit.

\textbf{Why a block is difficult.} A static encoding could simply give the rank of the set among all sets of its size and list the values in key order. An insertion near the beginning of that order could change the whole representation. Dividing the keys into short intervals seems to fix this problem, but the intervals have unpredictable populations. Reserving room for the largest possible population in every interval would destroy the space bound.

We separate the interval that identifies a record from the physical position that holds it. If an interval has too many records, it sends its excess along a sequence of rows. Changing a single count changes the balance along a path. The dictionary has to find a key without following every move that brought it to its current position. We use counts to recover the routing choices. A change in the encoding of these counts can leave all the records in place. A change of physical location can be scheduled over several updates while lookups still find the record.

\textbf{Saving the last \(\tfrac12\log n\) bits.} Even if we could store the records in exactly the right amount of space, we would still have to encode the counts. Here the dependence between intervals helps. Suppose each of the \(U\) keys were selected independently with probability \(n/U\). All sets of size \(n\) would be equally likely. Encoding a particular one under this distribution costs
\[
 \log\binom Un-\log\Pr[\operatorname{Bin}(U,n/U)=n].
\]
The second term costs about \(\tfrac12\log n\) bits. We cannot afford that loss in a dictionary with one redundant bit.

Group the intervals into a hierarchy. Given the number of records at a parent, encode how its children split that total. Multiplying the conditional probabilities cancels the contributions of intermediate totals. At full capacity the root total is known. Conditioning on it leaves each set with probability \(1/\binom Un\), saving the entire second term. The dynamic construction uses dummy records to control the total as the dictionary changes size. The hard part is to implement this cancellation with finite precision, read individual fields quickly and change them without copying the whole code. Sections~\ref{s:7}--\ref{s:13} implement these steps and account for every bit that must coexist during a change.

\textbf{Avoiding a second logarithmic factor.} Even a single path can be expensive. Decoding the split at each node from scratch could require a separate climb to the root for every node. We predict counts locally and store enough low bits to correct an accurate prediction. When several requests need information farther up, we arrange for them to share the search. This controls the total work of recovering counts. A separate schedule moves records while queries can still find them in either layout.

\textbf{Why compression costs time.} Fill the dictionary and repeatedly look up an old key, delete it and insert a fresh pair. The final map leaves the order of the replacements largely undetermined. If the algorithm seldom revisits locations across an interval of operations, a decoder can use the final image and a few disclosures to predict parts of that order. Too many correct predictions would specify the order too economically. A wrong prediction on a cheap interval would let us encode two executions using almost the same image. The proof counts these costs over many time scales. Conditioning the counting argument on completion also gives a lower bound when a crash can end the experiment early.

\textbf{Why determinism costs time.} Before a deterministic dictionary reads its first word, the key determines where it will look. If many keys lead to the same address, we can supply the contents of that word once and eliminate a read for all of them. If the addresses are dispersed, we try the contents from before a batch of updates. Many failed predictions would mean that the updates changed many locations. Iterating this argument on a single carefully chosen history forces the doubly logarithmic term even when compression is cheap.

\Needspace{8\baselineskip}\textbf{How randomization saves time.} A random permutation distributes the keys among small regions. Each region uses a short index to locate a candidate record, whose full key is checked before replying. Near \(R=n\), the main challenge is to change very few assignments per edit. With less redundancy, storing all the indices becomes expensive. We can then spend more time per edit to encode the indices more compactly. Each layout provides a test for whether a region can accommodate its records.

The two randomized algorithms differ in what happens when the ordinary layout cannot accommodate a record. The Las Vegas algorithm keeps exceptional records separately and can occasionally convert the entire dictionary. The algorithm with a worst-case deadline puts records in an indexed queue and retries one per update. A key that once caused a rejection may have disappeared by the time we inspect the queue. We therefore bound the space used by waiting records using the union of recent keys, and control the cost of indexing them using just the current keys.

We change the permutation one transposition at a time, keeping an independent factor intact. A first crash can then be witnessed using only recent random choices. This gives a risk bound even conditional on arrival. Conversely, fixing all bits used so far brings the deterministic lower bound back into play. It forces a fast algorithm either to draw another bit or to crash on a suitable continuation.

\textbf{Reading the proof.} Section~\ref{s:2} gives three upper bounds and a lower bound, then derives the twelve guarantees. Sections~\ref{s:3}--\ref{s:5} prove the time bounds using the technical results in the later sections and appendices. Section~\ref{s:6} explains the randomness separation. Appendix~\ref{s:A} contains the two lower-bound experiments, Appendices~\ref{s:B} and~\ref{s:C} give the randomized implementations, and Appendix~\ref{s:D} supplies the packing primitives. Appendix~\ref{s:E} treats other parameter ranges.

\clearpage
\startsec{Model and Main Theorems}{Main theorems}
\label{ch:main}
\begingroup
\setlength{\abovedisplayskip}{6pt}\setlength{\belowdisplayskip}{6pt}
\setlength{\parskip}{3pt plus 1pt minus 1pt}
\subsection{Dictionaries and Space}

Store at most \(n\) distinct keys in \([U]=\{0,\ldots,U-1\}\), each with a value in \([V]\). Membership has \(V=1\). Start empty. Inserting an absent key and its value requires free capacity. A present key can be deleted by key alone or its value overwritten, even at capacity. Lookup returns the value or reports absence.

Fix \(\sigma>0\) and \(a\ge1+\sigma\). For all sufficiently large \(n\) assume
\[
 n^{1+\sigma}\le U,\quad 1\le V,\quad \max(U,V)\le 2^w,\quad w\le a\log n,\quad 1\le R\le n.
\]
The space limit is \(B+R\) bits, where \(B=\log\bigl(\sum_{j=0}^n\binom Uj V^j\bigr)\). We suppress rounding. The last word counts only to its actual extent. Logarithms are binary except \(\ln\), \(\log^+ x=\max(0,\log x)\), and \(\log^*x\) counts iterations down to at most one.

\textbf{Word RAM.}\label{sec:main-machine-and-space} A unit instruction on a bounded number of \(w\)-bit words can load or store aligned words, compare, branch, perform Boolean operations, shift within a word, add, subtract, multiply, divide with remainder or draw up to \(w\) fair bits. Table reads cost time. No free clock or random tape position is visible. We count shared read-only data separately. They are prepared independently of the operation sequence.

The primary bound excludes a constant number of temporary registers that carry no state across calls. Strict accounting includes them. All other dynamic storage counts at peak, including work arrays, spills, pending changes and random bits drawn during execution and saved across calls. Lookups never write to the dictionary.

\subsection{Legal Executions and Crashes}
Deterministic histories may be adaptive. For randomized guarantees fix any finite legal list independently of all choices. One algorithm must handle every prefix without knowing the horizon. Each attempt terminates, and each completed operation is correct. Only updates can crash. An update may deliberately signal a crash even if it could complete. Execution stops at the first crash. For a fixed exponent \(\gamma>0\), at each prescribed update \(i\), we consider
\[
\begin{aligned}
\text{Unconditional risk}\qquad &\Pr[\text{first crash at }i]\le n^{-\gamma},\\
\text{Conditional risk}\qquad &\Pr[\text{first crash at }i\mid i\text{ reached}]\le n^{-\gamma}.
\end{aligned}
\]
The conditional constraint applies only at positive arrival probability.
\subsection{Four Time Guarantees}
Count every attempted call, including a crashing call. Include initialization in total time. A time bound \(W\) per operation applies uniformly to lookups, insertions, deletions and overwrites. We consider four guarantees.
\begin{enumerate}
\item \textbf{Worst case.} Each attempted call takes at most \(W\) time on every execution.
\item \textbf{Amortized on every execution.} Total time on each prefix is at most \(W\) times the number of attempts plus \(O(1)\).
\item \textbf{Expected given arrival.} Each prescribed call reached with positive probability takes expected time at most \(W\) conditional on arrival.
\item \textbf{Expected amortized.} On each prefix, expected total time is at most \(W\) times the expected number of attempts plus \(O(1)\).
\end{enumerate}
\endgroup
The additive constant is uniform over prefixes. The first two guarantees are \emph{pathwise}.
\clearpage
\subsection{Three Upper Bounds}\label{sec:main-main-result}
Use the parameters of Section~2.1 and fix \(\epsilon>0\), \(\gamma>1\). All three dictionaries run on the \textbf{word RAM}, start empty in constant worst-case time on arbitrary old data, and use \(B+R\) dynamic bits with a constant number of temporary registers. Under strict accounting the same upper bounds hold at \(C\log n\le R\le n\) for a sufficiently large constant \(C\).

In each construction the shared read-only bits, preparation time and additional bits used during preparation are each \(o(n^{\min\{\epsilon,1/4\}})\). These preparation bounds include all advice, seeds and tables supplied at setup. Any tables or random bits created and stored during execution count toward \(B+R\), even while a replacement table is under construction. We count every independent fair bit drawn, even if discarded. All upper-bound lookups are read-only and return the value or report absence. A single design works for every horizon.

\begin{theorem}[Deterministic worst-case time]\label{det}
For every \(1\le R\le n\), a deterministic dictionary supports each lookup, insertion, deletion by key and overwrite in worst-case time
\[
 O\bigl(\log\log n+\log(n/R)\bigr).
\]
The guarantee holds on every legal history, with no crashes.
\end{theorem}

The next two theorems give the optimal randomized time per operation. They also give a stronger guarantee for lookups. Even when the optimal time per operation is superconstant, lookups take constant time under the respective guarantees throughout \(R\ge n/(\log n)^c\), for any fixed \(c>0\) chosen before preparation. All constants may depend on the fixed parameters.

\begin{theorem}[Las Vegas time with a short seed]\label{lv}
For every \(1\le R\le n\), a dictionary that never crashes uses \(O(\log n)\) random bits at setup and none thereafter. Every call terminates correctly on every outcome. At each prescribed position of a fixed legal list its expected time is
\[
 O\bigl(\log^*n+\log(n/R)\bigr).
\]
For \(R\ge n/(\log n)^c\), lookups and overwrites each take \(O(1)\) expected time.
\end{theorem}

\begin{theorem}[Worst-case time with rare crashes]\label{deadline}
For every \(1\le R\le n\), under either risk constraint with probability bound \(n^{-\gamma}\), a randomized dictionary takes worst-case time
\[
 O\bigl(\log^*n+\log(n/R)\bigr)
\]
on every attempted operation. For \(R\ge n/(\log n)^c\), each reached lookup takes \(O(1)\) worst-case time. Overwrites count as updates.

\textbf{Unconditional risk.} \(O(\log n)\) bits suffice at setup with no further draws.

\textbf{Conditional risk.} With \(O(\log n)\) setup bits, at most one fresh bit per attempted update suffices. No lookup draws a bit.
\end{theorem}

Theorem~\ref{thm:fresh} in Section~\ref{s:6} bounds the draws per update and over the entire execution and shows why the supply of fresh bits can have arbitrarily small expected cost even when no fixed supply suffices on every path.

\clearpage
\subsection{Lower Bounds}\label{sec:lbs}
\begin{theorem}[Time, lookup cost and randomness]\label{lower}
For all \(1\le R\le n\) the following statements hold under either space convention.

\textbf{Time per operation.} Even under unconditional risk \(n^{-\gamma}\), expected amortized time is \(\Omega(\log^*n+\log(n/R))\). Without crashes, amortization on every execution requires \(\Omega(\log\log n+\log(n/R))\). Both lower bounds in this paragraph allow free local computation and temporary storage, free independent randomness and lookups that write to the representation.

\textbf{Lookup time.} With polylogarithmic amortized update time, a deterministic dictionary needs \(\Omega(\log\log n)\) worst-case time separately for successful and unsuccessful lookups, even after update-only histories.

\textbf{Random bits.} Here we require the read-only lookup interface of Section~2.1 and count setup and update draws alone. Suppose \(R=n/(\log n)^{o(1)}\) and the worst-case or pathwise amortized time is \(O(\log^*n+\log(n/R))\). Under either risk constraint some fixed list requires at least \(\lceil\gamma\log n\rceil\) bits on every path, including those that crash. Under conditional risk, for each finite bound some fixed list requires more bits on every successful execution. The same bit bounds apply at every \(1\le R\le n\) if updates have a pathwise polylogarithmic bound and either positive or negative lookups take constant worst-case time. Section~\ref{ch:draws} gives the precise hypotheses.
\end{theorem}

\subsection{Consequences for the Twelve Guarantees}\label{sec:twelve}
A worst-case bound implies both pathwise amortization and an individual expectation given arrival. Multiply the latter by the arrival probability and sum over positions to obtain expected amortization. Conditional risk implies unconditional risk. Without crashes, fixing every random bit to zero preserves pathwise guarantees, so the deterministic lower bound applies.

\textbf{Upper bounds.} The deterministic dictionary (Theorem~\ref{det}) gives both pathwise bounds without crashes, shown in blue in \(\dcost\). The Las Vegas dictionary (Theorem~\ref{lv}) gives the two expected bounds without crashes, improving the first term in green in \(\rcost{mint}\). Theorem~\ref{deadline} gives the other eight bounds, with the improvement in purple in \(\rcost{lilac}\). For \(R\le n/(\log n)^{\Omega(1)}\), the blue term \(\markterm{azure}{\log(n/R)}\) determines the order in every entry, so the deterministic dictionary alone suffices.

\textbf{Lower bounds.} The first bound in Theorem~\ref{lower} forces the underlined sum in \(\rcost{mint}\) and the underlined term in \(\dcost\). The second bound supplies the deterministic term. The table gives the optimal time per operation. Theorems~\ref{lv}--\ref{lower} distinguish the lookup and random-bit guarantees.
\begin{table}[!ht]
\caption{Optimal time per operation for fixed \(\gamma>1\), \(1\le R\le n\) and the parameters of Section~2.1 with temporary registers. Blue marks the terms achieved by the deterministic construction. Green and purple identify the improvements supplied by the Las Vegas and rare-crash constructions, respectively. Orange underlining marks the terms forced even by expected amortization under unconditional risk. Theorem~\ref{lower} supplies the remaining pathwise term.}\label{table:main}
\centering\small
\setlength{\tabcolsep}{3.5pt}\renewcommand{\arraystretch}{1.59}
\begin{tabular}{@{}lccc@{}}
\toprule
\textbf{Time guarantee}&\textbf{No crash}&\textbf{Unconditional risk}&\textbf{Conditional risk}\\\midrule
Worst case per operation & \(\dcost\)&\(\rcost{lilac}\)&\(\rcost{lilac}\)\\
Amortized on every execution & \(\dcost\)&\(\rcost{lilac}\)&\(\rcost{lilac}\)\\
\begin{tabular}[c]{@{}l@{}}Expected per operation\\[-6pt]given arrival\end{tabular} & \(\rcost{mint}\)&\(\rcost{lilac}\)&\(\rcost{lilac}\)\\
Expected amortized & \(\rcost{mint}\)&\(\rcost{lilac}\)&\(\rcost{lilac}\)\\
\bottomrule
\end{tabular}
\end{table}

\clearpage
\startsec{Lower Bounds}{Lower bounds}
\subsection{The Cost of Succinctness}\label{sec:succinctness}
We prove the expected amortized lower bound of Theorem~\ref{lower}. Count reads and writes to the persistent representation, allowing unbounded local computation and scratch within each call. Even a lookup may write. A RAM instruction makes at most a constant number of these accesses. Every return discards all local state.

\textbf{The experiment.} Start with a uniform full map and insert its \(n\) old keys in increasing order. A replacement looks up an old key, deletes it and inserts a fresh pair. The replacement order of the old keys is random, and the sample of old and fresh keys is independent of the algorithm. Appendix~\ref{s:A} specifies the experiment and proves the following estimate. The positive lookup is essential to the proof and is charged to the sequence.

\textbf{Why the replacement order is expensive.} On cheap intervals the final image and a few disclosures let a decoder predict part of the old order. Too many correct predictions specify the order too economically. For a wrong prediction the decoder can combine two possible computations into one image with a short correction. This also has a counting limit. The proof charges the resulting repetitions of accesses across several time scales. The charge is for a sequence containing all three kinds of calls. It does not force a large cost for any one update type.

\begin{lemma}[Replacements on surviving histories]\label{surv}
Under the hypotheses of Section~2.1 there is a distribution over legal lists of \(O(n)\) calls, each consisting of a fill and a linear number of replacements, with the following property. If the probability of completing the experiment is at least \(1/2\), the expected number of accesses after the fill, conditional on completion, is
\[
 \Omega\bigl(n(\log^*n+\log(n/R))\bigr).
\]
\end{lemma}
\begin{proof}
Use one batch of Section~\ref{ch:replacements} with a number of replacements equal to the largest power of two at most \(n/2\). We have \(U-n\ge n\) and \((U-n)^2V\ge Un^{1+\sigma/2}\) for large \(n\), so its product condition holds with exponent \(\sigma/2\). The logarithm of the number of full maps differs from \(B\) by \(O(1)\), since the ratio of successive terms going down from capacity is at most \(n/((U-n+1)V)=o(1)\). Restricting the count to a success event of probability at least \(1/2\) adds at most one further bit. Thus the effective redundancy in \hyperref[sec:replacements-from-events-to-rates]{the conditional estimate (3)} is \(\Theta(R)\). Its logarithmic term is \(\log(n/R)-O(1)\) or greater, and the iterated logarithm loses at most a constant. Since \(w=\Theta(\log n)\), the estimate gives the claim.
\end{proof}

\textbf{From the experiment to a fixed list.} Under unconditional risk the chance of a crash on any one list is at most \(3n^{1-\gamma}=o(1)\). Multiply the lemma by the completion probability and average over the prescribed lists. Some fixed list has at least this expected cost, while its expected number of attempts is at most \(4n\). This proves the expected amortized lower bound. The argument never assumes that a map conditioned on survival is uniform. Section~\ref{ch:survival} analyzes the smaller probabilities of completion that arise at other risk exponents.

\textbf{Why an iterated logarithm remains.} At \(R=n\) the compression term vanishes. The experiment still charges work at several nested time scales. In the \hyperref[sec:replacements-one-tree-for-both-losses]{recursive partition in Appendix~\ref*{s:A}}, start with a linear number of replacements. The ratio of the initial window length to the current length starts at one and grows by at most one exponentiation per level, up to constant factors. Before the partition stops, this ratio must reach order \(\log n\) or larger. Reaching that scale takes \(\Omega(\log^*n)\) levels.

\textbf{Beyond one bit per key.} For \(n\le R\le cn\) with fixed \(c>1\), repeat the same experiment. The effective redundancy divided by the number of replacements is bounded by a constant, so the iterated logarithm subtracted in Appendix~\ref{s:A}, equation~(3), is \(O(1)\). This still gives \(\Omega(\log^*n)\) even in expected amortized time. The upper bound uses only \(n\) redundant bits.

\clearpage
\subsection{The Cost of Determinism}\label{sec:det-cost}
The replacement experiment allows randomization. To see the additional restriction imposed by determinism, consider a lookup on an image reached by updates alone. Before the first read the key determines the address. If many queries ask for the same word, a description of that word answers all their first reads. If most ask for different words, try supplying the contents from before the latest updates. When many of these guesses fail, the updates must have changed many different locations.

Section~\ref{ch:determinism} of Appendix~\ref{s:A} turns this observation into a recursive test. It plants membership bits on fresh keys. Each step either forces substantial work or removes one initial read from a family of candidate decision trees. There is a difficulty with the order of choices. An adversary that chooses different later updates for every guessed description might never produce a single hard history. The proof builds the next distribution using all the descriptions together, then identifies the failed predictions after the updates.

\begin{lemma}[Eliminating reads]\label{lem:read}
Under the parameters of Section~2.1, every deterministic dictionary requires \(\Omega(\log\log n)\) amortized time per operation. If updates alone take polylogarithmic amortized time, some positive lookup after updates alone requires \(\Omega(\log\log n)\) initial reads. The same holds for some negative lookup, possibly after a different history.
\end{lemma}
An initial read accesses a location for the first time in that call. Both tests can start at any valid empty representation, a property we will use in Section~\ref{s:6}.

\begin{proof}
We specialize the two estimates of Section~\ref{ch:determinism}. The representation fits in \(3n\) words for large \(n\), since \(B+R\le 2nw+\log(n+1)+1+n\). The polynomial gap between \(U\) and \(n\) supplies \(\Theta(\log n)\) bits in \(\min\{\log n,\log(U/n)\}\). For the first test we need to account for the width of a word. For the second we must also account for how many words the updates can change. Since the word width is logarithmic and the amortized update time is polylogarithmic, the logarithm of either quantity is at most \(O(\log\log n)\). Thus both estimates in the appendix allow the recursion to use a small fixed power of \(\log n/\log\log n\) parts.

Each level of the recursive elimination uses three successive parts of a trial. The number of parts therefore grows exponentially in the number of reads eliminated. This gives
\[
 \Omega\!\left(\log\frac{\log n}{\log\log n}\right)=\Omega(\log\log n)
\]
levels and hence the claimed bounds.
\end{proof}

\textbf{Time per operation.} Without crashes, answering every request for random bits with zeros, including during setup, preserves exactness and any pathwise time guarantee. Thus the first conclusion applies. Taking the maximum with the bound from Section~3.1 gives the sum of the two bounds up to a factor of two, proving the claims about time per operation of Theorem~\ref{lower}.

\subsection{Deterministic Lookup Time}
Why can we force a costly hit and a costly miss separately? Suppose, for example, that every hit needs at most a prescribed number of initial reads. Simulate a query up to that limit. If it tries to read one more new location, report absence. This gives a correct membership decoder for both signs. If we assume fast misses instead, return presence upon truncation. The same decision-tree argument now tests the decoder on copies of the image without issuing any actual queries. Its time charge falls on updates alone. The proof of Lemma~\ref{lem:read} in Section~\ref{ch:determinism} gives the two stopping rules and the full counting argument.

Repeating a read-only lookup leaves its witness image intact, so the bound also holds for a separate amortized coefficient on that sign.

The two lower bounds now give the targets for the constructions. Section~\ref{s:4} matches the deterministic bound for the entire space range. Section~\ref{s:5} shows which operations randomization can accelerate. We return to the same deterministic test in Section~\ref{ch:draws} to prove the random-bit assertion of Theorem~\ref{lower}.

\clearpage
\startsec{Optimal Deterministic Dictionaries}{Deterministic dictionaries}
\subsection{One Extra Bit per Key}
Start with \(R=n\). A directory with one word per key would already exceed the redundancy by a logarithmic factor. Instead, let a directory entry stand for a large group of keys. If a group of nominal size \((\log n)^{12}\) can be maintained in logarithmic time in its size, each local change takes only \(O(\log\log n)\) time. Even several words per group would fit easily.

Two issues prevent a direct partition into independent dictionaries. The keys can all lie in a very short interval. Also, moving a boundary changes which group owns a record even when there is no room to move the record itself. We use intervals to identify owners and separate physical positions to store the records. Empty blocks can lend space. During a split the old and new descriptions coexist, and a query checks the relevant candidates without helping the split.

\subsection{Locating a Block in Doubly Logarithmic Time}
Suppose we have already solved the problem inside a block. To find the block we need the last interval start at or before the name being sought. We could store the starts in a balanced search tree, but even with a polylogarithmic number of records per block this search could take \(\Theta(\log n)\) time. How can the outer search be as fast as the inner one?

\textbf{Indexing interval boundaries.} An interval start is a position in an ordered universe. Deleting the record that once defined it leaves that position meaningful. A split adds a boundary. A deletion can empty an interval, but the interval will still answer a search correctly. Thus within one generation we need only insertions and neighbor searches.

\textbf{Why an insertion-only index helps.} Section~\ref{ch:ordered} supports both operations in deterministic \(O(\log\log n)\) worst-case time, using linear space in words in the capacity of the index. The search works in two stages. Group consecutive starts into groups of polylogarithmic size. A search among the group separators directs us to a small balanced tree. Descending that tree takes doubly logarithmic time. If a neighbor lies just outside the group, one link in the global order suffices.

The separator search itself must also finish in doubly logarithmic time. The construction uses tables to test prefixes in a trie and a bounded number of levels of snapshots to reduce the space. The resulting search is fast, but inserting a separator can still take polynomial time in \(\log n\). Grouping gives us time to do this work. The groups are chosen large enough to spread an insertion over many ordinary edits while the old search path still works.

\textbf{Publishing a separator.} Even if many groups approach a split at once, the algorithm does not start all their publications at once. At regular intervals it selects a largest eligible group. The split has already fixed the cut, and insertions cannot invalidate it. While the new separator is being installed, a search reaching the old group can still choose the correct side locally. The separator and its handle become visible together. The scheduling argument in Section~\ref{ch:ordered} bounds the largest group even while it waits. This is how the worst-case guarantee survives publication.

\textbf{Discarding obsolete boundaries.} The dictionary itself still supports arbitrary deletions. We replace its interval index over an epoch of \(n\) elementary size changes, counting an overwrite twice. The new generation owns a growing prefix of the name order. Each size change pays for four steps, each moving one record or skipping one empty interval, until the old generation is exhausted.

At most \(n\) records are present initially, and at most \(n\) more can be inserted during the epoch. The split count in Section~\ref{ch:generations} leaves fewer than \(n\) old starts to skip. Thus fewer than \(3n\) steps suffice. A migration can finish even between the two halves of an overwrite. The next search consults the current ownership boundary, so no operation has to finish the migration on its own.

\clearpage
\subsection{The Local Representation Theorem}
We state the interface at the level needed to choose the block scale. Section~\ref{ch:geometry} defines the exact block parameters and the representation of a record. A nominal size sets the precision of local computation. It need not equal the current number of records.

\begin{theorem}[Local representation and its two uses]\label{localrep}
For the machine and alphabets of Section~2 there is a deterministic representation with the following two implementations. Use the block scale \(q\), the smallest power of two at least \(\max\{\log n,n/R\}\). For a sufficiently large fixed \(J\) choose the implementation as follows.
\begin{enumerate}
\item If \(q\le n^{1/J}\), use nominal size \(q^{12}\) and load limit \(3\cdot q^{32}\). A local edit or search takes \(O(\log q)\) time. The interval index and migration schedule use a bounded number of local calls and \(O(\log q)\) additional time per dictionary operation. Including idle and migrating blocks, indices, scratch and temporary registers, the peak is at most \(B+o(n/q)\) bits.
\item If \(q>n^{1/J}\), a single block of nominal size \(n\) supports each operation in \(O(\log n)\) time with \(B+1\) bits and a fixed number of temporary registers. With registers charged the peak is at most \(B+O(\log n)\).
\end{enumerate}
Both implementations support the full interface, preparation and constant initialization of Theorem~\ref{det}.
\end{theorem}

The exponents \(12\) and \(32\) leave room for the index and for temporary imbalances during splits. Only the logarithm of the block size enters the time bound. The first assertion concerns a collection of cooperating blocks. It would be invalid to charge the information minimum independently at each current load and assume one could freely move the boundaries of the resulting bit strings. Section~\ref{ch:cost} accounts for a fixed physical image throughout the changes.

\subsection{Trading Space for Time}
The parameter choice can be read directly from the desired cost. The logarithm of a block size \(q^{12}\) is \(12\log q\). We want the fixed cost of the blocks to fit within \(R\) bits, so we choose \(q\ge n/R\). We also impose \(q\ge\log n\) to pay for global words. To see the slack, the count of physical blocks in Section~\ref{ch:outside} exceeds \(n/q^{12}\) by \(O(1+n/q^{32})\). The resulting excess capacity and the control words together cost, for a fixed \(b\),
\[
 O\left(q^{12}\log n+\frac{n\log n}{q^{20}}+
              \frac{n(\log n)((\log q)^b+q^2)}{q^{12}}\right)=o(n/q).
\]
Indeed \(q^{13}\log n=o(n)\) for large enough \(J\), and \(\log n\le q\). The base price of the records also matters. Section~\ref{ch:cost} shows that its excess over \(B\) is \(o(n/q)\), using the polynomial gap between \(U\) and \(n\) and choosing \(J\) after the constants in the local code. This accounts for the first space bound.

For example, at \(R=n/\log^2 n\) the nominal size grows to within a constant factor of \((\log n)^{24}\). The logarithm of that size is still doubly logarithmic. More generally, any fixed polynomial in \(\log n\) in the denominator preserves this time.

\clearpage
\subsection{One Extra Bit in Total}
At \(R=1\), even one stored pointer can exceed the available slack. A separate issue is the price of approximating the number of possible sets. The binomial probability of the exact population gives
\[
 \log\binom Un=n\log(U/n)+(U-n)\log\frac{U}{U-n}+\log\Pr[\operatorname{Bin}(U,n/U)=n].
\]
Discarding the final term already loses order \(\log n\) bits. Here is how the algorithm recovers this term. Each source describes its records and leaves a label identifying its count. Apportion a common label volume among the possible counts according to a binomial law. At a merge we encode the split of a total conditional on that total. Multiplying the conditional probabilities cancels all the internal factors. The root has no parent, so the probability of the prescribed total remains. The label volumes cancel against the corresponding charges at the sources. The exact accounting in \hyperref[sec:geometry-cancellation]{Section~7.1} carries out this calculation with the actual leaf sizes.

How do we store a label when there is no space for even a pointer? A source already supplies digits needed to distinguish the records it contains. At a merge we use some of this information in a joint encoding of the split and the labels. The original digits must be recoverable as well. Otherwise the shorter description would lose information about the records. Section~\ref{s:9} separates the digits that can be read privately from the ones that require this joint decoding.

\textbf{Starting the search.} A separate pointer to the first readable field would spoil the bound. The single block therefore uses the dummy records to expose its initial state. When many dummies are available a designated leaf supplies space for the control information. Near capacity there are few possible loads, so a small alphabet suffices instead. Section~\ref{ch:return} handles the transition. A dummy suffix keeps the population fixed up to a single elementary change. The final conversion accounts for the full representation, including incomplete operations. Section~\ref{ch:cost} gives the exact inequality.

\subsection{Why Local Updates Are Fast}
Consider adding one record to a source whose row is already full. We have to find the displaced record, determine where it goes and update the information that future searches will use. Even if the affected rows form a single path, recovering a split separately at each row by descending from the root could cost quadratic time in the height. Here is how the proof avoids paying for the same search repeatedly.

\textbf{Recovering a count locally.} Suppose we store the low bits of a count and have an estimate of its value. The possible counts with those bits form an arithmetic progression. If the error is less than half the spacing, the nearest candidate is the true count. This is useful because estimates can remain unchanged through many edits. A one-unit change of the count usually needs only a change of the low bits. The difficulty is to recognize when the available information does not yet single out one candidate.

\textbf{Sharing the remaining searches.} When the local information is insufficient, a request continues to a higher split. Several requests may need the same information there. Section~\ref{ch:paths} arranges the exceptional requests so that the cost is charged to the distinct continuations that they need. In particular, a request that only needs to distinguish two possibilities can sometimes use a single parity bit in place of a repeated long search. The important bound concerns all the requests generated by one edit together.

\textbf{Separating numerical and physical changes.} Suppose the estimate and the true count both increase by one. Their difference is unchanged, yet an additional record may have to pass to the next row. Conversely, revising an estimate may change the stored difference while every record stays put. We therefore compute the changes to the routes and to the code separately. Section~\ref{s:9} shows how to recover the choices represented by a split without unpacking an entire row.

\textbf{Keeping a search valid during a move.} A change of assignment can leave two layouts in use. The dictionary keeps track of which positions have been transferred. Searches use that information without advancing the transfer. Before replacing a field used to interpret the old layout, the update must finish every part of the current search that still needs its old contents. Sections~\ref{s:10} and~\ref{s:11} give the allocation and the order of these reads and writes.

Together these bounds pay for a bounded number of passes, with total work logarithmic in the nominal block size. In the many-block case this is \(O(\log\log n+\log(n/R))\). In the single block it is \(O(\log n)\). Section~\ref{s:12} checks that the temporary coexistence of old and new information also fits the space bound.

\subsection{Proof of Theorem~\ref{det}}
In the first case \(n/q\le R\). The time is \(O(\log q)\), since a bounded number of calls each take \(O(12\log q)\). In the second case \(\log n=O(\log q)\), and one extra bit suffices since \(R\ge1\). Under strict accounting choose \(C\) large enough to pay for all temporary registers in that case. In both cases
\[
 \log q=\Theta(\log\log n+\log(n/R)).
\]
The choice is made before initialization, so only one design is stored. This proves Theorem~\ref{det} subject to Theorem~\ref{localrep}. Sections~\ref{s:7}--\ref{s:13} establish its two assertions.

For \(R\ge n/(\log n)^c\) with any fixed \(c>0\), the algorithm also attains the optimal deterministic worst-case lookup time. Indeed its \(O(\log\log n)\) bound matches Section~3.3 even against dictionaries allowed polylogarithmic amortized updates.

\clearpage
\subsection{Following an Overwrite at Full Capacity}
We illustrate the first implementation by changing the value at key \(u\) while the dictionary is full. This example requires both directions of the interface. We must locate the old pair using only the key, then insert the new pair even if it belongs to a different interval. The exact implementation is in Section~\ref{ch:generations}.

\textbf{Finding the old pair.} Order pairs by \(y=uV+v\) and group consecutive coordinates into units of width \(D\ge V\). A search for \(u\) has no access to \(v\), but the interval
\[
 [uV,(u+1)V-1]
\]
meets at most two units. For each candidate \(i\) we route the name \((i,u)\) through the interval index. The local search reconstructs a candidate coordinate \(y\). Accept only if \((\lfloor y/D\rfloor,\lfloor y/V\rfloor)=(i,u)\). This is why a unit number by itself cannot serve as a key. A failed lookup tests both candidates when necessary and advances no pending work.

\textbf{Changing the owner.} Delete the old pair before inserting its replacement. This frees a position even at capacity. An interval boundary is an ordered name and stays meaningful if its defining record disappears. We can therefore leave the boundary in the index after the deletion. Before the insertion we search again. The new value may cross a unit boundary, and the deletion itself may have advanced a migration.

\textbf{Splitting without a pause.} Let \(K=q^{32}\). When an interval reaches \(2K\) records, open its right neighbor. After each of the next \(K/8\) edits in the interval move eight successive left maxima to the right. These transfers do not trigger further split work. At every step the right minimum identifies the cut. At completion exactly \(K\) records have been transferred and the ordinary edits contribute at most \(K/8\) changes on either side. Both loads therefore lie between \(7K/8\) and \(9K/8\). The transient load is below \(3K\), justifying the larger limit in Theorem~\ref{localrep}.

The example separates the work needed to locate a record from the work needed to keep locations up to date. The deterministic lower bound still applies to the search alone. We next ask how much of that search time a random choice of locations can save.

\clearpage
\startsec{Optimal Randomized Dictionaries}{Randomized dictionaries}
\subsection{Where Randomized Constructions Are Needed}
When \(R\le n/(\log n)^{\Omega(1)}\), Theorem~\ref{det} gives \(O(\log(n/R))\) worst-case time. By Theorem~\ref{lower} even expected amortization with unconditional risk cannot improve this order. In particular at \(R=1\) the same deterministic algorithm suffices for all twelve guarantees.

Even where the two curves agree, randomization can still speed up lookups. At \(R=n/\log n\) a deterministic lookup can take doubly logarithmic time even with polylogarithmic updates. We will make it constant in the worst case with rare crashes and constant in expectation without crashes. Both guarantees extend to \(R\ge n/(\log n)^c\) for each fixed \(c>0\).

\textbf{Choice of algorithm.} Thus we need randomized constructions only within a polylogarithmic factor of linear redundancy. We give them some overlap with the range where the deterministic algorithm already attains the optimal time per operation, so we can still guarantee fast lookups there. Choose a fixed integer \(l>c+1\). Use the deterministic dictionary when \(R<n/(\log n)^l\). In the rest of this section assume \(R\ge n/(\log n)^l\). We can charge even the temporary registers within \(B+R\) bits.

\subsection{A Common Representation}
Two demands determine the design. Near \(R=n\), we need updates faster than doubly logarithmic time. We use a layout that supports very few changes of location on an edit. Farther down the curve, \(\log(n/R)\) can already pay for \(O(\log\log n)\) work per update. Here we can afford a more elaborate encoding to save space, provided a query can read the answer without decoding the whole region. We give the two layouts a common interface so that the same algorithms can handle exceptions in both.

Apply a permutation to the key, then read the result as a root number, a head and a tail. Think of a root as a small dictionary. The head directs a search inside the root. We verify the entire name before reporting a hit. The value plays no part in deciding whether a set of names fits.

\begin{lemma}[Admission and lookup]\label{admit}
There are equal-size regions for the roots and a test for each root depending only on its set of names. Every subset of a passing set passes. On a passing set, lookup and a change of value take constant time. A deletion, a test of a proposed addition and an admitted insertion take \(O(\log^* n+\log(n/R))\) worst-case time. The regions together cost at most \(B+R/2+o(R)\) bits.
\end{lemma}
\begin{proof}
\textbf{Saving moves near linear redundancy.} A search uses the short part of a key to find a candidate slot. The remaining key bits and the value can occupy any slot assigned to that record. This freedom matters on insertion. Changing the short description of the assignment can avoid shifting a long run of records. For \(\lceil n/R\rceil\le 2\lceil\log n\rceil^{1/64}\), clusters in Section~\ref{ch:placement} store short prefixes that direct a query to at most one candidate digit. An edit can change several assignments. To see why the number of changes is small, consider how the layout matches records to slots.

\textbf{Where the iterated logarithm comes from.} Leaves match records and slots locally. An internal node pairs the remaining requests from its children with their remaining free slots. Adding one request either consumes a free slot or sends one request up. Deleting a matched request can free a slot or let another request take its place. In either direction only one change propagates upward and at most one old and one new pair change per level.

The tree groups slots so that two steps down to a nonleaf reduce the number of slots to at most the logarithm of the starting number. Thus only \(O(\log^*n)\) levels can contribute to one edit. The extra work within a leaf costs \(O(1+\log(n/R))\). Section~\ref{ch:placement} shows how the short assignment records let the word RAM perform this work without scanning the children.

\textbf{Saving directory space at smaller redundancy.} Below the corresponding redundancy threshold, we can afford \(O(\log\log n)\) time to edit a root. Section~\ref{ch:roots} divides its heads among a tree of fixed depth. A very full interval can afford a directory because encoding a dense subset saves bits. At ordinary populations each child receives a rounded number of chunks, with the choices of rounding coordinated to give exactly the parent's total. The long digits have a separate assignment. Thus an edit can change the allocation without forcing the query to reconstruct it by scanning the siblings. Section~\ref{ch:shapes} proves the admission and space inequalities for both choices. This leaves space for exceptions.
\end{proof}

\subsection{Keeping Lookups Fast Despite Exceptions}
Both algorithms try the same ordinary representation. They differ in what happens to a record that cannot be admitted. The Las Vegas algorithm can rebuild an exceptional region. With a worst-case deadline it places the record in a queue. A query must still find the record even if no later update ever arrives.

Two different events can make a particular operation expensive. The key being searched for may lie in an exceptional root, or exceptional roots throughout the dictionary may together exhaust the space left for them. The first estimate controls the work charged to one key. The second controls the space needed by all exceptional records at once.

 Call a root bad if its set fails admission. Write \(N_u\) for its population and \(E\) for the space parameter of Section~\ref{ch:shapes}. The threshold \(E\) bounds the number of exceptional records we can store separately. We choose it so that \(E\log n=o(R)\). This leaves room for several words per record. The second estimate below also controls the larger reservations needed when many waiting records fall in one root. For any fixed positive integers \(A,H_0\), Section~\ref{ch:occupation} constructs a permutation using \(O(\log n)\) independent fair bits with the following properties.
\begin{enumerate}
\item On at most \(n+1\) fixed inputs with one distinguished key, the root \(u_*\) of that key satisfies
\[
 \mathbb E[(1+N_{u_*}){\bf1}_{\{u_*\text{ bad}\}}]=O((\log n)^{-A}).
\]
\item On at most \(n+E+1\) fixed inputs,
\[
 \Pr\left[\sum_{u\ \mathrm{bad}}N_u^2\ge E/100\right]\le n^{-H_0}/2.
\]
\end{enumerate}
The square in the second estimate allows a local index to reserve space quadratic in the number of waiting records. The extra \(E+1\) inputs will allow a window of recent operations in the deadline algorithm.

\subsection{Optimal Expected Time Without Crashes}
\textbf{Why does one seed suffice?} Fix any position in the operation list. Since every earlier operation completes correctly, the logical map at this position is determined by the list alone. The seed affects how we store that map and how expensive the operation is. We can therefore average over the original seed for this position, even if the same seed made earlier calls expensive. We never need every position to be cheap simultaneously.

\begin{proof}[Proof of Theorem~\ref{lv}]
Sample the permutation once. As long as the bad roots together have at most \(E\) records, give each such root a list in a separate pool. If their total exceeds \(E\), encode all roots on one tape in chunks. Section~\ref{ch:exceptions} gives both conversion procedures. Their space bounds hold throughout the conversion, including on the worst permutation. A chunk can be decoded without computing the rank of a whole root.

Fix one call. The keys just before and after it, together with its operand, form a fixed set of at most \(n+1\) distinct inputs. A negative query can add one key and an overwrite adds none. Since failure persists on supersets, the local test on this union covers either endpoint. If the list pool would overflow at either endpoint, the sum of squares on the union exceeds \(E\).

By Section~\ref{ch:exceptions} the expected cost in excess of ordinary service is therefore bounded, for a fixed \(b\), by a constant times
\[
 (\log n)^b\,\mathbb E[(1+N_{u_*}){\bf1}_{\{u_*\text{ bad}\}}]+n(\log n)^b\, n^{-H_0}.
\]
Choose \(A>b+1\) and \(H_0\ge10\) before fixing the permutation accuracy. The proof there checks that these choices do not increase the polynomial exponent of the exceptional procedure. Both contributions are \(o(1)\). This proves the individual expectation, including constant time for each lookup and overwrite. Summing gives the expected total without conditioning on past costs. All paths terminate correctly. No call needs another random choice.
\end{proof}

\subsection{Optimal Worst-Case Time with Rare Crashes}
We prove the time and risk assertions of Theorem~\ref{deadline} under conditional risk, which also implies unconditional risk. Section~\ref{s:6} controls the number of random bits for each model. A refusal is the signal that an update crashes. There are no incorrect replies.

\textbf{A queue that supports lookup.} At the start of each update retry the oldest waiting record. If admission fails, append it again. Process the requested change and then the scheduled change of permutation. The queue of Section~\ref{ch:waiting} has stable record positions, an index by name and a separate order for service. A query computes the current internal name, tests the main placement and checks the queue index. It never traverses the queue. During resizing only a bounded number of candidate locations must be examined. A deletion can remove a record from the middle.

\textbf{Why renew the permutation?} With a deadline we can no longer pay for a rare, expensive conversion. We may have to refuse an update instead. Now the fact that we have reached a particular position tells us that all previous updates succeeded. With a fixed seed this information could bias its distribution. We need to explain a possible refusal using only recent choices, independent of survival through the earlier history.

\textbf{Changing the permutation.} Keep two independent permutation factors. Change one while the other remains intact. Each change of a translation is realized by two reflections, each a collection of disjoint transpositions. Apply the later factors to the two endpoints to obtain the swap of internal names. The schedule depends on the random choices and elapsed updates alone. Section~\ref{ch:stopping} gives constant-time evaluation in both directions even during a reflection.

If both endpoints are occupied, exchange the values. If just one is occupied, remove its record and insert it at the other endpoint with the saved value. This preserves the external map even at capacity. A failed update undoes its writes in reverse order. Each step needs a bounded number of placement and queue operations. Thus the time is \(O(\log^*n+\log(n/R))\) even on refusal, and lookup takes constant worst-case time.

\textbf{Following a single update.} Suppose a deletion is due on a step that also changes the permutation. The queue has two roles. It provides a record to retry and it answers searches for the key being deleted. Both roles must respect changes made earlier in the same update. The following order handles even a deletion of the record just retried.

\begin{center}
\begingroup\small
\renewcommand{\arraystretch}{1.18}
\begin{tabular}{@{}I{.21\linewidth}I{.75\linewidth}@{}}
\toprule
\textbf{Step}&\textbf{Effect on the representation}\\\midrule
Retry & Remove the first waiting record, if any. Try to admit it to the main layout. If it still fails, append it at the back and index it using the current function.\\
\rowcolor{faint}
Delete & Under the entering permutation, look for the key in the main layout and the queue. Delete the copy where it now resides. A change in the size of the local queue index can itself require migration.\\
Swap & Test both internal endpoints after deletion. With two live endpoints exchange the values. With one, move the record to the vacant endpoint. With none, leave both vacant.\\
\rowcolor{faint}
Commit & Complete the scheduled preparation or collection step and advance the controls. On a data refusal instead undo the writes in reverse order, including those to the queue index, and draw no bit.\\
\bottomrule
\end{tabular}
\endgroup
\end{center}

A function used to index a newly appended record may differ from the one used for earlier appends. The older function remains available for \(E\) more updates. Each retry removes the oldest record before any append, and the queue holds at most \(E\) records. Hence every record indexed by the old function has been removed or indexed anew by the time that function is discarded. This is why a lookup can check a bounded number of indices throughout the change.

\textbf{Why two tests?} A queue can contain records that were rejected because of a key that is now gone. Consider a specified update in the experiment extended past any refusal. A window containing it and at most \(E\) preceding updates involves at most \(n+E+1\) external keys. Every waiting record was last appended in this window. The square-sum estimate at window entry, allowing for at most one intervening transposition, pays for the space of all active reservations. Independently of this accounting, test the possible names at the current update against the bin capacities at every scale. This second test bounds collisions without conditioning on the actual queue. The \hyperref[sec:stopping-two-fixed-tests]{two-test argument in Section~\ref*{ch:stopping}} shows that a first refusal implies at least one failed test.

\textbf{From a fixed update to conditional risk.} The two tests fail with combined probability at most \(n^{-H_0}\). They use at most three recent generations. Survival strictly before those generations is independent of the tests, even though the physical queue may depend on earlier choices. Let \(Q\) be the cycle length in updates. If all preceding conditional risks were at most \(2n^{-H_0}\), then, given this earlier survival, the probability of reaching the update is at least \(1-6Qn^{-H_0}\). There are at most \(3Q\) intervening updates. Hence
\[
 \Pr[\text{first refusal here}\mid\text{arrival}]
 \le \frac{n^{-H_0}}{1-6Qn^{-H_0}}\le2n^{-H_0}\le n^{-\gamma}.
\]
The choice of \(H_0\) after the cycle length exponent in Section~\ref{ch:stopping} makes these inequalities hold. The same induction starts at setup. It never requires a lower bound independent of the horizon on the probability of arrival.

Since conditional risk implies unconditional risk, this proves the optimal worst-case time in both models. The argument uses fresh choices to keep the window of relevant history short. Could one seed chosen before the first operation sustain the same guarantee indefinitely?

\clearpage
\startsec{How Much Randomness Is Necessary?}{Randomness}
\subsection{Can One Seed Suffice?}
At \(R=n\), suppose that every operation must finish in \(O(\log^*n)\) time. A deterministic algorithm cannot meet this deadline. How long can a short random seed sustain it? The answer depends on which probability is bounded at a specified update.

A generation of the algorithm of Section~5.5 consists of two permutation factors and an independent function for indexing the queue. It takes \(O(\log n)\) fair bits to choose them. The initial seed and read-only tables are prepared independently of the operation sequence and counted separately. We spread the work of preparing later generations over updates. New tables built during execution, including unfinished copies and saved registers, count against dynamic space. Sections~\ref{ch:stopping} and~\ref{ch:coins} account for these costs. We fix \(\gamma>1\).

\subsection{A Single Seed Suffices Under Unconditional Risk}
For the data structure itself use exponent \(\gamma+1\). Choose a uniform ordinal among the first \(H=2^{\lceil(\gamma+1)\lceil\log n\rceil\rceil}\) updates at setup. If that update is reached, refuse immediately. Postpone both collection and the first permutation change until after these \(H\) updates. This is possible because the cycle length was chosen polynomially larger. Only the initial generation is ever needed.

At each prescribed update the two possible reasons for a first crash have total probability at most
\[
 n^{-\gamma-1}+1/H\le n^{-\gamma}.
\]
Later updates are never reached. Any intervening sequence of lookups, however long, uses no fresh bits. Both the ordinal and the initial generation fit in \(O(\log n)\) random bits. At the last possible update, arrival can imply certain refusal. This is exactly where the argument would fail under conditional risk.

Under conditional risk every finite list has a positive probability of completion. To rule out a fixed supply of bits we must find a single list that exhausts that supply on every path that completes it.

\subsection{Why Conditional Risk Requires Fresh Randomness}\label{ch:draws}
The difficulty is that a continuation designed for one seed might be easy for another. We deal with the seeds one at a time. Exactness ensures that after each continuation the surviving executions still represent the same map, so we can concatenate the continuations before any random bits are drawn.

Use the alphabets, widths, peak conventions and operation interface of Section~\ref{s:2}. Count independent fair bits, even if discarded, through the first refusal or the prescribed end. In this subsection we may count \textbf{only initial and update draws} for the lower bounds. Initial includes preprocessing and initialization.

Start with \(R=n\) and the optimal worst-case time \(O(\log^*n)\). Until the next draw or refusal, an algorithm with its past choices fixed would beat the deterministic lower bound. We use this observation to prove two claims. The same argument works if the time per operation is \(o(\log\log n)\), or if just one sign of lookup takes constant worst-case time and updates take polylogarithmic worst-case time. Section~\ref{ch:drawdetails} spells out the pathwise amortized versions.

\begin{itemize}
\item
If the conditional crash probability is bounded strictly below one, for \textbf{each integer} \(b\ge0\) some fixed finite list requires more than b bits on \textbf{every} successful path. Success has positive probability. Thus even the mean cumulative count given arrival at an appended query has no upper bound independent of the prefix length.

\item
Under either constraint with crash probability at most \(n^{-\gamma},\ \gamma>0\), some fixed list costs at least \(\lceil\gamma\log n\rceil\) bits on \textbf{all} paths, including those that stop. This gives the same lower in unconditional expectation.

\end{itemize}
For fixed \(\gamma>1\), the optimal worst-case time is \(o(\log\log n)\) when \(R=n/(\log n)^{o(1)}\). For \(R\le n/(\log n)^{\Omega(1)}\) a deterministic dictionary already attains the optimal time per operation. The lookup hypothesis can still force fresh draws in this range.

\unithead{draws-the-next-request-for-a-bit}{The next request for a bit}{The next request for a bit}
Give setup and each call its own independent stream. Fix all fresh choices \textbf{inside lookups} to zeros. Each run still follows a legal path with the required exactness and pathwise charges. The joint law of the initial and update executions, including arrival, is unchanged. Queries never refuse or keep state, and stream indices are invisible. In particular any trajectory of updates can be tested with these fixed lookups. For the remaining requests we may equivalently take successive bits of one infinite string. The program does not see unread bits.

At a successful prefix, fix the initial contents and all bits used so far. Until a new draw the execution is deterministic. We claim a legal suffix can force a new draw or a refusal. Under the individual bound at most \(2n\) calls suffice.

Delete the current map in key order. If this forces neither event, we have a fixed empty representation. Apply the \hyperref[sec:determinism-two-trees]{deterministic trial of Appendix~\ref*{s:A}} from that representation. If no continuation forces a draw or a refusal, we can run the entire trial deterministically. The fill uses at most \(n/16\) originals and the trial takes at most three further calls per original. Thus even including the deletions we need fewer than \(2n\) calls under an individual bound.

With a uniform time bound below a sufficiently small constant times \(\log\log n\), the trial forces more than the allowed total work after the fill. For constant-time lookups of one sign, the update-only trial instead tests hypothetical queries on copies. The read limit grows as \(\Theta(\log\log n)\) for polylogarithmic update time, eventually exceeding the lookup bound. The updates alone must then exceed their allowed total. Both comparisons absorb the constant cost of simulating one word RAM instruction. For pathwise amortization, repeat the trial without refilling. The strict excess in each repetition eventually outweighs any finite credit from the prefix.

\unithead{draws-a-single-prescription}{A single prescription}{A single prescription}
A multibit instruction reads its whole block. At a fixed legal list boundary, an execution using a finite string v of exactly the bits it has drawn is reproduced by every infinite extension of v. The program cannot learn an unread bit. The surviving histories at that boundary having at most b draws therefore correspond to a prefix-free set of strings of length at most b. Different strings can leave the same image.

Begin with the empty list, after setup and initialization. While this set is nonempty, select one of its strings in a fixed order and append a legal extension from the preceding argument for the corresponding execution. End that extension at the call making the first draw request or refusing. The whole operation is a legal prescribed request, independent of its eventual result. Every extension of the selected string either stops or consumes at least one additional bit. All other surviving strings evolve on the same suffix. The semantic state before that suffix is common to \textbf{all} surviving paths, since all previous operations were exact. This makes the concatenation legal even if the selected execution itself refuses. Once selected, no string can occur again at a later boundary. In fact the algorithm is online, all streams extending that string already progressed or stopped, and consumption never decreases.

At most \(2^{b+1}-1\) selections are possible. The construction is an existence argument wholly \textbf{before} the actual experiment. It uses the known algorithm, hypothetical strings and prescribed requests. No feedback from the sampled stream is received. For the resulting single finite list every path still surviving used more than b bits. With an individual time cap the list has at most \(2n(2^{b+1}-1)\) calls. Under conditional risk, the probability of surviving any finite number of updates is positive by the chain rule and the impossibility of query failure. This proves the first assertion. Under either risk law an actual first refusal after at most b bits would already occur at that same position on a cylinder of mass at least \(2^{-b}\). This exceeds \(n^{-\gamma}\) for \(b=\lceil\gamma\log n\rceil-1\), contradicting even the unconditional bound. The latter argument alone would not give the arbitrary-b assertion.

Section~\ref{ch:drawdetails} quantifies how many bits a finite prefix can force. The proof above gives no reason for the paths that need many bits to be likely. We now exploit precisely this distinction.

\subsection{How Little Fresh Randomness Suffices}
\begin{theorem}[Fresh random bits]\label{thm:fresh}
Under the hypotheses of Theorem~\ref{deadline}, for every fixed positive integer \(p\) the conditional-risk dictionary achieves the same space, update and lookup bounds with \(O(\log n)\) setup bits. No lookup draws a bit. Each attempted update draws at most one bit, with expected count at most \(n^{-p}\) given arrival. Through \(j\) attempted updates the total on every path is \(O(\log n+j/n^p)\), including setup. A variant simultaneously bounds the unconditional expected number of bits drawn after setup over any prescribed list by \(n^{-p}\).
\end{theorem}
\begin{proof}
\textbf{Spreading the draws.} In each cycle of \(Q\) attempted updates choose the start of a short collection interval uniformly within a range of \(Q/8\) positions just after the first quarter. The initial offset is chosen at setup. Collect one bit on each completed update in that interval. These \(O(\log n)\) bits specify the next generation and its next offset. Table construction and transpositions follow a fixed timetable independent of the offset.

Why can we average over the offset after conditioning on arrival? Imagine choosing the data generations and all offsets in advance on independent streams. Every generation is ready by the same deadline for every offset. Thus the data-dependent decisions are identical for all offsets on the same data streams. At any specified update the conditional expected number of bits drawn is at most \(O((\log n)/Q)\). Choosing the exponent of \(Q\) sufficiently large makes this at most \(n^{-p}\). Through \(j\) attempted updates at most \(O((1+j/Q)\log n)\) fresh bits are drawn. Taking \(Q\) to be a sufficiently large polynomial in \(n\) proves the pathwise bound and completes the proof of Theorem~\ref{deadline}.

\textbf{Even the expected lifetime cost can be small.} For a bound on the total number of draws in expectation we modify the stopping rule. In the first quarter of each cycle, independently allow a voluntary refusal in each of \((p+3)\lceil\log n\rceil\) consecutive blocks of \(H\) updates, using the first selected block only. We decide whether and where to stop \emph{before} the cycle starts. The first cycle uses bits drawn at setup. Each later cycle uses control bits collected during the preceding cycle together with the next data generation and offset. These include one independent fair bit per block and one uniform position shared by the blocks. Stop at that position in the first selected block, if any. Testing the current update against this decision requires no new draw. Here \(H\) has the value from Section~6.2. Given arrival within a block, the possible positions at which we can still refuse each have weight one and skipping the block has weight \(H\). Thus the conditional probability of such a refusal at any update is at most \(1/H\). The stopping choices and the data structure use independent streams. The combined conditional risk is at most \(1/H+n^{-\gamma-1}\le n^{-\gamma}\). Reaching the collection interval requires bypassing all these choices, an event of probability at most \(n^{-(p+3)}\). Counting the extra control bits as well, the unconditional expected number of fresh bits is at most
\[
 O(\log n)\sum_{i\ge1}n^{-(p+3)i}=O((\log n)n^{-(p+3)})\le n^{-p}.
\]
This bound is uniform over prescribed lists. Appendix~\ref{s:C} gives the exact schedules and also a variant that moves setup draws into the first updates.
\end{proof}

\clearpage
\subsection{The Limits of Randomization}
The two time curves in Figure~\ref{fig:comparison} answer the question we started with. To see what the curves leave out, compare three points on them.

\textbf{At \(R=n\), randomness saves time.} With rare crashes the optimal worst-case time drops from \(\Theta(\log\log n)\) to \(\Theta(\log^*n)\). More generally, for \(R=n/(\log n)^{o(1)}\) the optimal time per operation is \(o(\log\log n)\), below the deterministic lower bound. The argument of Section~\ref{ch:draws} therefore applies to either pathwise guarantee. Under unconditional risk the optimal total supply is \(\Theta(\log n)\) bits. Under conditional risk every fixed supply fails on some finite list.

There is no conflict with Theorem~\ref{thm:fresh}. The list in the lower bound depends on the proposed supply, and the paths that finish it can have very small total probability. The upper bound averages over all paths, including those that stop before collecting a single fresh bit.

\textbf{At \(R=n/\log n\), randomness saves lookup time.} The deterministic and randomized optima for time per operation are both \(\Theta(\log\log n)\). If this is the only requirement, the deterministic construction suffices. Now ask in addition for constant worst-case lookup time, even just on absent keys. With polylogarithmic worst-case update time, even this one-sided lookup guarantee contradicts the deterministic lookup lower bound. Section~\ref{ch:draws} therefore gives the same distinction between a logarithmic supply and an unbounded one. Theorem~\ref{deadline} achieves constant worst-case time for both lookup signs. If we ask only for the expected guarantees, the Las Vegas dictionary gives constant expected lookup time with a single seed and no crashes.

\textbf{At \(R=1\), space dictates the time.} The optimal time per operation is \(\Theta(\log n)\) under all twelve guarantees. A single deterministic dictionary attains this bound in the worst case.

\clearpage
\startsec{Representing the Records}{Records}
A key must identify its record before the value is known. The representation separates the short information needed to locate that record from the long part that carries most of its information. This section defines the two scales of Theorem~\ref{localrep}, then derives the charge that subsequent sections must meet. The arithmetic for assembling small fields appears in Appendix~\ref{s:D}.
\subsection{Two scales for the deterministic algorithm}\label{ch:geometry}
The local code separates \emph{where to put an item} from \emph{how to encode the counts determining that placement}. Each source sends an integer excess through successive rows. A unit change goes to very few rows. Encoding the resulting routing choices independently would be too expensive. Instead the rows exchange both load and information. The count code uses a hierarchy of sums over the very same rows. It can change its internal coordinates without changing the placement of a single item.

There will be a second distinction. Time in the graph below indexes a location. Time in a schedule counts actual edits. Changing the placement on every affected row immediately is too costly. We let old and new placements coexist, bounding the changes in their short remaining parts during migration. Very uneven sources and large deviations in the hierarchy pay for the auxiliary information this requires.

\unithead{geometry-local-problem}{Local problem}{Local problem}
Write \(L_{\rm g}=\lceil\log n\rceil\) and take \[
 H=\max(\lceil\log L_{\rm g}\rceil,\lceil\log(n/R)\rceil).
\] Thus the block scale in Section~4 is \(q=2^H\). We write \(J_{\rm g}\) for the cutoff constant \(J\) in Theorem~\ref{localrep}. Fix a sufficiently large integer \(J_{\rm g}\) after the local constants. The two choices below are deterministic.

\begin{itemize}
\item
\textbf{Exact.} For \(H> \lfloor L_{\rm g}/J_{\rm g}\rfloor\) take one block of nominal size \(m=n\). We allow only one extra bit under the primary convention. A strict implementation additionally needs \(O(L_{\rm g})\) bits. A dummy suffix keeps the internal size at m or \(m-1\), including between elementary edits.

\item
\textbf{Wide.} Otherwise put \(t_*=2^H,\ m=t_*^{12},\ K=t_*^{32}\). Use permanent blocks of nominal size m with changing loads up to \(3K<m^3\), including empty blocks. Store coordinates \(y=uV+v\) of records with key u and value v. Lookups and deletion will require only u. An overwrite can change blocks. The wide host charges all temporary storage.

\end{itemize}
Inside a block write \(k=\lceil\log m\rceil,\ k_-=\lfloor\log m\rfloor,\ n_+=2^k\). Our target is \(O(k)\) worst case per call on a block. This is \(O(H)\) in either regime. We refer to bounded-limb work on \(O(k)\) bits as local arithmetic, using the \hyperref[ch:packing]{packing conventions}. A bounded number of operands of \(O(L_{\rm g})\) bits also takes bounded time. We say which computations can afford the longer operands. In particular a stored item can require \(\Theta(L_{\rm g})\) bits.

Local design and register estimates in k use words of \(\Theta(k)\) bits. For the physical totals charge all registers required by the applicable convention and all actual table padding, using \(O(1+w/k)\) bits per local bit for whole rounded words if necessary. For example a bounded number of local registers costs \(O(w)\) bits physically. In exact mode \(w=\Theta(k)\). In wide mode \(w=O(L_{\rm g})\) and \(L_{\rm g}\le2^{k/12}\), so even a \(2^{o(k)}\) design with this factor costs \(m^{O(1)}\) physical bits. This allowance is for design and explicitly priced scratch only. No rounding factor applies to the dynamic bit tape.

Here are the two choices of digit radix Q and unit D. \[
\begin{array}{c|cc}
 & Q & D\\\hline
 \text{exact}&\lfloor (U/n-1)V\rfloor & Q/V\\
 \text{wide}& z\lceil UV/(nz)\rceil & Q
\end{array}
\] D can be rational in the exact case. In the wide case \(z=2^{C_s k+p}\) with \(C_s\) a large fixed integer and p a fixed integer multiple of k, both chosen before \(J_{\rm g}\). A wide item has a short part of \(C_s k\) bits and a long part of radix \(D/2^{C_s k}\). A block refers to an interval of m successive units of D coordinates each. Different blocks can refer to the same interval. We allow the whole last interval even if only a prefix contains real keys.

\unithead{geometry-rows-and-cuts}{Rows and cuts}{Rows and cuts}
Take \(\lambda=1+\lceil\log k\rceil\) and \(r=\lfloor(\log k)/1000\rfloor\), decreasing r by one if divisible by five. Put \[
 \rho=2^r,\qquad b=\rho^4,\quad h=\rho^3,\qquad
 P=2^A,\quad W=P^{51}/4,\quad\tau=P^{25}.
\] Here W is a local clipping radius. Choose integer A in \([C_A\lambda,C_A\lambda+r)\) with \(25A\equiv\lfloor k_-/4\rfloor\bmod r\). This is possible since r is coprime to 25.

At graph time t the rows are bit strings on \([4rt,e_t)\) with the first bits varying fastest. Use the following integer sizes. \[
\begin{aligned}
 e_0&=k_--100A-(k_-\bmod4)=4rg_0, & T&=4g_0-3,\\
 e_t&=e_0+3rt,& n_t&=e_t-4rt,\quad M_t=2^{n_t},\quad 0\le t<T.
\end{aligned}
\] Order all \(N=\sum_t M_t\) rows by time and then by string. A row i has a source with nominal size \(a_i\), where \[
 \mu=m/N,\qquad B_i=\lfloor i\mu\rfloor,\qquad a_i=B_{i+1}-B_i .
\] Call \(a_i\) its retirement. By the geometric sum \[
 \mu=(m/2^{k_-})\,2^{k_-\bmod4}P^{100}
                    \frac{1-\rho^{-1}}{1-\rho^{-T}},
 \qquad (1-2^{-8})P^{100}\le\mu<16P^{100}
\] eventually. Consecutive sums differ from their mean prediction by less than one. In a source use \(f_0=2^{\lfloor\log(\mu/(K_0 k))\rfloor}\) leaves with nominal boundaries \(\lfloor j a_i/f_0\rfloor\). Their widths s satisfy \(K_0 k/2\le s\le3K_0 k\) eventually. In all there are \(Nf_0> m/(2K_0k)\) leaves. The exact sum of their widths is m.

Each row sends h signed integers \(Y_{i,f}\) along edges dropping the first \(4r\) bits and appending the \(3r\) bits of color f. Thus b incoming types, indexed by the dropped bits, meet at the next row. The last b rows send to one sink. The label of a source determines \(c_i\in[a_i-W,a_i+W]\). We maintain \[
 x_i=a_i+\mathbf1^\top Y_i-I_i=c_i,\qquad
 E=\sum_i(c_i-a_i),\qquad |E|\le NW,
\] where \(I_i\) is the incoming sum, zero at time zero. The sink receives E by cancellation. We call these the raw quantities. The terminal code needs E before decoding. Its storage is charged in the host.

The numerical hierarchy starts with one vertex at each row, called a native vertex. At one time t merge the rows by dropping \(4r\) bits per level, dropping any positive remainder together at the end. Height j counts bits dropped. A vertex v has absolute cut \(g=4rt+j\), name on \([g,e_t)\), \(2^j\) native descendants and retirement \(a_v\) equal to their total. A full merge has b children and a truncated merge has \(\rho,\rho^2\) or \(\rho^3\). There is a merge even at the last time.

A vertex is born with the sums of its children's final counts, incoming terms and outgoing vectors, using the raw quantities for native births. It is consumed by its parent or by the terminal code. Between birth and consumption the code can change an outgoing component and the corresponding incoming term together at certain full cuts. This adjusts two counts oppositely, preserving \(x_v=a_v+\mathbf1^\top Y_v-I_v\) and all raw data. At a cut form all births before such adjustments.

Use the scales and projection \[
 \sigma_v=\sqrt{a_v},\qquad s_v=\tau2^{j/2},\qquad
 \Pi Y=Y-\mathbf1(\mathbf1^\top Y)/h,\qquad
 \theta_v^2=(x_v-a_v)^2/\sigma_v^2+\|\Pi Y_v\|^2/s_v^2.
\] In particular \(.69P^{50}2^{j/2}\le\sigma_v\le4P^{50}2^{j/2}\). Call a vertex heavy if at birth \(\theta_v>T_0=C\sqrt k\). Write Z for the number of heavy natives plus heavy merges having no heavy child.

\unithead{geometry-one-reference-distribution}{One reference distribution}{One reference distribution}
In the exact construction a source has a true interval of keys. In the wide construction its actual width is exactly \(a_iD\), subdivided in whole units. For counting only, give it an auxiliary interval. Put \[
 x=\begin{cases}U/n&\text{exact},\\2^{16k}&\text{wide},\end{cases}
 \qquad p_0=1/x,\qquad
 l=\begin{cases}(x-1)V/Q&\text{exact},\\1&\text{wide}.\end{cases}
\] Then \(x\ge m^\nu,\ l=1+O(m^{-\nu})\) eventually for a fixed \(\nu>0\). All these parameters have \(O(k)\)-bit rational descriptions even when the long field is much longer.

To partition the reference interval of length mx use \(a_-=\lfloor\mu\rfloor,\ a_+=a_-+1,\ r_+(i)=B_i-ia_-\) and \(r_-(i)=i-r_+(i)\). Keep both nominal classes even if one is empty. Source i has endpoints \[
  C_i=\lfloor r_-(i)a_-x\rfloor+\lceil r_+(i)a_+x\rceil,
               \quad C_{i+1},\qquad X_i=C_{i+1}-C_i .
\] Then \(|C_i-B_i x|<1\), and \(C_N=mx\) by integrality. Only one class advances at each step. Its increment is the floor or ceiling of that class's nominal key length. The rank within any of these at most four types follows by subtracting the number of steps times the floor from that summand of \(C_i\) to count strict ceilings, taking the complement for floors.

Within a source a nominal boundary d becomes \(\lfloor dX_i/a_i\rfloor\), relative to the source. A leaf u has reference length \(X_u=sx+O(1)\), with error at most \(1+s/a_i\). In the exact case these reference intervals are the actual real-key intervals, with dummies added separately. To find the source for a key y, first use the preliminary endpoints \(\lfloor B_i x\rfloor\). Each subdivision with boundaries \(\lfloor j\alpha\rfloor\) inverts at coordinate z by \(\lceil(z+1)/\alpha\rceil-1\). Use this twice and test that candidate source and its existing neighbors using the true endpoints. This suffices by the unit error and diverging interval lengths. Use the same inversion within the source. Wide lookups use the nominal cuts in actual D-units.

At a numerical vertex v, \(X_v\) is the sum over its rows, so \(|X_v-a_v x|<2\). This leaves boundedly many types at a given height. The child type sequence of a merge is available in constant time as a short table index. Indeed for a starting native i the nominal length increments at child boundaries d rows from i change only at breakpoints \((-dm)\bmod N\) in \(im\bmod N\), including zero. Use \hyperref[sec:packing-arithmetic]{public predecessor} with equality. Each resulting pattern gives all increments of the two class counts. Write \(x=M/Q_0\) in integers. For class increments u, the other breakpoints are \((-ua_\pm M)\bmod Q_0\) in \((r_\pm(i)a_\pm M+\omega_\pm)\bmod Q_0\), where \(\omega_-=0,\ \omega_+=Q_0-1\). Three searches thus give all child widths, with polynomially many patterns in k and no table over the possible full remainders.

Use throughout \[
                 b_v(c)=\Pr[\operatorname{Bin}(X_v,p_0)=c]
\] for counts, with the same convention for leaves and subtrees. In particular totals convolve \emph{exactly}. This auxiliary product law makes no assertion about a dictionary history. In wide mode it eliminates any dependence of the numerical design on D. Indeed at \(q=O(k)\) the ratio \[
 \binom{sx}q(x-1)^{-q}\big/(s^q/q!)
       =(1-1/x)^{-q}\prod_{j<q}(1-j/(sx))=1+O(k/x)
\] is close enough to pay for ties in a short key description. In exact mode one cannot afford that relaxation.

\unithead{geometry-cancellation}{Cancellation}{Cancellation}
Use log volumes before converting to bits. A \emph{genuine digit} represents an actual independently allowed input in a public radix. If its bits are taken out of a source and absorbed in another code, include their price at the source and charge the receiving code only its excess over that price. Every possible digit must be supported, even if a particular caller does not need every value. A sparse record, in contrast, needs its own paid storage while present. Here is the accounting to be proved, with \(R_0=2^{C_{\rm idx}k}\).

\begin{enumerate}
\item
The source cost, including designated digits but excluding the record vectors and the outgoing label per source, is at most \[
    mx\log\!\frac{x}{x-1}+m\log l-N\log R_0+o(1).
   \] The label identifies \(c_i\) with at most \[
       R_0\big((1+n_+^{-H_0})b_i(c_i)+n_+^{-H_0}\big)
                                                       \tag{1}
   \] choices at that count. An elementary edit affects one label, with a unit or zero change of count. Designated digits can be at unrelated addresses.

\item
The numerical code in exact mode costs at most \(N\log R_0+\log\Pr[\operatorname{Bin}(U,p_0)=n]+o(1)\) net. Wide mode allows \(N\log R_0+\operatorname{poly}(k)\) instead.

\item
Including the inventory and its sparse services contributes \(m\log Q+o(1)\) net in exact mode. Thus the main terms sum to \(\log(\binom Un V^n)\) exactly. The last probability in item 2 is vital. Omitting it would lose order \(\log n\) bits. In wide mode the principal charge with inventory is \(m\log(eD)\) since \(m/x=o(1)\). We account for the additional space including work areas, directories and changes between blocks at the outer scale.

\end{enumerate}
To achieve the time bound we must open \textbf{one} source and then serve its adaptive sequence of digit accesses. We cannot afford a new source search per access, or even one unrelated full row search per time. Beyond the affected paths, including cancellations and paid maintenance, we will allow boundedly many isolated requests \emph{in total} per elementary edit. Correctness of a counting argument alone gives none of these guarantees.

\unithead{geometry-scales-and-order-of-choices}{Scales and order of choices}{Scales and order of choices}
With the local k above put \[
 L=16r\lfloor k^{9/10}/(16r)\rfloor,\qquad
 J=4r\lceil C_J\lambda^2/(4r)\rceil .
\] Thus \(bhL=o(k)\), \(T=O(k/\lambda)\) and \(J\gg A\). At absolute cut g call a site high if \(j\ge\Phi(g)\), low otherwise, where \[
 \Phi(g)=\max(J,C_J k\lambda/g),\qquad
 D_t=\max\left(J,\frac{C_J k\lambda}{4rt+\sqrt{C_J k\lambda}}\right).
\] Take \(\Phi(0)=\infty\). High sites persist upwards and at a fixed cut towards earlier times. Solving \(j(4rt+j)=C_J k\lambda\) shows that the threshold height at time t is \(\Theta(D_t)\), whether reached or not. It is \(O(\sqrt{k\lambda})=o(L)\). The first high full split after a low split has \(j=\Phi(g)+O(r)\), going up or to earlier times. For an upward exit use \(g\ge\sqrt{C_J k\lambda}\) to bound the change in the threshold over \(4r\) bits by \(O(r)\). There are boundedly many such boundary sites per time since j grows by \(4r\) and \(\Phi\) never increases with g.

The harmonic sum gives \(\sum_t D_t=O(k\lambda)\), hence \(O(k)\) low sites when following one string through all restrictions at every time and height. Over any band \([G,2G)\subseteq[1,4k]\) the sum of \(D_t\) for times with \([4rt,4rt+O(D_t)]\) meeting the band is \(O(k+G\lambda)\). For \(G=O(\sqrt{k\lambda})\) use at most \(1+2G/(4r)\) times. For larger G every contributing time has \(4rt=\Theta(G)\), with \(D_t=O(J+k\lambda/G)\).

Fix the required polynomial support degrees and path and forecast coefficients before choosing \(C_A\ge10^6\) large. This precedes the temporal block length and \(C_J\). Fix sparse record widths and numbers of slots per contributor before taking the release coefficient u in units of k bits. Then take C large with \[
 \alpha=C^2/(16\ln 2)\ge160,\quad
 \delta=\exp(-C^2 k/16)=n_+^{-\alpha},\quad H_0=21C^2+60,\quad
 e^{-C^2 k/10000}\le n_+^{-4(u+200)} .
\] Choose an integer \(C_{\rm idx}\ge10\lceil H_0+\alpha+u+100\rceil\), increasing it for the source bounds. Fix numerical scales, generators, precisions and widths of designated digits. Then fix the inventory page and short digit constants, tag widths, and leaf constants \(K_0,C_*,C_\ell\) in that order. The subsections using them give the individual conditions. Finally increase \(J_{\rm g}\) for the combined design and space bounds. These are choices for each fixed theorem, independent of n, R and the operations.

\clearpage
\subsection{Counting on an arithmetic progression}\label{ch:masses}
The numerical code needs sums of local weights with prescribed residues. We give the estimates and their effective versions together. We always add the actual trial counts in \hyperref[sec:geometry-one-reference-distribution]{the reference law}. One cannot round a small relative discrepancy independently in every vertex and then rely on exact cancellation at the root.

\unithead{masses-binomial-masses}{Binomial masses}{Binomial masses}
Write \(p(i)=\Pr[\operatorname{Bin}(M,q)=i]\), zero off support, with \(0<q\le1/2\), mean \(\mu=Mq\) and standard deviation \(s=\sqrt{\mu(1-q)}\). This covers both the reference law and the fair binomial. The ratio at successive points is \((M-i)q/((i+1)(1-q))\), so a mode is within one of the mean. For \(s\ge1\) the peak is \(\Theta(1/s)\). The variance puts at least three quarters of the mass within \(2s\), and for large s the nearest s neighbors of the mode have comparable mass by multiplying ratios \(1+O(1/s)\).

For \(s\ge k^{20}\) and \(|i-\mu|\le 2k^2s\), uniformly \[
 p(i)=\frac{c_0}{s}
    \exp\left(-\frac{(i-\mu)^2}{2s^2}\right)(1+O(k^6/s)).
                                                               \tag{1}
\] Here \(c_0>0\) is absolute. Indeed subtracting \((j+1/2)\ln j-j\) from \(\ln(j!)\) leaves a constant plus \(O(1/j)\), since successive differences are \(O(1/j^2)\) by expansion of \(\ln(1+1/j)\). Apply this to the three factorials. The prefactor has relative error \(O(k^2/s)\). The remaining negative log term \[
               i\ln(i/\mu)+(M-i)\ln((M-i)/(M-\mu))
\] has zero value and derivative at \(\mu\), second derivative there \(1/s^2\) and third derivative \(O(s^{-4})\) throughout this interval. Outside the central window monotonicity gives \(p(i)\le s^{-1}\exp(-\Omega(k^4))\).

For the count \(b_v\) at a numerical vertex, \(\mu=a_v+O(1/x)\) and \(s^2=\mu(1-1/x)\). Thus at distance at most \(k^2\sqrt{a_v}\) one may center at \(a_v\) and use variance \(a_v\) throughout (1) at total relative error \(O(k^6/\sqrt{a_v}+k^4/x)\). The stated tail estimate still applies beyond this window. On the entire native clipped interval enlarged by one, successive probabilities in either direction have ratio \(1+O((W+1)/a_v)=1+o(1)\).

\unithead{masses-differences}{Differences}{Differences}
Write \(\nabla\) for forward unit difference. Unimodality gives \(\|\nabla p\|_1=O(1/s)\). For \(1\le r\le k\) reserve approximately half the trials, and divide the rest as equally as possible among r binomials. Each of these has width \(\Omega(s/\sqrt r)\). Differences commute with convolution in any one factor. Apply one difference to each of the r factors and use the remaining peak for the pointwise bound. Then \[
 \|\nabla^r p\|_1,\quad
 \|\nabla^r p\|_\infty/\|p\|_\infty
                       \le (C\sqrt r/s)^r .
\] For a product F of at most \(k^2\) such masses, possibly translated, reversed or divided by their peaks, with all widths at least \(k^{20}d\) for a positive integer d, \[
                    d^k\|\nabla^k F\|_\infty=n_+^{-\omega(1)} .
\] Indeed the product difference rule gives at most \(k^{2k}\) terms with shifted factors and total order k. With at least one undivided mass, sum absolute values on that factor to obtain the same bound in norm one. In the latter case \[
 \left|d\sum_{j\in\mathbb Z} F(i+jd)-\sum_z F(z)\right|
                     \le d^k\|\nabla^k F\|_1.                  \tag{2}
\] Before absolute values the discrepancy and its differences have mean zero over one period. A value is bounded by the sum of absolute successive changes on that period. Use d times the next maximum for the first \(k-1\) steps and sum directly in the last one.

Fix the total of at most \(k^{10}\) independent variables of the indicated widths. Requiring residues modulo d on all but the last and multiplying by d per requirement gives the unrestricted total mass to additive error \(n_+^{-\omega(1)}\). Remove one restriction at a time. With all but that variable and the last fixed, apply (2) to their product, the last reflected. The remaining scaled single-variable sums are each \(1+n_+^{-\omega(1)}\) by (2).

\unithead{masses-contrasts}{Contrasts}{Contrasts}
For \(h\) a power of two take the balanced binary tree on the h entries of an integer vector Y. At each split of a block of length l write D for the sum on the left minus the sum on the right. Put \[
 \mathsf B_a(D)=2^{-4a}\binom{4a}{2a+D},\qquad
 \mathcal G(Y;s)=\prod_{\rm splits}2\mathsf B_{l s^2}(D)
\] for integral \(s^2\). We have \[
         \|\Pi Y\|^2=\sum_{\rm splits}D^2/l,\qquad
                  \prod_{\rm splits}l=4^{h-1}/h.
\] Sum increases of squared block means weighted by block sizes for the first identity, and use induction for the second.

Assume \(s\ge 2k^{20}d\). Fix the integer total of Y and prescribe residues modulo d on all but the last entry. Then the sum of \(\mathcal G\) is \(d^{1-h}\) to relative error \(n_+^{-\omega(1)}\). At a split with given total, the left sum runs on a d-grid since its leaves are all prescribed. Thus D runs on a \(2d\)-grid. By (2) the factor two gives \(1/d\) with the stated accuracy. This holds uniformly going up the tree, with the right sum fixed by subtraction.

For \(\ell\le k\) rows \(y_i\) of given totals summing compatibly to Y, prescribe residues modulo d in the first \(h-1\) columns of the first \(\ell-1\) rows. Then \[
 \sum_{\sum_i y_i=Y}
       \frac{\prod_i\mathcal G(y_i;s)}{\mathcal G(Y;\sqrt\ell\,s)}
     =d^{-(\ell-1)(h-1)}(1+n_+^{-\omega(1)})
                                                               \tag{3}
\] if each denominator mass is at least \(n_+^{-O(1)}\). At a split the \(\ell\) contrasts have a fixed sum. Prescribing their first \(\ell-1\) residues modulo \(2d\) gives the correct last parity by subtraction. Apply the fixed-total estimate. Convolution adds the fair trial counts, giving \((2d)^{1-\ell}\) times the denominator mass to the stated relative accuracy. Accounting for the factors two gives \(d^{1-\ell}\). The uniform estimate carries through all splits by the same bottom-up argument.

\unithead{masses-evaluation-in-the-design}{Evaluation in the design}{Evaluation in the design}
At \(O(k)\)-bit integer arguments and positive rational probabilities of \(O(k)\) bits we can approximate the masses with absolute error \(2^{-\Omega(k^4)}\) in polynomial time and bits in k, even for exponentially many trials. Decide support first by integers. Take logs of the three factorials and of the numerators and denominators of the two probabilities.

To evaluate \(\ln(m!)\), group positive arguments y by dyadic intervals starting at \(2^i\). For a full interval or a final prefix use \[
       (i+1)\ln 2-\sum_{j=1}^{k^4}(1-y/2^{i+1})^j/j
\] for \(\ln y\), evaluating \(\ln 2\) by the same series at ratio \(1/2\). The total error including multiplication by any trial count is \(2^{-k^4+O(k)}\). Sum a polynomial over a range of consecutive integers exactly in the binomial basis by \[
            \sum_{i=0}^{m-1}\binom ij=\binom m{j+1}.
\] Use the initial differences through its degree, extrapolating the polynomial when the interval is short. All rationals have polynomially many bits, using a common denominator from the powers of two and the product of the small divisors. This gives the specified absolute accuracy even with cancellation in the log.

For a computed log below \(-k^4\) return zero. Otherwise use the exponential series through \(100k^4\) and round to \(k^4\) fractional bits. The argument has magnitude at most \(2k^4\). The absolute tail is at most twice the first omitted absolute term, bounded using \(j!\ge(j/e)^j\). The log perturbation contributes at most \(2^{-k^4+O(k)}\) on bounded values. The same procedure covers a floor \(\exp(-C^2 k/16)\) for fixed integer C. Even products of polynomially many bounded masses with total scaling \(2^{O(k^2)}\) keep \(2^{-\Omega(k^4)}\) absolute accuracy. Use a fixed order of arithmetic on the mathematical arguments. This claim does not require recognizing equality to a threshold.

\subsection{Moving short intervals}\label{ch:compaction}
A changing interval can be very long even when it has only two endpoints. Moving everything with the left endpoint would already be too expensive. We keep absolute names on both sides of a matching, with no mutable routing information.

Fix \(k\to\infty\). A side consists of at most \(k^{1/4}\) intervals on a ground of polynomial size in k. The two sides have the same population within each view. We can match them as a function of the two sets so that for total symmetric difference a across the two sides, only \(O(a\log k)\) pairs enter or leave. Both directions, the length of the change list and any indexed change take constant time from packed interval descriptions. All table bits, design steps and design workspace bits are \(2^{o(k)}\) each on local \(\Theta(k)\)-bit words. For \(w=\Omega(k)\) keep the time bound and charge a factor \(O(1+w/k)\) on design bits including all resident and temporary padding. Allow a bounded number of physical words per item. The claim concerns routing. Reading the descriptions and operating on the items have their own costs.

\unithead{compaction-compacting-one-set}{Compacting one set}{Compacting one set}
It suffices to match each side to a prefix of its population size and pair equal ranks. A lost pair loses a name or changes rank on at least one side. For grounds of size \(O(\sqrt k)\) the \hyperref[sec:placement-a-fixed-matching-for-short-prefixes]{short matching} therefore solves both problems. On such a ground we may also fix the intersection first, then match the two differences. Each endpoint edit affects only its own membership in this preliminary split. The two residual prefixes can change population, but each changes in length by at most the total endpoint difference.

For polynomial grounds put \(b=2^{\lceil(\log k)/4\rceil}\). Pad on the right with zeros to a power of b. Split positions by residue modulo b, compact each child recursively after stripping the residue and then interleave in the same order. There are boundedly many levels. Each interval remains an interval within each child. The child populations differ by at most b since one interval contributes a difference of at most one. Outside a band of length at most \(b^2\) we now have a full prefix and empty suffix.

Compact disjoint windows of length \(8b^2\), then do so with the grid shifted by half a window. Pad with ones before the ground and zeros after it. In each window fix the intersection of occupied positions and the target prefix before using the short matching. Positions outside the band thus stay unchanged in both passes, including the padding. One grid puts the whole band in a single window, which completes compaction.

At any window pass the sum of occupancy differences cannot increase. In each window the output difference is the absolute count difference there. Fixed interleaving preserves distance. When comparing two executions, any common name's first route divergence must be a changed pair in one window. Summing the short matching bound through the bounded number of passes proves the claim. In particular the band and the decomposition into intervals need no continuity properties.

\unithead{compaction-physical-changes}{Physical changes}{Physical changes}
The window construction costs \(2^{O(\sqrt k\log k)}\) by the short matching. Each packed list has \(O(k^{1/4}\log k)\) bits. For all descriptions, and pairs of descriptions of views, we can run the full polynomial length algorithm in design and tabulate the answers by short ordinals, including formats for polynomially many public grounds. Even a polynomial factor for word padding fits the stated estimates.

For moving data, also tabulate the following instructions. Return departing items first. Among surviving items draw an arc from each changed old slot to its new slot. Rotate each cycle with one carrier. Fill each path backwards from its vacant end. This leaves exactly the new arrivals' destinations open among the requested slots. They need not be filled immediately. With constant time access per supplied slot, execution takes \(O(1+a\log k)\) time and a bounded number of registers, apart from keeping outgoing data and pending requests. If occupations in a changing region are measured from a moving origin, first put the two views on a common absolute ground and include every change of role on its boundary.

\subsection{From leaf loads to a source label}\label{ch:sources}
We encode one \hyperref[ch:geometry]{source} at a time. A long vector of records has room to spare. A very short vector needs an additional tag. A second source of space is the small number of ways to realize an unusually large deviation in a sum of loads. We expose some of that saving as actual writable bits at a known end of a tape. Only a bounded number of bits enter or leave that end on an elementary edit.

\unithead{sources-the-quantities-used-by-placement}{The quantities used by placement}{The quantities used by placement}
At leaf u let q count records, including any current dummies. In wide mode some leaves, chosen in advance, supply an item to a permanent wire. Use \(z_u=1\) there and zero elsewhere, including throughout exact mode. A supplier with \(q>0\) gives its first item, otherwise a vacancy. Put \[
 T_\ell=C_\ell k,\qquad d_u=z_u[q>0],\qquad
 a(q)=\lfloor(q-T_\ell)_+/(C_*k)\rfloor.
\] The release count d, usable vector length \(q^\circ\) and first prefix length \(v_u\) are \[
 d=\begin{cases}
     a(q)&\text{exact},\\
     \min\{a(q),(q-d_u-P^{10})_+\}&\text{wide},
   \end{cases}
 \qquad q^\circ=q-d,\qquad v_u=\min(q^\circ-d_u,P^{10}).
\] Use a first prefix of \(v_u\) items after the supplier item, and a positive list of \(q-d_u-v_u\) items. The last d positions of that list are released. In wide mode only their short components are released, and we delay release until the first prefix is full. Thus \(v_u=\min(q-d_u,P^{10})\) there. The long components never have to change positive list indices merely because a release boundary moved. In exact mode a released position needs no residual component.

Inside the balanced binary tree of \(f_0\) leaves, give node v the sum \(t_v=\sum_{u\subseteq v}(v_u+z_u)\) and a bit of nonemptiness. The bit need distinguish two states only at the minimum possible sum \(\sum z_u\), since otherwise nonemptiness is certain. Combine by addition and Boolean OR. The public supplier counts recover all needed sums of first prefix lengths. This also permits descent to a first or last actual record. Each \(t_v\) changes by at most one on a unit edit. Use \(p_i=t_{\rm root}\), and clip this number to \([a_i-W,a_i+W]\) to get \(c_i\). No true-load sum is being substituted for \(p_i\).

Inside this source let \(a_v\) denote the sum of nominal leaf widths below v and \(\Delta_v=t_v-a_v\). With \(\kappa=8P^{-50}\) put \[
 d_v^{\rm cut}=\lfloor\min(P,\kappa|\Delta_v|)\rfloor
       \ \text{off the root},\qquad
 D_i=\lfloor\min(P,\kappa(|p_i-a_i|-W/2)_+)\rfloor .
\] Write \(d_v^{\rm cut}=0\) at the root, and \(D_v=D_i\) there, zero elsewhere. Each changes by at most one. Nodes with fewer than \(P^{10}\) leaves have zero cut since their absolute deviations are \(O(P^{20})\). The source grants \(D_i\) bits. Clipping implies a full grant P.

\unithead{sources-contract-for-vectors}{Contract for vectors}{Contract for vectors}
The leaf vector occupies \(q^\circ\) digits of radix Q in exact mode. In wide mode it uses \(q^\circ\) short components and q long ones. Assume mutable access by ordinal to the common part during a change, with one extra boundary item held locally as necessary. The tag at \(q=0\) or \(q>T_\ell\) is zero in radix one. For \(1\le q\le T_\ell\) take tag radix \[
 G_u(q)=\left\lceil(1+2^{-3k})
      \binom{X_u}q\,l^q (x-1)^{-q} f_q\right\rceil .
                                                        \tag{1}
\] Here \(f_q=1\) except in exact mode at \(q<g_*\), where \(f_q=D^q/\lfloor D^q\rfloor\le2\). Take \(g_*\) a fixed integer large enough that \(D^{g_*}\ge2^{256(k-1)}\) in exact mode. Thus the exact denominator after cancellation in (1) is \(D^q\) or \(\lfloor D^q\rfloor\). The tag takes \(O(k)\) bits by \(X_u/(x-1)\le 2s\) eventually and \((2s)^q/q!\le e^{2s}\). In wide mode \(G_u(q)\ge(1+2^{-3k-1})s^q/q!\) by the reference ratio.

We will give vector operations with this contract for all \(q\le m\) in exact mode and \(q\le m^3\) in wide mode. In exact mode an overwrite changes no tag. A wide overwrite will use deletion and insertion. Only the actual load of the leaf is needed for its vector length.

\unithead{sources-leaf-field-sizes}{Leaf field sizes}{Leaf field sizes}
Use rational numbers \[
 \begin{aligned}
 Z_u(j)&=\binom{X_u}j(x-1)^{-j},\\
 A_u&=(1+2^{-3k})(1+2^{-5k})\,l^s
         \left(\sum_{j=0}^{T_\ell}Z_u(j)+2Z_u(T_\ell+1)\right),\\
 \ell_u&=\lfloor\log A_u\rfloor-2\log R_0,\qquad
 J_u=\left\lceil A_u/(2^{\ell_u}R_0)\right\rceil .
 \end{aligned}
\] The tail ratios are at most one half, and \(Z_u(T_\ell+1)\le(2es/(T_\ell+1))^{T_\ell+1}\le2^{-8k}\) for \(C_\ell\) sufficiently large. Thus \[
 (1+2^{-3k})(1+2^{-5k})\le
 \frac{A_u}{l^s(x/(x-1))^{X_u}}\le1+2^{1-3k}.
\] In particular \(\log A_u=s\log e+o(1)\) locally. Keep the full expression when summing.

Give the leaf the low \(\ell_u\) bits of its tag and a remainder of radix \(J_u\) from the part above them. Send the remaining quotient upwards as an index. At states up to \(T_\ell\), the scalar is q except that an empty supplier has scalar one, distinguished by the state bit. Above \(T_\ell\) the scalar exceeds \(T_\ell\) and the tag is zero. Use \(4k\) of its low bits for literal q in the latter case. These are ordinary low bits at the smaller states.

The index radix \(I_u\) in an ordinary small state t is \(\lceil G_u(t)/(J_u2^{\ell_u})\rceil\) with \(G_u(0)=1\). Combining the integer ceilings gives \[
 I_u(t)/R_0\le
       \frac{l^{t-s}b_u(t)}{1+2^{-5k}}+2/R_0.                   \tag{2}
\] Indeed for \(t<g_*\) the extra mass from \(f_t\) is \(O((1+k)^{g_*}\exp(-s+o(1)))=o(1/R_0)\) by taking \(K_0\) large after \(C_{\rm idx}\). Give the empty supplier and every larger state just one index, and charge it entirely to the additive error. This works even for a saturated large state representing many q.

\unithead{sources-a-convolution}{A convolution}{A convolution}
In this paragraph a state argument t includes its bit if needed. For children 1 and 2 write \(i+j=t\) for the prescribed combination of states and keep the cut notation above. Use \[
 I_v(t)=1+\left\lceil
     \sum_{i+j=t}I_1(i)I_2(j)\,2^{d_v^{\rm cut}+D_v-d_1^{\rm cut}-d_2^{\rm cut}}/R_0
                   \right\rceil .                             \tag{3}
\] Child cuts are evaluated on their own states. There are polynomially many states since the sum is at most \(f_0(P^{10}+1)\). The bit never duplicates the contribution of one pair of child states.

Normalize by \(R_0\) throughout. Expand the upper bound obtained by (2) and by charging the leading one and the ceiling in (3) to \(2/R_0\) per state. An error terminates its branch, so the chosen errors occur on an antichain \(\mathcal J\). Write \(\Delta\) for the total deviation on leaves below no such error. The product of powers of two remaining at a subtree root v is at most \[
      2^{\kappa|\Delta|+|\mathcal J|}.
\] Indeed the interior cuts cancel. From the top cut or grant subtract the cut of each error site, using subadditivity of \(\min(P,\kappa|z|)\) and allowing one rounding bit per subtraction. An error at v itself has no multiplier. The product of tilts on the intact leaves is at most two, since \(f_0(T_\ell+3K_0 k)\log l=o(1)\).

For any subset of intact leaves take independent counts of the reference law. Their sum has mean at most \(O(P^{100})\) and differs in mean from the nominal sum by \(O(f_0/x)=o(1)\). The exponential moment at either \(a=\pm\kappa\ln2\), centered at the nominal sum, is \(O(1)\). Indeed with mean M the log moment in natural units is at most \(M(e^a-1-a)+o(1)\). These two bounds control \(2^{\kappa|\Delta|}\) even after removing the small-state restriction. There are only polynomially many nodes and states in k. Hence contributions with a nonempty antichain sum to at most \((1+\operatorname{poly}(k)/R_0)^{\operatorname{poly}(k)}-1
= o(n_+^{-H_0-10})\) up to a constant. In particular \(\sum_t I_v(t)=O(R_0)\) at every node.

At the root without errors a positive grant satisfies \(D_i\le\kappa|\Delta|-P\). All such terms together cost \(O(2^{-P})\) after normalization. At zero grant the sum is unclipped, so all terms for count c have the same tilt \(l^{c-a_i}\). The intact reference masses convolve to at most \(b_i(c)\) at c. Concatenate in state order at each c. The resulting index z has a range of size \(M_i(c)\) with \[
 M_i(c)/R_0\le
    l^{c-a_i} b_i(c)/(1+2^{-5k})+o(n_+^{-H_0-10}).
                                                               \tag{4}
\]

\unithead{sources-removing-the-tilt}{Removing the tilt}{Removing the tilt}
Wide uses z directly. Exact converts the remaining dependence on c to a small change of radix at the \emph{end} of the direct prefix of length \(r_i=W+c-a_i\). Put \[
 J=2^{24k},\quad
 J(j)=\lfloor Jl^j(1-2^{-12k})^j\rfloor\quad(0\le j\le2W),
 \qquad H_*=J(W).
\] These local side radices are separate from the hierarchy spacings. Combine z with a genuine digit h of radix \(H_*\) from this source. Use quotient and remainder \[
 y=\lfloor (zH_*+h)/J(r_i)\rfloor,\qquad
 s'=(zH_*+h)\bmod J(r_i).
\] The numerical label consists of c and y. It has at most \(\lceil M_i(c)H_*/J(r_i)\rceil\) possibilities at c. Since \[
 H_*/J(r_i)=l^{a_i-c}(1+O(W2^{-12k}))
\] and \(J(j)\in[2^{23k},2^{25k}]\), (4) gives \hyperref[sec:geometry-cancellation]{the required bound} in both modes. The remainder is needed only when opening this source tree, never to learn c. We will store it in the placement of auxiliary digits at total net cost \(o(1)\), counting h on the input side. Only the controlled change of a local radix is used here. Charging a separate rounded field per source would spoil the result.

\unithead{sources-realizing-the-convolution}{Realizing the convolution}{Realizing the convolution}
For a nonroot v with at least \(P^{10}\) leaves put a string of \(L_v=P\) genuine bits on the edge to its parent. Other edges have length zero. Give the first \(d_v^{\rm cut}\) bits to v and the rest to its parent. At the root take a further tape of P genuine bits. Make its rightmost \(D_i\) physical positions available for the grant, encoding the displaced bits with the root. Other tape bits have literal addresses.

Consider an internal node with children 1 and 2. Put \[
 L'=L_1+L_2,\qquad F=(L'-2\log R_0)_+,\qquad
 a=d_v^{\rm cut}+D_v+L'-d_1^{\rm cut}-d_2^{\rm cut} .
\] Here a is the length of its three parts in fixed order, using the tape in place of the parent edge at the root. We have \(a\le L'+2\) by the same subadditivity as above. Keep the first \(\min(F,a)\) bits with padding to F. There is a fixed body of radix \(R_0 2^{L'-F}\) and the outgoing index of (3).

\begin{itemize}
\item
For splits with \(a\ge F\) store the split, two child indices and the remaining \(a-F\) bits. For each parent state the total range for these splits is at most the body radix times \(I_v-1\), by (3).

\item
For \(a<F\) all bits have been kept. The body has radix \(R_0^3\), and the sum over such splits of products of child index radices is \(O(R_0^2)\). Use the one remaining outgoing index.

\end{itemize}
Order the splits and concatenate their blocks within each case. Use ordinary quotient and remainder to separate the body and index. Likewise invert the concatenation within each root count. All integer sizes in design, including dyadic shifts by P, are polynomial in k. In execution the omitted bits, body, indices and corresponding block boundaries have \(O(k)\) bits. One public predecessor search identifies the split. Given this split and the states, one can classify an incident bit without reading the kept tape.

To place the kept bits, take a fixed ground for the three strings and a padding interval. Within it compact the kept parts and a prefix of the padding interval to the F positions by \hyperref[ch:compaction]{short interval movement}. Every cut and every clipping to F changes by a bounded amount, including on changes of case, so at most \(O(\log k)\) bits move per visited node. Keep \emph{absolute} indices on the strings. An address or inverse costs constant time from the known lengths.

\unithead{sources-designated-inputs-and-total-charge}{Designated inputs and total charge}{Designated inputs and total charge}
There are at most \(2f_0/P^{10}\) long edges in a source. Thus the edge and root-tape bits use \(o(f_0)\) low bits of leaf tags, one per contributing leaf. Use disjoint low slices for the literal q field, for \(C_{\rm tag}k\) bits of storage above \(T_\ell\), and in wide mode for \(C_{\rm vac}k\) bits at an empty supplier. These last two uses are permitted because the logical tag is zero there. Retiring storage must be detached before rewriting its bits. A further disjoint slice of \(\ell=(C_{\rm ext}+50)k\) bits in each leaf can supply one exterior digit. Require a public list of \(\operatorname{poly}(k)\) radix types \(B'\le2^{C_{\rm ext} k}\), with known multiplicities, and constant-time assignment and ordinal within type, also for the null type. Charge this designation rule to its client. Use the remainder modulo \(B'\) and keep its quotient in radix \(\lceil2^\ell/B'\rceil\). On an undesignated leaf take \(B'=1\). All slices fit because \(\ell_u\ge(K_0/4-2C_{\rm idx})k-1\) eventually. Take \(K_0\) large after the indicated widths. A forced zero tag gives the logical bits zero even when their physical positions have other uses.

The exterior price with its quotient is \(\ell+O(n_+^{-50})\). Also \[
       \log J_u\le\log A_u-\ell_u-\log R_0+O(1/R_0).
\] Each internal body with its kept area costs \(\log R_0+L'\). Thus the edges are paid once, as is the extra P-bit tape. These designated bits replace the corresponding local tag positions. All \(\ell_u\) low bits are included once. Since there is one fewer internal node than leaves per source, the total price before conversion, with exterior digits and without the outgoing labels or vectors, is \[
 \sum_u\log A_u-N\log R_0+o(1)
   =mx\log\!\frac{x}{x-1}+m\log l-N\log R_0+o(1).
\]

In exact mode group fixed fields by source type and local position, using the type ordinals in \hyperref[ch:geometry]{Rows}. Group the exterior quotients separately by designation type, whose ranks must be supplied by the designation rule. There are \(O(m)\) factors in polynomially many runs in k. Use the single joint \hyperref[sec:packing-a-chain-of-fragments]{fragment chain} with the other fixed radices. Literal areas stay literal. The designation and local edge lists inside a source use polynomially many bits in k. In wide mode one can tabulate also by actual local node name, including the public supplier pattern, in \(m^{O(1)}\) work and bits. Apply the same conversion, grouping the body and remainder radices by local widths and leaf parameters. These still have only polynomially many types in k. The state counts that may vary between nodes are used in enumerations, never as separate rounded stored radices.

\unithead{sources-editing-without-a-stack-of-indices}{Editing without a stack of indices}{Editing without a stack of indices}
A descent from the source label learns the two child states and indices at each step before reading either child. Thus it can discard the indices it passes. The whole path of sibling states fits \(O(\log^2 k)\) bits since every node has only polynomially many states in k. Obtain q at the leaf, reading the literal slice only when appropriate. Recover its tag using the remainder, the locally kept low parts, at most one edge or tape bit and its possible exterior digit. The second descent to locate an edge bit uses states and bodies alone, never another tag. It can stop at either end of that edge. Obtain the vector results before changing the placement or losing any required storage.

For changes work on the union of the edited path and the possible supplied-bit path including both ends of its edge. Recompute states bottom up on the edited path. They determine all new lengths including when only the nonemptiness bit changes. Before overwriting a node, recover its old index and split by a fresh descent of the old ancestors. A completed child is never opened this way. Its parent still holds the old split and child indices.

At each cut transfer the possible crossing bit. If it goes up, pass the old bit to the parent before rewriting the child. If it goes down, take it from the still readable parent. On each side its kept endpoints change by a bounded amount. The new omitted suffix uses the old omitted bits, the boundedly many departing kept bits and any incoming bit. Conversely form any kept arrivals before forgetting the old suffix. Execute the short placement permutation, including padding. Apply the one possible replacement of a designated edge bit at its final owner and ordinal, even if it changes sides. Treat tape bits and activation or loss of grant storage by the fixed end rule. Report every loss before reuse. No common grant bit moves.

A completed subtree returns its new index and any transfer bit. Live completed subtree roots form an antichain on a bounded number of paths, so only boundedly many full indices are live. Return the new root label and the necessary exterior and side replacements without consulting an incompletely installed exterior. At fixed supplied root and digit interfaces, work outside the vector and exterior requests is at most a fixed power of \(\log k\), with \(O(k)\) local live bits in a bounded number of physical registers costing \(O(w)\) bits when charged. Read-only access changes no dictionary fields. All bit patches in these procedures preserve the current unrelated bits.

\subsection{A short set in an integer interval}\label{ch:short}
A leaf with \(O(k)\) entries has \(O(k^2)\) bits. Its encoding needs much better than a one-bit approximation, and in exact mode there is no room for a copy. We use just one level of coarse digits. Take a small \emph{fixed fraction} of a word for a digit. When many leading digits agree, even a crude description of the agreement saves enough space. Otherwise only a bounded number of records need special treatment.

\unithead{short-claim}{Claim}{Claim}
Given \(q\le Ck,\ c k\le t\le C k\) and an integer X with \(c k2^t\le X\le C k2^t\), for fixed \(0<c<C\), rank a q-subset of \([X]\) in an integer range of size Z with \[
            \binom Xq\le Z\le(1+2^{-4k})\binom Xq.
\] Read the records in decreasing order without writing. Convert in place in either direction to an ordered array of t low bits per record and the higher quotients by their ordered multiplicities in unary. Use \(O(k)\) work and \(O(k)\) additional bits each, including the unary string, given constant-time access to windows of \(O(k)\) bits on the \(\lceil\log Z\rceil\)-bit tape. Its length is \(qt+O(k)\) by \((X/q)^q\le\binom Xq\le(eX/q)^q\) for positive q and \(q\log(k/q)=O(k)\). For an empty set take rank zero, \(Z=1\).

For every fixed \(\gamma>0\) the combined design for \(\operatorname{poly}(k)\) such parameters takes \(o(2^{\gamma k})\) instructions and local bits, also during construction. These local costs use words of \(\Theta(k)\) bits. For \(w=\Omega(k)\) use masks or bounded limbs. Allow a factor \(O(1+w/k)\) on both resident and temporary bit costs for actual word widths and padding, grouping short pieces before rounding. The host charges this factor even in design.

Choose \(0<\beta<\min(\gamma/4,1/8)\) small enough for a \(\lfloor\beta k\rfloor\)-bit chunk to fit in one word. Fix an integer \(j_0>2C/\beta+2\) and put \[
 d=\lceil t/j_0\rceil,\quad y=t-d,\qquad
 M=\lfloor X/2^y\rfloor,\quad S=X-M2^y .
\] The first digit is the quotient by \(2^y\). There are M full digits and possibly a partial one of length S, with \(M=\Theta(k2^d)\le2^{\beta k}\) eventually. In particular \(d\ge c k/j_0\).

\unithead{short-streaming-the-distinct-full-digits}{Streaming the distinct full digits}{Streaming the distinct full digits}
For a chosen a-subset of \([M]\) in increasing order \(x_1,\ldots,x_a\), use \[
    \sum_{i=1}^a P_i(x_i),\qquad U_a=P_a(M).
\] Use \(P_0(x)=1,\ P_i(0)=0\) for \(i>0\) and compute by rows in x, rounding the following sum \textbf{up} to 64k leading bits with trailing zeros. \[
             P_i(x+1)=\operatorname{up}_{64k}
                              (P_i(x)+P_{i-1}(x)).
\] Zero stays zero. By induction, \[
 \binom xi\le P_i(x)\le(1+2^{1-64k})^x\binom xi
                      \le(1+2^{-16k})\binom xi .
\] Every partial sum through i is below \(P_i(x_i+1)\) by the recurrence. Thus the range \(U_a\) suffices. Given the residual on i digits recover the largest \(x<M\) with \(P_i(x)\) at most that residual, and subtract this threshold. Zero residual gives \(i-1\).

Store each positive threshold by exponent and leading 64k bits with zero fill. Ordinary predecessor on these pairs answers the test exactly even if the residual has a further nonzero suffix. Use the chunk search of \hyperref[sec:packing-arithmetic]{Arithmetic}, including zero thresholds. Only actual prefixes require tables, so the larger number of keys costs \(O(2^{2\beta k}\operatorname{poly}(k))\) bits and operations, including construction. Each search has bounded depth. After selecting a positive term the residual before subtraction is less than \(P_i(x+1)\le2(M+1)P_i(x)\). Thus the term lies in the leading \(64k+O(\log M)\) bits of that residual. Keep a moving window there. The highest nonzero bit can only decrease. Read farther down as needed, discarding exhausted words. Unread bits below the window are never modified. This works with read-only input, even with long zero runs, in \(O(k)\) total time.

Conversely, add thresholds from the smallest digit up at their indicated shifts. A long carry clears a run of all-ones words. Each such clearing charges a previous bounded addition or carry stop that created that word. Starting from zeros this again costs \(O(k)\) in total within a single conversion. With i digits already encoded or remaining to decode the partial rank needs at most \(id+O(k)\) bits, since \[
     \binom Mi2^{-id}\le(1+2^{-d})^M\le e^{O(k)}.
\] Also \(\log U_a=ad+O(k)\) by the lower bound \((M/a)^a\) for \(a>0\).

\unithead{short-encoding-repetitions}{Encoding repetitions}{Encoding repetitions}
Let a be the number of distinct full digits present, and \(e_*=q-a\), counting every record in the partial digit. Write \(N=\lfloor\log\binom Xq\rfloor\). Fix an integer \(h_*>4j_0(C+16)/c\).

\textbf{Many repetitions.} For \(e_*\ge h_*\) take the initial \(2^{N-6k}\) codes. Store a and the partial count in \(O(\log k)\) bits, and the runs of equal full digits in a q-bit boundary mask. Put this header at the high end of the reserved area. At the low end place the distinct full digit rank in \(\lceil\log U_a\rceil\) bits, then all q literal y-bit tails, padding the intervening gap with zeros. This fits. Dividing the required capacity, including header and rounding, by \(\binom Xq\) gives at most \[
       \operatorname{poly}(k)\,2^q(q/M)^{e_*}.
\] Indeed \(U_a\le 2M^a/a!\), \(M2^y\le X\) and \(\binom Xq\ge X^q/(2q!)\) eventually. The ratio is at most \(2^{-8k}\) by the choice of \(h_*\). Thus when \(N<6k\) this case cannot arise and no initial codes are needed.

\textbf{Few repetitions.} For \(e_*<h_*\) use a profile consisting of a, the partial count p, and the ranks among the a digits which occur at least twice with their multiplicities \(j_1,\ldots,j_b\). There are polynomially many such profiles in k. For each, rank the p partial tails and each repeated digit's tails in their own subsets, jointly in radix \[
             A=\binom S p\prod_{i=1}^b\binom{2^y}{j_i}.
\] Skip impossible profiles. The number of records ranked here is at most \(2h_*\). Use the exact version of the subset sum, with ordinary binomials. Products of boundedly many factors suffice per test, so binary search for every one of these digits together costs \(O(k)\) time, and all these records and indices use \(O(k)\) bits. The singleton full digits have \(Y=(a-b)y\) literal tail bits in increasing order. The exact number of sets of this profile is \(A\binom Ma2^Y\).

For each profile put \(f=\max(0,\lfloor\log U_a\rfloor-16k)\) and \(Z_1=\lceil U_a/2^f\rceil\). Keep the f low bits of the distinct rank followed by the Y literal bits. Then \(f+Y=qt+O(k)\). Take P the minimum of these lengths and \(\max(0,N-6k)\) so \(P=qt+O(k)\). Store the first P bits literally. In the integer above P allocate a consecutive interval of length \[
                     A Z_1\,2^{f+Y-P}
\] for each profile after the initial reserved codes. These lengths count the special subsets, the high quotient of the distinct rank and the leftover literal bits. Use product order inside each interval. All these head quantities take \(O(k)\) bits. Precompute the intervals in design by exact polynomial-bit arithmetic and locate by public predecessor. Let Z be the final exclusive endpoint times \(2^P\). As the reserved area is a multiple of \(2^P\) and the profiles partition the ordinary sets, \[
 Z\le\left(2^{-6k}+(1+2^{-16k})^2\right)\binom Xq.
\] Here the second inflation is rounding to \(Z_1\) and is absent for \(f=0\). This proves the desired bound.

\unithead{short-opening-and-closing-the-tape}{Opening and closing the tape}{Opening and closing the tape}
In either format read the head first, keeping all metadata and upper pieces in registers. To list the keys, stream the distinct rank downwards, merging it with the multiplicities and the descending literal tails or the bounded number of separately decoded tails. Start with the partial digit if present. A preliminary scan in the other direction on raw data finds the profile or mask in linear time. The unary quotients use \(O(k)\) bits and only monotone scans.

For a writable opening use an area for the coarse rank and an area for tails, in this order, of lengths \(qd+O(k)\) and \(qy+O(k)\). Shift the stored literal stream to the right into the second area before extending the coarse rank with its saved high bits. Directed shifts on either area cost \(O(k)\) even if the distance is large. Use additional registers for any length past the end of the actual tape. The following rules prevent an expanded part from destroying an unread one.

\begin{itemize}
\item
In the first area deposit the d low bits of each recovered first digit at its record index after a fixed guard of \(O(k)\) bits exceeding the residual allowance by one local word. Process decreasing indices. With i distinct digits left, at least i records are still available. This holds also when depositing the partial digit and when filling a run of repeated digits. Keep the upper quotients separately in unary. Conversely, consume raw fields in increasing order, emitting one term per distinct full digit. At least i slots have been consumed on emitting i terms. Initialize zeros only through the growing bound \(id+\text{guard}\) before adding, preserving the previous sum. No carry extends beyond the bound.

\item
Expand the literal tails downwards. Each record contributes at most y bits and receives a y-bit slot. Read before filling that slot. For closing, collect the special tails first, then compact in increasing order.

\end{itemize}
To join the d and y bits of each record, first close the guards. Pad y to \((j_0-1)d\) with fewer than \(j_0\) zeros per record, \(O(k)\) bits altogether. Permute the \(j_0 q\) d-bit fields by public cycles computed in design. One carrier suffices. Unpad to t bits per record. All padding changes are directed scans. This gives the raw form. Its inverse uses the reverse cycles and the closing rules above. Transfer the high pieces to registers before packing the two areas back together, and finally install the head. This finishes both conversions without separate storage proportional to the tape.

\subsection{Short vectors}\label{ch:vectors}
We implement the \hyperref[sec:sources-contract-for-vectors]{leaf contract} through \(q\le T_\ell\), with the growth and shrinkage boundary in raw form. The source supplies the tag, mutable vector positions by ordinal, and in exact mode the current and resulting dummy intervals at the leaf. A dummy follows the real keys and has value zero. The real keys lie in \([X_u]\), and the total extent with dummies is below \(2sD\) eventually, since \(X_u=sx+O(1)\), \(D=x+O(1)\) and there are \(O(k)\) possible dummy coordinates in consecutive intervals immediately following the real extent. We specify the required placement of the intervals in the host.

\unithead{vectors-wide}{Wide}{Wide}
The wide host can pay \(O(kL_{\rm g})\) working bits where \(L_{\rm g}=\lceil\log n\rceil\). Use the leaf's actual coordinate in \([sD]\), splitting off its low remainder modulo \(D/2^{7k}\), an integer since \(C_s\ge8\). This remainder fits a long component of radix \(D/2^{C_s k}\) and \(C_s k-7k\) short bits by quotient and remainder. Keep these fields in increasing order.

The high quotients \(a_i\in[s2^{7k}]\) may repeat. Adding their zero-based sorted indices gives a strict subset of \([s2^{7k}+q]\). Rank it by \hyperref[ch:short]{the short set code} at \(t=7k\). For positive q the rank range is at most \[
  (1+2^{-4k})\binom{s2^{7k}+q}{q}
   \le(1+2^{-4k})(1+q/(s2^{7k}))^q\,2^{7kq}s^q/q!
   \le 2^{7kq}G_u(q).
\] Use the \(7kq\) low bits in order in the remaining short fields and the quotient as tag. The empty code is zero. Decoding and re-encoding can materialize the sorted list on a charged working tape. All searches and updates including extrema take \(O(k)\) work. The tie order uses the actual remainders. No table is indexed by a whole long component.

\unithead{vectors-exact}{Exact}{Exact}
Here work space is limited to \(O(k)\) bits. Put \(t=\lfloor\log D\rfloor=\Theta(k)\). Let i count the real keys, known by subtracting the dummy counts from q. Rank only those i, by the short set code on \(X_u=\Theta(k2^t)\). Its range satisfies \[
                  Z\le(1+2^{-4k})\binom{X_u}i
                    \le(1+2^{-4k})\binom{X_u}q
\] since \(X_u>2T_\ell\). The full-load price of the vector therefore pays for this rank even with some or all keys dummy.

For positive q make blocks of \(g_*\) consecutive digits, extending the last block to length at most \(2g_*-1\) for any remainder. If \(q<g_*\) make a single block. Denote the lengths by \(g_j,\ 1\le j\le r\). In the \(Q^{g_j}\) choices of block j keep the integer \[
 x V^{g_j}+v,\qquad
 x<\lfloor D^{g_j}\rfloor,\quad v<V^{g_j},
\] with v the values in base V, zero when \(V=1\). Adjoin the tag as the high factor of x in the last block only. The key coordinates now have radices \[
 C_j=\lfloor D^{g_j}\rfloor G_u(q)^{[j=r]},\qquad
 S_j=\prod_{l=1}^j C_l .
\] A block, including the tag when used, fits boundedly many words. Preserve the current other coordinate on replacement. For \(q\ge g_*\), all floors keep at least a \(1-r2^{-256(k-1)}\) fraction together. At smaller q the factor \(f_q\) in \hyperref[sec:sources-contract-for-vectors]{the tag} accounts for the floor. In either case \[
                        Z\le (1-2^{-3k-1})S_r                   \tag{1}
\] eventually. If \(r=1\) the rank and the unpacked data fit in registers. For \(r>1\) we now give a reversible conversion to a tape with a freely writable binary prefix.

\smallhead{vectors-from-a-binary-tape-to-physical-digits}{From a binary tape to physical digits}
Use the adjacent fragments of \hyperref[sec:packing-a-chain-of-fragments]{Packing} with the prescribed storage radices now on the output side. Take \(a_0=0,\ J_0=1\) and \[
 a_j=\lceil\log S_j\rceil+8k,\qquad
 J_j=\left\lceil (1+2^{-6k})^j 2^{a_j}/S_j\right\rceil\quad(1\le j<r),
 \qquad T_j=\lfloor C_j/J_{j-1}\rfloor\quad(1\le j\le r).
\] Here \(J_j\le4\cdot 2^{8k}\), with at most \(1+2^{-8k}\) inflation by its ceiling. The floors in \(T_j\) lose at most a \(2^{-50k}\) fraction since \(C_j\ge2^{64k}\) eventually. Thus \[
 T_jJ_j\ge 2^{a_j-a_{j-1}}\ (j<r),\qquad
 T_r 2^{a_{r-1}}\ge
 \frac{(1-2^{-50k})S_r}{(1+2^{-8k})(1+2^{-6k})^{r-1}}\ge Z
\] by (1). Use exact polynomial-bit arithmetic in design.

Split the rank into fields \(y_j\) on \([a_{j-1},a_j)\) for \(j<r\), followed by the high integer \(y_r<T_r\). Put \(b_j=\lfloor y_j/T_j\rfloor\), so \(b_r=b_0=0\) with \(b_0\) defined separately. In key coordinate j store \[
                     (y_j\bmod T_j)J_{j-1}+b_{j-1}.
\] Each field can be recovered or changed at j and its successor using the current other parts. This includes adjacent changes and preserves all values. For \(j<r\) the binary interval has length at least \(g_jt\) by \(\lfloor D^{g_j}\rfloor\ge 2^{g_jt}\). Thus a window of \(O(k)\) bits touches boundedly many blocks. Precompute the offsets for the polynomially many positions and lengths.

The \(a_{r-1}=qt+O(k)\) initial bits may take \emph{arbitrary} values during conversion, with the high integer and a further \(O(k)\) bits available in registers. If the rank needs fewer bits, the excess is zero on return. This supplies the binary tape, including all guards. Read-only searches decode decreasing keys using the current dummy intervals and then the rank. The values remain accessible by ordinal. Overwrite can change the Q digits of one whole block while preserving the tag, the key coordinate and the other values.

\smallhead{vectors-changing-the-length}{Changing the length}
Open the rank in place, obtaining the \(it\) low bits of real keys at the beginning of the tape. Append the low bits of the known dummies. Keep the high quotients in unary for all q, requiring \(O(k)\) bits. In raw form one digit will hold \(lV+v\) for the key's t low bits l and actual value v, which fits since \(2^t V\le Q\).

Take the final block's raw low bits into registers. Going right to left, expand each earlier raw block to the beginning of its own binary interval, clearing the rest of that interval. The target starts weakly to the right of its former start. Now go \textbf{left to right}, recovering a block's t-bit fields from its physical key coordinate and next carry before storing the raw digits with the current values. Earlier blocks are never needed. Write the last from registers with its values.

Only this raw representation sees the count edit. A sorted scan and directed shifts, including updating the unary part, take \(O(k)\) work. To close at the resulting q, use its new block boundaries. Save the final block's low bits and set its key coordinate to zero. Process earlier blocks backwards. Encode the raw low bits into the low part of the corresponding binary interval with zero extension, put zero for the incoming carry and patch the carry in the already encoded next block. Preserve all current values. Compact the low bits leftwards and append the saved raw bits. Remove the known dummies from this tape and the unary vector and encode the new real rank. Clear unused bits, restoring the actual high integer at the end. These procedures also work with one block by keeping the whole tape in registers. Take empty vectors separately.

At the initial all-dummy state \(q=s\) the real rank, values, tag and represented digits are all zero. The costs above include all adaptive accesses and all conversion work. Each elementary edit requires only the one supplied leaf, with O(1) extra boundary positions and temporary bits as stated for the respective mode. The construction uses the arbitrarily small design exponent of the short code, plus polynomial tables in k and bounded-width public data.

\clearpage
\subsection{Long vectors with no holes between groups}\label{ch:long}
Here \(T=T_\ell\) denotes the local cutoff and \(q>T\). The tag is zero. A group of T to \(2T\) consecutive records can pay for its directory bits out of the savings on sorted high quotients. The issue is how to give every group exactly its current length. We store the first T positions together at a fixed name and arrange the suffixes by decreasing length. A change can translate arbitrarily long runs of such suffixes. It costs only one position move \emph{per distinct length} translated.

\unithead{long-tape-and-groups}{Tape and groups}{Tape and groups}
Let \(p=\lfloor\log Q\rfloor\) in exact mode and \(p=C_s k\) in wide mode. Use p bits per available digit in the first case and per short component in the second. Put \[
                   y=p-2,\qquad e=p-7 .
\] Taking \(C_*k\ge p\) gives \(q^\circ p-qy\ge q\) even at the largest permitted \hyperref[ch:sources]{release}. Use q positions of y bits from the start of this tape. In wide mode pair position i with long component i. The unused tape suffix is zero. On growth initialize any new digit or short component to zero before partial writes. The new position is available even if \(q^\circ\) stays fixed. On shrink clear the last unused position before dropping any digit. These rules require no scan of the padding. Use current masked stores including on straddles. Save both operands before a swap. Position addresses are independent of q and take bounded arithmetic on \(O(k)\) bits. The one extra digit or pair of the larger endpoint can be served from registers.

Use g groups of sizes \(T+j,\ 0\le j\le T\). The dense names \([g]\) have no prescribed relation to key order. Name i owns T positions starting at \(iT\). Its j further positions are a suffix located below. Thus their total length is \(q=gT+\sum j\).

We store one e-bit field for each record, plus an ordered sequence of high quotients in its group.

\begin{itemize}
\item
In exact mode divide the local key by \(D_2=\lceil D/512\rceil\). The high quotient is below \(1024s\), including dummies. Put the remainder times V plus the value in the field. This fits since eventually \(D_2V\le Q/256<2^e\).

\item
In wide mode divide the local coordinate by \(D/256\). The quotient is below \(256s\). Separate the remainder into its low digit of radix \(D/2^p\) and a quotient of \(p-8\) bits. The first uses the long component and the second the e-bit field.

\end{itemize}
In each fixed part store \(T+1\) consecutive fields starting at bit zero, leaving the last unused for \(j=0\). When \(j>0\) the first short position of the suffix in its cyclic order names its owner and the remaining \(j-1\) fields are consecutive starting at bit y of the suffix. Even a suffix of length one has an inverse owner. The name fits y bits. In exact mode \(g\le q/T\le 2sD/T\le D/32<2^y\) when \(T\ge64s\), and in wide mode \(g\le m^3<2^y\). All wide \textbf{long} components follow actual record order on the T fixed and j suffix positions, including the first suffix position. In particular the field of record number \(T+1\) is fixed even when its long component is in the suffix.

With ordered high quotients \(a_i\), indexed locally from zero, set bits \(a_i+i\) of a \(1024s+2T\)-bit bitmap. Recover all quotients or rebuild the bitmap by one scan. Choose \(C_\ell\) sufficiently large so \[
                 Ty-(T+1)e=5T-e\ge1024s+2T+512k .
\] In addition to the bitmap, this leaves 128 fields of \(4k\) bits each. The following data need fewer than 32.

\begin{itemize}
\item
At the group keep the first quotient, j, absolute suffix start or null, and the two child names, parent and height in a height-balanced search tree. The first record's remaining fields are always accessible at the fixed part.

\item
At fixed \textbf{position} zero keep g, the root and the number of occupied suffix lengths. At the first fixed portions, one slot per portion, keep the pairs (positive length, multiplicity) in strictly decreasing length order, at most \(\min(g,T)\) pairs. These fields stay in place when groups move.

\end{itemize}
Numbers including null codes fit since \(q\le m^3\). Clear unused fields and internal slack on recoding.

\unithead{long-searching-and-renaming}{Searching and renaming}{Searching and renaming}
Use an AVL tree on group minima, with the height difference of the children at most one. Boundaries of neighboring groups can change without reordering the nodes. Search the last minimum at most the key, using the first group when inserting before all minima. Reading a minimum never requires a suffix search. Descend to extrema, and use parent and child links for neighbors. After one search, scan the class table to locate suffixes of boundedly many selected groups, then scan just those groups. Exact overwrite changes one field with no tag or order change.

For completeness the minimum node count at a given height at least doubles every two levels, hence height \(O(\log(q+1))\). Splice in a new leaf at its order position. Before removing a node having two children transpose its \emph{tree roles} with the successor, relabeling all incident links and the heights together, then splice out the departing name. This works also for adjacent roles. With no intervening search, the surviving order is correct. In either operation rebalance upwards by parent links. At a left excess with children of heights \(a+2,a\), the left grandchildren have maximum \(a+1\), minimum at least a. If the outer is no shorter, a right rotation gives the old root height \(a+1\) or \(a+2\), the new root height \(a+2\) or \(a+3\), and balance at both. Otherwise rotate the left child left first and then the root right. The two middle subtrees have heights between \(a-1\) and a, so the new children both have height \(a+1\). Reflect for right excess. Each rewrite preserves order, adjusts all links and changes the subtree height from its pre-edit value by at most one. This last property holds also without a rotation, proving the induction. No stack is needed.

On removal fill the gap in fixed names by swapping the departing group's movable fixed data with the last if different. Relabel the survivor in its incident tree links, root, suffix owner position if present, and current local handles. Its inverse position is at its own stored start. The departing group will have no suffix. Position-owned controls stay where they are. This one swap costs \(O(T)\).

\unithead{long-circular-suffixes}{Circular suffixes}{Circular suffixes}
Write \(m_j\) for each multiplicity. For a positive length j its class occupies \[
       [A,B),\qquad A=gT+\sum_{i>j}i m_i,\qquad B=A+jm_j .
\] All absolute multiples of j in this interval are starts. Each suffix occupies j positions from its start, wrapping within the interval. These intervals partition the class since its length is divisible by j. An ordinal takes at most one wrap correction, and boundedly many adjacent fields require only boundedly many current reads and writes.

To translate a class one place right, copy A to the hole B, leaving a hole at A. All positions are preserved modulo the class length. If \(j\mid A\), transfer the pointer of the owner found there to B. No non-start needs interpretation. Translate left by moving \(B-1\) into \(A-1\) and testing \(j\mid B-1\). For a run translate in decreasing address order to the right or increasing order to the left. Read the old table sequentially in the same order, summing lengths from \(gT\) or subtracting them from q. One move per class suffices even if entire runs of exponentially many members change their logical endpoints.

To cut an arbitrary suffix out at an end, put \(r=(-A)\bmod j\). Exchange the selected block with the one starting at \(A+r\) for a left cut or \(B-j+r\) for a right cut. These are complete cyclic blocks, identical or disjoint. Update reciprocal links and detach the target.

\begin{itemize}
\item
With at least two members, for a right cut exchange \([A,A+r)\) with \([B-j,B-j+r)\). The last block's wrapped part returns to the detached interval. Its predecessor now wraps into the vacated prefix.

\item
For a left cut with at least two members exchange \([A,A+r)\) with \([A+j,A+j+r)\). The last block's wrapped part again follows the new left boundary.

\end{itemize}
Rotate the detached end interval left by r, putting it in linear order. This rotation alone suffices for one member. All surviving starts keep their absolute positions after the initial exchange. To attach a linear suffix at an end, reverse the corresponding steps without the initial exchange, using the enlarged class coordinates and installing the new start. Cuts and attachments cost \(O(j)\) by swaps and three reversals, including the possible whole-position long components.

\unithead{long-unit-changes}{Unit changes}{Unit changes}
Supply an extra position before growth and keep the last position through shrinkage. Keep table multiplicities until their moves finish, with the bounded corrections at affected cuts. Then remove vanished classes before inserting new ones, using directed shifts on the table.

For \(j<T\), to grow from j cut at the left of class j, just after class \(j+1\). Call the cut A. For zero take \(A=q\) and an empty cut. Translate the run \([A+j,q)\) right by one, counting the remaining \(m_j-1\) members when \(j>0\). This leaves \([A,A+j+1)\) for the enlarged suffix. Recode the group and attach this interval at the right of class \(j+1\). For \(j>0\) shrink in reverse. Cut at the right B of class j, recode using its first \(j-1\) positions, translate \([B,q)\) left by one and attach the shortened interval at the left of class \(j-1\) if nonempty.

In wide mode first capture all selected records in charged work space. Then write the resulting groups at the indicated locations, including every long component. In exact mode keep the bitmap in registers and shift the fixed-width record fields in decreasing order on insertion, increasing order on deletion. These are ordinary shifts on the logical concatenation of the fixed fields and detached suffix data. The field at the \(T+1\) boundary is already in the fixed portion. At \(j=0\) the first growth therefore needs only an owner outside it. Rebuild the bitmaps and minimum prefixes before any new search.

If a T-group would underflow, borrow the boundary record of an adjacent larger group if available. Shrink the lender and replace the deleted record with that boundary record in sorted position. There is always a neighbor while a T-group exists at \(q>T\).

\unithead{long-when-the-number-of-groups-changes}{When the number of groups changes}{When the number of groups changes}
\textbf{Split.} Inserting in a \(2T\)-group creates groups of sizes T and \(T+1\), with the left keeping the old name. Cut at the left of class T. This is just a suffix exchange since \(gT\) is a multiple of T. The new name g can take the detached T positions as its fixed part. Give it a suffix of length one at the appended position q. No shorter class translates. In exact mode shift the \(T-1\) fields in the detached block down from bit y to zero and then right by one field. Put the last of the \(T+1\) old fixed records at their front. Each fixed part now has T records. Insert into their concatenation with boundary after T and one spare in the right part. Only after reading their old contents write all controls, including any new table entry, and insert the new node after the original.

\textbf{Merge.} If two adjacent T-groups are used on deletion, remove the later tree node, then fill the name gap. Call \(A=gT\) in the old geometry. The later group's fixed data now occupy \([A-T,A)\). The table had at most \(g-2\) entries and \(g\ge2\), so no position-owned control there is needed. In exact mode save the two high sequences before changing the groups. Delete the target entry, transfer the first one or two remaining records of the later group to give the earlier \(T+1\), then compact the remaining \(T-2\) fields in the later portion and shift them up by y bits. In either mode form the new suffix of length \(T-1\) for the merged group, leaving the last position of the released portion free.

Let \(X=A+Tm_T\) be the old right end of class T. If it exists exchange the released portion with \([X-T,X)\), repairing the displaced T-block's owner pointer. Divisibility by T makes both linear. The new suffix and the hole are now \([X-T,X-1)\) and \(X-1\), also when \(m_T=0\). Translate the run \([X,q)\) left by one and attach the new suffix at the left of class \(T-1\). This gives the correct start \((g-1)T\) for the new suffix area and keeps all unrelated data. The new table fits its \(g-1\) slots.

\unithead{long-crossing-the-cutoff}{Crossing the cutoff}{Crossing the cutoff}
At \(q=T+1\) the only shape is one group with suffix length one. Wide uses a captured sorted list. For exact growth from T, first obtain the \hyperref[ch:vectors]{raw short form} and zero the new digit. Recover each full record, build the new high sequence and replace its \textbf{whole} raw digit by the e-bit field, zero extended. Only then treat the first T digits as a p-bit tape per digit. Compact the fields from stride p to stride e in increasing order, insert the new record in sorted position and form the group, controls, suffix owner and padding. Conversely, remove the specified record, saving the high sequence and leaving T fields. Expand from stride e to stride p in decreasing order. From each field and saved quotient build the raw short digit and its unary quotient string, using whole-digit replacements. Apply the short encoder and drop the final digit. Both full recodes take \(O(T)\).

Every edit, including oscillation at a threshold, has \(O(1)\) class scans and group recodes, at most T single-position translations of classes and \(O(k)\) tree work. This is \(O(k)\) individual time including all masks, comparisons and link repairs. Exact uses \(O(k)\) temporary bits in boundedly many registers. Wide uses \(O(kL_{\rm g})\) charged temporary bits. Read operations have no writes to the dictionary. No alphabet-size or load-size table is used.

\clearpage
\startsec{Routing Records}{Routing}
A change in a source count can alter the destination of a record. Recomputing all destinations after a change would be too expensive. We specify the rows that can be affected and how to find them. The routing rules here describe the required changes. We first specify how to use the digits of a split. Section~9 constructs those digits. To follow a lookup, read the translation and path algorithms here under the assumption that each named digit is accessible, then verify that assumption in the encoding and allocation sections. Section~11 schedules the physical work.
\subsection{Translating slow words}\label{ch:guards}
The two sources of expensive inversions so far are joints and flagged changes of list. Both require translated integers near the top of their ranges. We maintain translations with few such events on \textbf{every} permitted search. In a large domain it takes many operations to find and install a new vector of shifts. We start that work only after finding evidence that the zero vector could become unsafe. That same evidence gives the space to maintain the search.

\unithead{guards-a-domain-and-its-tests}{A domain and its tests}{A domain and its tests}
Use logarithmic scale z, with \(\log k=o(z)\) and \(z\le\beta k\) for the small positive fraction in \hyperref[sec:populations-size-and-access]{Size and access}. Write \(Q=2^z,\ p=128k\). Each position has its own D shift bits and a leading bits, with \[
  100\lambda\le D\le z,\quad 24D\le a=O(L+\lambda),\quad
  B=a+16z,\quad F=2^{B-D},\quad \Delta=2^{B-2D-7}.
\] Use a true B-bit slow word W and shift \(s\in[2^D]\). Put \(Y=(W+sF)\bmod2^B\). Accept \textbf{any} a-bit proxy V with \[
                    \|2^{B-a}V-Y\|\le\Delta/16
\] where the norm denotes distance to \(2^B\mathbb Z\). Keep the low \(16z\) bits of W literally. A position is near if \(\|Y\|\le\Delta\), with credit \(D-1\). Use at most \(2^{z/16}\) positions in one total order, putting the leading fields in contiguous groups of \(O((b+h)L)=o(k)\) bits.

Give a domain at most \(2^{z/4}\) public tests, padded to Q for scheduling. Each is a directed graph on at most \(k^6\) distinct positions, with bounded outdegree, edges descending in the total order, and initial vertices in \(O(k)\) groups. The required bound on every installed image is \[
 \text{distinct credit reachable from initials on entirely
       near paths in each test}<2p .                            \tag{1}
\] Include length-zero paths. If every subset of a family of credit in \([p,p+k]\) is tested with all its members initial, that family has near credit below \(2p\). Indeed a first crossing of p by one of the two owners described below violates its separate bound.

Allow at most \textbf{one tick} per elementary edit over all domains, a nonwrapping unit change of one W, with location, entering true word and sign supplied. Only such a tick can cause a shift change, at most one, announced first. Ordinary reads and replacements of a whole leading group including shifts or of an individual suffix take constant time. A tick and any replacement of a domain's separate genuine p-bit field take \(O(k)\) additional work each. Centered defaults from \hyperref[sec:populations-one-ordering]{Ordered inputs} start at zero shifts. No randomness or assumption on the choice of edits is needed.

\unithead{guards-a-small-public-list}{A small public list}{A small public list}
For every fixed vector of words there is a vector in a single public list giving credit below p in each \textbf{whole} test even at radius \(F/4\) at each position. Include zero first. For \(x,y\) ranging over the field of order Q take the assigned shift bit at index j to be the binary dot product of y with \(x^j\) in polynomial coordinates, using \(x^0=1\). Assign all bits distinct consecutive indices from zero, fewer than or equal to \(z2^{z/16}\) in total.

To prove existence let x and y be independent uniform elements for this argument. The sign of any nonempty parity has absolute mean at most \(z2^{-15z/16}\), since outside the roots of a nonzero polynomial of degree below \(z2^{z/16}\) the dot product with y is balanced. Expanding the indicator of prescribed values on d bits as a product of \((1\pm(-1)^{\rm bit})/2\) gives probability at most \(2^{-d}+z2^{-15z/16}\).

At a position at most one shift qualifies at radius \(F/4\). In a failing test take a subset by first crossing credit z, using at most \(2z/(100\lambda-1)\) vertices. Summing \(k^{6i}\) over these sizes gives at most \(2^{z/6}\) subsets. Each fixes at least z bits, and \[
            2^{z/4+z/6}(2^{-z}+z2^{-15z/16})<1 .
\] This proves the list property for arbitrary truth.

Construct a degree z irreducible polynomial by trying monic candidates and divisors through half the degree in \(O(Q^2\operatorname{poly}(k))\) work. Indeed the distinct roots of \(X^Q-X\) in a splitting field form a field by the Frobenius identity. Elements of smaller degree belong to the union of root sets of \(X^{2^d}-X\) for \(d\le z/2\) since their degrees divide z. That union has size below Q. Tabulate the resulting vectors by group during design.

\unithead{guards-keeping-a-good-translation}{Keeping a good translation}{Keeping a good translation}
The entering proxy, with the current shift undone, gives \[
           v=(2^{B-a}V-sF)\bmod2^B,\qquad
           \|v-W\|\le\Delta/16 .
\] In \(100Q^4\) ticks in this domain every true word moves by at most \(100Q^4=o(\Delta)\), since \(\log\Delta-4z=a-2D+12z-7\).

In \textbf{active} mode scan vectors in list order, using the current observations at each step. For trial shift vector u count credit in each whole test wherever \(\|v+uF\|\le F/8\). Reject at the first crossing of p in a test. Otherwise pass. On rejecting zero take the witnesses of that crossing as a new certificate. Migrate to the first passing vector in increasing position order, then start again unless that vector is zero. In the latter case drop the certificate on completion and enter \textbf{light} mode at zero shifts. Inspect one position or migrate one per local tick, using fewer than \(Q^4\) ticks for a scan and migration combined even allowing boundary steps. There are \(Q^2+1\) vectors and at most Q tests of at most \(k^6\) vertices. No progress is required when true words stay fixed.

A vector good at the start of a scan passes since \(F/8+\Delta/16+100Q^4<F/4\). For every passing vector the credit within \(4\Delta\) is below p in each whole test for that horizon from scan start, since every such position would have been counted on its visit. This covers its migration into use and even the next scan and migration.

In light mode on a tick of W use its \textbf{true entering} value to select test \(W\bmod Q\). From the initials admit and expand only vertices with \(\|v\|\le4\Delta\). On first crossing p distinct credit keep the discovered list as certificate, entering active mode at zero shifts, with scanning from the next tick. Otherwise stay light. The initial defaults enter light safely, since every word starts at distance at least one third of its range from the ends.

At light entry credit within \(3\Delta\) is below p in each entire test. Throughout light, even in the image right after a triggering tick, credit reachable on paths within \(2\Delta\) is below p. Otherwise fix witnessing vertices and paths and take the last earlier image since entry in which one of them was outside \(3\Delta\). From the next image that word moved at least \(\Delta\) net units towards an end on its nonwrapping line. Throughout those steps every witness and path vertex was within \(3\Delta\). Even excluding the last tick, the entering values on that word's own ticks ran through all Q residues. Hence the test would have triggered strictly earlier.

This last path bound still holds at radius \(\Delta\) through the first active scan and migration by the drift bound. During that migration positions still owned by the light version form a final interval. On a descending path they can occur only on its initial segment. Every other owner has the whole-test bound, and at most two owners coexist, even on positions whose shifts happen to agree. This proves (1) and the stated subset property.

\unithead{guards-paying-for-the-scan}{Paying for the scan}{Paying for the scan}
Use one genuine p-bit digit and one physical header of radix \(2^p+2^{64k}\) per nonempty guarded domain. The first part holds the genuine digit in light mode. The second holds active controls. The price above p bits is \(O(2^{-64k})\) per domain before conversion.

A certificate contains between p and \(p+k\) credit, hence at most \(q=\lfloor129k/(100\lambda-1)\rfloor\) positions. Store its test and local vertex numbers. Also keep the partial list in the current test when scanning zero. Use \[
          2(z+q\lceil6\log k\rceil)+20(2z+3)<64k
\] bits for these two lists plus four vector identifiers, test and vertex counters, cursor, credit, lengths, phase and direction, since \(z\gg\log k\).

At every kept witness \(\|v\|<F\), even on a proxy rewrite unrelated to a tick. Indeed on discovery the true word is within \(4\Delta+\Delta/16\) or \(F/8+\Delta/16\) of zero modulo \(2^B\). Including partial lists, at most three scans and migrations pass before replacement or release. Use drift and the new proxy tolerance. In the a-bit unshifted proxy \(v/2^{B-a}\) the first D bits are therefore all equal. Store just the first. Use the freed \(D-1\) bits as payload. Put the genuine digit in the first p such bits in certificate order, zeroing unused bits. Repetition and restoration of shifts recover the logical leading group. On a fixed certificate replace an unshifted sign and low part while preserving payload, even if the sign changes.

When changing the certificate or accessing its genuine digit read the hidden parts in list order. For a change first restore the old witnesses as ordinary fields. Apply the announced migration, then conceal the new payload in the new witnesses, allowing overlap. A migration can first add \((s'-s)2^{a-D}\bmod 2^a\) to an ordinary proxy to keep its unshifted value. With unchanged certificate at a witness no change of that physical field is then needed. Finally install any pending leading groups on their true final arguments and change the literal suffix at a tick. Use the true new digit on a genuine change. Both the unshifted intermediate and required final versions have the repeated bits at their witnesses. Neither a query nor a new tick interleaves these actions.

Make all old observations for scheduling on the entering image. Hold its controls during client edits until the above control change. Unaffected groups with consistent new proxies can already be written using the entering control. In particular \hyperref[sec:open-cost-of-a-mixed-edit]{open products} first write proxies for the true old translated words. Their final groups away from changed translations and ticks are consistent with the same truth. Keep the bounded number of exceptional groups separately until control replacement. A position that is itself migrating can be in such a group. Do not infer an old flag from a new or temporary proxy. If an operation uses an entering image for longer, the caller must supply that image.

\unithead{guards-access-cost}{Access cost}{Access cost}
Provide public tables by type and local ordinal. For each test and group they include the initial masks and the local numbers of its positions with absence bits. These are \(O((b+h)\lambda)=o(k)\) bits in a group of \(O(b+h)\) positions as used here. To see which are witnesses, split the stored list on index boundaries into chunks of at most \(\beta k\) bits. Tabulate membership masks for each chunk, length and supplied group of numbers. Take the union over the bounded number of chunks. Vector indices and the migration cursor also give the whole shift group by tables, using the single cut in position order. All restored leading data, masks and shifts occupy \(o(k)\) bits, so conversions use constant time. A suffix is accessed separately.

An active tick needs one position and trial shift or one migration, besides any certificate change. For a light tick, scan the \(O(k)\) initial groups with test masks, testing proximity on the whole group by short lookup. Enumerate qualifying local numbers up to the stopping credit. Maintain them as a packed queue of at most q discoveries, using the same chunk membership operation to avoid duplicates. Expand each discovery once, looking up each successor and its field in constant time. Rejected vertices need not be remembered since outdegree is bounded. This takes \(O(k)\) work with \(O(k)\) bits even including pending headers, changes and genuine payload, with no queue kept between calls.

\unithead{guards-domains-on-the-grid}{Domains on the grid}{Domains on the grid}
Set \(A_0=C_M\lambda\) with \(C_M\ge100\) integral, chosen before \(C_A>10^3 C_M\). At low sites put \(A_m=A_1=A_0\). At high sites put \(A_m=A_1=\lfloor H(j)/10^{12}\rfloor\), at least \(A_0\) eventually. The height j is that of the body. Use these families with the indicated D and a.

\par\smallskip\begingroup\small\setlength{\tabcolsep}{5pt}
\renewcommand{\arraystretch}{1.3}\noindent\begin{tabular}{@{}I{0.580\linewidth}I{0.170\linewidth}I{0.170\linewidth}@{}}\toprule
{\sffamily\bfseries Position} & {\sffamily\bfseries D} & {\sffamily\bfseries a} \\
\midrule
\rowcolor{faint}
Last private digit at a high merge & \(A_0\) & \(24A_1\) \\
Each low private digit, including natives & \(A_m\) & \(24A_m\) \\
\rowcolor{faint}
Other high private digits & \(A_1\) & \(24A_1\) \\
Each promotion pair & \(A_h\) & \(48A_h\) \\
\bottomrule\end{tabular}\par\endgroup\smallskip
For private digits use the translated leading a bits as the token. After list coding even the prefix modifications satisfy the tolerance by \hyperref[sec:lists-two-changes-and-four-possibilities]{Two changes} since \(3\cdot2^{B-8D}\le\Delta/16\), with greater precision allowed. A private joint requires a token in the top two, hence nearness, as does each flag at its own position. At a special site the second proxy is distinct from the last since every arity diverges. For a pair use \hyperref[sec:promotion-recognizing-costly-stages]{the whole translated leading rank}, which gives the tolerance and nearness for each qualifying pair. On a tick recover the true input and suffix first, applying the tick before retranslation as a \textbf{single} integer, with any carries and wrap.

Use bands \(G\le g<2G\) of absolute cuts g with G dyadic. Positions at \(g=0\) or in bands with \(G<k^{1/3}\) are direct, with no guard, \(B=a\) and zero shift. They are low by \hyperref[sec:geometry-scales-and-order-of-choices]{the threshold}. Else take \[
              z=\min(\lfloor G/2000\rfloor,\lfloor\beta k\rfloor)
                           =\Omega_\beta(G) .
\] Here \(g\le4k\) and \(H(j)\le\min(g,L)\), so \(D\le z\) and \(B\le C_z\lambda+g/100\) for fixed \(C_z\) before \(C_A\). The other full width bound in \hyperref[sec:populations-size-and-access]{Ordered inputs} follows from the cap on z.

Tile coordinates \((g,4rt)\) in a band by squares of side \(\lfloor\eta G\rfloor\), for a sufficiently small positive fixed fraction \(\eta\) depending on \(\beta\). There are boundedly many tiles since \(4rt\le g\). Within each tile and family take the intersection of all site intervals \([g,e_t)\), trimming \(\lceil C_0 k^{1/4}\rceil\) bits at each end for a fixed constant. Allow an empty result. One assignment to this common core defines a domain. The number of remaining bits in the union of the intervals is at most the two endpoint spans plus twice the trim, even for empty core. Thus the log counts of positions and of possible base words restricted to a domain are each at most \(z/16\) eventually, including all polynomial choices of indices. Use time order with public ties, keeping groups contiguous.

\smallhead{guards-low-and-high-positions}{Low and high positions}
A base is a word on the full coordinate span, used by restriction. Only boundedly many bases will be needed in a call, chosen adaptively.

For low private digits test the positions of each base on the tile, all initial without edges. They have \(O(k)\) groups by the scale estimates. Direct positions on boundedly many bases cost at most \[
             O((b+h)(1+k^{1/3}/r)^2)=o(k)
\] even charging them all. In guarded tiles (1) gives \(O(k/\lambda)\) distinct near positions per base and tile, hence \(O(k)\) such positions over all bands.

For the \textbf{last two rows} of the table include all changes to a base in the first and last \(O(d(g,j))\) bits, where \[
                    d(g,j)=r(H(j)/\Phi(g))^{1/4}.
\] The fixed multipliers are set before taking \(C_J\) large. These variants miss the core since \(r(L/J)^{1/4}=o(k^{1/4})\). Test every subset with credit in \([p,p+k]\), all initial. Indeed one position uses \(O(\lambda+d)\) description bits for coordinates, selector and both ends, hence \(O(H(j)\lambda/\Phi(2G))\) since \(H(j)\ge\Phi(g)\). Its credit is \(\Omega(H(j))\). The whole subset uses \(O(k\lambda/\Phi(2G))=O(G/C_J)\) bits, at most \(z/16\) for large \(C_J\), including lengths. This gives at most \(2^{z/4}\) tests with the base, using at most q initials.

Thus for distinct qualifying high positions of these two families on such bases and \textbf{all} their variants, \[
        \sum_{\text{in band }G} H(j)=O(k),\qquad
        \sum H(j)=O(k\lambda) .                                \tag{2}
\] Include early flags at high sites, private joints except at the last high digit, positive tests at unchanged promotion inputs and individual joint receivers, separately in each view. Each uses its own near position up to bounded overlap. Changed translations and ticks have separate charges. Boundedly many isolated sites add \(O((b+h)L)=o(k)\) even with whole stars. These estimates hold for distinct positions. Repeated evaluation needs its own time argument.

\smallhead{guards-last-flags}{Last flags}
We need a different test on the first row. Its small precision permits chains of late flags going to earlier times at a fixed full cut g. Here is the contract for their starting references.

A high reference at cut g, time t and height j uses the restriction of a base to its name, with one right suffix of \(O(d(g,j))\) possible changed bits. Use a span of full columns starting at g of length \(O(H(j))\) bits, at that time, paying also for skips and clipped ends. Assume in each absolute band \[
                     \sum_{\text{starts in }G} H(j)=O(k+G\lambda).
                                                               \tag{3}
\] A column can launch searches on boundedly many words per reference in a bounded neighborhood of that time, with a further individual change of \(O(r)\) rightmost bits. Follow late flags in bounded positive time gaps in that column by restricting the word at earlier rows. Allow a bounded gap to the first flag as well. Count only high full sites. Then there are \(O(k)\) distinct flags in these chains.

Indeed charge the first bounded number of rows of each search directly, through the disappearance of any individual change. They cost \(O(\sum H/r)=O(k)\) since a time step drops \(3r\) bits. The remaining first flag is still within a bounded gap of the indicated start.

For a tile, give the base and a list of references clipped to its columns. Give each entry its column interval, start time, maximal right endpoint and common exceptional suffix at that end, in \(O(\lambda+d)\) bits, allowing bounded extra colors. The individual variants are gone before using the list. Include this word throughout its columns at high full rows of the tile up to its right endpoint, restricting at both ends. For fixed column these rows form an interval, by the two monotone endpoint conditions and the high threshold. Include as initials the bounded neighborhood of the start time and the first bounded number of rows in decreasing time in the interval, covering the allowed gap. Join vertices by every descending restriction edge of the allowed gaps in the same column. The restriction is unique for a given earlier row. All listed words belong to the same domain since the exceptional suffix starts to the right of the trimmed core, even after restriction. A chain first enters the interval at an initial vertex, and successive flags there follow an entirely near path.

Take all well-formed lists of at most \(\lfloor z/16\rfloor\) bits and at most k columns with multiplicity. Together with the base there are at most \(2^{z/4}\) tests, each with \(O(k)\) initials and fewer than \(k^6\) vertices. The actual lists have total description length per tile and base \[
                  O((k+G\lambda)\lambda/\Phi(2G))=O(G).
\] Use (3) in the bounded number of comparable bands a span can meet, and both terms defining \(\Phi\). Column multiplicity sums to \(O(\sum H/r)=O(k)\). Every single entry has \(o(z)\) bits and \(o(k)\) columns. Pack greedily to satisfy both limits. Each closed list except the last uses at least half of one allowance, so boundedly many tests suffice. Now (1) gives \(O(k/\lambda)\) distinct remaining flags per tile and \(O(k)\) in all.

\smallhead{guards-finite-design}{Finite design}
Use one type per tile and family. Removing the core assignment gives identical positions, graph orders and tests on every domain of the type. Enumerate all descriptions just bounded, discarding malformed ones. Use integer powers and outward rounding for description limits. Label the vertices within each test by numbers below \(k^6\). No history recognition is needed. Local positions, edge tables, initial masks and group tables cost at most \(Q^2\operatorname{poly}(k)\) per type, and the vector data \(Q^3\operatorname{poly}(k)\). There are polynomially many types. Keep fixed bit intervals by type, then core ordinal, then local group, and likewise for suffixes. Given a site, extract its core and at most two end strings to use local offsets. Conversely, recover coordinates and end strings from a local ordinal and insert the known core. These are bounded-time operations. Direct positions have ordinary coordinate blocks with offset by name and selector. One header digit per guarded domain uses the same type and core order. The total number is at most the number of positions \(O(N(b+h))\), so its extra log price above the genuine digits sums to \(o(1)\). Distinct leaves suffice by \hyperref[sec:populations-size-and-access]{the same supply count}.

In all, including chunk masks, indices and public predecessor for type starts, each local resource of design time, additional design bits and resident bits is bounded by \(2^{4\beta k+o(k)}\), before the actual word charge in \hyperref[sec:geometry-local-problem]{Geometry}. The host still pays for converting the header digits, building or supplying the logical defaults and obtaining the required inputs. The procedure has no online or setup draws.

\subsection{From residues to a numerical split}\label{ch:division}
We give the local arithmetic that uses the list code. There are two axes. A spatial split descends one merge tree, and a temporal division connects different times at the same absolute cut. On each axis the offset used for predicting a value is already encoded. The errors can therefore follow paths independent of the absolute values on those paths.

\unithead{division-division-with-an-exposed-phase}{Division with an exposed phase}{Division with an exposed phase}
Number f outputs from zero. Use signed floors and nonnegative residues throughout. Write \[
   F_i(X)=\left\lfloor\frac{X+((\eta+i)\bmod f)}{f}\right\rfloor ,
                      \qquad \sum_i F_i(X)=X .
\] For truth X, prediction \(X-e\) and additive offsets \(v_i\), predict \(v_i+F_i(X-e)\) and take actual outputs \(v_i+G_i\).

\begin{itemize}
\item
In an ordinary division take \(G_i=F_i(X)\). Replace an independent genuine f-ary digit d by the phase \(\eta=(d-X)\bmod f\), invertible with \(X\bmod f\). Use the same phase in both evaluations. Since the numerator's remainder at truth is \((d+i)\bmod f\), \[
    F_i(X)=\left\lceil\frac{X-((d+i)\bmod f)}f\right\rceil,\quad
    G_i-F_i(X-e)=\left\lceil\frac{e-((d+i)\bmod f)}f\right\rceil .
                                                               \tag{1}
  \]

\item
At a selected division use public phase zero and \(G_i=F_i(X-e)+[i=c]e\) for one continuing output c. Also allow a prediction ending with no continuing output, taking \(G_i=F_i(X-e)\) for all i. This last case is used only where no sum constraint is needed.

\end{itemize}
For fixed error and genuine digits the output errors are independent of X and the offsets. In (1) each magnitude is at most \(\lceil |e|/f\rceil\). A unit change in e travels to one child with its sign, until stopped, going to the continuing child at a selection. A replacement of d can give a unit per output. Changes of X alone can still require changing the phase.

\unithead{division-spatial-coordinates}{Spatial coordinates}{Spatial coordinates}
Use \hyperref[sec:lists-conditional-law-of-a-split]{the merge notation} at height j, with \(\ell\) children and entering unit \(\pi=\lambda_v M_*\). For each color separately let Y be its parent birth component and \(y_i\) the corresponding child consumptions. Set \[
 X=\lfloor Y/\pi\rfloor,\quad r_i=y_i\bmod\pi,\quad
 C'=\frac{(Y\bmod\pi)-\sum_i r_i}{\pi},\qquad
 T_i=\lfloor y_i/\pi\rfloor-[i=\ell-1]C'.
\] Thus \(\sum T_i=X\). Expose the free \(r_i\)'s in units \(\lambda_v\), omitting only the last child. Their cost is the paid \((\ell-1)\log M_*\) bits per color. Given \(Y\bmod\pi\) recover the last and \(C'\).

Use the division with \(f=\ell\), ordinary except at selected sites with one spatial prediction error \(E_s\) per color. Form zero-sum contrasts \[
     Z_i=\pi(T_i-G_i),\qquad Z_{*,i}=\pi(T_i-F_i(X)),
     \qquad \pi\beta_i=Z_i-Z_{*,i}.
\] Always omit the \textbf{last} child regardless of c. Thus offsets \(Z_i/\pi+[i=\ell-1]C'\) recover the child quotients. In a prediction use these same offsets with the true residues and carry.

At selections require \[
 \pi(4+2|E_s|)\le P^{24}2^{j/2-60\max(A_1(j),A_1(j-4r))}, \tag{2}
\] using \hyperref[sec:guards-domains-on-the-grid]{the two precisions} at this cut, ignoring absent heights. This holds with zero error elsewhere. At low sites \(\pi=P^{15}\) and \(A_1=A_0\). At high sites use \(\pi\le T(j)2^{-H(j)/20}\) from \hyperref[sec:promotion-one-lane-at-a-time]{Promotions}. In free coordinates the left side of (2) bounds \(|\pi\beta_i|\) and \[
  |D_i|=|y_i-Y/\ell-Z_i|=|r_i+\pi G_i-Y/\ell| .
\] Indeed the ordinary division error is below one and the selection can add at most \(2|E_s|\). The omitted coordinate follows by summation, giving the crude bound \(|D_i|\le P^{26}2^{j/2}\) throughout.

\unithead{division-temporal-inputs-and-boundaries}{Temporal inputs and boundaries}{Temporal inputs and boundaries}
At an absolute cut g the full splits of different times are consecutive. From time \(t-1\) to t the receiving word appends its feeding color to the preceding word. For a full predecessor the previous child i's consumed lane of that color is exactly the receiving child's \(I_i\), including any changes at the child cut. Indeed the child index is on \([g-4r,g)\) in both words. Equality \(g=e_{t-1}\) counts as such a link. Use the previous \(Z_i,Z_{*,i}\) on that color as \(X'_i,X'_{*,i}\). Without a link take both equal to \(I_i-\bar I\), possibly fractional.

\begin{itemize}
\item
At time zero use zero. At a truncated root use the \hyperref[sec:terminal-boundary-information]{terminal subsets} even with a final promotion at the preceding time.

\item
At the first full crossing with \(g>e_{t-1}\), let \(\varepsilon=g-e_{t-1}\in\{r,2r,3r\}\). The preceding root was truncated with children at \(g-4r\). The current child digit uv of lengths \(4r-\varepsilon,\varepsilon\), followed by current word w of length \(3r-\varepsilon\), receives exactly the preceding child's consumption lane at u of color vw. This follows by restoring the bits at the child cut before appending the color. All these data come from one truncated split independent of w.

\end{itemize}
Use the centers \(c_i=X'_i/h,\ c_{*,i}=X'_{*,i}/h\) repeated over colors, and \(\gamma=c-c_*\). For the free coordinates this gives \[
 e_i=D_i+(X'_i-I_i+\bar I)/h,\qquad
 e_*=e+\pi\beta-\gamma,\qquad u=Z_*-c_*+e_* .
\] The parenthesis is zero or minus the preceding D on the feeding color. That split has height \(j+4r\), so (2) there includes the current precision. As \(S\ge P^{25}2^{(j-4r)/2}\) and \(2^{4r}=o(P)\), (2) on the two sites yields \[
       \max(\|e_*\|_\infty,\|\pi\beta-\gamma\|_\infty)
                                  \le S2^{-40A_1}
\] even in irregular mode. The starred quantities remove the spatial prediction errors from both sites.

\unithead{division-temporal-blocks}{Temporal blocks}{Temporal blocks}
Write R for the exposure modulus. Use \(B_0=R=P^{20}T(j)\) at low sites and high truncated roots. Their temporal divisions are ordinary. Choose a fixed even integer a with \(r(a-1)>45A\) eventually. Group consecutive high full splits at a cut into blocks with parameters \[
     u=1+((-j/(4r))\bmod a),\quad
     j_0=j-4r(a-u),\qquad B_0=P^{20}T(j_0),\quad
     R=B_0 h^{[u=1]}.
\] Time increases u through the block. Use the nominal ending height \(j_0\) even for a partial block. It is positive since \(ar=O(\lambda)\ll J\). Seed the complete blocks other than the first occupied block.

We have \(\pi\mid B_0\mid R,\ R\le P^{20}T(j)\). Indeed at low sites the entering unit divides \(P^{20}\). At high sites its gap below \(T(j)\) absorbs \(O(ar)\) bits and \(h\le 2^{2r(a-1)}\). Thus \[
  R\le Sk^{-100},\qquad S\ge2^{100A_1},\qquad
  \log((s+\sigma)/\lambda_v)=O(L)
\] by geometry and the spacing estimates. In particular \(\log D_R=O(bhL)=o(k)\) in \hyperref[sec:private-price-and-releases]{the header price}. Observe that \textbf{every} period, even at a low site, is between \(T(j)k^{-O(1)}\) and \(T(j)k^{O(1)}\).

For each free child i divide \[
       \chi=\lfloor X'_i/B_0\rfloor
\] among the h colors. Use ordinary division except at the end of a seeded block, where the prediction ends with no continuing index. Set \[
       H_{i,c}=B_0 G_c,\qquad \pi q=Z-H,\qquad
       v_c=\lfloor\pi q_{i,c}/B_0\rfloor .
\] Thus the true output with offset \(v_c\) is the next \(\chi\) along that color within a block. At a seeded entrance predict \(\chi\) by dividing by \(B_0\) and flooring an estimate of the preceding \(Z_i\) in the feeding color.

Specifically use the estimates of \hyperref[sec:evaluation-observations]{Observations}, multiples of the birth spacing. For child consumptions on one color use \[
                    \widehat y_i-\ell^{-1}\sum_l\widehat y_l
                                                               \tag{3}
\] as the Z estimate, with hats denoting forecasts at child birth. This is within \(5P^{61}2^{j/2}\) by the displacement and D bounds. Thus at a seeded entrance the initial error of \(\chi\) is at most \(1+10P^{41}2^{2ra}\le h^{a-1}\). By (1) it reaches the ending with magnitude at most one. There \(H_{i,c}=B_0F_c(\widetilde\chi)\) with predicted \(\widetilde\chi\) and public phase zero. Hence prediction and \(\pi q\) give Z at that ending. Even including rounding of a fractional boundary and any ending error, \[
                        \|H-c\|_\infty\le3B_0\le S2^{-40A_0}
\] with c here the center vector. This verifies the numerical inequalities for \hyperref[ch:lists]{regular lists}.

At positions one and two a preceding full split is high if present and has period divisible by \(hR\). Its period is respectively \(2^{2ra}B_0\) or \(hB_0\). Thus its raw exposure, or the actual boundary, supplies \(X'\bmod hR\). Adding \(hR\) to \(X'\) adds R to both the center and H, preserving an ordinary phase. Select spatially only at position one with \(j\ge2\Phi(g)\) and \(e_t-g\ge12ar\). Take as special sites precisely these and their immediate consumers. They have positions one and two, an incoming full link or zero and ordinary temporal division. Off these sites \(\beta=\gamma=0\). Therefore at a special site a bounded raw read supplies c and H up to common R translations. Elsewhere an unflagged calculation needs only \(H\bmod R\), zero when \(R=B_0\).

\unithead{division-what-the-inverse-reads}{What the inverse reads}{What the inverse reads}
Use \hyperref[sec:pressure-the-supply-from-rare-labels]{the test for regularity} and the stored status. On a regular site read exposure and slot from the header and both proxy prefixes from the translated leading groups. Always allow the phases and the free residues. At an irregular merge also store the following from installation, in its mode record. This includes a new irregular installation. \[
 \begin{array}{c|c|c}
 \text{quantity}&\text{physical modulus}&\text{unit}\\ \hline
 y_i\ \text{all}&\lambda_v 2^{128L}&\lambda_v\\
 Z_i,\ \pi q_i\ \text{free}&T(j)2^{110L}&\pi
 \end{array}
\] These cost \(O(bhL)=o(k)\) bits besides status and supplement. The second modulus includes R. Thus every site supplies exposure alone without any split inverse.

At a regular site use the following requests in \hyperref[sec:lists-information-used]{the order of the list code}.

\begin{itemize}
\item
Without flags get the final list by the raw rule above.

\item
A late flag requires the true preceding Z or actual boundary and H, including the prediction at any seeded ending.

\item
An early flag may require Y at birth, its spatial prediction, and the preceding numerical split or boundary including child inputs and any preceding correction. From Y and the residues obtain the carry. In particular \(D_i=r_i+\pi G_i-Y/\ell\), on each free coordinate, is now available without the current \(T_i\). Both corrections, \(e_*\) and parent count and projection follow before that quotient. At an ending obtain H from the earlier predicted shares, using only earlier offsets in this block.

\end{itemize}
This yields \(\pi q\). To obtain Z add H. Follow links back to a boundary or the end of a seeded block. At such an ending predict from (3), earlier phases and earlier \(\pi q\)'s in the block. At high full cuts there are at most two consecutive unseeded blocks. Thus a start or reached flag requires boundedly many rows plus fresh flag dependencies. At a fixed g all these temporal dependencies use earlier times. Spatial ones at early flags use strictly higher cuts. At a strict crossing use the one truncated split with terminal input. It has ordinary spatial division and temporal boundary, and no promotion at that root.

At a full private call open the child consumptions on the site and at its preceding input, with the needed predictions even without flags. The extra companion for a link needs numerical data only, with no independent companion on \textbf{its} behalf. Test all actual modes and radices, undo both list assignments when regular and use the direct header and any supplement otherwise. The recovered proxies and rank open \hyperref[sec:private-access-and-replacement]{the private product}. Reading a consumed label at one private coordinate does not require the enclosing body's outgoing label. Its generator does require the birth label in addition to the quotient. Request any such label through its own post position and promotion inverse.

At a promotion, unchanging receiver vectors use their consumed values. For a purely numerical request with all moves excluded by the entering pair tests, or for just a lane with its negative test, recover the corresponding birth component by adding its signed lift to the stationary output. At a positive test requiring inversion, or to recover a label or true pair, obtain the center post label, post vector, lifts and feeding input. The last uses the corresponding preceding consumption lane or completed subset, zero initially. At a link there is no simultaneous preceding promotion. Traverse with the named and joint receivers as in \hyperref[sec:promotion-traversal-and-changed-receivers]{Promotions}. In a numerical search charge actual joints and opened receivers. No receiver needs a further promotion inverse at this same cut on account of its vector.

On a \textbf{repeat} of a solved high request with zero forecasts or (3) separately supplied, keep two bits per regular slot required on the following bounded footprint. Ignore flag-induced prerequisites only for this repeat. For a full column use the ordinary links to a boundary or seeded ending, including earlier offsets of that block if an ending was used. From the unchanged slot and raw information, select the true final class by \hyperref[sec:lists-two-changes-and-four-possibilities]{the four possibilities} remembered when actually solved. Stop at direct Z when available at an irregular split and include any required boundary truncation. This takes a bounded number of selectors and local calls. A fresh solution must still obtain the correct selectors and any earlier true dependencies.

\unithead{division-physical-precision}{Physical precision}{Physical precision}
Use precision d for the physical modulus \(T(j)2^{dL}\). The integer lanes in a bounded neighborhood of heights \(j+O(ar)\) are multiples of \(2^{\max(0,\lfloor j/2\rfloor-6L)}\) by \hyperref[sec:pressure-incidences-and-spacing]{spacing}. Use this common unit with further dyadic denominators for averages and projections. Each quantity at fixed precision has \(O(L)\) bits. Division by \(\pi\) or \(B_0\) with the true remainder, followed by multiplication back to physical units, costs no precision. A share loses the log of its arity. This holds for negative inputs as well, by the translation law in (1) or its fixed-error counterpart. A bounded number of changes of height by \(O(ar)\) costs \(O(ar)=o(L)\) bits.

\begin{itemize}
\item
Precision 8 suffices for centering local differences. At a regular site the count deviations and projected components at the actual birth and consumption are bounded by \(T(j)2^{o(L)}\) by lightness and displacement. The same bound holds for the \(D_i\), both spatial corrections, \(\gamma,c-H\), the physical selection error \(\pi E_s\) and the temporal prediction errors after multiplying by \(B_0\). Thus centered residues recover these signed quantities exactly. Together with the exposures and reduced centers this gives the list inputs, even when varying the representatives. A late flag only requires \(c-H\) and residues for that step. For actual tests, including irregular sites, use the mark rule in \hyperref[sec:evaluation-observations]{Observations}. In particular the true I uses the corresponding \emph{consumptions}. Keep a full residue for any value used to refresh.

\item
Require the forecasts used for (3) modulo \(2^{144L}\) in their own birth units. Refresh a birth or consumption from precision 8 to 140 by centering against this forecast and adding back the signed difference. This works by the spacing and displacement bounds. A later need for the entire birth-unit residue uses the original forecast and this difference. Refresh Z to 130 by (3). For both refreshes the absolute physical errors are below \(T(j)2^L\), allowing also the height difference in (3).

\item
Cache high Z at precision 90. Boundaries have at least 100 by \hyperref[sec:terminal-boundary-information]{the terminal code} and the refreshes. For H use the preceding cached Z or the seeded prediction starting at precision 130 with \(\pi q\) exact or at precision 110. The loss is \(O(ar)\) bits. This gives Z at precision 88 before the next refresh. For spatial predictions a longer path will use its own precision argument.

\item
On the low grid restrict to a bounded number of base words. Take the high exits up and to earlier times, including truncated and boundary cases, with Z and child data modulo at least \(2^{40L}\). Both kinds of first exit have ordinary spatial divisions. Prerequisites within the grid increase j by \(4r\) and only restrict the word. They never require selection, promotion or a seeded ending. Here \(j=O(\sqrt{k\lambda})=o(L)\) by \hyperref[sec:geometry-scales-and-order-of-choices]{the exit estimates}. Even reserving \(100\log P\) bits per possible step from the greatest such height for all divisions and scales costs \(o(L)\) bits. One can therefore use a common modulus at each low height, always above \(2^{10L}\), without individual forecast calls. Take the same grid for flags, companions and cancellations. On each base it has \(O(k)\) sites.

\end{itemize}
These arguments require packed groups of \(O(bhL)\) bits per split. Tabulate their arithmetic, including whole child arrays, masks and projections onto feeding colors. This costs \(2^{O(bhL)}=2^{o(k)}\) local work and bits for design and takes bounded local time per group. The long slot, labels, individual ranks and joint traversals have the separate charges specified in their respective codes. No long absolute word is used as a table index here.

Under \hyperref[sec:pressure-return-to-small-support]{small support} one may use zero forecasts. Every lane is then bounded in magnitude by \(T(j)k^{O(1)}\) at that height by the birth bound and displacement. So are Z and all temporal inputs by the formulas above. Since \(B_0\) is within a polynomial factor of \(T(j)\), both \(\lfloor Z/B_0\rfloor\) and \(\lfloor\pi q/B_0\rfloor\) have \(O(\lambda)\) signed bits per component. They share a residue given by the exposure. More generally the short local data above cost \(O(bh(\lambda+H(j)))\) bits per split under this hypothesis, by taking absolute values with signs at \(j<L\), where even the dyadic denominators need only \(O(\lambda)\) bits. This observation concerns representations, without giving access to any first solution.

\unithead{division-installation}{Installation}{Installation}
For a full edit obtain the full old data even at an incidence with cancellation. Make an additional pass over \emph{all} children at both the current and feeding split, refreshing their true consumptions to precision at least 130 at the present height. Include boundary inputs, using the truncated children at strict crossings and terminal subsets at truncations. Add the signed increments on both sides. Compute Y, Z, residues, carry, phases and spatial corrections at both splits. To form the preceding Z needs no earlier temporal data. Hence form \(X'\), then H at the new quotient with the signed error at a seeded ending. Use the updated errors for any changed paths and the old errors by centering elsewhere. No prediction through a whole block at this increased precision is required. Total loss is \(O(ar)\) bits, leaving both rows of the irregular record available since \(\lambda_v\le T(j)\). Write them even on entering irregular mode. In regular mode install the actual rank. Use both images for the numerical tests, private products and guard updates.

A smaller edit applies with physical data, genuine inputs, labels, translations and modes fixed. With the starred data fixed, only the closing list assignment can change, besides explicit corrections, exposures and phases.

\begin{itemize}
\item
A spatial change at a selection keeps \(\gamma=0\) and H fixed there and changes Z by \(\Delta(\pi\beta)\). At the consumer keep \(\beta=0\) and Z fixed, changing \(\gamma\) by the corresponding correction divided by h. Both temporal divisions are ordinary. Recover their old inputs modulo \(hR\) from previous exposures or the zero boundary. Obtain the consumer's genuine phase digit, then its new phase. A common translation of the two inputs by \(hR\) adds R to their centers and shifts, so \(\Delta H\) is exact. Here \textquotedblleft{}two inputs\textquotedblright{} means before and after the change at the same site. Starred inputs stay fixed by their definitions. No temporal path starts from this edit, since neither entrance data nor genuine digits change.

\item
For a changed prediction at a seeded ending, obtain \(X'\bmod hB_0\) from the error path, even when raw exposure alone would not supply it. This and both errors determine \(\Delta H\) and the correspondence since \(R=B_0\).

\end{itemize}
In regular mode use \hyperref[sec:lists-two-changes-and-four-possibilities]{both closing assignments} with the first left intact, including when flagged. In direct mode add \(\Delta Z,\Delta Z-\Delta H\) to the two contrast rows. Neither edit by itself needs sibling forecasts or private labels. Use a full edit at coincident incidences, notices and changes of labels or genuine inputs. On supplied data the smaller edit takes bounded work per site and affected color, including all pre-reads and merged writes at true widths. Charge visits, guards, forecasts and rank jobs separately.

\subsection{Bounding a search by the words that continue it}\label{ch:paths}
A true vector can be expensive to find. Even a single request might need every higher split in the tree. We will follow the indicated word upwards until a prediction can be made exact in all colors. Arrange the exceptional words so that a whole collection of requests needs few different continuations. In addition, we arrange that a single bit can replace a whole vector when repeating a long continuation under small support.

\unithead{paths-where-to-select}{Where to select}{Where to select}
Use \hyperref[sec:geometry-scales-and-order-of-choices]{the grid}. Partition heights \(j\ge2J\) into bands \([B,\min(2B,L))\) for \(B=2^{i+1}J<L,\ i\ge0\) and \([L,\infty)\) with \(B=L\). In each band partition \emph{absolute} cuts starting at zero at multiples of \[
      s=4r\lfloor B/(4096r)\rfloor .
\] At time t keep a closed interval \([g_-,g_-+s]\) only if it lies in the band and tree, has bottom height at least \(2\Phi(g_-)\) and contains no promotion of that time, even at the two endpoints. Use its full splits at cuts \(g_-+s,\ldots,g_-+4r\) downwards, all with common unit \(\pi\). The bottom \(l=4r\lfloor s/(32r)\rfloor\) bits are the ending, all the others the preparation.

For a sufficiently large fixed \(C_1\), let \[
  K_B=\lceil C_1r(B/J)^{1/4}\rceil,\qquad
  q=\left\lceil(\lambda+K_B)/(4r)\right\rceil .
\] Within the ending use position one of the \hyperref[sec:division-temporal-blocks]{temporal blocks}, hence \(g/(4r)\equiv t\bmod a\), to select q splits in increasing order of cut, the first q with this residue. There are enough since \(ar=O(\lambda)\) and \(K_B+\lambda=o(s)\) uniformly. In particular the positions used are identical for t in one class modulo a.

\begin{itemize}
\item
At the first \(q-1\) selections take as continuing directions in \textbf{every} color the \(4r\)-bit digits of t on \(\lambda\) bits followed by the last \(K_B-4r\) bits of the word, padding the final digit. The time fits since \(T\le k\) eventually.

\item
At the last selection use the \textbf{color number} as continuing child, distinct in the h lanes since \(h<b\). This selection will be ignored in the search test.

\end{itemize}
These rules use only bits to the right of the ending since the preparation has room for the suffix. They also give the required margin \(e_t-g\ge12ar\). Use public phase zero there and ordinary spatial divisions everywhere else, including all truncated splits. Every selection has its consumer at the same cut, position two, since \(j\ge2\Phi(g)\gg4r\) leaves a next time. Sum conservation and the error rule in \hyperref[sec:division-division-with-an-exposed-phase]{Division} are per color, independent of the directions of other colors.

\unithead{paths-finding-a-true-vector}{Finding a true vector}{Finding a true vector}
Let the interval's top and bottom heights be \(j_T=j_b+s\) and \(j_b\). Start a prediction by \(\lfloor\widehat Y/\pi\rfloor\) at the top for each birth lane with the accuracy required in \hyperref[sec:evaluation-observations]{Observations}. Use the actual Z, residues, carry and exposed phases in every predicted step. Receivers do not change the outgoing vector. On a selected split the prediction adds just \(F_i(\widetilde X)\) to the offset, where \(\widetilde X\) is the predicted quotient. It does not need its own error. With ordinary contraction throughout the preparation and no expansion later, the actual error in quotient units at any selection satisfies \[
  \pi(4+2|E_s|)\le8\pi+
           2P^{61}2^{j_T/2-(s-l)}
       \le8\pi+2P^{61}2^{j_b/2-3s/8}.
\] This proves (2) of \hyperref[sec:division-spatial-coordinates]{Spatial coordinates} since \(\pi\le T(j)2^{-H(j)/20}\), \(s\ge B/1100,\ H(j)\le2B,\ B\gg\lambda\) in the interval. There is no need to know temporal forecasts for this estimate.

For a requested true segment look upwards along its word at successive \textbf{whole} kept intervals above the part needing truth. Compare the actual child numbers with the first \(q-1\) continuing directions. If some one differs, use the highest such miss. Prediction from the top gives the exact child in every color there, even if it previously passed the distinct directions. Continue from this child by true division and the \hyperref[sec:division-what-the-inverse-reads]{promotion inverse}. Keep the prediction too when using more selections inside this interval. For a later interval start its own prediction, including the preparation even if only part of that interval was requested. If the tests all match, share the search for the true consumption at the bottom, before splitting at that bottom. At a root reached without a miss use its true data and any requisite promotion inverse. A request only for a prediction inside a particular interval uses just the strictly higher splits through its top.

Get the true low residues even along a prediction by looking up to the next promotion or root. At a promotion the signed lifts give birth lanes modulo \(\pi\) since the new spacing is divisible by it. At an unpromoted root use the terminal residues. On the way down the free residues give the last by subtraction and hence the carry. Only the chosen child residue must continue. This needs one pass per gap, without any true Z in the lookahead and without labels. At a promotion crossed in true descent use its actual inverse separately.

Use \hyperref[sec:division-physical-precision]{physical precision} at least 80 initially, with Z at 90. The division loss of \(4r\) bits per full step, even over an interval of s bits, with the change of scale, leaves at least 70 in both true and predicted descents. The forecast and true residues give signed errors by centering. Refresh true lanes between intervals, within long uncovered stretches and at promotion inverses as needed, for instance before every true split with grouped estimates available. Predictions never cross a promotion. In the small-support case use exact small values and zero forecasts.

\unithead{paths-sharing-continuations}{Sharing continuations}{Sharing continuations}
Use a reference as in \hyperref[sec:guards-last-flags]{Last flags}, with the same charge \[
       \sum_{G\le g<2G} H(j)=O(k+G\lambda)                 \tag{1}
\] for its starts. It can be a point or a span of \(O(H(j))\) bits of full cuts at one time. Include skips and clipped ends in the charge. Take the restriction of one of boundedly many base words with one varying right suffix of length \(O(d(g,j))=O(r(H(j)/\Phi(g))^{1/4})\). There is no varying left part. Boundedly many independent isolated requests can use their own bases. Take \(C_1\) above sufficiently large for these bounds, including the fixed extra colors of nearby requests.

From a high start it costs \(O(H(j))\) bits to reach the first whole decision interval or root above the segment. Indeed \(\Phi\) is nonincreasing. Below L the bottom test is automatic by the next whole band beginning at height at least \(2j\). Each whole band has many grid intervals. There are boundedly many promotions in it by \hyperref[sec:pressure-incidences-and-spacing]{spacing} and each removes at most two intervals. In the final band eligibility holds on reaching L eventually and scheduled heights are over a hundred intervals apart. A band clipped at L or at the root only changes the constant. The same proof bounds the distance between decisions at the earlier scale. Each trip crosses boundedly many promotions and comparable bands. Likewise for residue lookahead, since after eligibility at most two scheduled advances are needed from the next scheduled height. Interval preparations added at a partially used end have the same bounds.

Pay this much at each start and again at each \emph{different} matching interval with its actual time and word from the interval bottom upwards. This is sufficient by sharing the bottom vector once computed, paying individually for distinct lower parts. At a match the tested digits come from the base since they lie wholly below all allowed suffix changes. At fixed absolute interval, base and time class they determine t and the full variable suffix, thus the actual word from the bottom. This is a count on the final family of requests, even when discovered adaptively. Index continuations by actual restriction, interval and time, without needing the counting base. Shared requests may refer to a common unfinished computation with dependencies strictly higher on the word. A scheduling and storage proof is still required to use the count.

For one height band with \(B\le2G\) there are only \(O(1+G/B)\) possible absolute intervals with bottoms in the absolute band G. Each costs \(O(B)\) bits with all its matches. Thus the matches add \(O(G\lambda)\) in that band, \(O(k)\) globally per height band. Extensions of length \(O(H(j))\) meet only boundedly many neighboring absolute bands, since \(H(j)\le g\) and a preparation extends below by at most a small fraction of g. On those extensions the height and suffix scales remain comparable. Hence (1) persists and the sum of all charges is \(O(k\lambda)\). Dividing by \(J=\Theta(\lambda^2)\) for starts and by \(4r=\Theta(\lambda)\) for individual steps gives \[
       O(k/\lambda)\ \text{starts and promotion encounters},
                  \qquad O(k)\ \text{elementary splits}.
\] These are spatial counts. Individual column searches, flags, automatic restarts, grouped estimate walks and label visits must meet their separate conditions.

\unithead{paths-a-parity-for-a-solved-gap}{A parity for a solved gap}{A parity for a solved gap}
Assume \hyperref[sec:pressure-return-to-small-support]{small support} and zero forecasts. In a previously solved true descent take consecutive promotions on the word at heights \(j_0<j_1\). Ask for the vector \textbf{after} promoting at the lower site. Supply raw residues, phases, the upper signed lift and the already solved Z stream along the descent. They may all require real reads. In addition we will need just one bit from the original solution.

Write \(H_i=H(j_i),\ \Delta=j_1-j_0\) and use the common division unit \(\pi\) produced at the lower promotion. Then \[
    3H_1/4\le\Delta\le3H_0,\qquad
    \pi\ge T(j_0)2^{-H_0/8}
\] by the two scheduled advances. Any kept interval with a split in the gap lies strictly inside it. There is at least one. The first \(H_0\) bits above the lower promotion satisfy the height test and cross at most one band boundary in the interior, counting the cut at L. In a piece of length at least \(H_0/2\) the grid length is at most \(2H_0/1024\), leaving room for a whole interval strictly inside.

At the upper split take the true low residues from its signed lift. In each lane start a fictitious quotient at \[
                  -\lceil k^{C'} T(j_1)/\pi\rceil ,
\] choosing a fixed power large enough to lie below any true quotient by the small-support bound. Descend with the true low parts, Z, offsets and ordinary phases. At selections use the genuine predicted argument \(\widetilde X\) from the interval top computed by a parallel recurrence with zero forecast. For fictitious input \(X'\) take the share \[
        F_i(\widetilde X)+[i=c](X'-\widetilde X).
\] The carry and residues remain correct in both calculations. No list inverse is requested on a fictitious vector.

A true minus fictitious quotient difference E stays nonnegative. It becomes at most \(\lceil E/b\rceil\) at an ordinary split by using the same exposed phase. At a selection it stays E or vanishes. At most \(\Delta/8\) bits are selected since all endings together occupy at most this much. By iterating ceilings, at the bottom \[
  0\le E\le
  \left\lceil k^{O(1)}2^{\Delta/2+H_0/8-7\Delta/8}\right\rceil
  \le1
\] since \(H_0\le H_1\), \(\Delta\ge3H_1/4\) and \(H_1\gg\log k\). At the distinct digit of one whole interval, say the lowest, at most one lane continues on this word. All others become and remain exact. Save the true bottom quotient parity of this one possible lane in the first solution, zero if absent. Its identity is public given the word and geometry. On replay add one to its fictitious bottom quotient just when its parity disagrees. The result is exact. All intermediate values in division units have \(O(H_1+\lambda)\) signed bits per lane by the spacing and growth bounds. The true low residues have the same short width in birth units. A gap therefore takes \(O(\lambda+\Delta/r)\) work including an \(O(\lambda)\) allowance for access to the signed lift. Use polynomial in k public geometry and the short tables of \hyperref[sec:division-physical-precision]{Physical precision}.

For a repeat at a specified high cut on a solved route use the lowest two promotions above the desired cut in the true descent, counting a wanted post vector as the lower end if applicable. Recover this post by the parity method, undoing the known move and lift if necessary before descending further. With fewer promotions, start at the root or original common miss with the actual lookahead and any one intervening promotion inverse. For each needed prediction use its interval top just as in the original route. A pure prediction requires only this latter method. The route decisions and end of the true part are supplied or determined by the same geometric tests. By the distance estimates this takes only \(O(\lambda+H(j)/r)=O(H(j)/r)\) work at a charged restart given the stated services. Thus \(O(k/\lambda)\) bits suffice for the parities on (1). This gives neither a free repeat at every interior position nor a supply of Z, movement data or route information for an unsolicited restart.

\subsection{Propagating a change}\label{ch:errors}
A change in a true input may change many phases. The error of a prediction, in contrast, depends only on the entering error and the genuine digits. Follow its unit changes. This separates a change to a numerical argument from one to the coordinates in which that argument is stored.

\unithead{errors-lines-and-their-tests}{Lines and their tests}{Lines and their tests}
Use \hyperref[sec:pressure-incidences-and-spacing]{the incidence rule}. Fix a time t and a color. From a native or a vector just after promotion follow its component up to \textbf{birth} at the next promotion, or to completion if earlier. Call this a line, of scale \(D_t\) from a native and \(H(j)\) from a promotion at height j. Intermediate receiver stages do not change this component.

Given its start, the following uses of a line in promotions can all be tested geometrically, even for a tentative change.

\begin{itemize}
\item
Test the next sender and its lift.

\item
For use in a receiver vector test the sender at \(t-1\), deleting the last color.

\item
For use in the incoming term of a sender at \(t+1\) append the line's color, keeping the surviving bits. At each cut just one subset uses this component, with at most one further full cut in the extra \(3r\) bits after completion. For the receiver input of a promotion the paired output of the center is used already at that promotion.

\end{itemize}
Use birth for birth and the consumed lane for a consumption at root equality, and actual completed subsets at crossings. A star at j uses data at \(j,j\pm4r\) from natives or strictly earlier promoting heights by \hyperref[sec:promotion-one-lane-at-a-time]{the spacing argument}. This includes the input traced from a completed root. Thus a line starting at a promotion can trigger only higher tests. Each spans a number of bits at most a constant times its scale and meets boundedly many such tests at comparable scales. Indeed neighboring times begin at comparable thresholds and only one intermediate scheduled height lies between two own promotions.

Assume the following input bounds, to be proved for the numerical updates.

\begin{enumerate}
\item
At most three directed signed unit paths on raw lanes use boundedly many bases, including stops and cancellations. Every changed promoted post component obeys the suffix and charge bounds of \hyperref[sec:paths-sharing-continuations]{Sharing continuations} as a start, counting changes from lifts or moves alone as well. Its change has magnitude at most \(2+2M\) in the produced units \(p_v\).

\item
Only one genuine exterior digit may change. In particular at most one genuine ordinary spatial \textbf{or} temporal digit is replaced. Use forecasts satisfying \hyperref[sec:evaluation-observations]{Observations}. At most one lane forecast changes and the correction is at most the producing division unit at that birth. Include its old forecast, true residue and announced increment.

\item
Use full jobs for lines, incident changes to physical data, marks as needed, assignments, translations, labels, digits and independent notices at their actual costs. Other than the lines, these jobs must supply their own visit charges. Apply the old \hyperref[sec:division-what-the-inverse-reads]{inverse} at full jobs with the preceding numerical companion, even on cancellation. A spatial digit replacement also gets a full job at its direct temporal consumer where present. Obtain both true and proposed physical changes in the following sense. Add genuine signed increments at the actual coordinates, coalescing all contributions and keeping the incidence even when the net is zero.

\end{enumerate}
For each actual changed line include the \textbf{whole} receiving span at \(t+1\) for the change through I and all needed earlier companions. This adds only neighboring spans with one extra color or a restriction. A changed boundary mean can affect every free index in a packed group together, but no boundary is seeded. Take the actual \hyperref[sec:division-temporal-inputs-and-boundaries]{truncated children} and terminal subsets. The ends differ by \(3r\), so there is at most one strict full crossing per time.

Hence the high spans keep the reference bounds, using \hyperref[sec:geometry-scales-and-order-of-choices]{the sum of native scales}. Low uses lie on the actual bases through their stops. Thus \(O(k/\lambda)\) lines give \(O(k)\) scalar steps even with multiplicity. Every changed birth lane is on such a step, and changing a displacement requires a changed input or post lane, so fewer than \(k^3\) displacements change.

For birth spacing p and producing division unit U choose \(D=4\lceil C_D\lambda/4\rceil\), taking \(C_A\) sufficiently large after \(C_D\). Then \[
 T(j)2^{-4L}\le p,\quad p\mid U,\qquad
       2^D\le U/p,\quad U\le P^{20}T(j),\quad
                   |\Delta Y|\le U2^{-D}.                    \tag{1}
\] Before the first promotion use \(p=1,\ U=P^{15}\) and at most three raw units. Afterwards add at most \(O(k)\) post differences on the last producing scale, where \(U=pM_*\) and \(M_*/M\gg k2^D\) by \hyperref[sec:promotion-one-lane-at-a-time]{the promotion parameters}. The same step bound holds for post changes on the scale used by a split receiving them. These verifications use no forecast accuracy or prediction decisions.

\unithead{errors-following-unit-changes}{Following unit changes}{Following unit changes}
At either kind of prediction, restore the old true arguments, errors and exposed phases where needed. This gives genuine digits on ordinary divisions. Use \hyperref[sec:division-division-with-an-exposed-phase]{the error rule} on changed entrance units at the old digits. A change of one error by one gives one signed unit along one path until stopped. At an ordinary digit replacement include the prefix from its prediction entrance and allow at most the arity in extra output paths. For a digit outside a prediction use only its required full jobs.

This rule includes collisions. At a fixed input add earlier accumulated changes to its old error before processing the next unit. Apply any genuine change last with its resulting input error. Telescoping gives the endpoint differences, or one can group by depth and coalesce before sending net changes. The number of branches is bounded by the sum for the individual units. Keep visits on cancellation. There is no need to evaluate a list or store a rank for an intermediate state. Take old fields before adding the physical increments, and use just the two genuine endpoints when installing.

\smallhead{errors-spatial-paths}{Spatial paths}
A line meets boundedly many kept interval tops, by their length and the spacing between promotions. At a changing top take the differences of floors \[
       \lfloor Y/\pi\rfloor-\lfloor\widehat Y/\pi\rfloor
\] in every lane. The physical error is bounded by \(P^{61}2^{j_T/2}+\pi\). The old true and estimated inputs up to a common translation therefore give the exact error at both endpoints using (1) and \hyperref[sec:division-physical-precision]{physical precision}. A changing lane gives at most one unit of error change, and the forecast correction at most one more. Use isolated openings at the correction and the top for a genuine replacement when needed. The b possible extra paths and prefix there cost \(O(bL)=o(k)\) bits of route length.

The path of a unit may leave all the base words on the \textbf{left}. It needs no new spatial search or temporal inverse. In fact throughout a kept interval \[
       \log(R/\pi)\ge H(j)/20-O(ar)\ge s,
\] by \hyperref[sec:division-temporal-blocks]{the period and unit bounds}. Start with Y modulo \(\pi2^s\). With p bits remaining get \(Z_i/\pi\bmod 2^p\) from raw exposures, restoring the last child by summation. The parent residue and free residues give the true carry. At an ordinary split the parent quotient modulo \(2^p\) with the phase recovers the genuine digit, since \(p\ge4r\). At a selection take the signed incoming error. These data give children modulo \(\pi2^{p-4r}\) in both cases, and the correction \(\pi\beta\) exactly by translation by b of the quotient. Carry the stationary errors of \textbf{all} lanes on the chosen path, using their own continuing directions including at the distinct digit. Only an affected lane launches a path. This uses bounded packed work per step and per emitted index since all residues, errors and phase data have total width \(O(bhL)\).

At a selection the change in Z due just to this error is \(\Delta(\pi\beta)\). At its position-two consumer take the induced change in \(\gamma\). With unchanged physical data these are the smaller edits in \hyperref[sec:division-installation]{Installation}. Use the old preceding exposure or zero at the selection, and at the consumer the exposure of the selection, applying the correction in the feeding color. This includes all changes even when many lanes arrive. There is no further change in Z from this cause. A purely physical argument change at fixed genuine digits has no downstream error effect except through a prediction entrance. It still requires recomputing the phase. Full coincidences have full jobs, including an affected site's changed modes and independent translations.

Each path stays in one color with its consumer at the next time, so the exceptional left bits occupy only the current interval and the right variation adds at most one color. Raw accesses to the relevant leading groups are unconditional. No bound on near positions with arbitrary left changes is invoked. Summing the interval scales, including the exceptions, gives \(O(k\lambda)\) bits, hence \(O(k/\lambda)\) starts and \(O(k)\) steps.

\smallhead{errors-temporal-paths}{Temporal paths}
A seeded entrance is fed by position a of a preceding full block or part of one. This split is spatially ordinary, so form its true old and proposed Z before any change to temporal predictions. Neither a spatial error alone nor the phase chosen in a temporal division can change these Z. Write \(\pi_{\rm prev}\) for the supplying unit. At each free index by (1) a child and a parent quotient change by at most one. At fixed genuine digit a unit change to the parent changes only one share, by the ordinary formula using that same digit and \textbf{recomputed} phase. A digit replacement can change all b shares by at most one each. There is no last carry on free indices. Hence \[
  |\Delta Z_i|\le3\pi_{\rm prev},\qquad
         \pi_{\rm prev}/B_0\le 2^{-D-2}
\] since the supplying height exceeds the nominal block minimum by \(4ra\), and \(J/\lambda\to\infty\). Take old low residues with these signed increments to form changes of floors before reduction. Each changed true index gives at most one entrance unit.

Charge these starts to the changed child and, for a parent share, to one contributing child in that color even if the index of that share differs. This is bounded work per start or contributing column per line, using packed masks to enumerate the actual changes. Each index has one consumer. A genuine spatial replacement can add b branches at an isolated column. A correction of a forecast used in (3) of \hyperref[sec:division-temporal-blocks]{Temporal blocks} affects at most one sibling group in one color. The birth step of the correction is at most \(\pi_{\rm prev}\), equal to the relevant producing unit without a promotion and smaller at a promoting child by the increase of unit. Subtracting the sibling average changes each predicted input by at most this much, so add at most b more error units.

A genuine temporal replacement adds a prefix and at most h extra branches. For each unit take numerical demands, with earlier Z and the block calculation of \hyperref[sec:division-what-the-inverse-reads]{the inverse}. Compute old and proposed prediction errors, using the true phases and true inputs modulo the required periods. True old errors follow by centering against the predictions since even the initial quotient error is polynomial in k. All arguments whose phases or shifts can change at unchanged error through true data changes were included on the receiving lines or independent full jobs. At a seeded ending take \(X'\bmod hB_0\) from these numerical demands and the two error vectors. Use the smaller edit if no full job intervenes. There is no outgoing error from the ending.

A path costs \(O(a)=O(1)\) visits at one cut and appends at most \(3ar\) bits. For ordinary starts charge these visits to the original column of the line, with bounded multiplicity. Process them at that column before advancing the span, even when the appended bits depend on the observations. The \(O(b+h)\) extra branches at isolated columns cost \(O((b+h)a^2)\) visits through erasure of their individual suffixes in backward searches. Even \(O(\lambda)\) work per such visit fits. Earlier continuations then agree with the base at boundedly many possible times. Each \emph{spatial} restart still has its own charge, with only \(O(ar)\) further right bits. Thus the ordinary and isolated searches are of the kinds allowed by \hyperref[sec:guards-last-flags]{Last flags} after accounting for the indicated initial visits.

\unithead{errors-scope-of-the-work-bound}{Scope of the work bound}{Scope of the work bound}
Given the boundary, guard and forecast services and the stated full inputs, the propagation uses \(O(k)\) elementary steps on the actual sites in one edit. Here a step permits one packed local calculation at the stated width and a bounded number of field accesses. This counts automatic pieces only as specified. It still needs the proofs of the input bounds, of the total observations including flags and promotion inverses, and of the program that accesses, coalesces and installs the data. In particular a path \emph{length} bound is not an allowance for storing a long record at each step. In both regimes use the actual endpoints for all rank conversions and the true increments for all openings including on coincidence. On the small side with zero forecasts there is no forecast correction. All pure spatial paths there still need their entering error, and all pure temporal paths their actual earlier input.

\subsection{Three tools for work inside an edit}\label{ch:work}
Some parts of the algorithm can afford \(O(k)\) temporary \textbf{bits}, others \(O(k)\) temporary \textbf{words}. The two services below have different roles. Both start fresh inside a dictionary operation and charge every instruction to it. Use \hyperref[sec:geometry-local-problem]{local arithmetic} and the chunk parameter of \hyperref[sec:packing-arithmetic]{Packing}. All short tables here have \(2^{\beta k+o(k)}\) local bits, design work and additional design bits, by polynomial in k generation per entry including invalid-index defaults.

\unithead{work-short-entries}{Short entries}{Short entries}
Store a sequence of total length \(O(k)\) bits in bounded registers, each item of length \(o(k)\) including a nonempty \(O(\lambda)\)-bit header giving the length. Keep serial numbers for handles when needed. By shifts and masks access, insert, erase or change length at a known offset in bounded time. Use a table on up to \(\lfloor\beta k\rfloor\) consecutive bits starting at an item boundary, the actual length and a short query of \(o(k)\) bits. Scan all complete items and return the number of bits consumed and the answer. Except on finishing this advances at least \(\beta k/2\) bits eventually. Thus boundedly many lookups and direct comparisons suffice to find the first, last, next or least entry satisfying short tests, including equality and order of specified fields. Likewise for local sums or ranks fitting a register with a bounded-time combining operation. Use polynomial-time predicates in k on individual items. A scan of just the matching entries costs bounded work plus bounded work per match.

\unithead{work-long-entries}{Long entries}{Long entries}
Given an explicitly paid bank of addressable local words, start an empty ordered map. Use up to polynomially many in k adaptive requests keyed on \(O(k)\) bits with \(O(k)\)-bit objects. Support lookup, put, logical deletion by marker, strict and weak successor among \textbf{allocated} keys, and ordered read-only range iteration, counting even markers. Every prefix takes linear work in the number of requests and iterated entries plus one, with a linear number of local words in the number of first allocations plus one.

Take \(d=2^{\lceil(\log k)/10\rceil}\). For up to \(2d+1\) keys in a node keep full data by slot, with a compressed binary trie on the keys from most significant bits. Topology, split indices and slot numbers cost \(O(d\lambda)=o(k)\) bits. Extract query bits at all these indices by tabulating the contribution of each \(\lfloor\beta k\rfloor\)-bit chunk given its position and control, combining by OR. Traverse by table to a candidate. Compare the full keys. On inequality locate the first differing bit by the same chunks. All traversed splits before it agree, the bit itself is no traversed split, and the remaining subtree has the candidate prefix through that bit. Insert a fork above this subtree according to the comparison. Thus we get exact rank, neighbors and updated control by short tables even on a miss. Append a new key in the next physical slot.

Use equal leaf depth and one lower boundary per child at internal nodes. Start with the whole range from zero. Route by predecessor. On \(2d+1\) entries split in order into d and \(d+1\), keeping the old left boundary. Use the first right key or boundary as the right one. Add the new child to the parent, recursively splitting or adding a root. Rebuild in \(O(d)\) per split. Splice the new leaf into a linked list, so successor and iteration include the next leaf if needed. All nonroots have at least d entries. Height is bounded since \(d\ge k^{1/10}\). After any split the number of nodes is at most a constant times the number of distinct allocated keys divided by d. Each split permanently increases this number. This pays for all rebuilds. Grow the first leaf one slot at a time, then use a counter for consecutive fixed-size nodes and one work node. Initialize just counters, an empty root and each live prefix on creation. Stable objects may live separately in allocation order with handles in leaves.

\unithead{work-serving-pressures}{Serving pressures}{Serving pressures}
For use across edits, start nonnegative loads at zero. In a step, if some integer part is positive, reduce a load of largest integer part by at least one. Then allow arbitrary decreases, total increase at most one, and operations increasing no sum of the i largest loads for any i. For a fixed population N the average of the i largest satisfies \[
       A_i\le 2+2\sum_{j=i}^{N-1}1/j .
\] Indeed if all start below one, they end below two. Otherwise look at the top i just after service. If they include the chosen load their sum lost at least one relative to the former maximum. If they exclude it, its former value was at least \(A_{i+1}-1\), so even with additions their new average is at most the old \(A_{i+1}+2/i\). This gives the result by induction, including \(i=N\) by the first alternative. On at most \(n_+^3\) positions padded by zero loads this gives a bound of \(100k\). We charge each actual counter and the work to find an eligible position separately.

\subsection{Limiting carries at promotions}\label{ch:lifts}
An input may be arbitrarily close to the place where rounding would add a carry. Advance detection will tell us \textbf{which} places could do this, before we have all the numerical arguments. A long list of such places has space for a record saying to keep each of them on its old side, together with the data to find the record from any of its members. We use this only for sufficiently long lists. Short ones can afford to propagate every actual carry.

\unithead{lifts-preliminary-tests}{Preliminary tests}{Preliminary tests}
Use \hyperref[sec:promotion-recognizing-costly-stages]{the promotion formula}. A position is one lane i at a promoting center v, with \(m_v=2^\nu,\ x=w_i\bmod m_v\). The signed lift \(l_i\) represents x. At net input increment F in old spacing units, \[
        \Delta U_i=(F-\Delta l_i)/m_v+M\Delta\epsilon_i.     \tag{1}
\] Call a nonzero first term a discrepancy. Leave both causes visible even when their sum vanishes. No new summand enters \(w_i\) except from the raw lanes and \hyperref[sec:errors-lines-and-their-tests]{earlier lines}. Use \hyperref[ch:populations]{the native paths} with at most three units, the entered pairs at all centers and the announced independent events including genuine edits and shift changes. Include all notifications that can change a match before performing matches. In particular treat both digits at a translated pair as mutable. Keep the old image accessible. The costs of obtaining the notifications and doing the actual numerical inversions are separate.

Use \[
       V_*=2^{\lfloor\nu/16\rfloor},\qquad
       R_*=2^{\lfloor\nu/5\rfloor},\qquad
       D_*=\lfloor\nu/8\rfloor .
\] Default to \([-m_v/2,m_v/2)\). When \(|F|\le V_*\) a default discrepancy requires the entering test \[
                   |x-m_v/2|\le V_* .                       \tag{2}
\] Crossing modular zero is harmless. Keep disjoint records of protected positions. Keep for each a choice of x or \(x-m_v\), giving \(\Delta l_i=F\) while its residue stays within \(R_*\) of the half cut. Both promises on increments and drift are proved below.

Retire at most one record per edit, keeping its members owned during the search but restoring them to default on the proposed residues. Start each of them with a possible post change and its own star test even at zero increment. Start also from native exits and the independent events. For each possible post change request the geometric tests of \hyperref[sec:errors-lines-and-their-tests]{Lines} including input stars. Test a sender for every possible lift input, owned or not.

Process tests once per name by increasing promoting height. Partition times into consecutive intervals of \(\lfloor k/\lambda^2\rfloor\) times, clipping the last. Keep a pending list for each interval and each of boundedly many base words. For an unowned tested lift passing (2), append its position once with credit \(D_*\) to its interval and a witnessing base as specified below. When a list reaches \(W_*=C_{\rm rec}k\) credit, for a large fixed integer \(C_{\rm rec}\), protect that whole list in a record with the entering default sides and clear the list. After completing a height send possible post changes from

\begin{itemize}
\item
every lane at this height named by a positive pair test, including separately charged changed pairs, regardless of its lift,

\item
every position of this height still pending.

\end{itemize}
Keep requests even after later protection. Subsequent tests strictly increase height. The final pending positions remain unprotected. Tentative requests alone never start numerical openings.

\unithead{lifts-names-and-charges}{Names and charges}{Names and charges}
Extend each independent start to a full base word. Use one base for each native path including stops, and keep one for a record from installation until retirement. A request has the restriction of that base with a short suffix change. Indeed each transition deletes bits at the left, and restricts or appends at most one color at the right. This also holds through a completed root with no surviving bits. Along any chain of causes g never decreases and promoting height strictly increases. Up to L the suffix costs \[
                O(r(1+\log(j/\Phi(g))))
\] bits since the first promoting height is at least twice the final \(\Phi(g)\) and scheduled heights double up to L. Above L it costs \(O(r(\lambda+k/L))\). These fit \(O(d(g,j))\) of \hyperref[sec:guards-last-flags]{Last flags}, using \(\Phi(g)\le\Phi(L)=O(k\lambda/L)\) above L. The bound includes fixed extra colors at neighboring requests. Use an actual triggering cause, even if tentative, for every forward step. At retirement resume the same cause at exactly the stored member without changing its word. This proves the bound across edits, without adding a new allowance at each retirement.

In one edit index names by time, height, lane or role as needed and the last \[
          a(j)=\lceil C_2 r(H(j)/J)^{1/4}\rceil
\] bits of the word, clipped at its length, together with the least base index matching the rest. Take \(C_2\) large enough for the suffix bound. Use masks on the boundedly many bases. Keep a \textbf{separate witness} for forwarding and for pending lists, with its actual suffix length. Do not take the canonical base or its wider allowance as a cause. Coordinates, serial numbers, role data, witnesses and names together cost \(O(\lambda(H(j)/J)^{1/4})=O(H(j)/\lambda)\) bits per entry, individually \(o(k)\).

We charge every name used during this search, even rejected tests and abandoned candidates, as follows. Each send pays for its boundedly many immediate tests at comparable scales.

\begin{itemize}
\item
Native starts cost \(O(k)\) bits by \(\sum D_t=O(k\lambda)\). Independent starts and exceptions even with a bounded number of whole stars add scale \(O((1+b+h)L)=o(k)\). Each record has credit in \([W_*,2W_*]\), since \(D_*=\Theta(H(j))=o(k)\). Thus a retirement adds \(O(k)\) scale. All entering positive lanes even without movement have summed scale \(O(k\lambda)\) by \hyperref[sec:guards-low-and-high-positions]{the guard tests}.

\item
At each height j with \(H=H(j)\) at most \(O(k\lambda/H)\) positions send as pending, since there are \(O(\lambda)\) lists. Over the geometrically increasing heights followed by \(O(1+k/L)\) capped ones the total bit price is \[
    O\left(\sum_{j<L}\frac{k\lambda^2}{J}(J/j)^{3/4}
      +(1+k/L)\frac{k\lambda^2}{L}(L/J)^{1/4}\right)=O(k),
  \] summing over scheduled heights only.

\end{itemize}
Thus all preliminary work lists fit \(O(k)\) bits with \(O(k/\lambda)\) entries. This already pays each installation member by its discovery as a tested position. Do not create h entries for an unexamined star. Enumerate the selected lanes in its packed test by short table at bounded work per report plus one. Use \hyperref[sec:work-short-entries]{short entries} to deduplicate, select the next unfinished height, store the pending decisions and group by list. Keep credit counters and issue a new list number after each installation, so old numbers still refer to the same members. The possible next heights and test types use polynomial in k public geometry. Actual words take shifts and masks. After charging the \(O(\lambda)\) owner or signed vector time below, the search costs \(O(k)\) work.

\unithead{lifts-completeness-and-retirement}{Completeness and retirement}{Completeness and retirement}
Now make the actual proposals by increasing promoting height, coalescing increments and matching with the chosen representatives at \((x+F)\bmod m_v\). A changed sum has an earlier changed component, so inductively its tests were reached. A discrepancy can arise only at retirement or at a final pending position, hence was sent. A changed \(\epsilon_i\) requires a move in at least one view and a changed star argument or independent event, by deterministic matching. Changes from lines or restoration lead to a star test, and an independent cause was included initially. \hyperref[sec:promotion-recognizing-costly-stages]{Recognizing costly stages} names every such lane without knowing proposed lifts. This proves inclusion in (1) also for changes at fixed input and for cancellation at the output.

For the increment induction the first promoting lift has at most three raw units. Later the preceding own height within one time is the same for every summand. At an earlier verified lift the discrepancy term in (1) has magnitude at most two since \(|F|<m_v\) and \(|l_i|<m_v\), and \(|\Delta\epsilon_i|\le2\). The total input increment has polynomially many such terms in units of that preceding output. Now \(\log M_{\rm prev}\le H(j)/10^4\) and \(\nu/16\ge H(j)/64\). The difference absorbs every \(O(\lambda)\) coalescing and rounding loss, proving \(|F|\le V_*\). Store the changes even at unexpanded width with two \(O(\lambda)\)-bit signed coefficients of \(1,M_{\rm prev}\). Raw units use only the first. Expand at use by a shift, in particular to test a pressure hit. Do not keep absolute values in these short names.

Count one hit for a nonzero F at any kept member including on its installation edit. Scale record pressures by \(1/(32k)\). Retire a record of largest positive integer part before counting each edit if any qualifies, starting its slot again at zero. Queries change nothing. There are eventually fewer than k coalesced increments by the preliminary count and fewer than \(n_+^2\) records by the storage bound below. By \hyperref[sec:work-serving-pressures]{Serving pressures} pressures stay below \(100k\). A member starts within \(V_*\) of the half cut. Even including one further increment, the resulting distance from that cut is bounded by \[
                    (2+3200k^2)V_*=o(R_*)
\] since \(\nu=\Omega(J)\). There is no wrap and both signed choices are valid through removal. This uses only the \textbf{entering} pressure bound and a single increment at each position in the induction above. Then use the verified count to continue the pressure induction.

For actual work in absolute band G every start has \(4rt<2G\), hence belongs to one of the first \(O(1+G\lambda/k)\) time intervals. Charge discrepancies to their \textbf{final} pending credit or the retiring record. For changes of movement add the positive tests and isolated events. Thus the post changes in (1) even counted by cause obey \[
                  \sum_{\text{band }G}H(j)=O(k+G\lambda).
\] This and the increment bound supply the promoted starts of \hyperref[sec:errors-lines-and-their-tests]{Lines}. Charge incident stars on those lines even at unchanged post outputs. In \hyperref[sec:promotion-traversal-and-changed-receivers]{traversal} charge each listed receiver to the actual paired lane, lift, restoration, receiving vector, independent hit or notice. Include changes to stationary arguments even at fixed final output. Other center lanes cannot change those arguments. Pay joints independently by the guard bound in both images. A changed consumption argument, label or child birth bit notifies its place in the next body. A label alone does not feed that body's generator. This adds bounded neighbors per step or endpoint and \(O(k)\) individual label incidences. The ordinary and joint inverses and storage of the actual long data still need their own schedule.

\unithead{lifts-making-the-records-fit}{Making the records fit}{Making the records fit}
The basic \(h\nu\) residue bits per star are already paid in its parent or terminal. Use a genuine field of \(W_*\) bits per position and one of \(C_g k\) bits per positive pressure integer part through \(100k\). A p-bit field has physical radix \(2^p+2^{p-20k}\), ordinary states first, the rest called direct. There are \[
       O\left(h\sum_t 2^{n_t}\sum_{j\ge2J}2^{-j}\right)
                         =O(hN2^{-2J})=o(m/k)
\] positions. Thus there are fewer than \(n_+^2\) fields altogether, with total extra log volume \(o(1)\) before \hyperref[sec:packing-a-chain-of-fragments]{packing}. Use the site index by time, height and word followed by lane, and a separate pressure array. They have polynomial in k many run types. Give them distinct genuine inputs. Build with default representatives, unowned, and ordinary genuine fields.

At a star without members store literal residues. Otherwise nominate the least member by its \(\log h\) bits first. Rank a nonempty member mask, members' signed offsets from the half cut, sides and \(D_*\) extra bits each, together with all nonmember residues. For \(A_*=2(2R_*+1)2^{D_*}\) these options fit since \[
     h((m_v+A_*)^h-m_v^h)=o(m_v^h)
\] by \(\log A_*\le13\nu/40+O(1)\) and \(\nu\gg\lambda\). Use short tables of cost \(2^{O(hL)}\) for enumeration and conversion. The first \(W_*\) extra bits in a record's order of members store the genuine input at its primary position. Zero spare bits. Decoding checks ownership of just the lane indicated by the first \(\log h\) bits, even on a literal vector. A literal has no member and an owned vector always nominates one.

To implement this test \textbf{without reading residues}, place the whole record at its primary in a direct state. Use the following links at the other members, overwriting ordinary genuine prefixes and saving exactly the displaced strings in the primary.

Order the list by time with ties by stable serial. Make a balanced binary tree on it, padding by empty leaves if necessary. At each join of two nonempty parts link the loser to the winner of larger cut g, breaking ties publicly. The final winner is primary. At each ordinary link give the source directory index, the destination coordinates and lane and the lengths needed for parsing. Use the source word on the overlap, correcting both exceptional suffixes by giving the destination bits there. Give all destination bits to the right of the source interval. No missing left bits are needed since g never decreases. This also works without overlap or on the empty word.

The primary stores the base and an \(O(\lambda)\)-bit directory entry per member in list order, with coordinates, lane, suffix length and offset, and the length and offset of the displaced prefix. Include the actual suffixes, primary index, displaced strings, counter, pressure links and room for one displaced pressure field. Each name can be reconstructed from its directory index in bounded time.

The new right bits on a link cost at most the span of \(e_t\)'s in its subtree. Spans sum to \(O(rk/\lambda^2)=O(k/\lambda)\) at each depth, \(O(k)\) altogether. Each member pays the other costs of its own directory data and \(O(\lambda)\) incident links, \[
      O(\lambda^2(H(j)/J)^{1/4})=O(D_*/C_J).
\] The constants here need neither \(C_J\) nor \(C_{\rm rec}\) as growing factors. In particular above L the exceptional suffix bound is \(o(r(L/J)^{1/4})\) for every fixed \(C_J\). Choose \(C_g\ge40\) large enough for a full primary name in its direct state. Then choose \(C_{\rm rec}\) large for all fixed \(O(k)\) terms including \(20k\) slack, then \(C_J\) large for the member charges since \(\sum D_*\le2C_{\rm rec}k\). Thus \(W_*-20k\) bits suffice and each single link fits its own field. All are fixed before the leaf constants. Generate topology and links in linear work in the member count by the short entry operations and bottom-up joins. Store only short endpoint indices, recovering each link when needed.

Follow a path for at most a sufficiently large fixed multiple of \(\lambda\) steps. Check syntax, coordinates, public eligibility, lengths and offsets \emph{before} each variable access. Reject failures or timeouts. Require a direct primary at termination and verify the \textbf{original} name there, using the index saved on the first ordinary step if there was one. True members pass and a nonmember cannot pass even by forging a link into a real list. Thus a signed vector or one owner with its actual prefix location costs \(O(\lambda)\) work. The primary's own input uses this price per member by gathering or scattering credit. Preserve every other credit in a common vector.

\unithead{lifts-publishing-without-stale-ownership-tests}{Publishing without stale ownership tests}{Publishing without stale ownership tests}
Keep doubly linked lists of primaries by positive integer part. Store the numerator of each pressure. Use an ordinary empty head field with the genuine data, or a direct head with the first primary name, displacing the genuine head to that primary. Scan all heads once per edit. Splice at threshold changes, transferring displaced data on each head change and using the latest controls. Each splice needs bounded work on named fields.

Only after all entering needs of this service use the following order.

\begin{enumerate}
\item
Detach the retiring record if any. Read the record and the genuine input from its credit. At each of its distinct stars decode the vector and remove \textbf{all} its retiring members together. Keep the old residues, other sides and credits. Nominate a survivor if any and otherwise write literal residues. Leave the links and primary intact until done. Then restore all ordinary fields including the primary.

\item
For each new record prepare it with zero pressure using unowned ordinary data. At each distinct star decode once and install all members of this record there together, with \textbf{entering} residues, default sides and the appropriate credit pieces, preserving every other member. Then publish its links and primary. Finish this record before continuing.

\item
Apply the net changes once per position to current residues with kept sides and credit intact. A literal or unprotected lane takes the new default lift. For a nonzero net on a currently owned position count its hit, including on new records. Retired records need no further count.

\item
Apply any genuine replacement at its final location, using ordinary data, displaced prefixes, credits or displaced head data as appropriate.

\end{enumerate}
Group members by star with short entries using the single base, omitting lane for grouping. Assign credit offsets by a prefix sum. While processing a record the raw link and direct-state system is fixed during all vector tests. Each unprocessed vector is still the entering one for this record. Never test an already processed vector until the links and primary are updated. No membership observation occurs during that update. Thus even a path through arbitrary ordinary bits gives the right test, including at stars shared across retirement, several installations and surviving owners. Pressure changes alter no membership. Pre-read current neighbors and merge writes including through straddles and the short tail.

Publication uses \(O(k)\) bits for one record, affected ordinary fragments, current vector, short schedules and controls, besides the caller's numerical service. The \(O(k/\lambda)\) total preliminary and installed members, coalesced changes, one retirement, boundedly many independent genuine accesses and \(O(k/\lambda)\) additional vector requests fit \(O(k)\) work. This does not provide a vector lookup at every split. Short tables, including packed tests, use at most \(2^{\beta k+o(k)}\) local design time, additional design space and resident bits. Actual addressing of genuine fields and consistency with the other stages of an edit are required of the host.

\subsection{From fluctuations to sparse records}\label{ch:trees}
We use one estimate for two rather different tasks. In forecasting, a large deviation from a parent mean pays for keeping an accurate approximation, sometimes in many copies. In placement the same deviation at a different scale pays for moving packet boundaries.

\unithead{trees-a-sum-of-squares}{A sum of squares}{A sum of squares}
Take trees on bit words, forming groups by dropping successive final colors of \(3r\) bits. At height t a group has \(N=h^t\) leaves. Select heights starting at zero with successor \[
                      \max(t+1,\lfloor257t/256\rfloor),
\] capped at the tree top. The selected path including one optional joint vertex above the tops has at most \(1024\lambda\) vertices eventually since growth is by at least \(513/512\) above 512 and heights are \(O(k)\). A joint vertex may have groups of a common top height from different trees as children.

Take a collection of disjoint selected children w of one height t, in complete sibling groups. At a top without a parent use zero as the outside mean. Consider one term on leaves, constant on aligned groups of \(h^d\) leaves, of magnitude \(S\rho^{-d}z\) per group. Subtract its mean in the selected parent of each w, calling the result y. Assume \(d\le t\) at a top, and elsewhere that terms constant on a parent have already been canceled. Thus only \(d\le257t/256\) can matter, because even for a step of one the last contributing height is t. Then \[
 \sum_w\left(\max_{i\in w} y_i^2+
     \sqrt N\,\operatorname{avg}_{i\in w} y_i^2\right)
          \le 5S^2\rho^{-.49d}\sum z^2.                      \tag{1}
\] Count each term group once. Before subtraction the two coefficients after factoring out \(S^2\sum z^2\) are at most \[
       \rho^{-2d}\max(1,h^{d-t}),\qquad \rho^d h^{-t/2},
\] by counting groups touched and leaves respectively. Both are at most \(\rho^{-.49d}\). Centering at most quadruples the first by averaging over siblings of equal size, and cannot increase the second. This proves (1). Apply separately for different common scales. For a sum of terms Cauchy's inequality costs at most the number of heights.

\unithead{trees-for-birth-lanes}{For birth lanes}{For birth lanes}
At a time and cut \(g<e_t\), extend the site word through \(e_t+3r\) to include its color. Take \(a=\lfloor(e_t+3r-g)/(3r)\rfloor\) as tree height, so the remaining root names have fewer than \(3r\) bits. At a numerical root take singleton trees instead, one per component. Use the birth spacing p and step U from \hyperref[sec:errors-lines-and-their-tests]{Lines (1)} and write \[
 x_i=Y_i/p,\qquad B=U/p,\qquad
                  S=P^{60}2^{\lceil j/2\rceil}/p .
\] These B and S are powers of two, \(2^D\le B\le S,\ \log S\le4L+60A+1\). Use \(N_v=h^{s(v)}\) at tree height \(s(v)\).

By \hyperref[sec:pressure-controlling-the-physical-fluctuations]{the expansion (8)} \[
       x_i=\xi+\sum_{d<a}h^{-d}u_{v(i,d)},\quad
       z_v=\frac{|u_v|}{S\rho^{2d}},\qquad
       \mathcal E=\sum_{z_v>2^D} z_v^2\le P^{-16}Z .            \tag{2}
\] Here \(\xi\) is common in each tree. Use the coefficients in that expansion divided by p and zeros thereafter, since \(t-t_0<a\) away from roots. At a singleton take \(\xi=x_i\). Each normalized coefficient decreases by a factor at least \(P^7\). Sum across all cuts, times and colors, with each distinct coefficient counted once. Under \hyperref[sec:pressure-return-to-small-support]{small support} every \(|x_i|\le S\).

Set \(T=2^{2D}S\). A nonroot w will need a record only if one leaf deviates from its selected parent v by more than \(2T\) in absolute value. It may need up to \(\rho^{s(w)}\) more records if the mean absolute deviation over w from that same parent mean is at least \(T/4\). Then the total nonroot need is at most \[
                    k^{O(1)}2^{-4D}\mathcal E.               \tag{3}
\] Indeed terms with \(z_v\le2^D\) together contribute at most \(4S2^D=o(T)\) after centering. For the others apply (1) at each selected child height and divide by \(T^2\), using \(\rho^{s(w)}\le\sqrt{N_w}\) and the mean square bound for the second test. Singletons and all selected roots together have only \(k^{O(1)}\) instances.

\unithead{trees-for-moving-boundaries}{For moving boundaries}{For moving boundaries}
At raw time \(s>0\) take the b incoming types j from the dropped bits. Vary the final a colors of a row name, \(0\le a\le m_s=\min(s,\lfloor n_s/(3r)\rfloor)\). For each type this gives a tree above each prefix at the top. If \(m_s=s\), keep the tops open, using zero outside. Otherwise join the tops at this time under one joint vertex of at most \(bh\) children, ordered first by type then by prefix.

For row i with incoming value \(x_{i,j}\) use \hyperref[sec:pressure-controlling-the-physical-fluctuations]{the raw case of the expansion} to get \[
 x_{i,j}=\xi_s+\sum_{a=0}^{m_s}h^{-a}u_{v(i,a),j},
 \qquad |u_{v,j}|\le P^{53}b^a,\qquad
 z_{v,j}=|u_{v,j}|/(P^{53}b^{a/2}),\qquad
 \sum_{z_{v,j}>P^{1/100}}z_{v,j}^2\le Z .                     \tag{4}
\] The common shift vanishes at open times. Count each typed group once across all times. These witnesses are never accessed.

Let \(N_v\) be the number of typed leaves, \(X_v\) their sum, \(\mu_v=X_v/(PN_v)\) and \(\delta_v=|\mu_v-\mu_{\rm par}|\) with the selected parent at ordinary vertices, using the outside zero at open tops. In packet units, \[
  \sum_{\delta_v\ge\tau_*} \sqrt{N_v}\,\delta_v\le P^{-2}Z,
                  \qquad \tau_*=P^{88.5}.                   \tag{5}
\] After centering, terms with \(\rho^a<P^{36}\) contribute \(O(P^{88})\) altogether by (4) and geometric growth. Small \(z\le P^{1/100}\) cost \(O(P^{52.01})\) and the common term cancels. Thus at least half a charged difference comes from the remaining terms. Apply (1) to these terms with \(S=P^{52}\) and \(\rho^{-.49a}\le P^{-17.64}\). The squared mean is at most the mean square. Thus the left side of (5) is at most \(O(k^3)P^{104-17.64} Z/\tau_*\le P^{-2} Z\).

\subsection{One changing forecast}\label{ch:forecasts}
The numerical inverses use approximate birth values. A direct update of every approximation implicated in one edit could start too many prediction paths. We instead change at most \textbf{one} scalar approximation in the forest, chosen before receiving the true changes. This requires two savings. A true change must affect very few of the sums used in scheduling. And we have to read a whole path of approximations without paying its depth at every numerical split.

\unithead{forecasts-contract}{Contract}{Contract}
Use \hyperref[sec:trees-for-birth-lanes]{the birth trees} and \hyperref[sec:errors-lines-and-their-tests]{the increment bound}. Approximate \(x_i=Y_i/p\) by integers, giving a physical forecast \(\widehat Y_i\) on its birth grid. Require \[
        |\widehat Y_i-Y_i|\le P^{61}2^{j/2},
         \qquad |\Delta\widehat Y_i|\le U .
\] We supply these bounds, all path contributions modulo \(\mathcal P=2^{144L}\) in birth units in the groups below, and exact individual values on request. Start from a supplied build. Use paid sparse access by public name, including absence and updates with the entering values still readable. Supply coalesced true changes on at most \(O(k)\) birth lanes with old residues modulo \(p\mathcal P\), signed increments and grouped entering contributions. Supply the old true residue also at the announced correction. The aggregate walk and point bounds are given below. This service runs only with its indicated working memory, except that if both endpoints satisfy \hyperref[sec:pressure-return-to-small-support]{small support} we can use zero forecasts and no state. We will prove this even on return.

\unithead{forecasts-tracking-a-mean}{Tracking a mean}{Tracking a mean}
Use \(B=U/p,\ S,\ T=2^{2D}S\) as in the birth trees and (1) of Lines. At selected vertex v of height s and depth l counting from root depth zero let \(N_v=h^s\) and put \[
 \begin{aligned}
 t_l&=4(l+1)T,& Q_l&=4^l B\,2^{-D/2+4\lambda[l>0]},\\
 a_0&=B2^{-D},& C&=B2^{-3D/4}.
 \end{aligned}
\] Choose \(C_D\ge10^5\) sufficiently large, then \(C_A\) sufficiently large. These are integers, \(Q_l\le B2^{-D/4}\), \(8t_l<\mathcal P\). On a centered period define \[
 G_t(y)=\operatorname{sgn}(y)\min(|y|,2(|y|-t)_+),
                \qquad G_t(y+\mathcal P)=G_t(y)+\mathcal P .
\] It is 2-Lipschitz, within t of identity and zero at \(|y|\le t\).

Sum contributions \(a_{v,i}\) over the path of i to obtain its estimate. Write \(r_{v,i}\) for \(x_i\) minus the strict ancestor contributions. Keep the nonzero sums \[
 M_v=\sum_{i\in v}G_{t_l}(r_{v,i}+\epsilon_{i,l}),\qquad
 \epsilon_{i,l}=la_0+C\lfloor(x_i-la_0)/C\rfloor-x_i
\] and a tracked integer d at each, implicitly zero on absence. Use pressure and target \[
   (|M_v/(N_vQ_l)-d|-1)_+,\qquad
             b_v=Q_l\operatorname{sgn}(d)
                       (|d|-\lfloor T/Q_l\rfloor)_+ .        \tag{1}
\] Build top down by exact sums with d nearest to \(M_v/(N_vQ_l)\) and \(a_{v,i}=b_v\) throughout.

Use \hyperref[sec:work-serving-pressures]{one queue per height} with all roots included at their own heights. There are \(J_X=O(k)\) possible heights in total. Give one a turn per edit in cyclic order. At s group turns in blocks of \(N=h^s\). On the first turn if a pressure has positive integer part choose one of largest such part. Step d by one towards the ratio, reducing that pressure by one. If \(b_v\) changes, sweep the leaves in binary rank order, one per turn of this block starting now, setting their contribution to the new target. Otherwise use no sweep this block. Thus on each edit we can announce at most one logical correction \(\pm p Q_l\) before learning the true changes. Read-only operations take no turns.

Consider the increase of pressures at s during one block, with \(N\) turns for each height in \(J_X N\) edits.

\begin{itemize}
\item
A sweep step at depth j affects sums only at strict descendants on one path, each by at most \(2Q_j\). In a given tree all levels use the same B. Nonroot ancestor heights above s have distinct fixed distances i to s on the common sequence, even though depths vary. Thus the total after division by the relevant \(NQ_l\) is at most \(2\sum_{i\ge1}4^{-i}=2/3\). Root heights may repeat a distance, adding at most \(2J_X2^{-4\lambda}\) by the extra factor for \(l>0\).

\item
The true step in birth units is at most \(a_0\). The boundaries \(la_0+C\mathbb Z\) for all depths are distinct and at least \(a_0\) apart since \(C/a_0=2^{D/4}\) exceeds all depths. Counting only the larger endpoint, a true change affects at most one rounded input, by C. Total additional pressure is \(O(kJ_X)2^{-D/4}=o(1)\), using \(C/Q_0=2^{-D/4}\).

\end{itemize}
The sum is below one, also on a partial block and during the initial wait for a first service. Starting from zero pressure, the queue bound gives, at all times with \(K=100k\), \[
       |M_v/N_v-Q_ld|\le(K+1)B=o(T).
\] A nonzero target or unfinished sweep implies \(|M_v|\ge N_v T/2\). Indeed even the last step of d towards a zero target leaves \(|d|\ge\lfloor T/Q_l\rfloor\) for such a sweep, with d fixed throughout it. Thus at zero sum reset d to zero. This only decreases pressure and has no effect on contributions. Apply the argument up to each reset before continuing.

\unithead{forecasts-accuracy-and-support}{Accuracy and support}{Accuracy and support}
Bars denote averages. The threshold, rounding and the possible unfinished change of size at most B give \[
 |\bar r_v-a_{v,i}|\le t_l+T+(K+3)B,\qquad
 |r_{v,i}-\bar r_v|\le |x_i-\bar x_v|+l B .
\] Indeed \(|\epsilon|\le B\), each tracker is within \((K+1)B\) of its mean and each strict ancestor has contributions differing by at most B. Magnitudes fit \(O(k)\) bits, since residual maxima at most double per selected level plus \(O(t_l+T+KB)\) and even a sum over all leaves adds only \(O(k)\) bits. At a leaf the first bound gives error below \(2^{4D}S\), proving the physical guarantee since \(2^{4D}\sqrt2\le P\).

For a selected child w, \[
       |r_{w,i}+\epsilon_{i,l+1}|
        \le |x_i-\bar x_v|+t_{l+1}-2T .
\] Each summand at w therefore has magnitude at most \(2(|x_i-\bar x_v|-2T)_+\). The formula for \(G_t\) gives this directly on the centered period. Beyond it use \(|G_t(y)|\le |y|+t\) and \(8t<\mathcal P\). A nonzero \(M_w\) needs a witness with \(|x_i-\bar x_v|>2T\). A nonzero target or ongoing sweep needs mean absolute deviation at least \(T/4\). Thus \hyperref[sec:trees-for-birth-lanes]{the birth-tree estimate} pays the trackers and up to \(\rho^s\) copies of each active contribution, including unfinished sweeps. At small support all \(|x_i|\le S\). At each root \(|x_i+\epsilon_{i,0}|\le S+B<t_0\), so its sum and contributions vanish, even with history. Descending proves the same everywhere.

\unithead{forecasts-reading-a-path-of-approximations}{Reading a path of approximations}{Reading a path of approximations}
The following organization reads the \emph{individual} contributions modulo \(\mathcal P\), including their prefix sums if needed. Use a walk on the grid of \((g/(4r),t)\) for full cuts including natives. Use a common word covering the coordinates, given at the start. At each request take its part on \([g,\bar e_t)\), \(\bar e_t=e_t+3r\). Allow an individual substitution in a suffix of \(F\le c_F r\) bits with \(c_F\) fixed. Return all variants of the resulting word in the first \(8r\) and last \(9r\) bits including the color. End lengths are clipped and inconsistent variants at overlaps are discarded. At truncated roots use the singleton rule with independent direct access.

\smallhead{forecasts-replication}{Replication}
Group sites at a nonroot height s into square tiles of side \[
        u_s=\min(1+\lfloor s/c\rfloor,\lfloor k^{.02}\rfloor)
\] for a sufficiently large fixed c. A node's name omits the final \(3rs\) rank bits. Use the interior interval \[
               I=[g+8r,\bar e_t-\max(3rs,9r))
\] possibly empty. Let J be the union of these intervals in the tile. Store a summary at each choice of bits on J. Within it allow all choices of each site's name bits outside I, \emph{even where those bits also occur in J}. Thus each node has \[
       A_v=2^{|J\setminus I|}\le2^{7r(u_s-1)}
                        \le\rho^s\le N_v
\] copies. The difference lies within the endpoint spans of lengths \(4r(u_s-1)\) and \(3r(u_s-1)\) even for empty I. Give roots their own site, side one with empty I and J, listing every root name explicitly. A summary has \(O(u_s^2 2^{17r})=O(k^{.06})\) target residues of \(O(L)\) bits. Omit all-zero summaries. Initially every copy has its true target.

During a sweep update one copy on each of the first \(A_v\) turns in order of the bits on \(J\setminus I\). Edit just that node's entry in the summary, preserving the rest and dropping all-zero results. Keep the site, node name, number q of ranks visited and both targets in a sweep record for its height until completion. A matching leaf of rank i uses the new value exactly for \(i<q\), \textbf{overriding} the summary even on absence. All copies agree on completion, including when targeting zero.

\smallhead{forecasts-a-walk}{A walk}
Let z be the grid length including skipped positions and count each request in z too. The walk can backtrack. Read the one relevant root height afresh at each request, including its sweep if applicable. There are only \(O(\lambda)\) possible nonroot heights, since only the final capped height varies as a root. For the boundedly many heights with \(u_s=1\) read the summary on the substituted word directly. At each other height cache a square of \textbf{nine} tiles about a center tile, keeping contents and coordinates, without nine long keys. Refill all nine on first use or upon leaving this square, centering on the new tile with defaults for nonexistent tiles. Use the common word for J since \(3rs>3r(u_s-1)+F+9r\) by the choice of c. All initial end variants are explicit in the summary. Thus no substitution needs to be known in advance for such a refill.

A refill after the first requires displacement at least \(u_s\), even across sites lacking this height. There are \(O(1+z/u_s)\) refills per height and \(\sum_s1/u_s=O(1)\) by geometric growth, including \(O(\lambda/k^{.02})\) from capped tile sizes. All cached contents and their coordinates take \(O(\lambda k^{.06}L+\lambda^2)=o(k)\) bits. Tabulate the mask of heights requiring a refill from the coordinates, validity bits and site. Enumerate only its set bits and replace just their cache areas.

At walk entry read one sweep record per possible nonroot height, ignoring sweeps of roots. Compile each sweep at its own site against this common word. Within the name and rank, only positions among the first \(8r\) and last \(\max(c_F r,9r)\) bits of the extended site word can vary. For name equality store the fixed middle comparison and the variable name bits. For the rank comparison with q store the three-way result on its fixed middle and the variable bits of q in binary order. There is at most one fixed middle interval in each comparison even when the name ends inside it. Empty pieces compare equal. Compare the high varying bits first, then the fixed result and then the low varying bits. Include site identity, shape and both target residues. This takes bounded work per sweep by masks and comparisons and \(O(\lambda(L+\lambda))\) bits altogether. Compile the relevant root sweep at use in the same way, checking that it is a root sweep at this site. One record per height suffices even if both kinds of nodes have that height.

By a short table select all target contributions with these overrides, compute their modular sums and apply any announced correction where required. Its name is tested by the same fixed-middle rule at its site and changes just one level at one rank. A physical copy update gives no further correction. All variant paths together take \(O(2^{17r}\lambda L)=o(k)\) bits. The supplied substitution is one short string, not a new set of variants. For a sibling contrast with child spacing p and arity \(\ell\), use the residue \[
    \ell\widehat y_i/p-\sum_j\widehat y_j/p
           \pmod{\mathcal P}
\] with unit \(p/\ell\), losing just \(\log\ell\) bits of physical precision from the division. This suffices for \hyperref[sec:division-physical-precision]{the contrast refresh}.

All long keys above use boundedly many mask operations or extraction on a public set of positions. For any public mask tabulate the extraction and its inverse scatter by chunks of \(\lfloor\beta k\rfloor\) bits, concatenating by known block lengths. Use this also for disconnected J and inserting a copy number. Hence a walk costs \(O(z+\lambda)\) time, using \(O(k)\) bits including its cache. One exact estimate costs \(O(\lambda)\) by individual path access to trackers and sweep records, using full integer targets and ranks.

\unithead{forecasts-performing-the-turn-and-the-true-changes}{Performing the turn and the true changes}{Performing the turn and the true changes}
Use one clock modulo \(J_X h^{s_{\max}}\) with \(s_{\max}\) the greatest tree height. Remainder modulo \(J_X\) gives the height index. Quotient then remainder modulo \(h^s\) gives the turn within its block. Maintain doubly linked lists by positive integer part of (1), computing it by integer division of \(|M_v-dN_vQ_l|\) by \(N_vQ_l\) then subtracting one and clipping at zero. Scan the \(100k\) heads only for a block start, at most once per edit, breaking ties by list order. Determine d, sweep, announcement and the possible one summary change from the entering view. Track the selected node even when its target does not change. Omit idle sweeps and empty heads.

During all walks use the entering fields plus the announced logical increment when specified. First charge that increment, if any, to the strict descendants of the swept node on the announced leaf's path. It changes each argument of \(G\) there by the negative of the announced increment in birth units. Spend \(O(\lambda)\) using a running prefix sum. The entering argument modulo \(\mathcal P\) is \[
   la_0+C\lfloor(x_i-la_0)/C\rfloor
                      -\sum_{\text{strict ancestors}}a_{v,i}.
\] Use period-correct differences. For signed change e evaluate \(G_t(y+e)-G_t(y)\) at \emph{any} lift y of the residue, adding back the period multiples in the two evaluations. Differencing just their centered outputs could lose a whole period.

For a true scalar change \(\Delta\) in birth units compare the floors by \(a_0\) for \(x_i,x_i+\Delta\) using signed arithmetic before reduction. If different, the larger floor modulo \(C/a_0\) is the only possible depth l. Check its existence. This selects the boundary open at the smaller endpoint and closed at the larger, with no dependence on the residue lift since \(C\mid\mathcal P\). Change the rounded argument there by \(\operatorname{sgn}(\Delta)C\), taking the preceding strict-ancestor sum \textbf{after} the announcement. Thus even on coincidence use its increment only if strictly above l. Compute the period-correct difference there. No other tracker is touched on account of this true change. The path prefix sums, depth lookup and site access take bounded work given the indicated group.

Aggregate changes by tracker using \hyperref[sec:work-long-entries]{long entries} or equivalent paid temporary rows. Only \textbf{final} zero sums reset d. Adjust pressure buckets once per affected tracker including the selected one. Use current links after each splice. Maintain a count of nonzero sums. On return to zero reset the clock, since all trackers, targets, sweeps and headers then vanish and we can restart the argument at zero pressure. Commit only after the last use of entering fields, respecting true widths including the short tail.

\unithead{forecasts-price}{Price}{Price}
Each tracker range uses site, height and prefix. For summaries with \(d=\bar e_t-g\) at any nonroot site of the tile, \[
          |J|\le |I|+7r(u_s-1)\le d-3rs+rs\le d .
\] Thus by direct ranges with null and ordinary site and level descriptors all potential names including links number at most \(k^{O(1)} h2^{e_0}=o(m/k)\) by the choice of \(C_A\), with fewer than \(n_+^3\) trackers. The summary slot within a range uses the integer on J. Each nonzero summary can be charged to a nonzero target or a sweep. By (2)--(3) of \hyperref[sec:trees-for-birth-lanes]{the tree estimate} all installed records including the controls cost at most \(k^{O(1)}+P^{-10}Z\) local words. Polynomial degrees here are independent of \(C_D,C_A\). All shared table bits, work and extra space for design are \(2^{\beta k+o(k)}\) in local units.

For \(O(k)\) total walk length including requests, \(O(k/\lambda)\) walks and as many separate exact scalar calls, work is \(O(k)\) including all sum changes and the turn. Charge each restart or kept walk. A bounded number of simultaneous walks needs \(O(k)\) bits. Even \(O(k/\lambda)\) saved walks, the change lists and all tracker edits fit \(O(k)\) temporary local words on the branch enabled for this work. No clock, forecasts or overrides need storage on a step with small support at both endpoints.

\clearpage
\startsec{Encoding the Routing Information}{Encoding counts}
Storing an independent description of every route defeats the space bound. The counts used by neighboring rows are constrained by their sums. We exploit these constraints to represent the choices together. The test for an encoding is twofold. Its total price must fit, and a change in a small number of inputs must be executable in local time.
\subsection{What large deviations pay for}\label{ch:pressure}
A rare configuration can fund records, even though it still has to work on every operation. We identify these configurations by a local test. Two properties matter. The test bounds both the number of exceptional labels and the physical fluctuations of the routes. Also, when a site changes its classification, \emph{both} its entering and resulting data admit a short description. This will allow an edit to change the placement of the very records used to implement the test.

\unithead{pressure-incidences-and-spacing}{Incidences and spacing}{Incidences and spacing}
Use \hyperref[sec:geometry-rows-and-cuts]{Rows and cuts}. Require at native birth \[
 \mathbf1^\top Y_i=I_i+c_i-a_i,\qquad
 \|\Pi Y_i\|\le17C\sqrt{hk}\,\tau.                         \tag{1}
\] At a common cut G group the sender rows by the bits at G and above, using a completed root if all bits are gone. Send each color to the receiver given by that suffix and appended color, dropping any color bits below G. This rule starts at \(G=4r(t+1)\) when sending from time t. Here the sender has height \(4r\) and no coarsening has occurred there. Subsequently the rule is consistent because restriction commutes with grouping the earlier contributions. When a component changes by y at a cut, add y to the receiver input. These two changes add y and \(-y\) to the respective counts. Common births precede any such changes.

Write \(H(j)=\min(j,L)\) and \(T(j)=2^{\lfloor j/2\rfloor}\) for spacings (at zero use 1 here, reserving \(T_0=C\sqrt k\) for the radius threshold). Starting at height \(2J\) with index zero, advance from j to \(j+H(j)\) and increase the index by one. At time t \textbf{promote} at the full merges of this sequence whose index has the parity of t and whose height satisfies \(j\ge2\Phi(4rt+j)\). The first such height ignoring truncation is \(\Theta(D_t)=o(L)\) by doubling and monotonicity of \(\Phi\). No promotion is low or the first high exit. The h receivers are distinct at height \(j-4r\), each with just this one incoming component. Inverting their addresses removes the color. At the same cut promotions cannot share a site, since the possible heights are separated by more than \(4r\).

Use dyadic spacing \(\lambda_v=1\) at birth for a native, and the common final child spacing at a merge. Leave it unchanged unless v promotes. Denote the final spacing by \(p_v\) and put \(m_v=p_v/\lambda_v\). At a promotion take \[
 p_v=T(j)2^{-\lfloor H(j)/8\rfloor},\qquad
      |\Delta Y_{v,i}|\le T(j)2^{-H(j)/9}                    \tag{2}
\] as the required displacement per component. The preceding promotion height d or zero is within \(2L+4r\) at every height, even at a truncated root. At a promotion, \(3H(j)/4\le j-d\le2H(j)\), since the first occurs before the cap, and thereafter \(j=d+H(d)+H(d+H(d))\). Consequently \[
 T(j)2^{-4L}\le\lambda_v\le p_v\le T(j),\qquad
 H(j)/4\le \log m_v\le H(j)\quad\text{on promotion}.
\] All spacings divide the lane values at their stated stages. Use (1) for the raw lanes, addition at merges and the new grid for each promoted component in turn.

For all stages at v relative to birth, \[
           |\Delta x_v|+\|\Delta Y_v\|_\infty\le k^{-50}s_v.
                                                               \tag{3}
\] Indeed \(H(j)\ge2J\gg\log k\) at promotions, there are at most \(h+1\) incidences and the loss in s at a receiver is only \(\sqrt b\). Thus the radius changes by at most \(k^{-10}\). Under the following update conditions (3) holds also \emph{between} any two such stages of the entering and resulting images.

\begin{itemize}
\item
The total absolute raw changes per time are bounded.

\item
At most \(k^3\) numerical displacements change.

\end{itemize}
Expand each quantity into raw sums and changes of earlier displacements. A given lower term appears at most once in a component. In I use only selected colors up to height \(j+4r\). The loss is again at most \(\sqrt b\), and even \(2k^3\) times the largest contributing displacement fits by (2). This use of the later influence bound will be for pricing edits only.

\unithead{pressure-the-supply-from-rare-labels}{The supply from rare labels}{The supply from rare labels}
At each stage define \[
  f_v=\lambda_v^h b_v(x_v)\mathcal G(Y_v;s_v),\qquad
  F_v=\delta+f_v .
\] Keep the birth spacing even during changes of spacing. These are analytical weights. We will give integer capacities without ever testing a small real weight for exact equality.

Within distances \(k^2\) times the respective widths in every factor, \hyperref[sec:masses-binomial-masses]{the mass estimate} and the contrast identities give \[
 f_v=\chi_v\exp(-\theta_v^2/2)(1+O(k^{-12})),\qquad
 \chi_v=\frac{\lambda_v}{\sigma_v}
        \sqrt h\,(\lambda_v/s_v)^{h-1}2^{O(h)} .
\] Here the last factor lies between \(2^{-O(h)}\) and \(2^{O(h)}\). The prefactor is below one and at least \(\exp(-o(k))\) by \(hL=o(k)\) and \(\lambda_v\le T(j)\). Outside this window \(f_v\le e^{-\Omega(k^4)}\) since the other factors cost at most their peaks. Hence, writing \(T_0=C\sqrt k\), \[
 f_v\le e^{-\min(\theta_v^2,4T_0^2)/2+O(k^{-10})},
 \qquad F_v\le e^{-\min(\theta_v^2,T_0^2)/32+O(k^{-9})}.
                                                               \tag{4}
\] In particular a site heavy at birth has \(F_v\le2\delta\) and \(f_v/F_v\le e^{-T_0^2/3}\), even across (3).

A heavy native is a \textbf{donor}. Call a merge regular when it and every child are light at birth. All other merges are irregular. An irregular merge donates unless it has exactly one heavy child and the squared \emph{consumption} radii of the others sum to less than \(T_0^2/100\).

At a merge take child weights at consumption and the parent's at birth. Put \(\eta=e^{-T_0^2/10000}\). Then \[
  \frac{\prod_i F_i}{F_v}\le
  \begin{cases}
    \prod_i f_i/f_v+\eta &\text{regular},\\
    \eta &\text{donor},\\
    3 &\text{other irregular}.
  \end{cases}                                                 \tag{5}
\] Moreover, for a donor at \emph{either} endpoint of an edit, or a site switching between regular and irregular, the middle bound holds at \emph{both}. For a native switching across the threshold the heavy estimate above applies on both sides.

To prove this write \(z_i\) for child consumption radii at the endpoint being evaluated. For \(\ell\) children, \[
 \theta_v\le(1+o(k^{-10}))\,\ell^{-1/2}\sum_i z_i .             \tag{6}
\] Indeed the s ratios are exact and the count widths have relative errors \(O(1/\mu)\) in the same ratios. This is the triangle inequality for the concatenated scaled count and projection.

If there is a heavy child it already gives \(F_i/F_v\le2\), and the other factors together cost at most \(\exp(o(1))\). For a donor with a heavy child as witness at either endpoint, the other evaluated radii clipped at \(T_0\) have squared sum at least \(T_0^2/200\). A second heavy child suffices, or use the donation test and (3) on the remaining light children. Thus the ratio is at most \(2\exp(-T_0^2/6400+o(1))\).

If all children are light at the witnessing endpoint, use \[
         \prod_i F_i\le\prod_i f_i+\sum_i\delta\prod_{l\ne i}F_l.
\] For each term of the sum, the same clipped bound works if the remaining squared sum reaches \(T_0^2/200\). Otherwise \(\theta_v\le T_0/5\) by (6) since \(z_i\le T_0+O(k^{-10})\) and even the smallest arity diverges. Then \(F_v\ge f_v\ge e^{-T_0^2/50-o(k)}\), enough against \(\delta\). For the first product at a regular merge use \(F_v\ge f_v>0\). At a witness heavy parent, Cauchy's inequality gives \(\sum_i z_i^2\ge(1-o(1))T_0^2\) and division by \(F_v\ge\delta\) still gives a negligible ratio by (4).

A switch with no donation has one child of radius \(T_0+O(k^{-10})\) at either endpoint. The remaining norm is at most \(T_0/10+o(1)\). Apply (6) again to get the small parent radius, now against a numerator at most \(2\delta\exp(o(1))\). In every estimate involving \(\eta\) there is room for all \(\ell\le k\) terms. This proves (5) and its two-endpoint version.

Let \(Z_d\) count donors. Then \(Z_d\ge Z\) by definition. All heavy vertices and irregular merges together number \(O_{C_A}(Z_d)\), with a constant independent of C. Indeed at birth put \(\psi_v=\log_\rho\max(1,\theta_v/T_0)\). Native radii are at most \(P/2\) by (1), so their potentials are \(O_{C_A}(1)\) and vanish at light natives. At a full merge (6) gives \(\psi_v\le3+\max_i\psi_i\). A heavy nondonor with unique heavy child i satisfies \(\theta_v\le(1+o(1))\theta_i/\sqrt b+0.11T_0\). Thus \(1+\psi_v\le\psi_i\) there. Sum \[
     [v\text{ heavy}]+\psi_v
               \le 4[v\text{ donor}]+\sum_i\psi_i
\] over full merges. Potentials telescope. Every heavy truncated root donates or has a heavy child. Each irregular site is heavy or the parent of a heavy vertex. This proves the claim.

\unithead{pressure-controlling-the-physical-fluctuations}{Controlling the physical fluctuations}{Controlling the physical fluctuations}
Use birth radii and \(N_v=2^j\). Projection is linear and both squared denominators add over children. Thus Cauchy's inequality and (3) give \[
 \theta_v^2\le\sum_i(\theta_i+1)^2
       \le(1+1/k)\sum_i\theta_i^2+(1+k)b,\qquad
 \theta_v/\sqrt{N_v}\le P/2+k\le P .
\] The last induction adds at most one per level. In particular the count deviation and projected norm are bounded respectively by \(P^{52}N_v\) and \(P^{27}N_v\) throughout. All signed arguments take \(O(k)\) bits. Indeed (1) and the clipped range give at raw time t \[
 |Y_{i,c}-I_i/h|\le P^{51}/(3h),\qquad
 |Y_{i,c}|\le P^{51}\rho^t/h
\] by geometric summation with ratio \(b/h=\rho\), and further sums and displacements contain polynomially many terms in m.

There are at most \((k+1)Z\) heavy sites since each lies above a counted vertex. Expand the second bound on \(\theta_v^2\) through heavy children only. A heavy native costs at most \(P^2\) and a heavy merge pays \(O(bk)\) for the additive term and light inputs. In the bound for one vertex each charge appears at most once, with multiplier at most \((1+1/k)^k\). In the total it appears at most \(k+1\) times. Thus \[
 \max_v\theta_v=O(\sqrt k+P\sqrt Z),\qquad
 \sum_{v\ {\rm heavy}}\theta_v^2=O(kP^2 Z)\le P^{2.501}Z.
                                                               \tag{7}
\]

Here is a single expansion used for both forecasting and moving data. At a full cut \(G<e_t,\ j=G-4rt\) name a birth lane by the vertex's word \emph{including} its color, on \([G,e_t+3r)\). Let \(t_0\) be the first time with \(e_{t_0}>G\). Removing the last a colors specifies a vertex w and a color c at \(t-a\), for \(0\le a\le t-t_0\). Write \[
 u_a=Y_c(w)-I(w)/h=(x_w-a_w)/h+(\Pi Y(w))_c .
\] Each I except the last is precisely the next Y, using births at the common cut. Hence our lane has the form \[
                        \xi+\sum_a h^{-a}u_a .                \tag{8}
\] For \(t_0=0\) put \(\xi=0\). Otherwise \(l=e_{t_0}-G\in\{r,2r,3r\}\). At the final term precisely \(h/2^l\) colors of the preceding root feed w. Take that root's completed vector \(Y^*\), at birth instead if the cut equals its root cut, and use \[
 u_a\gets u_a+h^{-1}\sum_{c\text{ feeding }w}(\Pi Y^*)_c,
 \qquad \xi=\mathbf1^\top Y^*/(h^{a+1}2^l).
\] For \(N'=2^jb^a\), the number of natives of w, this root has at most \(bN'\) natives. Thus \[
 |u_a|=O(P^{51}N'/h),\qquad
 z_a=\frac{|u_a|}{P^{53}\sqrt{N'}}
       =O\left(\frac{1+\theta_w+\theta_*}{hP^3}\right),
\] where \(\theta_*\) refers to the preceding root when used. Indeed the count width is \(O(P^{50}\sqrt{N'})\), the projection widths at most \(\tau\sqrt{bN'}\), and \(bh\tau=o(P^{50})\). Use (3) and the normalized radius bound. Count each coefficient once per distinct prefix for each \(G,t,a\). A vertex occurs at most h times at fixed parameters, a preceding root at most \(h^2\) times. When \(z_a>1\), only heavy radii matter up to constants. Even summing over all choices gives \[
                       \sum_{z_a>1}z_a^2\le P^{-3}Z
\] by (7) and \(O(k^3)P^{-6}P^{2.501}\le P^{-3}\).

At positive raw time s take \(t=s-1,\ G=4rt\). The missing type followed by the receiving row is exactly the name of (8). Here \(e_t-G=n_s+r\), so \(t-t_0=\min(s-1,\lfloor n_s/(3r)\rfloor)\). The expansion supplies one coefficient per type per group formed by dropping successive last colors, appending a zero coefficient at the last open level if necessary.

\unithead{pressure-return-to-small-support}{Return to small support}{Return to small support}
Suppose \[
                    Z\le P^{10},\qquad |E|\le b^2P^{53}.
                                                               \tag{9}
\] Then \(|x_v-a_v|+\|\Pi Y_v\|\le P^{56.5}2^{j/2}\) by (3) and (7). The consumed root totals change by \(x_v-a_v\) at each successive time and end at E by conservation. Summing backwards, every root lane has magnitude at most \(P^{57}2^{n_t/2}\), also at birth, since these widths decrease geometrically. Every nonroot is on a full cut. Use (8) with \(h^{-a}\sqrt{N'}=2^{j/2}\rho^{-a}\) and at worst another factor \(\sqrt b\) for the preceding root. Every birth lane is thus at most \(P^{58}2^{j/2}\) in magnitude, in particular \(P^{58}\) at a native. Condition (9) is an installed-state test. The maintenance proofs must enforce the required absence of extra controls on return, even after an arbitrarily large earlier excursion.

\subsection{Integer choices from short observations}\label{ch:evaluation}
We fix C to be an integer satisfying the strict large-constant requirements in \hyperref[sec:geometry-scales-and-order-of-choices]{the geometry}. Using \(C^2\) in place of any required \emph{upper bound} on \(\alpha\) suffices. The analytic weights can be smooth on the whole integer line. Only our \emph{implementation} discards distant terms. We specify which terms to discard by the argument of the function being computed. The same point may be visited from different directions with different estimates, so deciding by the estimate alone would require additional justification.

\unithead{evaluation-observations}{Observations}{Observations}
At vertex v of height j set \[
  D_j=T(j)2^L,\qquad Z_j=2^{\max(0,\lfloor j/2\rfloor-5L)}.
\] Use the signed tuple \[
       z=(x_v-a_v,Y_2-Y_1,\ldots,Y_h-Y_{h-1}) .
\] For now assume forecasts for each birth lane with absolute error at most \(P^{61}2^{j/2}\). Form estimates of z at birth, using the preceding lanes at this cut to estimate I, even if this uses birth in place of consumption at a completed root. At most h lanes from a preceding root, or just one lane, enter I at heights at most \(j+4r\). With \hyperref[sec:pressure-incidences-and-spacing]{the displacement bound} the error per component is \(O(h\sqrt b P^{61}2^{j/2})=o(D_j)\) even for any stage of either image in one elementary edit.

\textbf{Mark} v if the largest estimated absolute component exceeds \(3D_j/2\). In this case \(\|z\|_\infty>D_j\) throughout. Otherwise \(\|z\|_\infty<2D_j\). Supply \[
              (Y,I)/Z_j\bmod(16D_j/Z_j).
\] This costs \(O(hL)\) bits. All lanes are divisible by \(Z_j\) by the spacing bound, as are all incoming terms since a contributing preceding height is at least j, including a root of height \(n_t+r\) feeding time t. An unmarked vertex recovers z exactly by taking centered residues. Hence it has the count and all contrasts even though it need not know the common additive offset of Y.

Use the following convention for a calculation at a point, possibly also involving nearby samples.

\begin{itemize}
\item
If \(\|z\|_\infty\ge D_j/2\) at the \textbf{specified point}, replace \(f_v\) by zero throughout that calculation. Keep \(\delta\).

\item
Otherwise use the true tuple, translating on ordinary integers to any requested sample.

\end{itemize}
In all uses the point and samples are within \(o(s_v)\) of an actual stage in count and in one lane. The marked case therefore always uses the first rule. At a point satisfying the first rule, the count deviation or projected norm at any such sample is at least \(D_j/4\). Indeed an adjacent difference is at most \(\sqrt2\) times the projected norm. Since \(2^L\) dominates every polynomial in k, a count or contrast lies beyond \(k^2\) widths by \hyperref[sec:masses-contrasts]{the contrast identity}. The discarded term is at most \(e^{-\Omega(k^4)}\). In particular every marked vertex is heavy. There is no approximation in the heavy or donor tests. For light children in a sum test use their actual consumption residues. All squared comparisons can be made with integers in the design.

Store the donor bit and the birth heavy and mark bits for the site and its children at an irregular merge, with analogous data at a heavy native. Absence specifies the light case. This fits a word. Use entering marks through the edit, refreshing after any announced forecast correction. A single lane correction affects its own site and boundedly many receivers. A color has one destination per cut, with at most \(3r\) further bits after its root before the receiving root. Notify the parents too, maintaining both copies. A birth bit can change with unchanged consumption, and a consumed argument or label can change without a change of birth bit. Both require notice. Changing only a mark changes no mathematical code. Access must provide the entering classification and inverse before using the new interpretation of the same bits.

\unithead{evaluation-capacities}{Capacities}{Capacities}
For a target y below use a specified rational approximation \(\widetilde y\) of absolute error below \(1/4\), and take \[
 \operatorname{cap}(y)=\lfloor\widetilde y\rfloor+2,
 \qquad y\le\operatorname{cap}(y)\le y+3.
\] Use \hyperref[sec:masses-evaluation-in-the-design]{mass evaluation}, applying the observation rule at the point of evaluation for a numerical label. The following targets have overall scaling \(2^{O(k^2)}\) or less, and values of \(O(k)\) integer bits.

\begin{itemize}
\item
At a native use the capacity of \(R_0((1+n_+^{-H_0})b_i(c)+n_+^{-H_0})\) for the source index. Allow every integer c in the clipped interval. This dominates \hyperref[sec:geometry-cancellation]{the required number}. Neighboring capacities have ratio \(1+o(1)\) by the adjacent mass estimate and the additive floor.

\item
Give every vertex the same integral birth scale \(L^\circ=n_+^{F}\). For each participation in a spacing change as one of its two endpoints replace its scale \(L_v\) by \(\lceil(1+n_+^{-e})L_v\rceil\). Fix an integer \(e\ge40\) and take F sufficiently large for every subsequent scale requirement, in particular \(L^\circ\delta\ge n_+^{e+100}\). There are \(O(Nh)\) changes, each with factor in \([1+n_+^{-e},1+2n_+^{-e}]\), so they cost \(o(1)\) bits in total. At each stage use the label radix \[
                       R_v=\operatorname{cap}(L_v F_v).
  \] This depends only on the local type, stage and z.

\item
The individual native split radices with fair mass \(\mathsf B_{l\tau^2}\) and dyadic summands can even use exact ceilings, since all trial counts there are polynomial in k.

\end{itemize}
A useful quantitative estimate holds everywhere, even for hypothetical inputs. Put \(d=(|\Delta x_v|+\|\Delta Y_v\|_2)/s_v\le k^{-20}\). Then \[
 \frac{F'_v}{F_v}=1+O(\sqrt k\,d+hk^6/s_v+k^4/x+n_+^{-20}) .       \tag{1}
\] Here x without subscript is the reference expansion. If both variable parts are at most \(\delta n_+^{-20}\) use the floor. Otherwise the larger forces radius \(O(\sqrt k)\) by the mass and tail estimates. Since projection contracts, the change of radius is \(O(d)\). Apply \hyperref[sec:masses-binomial-masses]{the local approximation} to every factor at both points with the same prefactors. This gives (1) already for the variable parts, hence also on adding the floor. At the same scale for two images as in \hyperref[sec:pressure-incidences-and-spacing]{the displacement bound}, \[
                         |\Delta\log R_v|\le k^{-10}.
\] Indeed \(d=O(k^{-49})\), the first three errors are \(o(k^{-11})\), and the capacities add relative error at most \(3/(L^\circ\delta)\).

\unithead{evaluation-tabulation}{Tabulation}{Tabulation}
The nominal and reference types, height, stage and spacings have polynomially many choices in k. Index unmarked computations by z divided by \(Z_j\), and a marked one by a single symbol. Add any local shifts in grid units. For an unmarked input the same calculation on the same absolute tuple uses identical public type data, term order and dyadic rounding. No answer depends on the unknown common offset of a vector. All one-vertex arguments number \(2^{O(hL)}\), even allowing additional \(O(hL)\)-bit fields. All children together still cost \(2^{O(bhL)}=2^{o(k)}\). Arbitrary bit strings outside the specified ranges can be given default replies. A public argument may refer to a count of size exponential in k, but the only factorials exceeding polynomial length in their \emph{argument} use the polynomial-time mass procedure. Thus all shared bits, design time and additional design bits are \(2^{o(k)}\) in local units. Calls take constant time with bounded registers. This includes the short conversions from signed residues and forming whole test masks from supplied observations. It does not include obtaining the observations from stored fields, or learning a lift of a residue.

\subsection{Promotions}\label{ch:promotion}
We change the spacing in one star by operations on pairs. Almost every pair can be treated by two separate divisions. The other cases include those requiring a physical move. To locate all moves before we have the numerical inverses, we will arrange that the latter cases leave visible evidence in a few high digits.

\unithead{promotion-one-lane-at-a-time}{One lane at a time}{One lane at a time}
Use \hyperref[sec:pressure-incidences-and-spacing]{the promotion heights}. The center v at time t and height j has h receivers at time \(t+1\), height \(j-4r\). They exist since \(n_{t+1}=n_t-r\) and \(j\gg4r\). At this cut form all births first. With y the current center vector, the arguments for stage i are \[
  x_v=a_v-I_v+\mathbf1^\top y,\qquad
  x_i=a_i+\mathbf1^\top Y_i-y_i ,
\] where i here denotes receiver i. The receiver vectors stay fixed. Process the h lanes in order. A fresh label is supplied at each birth by dividing an independent generator. The rule on \textbf{vectors} can be executed by increasing promotion height. Indeed trace to the preceding promotions or natives contributing to a birth. For the center input I the preceding height can be as high as \(j+4r\), but there is no promotion in \((j,j+4r]\) by spacing, or at j there by parity. The receiver uses its paired lane and its own vector. The other dependencies all start strictly lower.

Write \(q=p_v,\ m_v=q/\lambda_v\) and in this subsection use K for the auxiliary digit size. Put \[
    A_h=\lfloor H(j)/10^6\rfloor,\qquad
    (\log M,\log M_*,\log K)=(100,120,24)A_h .
\] The new division unit is \(qM_*\). The entering unit \(\pi=\lambda_v M_{*,\rm old}\) starts at \(P^{15}\). It divides q by \(15A=o(J)\) and \(\log M_{*,\rm old}\le120H(j)/10^6<\log m_v\) for subsequent promotions. At every height \(j\ge J\) both units where applicable are at most \(T(j)2^{-H(j)/20}\) by the rule at production and monotonicity.

Supply signed lifts of birth lanes \[
 y_i^{\rm in}=\lambda_v w_i=qX_i+d_i,\qquad
 d_i=\lambda_v l_i,\quad l_i\equiv w_i\bmod m_v,\quad |l_i|<m_v .
\] Stage i changes just that lane to \(qU_i\), where \[
     U_i=X_i+M\epsilon_i,\qquad
                \epsilon_i\in\{0,\operatorname{sgn} d_i\}.
\] Call the first choice stationary and a nonzero second choice a move. The displacement is at most \(q(1+M)\), within the required bound by \(1/8>1/9+100/10^6\). Both endpoints have widths \(s,\sigma\) at least \(q2^{H(j)/9}\), allowing for the height loss of \(4r\). In particular they exceed \(qMK^3\) by a diverging factor. Also \(M\ge K^3,\ K=k^{\omega(1)}=2^{o(k)}\) and \(h\log M_*=o(k)\).

\unithead{promotion-reserving-moves}{Reserving moves}{Reserving moves}
Fix the other lanes, the lift and the side data. Work on the whole integer line in \(X_i\). Orient the physical coordinate by the sign of \(d_i\), taking either sign at zero. Write z for the stationary position in this coordinate, \(d=|d_i|\) and \(H=qM\) locally. Then the entering point is \(z+d\) and the successor stationary point \(z+H\). Take the two endpoint weights \(F_0,F_1\) along this line, center first, at birth spacings throughout. Use the \hyperref[sec:evaluation-capacities]{integer capacities} with scales \(L_0,L_1\) at entry, and increase both scales at output. Write \(R_a,S_a\) for the entering and stationary output radices for \(a=0,1\), and \[
                B=K^2R_0R_1,\qquad D=K^2S_0S_1 .
\] We claim there are computable integer reservations \(r(z)\) at all stationary points satisfying \[
 \begin{aligned}
   |R_a/S_a-1|&\le K^{-2},\\
   0\le r(z)&\le B/K^2,\qquad r(z-H)\le D/K^2,\\
   B-r(z)+r(z-H)&\le D .
 \end{aligned}                                                   \tag{1}
\] At \(d=0\) take all reservations zero.

To see this, write \(f=F_0F_1\ge\delta^2\). Uniformly over the line, \[
 H^k\|\nabla^k f\|_\infty=n_+^{-\omega(1)},\qquad
      F_a(z+u)/F_a(z)=1+O(\sqrt k/K^3)\quad(|u|\le H).
\] For the first estimate expand f. The variable factors are count masses and the center contrasts containing this lane, translated or reversed. Divide by the peaks, whose product with the spacings and factors of two is bounded by \(2^{O(h)}\) by the width estimates. Use \hyperref[sec:masses-differences]{the difference bound} with widths at least \(HK^3\). For the second use (1) of \hyperref[sec:evaluation-capacities]{Capacities} with relative distance \(O(K^{-3})\), \(s_v,s_i\ge HK^3\) and \(H\ge M\ge K^3\). Let A average over offsets \(0,-1,\ldots,1-H\) and \(A^*\) use the reverse offsets. Put \(T=I-AA^*\) and \[
                 p=\sum_{j=0}^{k-1} T^j A^* f .
\] Then \(Ap=f-T^k f\), and the error in supremum norm is at most \(H^k\|\nabla^k f\|_\infty\). Indeed T averages differences over at most H steps, each a sum of unit differences. The coefficients defining p sum to one, have support within \(kH\) and absolute sum at most \(2k^{3/2}\). For the last bound apply the operator to a spike of height one. After \(A^*\) its Euclidean norm is \(1/\sqrt H\). Each T contracts that norm since \(\|Ty\|^2=\|y\|^2-2\|A^*y\|^2+\|AA^*y\|^2\). Sum the k bounds and use Cauchy's inequality on the support. It follows that \(Ap=f(1+n_+^{-\omega(1)})\) and \(p=f(1+o(1))\), using the variation estimate over k intervals.

Send the real amount \[
             g(z)=K^2 L_0L_1 H^{-1}\sum_{a=1}^d p(z+a).
\] It is nonnegative and at most \(O(d/H)=O(1/M)\) relative to B at origin or D at destination. Cancellation gives \[
         g(z)-g(z-H)=K^2 L_0L_1(Ap(z+d)-Ap(z)).
\] Thus the load \(B-g(z)+g(z-H)\) is \(K^2L_0L_1 f(z)(1+O(n_+^{-e-100}))\), including the at most three additional choices per entering radix. Scale inflation therefore gives slack \(\Omega(n_+^{-e}D)>8\). Taking \(r(z)=\max(0,\lfloor\widetilde g(z)\rfloor)\) for a specified approximation within \(1/4\) loses less than two at each end. Together with the variation estimate, \(M\ge K^3\) and \(K=2^{o(k)}\) this proves (1).

\unithead{promotion-evaluating-a-reservation}{Evaluating a reservation}{Evaluating a reservation}
Use \hyperref[sec:evaluation-observations]{Observations} separately at each endpoint with the specified point \textbf{z of the reservation}, for all samples in computing this one g. The integer can therefore be the same in both traversal directions. In particular the incoming reservation is always evaluated at the predecessor, even in a computation that has no access to its label. Translating the actual physical lane by u changes the counts by \(u,-u\) and the center projection by \(u\Pi e_i\). The receiver projection stays fixed. All required positions, including hypothetical adjacent points and extrapolation samples, are within \((k+6)H=o(\min(s_v,s_i))\) of the current stage. Actual z need not be known absolutely. Center and receiver tuples and the signed lift specify the arguments. The translations are grid multiples in the short local data, with \(O(L)\) bits per component by \(q\ge T(j)2^{-4L}\), \(qM<T(j)\) and the preceding spacing bounds. Unit offsets for interpolation are internal to design. Thus \(2^{O(hL)}\) cases suffice.

For clarity, this prescription also defines a single function on the entire infinite line. Arbitrarily large coordinates that meet the far test contribute just the constant term at the corresponding endpoint. Otherwise the tuple and its translates in this computation have \(O(k)\)-bit components. All samples can use the local evaluation procedure, with the same fixed precision and arithmetic order, regardless of how the tuple was obtained.

Even one interval of length H could be too long. Instead form a Newton polynomial of degree below k from the first k unit samples of f starting at \(z-(k+2)H\), rounded to \(k^4\) fractional bits. At integer offset \(0\le u\le(2k+6)H\) the error with exact samples is at most \[
                      \binom uk\|\nabla^k f\|_\infty
                                      =2^{-\omega(k)} .
\] Indeed the error vanishes on the initial k points with known kth differences. Sum successively using the binomial identity. The numerical errors including discarded terms contribute at most \(2^{-\Omega(k^4)+O(k^2)}\) since initial differences amplify by at most \(2^k\) and the basis entries have \(O(k^2)\) bits. Even the outer factor \(K^2L_0L_1=2^{O(k)}\) and the absolute coefficient sum leave error below \(1/4\).

Compute p and the final interval sum exactly \textbf{on this polynomial}. Each averaging or summing step takes polynomial time in k in the binomial basis by \hyperref[sec:masses-evaluation-in-the-design]{the same summation identity}, valid also for negative integer starts. Evaluate at k consecutive arguments and difference again. A common denominator grows by at most a factor H per average. There are \(O(k)\) averages, and the basis and shift matrices have polynomial dimensions and \(O(k^2)\)-bit integer entries before division. This proves polynomial design cost per argument and the required accuracy.

\unithead{promotion-integer-matching}{Integer matching}{Integer matching}
Supply genuine pairs \((u_0,u_1)\in[K]^2\), one per stage. On entering labels \(a_0,a_1\), divide \[
             u_jR_j+a_j=v_jS_j+a'_j,\qquad 0\le a'_j<S_j.
\] By (1) each quotient differs from its digit by at most one. Indeed the dividend divided by \(S_j\) is between \(u_j-1\) and \(u_j+2\), strictly below the latter. Also \(KR_j\ge(K-1)S_j\). If both quotients are below \(K-1\) output these quotients and remainders at the stationary point. These \textbf{ordinary} cases fill exactly the rectangle with sides \(c_j=(K-1)S_j\).

The \textbf{joint} inputs constitute the complement of the rectangle within sides \(KR_j\) in dividend coordinates. The joint outputs are its complement within sides \(KS_j\) using final digits and labels. The output maximum is exactly \(K-1\) in a joint, and the true maximum is at least \(K-2\). Thus on all pairs the maximum changes by at most one.

Both complements have size at least \(D/K\) since \(B/D=1+O(K^{-2})\). Take lexicographic orders. With sides \(b_j\) there are \(b_1-c_1\) positions per row up to row \(c_0-1\), starting at \(c_1\), then \(b_1\) positions per row starting at zero. These two ranges give rank and inverse in constant time. Use zero-based ranks. An input of joint rank a below \(r(z)\) takes joint rank a at the successor. Otherwise give it joint rank \(a-r(z)+r(z-H)\) here. The reservations fit and the remaining capacities suffice by (1). At inversion the first \(r(z-H)\) ranks come from the predecessor, the others from here. Thus the matching is injective with local inversion. Compose the stages before restricting to actual inputs. Keep exterior targets.

\unithead{promotion-traversal-and-changed-receivers}{Traversal and changed receivers}{Traversal and changed receivers}
The packed \textbf{common output} contains all h output pairs. Given the center output label, current vector and input, and the lifts, invert stages backwards. Identify the joint set by the maximum test. At an ordinary stage the center uses only its own division, splitting the right side by \(R_0\). The receiver also inverts separately if wanted, using its vector and the paired center lane. At a joint obtain the receiver output label and vector. Its incoming amount is this center lane. The entering lane differs from the current one by either \(d_i\) or \(d_i-qM\operatorname{sgn}d_i\). Compute joint ranks and reservations as above to determine which, undo the matching, and recover both labels and digits. A full center traversal obtains all its incoming digits and moves.

For updating, list in I every change of receiver entering label, generator, outgoing vector, paired birth lane, signed lift, stationary receiver radices or genuine pair including its translation. Include the birth changes even at unchanged post lane. Traverse the entering image with all old joints and open I too. Supply their new inputs as needed, recovering an old generator from its birth label and quotient if required. Proceed forwards. At unlisted formerly ordinary receivers the true digit, label and stationary receiver radices are unchanged regardless of the other center lanes. Their division therefore remains ordinary on the receiver side. A newly failed center division requests the formerly ordinary receiver at that index, undoing its old division to enter the joint. The others keep their output labels. Send notices including all moves in either view and all changed output labels.

One must skip runs of ordinary stages in the \textbf{RAM} too. Consider an interval between interruptions. In the forward direction supply the initial short center data, lifts and true center digits, certifying the receiver divisions. Stop before a failed center test. In the backward direction supply all ordinary output pairs instead. The stationary translations are predetermined. Neither series of center radices needs a receiver.

Freeze these short data, leaving the initial long center label A free. Along any branch the current label is \(A+c\). For a forward step branch on \[
                   vS\le uR+A+c<(v+1)S .
\] Add \(uR-vS\) to c on success. For inversion branch on \(uR\le vS+A+c<(u+1)R\) and add \(vS-uR\). Each has at most three choices. Intersect with the proper incoming label ranges too. The feasible initial A on each path form an integer interval. The disjoint terminal intervals, including gaps for invalid answers, number \(O(3^h)\). Store the stopping index, short data, packed answer digits and final offset, still of \(O(k)\) bits. A failed forward test keeps the incoming data before that test. No extrapolation past failure is needed.

Use \hyperref[sec:packing-arithmetic]{public predecessor} on the left endpoints. Each trie now has at most \(O(3^h)\) keys and there are \(2^{O(hL)}\) contexts including the indicated interval. Only actual prefixes allocate child arrays, so all shared bits, design time and extra design bits are \(2^{\beta k+o(k)}\) each in local units. Include all direct tables above. The traversal takes \[
              O(1+|I|+|J_{\rm old}|+|J_{\rm new}|)
\] time and receiver requests for joint sets J as indicated. Interrupt the runs at I, old joints and the first failed forward tests. Keep all short data in bounded registers. For a read omit the new joints. Build with all h receivers in \(O(1+h)\). This is a streaming interface. Old answers come in reverse order and proposed inputs are supplied in forward order. Keeping or reobtaining long answers, access to generators, ancestor codes and the realization of the traversal order are separate charges. There is no free array of h labels.

\unithead{promotion-recognizing-costly-stages}{Recognizing costly stages}{Recognizing costly stages}
Across an edit, \[
       \Delta U_i=(\Delta w_i-\Delta l_i)/m_v+M\Delta\epsilon_i .
\] If \(|\Delta w_i|<m_v\), the first integer has magnitude at most two. Keep both causes even on cancellation. The unsigned residues cost \(h\log m_v\) bits once at the parent or terminal. These do not determine the signed choices, which require a service of their own. Even before inversion they give \(y_i^{\rm in}\bmod\pi=d_i\bmod\pi\). A known move preserves access to any supplied physical modulus by adding the displacement. In particular modulo \(T(j)2^{100L}\) each spaced lane needs at most \(104L\) bits, so all h fit together.

For an unchanged pair, test on the entering output whether the maximum reaches \(K-3\). A negative excludes a move and even a joint at that lane in either view. A positive implies true maximum at least \(K-4\). Count each such lane separately. Treat a changed input pair or translation as positive with separate charge.

To obtain the pairs, take a genuine B-bit word W per lane with \(B\ge48A_h\). Translate by a supplied \(s\in[2^{A_h}]\) to form \[
              Y=(W+s2^{B-A_h})\bmod 2^B .
\] Unrank the leading \(48A_h\) bits as a pair ordered by maximum and then lexicographically, keeping the suffix literally. Rank the output pair in the same order as a proxy V. Maximum u occupies \([u^2,(u+1)^2)\), so rank changes by at most \(4K\). With \(\Delta=2^{B-2A_h-7}\), \[
        |2^{B-48A_h}V-Y|\le 2^B(4K+1)/K^2\le\Delta/16.
\] Each positive at unchanged data and each joint has a true digit pair with maximum at least \(K-4\), so \(2^B-Y\le 8\cdot2^B/K\le\Delta\) in the corresponding view. All rank conversions are short tables. A service choosing translations must provide shifts before a build and accept these proxy changes. To change a word open the center, its joints and the named receiver if ordinary. Rank the true pair, join the suffix, undo the translation, apply the change and translate anew. Both digits can jump. Send notices even when numerical inputs stay fixed. Count the output pair fields just once. These pointwise estimates leave the number of costly stages to be bounded by the translation service and the actual visits.

\subsection{Ordered inputs}\label{ch:populations}
An arbitrary change in one input digit should disturb very few wires. We first arrange many genuine digits in a common order so that a single replacement changes one statistic by at most a unit. We use the same order for two purposes. At a split, the statistic divides a signed sum. At a translation it is a high part of the ordered rank itself. Both use exact integer counts. The key to using this rule all the way to the largest translation is to cap its \textbf{full width}, including the suffix.

\unithead{populations-one-ordering}{One ordering}{One ordering}
Put \(p_I=C_p k,\ B_I=2^{p_I},\ \xi=n_+^{-12}\) with integral \(C_p\ge H_0+300\). A population has s genuine digits of radix \(B_I\), except for the first of radix \((1-\xi)B_I\), with \(k^2\le s\le n_+\). Divide each alphabet into two equal consecutive classes, sending the bit and the index within its class up a binary tree that divides numbers of leaves as equally as possible. At an internal vertex send a sum a of class bits and an index of radix \[
        K_v(a)=\left\lceil
         B_I^{-1}\sum_{i+j=a} K_l(i)K_r(j)\right\rceil.
\] Use the true half radices at leaves and zero sizes outside the feasible counts. Rank by increasing left sum i, then lexicographically by the two child indices. Divide by \(B_I\), keeping the remainder in a \(p_I\)-bit body, sending the quotient. Enumerate every label by sum then index, giving the \textbf{ordered rank} at the root. Only actual encodings have to invert, including inside the final possibly incomplete block. No sum needs a separate field.

Normalize each radix by \(B_I\). At a vertex on t leaves the resulting count profile is the fair binomial mass on t times \(1-\xi\) if it contains the discount, times one otherwise, plus nonnegative errors of total at most \[
             (1+(s+1)/B_I)^{t-1}-1=O(n_+^2/B_I).
\] Indeed each convolution adds at most \((s+1)/B_I\) by rounding. To bound the terms involving rounding, increase all initial masses to total one. Then every convolution has total at least one and the addition gives at most that multiplicative factor. This proves the claim. Hence every enumeration fits below \(2B_I\), and that of the root fits below \(B_I\). One root rank and the \(s-1\) bodies use \(sp_I\) bits, costing \(-\log(1-\xi)\) above the genuine price. If the rank is absorbed by another code, give that code its \(p_I\)-bit credit once.

The two uses are as follows.

\begin{itemize}
\item
\textbf{Slow words.} For a word of z bits, including every suffix kept by a guard, take \(s=2^{\lceil\log(k^2)\rceil+2z}\). Give the word the top z bits of the ordered rank and keep the remaining bits literally. A replacement changes the sum by at most one. Two adjacent sum intervals have combined length divided by \(B_I\) at most \(O(1/\sqrt s)+O(n_+^2/B_I)<2^{-z}\) by the \hyperref[sec:masses-binomial-masses]{peak estimate}. Thus the word changes by at most one without wrap. This pertains to the entire word \textbf{before} translation. A single tick can change both digits of a translated pair.

\item
\textbf{Native splits.} For each split of l colors in the balanced tree on h colors take \(a=l\tau^2,\ s=4a-1\), and \(D_l=\lceil16C\sqrt{ak}\rceil\) by integer squaring. Subtract \(2a-1\) from the class sum and clamp to \([1-D_l,D_l]\), calling the result t. A replacement changes t by at most one. For a signed input S give the left half \(z=\lfloor(S+t)/2\rfloor\), the right \(S-z\). At known difference \(d=2z-S\), the possible classes t are \(d,d+1\) intersected with the clamp range. Together they occupy one interval in root order, even allowing incomplete blocks. Use the rank in that interval as the split's private digit. It fits the radix \[
             R_d=\left\lceil B_I
               (2\mathsf B_a(d)+n_+^{-H_0})\right\rceil .
                                                                  \tag{1}
  \] Indeed before clamping the two probabilities add to \(2\mathsf B_a(d)\) by Pascal's identity. The fair sum differs from its mean by at least \(D_l-1\) on clamping. Each centered bit has exponential moment \(\cosh(u/2)\le e^{u^2/8}\) by the series. Markov's inequality at \(u=\pm4(D_l-1)/s\) bounds this probability by \(2e^{-2(D_l-1)^2/s}\le2e^{-120C^2 k}\). Both this loss and the count errors fit \(n_+^{-H_0}\). The digit is recovered by subtraction of the interval start, and t by one comparison inside it.

\end{itemize}
Use a fixed default with the last \(\lfloor s/2\rfloor\) class bits one, all others zero, always at index zero. Every subtree takes the first feasible left count and indices zero at its actual count. Thus all kept bodies are zero and the root index at its count is zero. At a native this gives \(t=0\), and at \(S=0\) also \(d=0\) and private digit zero. At a slow word the ordered rank divided by \(B_I\) is \(1/2+o(1)\) by symmetry and the peak and error bounds. Its leading z bits divided by \(2^z\) lie in \([1/3,2/3]\) eventually for the diverging z used here. Store the literal remainder relative to its public default if needed, undoing any bias before use. The leading word must still be installed in its own representation.

\unithead{populations-size-and-access}{Size and access}{Size and access}
Take a fixed dyadic \(\beta<\min(\epsilon,1/4)/2^{14}\), positive, decreasing it for other design bounds. At an absolute cut g require \[
     z\le C_z\lambda+g/100,\qquad
     z\le16\beta k+O(L+\lambda).
                                                               \tag{2}
\] These will follow by taking at most \(\lfloor\beta k\rfloor\) bits in the logarithm of the guard's size parameter. Direct positions have only leading bits. Then all population sizes are below \(2^{33\beta k}\) eventually, including the polynomial native sizes.

Tabulate every vertex and every count and pair of child counts for each public size. There are \(O(k)\) choices of z and polynomially many split types. All indices, radices, sums and cumulative starts have \(O(k)\) bits, even in forming the products, so the exact integer rule is cheap. For inverse lookup use \hyperref[sec:packing-arithmetic]{public predecessor} on starts, with chunks of \(\lfloor\beta k\rfloor\) bits, including when the lists are long. Use at most one array per actual prefix with maxima filled by scanning children, and insert starts in order. Even \(O(s^3)\) entries before tries, including all paths by target leaf and depth, give at most \(2^{101\beta k}\) local bits, preparation time and extra design bits each, over all sizes. Include public defaults. This one cap removes any need to approximate a large population's cumulative count distribution at operation time.

A read follows the indicated path from the root rank. At each step the body determines both child labels given the current label. For replacement, write the sibling enumeration modulo \(B_I\) in the consumed body, saving at most one extra bit per depth in a register stack of \(O(k)\) bits. At the leaf apply the change. Ascend, restoring the sibling from this representation and using the new pair to install the new body and propagate its parent label. Access costs \(O(1+\log s)\) and bounded registers. Reads need no writes. This procedure requires direct, replaceable bodies after their last use and access to the root rank. The caller must accommodate the interval between learning the new root and using it. In particular in-place access alone does not provide an edit on an immutable entering image.

There are \(O(Nh k^2 P^{50})=o(m/k)\) genuine digits for native splits. Allow \(O(k^q)\) slow words and other direct genuine fields per site for any fixed exponent q chosen before \(C_A\). At a coordinate \((g,t)\) the site count is at most \(mP^{-100}2^{-g/4}\) by \(e_t-g=e_0-g/4-3j/4\). Thus (2) and the size formula give \(o(m/k)\) digits over all \(O(k^2)\) coordinates if \(100C_A>q+2C_z+10\). All population discounts cost \(o(1)\) bits together. Actual assignment to distinct source leaves must provide both directions of access.

\unithead{populations-signed-paths}{Signed paths}{Signed paths}
At row i use the native splits top down from total \(S=I_i+c_i-a_i\), in increasing graph time. The h leaves give \(Y_i\). Conservation and the split rule give \[
 \mathbf1^\top Y_i=S,\qquad
 \|\Pi Y_i\|^2=\sum d^2/l
       \le(h-1)(16C\tau\sqrt k+1)^2\le 289C^2hk\tau^2 .
\] In particular \hyperref[sec:pressure-incidences-and-spacing]{the birth bounds} hold and E is the sink sum by cancellation. There is no promotion before the first merge. The numerical adjustments at later heights leave raw wires intact. Given the incident values, all split differences are fixed. Any combination of compatible root ranks gives these same wires since each child sum is prescribed. It suffices to give all incident residues modulo \(2^{10L}\) for the count and differences, centering the count around \(a_i\) and d around zero. The bounds W and \(D_l\) are polynomial in k. The entire list of incoming types and outgoing colors so reduced, with all its split information, takes \(O((b+h)L)=o(k)\) bits. Tables recover the projection, all interval types and the label radix, without a common absolute offset.

An elementary edit can change one direct count by one and one exterior digit anywhere. A population hit can thus change at most one split class by one, or tick one true slow word. At a visited row combine incoming changes and any direct count change. Cancel opposite signs here, keeping both incidences. Pass remaining units at fixed classes, then apply the possible class change at fixed input. At a split the left change on a substep is \[
       a=\left\lfloor(t-d+\Delta S+\Delta t)/2\right\rfloor,
       \qquad d'=d+2a-\Delta S .
\] Since \(t-d\in\{0,1\}\), one input unit goes to one child with the same sign even at negative S. A class change can start one opposite pair. Thus at most three directed unit paths suffice. Record every raw incidence with its sign before coalescing, including the receiving type or sink. Per time this gives at most three incoming and three outgoing units plus one direct change, and \(|\Delta E|\le1\). Each path extends one word on the common span. Indeed successive row names agree on overlap and both endpoints move forward. Fill unused earlier bits arbitrarily and append actual colors as discovered. Through stops and the two immediate splits, restrictions of a bounded number of such words suffice. Following the first \(O(D_t)\) spatial bits of each through the hierarchy takes \(O(k)\) sites altogether by \hyperref[sec:geometry-scales-and-order-of-choices]{the scale estimates}.

Number private split positions with \textbf{decreasing} indices in breadth-first order. At each depth visit the splits with live units and any split hit by a class replacement, including one off the paths. Visit in decreasing order, merging with a decreasing stream of joint indices from the private code. Recover t at the entering difference, then use the formula in registers. This needs at most three path states and one separate split hit. There are \(O(1+\log h)\) visits besides joint indices per row, hence \(O(k)\) over the \(O(k/\lambda)\) times. A bounded number of isolated whole rows also fits. Cost of obtaining the incident residues, joint stream and numerical notices is separate.

On replacement use the new interval start for each changed private digit even when the root class stayed fixed. Include every index hit, wire difference change and shift notice, joining any suffix with its translated prefix before undoing the shift. An unchanged root rank can still require restoring changed bodies below it. In (1) a bounded change in d changes \(\log R_d\) by \(O(\sqrt k/\tau+n_+^{-40})<1/h\). Indeed the adjacent fair mass ratio at these differences is \(1+O((D_l+1)/a)\), adding the fixed floor can only decrease variation, and relative rounding costs at most \(n_+^{H_0}/B_I\). Thus these paths will permit bounded work per changed private position once the joint counts and body accesses are paid.

\subsection{Reading one digit of a product}\label{ch:private}
A native has a private digit at each split of its color tree. A merge has one per child. The digits are long, and their radices vary with the data. We need a fixed area supporting individual requests and small edits. There are two issues. A change of one radix can slide many field boundaries. Also a partially filled field can lose almost one bit, too much when repeated at every site. We stagger the rounding of the boundaries, then combine the partial fields using a bounded carry and one common rank. The rank will include the information used to issue a fresh label.

\unithead{private-staggered-cuts}{Staggered cuts}{Staggered cuts}
For \(1\le\ell=o(k)\) positions let \(\Omega(k)\le\log R_i\le w_i=O(k)\), with integer radices and fixed bit allowances. Write \(M=\sum w_i\), \(A_{\rm bit}=M-\ell\). With a fixed nonnegative integer cap \(L_c=O(k)\) set \[
 \begin{aligned}
    d_i&=w_i-\log R_i,\qquad
    D_j=\sum_{i\le j}\lfloor d_i+j/(\ell+1)\rfloor,\\
    F_j&=\min(D_j,L_c),\qquad
    u_j=\sum_{i\le j}(w_i-1)-F_j .
 \end{aligned}
\] In the \(A_{\rm bit}\)-bit area give field i the interval \([u_{i-1},u_i)\) of length \(p_i\), followed after all fields by a common suffix of \(F_\ell\) bits. Write \(P_i=2^{p_i},\ \widetilde R_i=\max(P_i,R_i)\) and \(s_i=\widetilde R_i/P_i\). Then \(p_i=\Theta(k)\) and \[
 \sum_i\log s_i\le2\ell,\qquad
 \begin{cases}
 \widetilde R_i=R_i\ \text{for all i} & F_\ell<L_c,\\
 \prod_i\widetilde R_i\le 2^{M-L_c+\ell} & F_\ell=L_c.
 \end{cases}                                                    \tag{1}
\] Indeed the increment of D at i lies in \([d_i-1,d_i+i]\). Without clipping this gives \(p_i\le\log R_i\). In general \[
       \sum_i(1-d_i+\Delta F_i)_+
                \le\ell+D_\ell-\sum_i d_i\le2\ell
\] using prefix increments. The product bound follows by \(\prod_iP_i=2^{A_{\rm bit}-F_\ell}\). When a radix changes by at most \(1/(\ell+1)\) in log it affects at most one cut. Indeed the affected phases \(j/(\ell+1),\, j\ge i\) lie in a half-open arc of that length modulo one. An aggregate change can affect only cuts so identified. Floors use comparisons of integer powers with exponent \(\ell+1\) in design.

\unithead{private-private-fields-and-a-common-rank}{Private fields and a common rank}{Private fields and a common rank}
Give each private input \(x_i\in[R_i]\) a \textbf{token} \(\omega_i\in[K]\) where \(K=2^{24A_m}\), \(A_m\ge\lambda,\ \ell A_m=o(k)\). We also encode \(y\in[G_q]\), with \(\log G_q=O(k)\) and \[
                      G_q\ge 2^{L_c+(\zeta+6)k}
\] for a fixed positive integer \(\zeta\). The output besides the area consists of a proxy vector \(V\in[K]^\ell\) and a common rank less than \[
 U_{\rm p}=\left\lceil(1+n_+^{-(\zeta+4)})G_q
                   \prod_i\widetilde R_i/2^{A_{\rm bit}}\right\rceil.
                                                               \tag{2}
\] Always \(|V_i-\omega_i|\le1\). Divide the interval \([0,K\widetilde R_i)\) into pieces of length \(P_i\). If there is a short final remainder of length r, combine it with the preceding piece and divide their union into \textbf{two equal} pieces. Both K and \(P_i\) are even, so \(2\le r\le P_i-2\), and the new lengths lie strictly between \(P_i/2\) and \(P_i\). This gives exactly \(\lceil K s_i\rceil\) pieces. Write \[
   \omega_i\widetilde R_i+x_i=l_i(z_i)+t_i,\qquad
       0\le t_i<r_i
\] using the start and length of piece \(z_i\). This costs one division and at most one boundary correction. Call i joint if \(r_i<P_i\). A joint lies within the last \(2\widetilde R_i\) positions, so \(\omega_i\ge K-2\). Otherwise \(l_i(z_i)=z_iP_i\). Keep the nonjoint \(t_i\)'s literally in their fields.

Start a carry b at y. At each joint in increasing order divide \(b r_i+t_i\) by \(P_i\), keeping the remainder in field i and replacing b by the quotient. Reverse by division by \(r_i\). The carry never grows and finishes below \[
                   \left\lceil G_q\prod_i(r_i/P_i)\right\rceil+\ell
\] since the new carry is below \((b+1)r_i/P_i\).

For every tuple z with \(z_i\in[\lceil K s_i\rceil]\) give row z and column V their intersection sizes \[
 a_i=\big|[l_i(z_i),l_i(z_i)+r_i)\cap
       [V_i\widetilde R_i,(V_i+1)\widetilde R_i)\big|.
\] For positive product allocate \(\lceil G_q\prod_i(a_i/P_i)\rceil+\ell\) places in this cell, otherwise none. Regard the final carry as an ordinal in row z in column order. Every row has enough places since \(\sum_{V_i}a_i=r_i\). Output the resulting column V. Both the token and proxy intervals meet the same interval of length \(r_i\) no larger than their own, proving proximity. Each column has at most \[
 G_q\prod_i s_i+(\ell+1)\prod_i(s_i+4)
                \le(1+n_+^{-(\zeta+4)})G_q\prod_i s_i
\] places since \(\sum_{z_i}a_i=\widetilde R_i\), at most \(s_i+4\) terms are positive (at most two new pieces) and \((\ell+1)5^\ell=2^{o(k)}\). Use the ordinal in the column in row order with the same within-cell order. Its low \(F_\ell\) bits are the common suffix. Its remaining part fits (2). Use lexicographic tuple orders throughout. The reverse recovers z, hence all joint indices and the final carry, before touching private fields.

Assume the public parameters and current radices are specified by a packed description of \(o(k)\) bits expandable in \(2^{o(k)}\) design time and bits. The row entry widths sum to at most \(\ell(\log K+1)+2\ell=o(k)\) by (1). The column vector, field endpoints and masks also take \(o(k)\) bits since \(\ell\log k=o(k)\). For both orders tabulate each positive cell's start and its opposite start. Starts have \(O(k)\) bits even in a row since it has at most \(K^\ell\) cells of size at most \(G_q+\ell\). Use \hyperref[sec:packing-arithmetic]{predecessor} on these short lists, transferring the within-cell offset. Exact products during design have polynomial bit length. All shared bits, design time and extra design bits are \(2^{\beta k+o(k)}\) in local units with the chunk fraction of \hyperref[sec:populations-size-and-access]{Ordered inputs}.

\unithead{private-access-and-replacement}{Access and replacement}{Access and replacement}
With common fields supplied, read a nonjoint pair individually or obtain the joint pairs in decreasing order and then y. Each step costs constant time. Build from an increasing stream. Recover any pair from its literal \(t_i\) by dividing \(l_i(z_i)+t_i\) by \(\widetilde R_i\).

For replacement supply both packed contexts, fixed allowances, token widths and cap. Let I contain every change of \(R_i,x_i,\omega_i\), with the small log changes of \hyperref[sec:private-staggered-cuts]{Staggered cuts}. Supply the new y after recovery of the old one. Supply changed pairs in increasing order, allowing each to depend on its own old pair by a bounded-time rule.

\begin{enumerate}
\item
Save z and the final carry. Undo the old joint sequence backwards, writing the recovered literals in place. Now all fields are literal and no old suffix read remains.

\item
Visit I, the old joints and both indices touching each moved cut, in increasing order. At the final cut include just the last index. Outside this union the fields are nonjoint and unchanged in both views. Decode the old pair, apply the change and encode. Pass the new carry through exactly the new joints. Repack any skipped short z entries together by a mask table. Finish in the new common order.

\item
Along each consecutive run keep the old literal data in \([u_i,\max(u_i,u'_i))\) after step i, ignoring any obsolete suffix. At most \(L_c\) bits are live. Use the saved prefix and the intact rest to read the next old literal. Before each write form the new buffer from the old buffer and the intact rest. Previous writes never extend beyond the preceding new endpoint. The buffer starts empty and is empty at each gap since its adjoining cut does not move. Preserve current boundary bits.

\end{enumerate}
Thus cost is constant plus \(O(|I|)\) and constant per old joint, with bounded registers. This does not permit unpriced scattered dependencies or further access to arbitrary old fields. For example in \hyperref[sec:populations-signed-paths]{Signed paths}, a read of a visited nonjoint needs its own field only. The decreasing joint traversal can supply routing before a separate rewrite. Then the new interval index is the old digit plus the difference of the public starting offsets, with any root replacement applied to the intermediate ordered rank. Only the affected digit and supplied notices are needed. For a merge the analogous use requires supplying the changed child labels or computing each from its own old label.

\smallhead{private-repeated-access-to-an-intact-product}{Repeated access to an intact product}
After one reverse traversal a correction string of constant bits per joint permits \textbf{any} private digit to be read in constant time given common data. This is why we prevented arbitrarily short pieces. The string is a temporary expense of the caller on products it wants to revisit.

Write \(b_i\) for carry after field i and \(Q_i=\prod_{j>i}(P_j/r_j)\). Then \[
        |b_{i-1}-(P_i/r_i)b_i|<2,\qquad
        |b_i-Q_i b_\ell|<2^{\ell+1}
\] by reversing a step and summing a geometric bound. Tabulate \(D_i=\lfloor2^a Q_i\rfloor\) for a fixed \(a=O(k)\) with \(2^a>G_q\), using each context and row. Set \(h_i=\lfloor b_\ell D_i/2^a\rfloor,\ c_i=b_i-h_i\). Then \(c_\ell=0\), \(c_i\) uses \(O(\ell)\) bits, and \[
                  c_{i-1}=\lfloor(P_i/r_i)c_i\rfloor+\nu_i .
\] Here \(|\nu_i|\le10\) because the carry error is below two, each \(h_i\) differs from \(Q_i b_\ell\) by less than two, and \(P_i/r_i\le2\). At a nonjoint take \(\nu_i=0\). Compute and keep only these signed corrections in joint order. The short row, context, corrections and one index determine \(c_i\) by this recurrence without using \(b_\ell\). Tabulate it. Recompute \(b_\ell\) from the common data and use the one indicated coefficient to obtain \(b_i\), hence invert its field, in bounded time. The reverse pass and stored record cost \(O(1+\#\text{joints})\) time and bits respectively, besides working registers and the caller's locator.

\unithead{private-price-and-releases}{Price and releases}{Price and releases}
Fix \[
  a'=u+200,\quad \zeta=4a',\quad
  c_0=H_0+C^2+10a',\quad L_c=(3c_0+\zeta+6)k .
\] Increase \(C_{\rm idx}\) to at least \(10c_0\), take \(e=40,\ L^\circ\ge n_+^{10c_0}\) in \hyperref[sec:evaluation-capacities]{Capacities} and give each birth a genuine generator of radix \(G=L^\circ n_+^{100c_0}\). Divide this integer by the birth radix \(R_v\). Its remainder is the fresh outgoing label. Combine the quotient with a source index in radix \(R_s\) as y with \[
                          G_q=R_s\lceil G/R_v\rceil .
\] Use the full product even if the last block is incomplete. The label and quotient are both necessary to retrieve the generator.

\begin{itemize}
\item
At a native use \(X_s=R_0\) of \hyperref[sec:geometry-cancellation]{Cancellation}, the indicated source capacity \(R_s\) and the \(\ell=h-1\) private split digits (1) of \hyperref[sec:populations-one-ordering]{Ordered inputs}. Set \(B_i=B_I,\ w_i=p_I,\ D_R=D_P=1\).

\item
At a merge take \(X_s=R_s=1\). For the \(\ell\) children use their consumed labels, \(B_i\) their scales at consumption, \(R_i=\operatorname{cap}(B_i F_i)\) and \(w_i=\lceil\log B_i\rceil+2\). With \(d=h(\ell-1)\), entering unit \(\pi=\lambda_v M_*\), child promotion multipliers \(m_i=p_i^{\rm final}/\lambda_i\) using final spacings, and a public exposure modulus \(R_{\rm exp}\) divisible by \(\pi\), require \[
   C_v=\prod_i m_i^h,\quad D_R=C_v(R_{\rm exp}/\lambda_v)^d,
   \quad D_P=C_v M_*^d,\qquad 1\le D_P\le D_R=2^{o(k)}.
  \] Use \(M_*=P^{15}\) if no promotion below this merge has yet changed the outgoing spacing, including at the first promoting merge. Otherwise use the multiplier supplied by the last such promotion. At a promoting merge this is the \textbf{entering} multiplier of \hyperref[sec:promotion-one-lane-at-a-time]{Promotions}. These multipliers are powers of two.

\end{itemize}
The actual inputs meet the hypotheses above with \(\lambda\le A_m=O(L)\). The packed observations specify the radices. At a native \(\log R_i\ge 2k\) by the additive floor and is below \(p_I\) by the peak bound. At a merge use \(F_i\in[\delta,2]\). Changes of private radices satisfy the required log bound by \hyperref[sec:evaluation-capacities]{Capacities} and the split variation estimate. Also \(G/R_v\ge n_+^{100c_0}/3\).

Use an individual header with radix \[
 D_*=\frac{G X_s}{L^\circ}\frac{\prod_i B_i}{2^{A_{\rm bit}}},
 \qquad T'=2^{uk}\left\lceil
           \frac{(1+n_+^{-20})D_*}{2^{uk}D_R}\right\rceil,\qquad
 T_{\rm hdr}=(D_R/D_P)T'.
\] Here \(D_*\) is a price parameter and \(T_{\rm hdr}\) the radix. We have \(D_*\ge n_+^{100c_0}2^{-2\ell}\), so the volume of the area with this header is \[
   2^{A_{\rm bit}}T_{\rm hdr}
       =(1+n_+^{-20}+O(n_+^{-40}))
           \frac{G X_s\prod_i B_i}{L^\circ D_P}.               \tag{3}
\] The header has \(O(k)\) bits. Keep the low \(uk\) bits literal, taking the remaining factor into common radix conversion. Its log can exceed any fixed required multiple of k by increasing G uniformly. Total rounding losses in (3) cost \(o(1)\) bits over \(O(m)\) sites.

Here is the rank bound explaining this choice. From (1) and (2), \[
 \frac{U_{\rm p}}{D_*}
 \le(1+O(n_+^{-4a'}))\frac{R_s}{X_s F_v}
            \prod_i(R_i/B_i)+o(n_+^{-4a'}).
\] Indeed \(R_v\ge L^\circ F_v\), the generator ceiling has relative cost \(O(n_+^{-100c_0})\) and the outer ceiling costs at most \(1/D_*\). On saturation include the extra \(O(n_+^\alpha 2^{4\ell-L_c})\) from (1), using \(R_s/X_s\le2,\ 2^M/\prod_i B_i\le2^{3\ell}\).

At a native, the product is at most \(\mathcal G(Y_v;\tau)+O(hn_+^{-H_0})\) by (1) of \hyperref[sec:populations-one-ordering]{Ordered inputs} since the individual masses with their factors of two are below one. Also \(R_s/X_s\le b_v(c)+O(n_+^{-H_0})\). Since \(H_0>\alpha+4a'+1\), the rank bound is at most \((1+O(n_+^{-4a'}))f_v/F_v+o(n_+^{-4a'})\). At a merge the product is at most \((1+O(n_+^{-8c_0}))\prod_i F_i\). By \hyperref[sec:pressure-the-supply-from-rare-labels]{the supply inequalities} we have the following storage rules.

\begin{itemize}
\item
At a donor \(U_{\rm p}\le T_{\rm hdr}/2^{uk}\), using \(D_P=2^{o(k)}\) and \(e^{-C^2 k/10000}\le n_+^{-4a'}\). The low \(uk\) bits accept arbitrary contents. The same compressed \textbf{private rank} bound holds at both endpoints of a donor change or regularity switch. At a regular endpoint this concerns the private integer before applying the list code.

\item
At other natives the whole header suffices. At other irregular merges \(U_{\rm p}\le4D_*\le
  2^k T_{\rm hdr}\). Use the remainder modulo \(T_{\rm hdr}\) and a separate k-bit quotient.

\item
At a regular merge, \(U_{\rm p}\) fits an entry of integer length at least \[
          T'(1-n_+^{-20}/2) D_R
                 \left(\prod_i f_i/f_v+n_+^{-2a'}\right)
                                                                  \tag{4}
  \] since \(T'D_R\ge(1+n_+^{-20})D_*\). The header allows an exposure of radix \(D_R/D_P\) and a slot of radix \(T'\) for the list code.

\end{itemize}
Count G once per generator. The \(B_i\) factor pays for a population rank or cancels the child birth scale up to its promotion increases, leaving one \(1/L^\circ\) per root. The \(D_P\) denominator funds exactly d free residues in \([M_*]\) and the incoming child lift residues of total radix \(C_v\). Root lifts are still due. Tokens are the leading translated digits of slow words, with proxies accounted once in their place. The whole price requires the regular list code, guards for these tokens and any additional storage including sparse records. A release in (3) by itself supplies no dynamic access to the bits released elsewhere.

\subsection{Regular merges}\label{ch:lists}
A regular merge has one header and one actual split among many possibilities. Its private rank can be largest just where possible splits are densely concentrated. We allocate the slot in proportion to that concentration. There is a further constraint. To continue a numerical search we often need only the split, and we need it \emph{before} knowing all the data used to price the private rank. Two changes of integer list serve this purpose. One feature will also permit repeated requests. Even when both changes take their exceptional branches, the slot seen with just the \textbf{last} list gives at most four possible answers.

\unithead{lists-conditional-law-of-a-split}{Conditional law of a split}{Conditional law of a split}
Use the notation of \hyperref[sec:private-price-and-releases]{Price and releases} at a regular merge of arity \(\ell\), with \(d=h(\ell-1)\). Write R locally for \(R_{\rm exp}\). The consumed child vectors \(y_i\), incoming values \(I_i\) and counts \(x_i\) give parent birth vector Y and count X by summation. Put \[
 \bar I=\ell^{-1}\sum_i I_i,\quad
 u_i=y_i-Y/\ell-(I_i-\bar I)\mathbf1/h,\quad
 \mathbf1^\top u_i=(x_i-a_i)-(X-a_v)/\ell .
\] Use the first \(\ell-1\) blocks of u as free coordinates, restoring the last by zero total. Put \(s=s_v/\sqrt\ell,\ \sigma=\sigma_v/\sqrt\ell,\ S=\min(s,\sigma)\). The nominal variances for counts satisfy \(\sigma_i^2=\sigma^2+O(1)\) by consecutive sums. We will supply integer precisions \(\lambda\le A_0\le A_1=O(L)\) with \[
   \pi\mid R,\quad R\le Sk^{-100},\quad
   S\ge 2^{100A_1},\qquad
   \log((s+\sigma)/\lambda_v)=O(L) .
\]

Expose a vector \(Z\bmod R\) of multiples of \(\pi\), at radix \((R/\pi)^d=D_R/D_P\) in the header. Here and below a vertex can have a public \textbf{special} role independent of its numerical heavy and forecast bits. Require \[
 \begin{gathered}
     Z_*=Z-\pi\beta,\qquad c_*=c-\gamma,\qquad \pi q=Z-H,\\
     u=Z_*-c_*+e_*,\quad
     \max(\|e_*\|_\infty,\|\pi\beta-\gamma\|_\infty)
                    \le S2^{-40A_1},\qquad
     \|c-H\|_\infty\le S2^{-40A_0}.
                                                               \end{gathered} \tag{1}
\] Here \(\beta,H/\pi\) are integral, with \(\beta=\gamma=0\) unless special. The desired answer is \(\pi q\). Define a first point and center \((Z_*,c_*)\). The final point and center are \((Z,c)\) at special sites and \((Z-H,0)\) elsewhere. The change in point minus the change in center is \(\Delta=\pi\beta-\gamma\) or \(c-H\) respectively. Use \(A=A_1\) or \(A=A_0\) in the respective cases.

On each side fix the residue of the point modulo R. For point P and center C subtract \(R\lfloor C/R\rfloor\) from both, obtaining \(\widetilde P,\bar C\). Form classes modulo \(B_{\rm box}=R\lceil k^6(s+\sigma)/R\rceil\) on that grid, in lexicographic order of the nonnegative reduced point residues modulo \(B_{\rm box}\). For each take the representative with \(\widetilde P-\bar C\in[-B_{\rm box}/2,B_{\rm box}/2)^d\). The number of classes is \(2^{O(dL)}=2^{o(k)}\). To compute the box size one can compare the two square roots to rational thresholds by squaring with signs checked. The true points are these representatives since \(\mathbf1^\top u_i=O(\sqrt k\,\sigma)\) and \(\|\Pi u_i\|=O(\sqrt k\,s)\) by lightness, the \hyperref[sec:pressure-incidences-and-spacing]{displacement bound} and \(\Pi y_i=\Pi u_i+\Pi Y/\ell\). Match classes by adding \(\bar C_{\rm final}-\bar C_{\rm first}+\Delta\) to the first reduced representative and taking the final representative of the result modulo \(B_{\rm box}\). This is a bijection \(\phi\), by reversing the additions. It includes wraps and is the true correspondence on actual arguments.

Vary the first point on its grid keeping all side data in (1) fixed except the points, u and q. This adds multiples of R to the free child vectors and restores the omitted child by subtraction. At every such point \[
       D_R\frac{\prod_i f_i}{f_v}
             =R^d\frac{\prod_i b_i(x_i)}{b_v(X)}
                    \frac{\prod_i\mathcal G(y_i;s)}
                         {\mathcal G(Y;s_v)} .                  \tag{2}
\] Indeed \(\lambda_i m_i=\lambda_v\). Given compatible counts, the row totals are fixed and \(h-1\) entries per free child have prescribed residues. By \hyperref[sec:masses-contrasts]{Contrasts} the sum of the contrast ratio is \(R^{-(h-1)(\ell-1)}\) to relative error \(n_+^{-\omega(1)}\). The remaining restrictions give one residue per free count, with total X. By \hyperref[sec:masses-differences]{Differences} the count ratio sums to \(R^{1-\ell}\) with the same accuracy, using exact count convolution. Every denominator mass is at least \(n_+^{-O(1)}\) by parent lightness. Thus (2) sums to \(1+n_+^{-\omega(1)}\).

This still holds restricted to the representatives. Indeed for a vector w in the free coordinates, extended by zero block sum, use \[
       {\cal Q}(w)=\sum_i
          \left((\mathbf1^\top w_i)^2/\sigma^2+
                 \|\Pi w_i\|^2/s^2\right).
\] The induced norm lies between the free Euclidean norm divided by \(s+\sigma\) and that norm times \(\sqrt{\ell h}/S\). Outside the box at least one free coordinate of u has magnitude at least \(B_{\rm box}/3\) by (1). Then some child count or contrast lies beyond \(k^2\) widths from its center by the preceding identities and parent lightness. That mass is at most \(e^{-\Omega(k^4)}\). The remaining factors, grid powers and number of supported terms together cost \(2^{O(dk)}\) at most. Indeed the supported counts are nonnegative with fixed total, and contrasts and total determine each vector. All these ranges have \(O(k)\) bits.

\unithead{lists-three-lists}{Three lists}{Three lists}
One list N gives each first representative its required length from (4) of \hyperref[sec:private-price-and-releases]{Price and releases}, using \(\operatorname{cap}\) on that real expression. Then \[
                    \sum N/T'=1-n_+^{-20}/2+o(n_+^{-20})
\] since \(T'\ge n_+^{100a'}\) and the padding costs only \(n_+^{-2a'+o(1)}\) after normalization.

The two other lists use only their own center and residue with public data. On each side put \(w=\widetilde P-\bar C\) and use weights \[
   \Psi(w)=C_0 e^{-{\cal Q}(w)/2}+D_R n_+^{-2a'},
   \qquad
   C_0=R^d\frac{\prod_i b_i(a_i)\mathcal G(0;s)}
                       {b_v(a_v)\mathcal G(0;s_v)} .
\] Use the product over i of both child masses in the numerator. Approximate each weight to absolute error at most \(2^{-k^2}\). Normalize to \(T'\), floor and restore the total by adding one each to initial entries in the specified order. Write \(d_*,d_0\) for these integer lists on first and final representatives.

All entries are positive. On corresponding classes i, \[
    |N_i/d_{*,i}-1|\le2^{-16A_1},\qquad
    |d_{*,i}/d_{0,\phi(i)}-1|\le2^{-16A}.                       \tag{3}
\] For the proof, compare \(N/T'\) first to \(\Psi(u)\). Within \(k^2\) respective widths in every count and contrast, \hyperref[sec:masses-binomial-masses]{the mass estimates} give relative error \(O(k^8/S+k^5/x)\) in replacing (2) by \(C_0e^{-{\cal Q}(u)/2}\), with x the reference expansion. Indeed changing nominal child count variances to \(\sigma^2\) costs \(O(k^4/S^2)\) per exponent. Subtract the parent quadratic, using the identities for \(\mathbf1^\top u_i\) and \(\Pi u_i\). This gives precisely \(\mathcal Q(u)\). Outside the window both main terms are negligible against the padding, since then \({\cal Q}(u)=\Omega(k^4)\) by parent lightness. Including the slack and integer rounding, relative error is \(o(2^{-30A_1})\), using \(S\ge 2^{100A_1}\) and \(A_1=o(k)\).

Move u to the first centered representative by \(-e_*\), then to the final one by \(\Delta\), allowing a wrap in the second step. By (1) the two unwrapped shifts have induced norms at most \(k^2 2^{-40A_1}\) and \(k^2 2^{-40A}\). If either endpoint has norm at most \(k^2\), the change of quadratic is \(O(k^4)\) times the respective power of two. Otherwise both main terms are negligible. A wrap belongs to the latter case since a coordinate is large at both ends. These comparisons give relative errors \(o(2^{-30A_1})\) and \(o(2^{-30A})\) in the weights. Normalizing by each sum preserves the required estimates, since \(\sum N/T'\) is as above. Each normalized auxiliary weight exceeds \(n_+^{-3a'}\) even before multiplication by \(T'\). Consequently approximation and integer rounding leave (3) valid and every auxiliary entry above \(T'n_+^{-4a'}\).

Use \hyperref[sec:masses-evaluation-in-the-design]{mass evaluation} for these computations. The nominal and actual parent products of unscaled masses are at least \(2^{-O(k^2)}\) since there are \(O(h)\) factors, each at least \(2^{-O(k)}\). Thus even computing all factors separately to \(2^{-\Omega(k^4)}\) absolute accuracy, with support tests first, gives the claimed precision after products, division and scaling. For the exponential of the quadratic use the same series with the same large-negative cutoff. Everything in its argument is rational. Use dyadic approximations with \(2k^2\) fractional bits before list normalization. The cap for N uses the same approximations of its masses at the indicated design precision.

\unithead{lists-one-change-of-list}{One change of list}{One change of list}
Here is the integer operation used twice below. On the same ordered classes take positive lengths \(a_i,b_i\) with \[
 \sum a_i\le T'=\sum b_i,\quad
 K|a_i/b_i-1|\le\delta'\le1/16,\quad
 b_i b_j/T'\ge 2\quad\text{for all i,j}.
\] For each target row j partition \(b_j\) places into cells indexed by i in class order, of lengths \[
       P(b)_{ji}=\lfloor b_j b_i/T'\rfloor\quad(i\ne j),
       \qquad P(b)_{jj}=b_j-\sum_{i\ne j}P(b)_{ji}.
\] This depends only on b. We will recover a source class from a target place up to the two possibilities j and i.

At source i concatenate an integer \(u\in[K]\) and a rank \(v\in[a_i]\) to form \(x=u a_i+v\). If \(x<(K-1)b_i\), divide by \(b_i\), outputting the quotient in place of u and the remainder in row i. This fills all target places with quotients below \(K-1\). Otherwise output \(K-1\), called a flag. It always holds that the new digit differs from u by at most one since \(|x/a_i-x/b_i|\le\delta'\) and the digit is the clipped quotient. A flag therefore requires \(u\ge K-2\).

There remain \(b_i+e_i\) flag inputs in class i with \(e_i=K(a_i-b_i)\). Send fractional amounts \[
        f_{ij}=(e_i b_j-e_j b_i)_+/T'
           \le 2\delta'b_i b_j/T'\le P(b)_{ji}
                  \quad (j\ne i)
\] to rows j, keeping the rest in row i. The rest is at least \((1-3\delta')b_i\), and row j receives \[
       b_j+e_j+\sum_{i\ne j}(f_{ij}-f_{ji})
              = b_j+(b_j/T')\sum_i e_i\le b_j .
\] Fill deficits with one dummy source. The source and row totals and all bounds are integral, using the whole row size as upper bound on its own source and the dummy. In the bipartite graph of fractional entries every nonisolated vertex has degree at least two. Along a simple cycle increase and decrease alternately until one more entry is integral. This maintains all bounds and sums. Iteration with fixed tie order takes polynomial design work in the number of classes and bit lengths, since denominators still divide \(T'\).

Use for each off-diagonal transfer the corresponding cell prefix, then give the diagonal its first available places in the whole row. For each source use these intervals in target order, assigning its flag inputs in increasing x. This gives the required injection, invertible by the same sets of intervals. No array of \(T'\) entries is needed.

\unithead{lists-two-changes-and-four-possibilities}{Two changes and four possibilities}{Two changes and four possibilities}
Use \(A_m=A_1\) in \hyperref[sec:private-private-fields-and-a-common-rank]{Private fields}. Take leading prefixes at two distinct proxies. The first uses \(8A_1\) bits and the closing one \(8A\). Use positions one and two at a special site and one and last otherwise. Keep all other bits intact. Each change uses \(K=2^{8A_1}\) or \(K=2^{8A}\) as appropriate.

\begin{enumerate}
\item
Change N to \(d_*\) on single classes using the first prefix. Read the resulting place as a row-cell pair and offset in \(P(d_*)\), whether flagged or not. The pair contains the true first class.

\item
Relabel both coordinates by \(\phi\) and change the relabeled \(P(d_*)\) to \(P(d_0)\) on ordered pairs using the closing prefix, \textbf{even with a first flag}. Use the resulting place in target pair order as the slot in \([T']\). Each partition always uses its own canonical order before relabeling.

\end{enumerate}
The two applications meet the size and ratio requirements. Indeed \(P(b)_{ji}\) differs from \(b_i b_j/T'\) by at most the number of classes even on the diagonal. Thus each pair entry exceeds \(T'n_+^{-9a'}\), and even products of pair entries divided by \(T'\) exceed two. By (3) the first and second ratio errors are at most \(2^{-16A_1}\) and \(4\cdot2^{-16A}\) respectively, since rounding is smaller than the indicated tolerances.

Using only \(d_0\) and the slot, obtain a pair row p in \(P(d_0)\) and its cell index q' in \(P(P(d_0))\). The relabeled pair at the start of the second change is p or q'. Therefore the true final class belongs to \[
                         p_0,\ p_1,\ q'_0,\ q'_1 .
\] This holds simultaneously for all compatible earlier data. Two bits suffice to identify the right answer on a repeat, provided the same slot and final data are still available.

\begin{itemize}
\item
With no flag use \(p_0\). With just a closing flag invert the second change using both auxiliary lists and the correspondence, then take the first coordinate.

\item
With a first flag invert both changes, including the closing change regardless of its flag. Use the full side data. A closing flag at a special site also has permission to use full side data. Call these cases \textbf{early}, and just a closing flag elsewhere \textbf{late}.

\item
For a full inverse undo both changes to get the original private rank and proxies. Each flag is visible on its own installed prefix, with no stored flag bit. For a change keeping the entire first assignment fixed, unconditionally undo and redo the closing assignment on the auxiliary data alone, remapping the pair by the old inverse and new forward correspondences. Preserve the first prefix even if flagged.

\end{itemize}
A changed prefix differs by at most one from the corresponding private prefix. Accounting also for the private proxy error of one unit and the literal suffix, for a B-bit translated word Y the installed leading integer V of \(24A_m\) bits satisfies \[
       |2^{B-24A_m} V-Y|\le 3\cdot2^{B-8A}.
\] Use \(A_1\) for A here at the first position, and at positions without list changes. A flag at a position requires \(2^B-Y\le 3\cdot2^{B-8A}\) there, since the invoked prefix was at least \(2^{8A}-2\). These bounds are local. The work proof must bound visits to qualifying positions, including both prefixes.

\unithead{lists-information-used}{Information used}{Information used}
To read the final list, its reduced center and point residue suffice. At a special site supply c and H up to common translation by \(R\mathbb Z^d\) and the exposure. The true representative gives \(\pi q=\widetilde P-\bar C+(c-H)\). Elsewhere supply \(H\bmod R\) and the exposure. The final center is zero and \(\pi q=\widetilde P\). For a late flag one additionally needs \(c-H\), giving the first center modulo R and the correspondence. For an early flag or full inverse supply both reduced centers, both residues and \(\Delta\), the parent count and projection and \(e_*\). These give N before knowing the true split, by (1) and the identities for counts and projections. A forward call supplies the same data and its true class. A change of the closing assignment alone uses both versions of its auxiliary data. No numerical-only unflagged request asks for a private digit.

In each case we require the indicated arguments \textbf{packed} in \(O(bhL)\) bits in boundedly many groups with public types. The subsequent division rules must show how to obtain them. Given such inputs, all classes, pair and subcell sets, interval descriptions and orders can be tabulated for all contexts in \(2^{O(bhL)}\) work and bits before predecessor indexing. This includes integer rounding and the polynomial-time allocation in the number of classes. Invalid descriptions can have default answers. Keep the final partition indexed by its own data, the closing rule independent of N and the first rule independent of the correspondence. Include both flag directions, with all translations of nonempty intervals. By \hyperref[sec:packing-arithmetic]{public predecessor} on the starts, including equality, each operation uses constant time and bounded registers, and the shared bits, design time and extra design bits are each \(2^{\beta k+o(k)}\) in local units for the chosen chunk fraction. Ranks and lengths themselves take \(O(k)\) bits. This uses exactly the slot and exposure of \hyperref[sec:private-price-and-releases]{Price and releases}. The processing order and lifetime of any remembered answer remain to be given.

\subsection{Using open products during an edit}\label{ch:open}
The read order and write order of different products can conflict. We show how to open an entire collection of them. While open, each allows arbitrary individual replacement of its digits, even at joints. At the same time an old numerical search can still use its split. A constant number of bits per open product suffices beyond its own fields and priced mode record. In particular, opening \(O(k)\) products this way will require only bounded registers for those bits.

\unithead{open-interface}{Interface}{Interface}
Use \hyperref[ch:private]{Private fields}, with the two true endpoint contexts of an edit. Use the same generator and public widths on the two sides. In addition to the permanent installed representation there is a temporary one with the \textbf{entering parameters}. Give the current phase at each access.

\begin{itemize}
\item
Before opening, supply the entering inverse and the classification at both endpoints. Finish the old uses of any data being reassigned. During the opening supply the old packed parameters for each private call and the appropriate header access. No array of all the parameters is assumed. The numerical-only read specified below does not need this private context.

\item
While open keep the old translated tokens. A digit \(x_i\) or y may be read or replaced in constant time. The new integer must be legal at one of the two endpoints for that coordinate. For a native this requirement concerns the entire y after combining the quotient with the source index. The user of a digit must know its current meaning.

\item
Close after all old uses, with values in the true target ranges and both contexts supplied. Give the actual token changes. No list of earlier edits to the digits is needed.

\item
Allow access to the entry and target mode information and storage specified below, and to whole proxy groups with entering translations and final notices. Until closing, maintain the prescribed old numerical inputs including any required exterior data. Location of open products and accesses through other products have separate costs.

\end{itemize}
\unithead{open-permanent-order-and-temporary-digits}{Permanent order and temporary digits}{Permanent order and temporary digits}
Use the following order throughout, including on intact products. With \(\nu=12\lambda\) put the high \(\nu\) bits of every encoded private field in order at the start of the area. Follow these by the low parts in order and then by the common suffix. The low part of i lies in \[
          [u_{i-1}+(\ell-i+1)\nu,\ u_i+(\ell-i)\nu).
\] It has \(\Theta(k)\) bits. The \hyperref[sec:private-access-and-replacement]{replacement buffer} works unchanged on low parts since cut displacements are unchanged. Hold all high bits of the current product together in a register, repacking them before leaving on a direct replacement.

Use \textbf{old} values \(D=\widetilde R_i,\ A=P_i/2^\nu\) at one coordinate. Then \[
                         0\le x<(1+k^{-2})D
\] in either image by \hyperref[sec:evaluation-capacities]{Capacities} or the \hyperref[sec:populations-signed-paths]{native variation estimate}. Write \(\omega\) for the old translated token. In the open image we have the low part in radix A, a proxy v in radix K, and a common digit \(c_i\in[M_i]\) with \[
             M_i=\lceil(1+k^{-2})D/A\rceil+3,\quad
             M_i^{\rm cut}=\lceil D/A\rceil+1 .
\]

\begin{itemize}
\item
If \(x<D\), divide \(\omega D+x\) by A, writing the remainder in the low part. For quotient a put \(v=\lfloor aA/D\rfloor,\ c_i=a-\lfloor vD/A\rfloor\). Then \(v\in[K],\,|v-\omega|\le1\) since \(A\le D\). Also \(0\le c_i<M_i^{\rm cut}\) since \(vD\le aA<(v+1)D\). Invert by restoring a, adjoining the low part and dividing by D.

\item
If \(x\ge D\), take \(v=\omega\) and divide \(x-D\) by A, keeping the remainder and taking \(c_i\) to be \(M_i^{\rm cut}\) plus the quotient. This fits since \(M_i^{\rm cut}+\lceil k^{-2}D/A\rceil\le M_i\). The threshold distinguishes the two rules.

\end{itemize}
This first rule preserves the low part of every entering nonjoint. Its piece starts at \(z_i P_i\). Thus a is the concatenation of \(z_i\) with the high \(\nu\) bits of the literal remainder, available without reading the low part. Both pieces at a divided tail are joints.

\unithead{open-keeping-the-old-split}{Keeping the old split}{Keeping the old split}
Let \(M=\prod_i M_i\), form C in this mixed radix from all the \(c_i\) in order, and put \(J=yM+C\). We have \[
 M\le 2^{\nu\ell}\prod_i s_i\,
           (1+k^{-2}+4\cdot2^{-\nu})^\ell
     <2\cdot2^{\nu\ell}\prod_i s_i
\] since \(D/A=2^\nu s_i\). The product fits in \(o(k)\) bits by \hyperref[sec:private-staggered-cuts]{Staggered cuts}. For either image \(y<4G_q\) with old \(G_q\). Indeed at fixed scale the birth radices vary by a factor below two, so the generator quotient radices do too, with room by their size. The other factor at a native is the source capacity, also within a factor two for a count change of at most one. Use the high parts as one temporary bit range, then the old common suffix, for the low \(\nu\ell+F_\ell\) bits of J. By (2) of \hyperref[sec:private-private-fields-and-a-common-rank]{Private fields} the remaining quotient satisfies \[
         J_1=\lfloor J/2^{\nu\ell+F_\ell}\rfloor<8U_{\rm p}.
\] The following alternatives use only old parameters in encoding this integer.

\begin{enumerate}
\item
\textbf{Regular throughout.} Keep the old exposure in the header. In the slot of radix \(T'\) keep \(J_1\) modulo the old true final length \(d_{0,j}\), offset by the cumulative start of that class. Hold the quotient in four bits. For the true first class i let \(N_i\) be its length in the \hyperref[sec:lists-three-lists]{first list} and \(j=\phi(i)\). By (4) of \hyperref[sec:private-price-and-releases]{Price and releases} and (3) of Lists, \(U_{\rm p}\le N_i<2d_{0,j}\). Thus \(J_1<16d_{0,j}\). The slot belongs to j's interval of the final single-class list. No pair partition or prefix interpretation is used while open. The slot therefore always gives the old true class by predecessor on the cumulative starts. Together with the \textbf{unflagged} final inputs this still returns the old \(\pi q\), whatever y and x now mean.

\item
\textbf{Light native throughout.} Use the whole header with at most three more bits.

\item
\textbf{Donor in either image or regularity change.} Use the upper part of the header, with at most three additional bits by the two-image private bound of \hyperref[sec:private-price-and-releases]{Price and releases}. If the entering merge was regular keep its exposure and true \(\pi q\) in the mode record. Require that these packed versions and any required reduced data fit \(O(bhL)\) bits. An entering irregular merge keeps its old direct numerical data.

\item
\textbf{Irregular throughout without donation.} Use the whole header. The quotient is below \(32D_P\) since \(U_{\rm p}\le4D_*\) and \(T_{\rm hdr}\ge D_*/D_P\). Use \(O(1+\log D_P)\) bits of the mode record in place of the consumed supplement. Keep the old direct numerical data.

\end{enumerate}
The last two rules require real mode storage. For a fresh release first replace the header by the shortened part, holding the current arguments, then activate the released strip before acquiring a record there. Preserve all existing donor contents. Before restoring a final header that needs these bits, retire its strip and relocate any surviving contents. Use current owner locations throughout. These are requirements on the allocator, including on a transition. No field of a live sparse record can be used for unrelated scratch.

\unithead{open-cost-of-a-mixed-edit}{Cost of a mixed edit}{Cost of a mixed edit}
Open by undoing all old common assignments. Get the row, joint mask and carry. Use the high parts to convert all nonjoints together, leaving their low bits in place. Undo joints in decreasing order, immediately replacing each low part. The next step uses just its own field and the recovered carry. Finish with y and install the open data and proxies. Cost besides supplied services is constant plus constant per old joint.

To access a private coordinate obtain \(J_1\), join the low bits and divide by M. Recover the indicated common digit from C and invert with its temporary proxy and low part. Replacements keep the old token, modify the indicated low part and proxy and restore the common code. A whole y change needs neither low parts of private fields nor proxies. The old split is invariant in all these operations. A change to a native interval uses the old start to recover the rank, applies any replacement, then subtracts the new start. This must be done in the appropriate version of the coordinate.

To close, include in I every change of private radix or token and both fields incident to each moved cut where present. Outside I every \textbf{final} x is below the old D, even after arbitrary intermediate assignments. Recover a there from \(v,c_i\), without reading the low part. If \(KD\) is not a multiple of \(P_i\), the union of the two joint pieces starts at \((\lceil KD/P_i\rceil-2)P_i\), a multiple of A. Comparison of \(aA\) to this threshold detects exactly the new joints outside I. If there are no short pieces there are no such joints. At other positions outside I the new row entry is \(\lfloor a/2^\nu\rfloor\) and the high bits are \(a\bmod 2^\nu\). Neither the low part nor the carry changes there.

Visit I and the detected joints in increasing order. Read each old-width low part, undo the temporary code at the old parameters, apply any token change and encode at the true new parameters. Use the same buffer as before at cut displacements. Perform the final private assignment and both list changes where applicable. Cost besides supplied services is constant plus constant per changed radix, moved cut, token change or target joint. Earlier individual replacements are charged when performed. No separate fields for saved digits or touched sets are needed across calls.

Use the entering guard controls on all open writes. The temporary proxy differs by at most one unit of the token from the entering true token. This is enough for the proxy error bound even if the old proxy had undergone both prefix changes. Leave the kept suffix alone. Make all decisions requiring the old flags or old guard tests at a group before any such replacement. At closing use the target proxies under the same controls except at the bounded number of exceptional groups from the tick and shift, kept separately for the control update. A valid physical guard must support these logical replacements even in the presence of concealed data.

All simultaneous conversions of short tuples use tables on \(O(bhL+(b+h)\lambda)=o(k)\) bits. Indeed a at a coordinate has at most \(\log K+\nu+\log s_i+O(1)\) bits and \(\sum_i\log s_i\le2\ell\). The same applies to row entries, masked partial tuples and every mixed-radix conversion involving only C. Actual long fields are handled one at a time by bounded-limb operations. The extra tables take \(2^{o(k)}\) local bits and construction work. Besides the bounded phase and quotient bits per open product, one operation uses bounded registers. The caller must price locators, retention of external values and any recovery of contexts, including later access through a \textbf{closed} product. The procedure offers no inverse of the former list code once its slot has been reassigned.

\subsection{All roots in one rank}\label{ch:terminal}
The final counts are constrained by one total E. We must use that constraint even though there are only \(O(k)\) roots. Ignoring it would lose order k bits. We will need both read-only access and edits in arbitrary order across the roots. We use one format for the stored and editable versions. We only freeze a few choices until the end of an edit, including the count class used to encode a label. This requires widening each class by a constant factor \textbf{in the maximum defining its price}. Its grid step and its literal residue width stay fixed.

\unithead{terminal-interface}{Interface}{Interface}
At graph time t write \(j=n_t,\ T_j=T(j)\) and use subscript t for that time's root at consumption. Its data are the exact signed total \(u_t=\sum_i Y_{t,i}\), the residues \[
             (Y_t/p_t)\bmod D,\qquad D=2^{160L}
\] and the actual consumed label \(\ell_t\). The final root spacing is \(p_t=m_t\lambda_t\). By the incidences and \hyperref[sec:pressure-controlling-the-physical-fluctuations]{the physical fluctuation bounds}, \[
 \begin{gathered}
   u_{-1}=0,\quad u_{T-1}=E,\qquad
   x_t=a_t+u_t-u_{t-1},\qquad |u_t|,|Y_{t,i}|\le n_+^{12},\\
   T_j2^{-4L}\le\lambda_t\le p_t\le T_j,\qquad
   p_{T-1}=1,\qquad h\log m_t=o(k).
 \end{gathered}
\] Indeed the preceding root has completed all its sends before this root, and differences of successive totals telescope. The last tree consists of b natives and just one merge. The crude bound on totals follows by summing the bounds \(P^{52}2^j\) on count deviations.

Supply E to start. In \(O(T)\) work open a view giving \(O(1)\) access to the current tuple at any t. A read-only view never writes. In an editable view replace tuples in any order by complete tuples of either true endpoint. Use the two-image displacement hypotheses of \hyperref[sec:pressure-incidences-and-spacing]{Pressure}, including \(|\Delta E|\le1\) here. Only the latest tuple is available at each row. The mixed state need not itself be a true endpoint. Finish the final image before closing, which takes \(O(T)\) work. Keep the view in bounded registers during other calls. No previous version of a complete array or absolute lane vector is provided.

The price, excluding root lift residues, is at most \[
      \sum_t(\log L_t^e-h\log m_t)+\log b_m(m)+o(1),             \tag{1}
\] where \(L_t^e\) denotes the final scale and \(b_m\) the count mass on all mx reference trials. We count literal bits and the log of one radix digit with \(O(k)\) bits, to be converted together with the other fixed fields. In particular there is no separate final ceiling.

\unithead{terminal-the-total-grid}{The total grid}{The total grid}
Set \[
 S_t=P^{50}T_j,\quad
 X_0=2^{\lfloor k/2\rfloor},\quad
 X_t=S_t2^{-20\lambda}\ (1\le t<T),\quad X_T=1 .
\] Here the X's are grid sizes. We have \(.69 S_t\le\sqrt{a_t}\le 6S_t\). Consecutive grid sizes have log ratios \(O(\lambda)\) in magnitude, including both ends since \(n_0=k_- -100A-(k_-\bmod4)\) and \(n_{T-1}=4r\). Since \(n_{t+1}=n_t-r\) and \(50A-20\lambda>r+1\), we have \(p_t\mid X_{t+1}\) also at the last transition. Allow \(\log(X_{t+1}/p_t)=O(L)\) literal bits for \[
                    z_t=(u_t/p_t)\bmod(X_{t+1}/p_t).
\] At \(t\ge1\) use an escape if \(|u_t-u_{t-1}|>kS_t\). Store the exact predecessor \(u_{t-1}\) there. Otherwise take the class \[
       i_t=\lfloor u_t/X_t\rfloor-\lfloor u_{t-1}/X_t\rfloor,
                  \qquad |i_t|\le k2^{20\lambda}+1.
\] Given \(u_t\) this identifies its predecessor by \[
        u_{t-1}=X_t(\lfloor u_t/X_t\rfloor-i_t)+p_{t-1}z_{t-1}.
                                                               \tag{2}
\] Time zero has just one class \(*\) and no escape.

Use \(b_t\) for the actual reference count mass in a row. For all integer classes in the indicated range put \[
 \begin{aligned}
  W_t(i)&= X_t\max_{|z-a_t-iX_t|\le2X_t,\ z\in\mathbb Z} b_t(z)
                                   && (t\ge1),\\
  W_0(*)&=X_0\max_z b_0(z).
 \end{aligned}
\] An ordinary entering class has \(b_t(x_t)\le W_t(i_t)/X_t\) for \textbf{either} true endpoint. At entry the deviation from \(i_t X_t\) of \(x_t-a_t\) is below \(X_t\). At a positive time the true count changes by at most \(k^{-50}s_t=o(X_t)\), with \(s_t=\tau2^{j/2}\). On an escape \(|x_t-a_t|>(k-1)S_t\) in both images, regardless of what the current neighboring row contains. Then \(b_t(x_t)\le e^{-\Omega(k^2)}\) by the mass and tail bounds. At positive times \[
              \sum_i W_t(i)\le1+O(X_t/S_t)=1+O(k^{-20}).
\] Indeed compare each maximum times \(X_t\) with the mass of the disjoint block of length \(X_t\) starting at \(a_t+i X_t\). The difference is at most \(X_t\) times the sum of absolute first differences over the enlarged interval. Each difference is counted boundedly often, so \hyperref[sec:masses-differences]{Differences} applies. Finally \(a_0=m(1-\rho^{-1})/(1-\rho^{-T})+O(1)\sim m\). Thus by \hyperref[sec:masses-binomial-masses]{the mass formula} at the respective modes, \[
                W_0(*)=X_0(1+o(1))b_m(m)=\Theta(1).
\] This is where a single time containing almost the entire nominal load matters.

\unithead{terminal-local-rank}{Local rank}{Local rank}
Use \(L^\circ=2^{Fk}\), \(\zeta=1+2^{-30\lambda}\), so \(L_t^e/L^\circ\le\zeta\) by the scale rule. Set \[
 A_t=Fk-h\log m_t,\quad C_t=A_t+\log(p_t/X_t),\quad
 D_*=160Lh,\quad f=D_*+100\lambda,\quad g_t=C_t-f.
\] Hence \(g_t=Fk+o(k)\). Divide \(u_t/p_t=h q+v\) with \(0\le v<h\) and center the vector of residues minus q in \([-D/2,D/2)^h\), giving y. Define \[
        \Phi_v(y)=p_t^{h-1}\mathcal G(p_t y;s_t)
                              [\textstyle\sum_i y_i=v].
\] For each v the sum is at most \(1+n_+^{-\omega(1)}\) by \hyperref[sec:masses-contrasts]{Contrasts} on the full lattice with prescribed total \(p_t v\), since \(s_t/p_t\ge P^{25}\).

On an ordinary row \[
          \ell_t+1\le2^{C_t}\zeta W_t(i_t)\Phi_v(y)+2^{g_t}.
                                                               \tag{3}
\] Indeed without wrap in the centering the contrasts equal those of \(p_t y\), with indicator one. Use \(\lambda_t=p_t/m_t\) in the label bound. A wrap implies \(\|\Pi Y_t\|\ge p_t(D/2-1)\), forcing a contrast beyond \(k^2\) widths since \(s_t/p_t\le2^{4L+O(\lambda)}\). Even \(2^{O(hk)}\) scaling leaves the mass negligible. Thus the additive term covers any wrap, the floor weight and the three rounding units. No wrap detection is needed. At an escape \[
                     \ell_t+1\le2^{A_t-120k}
\] by the count tail, \(\delta\le n_+^{-160}\) and the peak bounds on the contrast factors \(p_t^{h-1}\mathcal G\le2^{O(h)}\). These inequalities hold at either endpoint with entering escape status and class.

Give each row \(g_t\) literal bits besides \(z_t\). At escape keep the predecessor as a signed \(12k+2\) bit integer, the residue vector and the short label at fixed offsets there. In an ordinary row use those bits for the low part of \(\ell_t\). For each \((t,v)\) reserve ordinal zero for escape, then successive intervals for \((i,y)\) in fixed order of lengths \[
              \operatorname{cap}
                     (2^f\zeta W_t(i)\Phi_v(y))+1 .
\] In an ordinary row use the ordinal at offset \(\lfloor\ell_t/2^{g_t}\rfloor\) within that interval. This fits by (3). Given the current total, the ordinal and low bits invert this rule, undoing the centering with \(q\bmod D\). Use \hyperref[sec:evaluation-capacities]{Capacities} with mass evaluation on integer arguments. For the maxima take the binomial mode clipped to the interval, with zero on empty support. All errors remain negligible even after \(2^{O(hk+f)}\) scaling. All table inputs including the ordinal occupy \(O(D_*+\lambda)\) bits. Neither the exact total nor the label is a table address.

Let \(K_t\) be the maximum ending exclusive ordinal over v. There are \(O(k^{21})2^{D_*}\) intervals per v, so \[
            K_t/2^f\le
      \zeta(1+n_+^{-\omega(1)})\sum_i W_t(i)+O(k^{-78}).
\] Use \(\beta_0=16\lambda\), store the low \(f-\beta_0\) ordinal bits literally and combine the high digits of radices \(J_t=\max(2,\lceil K_t/2^{f-\beta_0}\rceil)\) in one mixed rank, time zero least significant. Add one sentinel state. This is one radix \(1+\prod_t J_t\) with \(O(T\lambda)=O(k)\) bits. The literal row width is \[
       \log(X_{t+1}/p_t)+g_t+f-\beta_0
          =A_t+\log(X_{t+1}/X_t)-\beta_0 .
\] The log ratios telescope. At positive times \(J_t/2^{\beta_0}\le1+O(k^{-16})\) and at zero the bound is \(W_0(*)+O(k^{-16})\). Since \(\prod J_t\ge 2^T\), the total price is at most \[
    \sum_t A_t-\log X_0+\log W_0(*)+o(1)
         \le\sum_t (\log L_t^e-h\log m_t)+\log b_m(m)+o(1),
\] proving (1).

\unithead{terminal-one-format-during-editing}{One format during editing}{One format during editing}
Unpack the mixed rank to fixed \(17\lambda\)-bit fields by T divisions. Read backwards from E using (2) or the escape. Freeze the escape mask, every ordinary class, the predecessor copy at each escape, and the external entering E. At t let \(v_*\) denote the old predecessor at the nearest \textbf{strictly later} escape, or the frozen E if none. In the same pass record \[
     c_t=\lfloor u_t/X_{t+1}\rfloor-\lfloor v_*/X_{t+1}\rfloor .
\] At an escape start using its stored predecessor as the new reference only after recording this coefficient.

Keep \(24\lambda\) signed bits per \(c_t\). For \(t<T-1\) the intervening differences are all nonescapes, hence \(|u_t-v_*|\le k^2S_{t+1}\) at entry. A new total differs from its entering value by at most \(hk^{-50}s_t=o(X_{t+1})\). At the last time the change is at most one. This proves the width bound for every coefficient, even after arbitrary replacements as specified. Find the reference by a table on the T-bit mask and t. The point access recovers \[
       u_t=X_{t+1}(c_t+\lfloor v_*/X_{t+1}\rfloor)+p_t z_t ,
\] then inverts the local rank. On replacement keep that same reference, class and escape status. Rewrite the coefficient, residue, label and ordinal at the \textbf{new} tuple's v, preserving a frozen predecessor at its fixed offset. The wider maximum in (3) is what allows this without locating the appropriate version of the neighboring row. In particular (2) need not be valid during editing. A coefficient change affects no other reference. Hold the current high ordinal digits in registers and change only the indicated field.

At close process in decreasing time order, with one-row lookahead to compute the final class or escape decision on actual neighboring totals. Carry the frozen reference for decoding the next unprocessed row, saving the old predecessor when passing an entering escape before overwriting it. Write the true final predecessor at each new escape. Recode ordinals on the true final classes and accumulate their high digits by the mixed radix rule. No point access crosses this pass. Even coincident physical words preserve the still unread fragments. Replace the single header digit, preserving other clients of its conversion. When instead supplied a paid array of final tuples the same order suffices for direct encoding without old references.

The sentinel represents all-zero tuples with \(E=0\). An initial read returns them without consulting old bits. The first edit starts with one ordinary installation pass on these tuples. The caller must realize this default and initialize the sentinel or supply the entire encoded default. The view uses bounded registers including mask, frozen reference, all high digits, coefficients and class indices since \(T\lambda=O(k)\). Extraction from packed registers uses shifts and masks and a bounded choice of limbs by branches. The tables take \(2^{O(T+hL)}=2^{o(k)}\) local bits and design work.

\unithead{terminal-boundary-information}{Boundary information}{Boundary information}
The residues give every consumed lane modulo \(p_tD\ge T_j2^{156L}\). Use the actual label radix from the numerical observations, never the capacity of a padded terminal class. With a birth forecast accurate to \(P^{61}2^{j/2}\), the residue determines the absolute consumed lane by centering, using the displacement bound. The forecast call is charged separately. For \(j\le18L\) the differences are at most \(2P^{27}2^j\) by the projection bound. The class and exact total then give the full vector by centering differences and solving for the common offset.

At a truncated root put \(\eta=j\bmod4r\) and \(g=e_t-\eta\). Each child receives precisely the colors of the preceding completed root with its specified \(\eta\) surviving bits, since \(e_{t-1}\le g\). Use its final vector even at equality and zero at time zero. Thus the child inputs are available modulo \(T_j2^{156L}\). At equality the input to use in a birth before simultaneous sends remains the one in \hyperref[sec:pressure-incidences-and-spacing]{the cut convention}.

In particular the last three trees have heights \(6r,5r,4r\), all without promotion. Their root vectors are exact. The \(\rho\) children of the middle root have exact incoming sums by the color rule. On opening that split down to residues modulo \(2^{8L}\), each child lane is determined exactly since \[
             |Y_c-I/h|\le P^{52}b/h+P^{27}b<2^{8L-1}
\] there. These \(\rho h=b\) lanes give the individual incoming sums of the final b natives. Opening their one merge gives all outgoing lanes by the same bound. The split openings and earlier stage inverses are charged by the numerical procedure, separately from terminal point access.

\clearpage
\startsec{Allocating Physical Space}{Physical space}
A logical record and the position holding its bits can change independently. In particular, a free field is useful only if its address can be computed before reading the datum it helps encode. We first count requests assuming access to fields at their installed addresses. Section~11 implements those requests, including their order when several fields share a word. We now specify the correspondence. The inventory describes what is present, and the matching tells a search where to read it. A change must also supply the next position without a scan of the inventory.
\subsection{Matching intervals with bounded change}\label{ch:pages}
A static compacting map can take logarithmically many changes on an edit. Here we allow history and charge the state. We need \textbf{bounded} change, even when a single list or the total population suddenly reaches zero.

Take two families of named integer intervals, at most f lists per side, empty intervals allowed. Each side has t items. Support both mate lookups, interval bounds and membership. Accept a bounded batch of endpoint insertions and removals preserving equal final totals. A singleton can start anywhere. Report every lost and gained pair. We charge bounded work and reports per batch under a paid sparse memory providing constant work per record operation including absence, insertion, deletion and access to the latest logical writes. All sizes and addresses below are \(2^{O(k)}\), all records \(O(k)\) bits. Lookups are read-only. Actual payload moves need separate accounting.

\unithead{pages-a-single-level}{A single level}{A single level}
Use aligned pages of dyadic size B, initially \(B\ge2\). An interval meets a page in u items including the local subinterval \([B-u,u)\) when nonempty. Order offsets from the middle out, alternating left then right starting with \(B/2-1,B/2\). Allow the first \[
                           c=(2u-B)_+
\] offsets to be bound. Pair disjoint opposite pages, matching their first h offsets in this order, with \(0<h\le\min(c,c')\). Use equality except on at most one growing pair. On each half of each page the remaining items form an interval. Send these lists to one residual matching, explicit or recursive. Membership in the binding uses twice the distance from the central item on that half plus a side bit. Test the reciprocal binding, or use one residual lookup. Keep doubly linked lists of free full pages and reciprocal page information.

For d endpoint edits first lower each binding as necessary to the least cap encountered on either side. The remaining bound offsets survive every edit, so the edits are residual. Pass them as one batch to the residual instance. Bring ordinary bindings up to the new minima. Always drop zero bindings immediately and make the growing pair ordinary on reaching equality. Then do up to \(10d\) further unit increases, continuing the growing pair or starting one on two free full pages, stopping early only when neither is possible. One unit of binding change toggles an inner endpoint on both sides, giving a paired residual edit. Through the batch a cap varies by at most twice its number of edits, so all calls and reports at this level number \(O(d)\).

Set \(Q=t-\sum h\), the residual total per side. Write \(R=\sum\min(l,B)\) on lengths l on both sides. Then \[
                              Q\le6R .
\] Initially this holds at zero, or on a supplied build pairing full pages to maximality and starting the residual service on the rest. Before the extra increases \(Q-6R\) rises by at most \(d+2d+6d\). Each further increase reduces Q by one. If stopping early, one side has no free full page. Partial pages contain at most \(2R\) items, since each list has at most two. On that side a full page with residual items has a distinct partial mate with more than \(B/2\) items. These full pages contribute at most \(4R\) more.

Translate recursive reports before reusing names. Compare the bounded set of touched pairs at the actual endpoints to remove temporary changes. Explicit matching at any base case uses reciprocal pointers. Delete pairs meeting departures, then match exposed survivors and arrivals in fixed order. This takes bounded work since only boundedly many items are involved.

\unithead{pages-bounded-recursion-for-short-capacities}{Bounded recursion for short capacities}{Bounded recursion for short capacities}
For capacity \(m\le a^g\), with dyadic \(a\ge2\) and fixed g, round m up to a power of two. We may take g integral. Fix a dyadic \(2\le D\le a\). Use explicit matching for \(m\le D\), otherwise one level with \(B=\max(D,m/a)\), recurring with capacity \(B/2\). This takes at most \(g+2\) levels, allowing also a single \textbf{extra} first level of arbitrary list capacities with separately addressed pages of dyadic size \(C\in[D,a^g]\). Each level has bounded branching. All work and reports are bounded, including rebuilding the touched pair list at each level.

For p nonempty lists in both families and \(S=\sum\min(a,l/D)\), the live count is \[
                         O_g(Dp+S),
\] adding \(O(t/C)\) in the extra-level version, zero at zero. The base is immediate. At a recursive level the number of occupied pages is \(O(p+S)\) since each list touches \(O(1+\min(a,l/D))\) pages. At the extra level use \(O(p+t/C)\). The residual p is \(O(p)\). Only partial pages and their mates, \(O(R/B)\) free full pages by the residual bound and one possible growing pair contribute. For \(B\le aD\) the residual S is at most \(2Q/D=O(S)\). Otherwise a list gives \textbf{at most four} residual halves on partial pages, each charged at most its original summand. Full pages contributing halves number \(O(R/B)\), since even partial mates and any growing pair require occupancy above \(B/2\). Their charge is \(O(aR/B)=O(S)\). This proves the claim through all levels, also with \(B=C\) at the extra one.

Given an upper bound F on simultaneous nonempty lists per family, use \(O_g(f+Fa)\) possible addresses, apart from separately given first pages in the extra case. Shorten nonempty names by a dynamic numbering. For q live names store both translations and doubly link just the unused numbers in \([1,q]\). On growth include \(q+1\) if unused and take a free number, which exists by counting. On shrink free the retired number if in range, then drop q from the free list if present. Larger live numbers stay fixed and no name exceeds the peak. No renumbering of an entire list is required. At each ordinary level a list has at most a pages or base items. Name child lists by parent page and half, then shorten afresh at that level. This gives the stated count by the residual p bound, allowing bounded transients. Include translations for extra-level pages in their separate price.

When using \textbf{paid arrays} for all potential addresses, avoid initializing the arrays by storing present indices on a stack with inverse ranks. Accept i only if its unsigned inverse is in the current stack range and that position contains i. Append new indices and fill deletion holes from the end, repairing inverses. The live length alone needs initialization.

\unithead{pages-large-capacities-with-few-partial-lists}{Large capacities with few partial lists}{Large capacities with few partial lists}
There is a second useful price when every interval lies in \([0,N)\) with N dyadic. Assume at most L proper nonempty intervals in both families at unit boundaries, for fixed public \(L\ge1\) for this instance. Allow paired unit additions or removals and transfers removing and adding an endpoint on one side. We get the same work and report guarantees with \(O(1+fN)\) addresses and \[
                        O(\sqrt{Lt}+t/N)
\] live records, none at zero.

For any fixed dyadic \(1<B\le N\) match using one level and \textbf{explicit} residual pointers. The same proof with \(R=(L+4)B\) constant works even if up to \(L+4\) lists are proper and nonempty in the installed endpoints, since only such lists have partial pages. Thus list headers, occupied pages and pointers cost \(O(t/B+L+LB)\) records at positive t. Keep links between nonempty lists too. At \(B=1\) use just explicit matching in \(O(t)\) records.

With \(X=LB^2\) initially take the largest allowed B with \(2X\le t\), defaulting to one. Double at \(t=8X\) and halve at \(t=X\), skipping forbidden sizes. During a switch use old and new instances. Initially everything is old. Maintain old items as prefixes of their lists, with at most one split list per side. Remove from the item\textquoteright{}s own instance, extend in the instance of the adjacent endpoint and start a new list in the new instance. Thus old counts differ by at most one after a unit. Move any excess to the new instance. Move 64 further old items per side, or all remaining, including on the triggering unit. Always move the rightmost old item of the split list when present and otherwise of any old list on that side. This preserves the split rule. Implement as one bounded batch per instance with equal final counts. The \(L+4\) allowance covers split lists. Read both instance intervals on lookup without advancing.

Old counts start at most \(8X\) and can grow by at most one per intervening unit. Thus the switch ends within \(\lfloor X/4\rfloor\) further units, with \(3X/4\le t\le9X\) throughout. At completion \(t/(LB_{\rm new}^2)\) lies in \([31/16,33/16]\) on growth or \([3,5]\) on shrinkage. Drop the old instance on emptying. The combined price during a switch is \(O(LB)=O(\sqrt{Lt})\). Outside switches \(B>1\) implies \(X\le t\), and \(B<N\) implies \(t<8X\). These give the desired price, using \(t/N\) at the upper cap and explicit matching below L. Store size and switch state only at positive t. There are fewer than \(2N\) page names per list over all sizes, and the same residual item addresses apply at every size. Two sets of arrays suffice. All page choices, offsets, half intersections and endpoint computations in both versions use bounded local arithmetic with signed comparisons, shifts, quotients and remainders. No growth step scans a page.

\subsection{Integer centers for packet boundaries}\label{ch:centers}
Moving a whole block of P records immediately would be too expensive. We will choose integer centers measured in such blocks, called packets. The true input changes much faster than the centers. When a whole family of targets moves one step, at most \textbf{one} center changes. To see why, it helps to ask how a center would depend on a price offered to every leaf, even though the actual algorithm uses a single fixed price.

\unithead{centers-a-constrained-rounding-rule}{A constrained rounding rule}{A constrained rounding rule}
Work in one tree of \hyperref[sec:trees-for-moving-boundaries]{For moving boundaries} at time \(s>0\), including its joint vertex if present. Denote the number of leaves by \(m_*\), the leaf order by \(i=0,\ldots,m_*-1\). Each group is a consecutive interval. A leaf has integer center \(c_i^*\) and each vertex v total \(C_v\) of its centers. Selected vertices can be active, imposing integral interval constraints on their totals. Assume feasibility.

Label an increment from c to \(c+1\) at i by \(m_*c+i\). For a threshold u on the integer line the leaf proposes \[
             \lceil(u-i)/m_*\rceil
       =\lfloor u/m_*\rfloor+[i<u\bmod m_*],
\] taking all increments with smaller labels. Use signed Euclidean division throughout. An internal vertex proposes the vector of child answers at u. At either kind return the proposal adjusting u just enough to make its total meet the vertex's own constraint. In the absence of a constraint return the proposal. Start at the root with zero.

By induction the answers are coordinatewise nondecreasing in u, with changes only on labels of the subtree and of at most one unit in total per integer step. Proposal totals cover the feasible integer interval before imposing this vertex's constraint, by adding intervals and using distinct labels for all leaves. Clip to intersect with the constraint. Equal totals give identical vectors, so plateaus cause no ambiguity. Adding or dropping an interval strictly slack at the result does not affect it. At its own recursive input no adjustment is needed. At an ancestor already adjusting to a finite endpoint, the proposal there at the old adjusted input still realizes that endpoint, and at the original input it is on the same side by monotonicity. Hence the same answer still holds.

A legal increment under a node with input u has label at least u. No downward adjustment could have occurred along that path since it leaves an upper bound tight. Likewise a legal decrement removes a label less than u. Thus no feasible transfer removes a more expensive increment and takes a cheaper one. Apply the two facts below the split of the branches, at the common adjusted input. At the tree boundary use outside price \(-1/2\), since the input is zero.

\unithead{centers-a-unit-change}{A unit change}{A unit change}
Translate by one the intervals at exactly the active vertices above one leaf, including the leaf if active. Feasibility persists by adding one there. At every fixed input u all answers increase weakly coordinatewise by at most one unit in total. Indeed only one child proposal can change, with the indicated property by induction. At unconstrained vertices pass it along. At a constrained vertex where the old proposal had to be clipped, the new total is one larger. Below the old lower endpoint it is still short of the new lower endpoint before clipping. Above the old upper endpoint it already attains or exceeds the new one. At the old adjusted input the new proposal dominates the old result and its total exceeds it by at most one. Thus the new answer dominates that proposal, by monotonicity and equality at ties of totals. If previously unclipped, only upward adjustment may be needed and the total still increases by at most one.

Consequently take the cheapest feasible increment, including no change at price \(-1/2\) when permitted. Any better choice than the rule's result gives a forbidden transfer. Reverse the argument for a decrease, taking the greatest removable label. In particular a decrease is preferred to no change at label zero.

\unithead{centers-choosing-which-intervals-to-move}{Choosing which intervals to move}{Choosing which intervals to move}
Allow true inputs \(x_i\) from \hyperref[sec:trees-for-moving-boundaries]{the moving-boundary expansion}, with total absolute variation at most \(L_{\rm var}=7\) at each time per paid step. Use a scheduler per time over its trees. Read-only operations take no steps. At selected depth j from the top, counting a joint vertex as depth zero, set \[
  q=1024\lambda,\quad
  D_v=2^{12j+88A+\lfloor5A/8\rfloor},\quad
  B_v=N_v D_v .
\] Thus \(q\tau_*=o(\min D_v)\), \(\max D_v\le P^{88.64}\) by \(A\ge10^6\lambda\). Write \(X_v\) for the true total, and use \[
 e_i=x_i-Pc_i^*,\qquad
 M_v=\sum_{i\in v}\operatorname{sgn}(e_i)
                         (|e_i|-PD_v/2048)_+ .
\] Then \(C_v+M_v/P\) estimates \(X_v/P\) to within \(B_v/2048\). Store nonzero sums.

An active vertex has target \(U_v\) imposing \(|U_v-C_v|\le B_v\). Build with every target nearest to \(X_v/P\), rounding up at halves. Individual leaf rounding proves feasibility. Use the constrained rule. Keep the active flag exactly at \(|U_v-C_v|\ge B_v/2\), forgetting the other targets. On a later change to \(X_v\) or \(C_v\) at an inactive vertex try the nearest integer to \(C_v+M_v/P\). Test by the same rule. Retest active flags on target or center changes.

Partition leaves by deepest active ancestor, counting the leaf itself. Unclaimed leaves have load zero. A part keeps only its size and sum of signed integer loads differing by at most one, initially zero. Assign each true unit to its part before changing the flags, dropping it if unclaimed. On activation split off the new part with a balanced share of the former part or zeros. On retirement merge it into the part above or reset to zero if now unclaimed. Rebalance after every change.

An idle scheduler chooses a load with largest positive integer part of absolute load divided by P, with fixed list ties. With none, refuse for this step. Otherwise take its part owner u and sign \(\sigma\). \textbf{Immediately} subtract \(\sigma P\) from this load and rebalance. Start a frame of \[
               F=\lfloor P/(100(L_{\rm var}+1))\rfloor
\] paid steps including the current one. At publication translate by \(\sigma\) the intervals at precisely the active vertices on the path from u to the top \textbf{at selection}, by adding \(\sigma\) to those targets. Before publication keep the old targets and centers fixed. New activations are allowed. Finish the frame before any further selection at this time.

Use \hyperref[sec:work-serving-pressures]{the queue rule} at frame starts and refusals. A selection decreases the chosen absolute load by P. A split need only partition the multiset. Balancing by exchanges between integers differing by at least two increases no sum of the largest absolute loads, by convexity and symmetry. The operations can be interspersed with true units whose total normalized increase per frame or refusal is at most \(1/100\). The same induction applies to any partial frame. With fewer than \(n_+^3\) leaves, every absolute load stays below \(100kP\).

During an active lifetime the sum of loads below v changes exactly as \(X_v\) less one signed P per selection through v. Descendant repartitions preserve this sum. Its magnitude is at most \(100kPN_v\). Publications differ by at most one pending selection. An activation inside a frame sees neither the earlier withdrawal nor the corresponding target change. Thus while active, including immediately before each retest, \[
        |U_v-X_v/P|\le B_v/2048+200kN_v+2<.001 B_v .
\] When inactive, \(|X_v/P-C_v|<.51 B_v\) from the last test, even if the estimate changes at fixed totals. At activation one step of variation, at most one center unit and the estimation error give \(|U_v-C_v|<.52 B_v\).

These arguments close by induction. At selection a leaf in u's nonempty part has exactly the selected active path. No active vertex can retire before publication. Ignoring activations inside the frame the translation is feasible and changes at most one center by one unit. Each activation inside has strict slack at either vector, so it does not change the answer. Dropping a failed flag after a retest also has strict slack. At all tested endpoints, with \(\mu_v=X_v/(PN_v)\), \[
       |\mu_v-C_v/N_v|\le1.001D_v,\qquad
       |U_v-C_v|\ge B_v/2\ \text{when active}.                \tag{1}
\] This bounds center magnitudes, targets, labels and all totals by a polynomial in \(n_+\).

\unithead{centers-how-many-centers-need-records}{How many centers need records}{How many centers need records}
A child may deviate from the simple rounding predicted by its parent's total. This costs more when the child is large. We bound both the total variation and a sum of square roots of these costs.

At a selected parent a take the actual \textbf{adjusted} threshold with unrestricted total R, that is, the total when taking every leaf below it by the unrestricted formula. For any unrestricted total r on a, let \(U'_v(r)\) and \(F_v(r)\) be the unrestricted total and constrained answer respectively at selected child v at a threshold giving r. Both are well defined because equal unrestricted totals agree on all labels in this subtree. Thus \(F_v(R)=C_v\). For children of common size N set \[
 \Delta_v=|C_v-U'_v(C_a)|,\qquad
 A'_v=\sum_{u\subseteq v}N_u\delta_u,\qquad
 M'_v=\sum_{u\subseteq v}\sqrt{N_u}\delta_u .
\] Use only selected ordinary vertices with \(\delta_u\ge\tau_*\), including v when applicable. Denote sums over children by \(A',M'\). We claim \[
             \sum_v\Delta_v\le2A',\qquad
             \sum_v\sqrt{\Delta_v}=O(M').                    \tag{2}
\]

For \(|r-C_a|\le N_a\) we have \(|F_v(r)-U'_v(r)|\le A'_v\). Indeed when propagating totals up at that common threshold, absolute errors add as upper bounds. Clipping either preserves this bound or costs at most the distance of the unrestricted total to the interval. Thus take the maximum sum of such distances over disjoint u in v. The distance for any u is at most \[
         N_u\!\!\sum_{\substack{u\subseteq w\subseteq v\\
                          \delta_w\ge\tau_*}}\!\!\delta_w .
\] The unrestricted mean is within two of \(C_a/N_a\). Telescope true means and use (1), the active target error and \(2+1.001D_u/4096+q\tau_*<.999D_u\). Sizes charged to w sum to at most \(N_w\).

Move r from \(C_a\) towards R within this window. All errors \(F_v(r)-C_v\) are on the same side by monotonicity, opposite to \(r-C_a\). Thus \[
          \sum_v |F_v(r)-C_v|+|r-C_a|
            =|\sum_v F_v(r)-r|\le A'.
\] At \(C_a\) the triangle inequality gives the first claim. Stop at R or after \(N_a\) steps, one full round of ranks. At most \(2+A'/N\) children changed unrestricted total, since their ranks are contiguous even at a joint. For these the square roots sum to at most \(\sqrt{2A'(2+A'/N)}=O(M')\), since \(\sqrt{A'}\le M'\) and \(A'/\sqrt N\le M'\). If any remain we reached R, costing at most \(\sum_v\sqrt{A'_v}\le M'\) for them. At an open exterior use one child with unrestricted zero. The same clipping argument starting at zero gives \(\Delta_v\le A'_v\).

Each ordinary v that is active or has nonzero \(M_v\) has a selected ordinary descendant u, possibly itself, with \(\delta_u\ge\tau_*\) or \(\Delta_u\ge N_u\tau_*\). Otherwise each center mean changes from its parent by at most \(\Delta_u/N_u+1\), also from an open exterior. Telescoping to any leaf gives \[
 |e_i|/P\le1.001D_v/4096+q(2\tau_*+1)<D_v/2048
\] by (1) at the parent or the outside zero, excluding both activity and nonzero summands. Write \(\mathcal L=\sum_{\delta_v\ge\tau_*}\sqrt{N_v}\delta_v
\le P^{-2}Z\) from \hyperref[sec:trees-for-moving-boundaries]{Trees (5)}. Divide the first inequality of (2) by N before summing, using \(A'/N\le M'\). Each term occurs at most q times. Taking ancestors of all witnesses gives \(O(q^2\mathcal L/\tau_*)\) such vertices and at most one further joint per time. Also \[
  \sum_v\left(\sqrt{\Delta_v}+\Delta_v/N_v\right)=O(q\mathcal L).
                                                               \tag{3}
\]

\unithead{centers-the-live-controls}{The live controls}{The live controls}
Store target differences \(d_v=U_v-C_v\) at flags. Try \(\lfloor M_v/P+1/2\rfloor\) at inactive tests. At publication update each previously active difference by \(\sigma\) times membership in the original selected flag path minus the change to \(C_v\). Keep equality at \(2|d_v|=B_v\). A true edit takes the old leaf residual by centering modulo \(P^{90}\), valid by (1) since \(1.001P^{89.64}<P^{90}/2\). At publication use the changed center row's updated true data with its old center, or skip this if no center changes. Update the sums by differences of signed clipped contributions on the affected paths. Track separately any true total changes, using the actual net changes at common vertices.

At each v store the number of leaves uncovered by proper descendant flags, default \(N_v\). Pass this number up unless flagged, then pass zero. At a flag keep the current part size w, sum z and positive pressure links. At \(w>0\) the maximum absolute load is \(\lceil |z|/w\rceil\), with sign of z if positive. Empty parts have sum and pressure zero. Use doubly linked lists by positive integer part after scaling by P, with an \(O(k)\)-bit mask per time to find the greatest present bucket. Use public defaults on absence. Selection, the immediate withdrawal and each list change take bounded time.

For a bounded number of affected paths at one time, including the two at publication, walk their union using path and branch descriptors. There are only boundedly many branch points. Find old owners of true changes before modifying flags.

\begin{enumerate}
\item
Apply tests top down, remembering old flags in a packed mask. Keep the old uncovered counts. At a birth transfer exactly its uncovered count from the nearest still active ancestor part, or start with zeros. Use a balanced share, for example the first items of the current balanced multiset in sorted order, by quotient and remainder. On retirement transfer the part to that ancestor or discard it. The size involved is the old uncovered count since no descendant has been processed. Use \textbf{current} part sizes and sums distinct from the old uncovered counts and repair links immediately. Continue carrying the updated nearest flag.

\item
Go bottom up. Adjust each old count by differences of amounts passed by affected children. Use the old flags for their former contribution. Drop restored defaults. One running difference per current chain and bounded branch data suffice.

\end{enumerate}
Including selection and saving the initial path membership, this takes \(O(q)\) work per time per paid step and \(O(k)\) short working bits, with actual access to sparse records and true row data assumed.

\unithead{centers-searching-for-the-one-center}{Searching for the one center}{Searching for the one center}
Use \textbf{tightness} at an interval endpoint, distinct from activity. Restore intermediate heights without constraints for search. Mark tight vertices and their ancestors. Keep child totals, tight directions and two extrema with witnesses. At v take the greatest returnable label L of a last increment and least reachable label H of a next increment, testing only strict descendant bounds on each branch. Allow infinite endpoints. Then \(L<H\) by the transfer test. At every integer \(L<u\le H\) the unrestricted centers at u are correct on each branch without strict descendant tightness, since at each such leaf the last and next labels bracket u.

For a positive edit start below the deepest tight lower bound on the selected path, using the whole tree if absent. This means to stay in the subtree of that bound. Ignore upper bounds along the path since they rise. On leaving the path test the branch root's upper tightness before using the minimum reachable label below it. At the path endpoint use its strict-descendant test, including a single leaf step if itself a leaf. Take the least allowed label. With no compulsory change compare also to \(-1/2\). Reverse bounds and take the greatest allowed removal for the negative edit. This implements \hyperref[sec:centers-a-unit-change]{the unit change}.

An unmarked subtree is balanced at its total. Its formula is an initial part of entries one above the others, possibly empty. The first low index minimizes the next label and the last high index maximizes the previous one when both parts are nonempty. For a constant vector use the first and last respectively. A wholly unmarked tree has zero centers. At a selected mark store the total and the integer u nearest zero in that label interval. From the top with threshold zero override at each successive selected mark. This gives any requested total or leaf by the unrestricted formula when unmarked, in \(O(q)\) time. Use the full heights likewise for slow changes.

Rebuild on the selected path and changed-center path, scanning the actual children at each full level, at most \(bh\) even at a joint. Recompute extrema and directions, dropping empty marks. Every formerly slack constraint that can become tight lies here. Recover any newly needed child totals by restricting the old threshold and changing the one entry as needed. New activations inside the frame have strict slack independent of which vector is used. Thus the slow search can use the marks and the initial path membership without copying all the changing sums and active flags.

\unithead{centers-simultaneous-residues}{Simultaneous residues}{Simultaneous residues}
For fast reads aggregate the selected marks at a physical group of N rows over the b types. With \(u=m_*a+r'\) and group interval \([i_0,i_0+N)\), the answer in an unrestricted part at local rank i is \(a+[i<\kappa]\) for \(\kappa=\min(N,\max(0,r'-i_0))\). Store the type mask, a modulo \(hP^{90}\), and a compressed trie over all such cutoffs with branch positions, order, candidate indices and ties. Keep the exact cutoffs separately. The short record uses \(O(b(A+\log k))=o(k)\) bits. Compare i to all cutoffs including N by \hyperref[sec:work-long-entries]{the trie procedure}, reading just one exact key after the branch bits. Use equality as a failed strict test. The order and ties give all comparison bits from this one rank. Override the indicated residues, preserving every other type.

At a joint with M rows per type the cutoff at type j is \(\min(M,\max(0,r'-jM))\), so use division by M and one comparison with the remainder for the whole group. Thus all b leaf residues at one row take \(O(q)\) work with bounded registers. Use short tables and trie chunks of \(2^{\beta k+o(k)}\) local bits, design work and extra design bits. No table takes all the exact cutoffs as an input. Rebuild the changed directories from the actual b types on the slow paths. We still owe a frame schedule paying for this preparation, plus the sparse storage, input access and publication.

\subsection{Placing a flow in fixed rows}\label{ch:packets}
Each wire of \hyperref[sec:geometry-rows-and-cuts]{the graph} has a fixed number of positions. A true flow tells us how many belong to the receiver and how many to the sender. If given the wire and its index we want the physical slot, or given the slot we want its wire and index. We must also move actual symbols. Merely knowing a bijection after every edit would give no useful time bound for doing this.

\unithead{packets-the-interface}{The interface}{The interface}
At time s put \(K_s=P^{90}\rho^s\). Each outgoing wire of color f at row i with signed output \(y_{i,f}\) has \(2K_s\) permanent names starting at zero. Give the receiver the first \(K_s+y_{i,f}\), the \textbf{head}. Give the sender the rest in reverse order, the \textbf{tail}. Local indices always run from the respective end. Use all b input types j at a row with \(s>0\), with incoming values \(x_{i,j}\) from the preceding time. Add the direct interval of length \(W+c_i-a_i\). By balance each row thus has exactly \[
                    bK_{s-1}+hK_s+W
\] names, dropping the first term at zero. Reserve that many fixed slots at the row. Use public time and row strides. Keep the last heads at the sink separately. Although packets can be assigned across rows, the slots not used by packets will serve their own row.

Assume \[
  |x_{i,j}|\le2P^{52}\rho^{s-1},\quad
  |y_{i,f}-\sum_j x_{i,j}/h|\le P^{52},\quad
  |c_i-a_i|\le W
\] and the \hyperref[sec:trees-for-moving-boundaries]{moving-boundary hypotheses}, including the zero shift at open times and the fluctuation estimate. Use the variation and trajectories of \hyperref[ch:populations]{Populations}, including true opposite incidences before cancellation and stopping rows. These assumptions hold also after simultaneously negating all flows, replacing \(c_i\) by \(2a_i-c_i\) and negating the witnesses in (4) of Trees. The direct length then changes to its complement in \(2W\). No split rule generating the reflected numbers is required.

Given a build, current sparse record access, requests and the observations specified below, we will spend \(O(k)\) work per paid step on the controls, placements, reports and movement at bounded work per symbol access. The service includes read-only points in either direction costing \(O(\lambda)\) plus the observations. A symbol can have boundedly many components. Direct requests at an opened row cost bounded work each. In the application charge boundedly many points per time on supplied rows, boundedly many additional isolated rows and one global maintenance observation per step. Allow \(O(k)\) direct requests on boundedly many opened rows including origins. Keeping or making additional observations has its own charge.

\unithead{packets-cuts-at-different-heights}{Cuts at different heights}{Cuts at different heights}
Use packets of P consecutive symbols with \[
   \Gamma=2^{89A+\lfloor7A/8\rfloor},\qquad
                        J_s=(K_s-\Gamma)/P .
\] Fixed reference slots per row start with \(J_{s-1}\) packets of each incoming type and \(J_s\) of each outgoing color, following the local orientation. Omit incoming at zero, where the reference cut needs no changes. At other times use \hyperref[ch:centers]{the center trees}. For signed n write \[
               f_N(n,i)=\lfloor n/N\rfloor+[i<n\bmod N].
\] On restriction to any ordered subset this is balanced at its restricted total. One unit change of n changes one index, the residue of the smaller total.

For a selected physical group of N rows with typed vertices \(v_j\), at local row rank i put \(a^*_{i,j}=f_N(C_{v_j},i)\). For a joint vertex instead balance its total in type-major leaf order. In either case the \textbf{cut} takes the local prefixes of lengths in packets \[
      J_{s-1}+a^*_{i,j},\qquad
                   J_s-f_h(\sum_j a^*_{i,j},f)                \tag{1}
\] on incoming and outgoing wires. Thus every row keeps the same packet count. By (1) of \hyperref[sec:centers-choosing-which-intervals-to-move]{Centers} leaf centers have magnitude at most \(2P^{51}\rho^{s-1}+1.001P^{88.64}\). Averaging adds at most one in rounding and outgoing division amplifies by at most \(b/h=\rho\) before rounding. The shifts in symbols are \(o(K_{s-1})\) and \(o(K_s)\), within the wires.

Only leaf cuts need fit the \textbf{true} lengths. The remaining lengths in symbols differ from \(\Gamma\) by at most \(1.001P^{89.64}\) and \(P^{52}+1.001\rho P^{89.64}+P\) respectively. Both are \(o(\Gamma)\). Thus the remaining lengths stay between \(\Gamma/2\) and \(2\Gamma\), even allowing one packet change and the true variation of a frame.

\unithead{packets-reference-to-leaf}{Reference to leaf}{Reference to leaf}
Start an open tree at reference. At a joint with M rows per type, write \(C=bMa+r'\) by Euclidean division. At row i the values by type are \(f_b(d,j)\), with \[
       d=ba+\lfloor r'/M\rfloor+[i<r'\bmod M].
\] For \(0\le u<d\) map each outgoing reference packet \[
       (u\bmod h,J_s-1-\lfloor u/h\rfloor)
             \quad\longmapsto\quad
       (u\bmod b,J_{s-1}+\lfloor u/b\rfloor)
\] on the incoming side. For \(d\le u<0\) reverse these pairs. Fix all common names. This realizes exactly the two differences by signed rounding. The formulas invert given type or color and packet number and a unit scalar change affects one reference packet.

At each selected group compare the restricted parent cut, using the initial cut at a top, with (1). Fix common names and match input-only with output-only names, possibly across types and rows. For each oriented type and absolute packet index list the row ranks in each difference. On either cut, even after restriction, incoming lengths are nonincreasing with range at most one. Outgoing lengths are nondecreasing with range at most \(\lceil b/h\rceil\). Membership sets are nested initial or terminal intervals, so each difference is one interval on just one side. Proper intervals require variation, at most \(b+h\lceil b/h\rceil\) indices per cut. Use \hyperref[sec:pages-large-capacities-with-few-partial-lists]{large interval matching} with \(L=4b+2h+8\), capacity N and \(O(1+(b+h)K_s)\) named lists. For equal difference size l this costs \[
                     O(\sqrt{(b+h)l}+l/N)
\] live records, including the headers, none at zero.

On descent take a mate if input-only, otherwise preserve the name. Follow the next group of the \textbf{resulting} row within this subtree. On ascent invert output-only mates, reject input-only and preserve others. This propagates any common absence upwards. Test the initial cut before inversion to catch all remaining absences. Either direction uses \(O(q)\) sparse operations for \(q=1024\lambda\), without true row data.

To sum costs, use \(D'=\sum_j\Delta_{v_j}\) from \hyperref[sec:centers-how-many-centers-need-records]{the center comparison}. The parent cut restricted to each type is balanced there. Its difference from the new rounding has the same sign on all rows in that type and absolute sum \(\Delta_{v_j}\). Outgoing differences total at most \(D'\) in absolute value by monotonicity and conservation at each row. Thus \(l\le D'\). Summing by (3) of Centers and \(\sqrt{D'}\le\sum_j\sqrt{\Delta_{v_j}}\) gives \(O(q\sqrt{b+h}\,\mathcal L)\) live records in all.

\unithead{packets-reporting-a-center-edit}{Reporting a center edit}{Reporting a center edit}
One center change toggles one row at each selected ancestor, exchanging one incoming and one outgoing boundary packet. At an ordinary group use the smaller type total modulo N. Use the smaller row sum modulo h for the outgoing change. At a joint use the smaller scalar modulo the number of leaves. A changed upper cut also affects a child comparison, possibly \textbf{off} the changed center path. Find this child by the toggled row. Read b scalar paths in both views at affected groups and their parents to evaluate (1) and its restrictions, including at signed wraps.

Change the two sides separately. Removing an input common to both cuts adds an output-only name, otherwise removes an input-only one. Reverse tests on insertion and swap roles on output changes. Nested membership makes every change a list endpoint even on disappearance or reversal through empty. Each exchange gives a paired addition, paired deletion or same-side transfer. Use the matching service once per such edit.

Collect the \(O(q)\) affected pairs with identities and domain changes, including remote repairs, scalar map and leaf boundary changes. Trace affected old inputs back to reference slots through the old map. Any changed composite first differs on its old route, hence is covered. Deduplicate and run both descents, saving both final packet names per differing reference slot in \(O(q^2)\) work. Every continuing packet in these slots also came from one of them by injectivity. Link old slot to new slot for each such packet. Order the reports into cycles and possibly one path, including a single vertex if applicable, with a further \(O(q^2)\) comparisons. A path begins with the slot receiving the one entrant and ends at the slot losing the one departure. These are precisely the packet exchange at the one changed leaf row. Store this list with separators to use at every offset.

\unithead{packets-what-is-left-in-a-row}{What is left in a row}{What is left in a row}
Use the proposed complete map for local offsets \(0,\ldots,d-1\) in packets and the old one for \(d,\ldots,P-1\), with \(0\le d\le P\). Each preserves its own offsets, so neither domains nor images conflict. Beyond the reference slots a row has \(W+(b+h)\Gamma\) places, omitting b at zero. This is exactly its number of true names outside the mixed prefixes at any cursor, since every offset uses the same packet count in the row.

At one oriented type let l be its true length and \(L_0,L_1\) the complete old and new cuts in symbols. The complement is \[
 \begin{array}{c|l}
 L_1-L_0&\text{remaining indices}\\\hline
 0&[L_0,l)\\
 P&[L_0+d,l)\\
 -P&[L_1,L_1+d)\ \cup\ [L_0,l).
 \end{array}
\] Use residues modulo \(P^{90}\) on each type, a ground of \((b+h)P^{90}+2W\) labels including direct indices. Gaps are unambiguous by the margins above, also across a true step. Allowing wrap gives at most \(4(b+h)+1\) intervals. Apply \hyperref[ch:compaction]{short compaction} against the fixed remaining places. The profile costs \(O((b+h)\log P)=o(k)\) bits for both cuts, true length residues, cursor, direct length and status. \hyperref[sec:centers-simultaneous-residues]{Simultaneous residues} give these cuts in \(O(q)\) work since adding \(hP^{90}\) to a signed sum adds \(P^{90}\) to each outgoing share. Use a short table to produce compaction descriptors. Once open, any direct or local residue request takes bounded work plus the actual access.

Test a permanent name against packets at \textbf{both} ends, using the offset and cursor of each end. The packet prefixes are disjoint inside the two true wire sides. If both tests fail, use the complement tests. Conversely, a prefix slot gives an absolute name and another slot gives a direct index or typed residue. To lift an ordinary residue, obtain the smaller complete head cut p in symbols by individual incoming centers in the two views. In head coordinates all remaining names and the true head length lie in \([p,p+6\Gamma)\) by the two gap bounds and one packet allowance. Use \(6\Gamma<P^{90}\) and reverse a tail index by \(u\mapsto2K_s-1-u\) at \textbf{sending} time s before lifting. At the last b rows keep the complete tail cuts in both views, using reference defaults without marks. Lift there in local coordinates and use the sink for last heads. Each point takes \(O(q)\) work plus the specified observations.

\unithead{packets-supplying-row-data}{Supplying row data}{Supplying row data}
Use true raw lanes modulo \(2^{10L}\), sufficient since \(90A\le10L\). At a receiving word wc with final color c the preceding first split at suffix w gives the output vectors of \textbf{all} rows iw, \(i<b\). Read their column c together. At zero omit this step. Take the current first split for own outputs or use \hyperref[sec:terminal-boundary-information]{the exact last outputs}. No promotion precedes these splits. Recover \(c_i-a_i\) by centering the difference of output and input sums in \([-W,W]\). For a reflected flow negate the true numbers. All reduced tuples fit bounded registers. On the actual trajectories the splits restrict the base words through stops and cancellations. Use boundedly many isolated bases, including any extra direct row needing opening. Variation per time alone would not ensure this. Use true incidences to form proposed residues.

To open all last rows the preceding tree of width \(5r\) has just \(\rho\) first splits at suffixes w of length r. Use their parent vectors from the truncated root. With \(g=4r(T-1)\) the endpoint at \(T-3\) is \(g-2r\). For split type uv with both halves of length \(2r\), the earlier argument is from child u of that earlier truncated root on color vw by \hyperref[sec:division-temporal-inputs-and-boundaries]{the crossing rule}. After those two boundary openings, even \(O(\lambda\rho bh)=o(k)\) work on supplied split arguments and selections fits without a new trajectory per suffix.

\unithead{packets-one-frame-at-a-time-per-time-coordinate}{One frame at a time per time coordinate}{One frame at a time per time coordinate}
For the scheduler of \hyperref[sec:centers-choosing-which-intervals-to-move]{Centers} save the active membership on selection in \(O(q)\) records. Freeze the published marks, directories and comparisons during preparation. Read overrides by direct shadow fields with explicit absence, linking touched addresses for copying. Maintain the live flags, loads and sums separately against the published centers. Points use the base before readiness, the two complete maps during movement and the proposal alone after publication.

Let \(f=\lfloor F/4\rfloor\).

\begin{itemize}
\item
Use the first f steps to prepare the one center change, both kinds of lookup and all packet reports. Put the changed row if any in one global first-in first-out queue by step \(\lfloor F/8\rfloor\). Serve one entering head on each paid step when present, before new requests. With at most one outstanding per time, delay is at most T more steps. This is the one maintenance observation. Cache that row's true length residues and direct length, applying \textbf{all} edits from the observation step onwards.

\item
In the \(F-2f\) middle steps after the j-th such step use cursor \(\lfloor jP/(F-2f)\rfloor\). This advances at most \(1000(L_{\rm var}+1)\) offsets per step and ends exactly at P. First do true changes at the entering cursor, then move offsets at proposed lengths. At the last offset publish the centers and target translation, refreshing affected live controls in \(O(q)\), even on a null center change.

\item
In the final f steps copy each override to the base \textbf{before} dropping it. During cleanup proposed reads remain valid. Drop temporary data and wait out any remaining steps before reuse.

\end{itemize}
These deadlines permit actual word operations. Each search or update path has \(O(k)\) full levels and at most \(bh\le k\) children per level. Rebuild a changed directory by scanning b types, sorting thresholds by comparisons and finding the first differing bits on consecutive ranges. Read all b scalar paths in both views for each affected comparison and scan the last b rows to maintain the final table as needed. The number of affected groups and reports is \(O(q)\). Page edits take bounded work on sparse records. Even \(O(k^2)\) sites or reports with \(O(k^2)\) passes on \(O(k^2)\) entries at \(O(k^2)\) work each, including tracing, duplicate removal and ordering, fit \(k^{30}\) steps with cleanup. Use indices into paid arrays, an explicit program counter and bounded operands and loop indices. Store each traversal stack as an indexed array if needed. Suspend between bounded operations including sparse accesses. Keep all unfinished state and array entries as sparse records, with fixed loop bounds or links for cleanup. Thus bounded slow work per time per paid step meets all deadlines since \(k^{30}+T=o(F)\). No array of P offsets is kept.

\unithead{packets-moving-the-contents}{Moving the contents}{Moving the contents}
At a true change all exchanged positions stay outside both packet parts. Compute both complement maps on each affected row. Use the signed differences after coalescing crossings. Identify each crossing by sender, color and residue in head coordinates. Reverse a tail residue v by \(-1-v\bmod P^{90}\), since the full wire length is \(2K_s\). The graph drops the first \(4r\) bits naming the incoming type and appends the color, so either endpoint produces that same identifier. Residue equality on this wire means identity even across the change by the gap bounds.

For explicit movement visit the bounded row lists in time order. At a row first extract departures, move survivors and locate the unfilled destinations for arrivals by \hyperref[sec:compaction-physical-changes]{the compaction plan}. The symmetric difference is bounded by the incident variation, hence the cost is \(O(\lambda)\) at a row. For crossings with the next time keep just the identifier and departing symbol or unfilled address. Resolve crossings with the preceding time against the saved boundary list. There are boundedly many items per boundary. A pending hole in a completed row needs no reading there. Exchange direct or sink symbols with the caller, who can also hold boundedly many such departures and destinations until the end.

At one offset advance rotate cycles on that offset alone. For the possible path take its first entrant from the changed row's complement and follow the ordered path with one carrier, finishing with the departing name to install in that complement. The row has just one complement departure and arrival. Use the two cursor maps at that row with the proposed true lengths. This costs \(O(q+\lambda)\) including all reports, \textbf{without} tracing separately for each moved packet.

These procedures report actual pairs of slots including all changes of anonymous symbols. Replacing a symbol that follows a name can use a supplied old slot before movement or a supplied new slot afterwards. Alternatively, collect all moves and logical replacements in \hyperref[sec:work-long-entries]{paid long entries}, reading each stage's view and applying explicit origins and fresh values even for stationary replacements. Include true crossings and role changes in the record. Access to an old occupant must finish before overwriting it unless it has been kept. Roles delegated to a separate allocator require its own migration proof. In particular the in-place version by itself assumes actual accessible symbols at those slots.

\unithead{packets-bounds-and-return}{Bounds and return}{Bounds and return}
Finish any pending true exchanges before using the resulting slots in an offset advance. All times together cost \(O(k+T(q+\lambda))=O(k)\), including active frames, the one global observation and the stated point and direct bounds. In particular \(O(k)\) direct requests do not allow \(O(k)\) independent traversals. On supplied data bounded local registers suffice for point access and the explicit procedures, beyond the sparse and client services and any separately paid change maps.

Charge published state to the current data. Even \(O(k^6)\) sparse records for paths, extrema, directories, thresholds and part counts per active flag fit by \hyperref[sec:centers-how-many-centers-need-records]{Centers}. A tight vertex is active. Nonzero sums and the comparison charges fit the same overall price. Including unfinished tasks and both views, the live count is at most \[
                         P^{-1} Z+k^{O(1)}.
\] Only polynomially many addresses are touched in a frame even during copying. This includes overrides, clocks, all suspended work, queues, masks and joint and last tables. Use a separate direct shadow address for each possible changed address. At comparisons the factor N cancels against \(M_s/N\) groups at a height. Thus \(O((1+b+h)M_s K_s)\) addresses per time and height suffice there. Elsewhere use \(O(k^6)\) per vertex plus fixed polynomial workspace addresses. Since \(M_s K_s\le m/P^{10}\) and there are \(O(k^2)\) time-height pairs, even \(k^{10}\) times all possible addresses is \(o(m/k)\). All degrees are independent of the coefficient in A. Public bit permutations for row orders or field extraction use polynomially many masks by site type and the chunk construction of \hyperref[sec:forecasts-a-walk]{Forecasts}. Including short compaction and center tables the local shared bits and both design costs are each \(2^{\beta k+o(k)}\).

At a time with every incoming magnitude at most \(2P^{58}\), all active targets have magnitude less than \(B_v/3\) by their accuracy bound. Thus zero is strictly feasible. The centers must be zero, excluding all active flags and nonzero sums. The published cuts agree with reference, so every comparison is empty. If every incoming magnitude is at most \(P^{58}\), a surviving frame must have begun with magnitudes at most \(P^{58}+L_{\rm var} F\le2P^{58}\), precluding its selection. In this case all state even for staging has the public empty defaults. This gives the return property on arbitrary histories.

\subsection{Records sharing the payload}\label{ch:records}
Suppose the data we have to store already occupy almost the entire array. Some parts are occasionally free. We know what to read at a fixed address, but we cannot afford to reserve space there for an optional record. Nor can we start by looking up an arbitrary pointer in the free space.

The first step is to move a \textbf{part of the ordinary data}, only when the record is present. The ordinary address then suffices to read the record and locate the missing part. The second step is to arrange that locating this part never calls for another such part. We give both the local code and the update protocol.

\unithead{records-contract}{Contract}{Contract}
At a fixed address there is always a genuine integer. The optional data are a d-bit record with a separate absent state. They need not describe the genuine data at this address. Assign each present record one slot from its pool. A slot can be at an unrelated location and need not be contiguous. Use positive \(b_0\)-bit names, zero reserved, in each direction within a pool. For example name a record by a direct ordinal plus one, a slot by type, supplying site, block and position. All tuples have fixed polynomial ranges in m. Use \[
             e\ge b_0+16k,\qquad p=d+b_0+e .
\] These widths are fixed multiples of k. Take \(b_0\ge32k,\ d\ge b_0+12k\), increasing them as needed. Endpoint records of bounded size can use a fixed number of such addresses. A slot stores an owner and p bits. With owner zero use the latter for both directions of a doubly linked free list. Keep the head and counts separately. A slot may also contain an independent reserved field, used for controls in the exact case.

For genuine \(0\le x<Z,\ Z\ge 2^p\), encode \[
  \begin{cases}
    x&\text{absent},\\
    Z+2^{d+b_0}\lfloor x/2^p\rfloor+2^d j+r&
          \text{record }r\text{ in slot }j .
  \end{cases}
\] The owner's slot holds \(x\bmod 2^p\). The alphabet \[
              Z+2^{d+b_0}\lceil Z/2^p\rceil                     \tag{1}
\] costs at most \(\log(1+2^{1-e})\) extra bits. Inspecting absence, the record or its slot never requires x. We allow the following accesses to a known valid slot.

\begin{enumerate}
\item
Fixed literal parts by offset, using the current logical contents of the specified fields.

\item
Parts of released digits via an address calculation that uses only record reads and fixed fields. A release offers actual low bits independent of every missing part of x. No further slot access may be needed for this calculation.

\end{enumerate}
A bounded number of such parts suffice per slot. Even if a slot lives at its owner's address or on its own routing path, a genuine read takes bounded time. Use the true current fragment and \hyperref[sec:packing-starting-on-arbitrary-bits]{block} interpretation for each access. We next specify exactly what can be read and changed at these locations.

\unithead{records-exact-groups}{Exact groups}{Exact groups}
There are \(O(m)\) inventory digits of \hyperref[ch:geometry]{radix Q}. In this case \(Q\ge m^{\nu'}\) eventually for a fixed \(\nu'>0\), and \(\log Q=O(k)\). Let \[
  \ell=\lfloor\delta k\rfloor,\quad
  A=2^\ell,\quad H'=\lceil Q/A\rceil,\qquad
  0<\delta<\nu'/3
\] with dyadic \(\delta\). A release has high part zero and can offer any \(\ell\)-bit low part. Group a fixed g digits, with \(Z=(H')^g\ge
\max(2^p,n_+^{30})\), possible by increasing g. Designate only complete groups as record addresses. At an absent group store all g complete digits in base Q. At a present group append to this range a product of the g lows and the \textbf{second} interval of (1), using x equal to the base-\(H'\) tuple of highs. Thus the single radix is \[
             Q^g + A^g 2^{d+b_0}\lceil Z/2^p\rceil .
                                                               \tag{2}
\] Number each tuple from the least significant position. No separate flag is needed. The relative addition is at most \(2^{1-e}(1+A/Q)^g\), giving \(o(1)\) total excess in bits. Groups without records, including the last incomplete one, may just use their true product.

In either interval \textbf{every} low is locally readable, including on a rematch of an item of unknown kind. Change a release low by replacing its local low in the second interval, or changing a complete digit with zero high in the first. A genuine change supplies a complete valid digit. Do not store a new high with an arbitrary old low. In a present group obtain all highs once, write the new group with the unchanged record and assignment, then patch the displaced part through that assignment. These patches may change unrelated lows even in the same group. Use freshly read fragments and current masks. No genuine read intervenes between the writes. A release losing its role must first have given up its slot bits, under the transition rules below.

For \(O(k)\) specified complete groups in a bounded number of fixed ranges use literal lows and a separate radix Z for the highs, before special treatment of the highs. The extra log cost \(O(kgA/Q)\) vanishes. Such groups can have independent access even during a change of their high representation. All ordinary products use a bounded number of limbs, and the group types give a bounded number of runs for \hyperref[ch:packing]{Packing}.

\unithead{records-wide-pairs}{Wide pairs}{Wide pairs}
Use \hyperref[ch:geometry]{Geometry}'s \(m\) pairs, each a short part of \(C_s k\) literal bits and a long part with a p-bit integer x and cofactor of radix \(Y=Q/2^{C_s k+p}\). Here a released short part can have a genuine long part. Take \(Z=2^p\) in (1), even at unused addresses. The x fields with their optional records use local packing with \(o(1)\) total log excess before conversion, since \(m2^{-e}=o(1)\). Slot accesses use no cofactor or x. A record belongs to a local pool. For a lent address use a directory to identify the borrower on finding a record, even on an access made to change ordinary data. No global identifier has to fit in the record.

For \(Y=1\) omit the cofactor. Otherwise take consecutive groups of the least power-of-two length j with \(Y^j\ge 2^{30L_{\rm g}}\). Then \(j\le64L_{\rm g}\) divides m eventually and \(Y^j\le\max(Y,2^{60L_{\rm g}})\). Use the \hyperref[sec:packing-a-chain-of-fragments]{fragment chain} now at global precision, storing the powers through j in shared space. This costs \(m\log Y+O(L_{\rm g})\) dynamic bits and bounded access even when j grows, by quotient and remainder at the requested position. Together the pairs cost \(m\log Q+O(L_{\rm g})\) bits per block. Changing x does not require decoding a cofactor. All charges for local and global arithmetic tables have the corresponding scales of Packing.

\unithead{records-reassignment-in-one-batch}{Reassignment in one batch}{Reassignment in one batch}
Given the entering image and final edits, allow t individual changes of records, genuine digits and slot availability. Require only endpoint capacity in each pool. Report any interruption of a slot, even with the same name on return, as an old loss and a new gain. One such pair suffices even on repeated interruptions. Keep the two interpretations through the \textbf{whole} calculation. Use the following order.

\begin{enumerate}
\item
Coalesce all changes at a physical group. Use the old assignment for its old genuine data, overlaying final ordinary values, including a complete legal digit at an exact replacement. Start a new released part at zero if needed. Preserve any unmodified continuing slot bits in the ordinary proposal, at their target locations.

\item
Unlink old free losses, using current links. Every occupied loss brings its owner into the changed set even on no other change. Acquire that owner's genuine data as in the first step. In particular use the old displacement even on a loss.

\item
Keep each surviving assignment of a continuing record. Return other surviving occupied slots with retiring records to the free list. Push the gains, initializing every new slot. If c assignments remain, exactly \(s_{\rm new}-c\) slots are free, with \(s_{\rm new}\) the final capacity. Pop for remaining demands. Finish affected slot contents including displacements and all modified reciprocal links.

\item
Encode the resulting genuine groups and records, including conversions between the intervals of (2). Apply slot patches \textbf{last}, only to final slots, using the final routing records. These patches use only literal or local low changes and cannot induce new assignments. On any unpatched part, the ordinary proposal has already preserved the required contents. No interpretation of arbitrary mixed records is needed.

\end{enumerate}
An unaffected assignment keeps both the record and the genuine high data, so needs no action. For a slot spanning several pieces, preserve each continuing piece individually. A transported low may belong to an unidentified slot. Copy the low regardless, with the rest of its item if any. All final slot patches to the low take priority and still fit. We will give the required transport, including when a piece stays in place.

With bounded changes store both views, touched slots including linked neighbors and the coalesced genuine inputs in bounded registers, scanning the short lists directly. Acquire all conflicting inputs before the first conflicting store. Final slot patches use the proposed map even on an overlap. The same argument permits an unchanged record to change its ordinary payload in place earlier, under the entering assignment, if all subsequently needed parts remain available.

With an addressable bank count all requests, using the \hyperref[sec:work-long-entries]{long entries} also for physical words, lists of events and touched pools. Key slots by pool, name and generation. On the first request use the old image unless newly created. Overlay tentative changes by actual key. In wide mode use global precision for such maps including pool identifiers and physical addresses. Keep the proposed records separately so old and final routes are available even during preparation of physical words. Apply each store, including fragment changes, block moves and false-link repairs, to a \textbf{single current map} with the current cut. Charge masked reads on that view. After all entering reads, enumerate the distinct changed physical words and write the last value of each, with its actual tail extent. No further logical read, block action or client call intervenes. The enumerator must occupy disjoint storage until this ends.

The reassignment costs \(O(1+t)\) work and words on the given interfaces, for polynomially many in k events. Only reached pools require setup. A loss adds at most one owner. List operations, including on adjacent losses, make boundedly many link requests per event. Iterate by pool using linked event lists, or a bounded number of passes over all events. No scan of all addresses or all slots is required. Work to produce the ordinary proposal, to preserve its pieces or to supply the bank is separate.

\subsection{Where the items go}\label{ch:inventory}
A leaf with too many items supplies some bits itself. A source with the wrong total can have a surplus list or a shortage of its own. Between the two, \hyperref[ch:packets]{wire placement} handles the small, distributed variations in the sizes of direct intervals. Here we give the assignments down to a system of signed lists. A \textbf{positive} list needs places. A \textbf{negative} list offers physical holes. Their indices start at zero.

\unithead{inventory-fixed-lengths}{Fixed lengths}{Fixed lengths}
Put \[
        F=hM_tK_t=hM_0P^{90},\qquad G=2TF .
\] Thus \(NW=o(F)\) and \(G=o(m/k)\). Each wire index at every time holds one item, \(G\) items in all. Use a radix-Q digit in the exact case and a \hyperref[sec:records-wide-pairs]{pair} in the wide case. Count the fixed row positions of Packets, including the direct parts but excluding the receiving ends at the sink. They number \((2T-1)F+NW\). Give the sink F positions. Give source i another \(a_i-W-g_i\) fixed positions, where \(g_i=0\) in exact mode and counts wide suppliers as follows.

\begin{itemize}
\item
In exact mode use G \hyperref[sec:sources-designated-inputs-and-total-charge]{exterior inputs} of radix Q, one per wire index in public order. Take one more such input, the \textbf{permanent digit}. At load \(m-S\), \(S\in\{0,1\}\), use the sink for it if \(S=1\) and a special field if \(S=0\).

\item
In wide mode assign each wire index to one distinct supplier leaf. Give the first i sources \(\lfloor iG/N\rfloor\) suppliers altogether, using the first leaves in each source. This gives \(g_i\le1+G/N=o(f_0)\). An occupied supplier gives its first pair. An empty supplier gives a vacancy. Use \(S=0\) for the sink formulas irrespective of the true load.

\end{itemize}
All fixed source lengths are positive. They start at \(B_i-iW-\sum_{j<i}g_j\) in a separate region. The physical inventory has \(m+G\) digits or m pairs, respectively, besides the special field. The powers and cumulative lengths for any time use polynomial tables in k. All local coordinates have \(O(k)\) bits. A wire index j uses head index j on the receiving side or tail index \(2K_t-1-j\) on the sending side. Decide which by the actual boundary. See the access rules below.

\unithead{inventory-source-routes}{Source routes}{Source routes}
Use \hyperref[sec:sources-the-quantities-used-by-placement]{the lengths} of the source calculation. At leaf u the \(v_u\) indices after the possible supplier item are the first prefix. The next list, positive of length \[
                    l_u=q-d_u-v_u ,
\] ends in d releases. The occupied vector ordinal j after the first prefix uses list index \(j-d_u-P^{10}\). In exact mode this rule for an ordinary item is needed only at saturation \(v_u=P^{10}\). Otherwise the entire list is released. In wide mode every positive list item has its long component, and the last d release their short components. There \(l_u>0\) already implies saturation. Neither map translates a continuing positive suffix when the first prefix changes. A supplier's first arrival or final departure affects no other surviving ordinal there. Even across a role change, a continuing release keeps its absolute list index. Use true release intervals \([q^\circ-d_u-v_u,l_u)\), not suffix-relative names. Each relevant endpoint changes by a bounded amount.

Collect first prefixes in the binary source tree. At each internal node \hyperref[ch:compaction]{compact} the two child prefixes on disjoint public grounds into one prefix. All grounds have length at most a fixed polynomial in k by \(f_0=O(P^{100})\). At the root the output length is \(p_i-g_i\). Use in order

\begin{itemize}
\item
the available fixed positions, up to \(a_i-W-g_i\),

\item
the entire direct interval of length \(r_i=W+c_i-a_i\) of this row,

\item
any residual, as a positive list.

\end{itemize}
A shortage is precisely an unused suffix of the fixed positions. Number its negative list from the fixed end in reverse. Thus the signed source length is \(p_i-c_i\). A hole at another source can be used without opening that source.

On an opened path the edited prefix and each sibling prefix are opaque, with known lengths. Together with the path these lengths take \(O(\log^2 k)\) bits. Each child prefix changes by at most one. Each changed assignment of a continuing input has a first divergence in a node, charged to a distinct old child index there. Thus \(O(\log^2 k)\) changes suffice by \hyperref[ch:compaction]{short compaction}. Precompute the two-way assignment by short path description and ordinal, and from two descriptions the changes and the path and cycle plans \textbf{at the root outputs}. Charge design polynomial time per description or pair, hence \(2^{o(k)}\) in total. The possibly very large q does not enter this table. Given both path descriptions only the bounded changes at the leaf ends and the fixed, direct and positive endpoints require separate attention.

\unithead{inventory-sink-routes}{Sink routes}{Sink routes}
At the last time \(s=T-1\) there are b rows. Number the \(d_0=bh\) lanes by i with last flows \(y_i\). The total length at the sink is \[
          f=F+E+S,\qquad F=d_0K_s .
\] Use ranks below F physically. Above or at F use positive terminal indices starting at zero. A shortage leaves negative holes in reverse order from F. For the moment count every wide vacancy like an ordinary item.

The individual heads have polynomially short uncertain ends despite their length. Indeed the last height \(\min(s,\lfloor n_s/(3r)\rfloor)\) is one. From \hyperref[sec:trees-for-moving-boundaries]{Trees (4)} and the outgoing bound of Packets, \[
 |y_i-(b/h)\xi_s|
   \le P^{52}+(b/h)P^{53}(1+b/h)\le P^{54}.
\] Use the same mean for all lanes. Since \(\sum y_i=E\), put \[
              p_*=K_s+\lfloor E/d_0\rfloor-P^{55}.
\] Then \(p_*>0\) by \(NW=o(F)\), \(P^{55}/2\le K_s+y_i-p_*\le 2P^{55}\), and \(p_*\) changes by at most one.

Give head index \(j<p_*\) in lane i rank \(d_0j+i\), even if this is a positive list index after subtracting F. At the ends use \hyperref[ch:compaction]{short interval matching} between

\begin{itemize}
\item
the lane-private intervals \([p_*,K_s+y_i)\) and the singleton permanent digit when used,

\item
the ranks \([d_0p_*,f)\).

\end{itemize}
Reduce each interval \textbf{at its absolute indices} modulo \(P^{90}\), splitting wraps. Use disjoint grounds for different lanes. Even the union of the two suffix spans of consecutive views in an individual lane, or on the entire rank side, has length at most \(2d_0P^{55}+d_0+2<P^{90}\). The number of pieces is at most \(2d_0+1<k^{1/4}\). Lift a residue z starting from a by \(a+((z-a)\bmod P^{90})\). The table needs only the residues of the ends, the small public data and S. The last \hyperref[ch:terminal]{numerical openings} give the packed residues, since \(90A<8L\) and \(bhL=o(k)\). No array of absolute lengths is needed.

In comparing assignments preserve all interleaved ranks below the smaller cut. Include the one possible shell of \(d_0\) items as fixed in the view with larger cut. The two compacted sets have \(O(d_0)\) changes, including the actual head incidences. At most \(O(d_0\log k)\) matches change, including the shell. Compare \textbf{absolute} ranks lifted from the smaller bases and precompute the movement plans by the two short descriptors and signed unit cut change. This works even at a sign change of \(E+S\), since the physical end is fixed. A true last crossing is identified by the lane and residue at its changed end. The table costs \(2^{o(k)}\) local design units. The movement uses bounded local registers apart from the supplied accesses and boundedly many pending actual crossings.

For a point on a specified wire use \hyperref[sec:packets-what-is-left-in-a-row]{the packet tests} at both ends, or the sending end and the sink comparison on a last wire. In particular the short span above allows a comparison to the last boundary from its residue and E. Conversely an occupied rank gives its wire and index or singleton. Obtain the packed \hyperref[sec:packets-supplying-row-data]{final profiles} once before the movement. The proposed lengths follow by true changes, including at stops and on cancellation. There is no new row search per changed rank.

\unithead{inventory-list-identity}{List identity}{List identity}
With load j in this block, v vacancies (zero in exact mode) and c vacancies among the positive terminal indices, the signed lists are \[
 \begin{array}{c|ccccc}
  &\text{leaf}&\text{source}&\text{terminal}
         &\text{physical vacancies}&\text{outer}\\\hline
  \text{exact}&l_u&p_i-c_i&E+S&0&0\\
  \text{wide} &l_u&p_i-c_i&E-c&c-v&m-j .
 \end{array}
\] Indeed \(\sum l_u+\sum p_i=j+v\) since \(\sum(z_u-d_u)=v\). Use \(\sum c_i=m+E\) and the actual internal load in exact mode. Every row sums to zero. A negative outer name exports a local item, a positive one accepts an outside item. A vacancy is a named empty supplier, distinct from an unfilled hole. It may occupy a coordinate on the wire or in the sink while that same physical slot holds data for an unrelated positive name. We will need its own translation in the wide case.

For a unit edit the total number of crossed endpoints before vacancy changes, with multiplicity, is bounded. The physical and virtual vacancy translations can have \(O(k)\) changes, since every moved marker is transported within the actual movement bound. Such movements concern names, before any rematch of the real data using their physical positions. The fixed ends ensure a negative source or sink index always names the same position while it lives.

\subsection{Paying for the changing source radix}\label{ch:complements}
In exact mode the \hyperref[sec:sources-removing-the-tilt]{source code} left a remainder of radix \(J(r_i)\), with \(r_i\) the direct length. It arises from a genuine digit of radix \(H_*=J(W)\). Keeping a fixed field large enough for every remainder would multiply the rounding loss by the number of sources. Instead let the row absorb the changing radix. This takes one more use of the same placement in the reverse direction and a small conversion at the sink.

\unithead{complements-two-complements}{Two complements}{Two complements}
Use \[
       B_c=2^{80k},\qquad A_c=\lceil l B_c\rceil .
\] In addition to the ordinary Q inventory put genuine \(A_c\) digits on the G wire indices, and put genuine \(B_c\) digits on G indices of a second copy. At each source take \(2W\) more genuine digits \(u_j\) of radix \(B_c\), besides the \(H_*\) input. Use the same first-copy locations for \(A_c\) as for Q \textbf{on the rows}, with no Q-specific interpretations of the contents. On the second copy negate the actual flows and use \(2a_i-c_i\). Apply \hyperref[ch:packets]{Packets} independently. The second direct length is \(2W-r_i\). Preserve its own offsets, controls and tasks. Two maintenance observations, one per copy, suffice. An additional observation can be on the entering numerical image, keeping just its profile including the arguments needed to apply true changes. No extra true numerical trajectory is required.

Let \(J_j=J(j)\) from Sources and \(L_j=\lfloor A_c/J_j\rfloor\) for \(1\le j\le2W\). Then \[
                 L_jJ_{j-1}\ge B_c .
\] Indeed \(A_cJ_{j-1}/J_j\ge B_c(1-2^{-23k})/(1-2^{-12k})\) and the last floor costs less than \(2^{25k}\). Put \(r=r_i\) just in this calculation. For \(1\le j\le r\), at direct position \(j-1\) in the first copy store \[
 (u_j\bmod L_j)J_j+q_{j+1},
 \qquad q_j=\lfloor u_j/L_j\rfloor,\qquad
 q_{r+1}=s',
\] where \(s'\) is the source remainder. These fields fit since \(q_{j+1}<J_j\) and \(L_jJ_j\le A_c\). Keep \(q_1\) in a fixed position of radix \(J=J_0\), also for \(r=0\) when \(q_1=s'\). Use the second copy at direct position \(2W-j\) for \(u_j\) unchanged whenever \(j>r\).

From r this gives the remainder before descending the source tree. To see a first-copy input use its position and its quotient in the preceding position modulo \(J_{j-1}\), or the fixed field. A replacement uses those two contributions. On growing r by one move the next input across and put its quotient in place of the former remainder. Install the new remainder at the new end. Reverse the procedure on shrinking. At both extreme lengths the same formulas apply. If an input also changes, take its bounded neighborhood in both views, for instance applying the change first on a local copy. Before moving the actual direct positions save the necessary old contributions. At the new locations apply the plan to the complete symbols, preserving unrelated components. A carrying position moves as an ordinary item and never needs the identity of a neighbor to travel with it.

\unithead{complements-one-fixed-sink}{One fixed sink}{One fixed sink}
Take the \hyperref[sec:inventory-sink-routes]{sink assignment} in each copy without a singleton. In a concatenation of F positions of radix \(A_c\) and F of radix \(B_c\) use ranks \(0,\ldots,F+E-1\) from the left for the first copy and \(0,\ldots,F-E-1\) from the right for the second. The second fits anywhere. Only the first \(E_+\) positions starting at F can be too small for their use.

Starting there use segments of length \(M=P^{110}\) and a possible short last segment. With \(D_0=1\) tabulate \[
     T_j=\lfloor B_c/D_{j-1}\rfloor,\qquad
     D_j=\lceil A_c/T_j\rceil,\qquad 1\le j\le M .
\] Then \(D_j\le1+2j\). Given this bound so far, the unrounded ratio is at most \(D_{j-1}(l+1/B_c)/(1-D_{j-1}/B_c)
 \le D_{j-1}+o(1)\) uniformly since M is polynomial in k and \(l=1+O(m^{-\nu})\). For a segment of length t and logical digits \(v_j\) put \[
  q_0=0,\qquad q_j=\lfloor v_j/T_j\rfloor,\qquad
  d_j=(v_j\bmod T_j)D_{j-1}+q_{j-1}.
\] Thus \(q_j<D_j,\ d_j<B_c\). Store \(d_j\) at the given position and \(q_t\) in one sparse record by segment number. A logical read or replacement also uses the next remainder, or the sparse quotient when last. An append takes the ending quotient into the new position and supplies a new one. A pop reverses this, creating or removing one record also at a segment boundary.

Execute both sink plans at \textbf{logical} ranks. At a boundary change keep the entering storage map while completing the moves on common positions and consuming the departing position. Buffer the sole new position. Then change the boundary and install that value. This costs bounded additional work per move, including at \(E=0\) and at a change affecting both a crossing and a neighboring carry. The temporary boundary operands use \(O(k)\) bits. The planned version may simply form the proposal from entering values and new inputs. Use separate sparse addresses for at most \(1+NW/M=o(m/k)\) possible quotients. Since \(\sum p_i\le m\), \[
       E\le\sum_i(c_i-p_i)_+
         \le \max_i a_i\cdot\#\{i:p_i<a_i-W\},
\] and \(\max_i a_i<M\). Even after rounding up, the number of records is bounded by the number of these sources, each with a full grant P.

\unithead{complements-price}{Price}{Price}
Each copy has \(G+NW\) positions including its \textbf{fixed} F at the sink, without fixed source positions. The excess over all additional genuine inputs, including the \(H_*\) inputs, is \[
 N\big(W\log(A_c/B_c)+\log(J/H_*)\big)
       =O(N(W/B_c+W2^{-12k}+2^{-24k}))=o(1).
\] Here ending quotients and packet records require the separate funded slots. Carry arithmetic on boundedly many limbs uses tables of polynomial size and construction cost in k, using exact rational powers for \(J_j\) in design. The fixed radices can all enter the common fragment chain.

\subsection{Matching surplus items to holes}\label{ch:matches}
We place the \hyperref[sec:inventory-list-identity]{signed lists}. First match within one block. In wide mode we will also match exports and imports \textbf{between} blocks. Use record reads only in both directions. Thus this procedure may itself be stored by \hyperref[ch:records]{Records}. It does not assume that a hole contains zeros.

\unithead{matches-marked-positions-in-wide-mode}{Marked positions in wide mode}{Marked positions in wide mode}
Use the wire and sink assignments before matching. A vacant supplier places a marker instead of an item. Store both directions between empty suppliers and physical or virtual marker locations. Only wire rows and sink ranks are eligible, including positive terminal indices in the virtual range. Their possible addresses take \(O(G+NW)\) positions in the sparse memory. Use explicit names and public time strides.

Take z virtual positions with c markers, so \(z=E_+\). Pair the markers in \([0,z-c)\) with the unmarked positions in \([z-c,z)\), bijectively. Keep reciprocal records only on actual pairs. A positive terminal name in the first interval thus means itself if unmarked, its partner otherwise. Negative terminal names for \(E<0\) are the original physical holes. Keep also the dense list of physical markers with the inverse location of each, giving the \(v-c\) negative vacancy names.

Identify every changed marker location. For the selected supplier request its actual position, including on a change of occupancy. On every reported transfer, even of an unnamed item, test the \textbf{entering or current} inverse at its origin. Move only the marker when present. Keep both interpretations. The real item that the matching had placed in a marked position travels by its own prescription. This gives \(O(k)\) changes including membership changes at a stationary position.

Maintain the dense list by deleting with replacement from the end, then appending, using current inverse links even for repeated moves. Changes of membership in the virtual pairing occur only at the reported locations or the \(O(k)\) positions crossed by z and \(z-c\). Drop pairs with an endpoint leaving, keep the others and pair exposed and new members in fixed order. Counts agree by construction. Report every interpretation change including to or from an unpaired index. Charge \(O(k)\) work with \hyperref[sec:work-long-entries]{long entries}. For finding an extremal item keep a mark for every completely empty node of a balanced binary tree over the sources. With ordinary bisection to singletons this gives fewer than twice as many marks as empty sources when any are empty, by counting maximal empty subtrees. An emptiness change updates along one path. An extremum query descends to one nonempty source, both in \(O(k)\) work. Only \(O(N)\) addresses are needed.

\unithead{matches-matching-the-local-lists}{Matching the local lists}{Matching the local lists}
In wide mode first pair the terminal and outer lists at equal indices up to the common length if their signs differ. Keep orientation and length and use \textbf{absolute} indices on all remainders. The number of pairs still needed is at most \[
                \sum_u l_u+\sum_i |p_i-c_i|+v,                 \tag{1}
\] since the two remaining special lists are on one side. This applies in exact mode without a preliminary step, putting v zero.

Use \hyperref[sec:pages-bounded-recursion-for-short-capacities]{bounded page recursion} with extra page size \(C_p=P^{220}\), ratio \(a_p=2^{\lceil(\log k)/4\rceil}\) and large fixed dyadic base \(D_p\). A fixed depth suffices, independent of \(D_p\), since \(C_p\) is a fixed power at most of k. Charge every record change in the current view. Lengths, totals, free-page lists and both translations are included. Use absence for an empty list and for its empty assigned data.

A step changes boundedly many endpoints with bounded total distance in exact mode, and \(O(k)\) items in wide mode including the direct pairs. A reversal of sign must cross zero. Keep the intersection of direct pairs with unchanged orientation and report all changes at their ports. Use different names on different sides. If a special remainder interval moves to a disjoint nonempty interval, use a second name and retire the old one completely, alternating with a paid selector. Thus no large empty gap has to be crossed. For intersecting intervals keep the natural order of changes at each end. Pair a departure and arrival on one side while possible and pair remaining changes of the same direction across sides. These are balanced edits by equality of the final counts. Translate every pair report before reusing an index. Cancel transient changes by actual names, using bounded lists in exact mode and long entries in wide mode. A persisting pair can receive a new value without changing the match.

For a nonempty leaf or source list of length l charge \[
                 O(D_p+\min(a_p,l/D_p)+l/C_p) .               \tag{2}
\] Constants here are independent of \(D_p\) and the leaf constants. This pays for the page records and the band translations below. In exact mode the terminal cost is included. Its length is at most the sum of the other lengths, so use subadditivity, also at zero. In wide mode allow \(O(D_p+a_p+v/C_p)\) additional records by (1) and Pages. Besides these counts allow the marker and tree records already identified, costing \(O(v+\#\{\text{empty sources}\})\) in wide mode.

\unithead{matches-address-space}{Address space}{Address space}
Let f count the \(Nf_0\) leaves. In exact mode use \(J'=m\). In wide mode use the peak load \(J'\) since binding this block to its current domain, including the endpoint being prepared. It starts at zero and is at most \(3K\). Total list length even during the match changes is \(O(m+J')\), using \(\sum p_i\le J'+G\), \(|E|\le NW\) and \(O(k)\) temporary changes.

Give the terminal, vacancy and outer lists direct page numbers through \(O(1+(m+J')/C_p)\), including both alternate names. Give leaf and source lists direct page zero. Sources need only this page since \(p_i\le f_0(1+P^{10})\) and \(|p_i-c_i|\le P^{210}\). For the remaining leaf pages group page numbers into bands \([2^d,2^{d+1})\). A list reaching a band has at least \(2^d C_p\) entries on preceding pages. Use \hyperref[sec:pages-bounded-recursion-for-short-capacities]{shortening} at this band, with \(O((m+J')/(2^d C_p))\) possible short names whenever reachable. Give each leaf a direct translation address at the band and each short name a reverse address and \(O(2^d)\) page addresses including records for next-level translations. Pay for unused-number links too. Allocate a name only on first entering the band and release it on leaving. No high record survives that release. A nonempty band header can be charged to any current use. A list uses \(O(1+l/C_p)\) live band and page records including its share of free links by the current-range rule in Pages.

There are \(O(k)\) bands. Below the first pages at most \(O(f)\) residual lists are nonempty at one level. Thus the number of possible addresses is \[
               O(k f + k(m+J')/C_p + f a_p) ,                \tag{3}
\] including all shortening. Use the upper bounds also for bounded transients inside a page update. The constant does not depend on \(K_0\). Give the lower levels, per-leaf arrays and direct page zeros permanent positions. The addresses for child translations at first pages are in the corresponding page ranges. Names and indices take \(O(k)\) bits. Get a band by the leading bit and use the polynomial table of strides, with the same bounded arithmetic for conversion back.

In particular take any sufficiently small fixed dyadic \(\zeta>0\). In exact mode at most \(\zeta m\) addresses suffice. In wide mode reserve one slice of \(\zeta m\) addresses and \(\lfloor J'/m\rfloor\) additional such slices. Indeed \(f\le m/(K_0k)\) and \(k/C_p=o(1)\), taking \(K_0\) sufficiently large. To include all prefixes of this reservation, at level i bound \(J'\) by \((i+1)m\) with monotone capacities. Order addresses by first permitted level, putting all permanent ranges at zero. Every such prefix fits \((i+1)\zeta m\) positions by (3). Tabulate rank and inverse for these \textbf{local} names at \(m^{O(1)}\) design cost in wide mode. Only the physical starts and their inverse directories need global addressing. At an empty block there are no leaf lists. The shortened names at high bands and their unused-number links are gone, and the special lists need only the base ranges. Thus a binding can end on empty without leaving any active record in a borrowed slice. This does not reset the permanent state of the block.

\subsection{Three disjoint pools}\label{ch:supplies}
Large deviations do more than save information on average. In this construction they supply actual slots with known names. We verify sufficient capacity at every installed image. For in-place work we need further guarantees during the edit.

\unithead{supplies-what-can-be-borrowed}{What can be borrowed}{What can be borrowed}
Use separate \hyperref[sec:records-contract]{record pools} for \hyperref[ch:matches]{matching}, for packet and forecast data together, and for modes. Call the middle one the \textbf{control pool}. Use one set of pools per block. All heads and counts and a bounded number of global words use a common tuple of \(d_h=O(k)\) bits per block. In particular include E, all bounded extra matching headers and, in exact mode, room for the external load and the initialization cut. Use sparse records for nonconstant data. The global tuple still needs to be placed.

Take \(b_0\ge3w\) also in the exact case. Allow \(p_h=d_h+b_0+e\) reserved bits in each exact control slot. Take \(C_{\rm slot}k\ge b_0+p+p_h\) for all slots. Widths can be fixed before the leaf constants. Take fixed polynomial name bounds in m with slack, then width multiples for records, the tuple and reserved parts. Only bounded words for links, indices, cut numbers, small masks, mode information and control state are needed. A constant-size set of related words can use separate fixed addresses. Label widths later chosen for precision do not become sparse record widths.

Use the following supplies, with no sharing between the three pools.

\begin{itemize}
\item
Give complete slots of each \hyperref[sec:sources-the-quantities-used-by-placement]{grant} from its fixed end alternately to control and matching, control first. A one-bit change cuts at most one slot.

\item
At \(q>T_\ell\) give a fixed number of literal slots from the \hyperref[sec:sources-designated-inputs-and-total-charge]{tag} to matching, and at least one to control. In wide mode give a fixed number also to matching at every empty supplier, from its vacancy slice.

\item
Take aligned blocks of \(b_*\) consecutive releases on the \textbf{absolute} positive leaf indices, aligned from zero and wholly released. Give one slot per such block to control or matching by parity of block number. Use the initial bits of the concatenated available fields. Fix \(b_*\ell\ge C_{\rm slot}k\) for the exact low width of Records. For wide short fields take \(C_s\ge C_{\rm slot}\), so one may take \(b_*=1\). Each parity gives at least \(d/(2b_*)-2\) slots from a run of d releases. A change at one end affects boundedly many blocks.

\item
At every donor use the literal low \(uk\) bits of its \hyperref[sec:private-price-and-releases]{private header}. Give one slot to control and a fixed number to modes, choosing u accordingly.

\item
In wide mode give matching and control additional permanent slots polynomial in k as specified below.

\end{itemize}
Every slot is a fixed literal range or uses the release route by absolute index. No inverse of a private body or source is needed at a given valid name. Protect the actual used ranges under ordinary changes. The granting tape hands off bits at the changing end. A forced tag knows its active slices and the literal q has a different slice. Keep any unchanged donor strips intact. Give every interrupting change an old loss and a fresh gain. The profiles of a leaf and source report boundedly many changes to tag, release, vacancy and grant slots in an edit. The donor transitions cost \(O(k)\) even counting the temporary openings of the \hyperref[ch:closing]{closing procedure}. The same bounds include loss and reinsertion of a literal range that is interrupted in a local rewrite. No scan of the slot owners enters these notices.

\unithead{supplies-paying-for-matching}{Paying for matching}{Paying for matching}
Use \hyperref[sec:matches-matching-the-local-lists]{the actual count (2)}. Any nonempty source list has length below \(C_p\) and the source gives a full grant. Its charge \(O(D_p+a_p+1)=o(P/k)\) fits the matching share. An empty wide source also gives a full grant since \(p_i=g_i=o(a_i)\), so its share pays as well for the sparse emptiness marks.

Every nonempty leaf list has \(q>T_\ell\). If \(l_u=d\), choose \(D_p\) large after \(b_*\) and the uniform constant in (2). The variable part is then at most \(d/(4b_*)\) eventually. Otherwise \(q\ge P^{10}\) and \(d=\lfloor(q-T_\ell)/(C_*k)\rfloor
\ge q/(2C_* k)\) eventually. Thus \(a_p+l_u/C_p=o(d)\). This dichotomy includes the delayed wide release at saturation, where the first case can apply even at \(v_u=P^{10}\). A fixed number of tag slots covers the remaining deficit, including short runs and the fixed \(O(D_p)\) cost. Choose \(C_{\rm tag}\) for this and the control slot. In wide mode charge the additional \(O(v)\) records to actual empty suppliers, choosing \(C_{\rm vac}\) accordingly. Permanent slots pay \(O(D_p+a_p+1)\). All these constants precede \(K_0,C_*,C_\ell\).

\unithead{supplies-funding-the-active-modes}{Funding the active modes}{Funding the active modes}
Keep one record at a heavy native or irregular merge. It contains its mode, birth and forecast marks as needed, child masks, donation flag and the direct numerical data used instead of regular list coding. The latter are bounded groups of \(O(bhL)=o(k)\) bits, including true reduced coordinates and the actual residues used by \hyperref[ch:division]{Division}. Include the at most k-bit private quotient on a nondonating irregular merge. At a heavy native one needs only the indicated flags. Omitted all-light cases use absence. True labels, generators, phases, guard and lift services have separate fields. The open representation permits the same record width including both masks and the temporary data in \hyperref[sec:open-keeping-the-old-split]{Open products}. Choose d in Records large enough for one record.

By \hyperref[sec:pressure-the-supply-from-rare-labels]{the supply proof} at most \(C_0 Z_d\) sites are active, for \(Z_d\) donors and \(C_0\) independent of the later radius coefficient C. Take at least \(C_0+2\) mode slots per donor, fixed before u. With an addressable proposal, use endpoint reassignment. In place follow the \hyperref[sec:closing-preparation-and-opening]{strip order} of Closing, using newly available space on a switch even at a temporary nondonor, but giving a control slot only on actual donation. Newly active sites obtain the strip before the record. At most \(C_0+1\) records per available strip on average suffice, also after each strip loss. Retire slots individually. Unlink a free loss. On an occupied loss move the owner to a current free slot, transferring the displacement and correcting the owner's slot name. Such a slot exists since even after the loss there is room. A later loss may transfer this same owner again. This costs bounded work per slot event.

Always use the actual current genuine group in a presence change. Restore it and release the slot on deletion. On creation put the displaced part in the slot, preserving the current lows and unrelated fields. No genuine is changed by these operations, which use a stable match. The movement stage in turn can change a genuine without changing any mode. A mode slot is never a working register, even while its owner is open. Finish retiring it before the strip's ordinary header is restored.

\unithead{supplies-control-including-after-a-large-excursion}{Control, including after a large excursion}{Control, including after a large excursion}
Write s for the number of all control slots. Include both copies of \hyperref[sec:packets-bounds-and-return]{packet records} when required, with all pending work, and the \hyperref[ch:forecasts]{forecasts}. By their bounds and \hyperref[sec:complements-one-fixed-sink]{the sparse ending quotients}, the installed demand for these clients is at most \[
       O\big((P^{-1}+P^{-10})Z\big)+k^{c_0}+O(k s/P).
                                                               \tag{1}
\] The last term uses the full grants producing the quotients. The fixed exponent \(c_0\) can be taken before \(C_A\). Take \(c\ge c_0+4,\ C_A>c+3\) also meeting the earlier requirements. Since \(Z\le Z_d\le s\), (1) is at most \(s/4\) when \(s>2k^c\). In wide mode take polynomial permanent supply exceeding \(2k^c\).

Suppose in exact mode \(s\le2k^c\). No grant can be full, since a full grant alone supplies \(\Omega(P/k)\) slots. Hence \(c_i=p_i\) everywhere. The total number \(d_*\) of releases is \(O(b_*s)\) by the parity bound and the tag slot at every leaf with releases. No \(q\ge P^{10}\) is possible since that would give \(\Omega(P^{10}/k)\) releases. Thus \(v_u=q^\circ\) and \[
                  E=-S-d_*\le0.
\] There is no ending quotient. Moreover \(Z\le P^{10}\) and \(|E|\le b^2P^{53}\). By \hyperref[sec:pressure-return-to-small-support]{small support} the installed packet controls vanish in \textbf{both} copies by the incoming bound \(P^{58}\), even accounting for a suspended frame. Forecasts also have zero sums, contributions and clock throughout the forest by their return proof. Thus the ordinary control demand is zero in this range. The \(s/4\) bound is valid everywhere.

At \(s=0\) there is no complete grant slot since the first would supply control. There are no active tags, donors, modes or positive leaf lists, and all source lists and the terminal list are empty. Even the short names and free lists of matching have their public empty states. The tuple, apart from external data handled at startup and return, follows from S and defaults, including \(E=-S\). This does not require guard or lift state to be trivial.

\unithead{supplies-where-the-addresses-fit}{Where the addresses fit}{Where the addresses fit}
Use consecutive record addresses at fixed source positions. Take \(g\) in \hyperref[sec:records-exact-groups]{exact grouping} also sufficient for the tuple and bank widths. Set \(\zeta<1/(4g)\) in \hyperref[sec:matches-address-space]{Matches} and \(\zeta\le2^{-10}\) in wide mode. Every mode has a site address. Include every potential tracker, frame, task and comparison address by the direct bounds of Forecasts and Packets. These and all other nonmatching sparse records have \(o(m/k)\) possible addresses. Indeed there are \(O(N)\) numerical sites and the ranges for ending quotients, vacancy maps and empty-tree marks are \(o(m/k)\). Group site and public type ranges by time, height, record category and tree level as applicable, using polynomially many strides in k. Ordinary local indices use shifts and fixed-radix arithmetic. Short public descriptors use the charged tables of the individual services. Reserve the stated ranges regardless of occupancy.

The fixed region has \(m-o(m)\) positions. This covers matching and all these address ranges, with room for the \(O(k)\) separate exact groups. A wide block can also lend up to 56 slices of \(\zeta m\) addresses by using the long parts of its pairs. Logical names on such slices are within their own block's pools. The actual slices, translation directories and global match still need to be supplied. All these uses are of the optional intervals of Records. No physical item position is subtracted or reserved empty, even at a negative hole. The slots themselves use the stated fields and a polynomial number in k of additional local bits in wide mode only.

\clearpage
\startsec{Worst-Case Updates}{Updates}
A bound on the total number of changes would permit a single long operation. We instead keep enough information about unfinished changes to serve the next operation immediately. The main invariant concerns the work still due when a new event arrives. It also determines which old and new positions must coexist.
\subsection{Reading an intact image}\label{ch:observations}
Here we specify the old information needed to change the placement or answer a query and bound the size of the calculation. With a paid bank of \(O(k)\) addressable local words the proof will already give an online algorithm. We also need bounds that apply \textbf{without} that bank. In particular we separate the number of simultaneous tasks at a cut from the number of steps over all cuts.

\unithead{observations-requests}{Requests}{Requests}
Take the installed image with the actual terminal and source data, capacities, modes, translations, signed lifts, forecast records and private and promotion fields. Allow the raw accesses of their subsections. In particular the entering fields are still readable in their entering order. Use the \hyperref[sec:division-physical-precision]{precision rules}. Supply the following geometry, charging in actual multiplicity when a client adds tasks.

\begin{itemize}
\item
On a bounded number of base strings allow the low grid of \hyperref[sec:geometry-scales-and-order-of-choices]{Geometry}, including numerics and full private openings. A trajectory can specify its next bits adaptively if each actual name requested is a restriction of its eventual base.

\item
Use high references as in \hyperref[sec:paths-sharing-continuations]{Sharing continuations} with (1) there, including any requested isolated points, partial spans and repetitions. Ask for a prediction, post (consumption), birth, numerical split or full opening. A numerical split includes the actual child consumptions and its numerical inputs. A full opening also needs its numerical predecessor \textbf{even without flags}, and permits inverse access inside the private product. Give the word of a span before using it, including if serving individual requests along that span. Charge a separate high point for each independent entry, including each requested promotion center and named receiver and its center if needed.

\item
Include the numerical column demands of \hyperref[sec:errors-temporal-paths]{temporal paths} at their stated cost. Include pure spatial paths only at their charged tops. The off-base left variants below those tops have a raw calculation of their own.

\item
Allow \(O(k)\) direct calls and specified individual private indices besides automatic jobs, charging a scan for its actual number of requested indices. Allow \(O(k/\lambda)\) additional exact scalar forecast calls. Count the terminal and final \hyperref[sec:packets-supplying-row-data]{packet row} separately as below.

\end{itemize}
\unithead{observations-why-the-dependencies-stop}{Why the dependencies stop}{Why the dependencies stop}
Read terminal data first, including the actual total. Use each truncated split directly with its earlier completed subset, at time zero with zero input. The spatial division there is ordinary with no promotion. Even if flagged, its parent and earlier child inputs are available from the terminal data. At strict crossings obtain all inputs by the one selection \(uv,w\mapsto(u,vw)\) of \hyperref[sec:division-temporal-inputs-and-boundaries]{temporal boundaries} on that earlier truncated split. Take consumed values even at equality on the child cut. None of these boundary calculations needs a full split below it. At \(g=e_{t-1}\) the preceding split is \textbf{full}, with its actual child consumptions.

For full cuts use higher cuts before lower. At one cut use this order.

\begin{enumerate}
\item
Lookahead for low residues uses raw fields and lifts, or terminal data. Selection directions are public given the word. A required spatial prediction before the split uses strictly higher splits. Both the post vector and its label come from above or the terminal. The label at a child needs one private index and the full opening at its parent. No private opening needs the enclosing body's outgoing label. For a generator inverse request its label separately.

\item
At a sending promotion read the signed vector. For a numerical demand with negative tests, undo the stationary changes. For a positive test needing inversion, or \textbf{any} demand for an incident birth label or true pair, use the \hyperref[sec:promotion-traversal-and-changed-receivers]{whole inverse}. Take center post data, the incoming consumption at this cut from an earlier time or a completed subset and the post data of all old joint and named receivers. A later time for a receiver is harmless. These are \textbf{post} requests. They need no current-cut split. There is no simultaneous preceding send at a link and a receiving body keeps its vector. Thus one can obtain all the required births before inverting the splits.

\item
In increasing time use the actual flags in \hyperref[sec:division-what-the-inverse-reads]{Division}. On each numerical route that needs Z, even a prediction-only step, take the bounded footprint back to a boundary or seeded ending including its block prefix. Allow that whole footprint even at a direct mode. For a flag needing earlier inputs add the corresponding bounded footprint at the preceding time, including any ending prediction, on the restricted words. Extend recursively beyond it only through new flags. A late flag alone needs no spatial restart. For an early flag get also the true birth and any spatial prediction \textbf{before} its split, and the true preceding numerical split with corrections and child values or the boundary. All its own nonraw temporal prerequisites are earlier. Now obtain \(\pi q\), add H to get Z, and take the true or predicted spatial step as requested. For a full opening take the actual rank with all its inputs. A numerical companion does not itself require a second companion.

\end{enumerate}
Every shift or mask here is at its actual endpoint. In particular an entering positive test or the need for a joint can be found from the exposed digits before inverting the star. Neither temporal testing nor the bearing of a potential promotion movement is inferred from conjectured new digits in this calculation.

\unithead{observations-size-of-the-calculation}{Size of the calculation}{Size of the calculation}
A leg is the search from one high start or continuing match up to the next whole decision or terminal, with the charged span where applicable. A route consists of these legs linked at matches. Install its geometry as in \hyperref[sec:paths-finding-a-true-vector]{Paths}, scanning the positions if necessary. Distinguish answers \emph{before} a split from those needing the split, and true steps from prediction. At a miss only the indicated child needs to be exact. At a match insert or reuse one request for the bottom consumption, by restriction, even when awaiting its solution. Continue above it only on first insertion. Include partial preparations and lookahead for residues. Each companion over common cuts has a restricted word at the preceding time with height larger by \(4r\), and uses the direct boundary rules off those cuts.

Low prerequisites are restrictions increasing height, so the full low grid on the given bases has \(O(k)\) points including repeated uses of each in boundedly many roles. Group the upward and earlier exits, charging separate high starts and companions as needed. By \hyperref[sec:geometry-scales-and-order-of-choices]{the threshold estimates} there are boundedly many per base and time at scale \(O(D_t)\), satisfying (1) of Paths.

Use a separate charge for a restart generated by an early flag and its predecessor, a positive promotion inversion, a joint receiver or a named request. For each actual trigger allocate a bounded number of new roles only once, including label requests high enough to reach the storing parent. That parent can require its own companion, but no label of its own to supply the index. Count any additional triggers on these routes in their own right.

To check the suffix condition simultaneously, earlier and higher steps restrict. A forward step to a receiver appends a color but asks only for its post data. Its storing body is at least \(4r\) higher in absolute cut or a boundary. At the new time the height is then at least the sending height. At equality opposite parity rules out a sending promotion. Thus along successive such steps the sending heights strictly increase. Use \hyperref[sec:lifts-names-and-charges]{the suffix calculation} also for the additional roles, starting with the actual patch at the given reference. This patch still fits as \(H\) increases and \(\Phi\) decreases on the climb, allowing fixed neighboring steps, including the bounded changes at column starts. The post request right at a receiver might have height \(j-4r\), but a sending height has \(j\ge2\Phi(g)\). All new full jobs generated from high starts stay high. A boundary ends the chain.

Now apply (2) of \hyperref[sec:guards-low-and-high-positions]{Guards} to \textbf{all} potential triggers on this family. Their distinct high positions have \(O(k)\) total H per dyadic absolute band. Each restart has comparable height charge in a neighboring band. This establishes the input bound of Paths without a factor per round of discovery. Including distinct matches, the starts, legs, ends, promotion encounters and independent points satisfy \[
      \sum H=O(k\lambda),\qquad
      \#\text{ such records}=O(k/\lambda),                 \tag{1}
\] because \(H\ge J\). There are \(O(k)\) spatial steps including lookahead and preparation. Signed vector accesses and boundary entrances at \(O(\lambda)\) per encounter fit this price.

The bounded temporal neighborhoods of spatial visits and restarts cost \(O(k)\) visits altogether. Give a reached flag its preceding neighborhood once per role, including repeated calls from a seeded prediction or the earlier input of an early flag by linking to that same neighborhood. This still costs \(O(k)\) by \hyperref[sec:guards-last-flags]{Last flags}, taking the gap constant there large enough for the blocks. At any one full cut g there are in fact only \(O(k/\lambda)\) distinct required sites including unflagged neighbors. For spatial visits use (1) since each leg visits g boundedly often. Early flags use their own charge in (1). The late-only chains at g use boundedly many tests for each base and each of a bounded number of tiles of this absolute band. Each such test pays \(O(k)\) total credit with \(\Omega(\lambda)\) per reached flag. Include directly the initial bounded trips, including the \(O(b+h)\) extra branches of isolated temporal edits. Take boundedly many neighbors per flag. The per-cut bound will control storage. Only the aggregate visit count justifies the time bound.

A full opening uses boundedly many header, exposure, mark and proxy group accesses before individual indices. Count the last high private index at each full opening, whether joint or not. The \textbf{other} distinct high joints sum to \(O(k/\lambda)\) by (2) of Guards and \(H\ge J\). For low joints use the \(O(k)\) bound there. Thus even with a separate charge per such joint, and all specified indices, the work is \(O(k)\) when each common inverse is made once. An additional repeated use must pay for access to its common data or keep them, as well as for the particular index it needs. A private rank is not the collection of long labels.

\unithead{observations-online-algorithm-with-a-bank}{Online algorithm with a bank}{Online algorithm with a bank}
Use \hyperref[sec:work-long-entries]{long entries} keyed by actual coordinates, word, side, role and any index. Keep both requests and answers even for later adaptive calls, allocating one bounded record per elementary clause with boundedly many inputs. Represent streams by chains of clauses, charging for every index. Separate low residues, high precision, and absolute scalars. Use fixed sufficient precision for each type as specified in Division.

On demand, discover clauses, first taking the legs of the requested routes. Scan a leg with a \hyperref[sec:forecasts-reading-a-path-of-approximations]{forecast walk}. At each column add out-and-back excursions to earlier times. Charge the first incoming arc of each flag role for the descent from its immediate caller and return. Expand that role once. Reaching an allocated role pays only for the trip to it. All arcs between consecutive flags, from a column or to other immediate data have bounded length. Activate new spatial starts separately with the actual words there. Attach ordinary temporal edits by another pass along their originating spans if needed once they are found. Use their bounded branches before advancing, starting separate walks for the isolated exceptions. Thus even with return trips there are \(O(k/\lambda)\) walks of total length \(O(k)\). These are visits for discovery. Numerical values need not yet be available.

Use the word known on entry to a leg, padded to its left and in any bounded future extension for a common walk key. Earlier steps restrict it. A final change of \(O(ar)\) bits, even for a whole temporal block, uses the individual substitution. A color for an independent start belongs to that start's word. Take also walks shifted by one cut or time for child and feeding splits. The first \(8r\) bits cover two child digits, the last \(9r\) cover two colors plus the component lane. Thus the variants give all needed summands together including for \hyperref[sec:division-temporal-blocks]{the estimate of Z}. Keep the packed contributions and masks, at most \(O(2^{17r}\lambda L)=o(k)\) bits per answer. Extract or combine specified pieces by short tables. When another kind of answer is needed at a solved point charge for its own additional dependencies.

For low sites discover by restriction before taking estimates. Even when the next base bits are given adaptively, keep the reached words by actual names. Once the trajectories are known, use one vertical walk per time and base with its neighboring supplies. Take the whole grid including skipped portions for \(O(k)\) more work. Use direct access to truncated roots and the b initial variants on their actual child cut, including at strict crossings. These are boundedly many grouped calls per truncation, so \(O(\lambda)\) per call fits. Also take the final packet batch at the price \(O(\lambda\rho bh)\) of \hyperref[sec:packets-supplying-row-data]{Packets}, covering all suffixes there by the two actual boundary openings.

Evaluate the clauses needed for the current demand by a return stack or unresolved-input lists, sharing the reached answers. Refine each span into its actual ordered steps. The lower answer of a span is never an input of its higher steps. This gives the acyclic order proved above even if another span is waiting on a continuation from it. For each private parent store common data and the \hyperref[sec:private-repeated-access-to-an-intact-product]{joint corrections}. For a promotion save its movement mask and the opened long answers at the center and at old joints. A late ordinary receiver needs just its own post data, output digit and the center lane before and after its one stage, known from the endpoints. Undo the one stationary receiver division with these radices. A label demand after a negative numerical test can still require a first full traversal.

Thus every prefix of the computation on this intact image takes \(O(k)\) work and \(O(k)\) local words under the input bounds. Repeated references to cached items have still been charged. All added short tables have \(2^{o(k)}\) local design work and bits. We have not yet paid for this bank, for any change of the image or for buffering the client's answers. In particular the count alone does not permit keeping this algorithm on an operation with only \(O(k)\) temporary \textbf{bits}.

\subsection{Computing the numerical answers in bounded registers}\label{ch:reports}
Suppose \hyperref[sec:pressure-return-to-small-support]{small support} so forecasts are zero. We give the old calculation of \hyperref[ch:observations]{Observations} with only \(O(k)\) temporary bits, hence bounded local registers. Keep the entering image intact. The service returns \textbf{numerical} answers, including their required label inverses internally. We will handle the other demands for long labels and for changes of representation separately.

Use the high starts of Observations, including the actual companions required for full openings. Give the words of any one span as there, but permit arbitrary online arrival of successive starts, even depending on the previous answers. Permit the low trajectories in the row order below. For extra temporal edits with a different displacement at each column of a span, supply here only the true spans and the \textbf{distinct early requests}, each at its own charge. We will use the block structure separately for the variable words.

\unithead{reports-two-kinds-of-index}{Two kinds of index}{Two kinds of index}
Keep a bounded number of base strings including all already used positions, even at the left. A new base may come with arbitrarily filled earlier bits. Extend on the right. For internal arrivals at later times, include any unknown letters in the actual literal patches of the requests. No earlier statement about a base bit may be changed. Thus for counting we can take the final bases, filling the unused parts arbitrarily.

For the charged records in (1) of Observations keep coordinates, short handles and one literal right patch. The total width of a record at a start is \[
 O(\lambda+r(H(j)/\Phi(g))^{1/4})=O(H(j)/\lambda)
\] since \(H(j)\ge\Phi(g)\ge J\). The patch has length at most \(\Delta=\lceil k^{1/3}\rceil\) eventually. This costs \(O(k)\) bits altogether. Copy a new patch at an independent reference. Do not derive one letter by following an unbounded chain.

\begin{itemize}
\item
\textbf{Implicit keys.} To index \(O(k/\lambda)\) records on actual long names with \(O(\lambda)\)-bit descriptors use \hyperref[sec:work-long-entries]{long entries} with a change of storage. Save just the descriptor in place of a key, also at child boundaries. Require that the key be immutable once referenced and expandable in bounded time. At a node expand the candidate key on demand. The compressed trie and its update use only this and the query. With short handles and slot data a node of fanout \(O(d)\) costs \(O(d\lambda)\) bits including its control. Keep packed nodes in bounded registers, using shifts, masks and a bounded choice of limbs. The splitting proof there gives \(O(k)\) bits even with spare nodes and \(O(d\lambda)\) for a fresh map. Initialize only the root, live prefix and counters. The time bound is the same including resets on actual use.

\item
\textbf{Column reports.} There are more positions than this. They acquire just a bounded number of bits each. Keep a dictionary on actual keys consisting of g, time s and word on \([g,e_s)\) for the regular high requests for \(\pi q\). Use presence and solved bits and the two bits of \hyperref[sec:lists-two-changes-and-four-possibilities]{the list rule}. A key has only one present location in this dictionary. The stored item depends on neither its first naming base nor the reason for asking. Use direct data outside regular high full sites, with a boundary opening at a truncation if needed.

\end{itemize}
Here is the layout for the second index. Append one range at a time, in a fixed stride along a leg, also allowing a singleton. Its header gives the serial, time t, geometry, base and patch. At each column g supply a complete run of z positions at times \(t,t-1,\ldots,t-z+1\), with holes. Use the actual restrictions of the word to those times. We will have \(\sum(1+z)=O(k)\) including empty columns and \(\max z=O(k/\lambda)\).

Store unary lengths with terminators followed by the fixed-width records, concatenating headers and their columns in pieces of \(\lfloor\beta k\rfloor\) bits. Use short counts in the header for the first local column index and number of appended columns of this fragment. Split before a column or header that would overflow, repeating the current header in a new piece when continuing a range. Since a header and a column both have \(o(k)\) bits, a closed piece has at least \(\lfloor\beta k\rfloor-o(k)\) bits of original data. Reserve boundedly many pieces. Use a table on each piece and serial and index to return the physical beginning and length of a column. Change a report in place by masks, preserving presence. Once appended a column never moves.

For a search by g, s and actual word, extract its last \(\min(\Delta,e_s-g)\) bits. For each base supply the corresponding last bits, padding unknowns with zero, and test by direct comparison whether all bits of the earlier part are known and equal. Pass just these short fields and the coordinates to a table on the piece. A candidate has \(e_t\ge e_s\), so its patch affects at most the last \(\Delta\) bits of this interval. Require equality on the earlier part. In the base fragment replace the indicated bits by the literal patch, clipping at \textbf{both} ends. Compare with the query. This is actual equality, even if the final base differs where positions had still been unknown. The table tests coordinates and presence too, returning the location or a miss. Combine the bounded number of replies. Any parse of valid data is polynomial in k, with limits and defaults on invalid indices. The total local design time, design scratch and resident bits are each at most \(2^{\beta k+o(k)}\). No complete long word is needed as a table index.

\unithead{reports-discovering-a-request}{Discovering a request}{Discovering a request}
Keep all previous answers. A new request starts a wave. Install the new spatial routes, queuing their additional starts to exhaustion. Follow the steps of \hyperref[sec:observations-size-of-the-calculation]{Observations} including the prediction and lookahead roles. Store the legs with links at common matches, using implicit keys on actual names. Use the same method for early starts, promotion decisions and private parents. On the first relevant demand for a star, schedule its center and old joint data. A first request for a true birth, post, predecessor or prediction can require a new paid point even at a word with known \(\pi q\).

Finish the columns of a range before starting another. At g take all regular \(\pi q\) demands of the bounded temporal footprint of a needed Z, even when one of those demands already has an answer. Include the actual earlier sites needed at a seeded ending. Test each demand against the current column and the dictionary above. On first discovery set presence and pending status. For a flag queue any automatic spatial requests as in Observations, including the required true predecessor for an early flag. Expand its bounded earlier neighborhood here. A duplicate encounter needs no repeat of this expansion. An older pending key outside the column already had its temporal expansion and any spatial calls enqueued. Inside the column process each new position once. An earlier wave is solved.

All these steps stay at the indicated g with restriction to earlier right endpoints. If this column adds u new keys, its deepest new one is at distance at most \(C(1+u)\) from t for a fixed gap bound C. Indeed only first encounters continue and the distance to the first or next fresh one is bounded. Use presence and work masks by time offset on \(O(k/\lambda)\) positions, including the extra gap for hits. Set them empty in bounded time. Find set bits by short chunks. Append the run of new keys with holes, empty if none. Now both length promises follow from the aggregate and per-cut estimates of Observations. In particular we pay for holes over the \emph{entire} invocation and do not allocate a short handle per late flag.

\unithead{reports-turning-discoveries-into-answers}{Turning discoveries into answers}{Turning discoveries into answers}
Process the new range positions and point tasks by decreasing cut. Allocate bucket heads of \(O(\lambda)\) bits at multiples of r and a mask of nonempty buckets. Advance each range one column at a time with one link and cursor. On emptying a bucket clear its bit and use the greatest remaining one by short chunks, avoiding a scan of all buckets per wave. At a cut read the appended columns by their serial and index. Enumerate only these runs. Order their present keys by increasing time using a fresh implicit map, with descriptors of the range and offset, and short links into the reports. By the per-cut estimate all fit. Older solved keys are still available from the dictionary, with no need to enumerate them.

The invariant at g is that above g we have solved the new temporal requests and have the following additional data on the agreed routes.

\begin{itemize}
\item
Each promotion post with a complete preceding descent gap has the \hyperref[sec:paths-a-parity-for-a-solved-gap]{parity} of the possible surviving lane. Use it only when the whole gap was covered. This is determined by the route including its top, miss and requested endpoint. Record the actual moved lanes for an inverted star, \(O(\lambda)\) bits per such index and per encountered promotion, using its paid handle. The nonzero sign follows from the signed lift. A list fits in \(O(h\lambda)\) bits at one star. Convert to a packed mask by short table without a repeated traversal. A numerical negative uses stationary moves.

\item
A position needing Z can read a bounded report of all its regular selectors on the bounded footprint, by distance from the leg start. Save these bits also for repeated occurrences. Direct sites use their own rules. The contiguous report for the leg has no pointer per step.

\end{itemize}
Here is how to use the invariant before extending it. For a charged point at height j get any already solved higher input by the repeat rule of Paths. In particular, to compute a parity now at g, start from the preceding \textbf{higher} post using its parity and the gap above it, or the actual terminal or miss with its lookahead. Invert the encountered higher promotion by the mask and signed lifts, and use true division to reach the new post. This does not assume the new parity. Apply prediction from its own top including the original phases and carries. Use only the saved bounded reports and raw data for Z, taking the two bits on each needed slot as in \hyperref[sec:division-what-the-inverse-reads]{Division}. A true start must have paid for true positions. Following links up and enumerating their relevant ranges down takes \(O(H(j)/r)\) time including lifts. Indeed the bounded number of gaps met, preparations and lookahead have \(O(H(j))\) bits, and a whole intervening match has \(\Omega(H(j))\) bits on this scale. There is no long link chain inside one such range.

For an automatic label at a higher parent, repeat also its companion and get the true inverse and \hyperref[sec:private-repeated-access-to-an-intact-product]{private corrections}. Create this correction string only once per parent, on first need. Its locator is a charged record and the total correction length is \(O(k)\) by the private joint estimate. Thus a new index needs one real field calculation besides its charged parent reentry. A truncated parent uses its terminal and subset rule with the same private service.

At g fill all post markers and invert the required old stars using precisely these higher accesses. Take one receiver at a time. Reading its post label uses a higher parent with numerical movements already known, never another long star inverse. An earlier incoming consumption at this cut also needs only higher data or the completed boundary. Save the movement masks and discard streamed long answers. All necessary births are now obtainable. Numerical access to a previously inverted star uses its actual movement.

Next solve the new regular \(\pi q\) requests in the indicated time order. Read earlier regular selectors by actual name. They are from a previous wave or already solved at this cut. Use the true earlier Z for a late flag, including the prediction from zero at a seeded entrance and the actual earlier offsets. On an early flag use its registered birth and any spatial prediction from before the split. Take also the earlier true split with its child consumptions and corrections using the earlier birth, any required prediction and the already solved Z, or the prescribed boundary. Thus perform the actual first inversion on the intact view. There is no recursive invocation of an earlier flag's list calculation. Set the corresponding two bits by the resulting true class, even on a first flag. Finish the bounded report of each spatial occurrence by the same dictionary. Drop the temporary map at g. This proves the invariant.

A paid point can now use this same repeat method including its actual split as requested. For a span initialize at its upper end with the true data and any needed preparations and use the ordered reports in a scan, taking its companion in the same order. Each paid point and leg permits boundedly many such uses. Initial discovery is charged \textbf{in total} within the invocation, not bounded individually by the repeat price of a point. By (1) of Observations the sum of repeat prices is \(O(k)\). All other work is bounded by the same visit counts as there and the actual sizes of the new columns and records. Each wave touches only its own new work and the specific paid repetitions. Thus the total time and temporary bits are \(O(k)\), including packed storage, traversal stacks implemented by the links, the work queues, short maps, reports and working registers.

\unithead{reports-reading-consecutive-rows}{Reading consecutive rows}{Reading consecutive rows}
For a fixed low base use increasing time, descending in each row. For each low split keep the free \(\lfloor Z/B_0\rfloor\) of its entering view, \(O(bh\lambda)\) bits, and keep the true vector at the top of the low run on this row with \(O(D_t+\lambda)\) bits per coordinate. Use \hyperref[sec:division-physical-precision]{the small values}. Recover the remaining Z coordinate by summation. Obtain the top and earlier high exits by the high service, or use the true terminal data, with an actual truncated calculation where needed. Prepare the bounded exits at this time just when their words are known.

Keep two rows. Repeat the preceding one down from its saved top in step with the current one. Traverse also any skipped previous low splits needed to reach the next common cut. Read each earlier Z by its saved floors and raw exposure, since \(R=B_0\) there. From its current parent, free residues, carry and phases obtain the entire group of child consumptions. Keep just the continuing child across steps. Thus every current step has its parent and its actual earlier inputs even if both were flagged. At equality use the full link and at a strict crossing the truncated split. There are no selections, seeded endings or promotions on these low runs. The first row has zero preceding input. For a trajectory first requested at a later time, sweep once on the already specified earlier restrictions. Appending on the right preserves all of these. Advance thereafter with actual arrivals only, pausing the frontiers over new high calls.

Their total space per base, including current groups and a bounded number of neighboring first splits needed by the client, is at most \[
 O\big(k+bh(\lambda(1+\sqrt{k\lambda}/r)
                     +\sqrt{k\lambda})\big)=O(k)
\] since \(bh\le k^{.007}\). All low steps still cost \(O(k)\) by the grid count. Each frontier supplies its current numerical contexts in order, with the preceding input or boundary. Additional full private inverses must pay their joint and index costs. No general repeat at arbitrary lower points, retention of a sequence of long answers or re-reading of a repurposed field follows from this lemma.

\subsection{From a digit change to a list of instructions}\label{ch:incidents}
Take the local code with genuine inputs assigned distinct physical roles. A numerical step may replace one source label with a unit or zero count change and replace one independent genuine digit. Either can be omitted. Include maintenance of the representation itself. A separate movement program will realize this interface even when the source of a genuine digit moves.

We give a common procedure for finding true changes. In the larger workspace use \hyperref[sec:observations-online-algorithm-with-a-bank]{the bank} and keep answers at their actual names. In the smaller workspace take \hyperref[ch:reports]{Reports} and regenerate needed answers. Require small support in both images there. Keep only the instructions specified below and boundedly many isolated long operands. In particular the procedure does not hold all labels for the proposed installation. The entering logical image remains available throughout the procedure.

\unithead{incidents-independent-access}{Independent access}{Independent access}
At a native, take incident residues as in \hyperref[sec:packets-supplying-row-data]{the packet calculation}. They yield the true count and \textbf{all} split differences d by centering because W and the clamp sizes are polynomial in k. They give the projected norm by the sum of \(d^2/l\), determining the mode and, with the count, the capacities. The incident groups fit \(O(bhL)\) bits. Imply each long radix separately from this description. Use the \hyperref[sec:private-access-and-replacement]{private inverse} in the full or shortened header, without a list change. Taking y after the joint stream gives the source index at the actual count and the generator quotient by division. Use the actual indices even when the nominal range is larger. This obtains a requested source label.

For an independent genuine access use its one designated address.

\begin{itemize}
\item
For a generator obtain its quotient and birth label. At a star require the actual inverse even on a negative numerical test. Recover a genuine ordinary spatial or temporal digit as \((\eta+X)\bmod f\) using the true argument, respectively the spatial quotient or the \hyperref[sec:division-temporal-blocks]{temporal input}. Take a genuine control digit by the procedures of \hyperref[ch:guards]{Guards} and \hyperref[ch:lifts]{Lifts} and a literal digit directly.

\item
For \hyperref[sec:populations-one-ordering]{ordered inputs} read the split digit at the old d and add the interval start, or take a true slow word and the literal low part of its ordered rank. To get a translated word invert the private product or star, taking both digits of a promotion pair and ranking by maximum. Join the suffix and undo the entering shift. Use the full direct digit when there is no translation. This obtains the initial rank for a real population path, charged its \(O(1+\log s)\). Save any new root information even without a change of the leading word, and restore the actual internal path even with no change of root rank. Path accesses are needed only on this isolated request. Later numerical calls use the kept information or the entering split, token or pair, never the changed lower path to obtain a new old root.

\end{itemize}
Take the shift notice of a tick on the \textbf{entering} controls using its true increment. Read also the true word at the notice point, apply any coincident tick once, then translate by the proposed shift. Pair digits can both jump. Keep these values, changed suffixes, proposed header and any certificate transition. Preserve the shifts and membership of the entering controls for old reads. At a native split replacement include the within-class index even at fixed class. A generator replacement can change a label without changing any true raw wire.

These isolated openings cost \(O(k)\) in all. At low sites start a separate base if necessary, paying the prefix sweep even for a late start. Invert the actual private row with its predecessor or boundary, reading one field and carry at a time. Use higher paid points at an isolated sender or receiver, including all incident receivers if needed since \(hL=o(k)\). Across the inverse keep only its short group and specified long answers.

\unithead{incidents-raw-paths}{Raw paths}{Raw paths}
Route in increasing time by \hyperref[sec:populations-signed-paths]{the signed path rule}. At each reached row include its native opening, first split, feeding split and required adjacent groups, even on cancellation. In a merge above the native use the numerical companion as needed. In the small workspace pause a low sweep with the indicated current and preceding groups for all these accesses. If a genuine change starts at a later time on its own base, use the already fixed restriction for a prefix sweep there too. After discovering a color append the actual bits. Thus every observation so far uses a restriction of the eventual string, including at stopping rows. Coincident paths can keep both names. Do not start an independent sweep for every row.

Make the single breadth-first traversal per reached row in \hyperref[sec:populations-signed-paths]{Ordered inputs} including the independent split if any. Keep the changed d mask and values just while there. Recover the old split class and rank in the decreasing joint stream even when applying several ordered units in registers. Incorporate the class change after the units, wherever the actual hit occurs. Both readings and recoding of this path take \(O(k)\) work beyond the supplied old and new numerical data. Indeed there are boundedly many rows per time, including each necessary repeat, and \hyperref[sec:guards-low-and-high-positions]{the low joint test} pays the joints in the respective views. In recoding use the same rank with the new interval start except on actual replacement. Take the new token if changed.

Keep the actual row trajectories, signs and incidences including canceled ones, stops, and the bounded independent notices. Coordinates, colors and contributions cost \(O(\lambda)\) bits per reached row besides the bases. This determines the change of E by the actual clipped count change. It provides \hyperref[ch:packets]{Packets} with the signed row edits, subject to regenerating the needed old field values and serving motion at their stated times. For any native where the client needs absolute values as well, the adjacent differences from the residues and one exact forecast with a true birth residue give all lanes, by centering and adding the differences to the first. At boundedly many rows per time this costs \(O(k)\). In the small workspace use the zero forecast. Keep a single absolute lane and the packed offsets at the current row.

\unithead{incidents-which-changes-to-follow}{Which changes to follow}{Which changes to follow}
Execute \hyperref[sec:lifts-preliminary-tests]{the preliminary lift procedure} from the signed exits, independent effects and retirement, keeping the actual witnesses including the retiring base. The conservative tests use only entering outputs and the separately named causes. Preserve the resulting choices for the candidate positions. Do not send a real line or open a body for every candidate.

Maintain a queue of actual promotion centers ordered by \textbf{sending height}. Initialize it with independent star changes, retirement attempts and contacts from the native lines. From a changed promoted post continue with its own line. For a component follow \hyperref[sec:errors-lines-and-their-tests]{Lines} at the actual cuts. Give each line its own and receiving span and consider all the contacts there, including as a receiver at an intervening stage. A receiver event goes to its center. Track any subsequent uses after root completion, clipping by the actual surviving bits. Distinguish birth from consumption, using the completed \textbf{post} at a root equality in the next input when the change has already been made there. At a crossing take the real subset. No second changed outgoing component arises from a receiving input alone.

Include the signed physical increments in every role affected at a stage. For example at a merge take the child index at that cut and add its change on the corresponding lane of the parent birth. Add a change of a contributing lane to the incoming amount at its actual receiver. At a sender coalesce all changes of one birth lane \textbf{before} computing the lift increment F. Keep all incidences even at zero. On any one lane at one stage the producing units are identical, since the spacing schedule depends only on time and height. Record raw units or coefficients \[
                     u+Mv
\] in those producing units, with \(|u|,|v|\le2\) at each promoted origin by (1) of \hyperref[sec:lifts-preliminary-tests]{Lifts}. M belongs to the producing promotion. Keep different units distinguishable, including incoming and outgoing data. Use public shifts to expand or combine at the required physical scale. Both coefficient sums need only \(O(\lambda)\) bits since there are polynomially many additions. The signed amounts themselves fit bounded local limbs by the spacing bounds.

Finish every real center when its height is reached. All incident changes have arrived by the strict ordering of \hyperref[sec:promotion-one-lane-at-a-time]{Promotions} and the preliminary procedure includes them. Obtain the proposed signed lifts using the real coalesced increments, restoration and new protections. Use the entering marks and true residues for all new argument evaluations. This needs only the stated upper bounds on changes. Indeed the preliminary estimates in \hyperref[sec:lifts-completeness-and-retirement]{Lifts} already give polynomially few changes, below \(k^3\), and the increment induction there applies to each prefix. The actual traversal below specifies which new movements and hence post increments result, and which old labels will be consumed. It compares endpoints even if a change to one component cancels another. New physical transmissions lead strictly higher. A contact for an incoming-only effect does not end the receiving span.

Allow a full private job at every true incidence on both spans, including cancellations, and the necessary adjacent storing parents and companions. A changed consumption argument, birth bit or label notifies the child position of its storing body or the terminal. Include every direct digit or translation change, and any change of the effective source index even if count is fixed. For every potential redivision include the site itself and the storing parent of its label, even before knowing whether the label changes. This includes an independent generator hit. Conversely a notice \textbf{only} about an index at the parent entails no division of the parent's generator and no new promotion of it.

\unithead{incidents-a-star-without-saving-all-receiver-labels}{A star without saving all receiver labels}{A star without saving all receiver labels}
At any generator of birth radix R the actual genuine integer is \(qR+B\), with q the generator quotient and B the birth remainder. Apply any independent replacement, then divide by the actual new radix. This works for the last incomplete block. A source factor at a native affects y separately. When radix and genuine integer are unchanged keep the original quotient and birth remainder.

In a star this rule can require reading old labels in reverse order and supplying changes in forward order. We give the traversal also for the small workspace. Take the entering center post label, pair group and signed lifts. List the receivers I of \hyperref[sec:promotion-traversal-and-changed-receivers]{the traversal rule}. Use all contributing paired lanes, receivers affected in any true argument, restoration or genuine change and all true digit and translation notices, even at fixed final lane. This supplies I before the forward decisions. No earlier lane's movement can alter the birth of a later receiver.

Invert the center backwards, keeping the true center digits and the original center post label. At an old joint get the receiver post data and save its recovered genuine digit, the movement and \textbf{one extra bit} specified next. Discard its long reply. For an old ordinary receiver the separate inverse can wait, or be requested now also for a true pair change.

Write A and B for the entering center and receiver labels \textbf{of one old joint}. Write C and D for its output labels and \(u_i,v_i\) for genuine and output digits on sides 0 and 1. Use \(R_i,S_i\) from the integer matching and \(\widehat S_i\) for the actual output radices, which can be at the successor. With sides \(b_0,b_1\) and omitted rectangle of sides \(c_0,c_1\) at zero define \[
 f(z)=\begin{cases}
 z(b_1-c_1)-c_1&z<c_0,\\
 c_0(b_1-c_1)+(z-c_0)b_1&z\ge c_0 .
 \end{cases}
\] Then the complement rank at \((z,z')\) is \(f(z)+z'\). Use \(f_i\) on input sides \(KR_i\) with exclusions \((K-1)S_i\), and \(f_o\) on output sides \(K\widehat S_i\) with exclusions \((K-1)\widehat S_i\). For fixed \(v_0\), varying C never crosses the branch boundary. Set \[
 \begin{aligned}
 W&=\widehat S_1\quad(v_0<K-1),\qquad
 W=K\widehat S_1\quad(v_0=K-1),\\
 P'&= f_i(u_0R_0+A)+u_1R_1+\gamma,\\
 Q'&= f_o(v_0\widehat S_0)+v_1\widehat S_1+D .
 \end{aligned}
\] Here \(\gamma=0\) on a move and otherwise equals the reservation for arrivals minus the one for departures at this point. Exactly \(P'+B=Q'+WC\). We have \(R_1<2\widehat S_1\) even for a move. Indeed the receiver argument changes only by the center lane displacement, so \hyperref[sec:evaluation-capacities]{the capacity variation} is \(o(1)\) in log weight and the scale factor does not decrease. More directly the moved arguments in the oriented coordinate differ by at most \(p_v M\) and lie in the same neighborhood used for \hyperref[sec:promotion-reserving-moves]{reserving moves}. The small relative rounding errors preserve the factor two. Save \(e=\lfloor B/W\rfloor\in\{0,1\}\).

Now start two forward traversals together, from the old center birth and the proposed one obtained by redivision. Apply the true digit changes. For the old traversal at an old joint reread D and set \[
 B=((Q'-P')\bmod W)+eW,\qquad C=(P'+B-Q')/W .
\] Use nonnegative remainder. The current A and the short joint data make both operations exact. For a named old ordinary receiver use its separate stationary inversion. In either case derive the new receiver inputs by its own redivision and actual changes, and make the proposed stage. Include the receiver if a new failure of the center's ordinary test requires it.

Indeed through an unlisted old ordinary run the receiver stays ordinary on the stationary trial. Use the \hyperref[sec:promotion-traversal-and-changed-receivers]{predecessor traversal} of the new center up to the first failed test. Advance the old center just over the successful prefix by its forward predecessor operation. At a failure recover that previously unlisted old receiver individually, act at the index in both images, then resume. This costs constant work per interruption besides the entering requests, using only two centers, short data of \(O(h(L+\lambda))\) bits and one receiver. All arithmetic on long ranks and offsets fits bounded limbs.

Thus the trial obtains the changes and the required participants, including all old and new joints. Charge even a newly interrupted receiver its own post and body requests, taking its quotient when needed. Obtain these from the entering image including the private corrections of \hyperref[sec:reports-turning-discoveries-into-answers]{Reports} when using small workspace. The same correction at the start of the private order gives y by the carry recurrence. An interruption there can call the old solver while two centers are suspended. The solver never requests a new trial.

On the bank keep all proposed answers at interruptions. Otherwise keep participants, movement \textbf{changes} and line origins in short records, using the already solved numerical moves for the entering view. A constant number of complete traversals at the same prices can reproduce the long answers if all required old fields are available. We will specify the order on a mixed image separately. The collection of one-bit joint answers need be live only for the current star.

\unithead{incidents-a-bound-for-expanding-the-instructions}{A bound for expanding the instructions}{A bound for expanding the instructions}
For every paid true line, independent point, promotion contact and interrupted receiver in the \textbf{edit}, take its scale H from \hyperref[sec:errors-lines-and-their-tests]{Lines}, using \(D_t\) for a native. Include their bounded neighbors. In addition to the bound per absolute band required by \hyperref[sec:paths-sharing-continuations]{Paths}, we have \[
 \sum H=O(k\lambda)\text{ overall},\qquad
 \sum H=O(k)\text{ at boundedly many specified times
                 in one absolute band}.                       \tag{1}
\] These bounds include time neighbors at bounded distance and a bounded number of neighboring bands. They do not concern all discoveries in the old calculation. In particular the second bound does not follow from the reference hypothesis of Paths alone.

For the overall and absolute-band bounds use \hyperref[sec:lifts-completeness-and-retirement]{Completeness and retirement} and the native estimates, paying listed receivers by the paired changes and joints at their actual endpoints. For the second bound distinguish the following causes.

\begin{itemize}
\item
A discrepancy in a signed lift uses final pending credit or the retiring record, each of \(O(k)\) credit including overshoot. Boundedly many times meet boundedly many time intervals, with boundedly many actual base words. Temporary preliminary transmissions that later received protection do not create these instructions just for passing a test.

\item
Both endpoints' moves and joint receivers, even where the change vanishes, have \(O(k)\) weight in the band over \textbf{all} times by \hyperref[sec:guards-low-and-high-positions]{the guard bound}. Take \(O((b+h)L)=o(k)\) also for independent exceptions.

\item
At a given time boundedly many raw starts cost \(O(D_t)=o(k)\). A true line contacts boundedly many stars, actual incoming changes and endpoint notifications at promotion heights, all at comparable scales. A receiver interruption other than a joint or independent action uses such a contact. Count ordinary notices along a line as its steps, including a bounded extension. A child-label report costs no new chain.

\end{itemize}
A promoted span lies within \(O(H)\) bits, so its absolute coordinates stay within constant factors and heights comparable on these uses. For native starts the high part has \(4rt+\Omega(D_t)\le g\le4rt+O(D_t)\), including clipped starts and the high exits of neighboring rows. Thus the same bounds hold when distributing by intersected band instead of origin. The low uses here are the raw ones and isolated calls. Each position of the \hyperref[ch:forecasts]{forecast schedule} needing a separate numerical opening is included by its own price. In particular the one announced correction costs boundedly many independent roots of calculation. A bank pays for any kept observations and proposals of the schedule.

Here are storage details for (1). Keep one descriptor per charged origin, with geometry, stopping conditions, time, lane, witnesses and changes. Keep the actual base plus right patch as in \hyperref[sec:reports-two-kinds-of-index]{Reports}. Use \(O(\lambda)\)-bit handles per use, including participant and writer status, signed coefficients and the bounded copies for neighboring roles. Use the implicit maps there by actual keys. Take one ordered map for real centers and link the scalar contacts by center, or use bucket heads at the \(O(k/r)\) possible heights. Group contributions at a center by role and coordinate, keeping zero flags. Iterate over contacts to accumulate and then over reached coordinates once. The coalesced list at a group fits \(O(bh\lambda)=o(k)\) bits, so convert it into masks or packed differences by short tables, including the real units. This costs constant work per contact and group.

Therefore the instruction lists cost \(O(k)\) bits and the true changes can be determined in \(O(k)\) work, including every charged point of the online old calculation and the trials. The counts may be taken over a final family by the actual witnesses through all discoveries. There is no circular assumption that a proposed action takes its original test again after altering the image. Use polynomial in k public geometry and short tables of \(2^{o(k)}\) local design work and bits beyond the cited services.

All intervening ordinary generator divisions can wait. Native routing, lift tests, current star arguments and own genuine generators require no \textbf{proposed} label of a different ordinary body. On entry one may get a private index independently of its parent's label. Forecasts, modes, pressure and predictions use the true numerical changes and incidences, not those pending divisions. Even a terminal total only needs consumption changes. The waiting jobs must still supply every quotient and remainder before finalizing any dependent field.

\subsection{Organizing the edits in bounded registers}\label{ch:slabs}
This subsection and the next two give a small-workspace algorithm. Assume \hyperref[sec:pressure-return-to-small-support]{small support} at both endpoints, with zero forecasts. Each step uses \(O(k)\) time and \(O(k)\) temporary bits. We give the operations on fields, including at changes of mode. The host must provide the sparse allocation and the raw access stated at each use, with real short-tail masks. Entry and final active modes can have different owners.

Two kinds of conflict determine the order. At a product we can receive new labels before reading all the old ones, so first put its fields in the \hyperref[ch:open]{open format}. But closing one split can destroy the input of a different numerical calculation. We will keep the old numerical meaning during all label changes and choose a special order for the final closures. The search intervals give a convenient unit for the latter order. Each whole spatial prediction, however many actual words it reaches, fits in one such interval.

\unithead{slabs-full-jobs-and-true-walks}{Full jobs and true walks}{Full jobs and true walks}
Use \hyperref[sec:incidents-which-changes-to-follow]{the instructions} from the intact calculation. Mark a full job on every affected native and merge. In particular include

\begin{itemize}
\item
every changed true birth, consumption, incoming argument, mode and affected child position, including feed-through along the \textbf{whole} receiving span and at cancellations,

\item
all contacts requiring private access in the repeat of a star, including its center, all listed receivers, all joint interruptions in either image, their y fields and label destinations,

\item
any other possible generator redivision and label destination, source change, private or independent digit hit, or changed translation requiring a product rewrite.

\end{itemize}
Take also the immediate temporal consumer of an ordinary spatial digit hit if present. An ordinary change of a lane can change a whole boundary mean but is just one scalar incidence, with packed calculation at the receiving split. A storage job takes full treatment too, even with unchanged numerical endpoints. Use identity jobs as necessary for this convention. Combine coincidences at the actual site, giving a full job precedence over any smaller edit of \hyperref[sec:division-installation]{Division}. A terminal label uses its own entry. Merely reading a split in a numerical search does not give it a full job.

These positions are covered by the native and higher spans in (1) of \hyperref[sec:incidents-a-bound-for-expanding-the-instructions]{the expansion bound}, and bounded extensions and isolated starts there. Indeed include the restriction to the storing parent for each required child position. For jobs along a span this extends the span upwards just one step. There is no transitive closure under storing-parent requests. Use the next time on the indicated word for a receiving span and the preceding time for a feeding companion. When the word crosses a terminal, use the actual subset or child restrictions. There is at most one strict full crossing per time.

At high full splits of time t divide the work into \textbf{slabs}. Use the height bands and absolute grid of \hyperref[sec:paths-where-to-select]{Paths} including intervals discarded there. Add the initial band \([J,2J)\) using \(B=J\). For grid length s a slab takes splits at cuts \[
          g_-+4r,\ g_-+8r,\ldots,g_-+s
\] for a grid multiple \(g_-\), intersected with the height band, high range and tree. Each kept interval has exactly its splits in one slab, including the top and excluding the bottom. Use a separate last singleton for a high truncated root.

Intersect each high true span just specified with each slab it meets. In a slab extend the part \textbf{upward} to the top split of that slab on its own word, descending to the lowest needed split. Call this a complete walk. Charge it as a true reference with its own earlier numerical companion. Obtain the input at its top from the strictly higher storing split or the terminal. Include the actual storing-parent observation at a top when needed for an ordinary label. At a low endpoint include the high exit for this role, even if not marked by an independent high start. Include the \hyperref[sec:reports-reading-consecutive-rows]{ordinary low exits} on all bases, using the first-merge contexts too.

For each high reference its height scale H varies only by bounded factors on the portions used here. This follows for high portions of a native line from \(\Theta(D_t)\) at its exit and \(O(D_t)\) length thereafter. Other spans are restrictions at a comparable promotion scale or isolated points. The grid size is \(\Theta(H)\), so each such span generates boundedly many walks, each of \(O(H)\) bits. This includes clipping at a threshold, at the end of the tree or at a narrow last band before L. The walks and their bounded extensions stay within comparable absolute cuts since \(H\le g\). Thus (1) of Incidents and the band hypotheses of \hyperref[sec:paths-sharing-continuations]{Paths} still hold.

Before changing any numerical field, extend the one \hyperref[sec:reports-discovering-a-request]{old solver} to supply \textbf{all} of the following.

\begin{enumerate}
\item
Provide every walk just described including introduced portions. At a high split request its true pre-split birth and any spatial prediction, its child consumptions and numerical inversion, the earlier numerical companion with its true inputs, and the bounded temporal footprints. Obtain H of the temporal division even if the current split is direct. In particular solve the offsets at earlier positions of a seeded block through its ending prediction. This is needed on a possible departure from direct mode as well. Take the same bounded neighborhoods for any later repeated use of a prediction. A companion for this numerical service does not need a further full private call. No extra private digit or field update is implied by an introduced visit.

\item
Provide the separate high point accesses of every real star repeat and their storing contexts and earlier data, with bounded repeats as in \hyperref[sec:incidents-a-star-without-saving-all-receiver-labels]{the trial}. For nonparticipant promotions crossed on a numerical descent provide the old movements including the stationary decision. Include the actual old lift accesses.

\item
Obtain the top inputs for spatial prediction changes. For a true change at the top use the line reaching it. For an independent digit in a kept interval include that top. Take the inputs through the strictly higher parent, or terminal. Include the supplying changes for temporal blocks on their own true spans, and the input to the block of a genuine temporal change on its own word, even with no supplying change. Take the additional early requests of the prefix procedure below while still intact.

\end{enumerate}
These are first solutions with the actual roles and flags even on overlaps. In particular a prediction-only occurrence cannot stand in for truth. All new starts are on the original words, restrictions, bounded right extensions or isolated bases except as explicitly provided for the early triggers. Each has (1)'s charge with bounded multiplicity. None is issued per step of a long span.

\unithead{slabs-addresses-during-the-edit}{Addresses during the edit}{Addresses during the edit}
There are \(O(k)\) candidate full jobs and boundedly many bits of stage per job. Include flags for required work, opening, current writer and mode pair, the two birth tests and just the constant-bit quotients of \hyperref[sec:open-keeping-the-old-split]{Open products}. Longer supplements always use real mode storage. For \textbf{high} tasks use a further \hyperref[sec:reports-two-kinds-of-index]{column index} on the true spans, extensions and isolated starts. A column here has just one position, or an empty record on finding the actual site already present. Include the empty word of a truncated root. The same layout works at g not divisible by \(4r\) by giving a singleton. Use actual membership for each role, independent of how the word was spelled. Even a numerical point included for convenience does not announce an opening until so marked. Test this stage on arbitrary words in bounded time, including misses off the spans.

For low jobs use the fixed grids after path discovery, one copy per base. Address each by the earliest of the boundedly many bases agreeing on the actual interval. Isolated exceptions have their own bases. At high and low interfaces use the appropriate index on each side, including child bits needed in an adjoining range. On a bounded number of current low rows use \(O(bh\lambda)\) more bits per site for signed change coefficients, masks, floors and phases. This is \(O(k)\) bits by \hyperref[sec:reports-reading-consecutive-rows]{the row space bound}. It is not a buffer of all numerical contexts.

Keep short lists of \emph{origins} by the slabs that need them, not every interior occurrence. Each requires boundedly many assignments.

\begin{itemize}
\item
For each true contribution take the actual cuts intersected, and include its contacts with adjacent times or cuts needed for coalescence, incoming data, earlier arguments, child notices and the one-step extension for label access. Include all potential jobs before coalescing. Neighboring height and absolute scales remain comparable. The origins' true word restrictions and any appended color give the incidences by masks and shifts at each step. At a terminal remove the exhausted bits. A contribution to a changed mean does not create a list of every child in the group.

\item
For a kept interval containing a spatial prediction change, assign the origin to its slab and also to the slabs of the next time it can meet as a consumer. A true line can give changes at boundedly many interval tops. For a supply of temporal prediction changes, assign the span at g to the slabs covering its cuts up to a block length later. Make these assignments before determining the paths. This requires only the possible cut ranges and times. Include the independent exceptions on the same terms.

\item
Low contacts use the bounded number of actual base projections per time. A promoted origin with \(j\ge2\Phi(g)\) has no adjacent low role. At transitions charge the actual high exit at its native scale with a bounded number of neighboring tasks. In particular a low use of a preceding high split needs its actual child data. A low site cannot hide a spatial prediction change or a seeded ending.

\end{itemize}
Use publicly tabulated geometry on \(O(\lambda)\)-bit coordinates for the first relevant slab and the bounded extensions. For \(O(k/\lambda)\) nonempty lists use \hyperref[sec:work-short-entries]{short entries} in an order of times and cuts. Enumerate only nonempty slabs and low rows, without a table of heads at every possible slab. Each clipped assignment has a handle, not a new long name.

Regenerate the relevant increments and statuses at their sites on each visit to a slab. Include the contributing spans for any required earlier physical arguments and for the supplying split of a temporal prediction change. One may enumerate a covered span in its entirety for this purpose, with \textbf{all} other contributions at the actual cuts in question included by the assignments. Do not recursively take every span intersecting an enlargement. At a slab boundary the needed data are determined at the original target cuts, bounded shifts thereof, and the stated tops and supplying positions. At a low-to-high interface even regenerating the adjoining true changes once on each side fits.

Use local implicit maps and actual keys to store one record per \textbf{scalar} incidence, keeping all occurrences and flags. Coalesce as in \hyperref[sec:incidents-a-bound-for-expanding-the-instructions]{Incidents}. For sparse child updates count the distinct coordinates per group, reserve consecutive fields by prefix sums and emit each reached coordinate just once with its coalesced effect. This takes linear work on the local records by linked lists. At a site the compressed record list has \(O(bh\lambda)\) bits. Use tables for packing including masks, distributing by the correct physical units and computing necessary projections. Keep exact signed data at forced zeros. Later use the same rule for prediction error \textbf{increments}, which have polynomial magnitude as they count paths.

Only boundedly many neighboring times and comparable absolute bands are being used. By (1) of Incidents their assigned origins have total scale \(O(k)\) per slab and \(O(k\lambda)\) overall. The expansion has \(O(k/\lambda)\) steps per slab since \(r=\Theta(\lambda)\) and \(H\ge J\). The sums of the step counts are \(O(k)\). The same prices cover the independent exceptions, even with \(O((b+h)L)=o(k)\) added scale. Thus one slab's records including the extra walks and changes require \(O(k)\) bits. Allocate one at a time, allowing boundedly many concurrent scans. Each complete walk can carry its own current long arguments only while being executed. In particular we will use no array with a long entry per intersection of a high line and a cut.

\subsection{Regenerating the two error paths}\label{ch:prefixes}
Work with \hyperref[ch:slabs]{the slabs} under small support. We will need the path of an error twice. The first time the old assignment is still intact. Later some assignments will no longer exist. We arrange that the later temporal calculation reads \textbf{only strictly earlier times}, and a later spatial calculation on an arbitrary word below a known top reads only raw data. This removes any need to store a changed word per visited column.

\unithead{prefixes-coalescing-entrances}{Coalescing entrances}{Coalescing entrances}
Combine all true increments first. Keep the record of canceled physical contacts. For prediction \emph{errors} we can then start with net changes at the entrances. This distinction simplifies the proof that every path needed later has already been served.

\begin{itemize}
\item
Each spatial top has one error per color. Its forecast is zero in both images. By (1) of \hyperref[sec:errors-lines-and-their-tests]{Lines} a floor changes by at most one. Inside the interval a site at a lower cut has a unique spatial parent and the color is unchanged.

\item
At a seeded entrance the predictor also starts at zero. A supplying change on a free coordinate and color changes the floor by at most one by \hyperref[sec:errors-temporal-paths]{the temporal estimate}. At a fixed g in the block each subsequent time fixes the preceding word by removing its last color, and fixes that color too. The free index does not change.

\end{itemize}
Consequently two different net entrance coordinates of the same kind cannot feed the same \textbf{scalar} within one prediction. There can be coincidences in a packed group. At an ordinary division use (1) of \hyperref[sec:division-division-with-an-exposed-phase]{Division} with the old genuine digit, then make the single possible digit change at the resulting error. Equivalently compute the difference directly at the two arguments. Even in this case it has magnitude at most one in each output, since the two integer numerators differ by at most the arity. At a selection the changed error goes to the continuing child and at a seeded ending it stops. If an independent digit hit is not reached, take its own prefix. One can determine this by keeping the net entrance change of the indicated scalar and walking that one path to the digit's depth. Only this hit can branch. Repeat the bounded prefix or the isolated spatial prefix even once per new branch. Other changes at fixed errors still need their actual \textbf{phase} changes on the full or smaller jobs.

Use the lists in \hyperref[sec:slabs-addresses-during-the-edit]{Slabs} to find the contributing cuts. On a true spatial span take one visit per affected top and true lane and on a true supplying span take the free indices at each feeding split. Obtain the latter from the actual changed child and parent incidences, including the supplying digit if hit. Coalesce by site before enumerating changes. In particular a change of one parent quotient with its \textbf{genuine} digit fixed changes just one ordinary share, whose index may be different from the contributing child's. By \hyperref[sec:errors-temporal-paths]{the supply bound} the total number of changed free terms is linear in those scalar incidences plus the b allowance for a digit. Mask calculations enumerate them in constant time per term plus one per site. A chronological repetition regenerates the same set of net starts independent of the order in a map. No choice of order among canceling inputs is implicit.

\unithead{prefixes-spatial-visits}{Spatial visits}{Spatial visits}
For a target slab take the kept interval in that slab if any, and any previous-time kept intervals whose selections can feed this slab. Trace each activated unit from a true top. Include the prefix for a digit even if nothing changed at its entrance. Use the old data of \hyperref[sec:errors-spatial-paths]{spatial paths}, taking the real current path with its own new leading digits. Along a chosen child carry \textbf{every} old color's error and numerical residue, through ordinary and selected divisions. This is needed even if only one color changes. At a selection these give all old \(\pi\beta\)'s. For the two images keep the error increments for all reached colors. True quotient changes at a changed physical argument are taken separately from the true incidences. On a smaller job at the selection the true arguments are unchanged, so the new correction uses the new error and old quotient. At a smaller job at its consumer take the correction for the actual feeding color.

Store the actual child choices in a growing literal left part per path. Keep its immutable prefix length at each incidence. On branching we can even copy the prefix to each new path. Use the originating right patch and one further color for a consumer. This costs \(O(H)\) bits per path, including its leading changes, charged by the slab bounds. Never modify already used bits. The full word can be compared by masked pieces in constant time even though its left patch need not fit the short right allowance. Use these implicit keys to accumulate the effects by target, and to mark \textbf{every} raw visit, including one with no local action. The lengths and visited orders can also be replayed. No old spatial error vector per interior site is kept.

\unithead{prefixes-strict-temporal-prefixes}{Strict temporal prefixes}{Strict temporal prefixes}
For a seeded ending at time t in the target slab start at the true supplying split of this block. It is at the same g, at an earlier time, and has ordinary spatial division. Its own temporal status does not enter its proposed spatial Z. Use a complete walk there with its actual incoming changes to obtain that Z, computing free coordinates from the two physical arguments at the true spatial digit or its replacement. This is also the access to test the net starts above. Process all starts of that part of the walk as their supplying positions are reached. Include the isolated digit prefix in a seeded block, with its supply at the word obtained by deleting colors, even if the supply does not change.

At a reached word hold the old feeding input \(X'_i\) and predicted \(\widetilde\chi_i\) of \hyperref[sec:division-temporal-blocks]{Temporal blocks} on \textbf{all} free indices. For the first position these are the old supplying Z column and zero. At every nonfinal step take \[
        \chi_i=\lfloor X'_i/B_0\rfloor,\qquad
        H_{i,c}=B_0 F_c(\chi_i).
\] Use the actual phase to restore the genuine digit and take the difference against the prediction to obtain the old error. For the next color c on this path use \[
   X'^{\,\rm next}_i=H_{i,c}+\pi q_{i,c},\qquad
   \widetilde\chi_i^{\,\rm next}
      =\lfloor\pi q_{i,c}/B_0\rfloor+F_c(\widetilde\chi_i).
\] Beneath the same \(B_0\) all these are exact signed calculations on packed small-support data. The new error needs only the old error, its increment and the genuine digit or its replacement.

Stop \textbf{before reading the ending}. This already provides its old true input including \(X'\bmod hB_0\) and all old errors, which with the arriving increments give the new errors. In particular the prefix does not assume that an endpoint being sought for a smaller edit has a prepared spatial observation. It does not read a \(\pi q\) at time t.

Here is how to obtain the \(\pi q\)'s in this procedure in both uses.

\begin{enumerate}
\item
First traverse all activated paths and digit prefixes while the entering view is intact. Use the actual direct data or test the two flags. An unflagged request is raw. With only a late flag we already have the true preceding Z and H, hence \(c-H\) required in \hyperref[sec:lists-information-used]{the list calculation}. This needs no new backward chain. On an early flag look up the solved selector for this actual site in \hyperref[sec:reports-two-kinds-of-index]{Reports}. On a miss include the real spatial restart with its preceding true split and any prediction. Ask for the split itself, even if the preceding calculation had used only a prediction there. Finish this demand in the intact solver. That solver uses no new error paths. Only the current path and supplying walk need be paused.

\item
For a later traversal require that the strictly earlier high splits are either still intact or open. Test by actual site. At an open product take \hyperref[sec:open-keeping-the-old-split]{its preserved numerical class} with the old final-list inputs, or the actual entering direct or departure data in the mode record. Do not interpret its temporary integer using a saved two-bit selector. At all other positions use the original exposure, slot and logical flags, and the same rules as in step 1. The early selector is now always present because the net paths and genuine-hit prefixes are identical. No old private data or new early inversion is needed.

\end{enumerate}
For the second step preserve the old logical flags of each still intact product, including through current writes to adjacent physical fields. In particular use the entering certificate, including its hidden data, until the final control change. A translation change on a private digit is a full job. A change of only the \textbf{physical encoding} of a flag leaves its logical value available by the appropriate mask. This use of the flags lasts longer than initial discovery but never past reassignment of that logical product.

Only distinct early triggers create new independent starts. Their additional right variation is \(O(ar)\) and (2) of \hyperref[sec:guards-low-and-high-positions]{Guards} counts them jointly with the others. Their ordinary automatic dependencies are included in \hyperref[ch:reports]{Reports}. No new global record is made for a different final color at each column. During local processing store up to \(3ar=O(\lambda)\) extra suffix bits and short incidences per step by the slab maps. A simultaneous change of several free indices at an ending uses all their increments, together with the one vector provided on \textbf{any} of its actual prefixes. The prefix to this word is unique. At a full ending with no incoming error change take its original errors by the true walk's solved footprint.

\unithead{prefixes-total-cost}{Total cost}{Total cost}
Regenerate the spatial visits of the target time and actual previous-time selections, the temporal prefixes and the signed changes in each slab with the scalar lists of \hyperref[ch:slabs]{Slabs}. This takes linear work in the local expanded step counts, in addition to the actual high reentries and intact discoveries. In particular a supplying split used at many positions of a long span is found by an \textbf{ordered} supplying walk with one paid start, processing the indicated range of columns. Each such walk is repeated for only boundedly many target slabs. A single supplying site is acted on once per required traversal, even across many lines through it. Identify first occurrences by the temporary maps after coalescing the true changes. Other walks still pay for their own positions. The same applies to spatial tops. Even with the independent digit's branches the total charges of Slabs apply. Overall the work and temporary bits are \(O(k)\), with short tables of \(2^{o(k)}\) local bits and design work apart from the cited services. This leaves to prove the order that preserves the entering arguments at every stated use.

\subsection{Last uses in a small-workspace edit}\label{ch:closing}
Here we complete the numerical calculation under the assumptions of \hyperref[ch:slabs]{Slabs}. The long old labels will disappear before the final numerical passes start. Those passes will still see \textbf{every old number they need}, including inside a product serving new labels.

\unithead{closing-preparation-and-opening}{Preparation and opening}{Preparation and opening}
Finish \hyperref[sec:slabs-full-jobs-and-true-walks]{the intact observations} including the \hyperref[sec:prefixes-strict-temporal-prefixes]{temporal prefixes}. Make all necessary isolated accesses, native decisions, trial observations and guard decisions on the entering view. Finish ordinary payload motion under the entering mode allocation before moving any of its strips. Keep the actual numerical effect of any genuine replacement separately. Use the \hyperref[sec:terminal-one-format-during-editing]{frozen terminal representation} whenever editing entries, with the entering E. In particular the first use of the default sentinel includes the indicated zero installation before individual writes. The payload and numerical programs must jointly satisfy this order. Here we require the old numerical accesses after motion.

Use these two types of complete pass as often as specified below, always boundedly many times.

\begin{itemize}
\item
Sweep the low rows from time zero on all fixed bases including those that first started at later times. Use \hyperref[sec:reports-reading-consecutive-rows]{the two-row calculation} and the actual high exits. Keep only the active packed data for each step including its earlier inputs. Form true changes at the touched rows and include the adjacent incidences of exits. At a native use the first and feeding groups for both physical endpoints. In particular at a last row use the actual completed boundary data of \hyperref[sec:terminal-boundary-information]{Terminal}.

\item
Take all high complete walks, also the isolated endpoints and crossings. Descend each with its true earlier companion on common cuts and its actual boundary inputs elsewhere. Use the coalesced incidences at each visited site. Overlaps take the same numerical computation again, with just one action per actual key and role. Use \hyperref[sec:slabs-addresses-during-the-edit]{the assigned lists}, regenerating even the increments from adjoining groups. No call on an arbitrary low interior is needed. Child consumption data come from this split, with their true incoming terms supplied by the preceding split or boundary. A high full step's earlier full predecessor stays high. At a strict crossing the earlier truncated root stays high too, since its cut is at least \(e_0=\Theta(k)\), with threshold J, and its height exceeds the current one by at least r. A preceding subset at a truncation uses the terminal directly.

\end{itemize}
First determine both birth classifications at each full job, before the \textbf{next} pass needs a new child bit. Use the exact tests of \hyperref[sec:pressure-the-supply-from-rare-labels]{Pressure} on the two numerical endpoints. All marks are absent by small support. For the parent pass, obtain its entering child mask from the active mode record or use the all-light default. Regenerate the child notices by actual index and patch with the already stored classification bits, even on changes leaving the post vector fixed. Across the low boundary use those very bits too. Test regularity and donation, using the \textbf{consumption} squares of other children in the one-heavy-child test. Thus in boundedly many passes store both modes per site. Keep only boundedly many masks at once until a mode record is available. Use these results for the allocation, including gains and losses. No proxy test is needed on the proposed physical store.

Now open every full job by a further pass. At first action on that site take the full \textbf{entering} inverse on its actual inputs even where a numerical query could have stopped earlier. Install \hyperref[sec:open-cost-of-a-mixed-edit]{the open form} at the old parameters, leaving phases, free residues and the old exposure meaning unchanged. Use the old guard shifts and certificate, preserving any hidden payload. Test and set the stage by actual key. Thereafter a visit through this site uses its preserved old class or direct data, never an old selector on the repurposed slot. On intact high sites it uses the solved reports. On intact low ones the actual current parent and preceding row supply even flagged inputs. At a truncated root the same distinction applies with the terminal inputs. Thus no pass needs the original private inverse at a site already opened.

An active site means a heavy native or an irregular merge. Here is the allocator order required by these passes.

\begin{enumerate}
\item
Keep all entering donor strips. At a new donation or change of activity use the short temporary header \textbf{before} taking the freed strip, even for a newly active nondonor. Then activate its mode slots before asking for a new record. Each old-only active site without a former strip also makes one available when opened. Finish opening all full jobs before any closure.

\item
Use a real mode record at every site active in either image while open. Keep both masks, any long temporary supplement and the numerical fields in \hyperref[sec:open-keeping-the-old-split]{Open products}. These are a constant number of groups of \(O(bhL)\) bits and bounded state. Preserve all live fields in a relocation. At sites regular throughout both child masks are all light.

\item
At closure keep the row being processed in registers. Install the target mode record or remove the old-only one \textbf{before} retiring any nonfinal strip at that site. Move live contents before writing a header over that strip. Always use a record's updated owner. The separate packet and forecast allocation cannot borrow a mode slot, even temporarily.

\end{enumerate}
Indeed, if per image the number of active sites is at most \(C_0\) times its donor count, during opening there are at most \(C_0+1\) mode records per available strip on average. Every new record uses a site providing a strip. During closing every target donor has a strip, and every remaining old-only active site still has its own strip. Thus the same average bound holds even after each loss. At zero strips nothing needs mode storage. This is an aggregate statement. We still require an allocation that can find and move these records in the stated time.

\unithead{closing-giving-every-field-one-writer}{Giving every field one writer}{Giving every field one writer}
Keep lift ownership and the literal lift \textbf{fields} of the entering view, including those paid at parents and roots, until the last numerical reads. Likewise keep the guard controls. Charge every actual signed vector access. In all numerical reentries use the solved movements and the entering lifts applied to the old post values, even after changing promotion outputs. Never reopen a star for its old numerical input. Read the entering masks at the \textbf{current} mode handle. Use the old numerical parameters at every mixed private access. Replacing a private coordinate or y preserves all the others in the open code, and preserves the means of reading the old split. It does not preserve the old whole private rank.

Group a promoting center and its receivers under one writer. Process these writers first, only where actual work was required. Repeat \hyperref[sec:incidents-a-star-without-saving-all-receiver-labels]{the trial} using the old observations and the true changes. Use its charged points including the corresponding storing parents. The y and post label of each receiver are untouched until its own stage has made its last use. At an old joint this includes \textbf{rereading} its post label on the forward pass. On that pass form the actual new y and post label and write them at the last use, not after buffering a star's long answers. The two centers and the one current receiver use only bounded limbs. Unlisted old ordinary receivers have the same stationary tests as in the trial, so all new interruptions were prepared. Write the center result at the end. There is no other owner of any of these generator quotients or labels.

A post label is one index in the open parent or a terminal entry. For a terminal write process a \textbf{whole} tuple with its new numbers and actual target label under the frozen references. Keep writer bits. Later old numerical reads subtract the signed endpoint changes from the entry's current residues and total where replaced. There are \(O(k/\lambda)\) contributing terminal contacts by the line count, each with a bounded number of signed coefficients, and as many entries. Coalesce and pack the per-root lists by lane as in \hyperref[sec:incidents-a-bound-for-expanding-the-instructions]{Incidents}. No subtotal or long label per entry needs to be saved. A different entry keeps its own ordinal. Only the permanent final refresh uses new references between rows.

Write the actual promotion pairs on finishing a star except for whole exceptional groups affected by a tick or migration. Keep the latter group results separately. The other groups can already use their final proxies with the same translated true words, preserving the entering certificate and payload. No later use calls for their old inverse.

For all remaining ordinary generators take a further complete pass. At an owner keep the immediately preceding storing parent's old description during descent along the true span. This is the \textbf{same-time} parent, even if the job arose from a receiving effect. Use the upward extension at a slab top, the high parent at a low boundary and the first merge at a native. At a root use the terminal. The stage bits permit just one action on repeated walks. Use the two old parameter sets concurrently. Restore the generator from its actual label and quotient, apply any replacement and divide anew. Write y and the remainder. If the genuine and divisor are fixed, both components can be kept. A native uses the full new y with its actual source factor even if only the source index changes. A changed child index cannot require a new division at another owner.

At natives include every private split on a unit path and the independent split edit even at fixed class. Regenerate the mask by the signed arrivals and exits through their paths on the binary tree. A changed difference must lie on one such path or at the genuine hit. Use the old compatible start and actual old index, then any new rank and the new difference, to write the new private index. Repeat accesses of the same index are combined. Keep its entering translated token for now. The times and joint visits have the charge of \hyperref[sec:incidents-raw-paths]{Raw paths}. After all writers, complete the remaining terminal tuples with their unchanged labels. Every open product now has its target private coordinates in the old parameterization. None must serve another old-label use.

\unithead{closing-closing-low-rows}{Closing low rows}{Closing low rows}
Now integrate the true changes using \hyperref[sec:division-installation]{Installation}. At a full job compute the spatial data at the current and feeding split on \textbf{all} children with the true increments, the proper ordinary phases and actual error changes. At a boundary use actual terminal subsets or earlier truncated children. Compute both temporal inputs and shifts. Use the two modes, including all direct fields and supplements even on a mode change. Close with \hyperref[sec:open-cost-of-a-mixed-edit]{the target private order} and actual token substitutions. Do not substitute a paid identity access for a genuine effect that also occurs there. Each closure pre-reads the current needed fields and keeps its running traversal state before any overwrite.

Close low rows first, in increasing time, processing all bases even before their original starting times. A previous full high neighbor of a low site needs its own paid reentry. At a full link across this boundary that predecessor has height below \(\Phi(g)+4r\), so no selection there can affect the computation. Recompute its proposed Z from its physical changes and any genuine spatial change. No proposed temporal shift there is needed. Use the real truncated calculation at a strict crossing. There is no selection or seeded ending on the low site itself.

\begin{enumerate}
\item
At the current row take every base descent with the parallel previous scan, keeping its old top and Z floors as in \hyperref[sec:reports-reading-consecutive-rows]{Reports}. Before writing this row keep also the old phases and corrections to the child residues and exposures at all jobs. For a free index the exposure change in units \(\pi\) is \[
         \Delta\lfloor y_i/\pi\rfloor-\Delta G_i.
   \] It has \(O(\lambda)\) signed bits since the true quotient changes by at most one, and ordinary shares change by at most one each for a unit argument and at most one more in a digit change. Keep the physical increments in their own units. These short groups fit the two-row bound, including coincident bases.

\item
Repeat in the same row, closing each full job once. At an already closed step read the target exposure in its actual new location and subtract the exposure correction in its physical modulus. Restore the old free residues by subtracting the true increments and use old phases. Thus the saved floors still give old Z and the true old parent gives \textbf{every} old child. No old flag or former supplement is needed. For a prior low truncated split at a crossing use its own original terminal inputs and this same rule. At a native the first groups on both sides provide the two true sets of differences.

\item
Keep the reports through their use as the next row's predecessor. Then drop them. There is no later high predecessor needing a closed low split by the height checks above.

\end{enumerate}
Every high exit used here is still unclosed. For high reentry use its old numerical rule on open or intact bodies with the actual terminal writer status, not a new search.

\unithead{closing-closing-high-splits}{Closing high splits}{Closing high splits}
Take times in \textbf{decreasing} order. At a fixed time take nonempty target slabs in \textbf{increasing} order of absolute cut, but walk each individual path within a slab downwards. At slab entry the strictly earlier high times and higher cuts of this time are intact or open. We justify that the lower cuts already written at this time are no longer needed.

A complete walk obtains its top input from above or the terminal. These higher calls cannot return to a split of this slab. A prediction needed at a higher split has all of its interval splits strictly higher, even if the bottom cut of that interval is the top cut here. Its bottom \textbf{split} was excluded. Lookahead and movement reentry use higher or raw lift data. A spatial arrival for the start of a raw prediction path uses the same strictly higher rule. At a truncated singleton the parent is terminal.

The preceding-time companion, any required previous-time raw selection path and all \hyperref[sec:prefixes-strict-temporal-prefixes]{strict temporal prefixes} use only earlier high times or terminal data. No \textbf{first} solution remains, so there are no additional forward calls into other times for receiver labels. A high split uses old consumption data from above, or the pre-split true state of an actual walk. Recover a covered promotion birth by signed lift and solved moves. On a kept interval track the prediction as well from its top. At steps of the temporal footprint use saved selectors on intact sites, the old unflagged-class rule on open regular sites and kept direct or departure data where specified. Open and intact are distinguished by the stage before using the slot.

Before any writes in this slab regenerate its complete contribution lists, the coalesced prediction paths and the locations of all actions. Keep their sparse increments, not their full numerical tuples. For all current-time complete walks mark by actual key the \textbf{last visit} to each split in a fixed order of walks. Include every step, even if it has no local change. Separately mark the last raw visit of every current-time spatial error walk, including a digit prefix. The old inputs needed for numerical traversals are charged as above. For example, to enumerate and mark the complete visits use just their prescribed words, while the raw paths use their literal choices or rederive them on unchanged data. These marks fit the local maps of Slabs. Then use the following order.

\begin{itemize}
\item
\textbf{Raw paths of this time.} Repeat them, using the old state to compute the next state before acting. At the last raw visit close a smaller selection job only when no complete visit is present. The walk supplies all old errors and corrections, including those in colors other than the traversed one. Apply all increments and use the preceding exposure or boundary. On a step also having a complete visit take the old raw data and leave its action to that visit.

\item
\textbf{Other smaller jobs without a complete visit.} Process a consumer from the earlier selection path and this consumer's exposure and phase. Process an ending from a strict temporal prefix and the endpoint itself. Use all net changes at that position together. Skip a repeated action before reading the current endpoint. The earlier calculations can run without reading it. The three smaller roles use different block positions, one, two and a.

\item
\textbf{Complete walks.} Repeat each downwards with its earlier companion, carrying the old state into the next step even if closing now. At the last complete visit of a full job perform its full closure. Earlier temporal errors at a seeded ending follow from the solved footprint, with proposed errors from the local increments. An earlier split's spatial prediction comes from its companion walk. Use true increments and any digit changes at \textbf{both} sites. For a smaller job met on a complete walk, the last visit supplies the same data as needed above. It includes the whole spatial preparation to a selection, or the corresponding one on the feeding companion for a consumer. At a seeded ending it supplies the true earlier input modulo \(hB_0\) and errors by the solved block calculation. Apply only the smaller rule there.

\end{itemize}
The smaller rule includes the closing-assignment change at a regular site even on a first flag, and both contrast increments in direct mode. At a full coincidence always use the full rule. All scheduled writes to a split follow its last need, since later raw and complete walks of this time in this slab have no such occurrence and no smaller action outside complete walks needs another current endpoint. In particular a complete walk overlapping an earlier raw walk has the site's old exposure available. Higher slabs begin above this one. This proves the invariant without reconstructing any high assignment from a \textbf{completed} split.

\unithead{closing-finishing-the-edit}{Finishing the edit}{Finishing the edit}
Use old shifts on all temporary proxy writes and on final ones with unchanged underlying word and translation. Keep the bounded number of exceptional final groups and literal changes separately, including a tick and migration on the same word. Restore old witnesses, handle the actual genuine payload, migrate, apply any new concealment and finish these groups by \hyperref[sec:guards-keeping-a-good-translation]{the guard order}. Every write to a witness in the meantime preserved its hidden bits. The controls did not need to infer an old result from new proxies. Use \hyperref[sec:lifts-publishing-without-stale-ownership-tests]{the lift publication} only after the last old signed reads, with no fresh ownership tests during the transitions. For these disjoint services pre-read and merge their actual fields, including on shared words. Refresh terminal orders and the header. Install final E, remaining literal fields and exterior controls according to their own interfaces.

All passes have bounded multiplicity. Even within a pass, a separate paid reentry is made only at stated starts or contacts, with ordered scans from them. Initial and final private joints are counted on their \textbf{actual} endpoint assignments by \hyperref[sec:guards-low-and-high-positions]{Guards}. This applies to a proposed image by the logical tick and shift guarantees before its fields have been written. At a fixed product enumerate actual index notices, changed radices and displaced cuts by the masks in the supplied context. Their work is linear in the charged incidences by the \hyperref[sec:private-staggered-cuts]{private displacement bound}. The total is \(O(k)\) even counting all repeated visits, allocator events at their stated unit price, owners and controls. Temporary bits including masks, maps, exceptional operands, union-mode buffers for a current call and active walks are \(O(k)\). All additional tables are on short data with \(2^{o(k)}\) local design time and bits. There are no coins. The proof still requires the physical field and allocator services, the ordered movement of records and the actual workspace choice at both endpoints.

\subsection{Numerical editing with a paid bank}\label{ch:bank}
With \(O(k)\) addressable local words of scratch we can store the current state of each elementary action. We no longer require small support or zero forecasts. Use \hyperref[ch:incidents]{Incidents} with \hyperref[sec:observations-online-algorithm-with-a-bank]{the bank algorithm}. The entering image remains readable even while collecting changes. We explain which actions cost a word, including the new actions needed for forecasts. Each local word here is \(O(k)\) bits. Larger operands for payloads are priced separately.

\unithead{bank-all-numerical-inputs-before-field-replacements}{All numerical inputs before field replacements}{All numerical inputs before field replacements}
Take the forecast turn once from the entering state, before applying the true increment stream. This gives at most one logical change despite all work on copies. Get the actual old scalar there. Take all the entering observations for the true trial and effects. Use the entering marks and shifts. In particular the trial does not use a final classification to justify choosing a movement. Use the full jobs of \hyperref[sec:incidents-which-changes-to-follow]{the incidence calculation}, including generator and child notifications and the direct consumer of any genuine ordinary spatial digit change. Keep both versions of the terminal tuples, including exact totals.

At each affected ordinary generator use its old quotient and birth remainder to recover the true input and divide anew, with replacement if specified. Restore an unchanged component instead if neither radix nor input changed. Save the proposed quotient and the label to its destination. Stars already give their actual changed coordinates. A new y at a native includes its actual source index in the target radix. Even a label-only change notifies its index but never calls for the storing parent's own redivision solely on its account.

Use the grouped walk answers for every changing birth and for the announced point, taking the vertical passes on low sites after finding the bases. Restore each old true residue modulo \(2^{144L}\) in birth units by \hyperref[sec:division-physical-precision]{refresh}. Give \hyperref[sec:forecasts-performing-the-turn-and-the-true-changes]{the tracker procedure} these, their coalesced increments and entering path contributions. Apply the logical correction and charge the true changes at their identified tracker depths in that order. No path recomputation per change is required. The only change to \textbf{mark decisions} can be at the announced coordinate's own site and its indicated receiving uses. Take \(O(h)\) exact forecast calls, adding the announced increment, to refresh those marks as in \hyperref[sec:evaluation-observations]{Observations}. Include the parent copies. A mark change alone needs only its mask update. Marked vertices remain heavy in the endpoint tests and the classification compares true data when unmarked. A change of a birth test can arise only at the enumerated true arguments.

For each affected parent patch the mask of child birth tests before deciding regularity and donation. Use consumption radii of the light siblings for the exceptional donation test. Read old masks from irregular rows with absence giving the light default. Obtain true consumption data for \textbf{all} children of each full job at this and the feeding split by the actual numerical companion, grouped refresh at precision at least 130 and the real boundary cases. Include the true earlier input even at direct sites and solve any ending prediction using its actual earlier offsets, as in \hyperref[sec:division-what-the-inverse-reads]{Division}. Keep both mode decisions. Sites active at an endpoint supply or receive one actual mode row, including the two direct contrast fields where needed.

\unithead{bank-the-extra-prediction-inputs}{The extra prediction inputs}{The extra prediction inputs}
Use \hyperref[sec:errors-following-unit-changes]{the two error calculations}. For spatial starts include the possible forecast correction at the top and the isolated prefix of an ordinary digit hit. Bound each entrance change by its actual signed causes, giving the genuine change last. Below the top even at an arbitrary left deviation use the true low argument, raw exposure and phases, carrying all old color errors on the visiting path. Compute the correction using the actual quotient modulo b. Keep all affected numerical effects, including the consumer with its actual feeding color. A spatial change outside a selected step can affect Z only through a true argument or a digit replacement.

For a temporal entrance use the old and proposed \textbf{spatial} Z of its feeding split, which is ordinary. Its free changes have the prices of \hyperref[sec:errors-temporal-paths]{Temporal paths}. Include the independent forecast correction in the initial estimate. It changes at most one sibling group in one color before feeding, hence at most b free terms. Include the genuine temporal hit's prefix in a seeded block even without a change at its supply. Take actual predecessors and the bounded block calculations with their flag dependencies through the bank algorithm. In particular the differing right suffixes along a supply span are charged as column demands there. A reached numerical point need not have been on a true line. Use the entering errors with accumulated changes on the same scalar. One may group at each depth and apply the genuine hit after all ordinary changes there. The full arguments before and after the edit give the required ordinary phases even at unchanged errors.

Keep these path effects by actual site and role, including on coincidences with full jobs. All affected physical sites have been included. Indeed every changed child or parent argument and every changed free residue has its true incidence on the lines or at an independent action. The corresponding temporal input has the full receiving incidence, even on cancellation. Boundary means are processed as packed groups. Beyond them the only numerical edits are a selection correction, its consumer or a seeded ending. Apply the smaller rule of \hyperref[sec:division-installation]{Installation} on coalesced arguments there. Keep the original first assignment even when flagged. On a full coincidence compute the two actual complete contexts together, using the old errors and their increments at all required places, then do only one full edit.

\unithead{bank-gathering-final-changes}{Gathering final changes}{Gathering final changes}
At a full merge undo both list changes before recovering private data if regular, and include the actual supplement otherwise. Invoke the \hyperref[sec:private-access-and-replacement]{private replacement} in \hyperref[sec:open-permanent-order-and-temporary-digits]{the permanent order}. The generator quotient uses the birth capacity. Each child radix uses the actual consumption. From the notifications take its new label and translated token at a visited index, preserving unchanged components. A translated token here precedes any list assignments. Include both indices incident to a shifted cut as required by the private service. At a native take also the true new compatible intervals. Use the common rank, both changes of list or correct direct form and the actual donor header rule to install the proposed data. Keep the distinct physical low donation uses separate. Submit all affected proxy groups once using the final true arguments and list assignments.

Publish the lift and guard changes in the orders of \hyperref[sec:lifts-publishing-without-stale-ownership-tests]{Lifts} and \hyperref[sec:guards-keeping-a-good-translation]{Guards}. Include path and literal updates even in unchanged root classes. Write the full terminal target using \hyperref[sec:terminal-one-format-during-editing]{the final order} and actual E. Give the final active sites and donation changes, record contents and all tracker and packet changes to their installers. The map of proposed changes must still serialize accesses to \textbf{current} masks and fields during each procedure, including active controls and overlapping physical words. An old access always uses the entering image. There is no decoding through an arbitrary mixture of proposals.

Use actual-name maps with separate entering and proposed columns, live and removed states and stable lists for individual records. Apply \hyperref[sec:work-long-entries]{long entries} for all requests. There are \(O(k)\) elementary inputs and work by the previous counts. In particular count actual high last joints by full visits, other joints by Guards, cut displacements by the affected indices' log changes, and complete native split actions by their binary paths. Use only boundedly many passes over each group. Take a local word for every elementary visit, including masks and any long labels there, and separate words for charged joint indices, stream elements, kept walks and physical word patches. This costs \(O(k)\) words, with linear aggregate map work inside this step including all overheads. Only the trackers and actual activated records, not the work tables, have to persist as numerical state. The logical proposal uses \(O(k)\) total time on the supplied interfaces, with the cited local design charges. No additional coins are used. This calculation does not assume that the bank can be placed outside the physical space cap.

\subsection{A workspace inside an exact image}\label{ch:arena}
The larger numerical algorithm needs a bank of \(O(k)\) temporary words. This space must still be paid while the records funding it can disappear and the actual words holding them can move. We use \textbf{one ordinary occupied slot per row}. The bank itself stays at fixed addresses. There is no search for a set of surviving backup locations.

\unithead{arena-rows}{Rows}{Rows}
Use \hyperref[sec:supplies-control-including-after-a-large-excursion]{the control pool}. Take \(q=Ak\) rows for a fixed integer A chosen below. Each corresponds to a separate complete group as in \hyperref[sec:records-exact-groups]{Records}, outside other address ranges. Its high tuple x of radix Z has a direct part \[
       x\bmod 2^u,\qquad
       u=h_0+2w,\quad h_0=w\lceil b_0/w\rceil,
\] and a quotient of radix \(\lceil Z/2^u\rceil\). Here u is just a width for this subsection. Choose g also with \(Z\ge 2^u n_+^{32}\). The extra price of this split across the q groups is \(o(1)\). The lower parts of \textbf{individual inventory digits} are still independent literals, separate from x. The quotients enter the common fragment chain. Put all direct parts at whole words starting at address zero, without a gap. The region requires no block interpretation.

At rest choose the interpretation by the number s of control slots, counting both free and occupied. Below threshold keep all direct parts literally. At or above threshold

\begin{itemize}
\item
give each row an ordinary positive owner name by group ordinal, disjoint from every other owner,

\item
store the u bits in that owner's slot, since \(u\le b_0+3w\le2b_0\le p\),

\item
store the slot name in the first \(h_0\) bits of the row and use the remaining two whole words as scratch.

\end{itemize}
This puts scratch word i at a direct offset by \(\lfloor i/2\rfloor\) and its parity. None is ever read to find its own location, interpret a low field or obtain genuine data on this branch. These words carry no information between calls. Lookups may use them. Point changes of the genuine update the quotient and the named slot preserving every scratch word. A slot may be in the release lows of this same group.

\unithead{arena-which-steps-can-use-the-bank}{Which steps can use the bank}{Which steps can use the bank}
Call an elementary change a step, including each internal dummy change. Assume individual charged work \(O(k)\) for the \hyperref[ch:closing]{small procedure} on low supply and for a \hyperref[ch:bank]{planned step} when funded, including allocation, placement, all contacts and destinations. Let \(Dk\) bound the control slot gains plus losses of a step. Set the threshold to \(A'k\) with \(A'>D+2A+2\). Use the \textbf{entering} branch throughout the step.

On low entrance both endpoints have \(s\le(A'+D)k\), so \hyperref[ch:supplies]{Supplies} gives small support with no ordinary control records. Work in place with inactive rows. Afterwards if crossing up pop q free slots, saving each next link before overwriting and maintaining the reciprocal links. Move the direct parts into these slots and install the names.

On high entrance both endpoints have \(s>(2A+2)k\). Hold all q owners through the step. At either endpoint including the crossing return \[
   s-\#\{\text{ordinary control records}\}-q
                      \ \ge\ 3s/4-q>0 .
\] Use \hyperref[sec:records-reassignment-in-one-batch]{batch reassignment} with the row owners included. Reconstruct an old tuple through the entering name and slot. A loss brings in that owner even without a genuine change. Changes of assignment, quotient, genuine and the position of a release in the backing slot can all occur together. Keep a surviving assignment and update its displacement, or reassign with the final genuine in the batch. Do not use or update an old displacement through the proposed match.

The proposed word destinations may include the aligned \textbf{name}, never either scratch word. Use scratch until finishing the raw stores, then switch to the resulting controls and initialization cut and discard scratch. Even on a downward crossing the row interpretation is still active at this moment. Read each new name and displacement, restore the direct part in place and push the slot onto the free list. Use the installed routing and latest cut throughout, preserving links and other bits. Neither scan runs a genuine client or stores another assignment array. A cursor suffices. The interpretation at rest now agrees with the threshold rule, without a flag. No intermediate head or interpretation is visible to a caller.

The work and space constants of the proposal can be fixed \textbf{before} A. The only new events inside it occur on genuine contacts or slot losses, each already charged and causing boundedly many additional requests. Identifying a row and its two pieces takes bounded work by fixed interval offsets, uniformly for any fixed A eventually. The register bound on point procedures and the long-entry costs similarly do not depend on A. Only initial filling and crossing scans enumerate the rows, outside the proposal with bounded registers. Choose A to cover simultaneous working words, including maps and enumeration, then \(A'\). The scans still cost \(O(k)\). All direct words including the inactive interpretation are charged even at peak. This argument assumes the fixed layout and the claimed bounds on the clients. The tuple must be available before such access, expanded during a write and published only after the switches.

\clearpage
\subsection{One elementary operation on a block}\label{ch:motion}
We now connect the numerical edit to movement of actual data. The order matters even at the last step. In particular, a placement change that requires an old numerical observation cannot automatically be executed after the numerical code has been edited.

Assume an installed image with the designated genuine inputs and current pool controls. On an exact write use the expanded \hyperref[ch:return]{public controls}, including the working cut, and on a wide operation assume the global matching interface specified below. A point can inspect an item and, in wide mode, find an extremum. An exact point can overwrite a value. A size step changes one item of one leaf and updates the corresponding representation, including all scheduled work. Call a step \textbf{planned} on the \hyperref[ch:arena]{active exact branch} or in wide mode. Otherwise use the \textbf{in-place} procedure.

\unithead{motion-opening-an-item}{Opening an item}{Opening an item}
\begin{enumerate}
\item
Get E and open \hyperref[ch:terminal]{Terminal}. Use \hyperref[ch:observations]{Observations} with a bank, \hyperref[ch:reports]{Reports} otherwise. On first \textbf{editable} use of the exact sentinel install the indicated zero tuples. Read-only operations use the sentinel directly. A planned step can keep all required terminal answers and produce the final installation separately. Also obtain the packed last data of \hyperref[sec:packets-supplying-row-data]{Packets}.

\item
At the requested source obtain the count and numerical index by \hyperref[sec:incidents-independent-access]{independent access}. Take the opening even for an apparent negative test when true private data are required. This uses numerical data alone. Recover its raw row and applicable cuts at the entering cursor. In exact mode get both signs. Take the source remainder at the positive direct end or fixed radix J by \hyperref[ch:complements]{Complements}, before inverting the quotient to get the original source index z and local genuine h. In wide mode the numerical index already supplies z.

\item
With z take the \hyperref[sec:sources-editing-without-a-stack-of-indices]{source paths}, including the designated bit if needed. Obtain q, not just the saturated state, and the lengths for \hyperref[sec:inventory-source-routes]{Inventory}. For an extremum use the empty-tree marks and then the nonempty bits. States alone suffice to descend. No path depends on obtaining a genuine digit from an unopened source tree.

\item
To get the designated digit of the tag use one of the following. Numerical inputs use Incidents, including the actual label inverse, prescribed ordered path, post data and promotion receivers as needed. The direct auxiliary inputs and h use the source itself. Use the special location or sink rank for the permanent digit as prescribed by S. A permanent wire name in either sign uses \hyperref[sec:inventory-sink-routes]{the two-ended test} with its own cursors and intervals, including the true orientation. Use its last boundary at the sink, with total E or \(-E\), and add the singleton only for the Q assignment at \(S=1\). Use the actual sparse ending quotient when required. Fetch the selected wide supplier location once by the same rule, even for an insertion at an empty supplier.

\item
Now serve \hyperref[ch:vectors]{vector} and \hyperref[ch:long]{long vector} requests by ordinal. The selected supplier is already located. A first prefix uses its packed path and root assignment and hence a fixed position, a direct position on the opened row or a source positive. A remaining position uses the leaf list. Use \hyperref[ch:matches]{matching} for positive indices, including the global match for exports. Once on an actual position, use the current ordinary field and \hyperref[ch:records]{record} interpretation. A wide marker is distinct from \textbf{any} ordinary occupant of its position.

\end{enumerate}
These are boundedly many isolated requests, in the actual order discovered. A last head residue or neighbor of an isolated call can require its own point. Even the \(\rho\) final first splits use their two boundary openings, with \(O(\lambda\rho bh)\) work as in Packets. Keep the packed last residues, not an absolute long label per lane. A low isolated call in Reports can start its own ordered sweep from zero. At a private or promotion inverse take the required joint stream in order, keeping the packed short group and specified long operands in the in-place case. With the separate cut searches and path descents charged, all these openings use \(O(k)\) work in their respective algorithms. The subsequent \(O(k)\) vector contacts have \textbf{bounded} extra work each, including direct indices. They are not new packet or numerical searches. A lookup changes no dictionary field. In an exact overwrite the short key rank or long key data and the tag stay fixed. Apply complete current-digit writes including any displaced changes. Neither assignment nor the numerical state changes.

\unithead{motion-source-changes}{Source changes}{Source changes}
Keep the entering numerical image for the whole observation procedure. On a planned step take one forecast announcement and request the \textbf{entering} head of each packet maintenance queue when present, before changes. These are a bounded number of additional isolated demands. Keep each maintenance profile for the actual procedure of that copy. In-place endpoints satisfy \hyperref[sec:supplies-control-including-after-a-large-excursion]{small support}, so no such calls are needed.

Use the vector's changing-length routine \textbf{before} moving any of its old positions. Give the common ordinals their mutable values at entering locations. Keep an additional endpoint locally on growth. Complete all old uses of a shrinking position. Treat short and long parts by their own lengths. In wide mode use the current logical item at the supplier, including its change to or from a marker. No other marker is treated as an item. Save the bounded boundary information including surviving components of a position changing role.

Perform the source change with the original z through its last reopening. Keep both path descriptions, old and new q, the new clipped count and numerical label, and any genuine replacement. These include the actual tag changes and the genuine bit transfers over moving cuts. On literal losses in place, before reuse copy the affected complete slots from the grant or tag and direct \textbf{all} old requests for these slots to mutable copies, including displacement and link changes. No live slot comes from a partial end. In the planned case old reads have the physical entering version. Mask unbroken literal occupants in either case.

Do the following before any true wire motion.

\begin{itemize}
\item
For a permanent wire or permanent singleton replacement, replace at the old logical location, with the ordinary end conversions. A changed h enters the recomputed numerical label and side remainder. Keep the short direct plan for the new remainder and any direct input change. Compute it on both endpoint assignments, reading the needed old entries now.

\item
Give \hyperref[ch:incidents]{Incidents} the proposed source label and any independent numerical replacement. Use its observations and actual trial to obtain every true trajectory, including both sides of a cancellation. Keep all indicated old data for an independent change. No new field of a different ordinary numerical producer is needed for this decision.

\item
In place complete the intact demands of \hyperref[ch:slabs]{Slabs} and \hyperref[ch:prefixes]{Prefixes} including guard decisions, trial answers and any required repeated observations. The long current z or a changed vector is not an input to a new read of a private numerical split. Only the numerical source coordinate inside that product is used, still at entry. There is no pending search in a recoded old source body or lower path.

\end{itemize}
Use \(E'=E+\Delta c_i\) and the actual deficit transition. An exact permanent digit coming out of or going into the sink has its own register. Use the actual incoming positions and supplier ranges regardless of whether the clipped count changed.

\unithead{motion-the-true-sweep}{The true sweep}{The true sweep}
At each time use the reached rows of Incidents, including the direct change. Coalesce by actual row and wire before moving anything. In the planned case keep the relevant answers, even when a base was discovered late. In place keep the actual bounded list of bases and the signed incidences with \(O(\lambda)\)-bit fields per time, including colors, roles, stops and any crossing residues modulo \(P^{90}\). Use the word restrictions even through a cancellation. Their total takes \(O(k)\) bits.

Make one further ordered sweep on those bases in the in-place case. Use \hyperref[ch:reports]{the low frontiers} in time order, paying for the earlier companion on each and using the solved higher exits. A new start uses its own preceding restriction. At a time keep the simultaneous profiles of its bounded row list. Take the first split at the current time for raw outputs and the pertinent grouped first split at the preceding time for the incoming column. Omit the latter at zero. At the final times use also the packed terminal openings. These are numerical-only requests. Even if genuine data at a mode address changed, its record and assignment are still available. From signed sums take direct lengths, and from actual incidences the new profiles. Do this for both signs before discarding the row. Keep also the bounded number of direct profiles needed later. At every time these profiles fit bounded registers, including \(O(bhL)\) bits for reduced groups.

Execute \hyperref[sec:packets-moving-the-contents]{the movement} at the \textbf{entering} cursors. Move whole row symbols, combining Q with its first auxiliary component in the exact case. Match a crossing within its copy only, by absolute wire and reversed residue. A sign reversal need not cross the same permanent index. Keep only the adjacent boundary list, with its true departures and holes, plus the bounded direct and last exceptions. Finish each preceding boundary as soon as its other side is known. This costs \(O(T\lambda)\) outside the opening and the full reported actions.

Now every continuing direct index is available under its proposed true profile and entering cursor. Use the saved departing values as old slots for lost indices and the new holes for arrivals. Execute the \hyperref[sec:inventory-source-routes]{source plans}. At a source moving the Q data between direct positions does \textbf{not} move the corresponding auxiliary symbols. Apply the bounded direct auxiliary plan there separately, including any changed predecessor contributions. Likewise use independent \hyperref[sec:inventory-sink-routes]{plans at the sink} on the actual last lengths. Exchange their departures and arrivals with the saved crossing lists. Use \hyperref[sec:complements-one-fixed-sink]{the two-ended storage} for the two auxiliary plans, without a singleton and without matching. Keep the actual permanent input in the Q plan at a deficit, including its updated value if replaced earlier. The next two rules specify the order within this prescription when the positions themselves have to change.

\unithead{motion-in-place-put-the-sink-last}{In place, put the sink last}{In place, put the sink last}
There is a sharper structural consequence of \hyperref[sec:supplies-control-including-after-a-large-excursion]{the control count} at \textbf{both} endpoints. In this case \[
   p_i=c_i,\qquad v_u=q^\circ,\qquad
   l_u=d,\qquad E+S=-\sum_u d .
\] Thus all positive names are release positions. All negatives are reverse holes at the Q sink. All fixed source positions are in ordinary use, and all record groups including the currently inactive bank are there. \textbf{No Q sink position carries a record address.} No auxiliary ending quotient is present either.

Finish the true row motions and all fixed source moves before moving the Q sink. For the root plan, each common direct slot is now the surviving direct name's position. A departing or arriving direct index may use a separate operand, preserving any raw index needed until its last read. Run the precomputed paths backwards and rotate cycles on the root outputs. Attach the arriving endpoint from the edited leaf, or drop its last index after use. Common inputs needed later already contain their new vector digits. Actual accesses here use the \textbf{entering} matching, with the saved literal exceptions. The shrinking or growing direct end on a row does not consult a release through a future hole. No ordinary replacement at a fixed position is needed after this stage of the step.

Obtain the bounded local match report. Use the endpoint batch of Records for the matching pool. Apply the analogous bounded slot changes of the control pool for these literal and release events, keeping donor membership as on entry for now. Every control slot is free. Use current links, including mutable saved losses. This calculation needs only boundedly many additional registers and may delay \textbf{all} its final writes. In particular:

\begin{enumerate}
\item
Save the latest pieces from every changed old pair, by positive index. Cover every interrupted slot even at an unchanged pair. Read the actual current genuine inputs of the changed record groups and the current slot inputs to the bounded batch. Any earlier displacement changes are included. Coalesce identical keys.

\item
Use the ordinary Q sink plan between ranks, taking all old rank contents before their conflicting uses as in \hyperref[sec:compaction-physical-changes]{Compaction}. A retiring negative can already be used as an ordinary rank. A new negative is available after consuming the old rank. No unchanged matched position is touched. No lookup through the old or new matching is needed for these moves.

\item
At each changed new pair install the saved low of a continuing positive or an initial zero, with zero high. Use the bounded batch's final record encodings and slot patches, patches last through the new matching, including new free links. A continuing piece not patched has its latest bits even if a different piece of the same slot was rematched. Never flush a retired piece to an ordinary rank.

\end{enumerate}
All other true crossings and auxiliary plans finish before numerical closure. The numerical modes still have the entering assignments. Use \hyperref[ch:closing]{Closing} with the current genuine groups and the new matching. Handle the donor control slots as free additions or removals, independently of moving live modes, after the last use of their old physical interpretations. Pass the actual \textbf{entering} E and old terminal view to the old calculation and use the final E in the completed terminal. There is no offset turn or pending maintenance. Apply the \hyperref[ch:arena]{bank switch} on the result, after the numerical edit is complete.

\unithead{motion-planned-movement}{Planned movement}{Planned movement}
Use \hyperref[sec:work-long-entries]{long entries} at global precision when storing actual physical addresses and values. Here keep every logical item in its own coordinate until the final match. Use the following distinctions.

\begin{itemize}
\item
Fixed used positions, row slots and ordinary sink ranks refer to the \textbf{unmatched} placement. Read a virtual coordinate, a positive name or a wide wire item through its entering interpretation on first need. Test the inverse marker before reading a wide pair. A replacement or move is a current logical write to that coordinate. Newly used names receive an explicit value or role. Never pass a rematched occupant of a hole to a program acting on its marker.

\item
Separate the short and long parts of moving roles as needed. At a continuing leaf release keep its short contents at the same positive index, even when the associated long component is replaced. Give a newly released part zero and supply a complete ordinary component on loss if it is now used. No continuing vector ordinal requires a new list name inside an unbounded suffix.

\item
Apply \hyperref[sec:packets-one-frame-at-a-time-per-time-coordinate]{packet maintenance} independently in each copy. Keep the frame's entering view until its true motion is done. Update cached true cuts even on the service step. Finish all the true motions and endpoint exchanges \textbf{before} the steps advancing offsets. Use the proposed true lengths there. Charge each offset motion, transporting entire row symbols including both components on a first-copy exchange. The slower control actions and copies still run with the stated deadlines. A sparse record write never requires its old displaced genuine to be decoded through a proposed match.

\end{itemize}
After the last motion, update the two-way marker translations. Preserve both endpoint interpretations of the local lists, their matching and, where applicable, the outer matching. Include changes to passing an unchanged value along a changed edge. Form a proposal at \textbf{physical inventory positions} as follows.

\begin{enumerate}
\item
Include every supplied ordinary replacement or move, every change of an origin, role, endpoint or marker translation, and all pair reports. In wide mode use the paths and reports of the \hyperref[ch:outside]{global match}. In exact mode paths are direct or one pair. Follow affected edges at both endpoints to include the corresponding old origins and final destinations.

\item
For each reached surviving item use its latest complete contents, getting an unchanged item from its entering origin. In particular a remote positive can be rematched without learning \textbf{anything} about the load of its leaf. Copy its entire payload. For an ordinary item the full digit is valid. For a release the same copy transports all current pieces of slots on that item. Literal slots are preserved by their own masks. Retirements have no obligation to carry stale bits. An unaffected location still holds the correct item since neither its route nor its origin nor its value changed.

\item
Use \hyperref[ch:bank]{Bank} with all old numerical accesses on the entering image. Finish the numerical and \hyperref[ch:terminal]{terminal} proposal including auxiliary effects, generator and label decisions, using one forecast turn. Gather the resulting sparse notices of all clients by pool. Their logical proposals coexist \textbf{only in the bank}, with no intermediate requirement on the installed slot counts. Obtain every required ordinary genuine before applying a proposed slot interpretation.

\item
Run \hyperref[sec:records-reassignment-in-one-batch]{the endpoint batch} including any affected remote pool, bank owner and lost assignment not otherwise visited. Installation of sparse records and slot patches is through the single current physical map including the initialization cut. Use the actual merged word pass with no intervening logical use. Apply the resulting cut, all global controls and then any switch of the exact bank. Public progress and final header coding in exact mode remain outside this pass.

\end{enumerate}
These phases charge \(O(k)\) total worst-case work. In particular the two endpoint plans cost \(O(\log^2 k+bh\log k)\). Charge the openings, signed trajectories, crossings, end roles and maintenance with their stated multiplicities. The matching has bounded changes in exact mode and \(O(k)\) in wide mode. Each induced physical access or assignment event costs bounded additional requests. Charge all long-entry requests by the prefix bound including the final enumeration. In place only \(O(k)\) temporary bits coexist, including boundedly many live operands, openings, mutable slots and endpoint moves. A plan needs \(O(k)\) working words and \(O(1)\) further registers in exact mode, \(O(kL_{\rm g})\) working bits in wide mode. Charge even the workspace for a point under its applicable rule. All new tables use the prior component bounds. We still need the actual initial states, the global wide services and the common physical accounting.

\clearpage
\startsec{The Exact Space Bound}{Space analysis}
We now follow a call all the way back to its public interface. For a single block, dummy records absorb changes in the actual population. In both implementations it is essential to charge a field once when it becomes the input to a second encoding. The final calculation includes the physical space occupied while the change is in progress.
\subsection{The exact public image}\label{ch:return}
\textbf{The first insertion.} Begin with a neutral image containing \(n\) ordinary dummies. Remove dummy zero, insert the real key, remove another dummy, insert a marker and remove one more dummy. Even this first public operation can reach internal size \(n\) three times, including the neutral state. None of the intermediate keys are visible to the caller. Section~\ref{ch:origins} explains how to generate the initial image locally, so constant-time initialization does not require a scan before the first write.

The numerical code needs E \textbf{before} it can open its terminal. We must also find the current load, the initialization cut, the free lists and the interpretation of the \hyperref[ch:arena]{bank} without consulting an unavailable slot. There may be no slot at all.

We solve this by choosing which dummies to keep. After a short initial period, one leaf has many markers and thus supplies an actual slot. At high load, when we cannot keep the markers, the load is close enough to capacity to fit a small alphabet. All state is encoded even at the first insertion and the last vacancy.

\unithead{return-two-intervals}{Two intervals}{Two intervals}
Assume the exact elementary algorithm for loads \(n-1,n\) with arbitrary transitions between them, including the required leaf codes for known dummy intervals. Use a public ordered list of n ordinary dummy keys, one per nominal unit in leaf order, with the same nominal subdivisions as \hyperref[sec:geometry-rows-and-cuts]{Geometry}. Provide also \(h=T_\ell+1\) markers in one fixed leaf. Within a leaf place its ordinary dummy coordinates consecutively after the actual real extent, then its marker coordinates if any. Dummy values are zero. These internal coordinates meet \hyperref[ch:vectors]{the vector bound}. Only bounded-limb arithmetic is needed to locate either kind. For instance invert the nominal cuts for the ordinary number.

Initially use a fresh sentinel. Only a first insertion leaves this state. Begin that call by establishing the supplied neutral image with all n ordinary dummies and deleting ordinary dummy zero. This gives the starting nonfresh state at internal size \(n-1\).

At load j below n keep the first p markers and a suffix of \(n-1-j-p\) ordinary dummies. For the first h public writes, including the first insertion and counting overwrites, increase p by one per write from zero. Thereafter set \[
                  p=\min(h,(n-1-j)_+).
\] The rules agree at the h-th write since then \(j\le h\) and \(2h+1<n\). At full load keep only the n real records.

An overwrite changes the real value first, by point access. Between nonfull returns the three counts of real, marker and ordinary keys change by at most one, one and two, respectively, with sum of changes zero. Pair arrivals with departures. Insert each arrival and then delete its departure. Extend or shrink the prefix and suffix in their natural orders. All inserted keys are absent and deleted keys present even on coincidences of leaves. Crossing full load requires just the real edit. A full overwrite needs no extra place. There are at most five elementary size steps including the initial prelude, with an internal deficit \(S\in\{0,1\}\) at each boundary.

Hold both versions of the actual counts during each step, including the ordinary suffix length separately. Intersect the suffix with a leaf's nominal interval to obtain its known dummies and include its marker prefix if applicable. Only the edited leaf changes this information. Moving another leaf's data preserves its actual logical digits. Finish each complete installation and any bank switch before starting another step. No query sees an intermediate size.

\unithead{return-physical-order}{Physical order}{Physical order}
Use the direct whole-word region of Arena, then the \hyperref[sec:packing-a-chain-of-fragments]{one fragment chain}, then the remaining literals, with no alignment padding. This includes the terminal literals. Use a first group containing

\begin{itemize}
\item
the terminal's one mixed-rank digit,

\item
the two control digits below.

\end{itemize}
Include any final small residual factor as in Packing. All together have \(O(k)\) bits. Keep the whole words through both fragments needed to recover this group explicit. Use the \hyperref[sec:packing-starting-on-arbitrary-bits]{initialization cut} for all further complete pairs of whole words. Keep the remaining bounded suffix including the actual last word explicit. These choices make only the direct region and a bounded number of words explicit outside the cut. They do not add space. Assume the final size estimate, which gives at most \(B+1\le2nw+O(k)\) bits. Thus the number M of pairs is at most \(16n\) and fits a word. Use the actual lengths in every physical access.

The first control digit is the high tuple x of a second separated group, otherwise with no record. Use (1) of \hyperref[ch:records]{Records} with widths \(d_h,b_0,e,p_h\) of \hyperref[ch:supplies]{Supplies} and \(Z\ge2^{p_h}\), taking g sufficiently large. When control supply is positive store the entire tuple of controls as record and the free head as slot name. Put the displacement in the head's \textbf{separate reserved field}, leaving it free. Such a head exists by Supplies and Arena even on the active branch. At zero supply use the absence interval and public defaults. Since \(p_h\ge 32k\), this digit alone meets the first product threshold. Its extra cost is \(o(1)\) bits. Use \(k+1\) bits in the tuple for j and \(k+6\) bits for the cut c.

The second control digit has the following disjoint portions in any fixed order.

\par\smallskip\begingroup\small\setlength{\tabcolsep}{5pt}
\renewcommand{\arraystretch}{1.3}\noindent\begin{tabular}{@{}I{0.340\linewidth}I{0.210\linewidth}I{0.370\linewidth}@{}}\toprule
{\sffamily\bfseries Condition} & {\sffamily\bfseries States} & {\sffamily\bfseries Data} \\
\midrule
\rowcolor{faint}
Fresh & 1 & Ignore all other data \\
Full & \(Q\) & Permanent digit, \(S=0,\ c=M\) \\
\rowcolor{faint}
Fewer than h writes, nonfresh & \((h+1)^2(k^4+1)\) & \(j,p,c\) \\
Later, nonfull, \(n-1-j<h\) & h & \(p=n-1-j,\ c=M\) \\
\rowcolor{faint}
Other nonfull & 1 & \(p=h\), use j and c from the tuple \\
\bottomrule\end{tabular}\par\endgroup\smallskip
At every nonfresh nonfull return \(S=1\) and the permanent digit is in \hyperref[ch:inventory]{the sink}. The last case guarantees a control slot since a leaf has \(q\ge h>T_\ell\). Zero the tuple's j and c fields when present but not needed. The extra price beyond the permanent digit is \(O(\operatorname{poly}(k)/Q)=o(1)\).

Recover both control digits from the explicit prefix. On a nonfresh call they give c before any implicit access, and all pool controls and E before any numerical opening or displaced read. Neither a missing x nor an inaccessible bank row can be needed to read a record and route a slot. Recover x as required through the head and these maps. A query leaves the interpretation intact. For writes expand the first control digit to its direct x before other edits. The reserved part can now be forgotten, even if the head itself disappears. Carry the controls and the current permanent digit when outside the sink in local registers. Preserve the stale but in-range contribution of the second digit during all neighboring changes.

\unithead{return-initialization-and-publication}{Initialization and publication}{Initialization and publication}
Supply \hyperref[ch:origins]{the initial biases} so the neutral basis at internal size n has zero bits on the implicit region. Initialize only the explicit prefix with the fresh code and the complementary contributions of the neutral basis, using bounded work on arbitrary old words. The fresh test needs only that prefix. A fresh lookup returns absence. On the first insertion restore the neutral prefix, initialize the explicit suffix and all direct rows and take cut zero. There is no linked pair. This costs \(O(k)\) including the bank region. Keep a true current cut during all subsequent work, changing even an unchanged block's location as required by Packing. A proposed image uses a separate proposed cut.

After all steps of a write including bank switches, take the final x. At positive control supply write its displaced part to the new head's reserved field by current accesses. This needs the current match and controls but no published tuple. Preserve all links and neighbors. On an insertion materialize 32 more implicit blocks or stop at M as in Packing. This changes no logical data, including the reserved field. Only then publish both final control digits, including the new c wherever needed, through the explicit prefix. This cannot advance c again. No logical client runs between the displacement and publication.

At an early return even counting every contact of all writes the cut is \(O(hk)=O(k^2)\le k^4\). Read-only calls do not advance it. Any return requiring \(c=M\) needs at least \(n-h\) insertions, with \(32(n-h)\ge16n\) eventually. The cut is monotone from the first insertion. This proves the stated sizes and access order, including repeated shrinkage, with bounded extra local registers and polynomial additional design cost in k.

\subsection{Installing the initial state}\label{ch:origins}
We need two different empty images. For one bit of redundancy the large fields must start at a pattern we can decode locally, almost without storing an initialization index. For many permanent blocks the hard part is that an empty block can already have high internal pressure. We start both with exactly the nominal numbers of items per leaf. This permits one prescription for \textbf{all} the numerical codes. Then the designs diverge.

\unithead{origins-assigning-the-inputs}{Assigning the inputs}{Assigning the inputs}
The \hyperref[sec:sources-designated-inputs-and-total-charge]{source code} accepts a list of independent genuine inputs. One input of radix \(B'\) uses one designated leaf. We may specify its origin arbitrarily. After extracting the remainder from its slice add the origin modulo \(B'\), and invert on return. The quotient kept at the leaf uses the unshifted integer. Thus a zero tag can supply a nonzero prescribed input. Keep these offsets permanently, even when the logical tag is forced to zero or its positions contain other data. The origin depends only on public indices.

In exact mode use the first \(1+2W\) leaves of each source for its digit of radix \(H_*\) and the \(2W\) inputs of radix \(B_c\) in \hyperref[ch:complements]{Complements}. This is \(o(f_0)\). Use the remaining leaves in source and leaf order for the following blocks of positions. In wide mode start at the first leaf instead. Use a null type on the unused suffix.

\begin{itemize}
\item
In exact mode give each wire index three digits, of radices \(Q,A_c,B_c\), and take one permanent Q digit. Use the order of \hyperref[ch:inventory]{Inventory}, separately for each radix. Together with the source assignments these use \(O(G+NW+1)=o(m/k)\) positions. In wide mode each wire uses an actual item or vacancy, separate from this assignment to leaf tags.

\item
Take one \hyperref[sec:private-price-and-releases]{generator} per birth, the ordinary \hyperref[ch:division]{phase digits} on both axes, all native split populations, one population per private token and \textbf{one} per whole promotion pair, including direct positions. Supply a genuine \hyperref[sec:guards-paying-for-the-scan]{header} for every nonempty guarded domain and all ordinary fields at \hyperref[sec:lifts-making-the-records-fit]{lift positions and heads}. Use the field sizes specified there, in particular the discount on the first member of every population.

\end{itemize}
For this second list use one block per time, height, kind and local selector such as split or lane. Within it use the binary site order and a common stride, with parallel ranges for a special first member and the remaining members when needed. Carry separate blocks for pressure heads and for the string of cores in each guarded tile and family. A special division with fixed phase needs no digit. The exceptional \emph{sites} are fixed by the grid in \hyperref[ch:division]{Division} and \hyperref[ch:paths]{Paths}. The exception's continuing direction can depend on bits of a name without affecting the blocks. There are polynomially many block descriptors in k. To enumerate the members of a guard domain the end pieces and core are inserted or extracted as in \hyperref[sec:guards-domains-on-the-grid]{Guards}.

The \hyperref[sec:populations-size-and-access]{population bound} and the counts in Guards and Lifts give \(o(m/k)\) leaves for the entire second list. Before expansion into populations the multiplicities per site are polynomial in k of fixed degree independent of \(C_A\). Use \(Nf_0>m/(2K_0k)\) and choose \(C_{\rm ext}\) large enough for all these individual radices, then choose \(K_0\). Both directions, including the ordinal at a given radix type, take bounded time by \hyperref[sec:packing-arithmetic]{public predecessor} on block starts and quotient and remainder within a block. This specifies the assignment even at a null leaf.

\unithead{origins-a-neutral-image}{A neutral image}{A neutral image}
Use one coordinate per nominal unit, with all \hyperref[sec:return-two-intervals]{ordinary dummies} in exact mode. For wide use the first coordinate of each full D-unit in the internal domain. We need only a state of the local item algorithm, with no public projection. The item order is the unit order. Each leaf of nominal width s has \(q=s\le T_\ell\). Wide suppliers are occupied. Compute the vector codes and tags by \hyperref[ch:vectors]{Vectors}. In wide mode subtract that initial tag modulo \(G_u(s)\) at \(q=s\), always undoing it on access, with no change at other lengths. In exact mode the vectors, values and tags are already zero.

All state sums in \hyperref[ch:sources]{Sources} equal their nominal sizes, since \(v_u=s-z_u\). There is no grant, release, vacancy or source discrepancy. Edge bits and root tapes are zero. Put the ideal split first in its ordinary block at every internal node. Its incident cuts are zero, so \(a=L'\ge F\) in that construction. Inductively the body and the outgoing index are zero. Put the ideal state first at root count \(a_i\). In exact mode give \(H_*\) and all wire, permanent and complement inputs origin zero. Thus the root index and any \hyperref[sec:sources-removing-the-tilt]{changing remainder} are zero.

Use the final-segment defaults of the \hyperref[sec:populations-one-ordering]{ordered populations}. Thus all native splits take zero input to two zeros at private index zero. Starting at time zero we get all raw flows zero and \(E=0\). Every slow word is in the middle third of its range. Choose zero shifts. All guarded domains start light with empty controls and genuine header zero. Even with proxy error \(\Delta/16\) there are no light witnesses. In a promotion the leading pair rank divided by \(K^2\) is at most \(2/3\), so both digits are below \(K-4\) eventually by the order by maximum.

Choose zero lifts and ordinary zero genuine fields in \hyperref[sec:lifts-making-the-records-fit]{Lifts}. We arrange every \textbf{consumed} label to be zero. With all vectors zero the \hyperref[sec:promotion-integer-matching]{pair divisions} can be treated separately on the two sides. Use the stationary choice and keep the given digit u. For entering and stationary radices R and S of this side, the desired post-label a requires the entering label \[
                   a+u(S-R).
\] Here \(S\ge R\). The point has not changed and even the minimum absolute increase of the scaled weight exceeds three by \hyperref[sec:evaluation-capacities]{Capacities}. Also \(R/S\ge 1-K^{-2}\). Work back from zero through at most h stages of this star, the only one using the vertex, with one K throughout. All labels are bounded by \(h S_{\rm last}/K\), strictly below the least radix since \(h/K=o(1)\) and \(R_{\rm first}/S_{\rm last}\ge(1-K^{-2})^h\). Both divisions thus work together as ordinary divisions. Set each generator's origin to its computed birth label, giving zero quotient. Without stages take zero directly. This realizes the choices simultaneously by the birth order. No moves, members or exceptional modes are needed.

Use zero phase digits. All forecasts start at zero with no records. This gives zero starting estimates, exact on all lanes. The \hyperref[ch:division]{divisions} have zero residues, carries and contrasts. Prediction on the spatial axis and then along temporal links, including seeded starts and selected endings, gives zero. There are no packet controls, with zero centers for either sign and no frames. Use the \hyperref[sec:terminal-one-format-during-editing]{terminal sentinel} and its zero tuples. No split is irregular and no site donates. Use the actual \hyperref[ch:private]{private} and \hyperref[ch:lists]{regular} encodings with these splits, tokens and zero private input indices. Their headers, proxies and bodies need \textbf{not} be zero.

\unithead{origins-the-exact-start}{The exact start}{The exact start}
In this image all ordinary inventory digits, both complement copies and the permanent digit are zero. Indeed all inventory occupants have been specified and all local matching lists are empty. Both signed placements are at their balanced defaults, including every direct position and end quotient. There is no sparse occupancy or free list to build. No slot is provided at all. Keep the \hyperref[ch:arena]{direct rows} in their literal interpretation.

Compile the possibly nonzero fields as follows.

\begin{itemize}
\item
A population default uses the index in its public type and the actual within-population position. \hyperref[sec:populations-size-and-access]{Its design} covers every body and the initial root. A phase position, lift, direct or guard position is given by the indices above.

\item
At fixed time and height take the pattern of \hyperref[sec:geometry-one-reference-distribution]{true widths and retirements} at a site and its children. This has polynomially many possibilities in k, identifiable in constant time. Spacings, arities, division types and ordered split sizes are public. At a receiver the initial paired digit depends on the feeding site's public slow-word type and the appended color, obtainable by a mask. At a center all its h pairs are given by these public types. The calculation backwards uses only the capacities at this vertex. Thus the generator offsets need no other numerical inputs.

\item
The initial child label indices are zero regardless of how their offsets were computed. In a regular list all physical deviations, predictions and leading contrasts are zero. Only their public types, split quantities and initial token inputs are needed to compute the actual code. Even the choice of a continuing child makes no difference at zero errors. For each pattern run the local algorithms in design and keep the entire fixed layout, including the leading groups. Recover the site from a guard group address by its core and end pieces. The group is addressed separately even if several groups share a physical word.

\end{itemize}
This adds only polynomial resources in k beyond the public tables used in the component calculations. In particular there is no table by native number. For each fixed digit subtract its compiled default modulo the storage radix at \hyperref[sec:packing-a-chain-of-fragments]{fragment conversion}. For each literal field XOR the corresponding substring of the default, indexed by \textbf{absolute} bit offset within the fixed area. Undo both conventions on read. For instance keep the same offsets when private cuts move, at temporary uses of the field, on certificates, and on granting or donating a range now used as slots. The addressed client specifies the field. A raw store preserves adjacent biased bits without interpreting them. There is no request for an arbitrary concatenation of defaults.

Consequently the neutral basis has zero physical bits. Use the \hyperref[sec:return-initialization-and-publication]{explicit prefix and return controls} with the full code at \(j=n\) as the basis of its second control digit, the permanent input zero. The contents need not assert full \emph{real} occupancy in this initialization step. Use internal size n, no real keys and all ordinary dummies, given directly to the step. Use the fresh control value at actual startup. Neither a fresh lookup nor the first change requires extracting the dummy counts by interpreting a full public return.

\unithead{origins-one-installed-wide-pattern}{One installed wide pattern}{One installed wide pattern}
Construct \textbf{one} wide block in design. Tabulate the preceding choices and build the actual layout, including the supplier pairs, nonzero vector codes, \hyperref[sec:records-wide-pairs]{record groups} in absence states, pool controls and the polynomial reserve of permanent slots linked as free. There are no empty-source marks. Install the wire and source assignments by \hyperref[ch:inventory]{Inventory} with the true pairs at their default routes. Everything can use \(m^{O(1)}\) work and bits since \(L_{\rm g}\le m^{1/12}\).

Using the local \hyperref[sec:motion-planned-movement]{planned steps} delete the m coordinates one by one. Pair the growing accepting prefix at the outside with successive zero fillers by identity. This has the required reports and endpoint accesses. No export or extra address slice is needed at these loads. Save the empty result as a raw pattern. Keep \textbf{all} persistent local contents, including jobs, offsets, real owners and clocks. An empty block need not have empty lists. Its m accepting names now receive zero pairs as genuine data, possibly displaced by live records.

The pattern can start every permanent block with the \hyperref[sec:outside-one-more-interval-match]{initial global match}. All saved positions are local. The past peak m is covered by the base allotment, with no lent or borrowed record at initialization. Start each new binding with peak zero. Binding to another domain at load zero is just continuation in the local coordinates. Neither unbinding nor an epoch change restores the pattern. A detached block can even change through its role in the global placement.

Concatenate the actual block layouts using bounded word padding per block. XOR at the raw local word boundary with this shared pattern and apply \hyperref[sec:packing-starting-on-arbitrary-bits]{one initialization cut} to the entire encoded array, with zero default. Address the pattern by quotient and remainder. Even a partial write uses the actual current block and changes only the indicated portion. The cut and its residual cost \(O(L_{\rm g})\) bits. Startup writes just these and the bounded reset data of the outside match, bindings and ordered indices. This costs bounded time independent of all old contents.

\clearpage
\subsection{Accounting for the deterministic algorithm}\label{ch:cost}
This subsection combines both block sizes in \hyperref[sec:geometry-local-problem]{Geometry}. We first add prices \textbf{before} physical conversion. If a code absorbs an input, we leave the price of the input where it was first charged and add only the difference. The following calculation includes controls, even at inactive positions. It gives the actual dynamic peak after we add work storage and convert to bits. We then specify the order of machine operations and the other resources.

\unithead{cost-numerical-price}{Numerical price}{Numerical price}
Include the source charge \[
        mx\log\frac{x}{x-1}+m\log l-N\log R_0+o(1)
\] from \hyperref[sec:sources-designated-inputs-and-total-charge]{Sources}. This already pays for all \hyperref[sec:origins-assigning-the-inputs]{designated inputs}. Use the following rules.

\begin{enumerate}
\item
The cost of each \hyperref[sec:populations-one-ordering]{population} over the assigned digits is \(-\log(1-n_+^{-12})\). This includes the entire root. Count its output bits once, whether kept as literals, used for a native split, translated as a whole word or scattered over leading fields and suffixes. Each pair of digits uses just one population. There are \(O(m)\) populations. The \hyperref[sec:guards-paying-for-the-scan]{guard headers} cost \(\log(1+2^{-64k})\) each above their supplies and the \hyperref[sec:lifts-making-the-records-fit]{lift fields and heads} cost \(\log(1+2^{-20k})\) each. Together these losses are \(o(1)\) bits even at \(n_+^2\) occurrences. Phases replace genuine digits of the same radix. Public phases cost nothing.

\item
At a native the \hyperref[sec:private-price-and-releases]{private area with its header} has volume, after division by its genuine generator, \[
          (1+O(n_+^{-20})) R_0 B_I^{h-1}/L^\circ .
   \] Its \(h-1\) factors \(B_I\) are \textbf{the roots in item 1}. No other copies are made. The new factor is therefore \((1+O(n_+^{-20})) R_0/L^\circ\). At a merge the factor beyond the generator is \[
         (1+O(n_+^{-20}))
                 \frac{\prod_{i\ {\rm child}} L_i^e}{L^\circ D_P},
   \] where \(L_i^e\) is the child's final scale. Here \(D_P\) pays exactly for the free \hyperref[sec:division-spatial-coordinates]{residues} and the child lift fields of radix \(m_i^h\). The low \(uk\) bits and high factor of the header partition its one radix. Exposures and list assignments use that radix, including when editing by the \hyperref[ch:open]{open product}. Mode records, additional quotients and actual maintenance data will be in the paid pools.

\item
Add \hyperref[sec:terminal-local-rank]{Terminal}, with its sentinel, at cost \[
               \log b_m(m)
                +\sum_t(\log L_t^e-h\log m_t)+o(1),
   \] where the sum uses the roots at each graph time. Add their lift fields of \(h\log m_t\) bits. The terminal needs the actual E from the host. Its working references use the same layout and the workspace accounted below.

\end{enumerate}
Every vertex contributes one birth denominator and is consumed exactly once. All scale increases together cost \(o(1)\) bits by \hyperref[sec:evaluation-capacities]{Capacities}. This leaves \[
                   N\log R_0+\log b_m(m)+o(1)                 \tag{1}
\] above the source charge. In particular the negative term is present \textbf{also at the smallest redundancy}.

\unithead{cost-one-bit}{One bit}{One bit}
Now \(m=n\). Add \hyperref[sec:inventory-fixed-lengths]{Inventory} with \(m+G\) positions, the permanent field and both control digits including progress and actual load by \hyperref[sec:return-physical-order]{Return}. By \hyperref[sec:records-exact-groups]{Records} the optional intervals in all groups cost \(o(1)\) extra bits together, as do the separated lows and the \hyperref[sec:arena-rows]{workspace rows}, even with whole words through their direct parts. The two control digits cost \(o(1)\) over the permanent digit and the absorbed tuple. Thus after removing the \(G+1\) designated Q inputs the inventory costs \(m\log Q+o(1)\). The other two copies, both direct ends with their varying radix, and the signed sink add \(o(1)\) more by \hyperref[sec:complements-price]{Complements}. Any sparse ending quotient uses a paid record.

At every return \hyperref[ch:supplies]{Supplies} covers all record classes, their own routing, free links and the current interpretation of the direct rows. Each physical slot lies inside the above areas and its displaced genuine is reinstalled or accounted for in the slot code. A tape interval does not get longer when its occupant changes. Inside a call use the old interpretation until the \hyperref[ch:motion]{specified handover}. Intermediate plans use the bank or registers, never an assumption that each provisional state has enough slots.

Use the exact physical order of Return. Put every nonliteral radix into \textbf{one} \hyperref[sec:packing-a-chain-of-fragments]{fragment chain}. Each fixed item and total bit offset has \(O(k)\) bits, with a polynomial number of run types. In particular the source types and designated leaf orders are those of \hyperref[ch:origins]{Origins}. Site widths for private, population and phase data use time, height and local selector, independent of the changing local radices of their decoders. Fixed literals need only ranges with the same known strides, and the header types use the guard and lift orders there. Record groups, complementary inventories and terminal fields have the indicated constant or polynomial numbers of types. Use \(O(m)\) factors, since the total positions at every nontrivial input population, selector, wire and site together are \(O(m)\). Do not turn each literal bit into a separate factor. An exact physical request uses its current conversion, initialization cut and assignment, even for a later read in the same call.

Here \(b_m(m)=\binom Un x^{-n}(1-1/x)^{U-n}\) and \(l=(x-1)V/Q\). Consequently the number of actual bits including the explicit prefix and the true tail is at most \[
 \begin{aligned}
    &U\log(x/(x-1))+n\log(lQ)+\log b_m(m)+1+o(1)\\
    &\hspace{30pt}=\log(\binom Un V^n)+1+o(1)
                    \le B+1+o(1).
 \end{aligned}
\] The 1 is the single final conversion allowance. Both the extent and \(B+1\) are integers, giving the desired inequality for large n even arbitrarily near a rounding point. The program needs the stated field and conversion lengths, never B itself.

\unithead{cost-work-storage-in-the-exact-algorithm}{Work storage in the exact algorithm}{Work storage in the exact algorithm}
Use only temporary registers outside the preceding extent. Here is one simultaneous count, parameterized by the constants of the chosen programs. Choose positive integers \(c_i\) to bound the following allocations in units of k \textbf{bits}, using the simultaneous upper bounds in the indicated procedures. Round up including instruction operands, limb ends, local cursors, arguments and inactive capacity.

\par\smallskip\begingroup\small\setlength{\tabcolsep}{5pt}
\renewcommand{\arraystretch}{1.3}\noindent\begin{tabular}{@{}I{0.045\linewidth}I{0.915\linewidth}@{}}\toprule
{\sffamily\bfseries i} & {\sffamily\bfseries Allocation} \\
\midrule
\rowcolor{faint}
1 & \hyperref[ch:return]{Wrapper}, both cut and control versions, dummy data, bank switches, origins and ordinary handles \\
2 & \hyperref[ch:terminal]{Terminal}, including frozen mask, high digits and reference state even across client computations \\
\rowcolor{faint}
3 & \hyperref[sec:motion-in-place-put-the-sink-last]{In-place motion} including point access, source and vector tapes outside their own fields, both signs and matching events \\
4 & \hyperref[ch:reports]{Reports}, \hyperref[ch:incidents]{incident programs} and \hyperref[ch:closing]{closing} on this branch, including overlapping walks, contexts, exceptional operands and masks \\
\rowcolor{faint}
5 & \hyperref[sec:motion-planned-movement]{Planned motion} including the \hyperref[ch:bank]{bank procedure} outside its charged rows and all point uses \\
6 & All additional field operations, arithmetic, record displacements, initialization and publication \\
\bottomrule\end{tabular}\par\endgroup\smallskip
The \(O(k)\)-bit bounds here include the maxima of individual compiled buffers used together. For example, the temporary form of a common rank stays in its own area, with the exceptional pieces and current contexts in row 4. In row 5 every long-entry list, explicit stack and map of intermediate words, including the final enumerator, is on the charged tape, which \hyperref[sec:arena-which-steps-can-use-the-bank]{remains available} even through a downward crossing. A displaced read descends to slot access by fixed data and record-only tests. It does not recurse into genuine reads. Sum constant nested uses and reuse the allocation on each iteration. The coefficients can be fixed after all algorithm constants, independently of n, R and history.

Use \(64+\sum_{i=1}^6 c_i\) fixed word registers simultaneously as an upper bound, since \(w\ge k\). Pack each row into its own named registers. For a variable bit offset compute the limb and local offset and select by branches among this fixed set, using the 64 extra names for this scalar access, including masks and neighboring limbs. Reuse them word by word. This implements the buffers without a register-address oracle, managed array or hidden spill. The strict convention charges even unused registers. Thus the same construction fits strictly if \(R\ge C\lceil\log n\rceil\) with C fixed large enough. Its peak in the primary convention is \(B+1\) bits or less.

\unithead{cost-many-blocks}{Many blocks}{Many blocks}
In wide mode the local reference uses \(x=2^{16k}\), \(l=1\). We may discard the nonpositive term in (1). Since \(m/x=o(1)\), the source and numerical price together is at most \(m\log e+o(1)\). \hyperref[sec:records-wide-pairs]{Wide pairs} add \(m\log D+O(L_{\rm g})\) bits. They include optional addresses, even on loans, with their actual slot contents wherever placed. There is no second charge of a multiplier for the long cofactors when their joint conversion is used. At this scale no varying source radix needs complementary copies. Use the common chain at local precision for the remaining local radices with \(O(1)\) rounding allowance per block. Any conversion of large equal cofactors at global precision is already in the pair price.

Allow \(\operatorname{poly}(k)\) global words per block for permanent slot reserves, local headers, cursors, arbitrary endpoints, padding and all working storage. This covers \(O(k)\) \textbf{global} words for the whole transaction even on long entries, operand registers and projected inputs. The block length and the offsets of every public part are computable in design. The outer initialization has one further cut and a bounded tail. \hyperref[ch:outside]{Outside} and \hyperref[ch:generations]{Generations} need \(O(F(k+t_*^2))\) global words, including both indices, expiring directories and every link. This charges both the design of fixed addresses and their dynamic lengths in the appropriate spaces.

All \(N_0\) blocks are counted, whether bound, moving or idle. Thus \(N_0m=n+O(m+nm/K)\) gives a dynamic peak, even with registers, for some fixed b of at most \[
 \begin{aligned}
     &N_0m\log(eD)+O(F(k^b+t_*^2)L_{\rm g})\\
     &\qquad\le n\log(eD)+O\left(
           t_*^{12}L_{\rm g}+\frac{nL_{\rm g}}{t_*^{20}}
                +\frac{n(k^b+t_*^2)L_{\rm g}}{t_*^{12}}\right)
        =n\log(eD)+o(n/t_*).
 \end{aligned}                                                     \tag{2}
\] Indeed \(t_*\ge L_{\rm g},\, k=12\log t_*\) and \(t_*^{13}L_{\rm g}=o(n)\) for \(J_{\rm g}>14\). Thus a sufficient guard, for a fixed \(\delta>0\), is \[
             n\log(eD)\le B+(1-\delta)R ,                        \tag{3}
\] since \(n/t_*\le R\). This also applies on a smaller universe if the actual addresses fit.

In Section~\ref{s:2} take \(J_{\rm g}\) large enough that \(t_*z=o(n^\sigma)\) for \(z=2^{C_s k+p}\). Since \(D\le UV/n+z\), \[
    n\log(eD)-\log(\binom Un V^n)
       =O\left(\log n+n^2/U+n^2z/(UV)\right)=o(n/t_*).
\] Use \(\log(n!)=n\log n-n\log e+O(\log n)\) by integral comparison, and sum the errors \(-\log(1-i/U)=O(i/U)\) for \(0\le i<n\). Hence (3) holds uniformly on this branch. Unused bits can be ignored. No ceiling is taken per word of a logical tape.

\unithead{cost-executing-a-call}{Executing a call}{Executing a call}
The physical client of a local primitive knows its field type and obtains a genuine digit, fixed body or literal segment through the corresponding interpretation. Use \hyperref[ch:origins]{the prescribed initial state}, including explicit prefixes on arbitrary old contents, and maintain the following order.

\begin{enumerate}
\item
Use the \hyperref[ch:return]{return fields} or the \hyperref[ch:ordered]{ordered service} and generation controls. Find the exact leaf from real boundaries. In wide mode use both candidate units if necessary and confirm by the projected comparison. Use point accesses even on negative lookups. A pure lookup cannot write through an initialization cut or advance a scheduled job. Its only writable storage is working space, including any applicable scratch interpretation of the active rows.

\item
Issue the bounded number of elementary calls in \hyperref[sec:return-two-intervals]{Return} or \hyperref[ch:generations]{Generations}. Each one gets the \textbf{completed} result of its predecessor, even within an overwrite or the four migration actions. A size action uses \hyperref[ch:motion]{Motion}, including the endpoint batch or the in-place sink order and the maintenance of the numerical and packet clients. In place \hyperref[sec:supplies-control-including-after-a-large-excursion]{Supplies} guarantees the small support needed at both endpoints of the step. On the paid branch the enumerator stays live until the last actual store. Apply switches and at public return publish the true controls. For an overwrite in exact mode the real value itself needs only point work. Keep all accompanying dummy actions.

\item
The bounds of Motion include the opening, value or extremum, field conversions, repeated accesses and all induced movements. In wide mode include the two-view global routing and remote assignments of Outside. Each planned map at a physical address uses \hyperref[sec:work-long-entries]{long entries} at precision \(L_{\rm g}\). At \(O(k)\) events this is polynomially many in \(L_{\rm g}\) and the whole map, including enumeration, costs \(O(k)\) time inside the step. A started local job gets exactly its specified ticks, with its own charges even if the public call is only to change a value. No deadline depends on progress in another block.

\end{enumerate}
These rules give correct online execution by induction from the installed state. In particular each elementary call takes \(O(k)\) time and the index operations add \(O(\log L_{\rm g})\) per public operation. Startup itself takes constant time. The individual bound is \(O(H)=O(\log\log n+\log(n/R))\), including the exact side since there \(H>L_{\rm g}/J_{\rm g}\).

\unithead{cost-design-bounds}{Design bounds}{Design bounds}
Choose a fixed \(0<\xi<\min(\epsilon,1/4)\). All individual local design estimates hold for bits, work and additional design bits. They have polynomial factors in k, tables on \(o(k)\) bits, or the stated selectable small exponent. For example the population tables take \(2^{101\beta k}\) local units, the guard tables \(2^{4\beta k+o(k)}\), and grouping ever more descriptors uses only the stated additive widths, not independent tables at every site number. For the exact branch choose every such coefficient sufficiently small, including the chunk tables of \hyperref[ch:packing]{Packing}, and the precision choices for \hyperref[ch:short]{short ranks}. Use any common smaller coefficient required by a client before fixing its dependent constants. The total is \(o(n^\xi)\) for each resource. Make the same choices at global precision in wide mode, including in Theorem O and the maps.

The remaining wide contribution is bounded by \(O(m^A L_{\rm g}^A)\) for a fixed A before \(J_{\rm g}\). This includes actual word rounding for tables, the local pattern, its installation by deletions during design, all public indices and addresses, and reversible representations when used. Take \(J_{\rm g}\) also with \(12A/J_{\rm g}<\xi/2\). All combined ceilings follow, including bounded program data and temporary arithmetic in design. The constructions are deterministic with zero random bits. Thus the deterministic upper bounds of Section~2 hold under each stated convention.

\clearpage
\startsec{Maintaining Multiple Blocks}{Multiple blocks}
The remaining issue in Theorem~\ref{localrep} is the lifetime of a block. The ordered index stores interval starts. A dictionary deletion therefore need not delete an index entry. Replacing a whole generation eventually removes obsolete starts. The proof bounds both the number of live blocks and the work between consecutive changes.
\subsection{Matching different blocks}\label{ch:outside}
The wide case uses permanent physical blocks. A \textbf{binding} associates one, starting at load zero, to an interval of one public domain. This interval is an ordering device. An item of a bound block may occupy a physical position of another block. Even an unbound block can hold such an item or lend a record address.

Use \hyperref[sec:geometry-local-problem]{the wide parameters} and put \[
    F=\lceil n/m\rceil,\qquad
    N_0=F+2+32\lceil n/K\rceil .
\] All \(N_0\) permanent blocks participate from the beginning. Assume at most two generations of bindings, at most \(14n\) insertions into bindings in each generation including transfers, and elementary changes with total load \(j=\sum_i j_i\le n\), \(0\le j_i\le3K\). End a binding only at zero load. Reuse the block with all its local state, not just the set represented. We give the scheduling proof in \hyperref[ch:generations]{Generations}.

\unithead{outside-borrowed-addresses}{Borrowed addresses}{Borrowed addresses}
Maintain the peak load \(J'\) of each binding. The number of additional slices requested in \hyperref[sec:matches-address-space]{Matches} over one generation is at most \(14n/m\le14F\) since each peak is bounded by the insertions into that binding. Reserve \(28F\) physical slices in each generation. Give a binding consecutive runs for additional numbers \([2^i,2^{i+1})\), reserving a new run from a counter when first reaching \(2^i\). Reserved length is less than twice the number reached in a nonempty request prefix. Keep the start by binding and exponent, with a reverse entry by physical slice as each number is reached. An insertion can increase the requirement by at most one. Reserve before preparing its proposal.

Store the \(56F\) slices in fixed order on the permanent blocks, at most 56 on each, by the \hyperref[sec:supplies-where-the-addresses-fit]{record overlays} with \(\zeta m\) addresses each. Local names need \(O(k)\) bits. Use separate \(O(L_{\rm g})\)-bit operands and directory entries for physical addressing. Run directories, peaks, counters and their inverses take \(O(FkL_{\rm g})\) bits and bounded work per access using the leading bit of the local number. Consult only reached entries. A genuine read finding no record needs no reverse name. A present record uses the reverse directory until its last use, including on a loss. Clear every association requiring a live borrower before detaching. Positions released at generation reset still contain all their genuine fields, but no live record by Matches. Neither a new loan nor an index reset initializes those physical words.

\unithead{outside-one-more-interval-match}{One more interval match}{One more interval match}
Match every export, plus \(N_0m-j\) zero fillers, to the accepting outer names by \[
                       \sum_i(m-j_i)=N_0m-j .
\] Give each block one accepting list of capacity m. Use \(N_0\) consecutive m-segments for the filler prefix. Split a block's exports of length \((j_i-m)_+\) into such segments too, using the extra slice of the same one-based number as the name of each nonempty segment. Indeed segment r requires \(j_i\ge rm+1\). A unit edit changes a bounded number of these segments and at most one filler end. Clear all uses of a retired export segment in the match. Use both versions before any binding change. Thus \(O(F)\) possible lists suffice, even over a generation reset.

Use \hyperref[sec:pages-bounded-recursion-for-short-capacities]{Pages} at global word size with ratio \(a_*=t_*^2\), \(m=a_*^6\) and base size two. Use explicit paid arrays of \(O(Ft_*^2)\) global words for all records and controls. Initially pair each full filler segment to the corresponding full accepting list. At the first level directly address pages, pairing equal pages by identity with all offsets bound. There is no growing pair, free full page or residual. All lower tables start empty. Word defaults including lengths, bindings and totals are computed in bounded work from the array index by public strides. Store overrides with the stack and checked inverse of Pages, recording even an empty value when it replaces a nonempty default. This gives bounded-time initialization and bounded work per access or edit, including both translations.

\unithead{outside-end-to-end-paths}{End-to-end paths}{End-to-end paths}
A positive leaf or source index or translated virtual terminal name has a local mate. This is either a physical hole or an export. An export goes through the global match to an accepting name, which goes through its local match to a physical hole. An accepting block cannot export. Fillers start at the global match. Negative source and terminal holes use fixed ends. Negative vacancy indices use \hyperref[sec:matches-marked-positions-in-wide-mode]{the explicit marker translation}. All these edges are bijections on their indicated names. Ordinary occupations with their own physical positions have singleton paths. Thus the nonmarker data with fillers correspond one-to-one to the \(N_0m\) positions.

The \hyperref[sec:motion-planned-movement]{logical proposal} provides all actual edits of unmatched items. Follow these and the changed edges, including both endpoints of any corrected virtual pair, dense marker move, role change, list change or arrival or departure. In each view follow the valid path to its origin and destination. For a continuing origin found on one side include its route in the other. Explicit list bounds, corrected singleton translations and reported memberships suffice here. Stop at a positive leaf or source name without opening its contents or deciding whether it carries a release. A marker's old physical hole requires the inverse dense index, not the pair at the marker in the logical calculation. Do not ask for occupancy of an arbitrary remote prefix.

A route neither changed nor meeting a reported event has the same data at the same position. All others have been identified, since no valid path branches and every path has bounded length. Use \hyperref[ch:records]{Records} in the true physical proposal, including any remote pool whose ordinary genuine changes. An alteration only in how an edge is encoded needs a sparse edit, without enumerating the items served by that encoding. Every route computation including that of a release slot uses record reads, valid literal controls and directories alone. Thus remote accesses do not require another numerical operation.

For example, consider a rematched pair with a continuing released short part. Its old hole can have a record on loan over its long part. Separate three identities.

\begin{itemize}
\item
The release belongs to the \textbf{origin}. Carry its short bits to its new mate before final slot patches. For a continuing free slot even a reciprocal link might need a patch there.

\item
The record address stays at the \textbf{hole}. Read its old record with the reverse directory still live. Use the borrower's old route to its slot for the displaced integer. Even if this route returns to the short bits just mentioned, it uses no displaced integer. Obtain the cofactor separately. The resulting long part belongs to the old occupant, never to the borrower by virtue of the loan.

\item
The \textbf{assignment} can itself change. Include an occupied loss even for an unchanged record. Use the incoming occupant's genuine data at the hole and the final assignment for any displacement. Apply the patches through the new routes. A fragment crossing an initialization block boundary uses the same current word map for both pieces, including repairs of reciprocal initialization pointers. Perform all entering reads before the final stores.

\end{itemize}
This order does not require that all three changes can be forced simultaneously.

There are \(O(k)\) reports and requests beyond the local service, counting both views and all contacts. Coalesce them with Motion's global-width maps. Total additional dynamic cost for these services is \(O(F(k+t_*^2)L_{\rm g})\) bits and the same \(O(kL_{\rm g})\) working bits as for a block proposal. No nonlocal table of defaults is needed. Local numbering uses polynomial in m design resources. Remaining work uses the previous global arithmetic and map bounds.

\clearpage
\subsection{A deterministic ordered index}\label{ch:ordered}
The \hyperref[sec:generations-intervals-and-bindings]{generation schedule} indexes just the permanent starts. Here is the service with its own local parameters.

\textbf{Theorem O.} Let \(\sqrt n\le N=O(n)\), \(L=\lceil\log N\rceil\), \(d=1+\lceil\log L\rceil\), \(w=\Theta(L)\). Use \(W=O(L)\)-bit keys. Insert up to N distinct keys and ask for both inclusive neighbors, each in individual worst-case \(O(d)\) RAM time. This takes \(O(N)\) addressable words including all workspace, bounded initialization or reset on arbitrary old data and no coins. Searches only read. Allow missing answers and stable references to records of \(O(L)\) bits. The pointer inserted is immutable, so the record it names can separately change.

Large tables give fast searches (O2--O4). A bounded number of levels of trie snapshots makes the space nearly linear (O5). Finally a schedule spaces out insertions of separators, giving time to finish each before the next (O6). Assume L sufficiently large throughout, using direct scans for bounded exceptions and handling zero-width keys directly. Use W locally for the indexed width, including encoded keys of width \(O(L)\). Empty indices report both sides missing. Break ties by fixed rules.

\unithead{ordered-o1-building-and-publishing-tables}{O1. Building and publishing tables}{O1. Building and publishing tables}
A slow index serves searches between completed insertions. A \textbf{step} costs boundedly many instructions, also when suspended. Store the program position, cursors, all registers needed on resuming and indexed stacks with explicit tops. Use \hyperref[sec:packing-arithmetic]{bounded limbs} for \(O(L)\) bits. Choose a dyadic \(\eta\) so small that for \(b_*=\lfloor\eta L\rfloor\) the shared tables here with \(3b_*+O(d^2)\) input bits fit one address per index and cost \(o(n^{\min(\epsilon,1/4)})\) bits, build time and extra build bits each. Here \(\epsilon\) is the design exponent in Section~2. Enumerate these signatures with polynomial work and bits in L per entry, zero on format errors. They include polynomially many small geometric parameters and a bit-length table on chunks. Only the tables on these short inputs are public. All structures depending on past insertions belong to the index.

For bounded-time defaults keep a list of written addresses and its inverse. Check the inverse against the length and list before use. Append on first write and reset by zeroing the length. To stage one job at a time, tag each modified word with the job number and on its first modification save the old value until commit. The job sees its writes. Readers use saved values on tags ahead of the committed number. Increment that number to publish. Give tags checked defaults too. These simulations nest only constantly deep and all addresses and job numbers have \(O(L)\) bits. Protect inner metadata too when recycling an entire subrange. Independent streams have disjoint regions. Each stream lasts for only one bounded-capacity construction. Reset the enclosing length on reuse.

\textbf{Static dictionaries.} On m distinct v-bit inputs, \(v=O(L)\), use \[
 h_s(x)_i=\bigoplus_{j<v}s_{i+j}x_j,\qquad 0\le i<b .
\] For a pair with largest differing index p, fixing the first t seed bits determines the first \(a=\min(b,(t-p)_+)\) output differences. Under independent fair remaining bits the rest are jointly uniform by successive fresh highest bits. Count conditional expected collisions by sorting for each p on input bits above p and the first a output bits. Set unfixed bits to zero since their contributions cancel for pairs agreeing above p. In each tie group multiply opposite counts at p and weight by \(2^{a-b}\). Summing gives the expectation. Choose successive bits minimizing it. Counts scaled by \(2^b\) fit in \(O(L)\) bits. Use bottom-up merges with saved cursors. To evaluate a product, for each input chunk at r and output chunk at t use a table on the \(b_*\) input bits and \(2b_*-1\) seed bits starting at \(r+t\), padding by zeros. XOR the contributions into place. This takes bounded time.

For \(m\ge2\), \(b=2\lceil\log m\rceil\) gives an injection since the initial expectation is below one. First using \(b=\lceil\log m\rceil\) gives squared bucket sizes summing to at most \(m+m(m-1)2^{-b}<2m\). Use direct injection arrays within buckets and verify full keys, handling sizes zero and one directly. This gives constant steps, \(O(1+m)\) words and \((1+m)\operatorname{poly}(L)\) construction steps.

For \(m\le2^x,\ d\le x=O(L)\), shorten the injection description. Pad inputs to the same power-of-two number of \(Cx\)-bit chunks. Replace aligned pairs by single chunks using one injection on all distinct pairs at all positions. There are \(O(L2^x)\), so large C suffices. Put \(J(x)=1+\log^+(L/x)\). In \(O(J(x))\) rounds we get distinct \(O(x)\)-bit outputs with \(O(xJ(x))\) description bits and \((1+m)\operatorname{poly}(L)\) steps and words. Fix the chunk width and pad each hash output with zeros. A single distinct input can use the zero map. We will evaluate many such descriptions at once.

\textbf{Tries.} In slow indices store all binary prefixes with permanent pointers, counts, extremes, sorted leaf links and, as needed, ancestor arrays, first and latest arrival times, threshold crossing times and arrival lists. Segments of sizes \(1,2,4,\ldots\) with a direct directory give indexed lists. Insert along one path in polynomial steps in L. At the deepest match a missing next bit gives the two neighbors from one extreme and its link. A full match gives both. For variable-length names count all extensions including equality.

\textbf{Selection.} Start J nonnegative loads at zero. Each window removes a maximum and adds at most E in total. \hyperref[sec:work-serving-pressures]{Serving pressures} in units of E gives maximum \(O(E(1+\log J))\). During the window keep the selected item, adding at most another E before removal. For unit increases maintain a maximum at or above a threshold by direct size heads and doubly linked lists of items and nonempty sizes. Entry at threshold, creation of a successor size and removal all take bounded work.

At a trie node (an \textbf{anchor}) through \(2^z\) arrivals, promote distinct descendant names including possibly the anchor into a slow index. Suppose each costs at most \(2^{y/8}\) steps, \(10d\le y\le z=O(L)\). At each completed arrival we can ensure for every descendant count c \[
 c\ge2^y\ \Longrightarrow\ \text{name published}
       \ \Longrightarrow\ c\ge2^{y-1}.                         \tag{O1}
\] Every \(D=2^{\lfloor y/2\rfloor}\) local arrivals select a largest unpublished descendant at or above \(2^{y-1}\), if any. Stage its name and permanent pointers over the next D arrivals and publish at the end. Unpublished excess above threshold obeys selection with \(J=1+(1+W)2^z,\ E=(1+W)D\), since an idle window starts with zero excess. Hence maximum excess is \(O(E(1+\log J))=o(2^y)\) even in partial windows. Jobs need no changing counts and may stay pending. Updating the path and simulating boundedly many steps costs polynomial work in L per arrival with \(2^{O(z)}\) control words.

\unithead{ordered-o2-several-divisions-at-once}{O2. Several divisions at once}{O2. Several divisions at once}
Index an increasing grid of prefix depths, allowing a final empty sentinel. At a confirmed index a with pointer and population s, divide \([a,u]\), \(u>a\), into \(\min(h,u-a)\) nearly equal integer gaps, longer first. Take integers \(2\le h\le\sqrt d\), \(d\le t=O(L)\). For large fixed C put \[
 l=\lfloor\log s\rfloor,\qquad \beta=\lfloor\max(l,t)/(Ch)\rfloor,
 \qquad A=2^{\max(0,l-\beta)} .
\] At internal divisions mark descendants of population at least A, using current counts or, when \(l\ge t\), one snapshot fewer than \(2A\) local arrivals old. Let b be the deepest marked match (default a), p the next division including u. Then \[
                 p-b-1\le(u-a-1)/h.                            \tag{O2}
\] A present \(p<u\) has population below \(3A\), impossible for \(A=1\) since marks are then current. Thus its floor log drops by at least \(\beta-1\ge\max(l,t)/(3Ch)\), strictly decreasing \[
                 \lceil12Ch\log(1+l/t)\rceil .                 \tag{O3}
\] Indeed the unrounded decrease is at least \(12Ch(\beta-1)/(t+l)\).

There are at most \(h2^{1+\beta}\) marks by disjointness per depth. Inject them with depth tags into \(4\beta\) bits by O1 since \(\beta\gg\log d\). For each vector of hash outputs at the divisions store a deepest marked path agreeing as far as it goes, allowing the empty path. For the query vector this path reaches at least b. Its ancestors through b are marked by the common threshold and agree with the query by injectivity on marks. Comparing its representative string thus identifies b despite false hash matches deeper down. One ancestor access returns the pointer. This takes bounded steps. Enumerating vectors and scanning marks and their paths takes \(2^{O(h\beta)}\operatorname{poly}(L)\le
2^{\max(l,t)/8}\operatorname{poly}(L)\) steps and words given the marks, choosing C large.

\textbf{Computing the vector.} Place each prefix at its original positions, zero the rest, and append its depth at one fixed offset. Use this formatting also at construction. For each chunk pair in O1 the same raw query chunk and seed slice give all contributions by one lookup, including chunks beyond the query. Inside the table mask each prefix separately and add the tag bits within that chunk. Pack outputs at the corresponding offsets, of total width \(O(h\beta)=O(L)\). XOR across chunk pairs.

To see why no list of depths is needed, dividing length z into a gaps takes displacement \[
              i\lfloor z/a\rfloor+\min(i,z\bmod a)
\] after i gaps. Use just this grid rule for bit or symbol depths and again to subdivide the current grid interval, with the sentinel an endpoint only. The origins, lengths, gap counts, widths and chunk offsets need \(O(\log L)\) extra input bits. Undo the two subdivisions by quotients on each of the two constant gap lengths, longer gaps first. Thus after finding the first differing bit against the winning path, clamping to its actual extent and taking whole symbols, we find b in bounded time even for an empty winner.

\textbf{Live use.} On up to \(2^x\) names count extending names and support every interval of polynomially many prescribed grids. For \(l<t\) scan and rebuild each local arrival. Otherwise prepare from count \(jA\) over the next A arrivals for counts with this l in \([(j+1)A,(j+2)A)\). Skip empty ranges, so \(1\le j,\ jA<2^{l+1}\). Traverse only nodes qualifying at \(jA\), testing children by crossing times on the insertion clock. Later creations fail this test. The traversal costs \(2^{1+\beta}\operatorname{poly}(L)\) steps. Together with construction this fits \(A2^{O(t)}\) since \(\beta\le l/2\). Pointers still give live counts. Only polynomially many path nodes, grids and levels need work per arrival. This gives \(2^{O(t)}\) steps and \(2^{O(x+t)}\) words even keeping old jobs.

\unithead{ordered-o3-finding-a-supported-prefix}{O3. Finding a supported prefix}{O3. Finding a supported prefix}
On up to \(2^x\) distinct names put \(P=2^t,\ g=1+\lfloor x/t\rfloor\) for \(d\le t\le x=O(L)\). Maintain the real binary trie. Use the following device at any depth. A group supports a prefix there when a member extends it.

\textbf{Strings of hashes.} At insertion count m set \[
 e_\Delta=\Delta\max(0,\lfloor m/\Delta\rfloor-2),\qquad
 G_\Delta=(e_{P\Delta},e_\Delta],\qquad
 \Delta=1,P,\ldots,P^{g-1}.
\] Order by decreasing scale with oldest left endpoint zero. Take the newest at most two names as one further group tested directly. At a scale, generation \(z=\lfloor m/\Delta\rfloor\) serves one fixed group, empty for \(z\le2\). Otherwise it is known at \((z-2)\Delta\), with at most \(3P\Delta\) members. Prepare over the next \(\Delta\) ticks. Ignore generations starting service past capacity.

Use O1's short injection and exact inverse on each group's distinct participating prefixes, skipping shorter names. A symbol consists of a one, the \(x+1\)-bit generation and this hash (zero at empty groups). Each such prefix gives a string of symbols through its group, using the same prefix at every preceding hash, then zero padding. Use fixed symbol lengths and the one also at empty groups. Indeed the coexisting older generations stay fixed through service since their scales are multiples of \(\Delta\). Each such generation \(z'\) has its hash by \[
             (z'-1)\Delta'\le(z-2)\Delta
\] since \(\Delta'\ge2\Delta\), or uses an empty group.

Keep every string, even obsolete ones. Its last nonzero symbol identifies the group and prefix. Give it O1's static dictionary of \textbf{all} prefixes returned by the individual group inverses at its symbols, skipping misses, with permanent trie pointers. Through m names there are at most \(3gPm\) strings per depth even during preparation, since a scale has at most \(m/\Delta\) nonempty generations. Preparing one generation takes \(P\Delta\operatorname{poly}(L)\) steps including construction and inversion of hashes, hence \(2^{O(t)}\) steps per insertion across all scales and depths. Repack current descriptions and generation numbers per depth in \(O(gxJ(x))\) bits each tick.

A query prefix uses current symbols. If supported by a scale group i, some stored string agrees through i. \textbf{Every} such string agreeing through i contains the prefix in its dictionary by agreement of generation and hash. Any confirmed prefix is still present, by persistence.

\textbf{Computing the string.} Give every scale a field of length \[
       \lambda=C' x(1+\lceil\log^+(L/x)\rceil)
\] for seeds, generation and selectors, with a common constant \(C'\). We use the string when \(g\lambda=O(L)\). If \(\lambda>b_*\) then \(x=\Omega(L)\) since \(v(1+\log(1/v))\to0\) at zero. There are boundedly many groups, fold positions and rounds. Evaluate separately by O1.

Otherwise extract consecutive batches of \(\lfloor b_*/\lambda\rfloor\) fields with a possibly shorter last batch. Their number is \(O(1+g\lambda/b_*)\). For each batch and each original input chunk look up the batch descriptions and the chunk with short geometric data. The table zeroes all other inputs and runs every fold of the batch. At fixed seeds each round is linear over the binary field. XOR thus gives all the hashes even across unaligned chunks. Supply marker and generation just in the contribution of chunk zero. For the support tests take actual bits of the specified prefix without a length tag. Only an equality test on whole variable-length names adds length before padding and hashing.

\textbf{Bounds on groups.} For \(gxJ(x)=O(L)\), use direct arrays for each depth indexed by initial segments of symbols. When storing a string, register it at each prefix through its group if still empty. This takes \(2^{O(gx)}\) words including all checked defaults and O2, with the same insertion time.

In bounded steps test one scale group by its inverse (a point test). At a cut after i, check the newest names first. Look up the query through i. A missing entry confines support to groups before i. On a hit test the registered dictionary. Either confirm or confine support to groups after i. Thus a cut confirms or gives a side containing all support, either side valid for empty support. Confirmations give trie pointers, so the two extreme supporting groups follow from first and latest arrivals. For ordinal i, \(i\le e_\Delta\) exactly when \(m-i\ge2\Delta+(m\bmod\Delta)\). Lag below two uses the newest names. Otherwise try the largest power of P through \((m-i)/2\) and if necessary its predecessor. No larger scale can pass, the predecessor has \(3\Delta\le m-i\) and scale one passes. Take logarithms rounded down by bit lengths and integer division by t.

\textbf{Grid.} On variable-length names find the deepest supported position of a grid of G samples, first confirmed, followed by an empty sentinel. For any O2 fanout the cost is \[
 O(1+\log T+h(1+\log(x/t))+\log_h G),\qquad
 T=2+\lfloor x/t\rfloor .                                     \tag{O4}
\] We pay for narrowing the group range across the entire search.

A bound at a position is an interval containing all supporting groups. Give length m rank \(1+\lceil\log m\rceil\), empty rank zero. Narrow by a halving cut or a singleton point. Unless confirmed, rank drops by at least one. A bound I at u can transfer to an earlier p by cutting at p on both sides of I where applicable. Either confirm p, obtain bound I there, or prove u empty since support at p is confined outside I and contains that at u.

Keep a confirmation a and an empty endpoint U above it, initially the first sample and sentinel. Use just \textbf{one} working endpoint \(a<u\le U\), carrying a bound if \(u<U\). Its rank must then be below r, the rank of the true group interval at a. Start at \(u=U\) and return there whenever an advance drops r to or below the bound rank. Both r and (O3) are nonincreasing.

Stop at \(a=U-1\). Otherwise run O2 up to u, advance to b and restart if r drops. At unchanged rank do the following.

\begin{itemize}
\item
If \(p=U\) keep U. Otherwise bound p by b's true interval if \(u=U\), or transfer u's bound to p, using it directly for \(p=u\).

\item
Narrow a supplied bound once. On confirmation advance to p. This drops r for \(p=u\), or (O3) from before O2 for \(p<u\). On proving u or p empty set both u and U there. Otherwise use p with the narrower bound as u.

\end{itemize}
Each replacement by a bounded u strictly lowers the bound rank, starting below r. Thus all replacements since last leaving U can be paid by the intervening drop of r if we return by that rule. If we establish emptiness instead, each replacement has divided the working gap \(u-a-1\) by at least h by (O2). Advances only shrink it. Directly keeping U or proving p empty also gains a division. The permanent gap never increases, so positive gaps pay for at most \(\log_h G\) divisions. A final zero gap costs at most \(O(1+\log T)\) further replacements. This proves (O4).

\unithead{ordered-o4-polynomial-space-in-the-local-capacity}{O4. Polynomial space in the local capacity}{O4. Polynomial space in the local capacity}
For \(C_4d=T_*\le X\le L\) use \(2^{C_sX}\) words for a slow index of capacity \(2^X\), with \(O(d)\) search and polynomial steps in L per startup or insertion. Put \(I=\lfloor\log(X/T_*)\rfloor\le d\) and \(Y_r=\lfloor X/2^r\rfloor,\ s_r=2^{Y_r}\) through I. Use the same promotion on bits for order and on larger symbols for equality.

\smallhead{ordered-promotion}{Promotion}
Take a terminal \(f\le I\). Maintain a real trie with O1's path data, symbol width \(O(X)\), total width \(O(L)\) and checked direct child arrays. At each anchor through \(s_r\) arrivals for \(r\le f\), put \[
 k=k(r)=\min(f,r+\max(1,\lfloor(r+1)/4\rfloor)),
 \qquad x=Y_r,\quad t=\lfloor Y_k/B\rfloor .
\] Use O3 on bits, sampling grids of symbol depths.

\begin{itemize}
\item
For \(r<f\) promote real prefixes by (O1) with \((z,y)=(Y_r,Y_k)\). At most \((1+W)2^{x+1-y}\le 2^x\) names qualify, counting disjointly per depth.

\item
At \(r=f\) enter actual arrivals directly.

\end{itemize}
A mark means a supported prefix. Count at least \(s_k\) ensures a mark. A mark implies count at least \(s_k/2\), except at the terminal where it means presence exactly. From a marked anchor (O4) finds the deepest mark and real pointer, taking a witness's ancestor.

Choose B large after O2--3's step exponents and \(C_4\ge10B\). Thus \(t\ge d\) and O3 entries cost \(2^{O(t)}\le 2^{Y_k/8}\) steps each. Direct arrays and packed descriptions fit since \(k\le5r/4+1\), \(J(x)\le2+r+\log(L/X)\) and \[
 \frac{x^2}t=O(X2^{k-2r})=O(X),\qquad
 \frac{x^2 J(x)}t=O(L).
\]

\smallhead{ordered-equality}{Equality}
In the ordered bit trie for \(r<f\), also promote by (O1) with \(y=Y_f\) into a separate equality index. Use \(x=Y_r\) but \(t=\lfloor Y_f/B\rfloor,\ g=1+\lfloor x/t\rfloor\). Include length in fixed-width names.

\begin{itemize}
\item
If \(L\le g^2x\), use x-bit symbols with final padding. Test full agreement.

\item
Else use O3's strings at full length, checking the newest names directly. The descriptions fit since \(gxJ(x)=O(gx\sqrt{L/x})=O(L)\). Test the dictionary of any longest match in initial symbols if one exists. Support in group i forces agreement through i by O3, so no direct arrays are needed here.

\end{itemize}
Both types have \(O(g^2)\) symbols of fixed \(O(x)\) bits and \(O(L)\) bits overall. Even counting obsolete strings, by O3 their number is at most \(3g2^t(1+W)2^{x+1-Y_f}\le s_r\) since \(g=O(L)\) and \(Y_f-t\ge5d\).

Use the same promotion from r through f on this trie of strings. Start at its root if nonempty. Search all remaining symbol depths with \(h=2\). Before f skip this if count is at most \(s_k\), else take the child following the last mark, with count below \(s_k\). Continue at k. At f the search is exact. Return any extending string there or on earlier absence or full depth.

By (O4) each step costs \(O(f)\) steps since \(\log g=O(f)\) and local log capacity ratios are \(O(f)\). There are \(O(1+\log((f+1)/(r+1)))\) steps by growth of \(r+1\) by at least \(9/8\) except at the last.

Only path anchors tick. Ordinary promotions take polynomial work in L per arrival. Including terminal entries costs \(2^{O(t)}\) steps per string. Schedule \(2^t\Delta\operatorname{poly}(L)\) tasks per O3 generation over its \(\Delta\) ticks, serializing even across scales. This keeps \(2^{O(t)}\) steps per name, publishable upon completion of a suspended tick. Choose B large enough also for this to fit \(2^{Y_f/8}\). The loop degrees before choosing B are fixed. An equality stream only makes strings at \textbf{one} encoded depth and there is no recursive equality index within it.

\smallhead{ordered-bands}{Bands}
Group \(0\le r<I\) into bands \([i,f)\) by the power of two j with \(j\le1+\lfloor\log(d/(r+1))\rfloor<2j\). Within a band put \[
 \begin{aligned}
 h&=2^{\max(1,\lfloor j/4\rfloor)},\qquad K=jhf,\\
 f&\le2d/2^j,\qquad i+1>d/4^j,\qquad f/(i+1)\le2^{j+1}.
 \end{aligned}
\] Thus \(\log h=\Theta(j),\ 2\le h\le\sqrt d\).

In the real bit trie, at each anchor through \(s_r\) arrivals maintain both schedules below independently.

\begin{itemize}
\item
Use the promotion at r with this f. In this trie only I serves as terminal. From anchor depth a to any deeper u take \(G=\min(u-a,h^K)\) nearly equal gaps, longer first. Sample the left endpoints. From a marked anchor (O4) takes \(O(hf+K)=O(K)\) steps for the last mark, since \(\log(x/t)=O(f)\).

\item
The equality index takes \(O(jf)=O(K)\) steps to test whether a specified prefix has count above \(s_f\), by reading the real count on a hit. A miss implies count below \(s_f\).

\end{itemize}
Write \(c_a\) for the real query count at depth a, zero at \(W+1\). Start at the nonempty root. Enter each band with \(c_a\le s_i\), set \(u=W+1\) and continue while \(c_u\le s_f<c_a\). At adjacency test the child, finishing the search if absent or at full depth, otherwise advancing and completing this band.

Else take the largest r with \(c_a\le s_r\) in the band. Use \(2^r\lceil\log c_a\rceil\le X\) to do this by bit lengths and a quotient, taking the last r for one. The powers \(h^K\) have \(O(d)\) bits. Then \(c_a>s_{r+1}\), so a is marked. For deepest marked b and next division p (possibly u), \(c_p\le s_{k(r)}\). If \(c_b\le s_{k(r)}\) advance to b. Else if \(p<u\) and the second test gives \(c_p>s_f\), advance to p. Either advance keeps u and finishes the band or reaches at least \(k(r)\), growing \(r+1\) by a factor at least \(9/8\). Otherwise set \(a=b,\ u=p\), dividing interior length by at least \(h^K\) or reaching zero.

By \(f/(i+1)\le2^{j+1}\) there are \(O(j)\) advances. Interior length never increases so there are \(O(1+d/(K\log h))\) contractions. The cost per band is \[
 O(jK+d/\log h)=O(j^2d2^{-3j/4}+d/j)=O(d/j).
\] Sum over dyadic j. Finish from count at most \(s_I\) by the terminal search at I on all depths with \(h=2\), in \(O(d)\) steps. Its entries cost polynomial work since \(Y_I<2T_*\). There are \(2^{O(X)}\) real prefixes over all outer instances, with polynomially many indices each. Each equality index itself uses at most \(2^{O(X)}\) such prefixes with only \(2^{O(X)}\) words per promotion, including old jobs. Choose \(C_s\) last. This proves O4.

\unithead{ordered-o5-approaching-linear-space}{O5. Approaching linear space}{O5. Approaching linear space}
Build a slow index for capacity \(M=2^X,\ X\le L\), using \(M\operatorname{poly}(L)\) words and \(\operatorname{poly}(L)\) steps per startup or insertion. We give it a allowance \(2^{X+q}\), initially \(q=C_5d\) for a sufficiently large fixed integer \(C_5\). All calls have \(q\ge C_5d\). Stop at \(q\ge C_s X\) using O4 with \(\max(X,T_*)\) in place of X, possible for large \(C_5\).

\textbf{Schedules.} Otherwise use the permanent trie. Take \(z_0=\lfloor q/(8C_s)\rfloor\) and \(z_{i+1}=\lceil(1+\rho)z_i\rceil\) while at most X, \(\rho=1/(100C_s)\). This gives \(D=O(d)\) scales. At every prefix, for its first \(2^{z_0+1}\) arrivals use O4 with that cap. This fits since there are at most \(1+WM\) prefixes and \(C_s(z_0+1)\le q/4\), taking \(C_5\) large enough that \(z_0\ge T_*\).

For each \(z=z_i\) put \(A=2^z,\ H=M/A\). Snapshot the trie every H local arrivals from zero. Call the root and all prefixes of count above A \textbf{heavy} in that snapshot. For snapshot count s serve its O1 dictionary with permanent pointers at counts in \([s+H,s+2H)\), using just the root below H. Build over the H arrivals after s by traversing the heavy trie with crossing times. It has at most \(1+WH\) nodes so polynomially many steps per arrival suffice. Alternate two slots.

During both preparation and service, for each prefix light at the snapshot start one recursive index when its live count reaches \(3A/2\). Identify light prefixes on the path by the crossing times, including prefixes absent at the snapshot. This applies also to the initial root-only snapshot used immediately. Use \(q'=q+\lfloor z/2\rfloor\). Reserve its entire capacity \(2^{X'}=\min(M,2^{z_{i+1}+1})\), taking M at the last scale. Tag its pointer by snapshot to ignore expired indices.

Over the next \(A/2\) arrivals there, copy four originals in order per arrival from the permanent list. The jth batch exists since \(4j\le3A/2+j\). Thereafter copy once per arrival, stopping at capacity even during catch-up. Thus from count \(2A\) through capacity the copy is complete.

Each start took at least \(A/2\) prefix arrivals since the snapshot, so a slot has \(O(WH/A)\) starts. Since \(X'\le(1+\rho)z+2\), these cost \(O(WM2^{q-(1/2-\rho)z})\) words in total. Summing over the scales fits the allowance since \(z\ge z_0\), including the permanent trie and snapshot tables, for \(C_5\) large.

\textbf{Search.} Each snapshot matches an initial interval of query depths. Keep the deepest confirmed depth a, initially the root, and an upper bound per snapshot, initially W. For each \(j>a\) let \(c_j\) count bounds at least j. Give it weight \(2^{c_j}-1\).

While weight remains, test the first depth through which at least half the weight lies, in a snapshot with largest bound. On a hit advance a there, keeping the pointer. This removes at least half the weight. On a miss reduce that bound to just below the tested depth. From this depth onwards each positive weight drops by at least half, losing at least a quarter of the total. The initial total is below \(W2^D\). The bounds, a and the snapshot selectors fit \(O(d^2)\) bits together. A table on them gives a median and largest selector and implements each hit or miss transition. Include the active scale list by its public shape and count. The weights for enumeration have \(O(d)\) bits, and the test itself uses one O1 lookup. Thus \(O(d)\) steps find the deepest union match.

Take the next real child in the permanent trie, finishing on absence. It is light at every serving snapshot. If its live count is at most \(2^{z_0+1}\), use its O4 index. Else choose the largest i with count above \(2^{z_i+1}\). Its copy is complete. A single descent and the real links give both neighbors. Keep original references in the copies.

\textbf{Depth.} Every recursive capacity \(2^{X'}\) satisfies \(X'\le(1+\rho)z+2\). For \(X'>0\) \[
 \frac{q'}{X'}\ge
 \frac{q/X+1/2-1/z}{1+\rho+2/z}\ge q/X+1/3
\] by \(q/X<C_s\) and large \(z_0\). This gives constant depth. All exponents are \(O(L)\).

Only path prefixes need work. Each startup or insertion takes polynomially many local steps and polynomially many recursive calls. Their combination is still polynomial in L. Address direct subranges by cursors with explicit headers or checked defaults. Reuse whole expired slots. Search costs \(O(d)\) since it enters only one child per level. This proves the stated bounds.

\unithead{ordered-o6-individual-bounds}{O6. Individual bounds}{O6. Individual bounds}
Use the \hyperref[sec:generations-cutting-an-interval]{interval cut} on blocks of this index, with only insertions as hits. At the end of movement keep the cut fixed until publication. Route equality right. An insertion cannot change the cut.

\textbf{Pacing the starts.} Use \(A=2^{Ed}\) for a large fixed integer E. Start with one block. Index each new start with a permanent handle by O5 at \(X=\lceil\log(2+\lceil2N/A\rceil)\rceil\). An inclusive predecessor selects the block in \(O(d)\), using the initial one by default. O5 costs \(o(N)\) words and \(o(\sqrt A)\) steps per insertion.

Every \(D=2^{\lfloor Ed/2\rfloor}\) insertions select a largest block of size at least \(17A/8\), if any. It has finished moving and its cut is fixed since we only insert. Stage its right start and handle in O5 over the next D insertions as in O1, keeping both sides live outside the job. Publish together at window end. This job takes bounded steps per insertion including slot reuse.

O1 selection with \(J=4N+4\) bounds excess over \(17A/8\) by \(O(DL)=o(A)\) even inside windows. Thus neither side reaches \(5A/4\) before publication and both restart below threshold. The argument holds up to a first violation, ruling one out. The number of split starts is at most \(2N/A\). All jobs and direct size heads fit \(O(N)\) words.

\textbf{Records.} Within each side use the \hyperref[sec:long-searching-and-renaming]{balanced search tree} on permanent handles with global sorted links, moving only references. Search the appropriate side with comparisons and keep both candidate neighbors on descent. For a nonempty tree recover a missing answer by one global link at that extreme, allowing null. Route left while the new right is empty. On equality give both answers. No publication or link change occurs in a query. These trees have height \(O(d)\) and take linear space by recycling nodes. Keep one descriptor for the initial empty block.

Charge O5 startup in the first staged job. Until it commits the separator index is empty. Choose E after the polynomial degree in O5, so its startup fits that job too. Use only the actually allocated ranges, all within \(O(N)\) words. O1 defaults, counters and flags start the empty structure and forget even unfinished work on reset in bounded time. This proves Theorem O. \(\square\)

\subsection{Searching and replacing wide blocks}\label{ch:generations}
We use the \hyperref[ch:ordered]{ordered index} only on starts of intervals. All its keys are permanent until a complete reset. In particular a deletion of a dictionary item never deletes an index key.

\unithead{generations-searching-with-no-value}{Searching with no value}{Searching with no value}
Store a real pair \((u,v)\) by the coordinate \(y=uV+v\), \(i=\lfloor y/D\rfloor\). Use \hyperref[sec:geometry-local-problem]{the wide D}. Then \(D\ge V\) and \(i<n\). Use the full m units of the domain containing unit i, with local coordinates measured from its beginning. The \textbf{outer name}, used also for boundaries, is the ordered pair \((i,u)\). These names are distinct on live items and their order equals the order of y there. They have \(O_a(L_{\rm g})\) bits even with unused endpoints. A fence remains a valid cut after deletion of the item that gave its name.

A query for u tries all units from \(\lfloor uV/D\rfloor\) to \(\lfloor((u+1)V-1)/D\rfloor\), at most two. Route each corresponding name to its only candidate block, if any, as below. Use the \hyperref[sec:geometry-one-reference-distribution]{true unit boundaries} to find the leaf. In a \hyperref[ch:vectors]{short vector} scan the decoded actual list. In a \hyperref[ch:long]{long one} use the group minima under the same comparison, then one group scan. Each minimum uses its first fixed parts and bounded work. Restore the actual coordinate including the domain and leaf offsets. Compare \((\lfloor y/D\rfloor,\lfloor y/V\rfloor)\) with the requested name and return the remainder modulo V on equality. If no test succeeds, return absence. All comparisons use boundedly many limbs. A unit alone is never a positive test.

Insertion has y already. Delete by first finding the true coordinate. For an overwrite use deletion and then insertion, counting both as edits even across an epoch boundary. The new name may lie on the other side of a frontier. This is legal even at full capacity. At a private transfer save the item and delete it before reinserting, using its full coordinate. The total load is at most n at every \hyperref[ch:motion]{block transaction}.

\unithead{generations-cutting-an-interval}{Cutting an interval}{Cutting an interval}
We give the rule also for a general parameter A divisible by eight. On reaching \(2A\) items in an interval, open an empty right side next to its current left side. On the next \(A/8\) ordinary insertions or deletions in the interval, perform the requested edit and then move eight successive left maxima to the right. These transfers have no independent effect on the cut schedule. The current right minimum determines the cut, with equality right. Route left when the right is empty. Even if the edit removed the previous minimum, the last of the transferred maxima is the new right minimum. The total load stays below \(3A\) and even after the last transfer the left keeps at least \(2A-A-A/8=7A/8\). Now both sizes are in \([7A/8,9A/8]\). The cut is strictly interior. A split in an interval beginning empty or with at most \(5A/4\) items can thus be charged to at least \(3A/4\) \textbf{distinct} preceding ordinary insertions there since the interval started or last split. Across restarts the charges are disjoint.

\unithead{generations-intervals-and-bindings}{Intervals and bindings}{Intervals and bindings}
Use \(A=K\) and \hyperref[ch:outside]{the permanent blocks}. Each of two generations uses an index of capacity \(4F\) where \(F=\lceil n/m\rceil\). Its size is between \(\sqrt n\) and \(O(n)\) by the choice of \(J_{\rm g}\). Use the inclusive predecessor, checking the domain. At first insertion into a missing domain b create its base start \((bm,0)\). Keep every start including an empty interval's, with an immutable reference to a mutable descriptor. Link starts in order with both neighbors from the index.

Bind an empty block when needed and detach on emptying an ordinary interval. A split uses one extra binding. At completion publish the right minimum as a permanent new start and keep the old handle on the left. No other start was interior. An unfinished split may persist even across the change from new to old generation. Use the actual extremum procedure, or the last transferred name during the split for routing. Keep a counter of as yet unassigned block numbers and a stack of returned numbers. Each binding begins with its peak at zero. Keep the actual peak and all local data through any split on the same block. There is no rebind merely because a start changes. Unbound blocks keep their storage roles in the global match.

\unithead{generations-advancing-a-prefix}{Advancing a prefix}{Advancing a prefix}
Use epochs of n public size edits, counting an overwrite as above. The preceding epoch's new generation becomes old. The first old generation is empty. The new one begins empty. Maintain a prefix of the outer name order owned by the new generation. All greater names are old. Initially start the old cursor at the first old interval with frontier just before its start, or give everything to the new generation in the absence of a cursor. Use explicit lower and upper sentinels. Route public edits and lookups by this rule. A lookup advances nothing.

After each size edit take four steps or stop upon exhausting the cursor.

\begin{itemize}
\item
For an empty cursor interval, pass to the next start and advance the frontier to just before it, finishing on no successor.

\item
Otherwise move its minimum to the new generation by deleting, advancing through the moved name and inserting. Both hits invoke the ordinary split rule. Keep the cursor on the same left handle even if its deletion completed a split.

\end{itemize}
An old insertion must be beyond the frontier. It cannot reuse a skipped interval. A missing domain in the old part cannot start before the cursor, since the current domain already has a base. A new old cut comes from a remaining key, so a split finishing on a migration deletion puts the new start strictly after the moved minimum. Thus the prefix advances without ever passing a still-present old item.

Through any attempted epoch prefix a generation has received at most \(n+4n+n=6n\) ordinary insertions in its life, counting migration arrivals. Hence at most \(8n/K\) split starts. It has at most \(F+8n/K<\min(n,4F)\) starts in the index, including kept empty intervals. At most \(2n\) old items can require transfer during the epoch, including arrivals. Each skip passes a distinct old start. Fewer than \(3n\) steps suffice, so the old generation finishes with no bindings. Reset its index, counters and slice allocator and interchange generation roles in bounded work. Including at most K private arrivals per split gives the promised \(14n\) insertions.

Only one domain can have items on both sides of the frontier. Count one binding per occupied generation-domain and one more per split start, even for a needed empty right side. Empty unsplit intervals need no binding. Thus \(F+1+16n/K\) suffice, leaving space in \(N_0\) even on taking another block. The two ordered indices, links, bindings, controls and their workspace cost \(O(F L_{\rm g})\) bits. The outer match is charged separately. Use bounded initialization on arbitrary old contents by counters and checked defaults. Every public operation takes a bounded number of actual block and ordered index calls, including extrema and maintenance, thus \(O(k)\) work since \(\log L_{\rm g}\le H\).

\subsection{Completion of the local representation theorem}
For the single block, the return procedure of Section~\ref{ch:return} supplies the elementary calls, and Section~\ref{ch:cost} bounds their price and work. For multiple blocks the interval search and replacement procedure above supplies the calls instead. The count of blocks in Section~\ref{ch:outside} is exactly the count charged in Section~\ref{ch:cost}, including blocks that can lend storage while unbound. The bound on work applies at each migration step. This proves both assertions of Theorem~\ref{localrep} and completes the construction used in Theorems~\ref{det}--\ref{deadline}. \(\square\)

\clearpage
\startsec{Related Work}{Related work}
\subsection{Deterministic dynamic dictionaries}

For a fixed set, \href{https://www.cs.umd.edu/~gasarch/BLOGPAPERS/FKS.pdf}{Fredman, Komlós, and Szemerédi}~\cite{r5} showed that linear space suffices for constant worst-case membership queries. The cost of finding such a representation is a separate question. \href{https://www.rasmuspagh.net/papers/det-jour.pdf\#page=4}{Hagerup, Miltersen, and Pagh (Theorems 1.1 and 1.2)}~\cite{r2} gave a weakly nonuniform deterministic construction in \(O(n \log n)\) time on the word RAM. Their dynamic result also permits constant lookup time, at the price of polynomial insertion time. Our deterministic query lower bound applies even if updates are allowed polylogarithmic amortized time. This restriction on updates is essential to the comparison.

Early lower bounds captured the cost of reorganizing particular representations. \href{https://www.cs.umd.edu/~gasarch/BLOGPAPERS/DynPerfHash.pdf\#page=14}{Dietzfelbinger et al.}~\cite{r6} studied deterministic hashing schemes. In the tree game of \href{https://epubs.siam.org/doi/10.1137/0219062}{Mehlhorn, Näher, and Rauch}~\cite{r7}, inserting a leaf costs its depth and replacing a subtree costs its size. The optimal total cost over \(n\) rounds is \(\Theta(n \log \log n)\). The rules specify which reorganizations are possible and what they cost, so this bound alone cannot rule out a faster dictionary with a different representation.

For general dictionaries, an important upper bound came from a stronger problem. The exponential search trees of \href{https://arxiv.org/pdf/cs/0210006\#page=5}{Andersson and Thorup}~\cite{r4} maintain an ordered set in linear space. A predecessor query suffices for membership, so their bounds apply to dictionaries as well. For polynomial universes, the resulting deterministic worst-case bound is \(O((\log \log n)^2 / \log \log \log n)\). A lower bound for predecessor search alone would leave open the possibility of constant-time membership.

In their proof for unrestricted dictionaries, \href{https://arxiv.org/pdf/2612.15100\#page=6}{Yingchareonthawornchai and Zuzic (§1.4)}~\cite{r9} trace the induction to Sundar’s work on multilevel hashing. Their \href{https://arxiv.org/pdf/2612.15100\#page=2}{Theorem 1.1}~\cite{r9} forces \(\Omega(\log \log \log n)\) amortized time using insertions and membership queries alone. The stronger lower bound of \href{https://arxiv.org/pdf/2612.29784\#page=69}{Hu et al. (Theorem B.1)}~\cite{r10} allows even lookups that modify the dictionary. Their \href{https://arxiv.org/pdf/2612.29784\#page=4}{balanced upper bound}~\cite{r10} supports predecessor and successor queries as well, including when \href{https://arxiv.org/pdf/2612.29784\#page=67}{deletions are allowed}~\cite{r10}. We match their membership lower bound for dictionary operations without requiring predecessor or successor queries.

\subsection{Space guarantees for succinct dictionaries}

\textbf{Which sets must the representation encode?} For a fixed set of \(n\) keys from a polynomial-size universe, \href{https://www.rasmuspagh.net/papers/dict-jour.pdf}{Pagh}~\cite{r11} achieved constant worst-case membership time with \(o(n)\) bits beyond the information minimum. In the dynamic setting, \href{https://link.springer.com/chapter/10.1007/3-540-45061-0\_30}{Raman and Rao}~\cite{r12} measure space against the number of sets of the current size. Their Theorem 1 gives \(O(n \log \log n)\) extra bits for \(n\) keys and logarithmic words, with constant worst-case membership time and constant expected amortized insertion time. Our reference point \(B\) counts all maps of size at most \(n\), and the same capacity bound applies throughout an execution.

\textbf{How large is the additive overhead?} \href{https://arxiv.org/pdf/0912.5424\#page=17}{Arbitman, Naor, and Segev (Theorem 5.1)}~\cite{r14} give a vanishing relative overhead and constant-time operations with high probability over polynomial-length sequences. For polynomial universes, \href{https://arxiv.org/pdf/2109.04548\#page=31}{Iceberg hashing (§7)}~\cite{r15} uses quotienting to achieve \(O(n \log \log n)\) extra bits. When the information minimum is \(\Theta(n \log n)\), even this additive term is consistent with a space ratio tending to one. A bound on that ratio alone cannot distinguish linear from sublinear redundancy.

\textbf{How large is the universe?} The dynamically resizable dictionary of \href{https://arxiv.org/pdf/2111.00602\#page=36}{Bender et al. (Theorem 21)}~\cite{r16} measures space as a function of the current number of keys. Their \href{https://arxiv.org/pdf/2111.00602\#page=40}{Theorem 25}~\cite{r16} gives a fixed-capacity dictionary with sublinear redundancy and constant-time operations with high probability for certain smaller universes. In those cases the key length exceeds \(\log n\) by only a sublogarithmic term. The comparison in §1.2 concerns \(U\ge n^{1+\sigma}\) for fixed \(\sigma>0\).

\textbf{Which operations must be fast?} The lower bounds of \href{https://arxiv.org/pdf/2306.02253\#page=2}{Li et al. (FOCS 2023, Theorems 1.1 and 1.2)}~\cite{r17} apply to a common time bound for insertions, deletions, and queries. Their \href{https://arxiv.org/pdf/2310.20536\#page=2}{SODA 2024 construction (Theorem 1.1)}~\cite{r18} also gives constant expected query time over its redundancy range. Matching the common time bound for smaller \(R\) does not require constant-time queries.

\clearpage
\subsection{From expected time to rare failures}

In \href{https://www.sciencedirect.com/science/article/pii/0022000079900448}{universal hashing}~\cite{r1}, the random choice of the hash function gives a bound in expectation for each fixed input sequence. \href{https://www.cs.umd.edu/~gasarch/BLOGPAPERS/DynPerfHash.pdf}{Dynamic perfect hashing}~\cite{r6} and \href{https://courses.cs.umbc.edu/undergraduate/341/spring08/projects/proj4/pagh01cuckoo.pdf\#page=2}{cuckoo hashing}~\cite{r3} give worst-case constant lookup time and expected amortized constant update time. An individual insertion can still be expensive. One way to control this cost is to distribute the work of an insertion over later operations.

\href{https://soltenborn.de/LocalAlgoPapers/DynamicHashingInRealTime.pdf\#page=2}{Dietzfelbinger and Meyer auf der Heide (Theorem 1)}~\cite{r19} gave a linear-space dictionary with worst-case constant lookup time and an inverse-polynomial bound on the probability of any slow update during a sequence of \(n/2\) instructions for a dictionary of size \(n\). In \href{https://arxiv.org/pdf/0903.0391\#page=10}{de-amortized cuckoo hashing (Theorem 3.1)}~\cite{r20}, the parameters can be chosen for any prescribed polynomial horizon so that, with high probability over initialization, every operation up to that horizon takes constant time.

A separate question is how small the failure probability can be. \href{https://people.cs.georgetown.edu/jthaler/paperFull.pdf\#page=6}{Goodrich et al. (Theorem 3)}~\cite{r21} obtained superpolynomially small failure probability for constant-time operations assuming sufficiently independent hash functions with constant evaluation time and sublinear storage. \href{https://arxiv.org/pdf/2209.06038\#page=13}{Kuszmaul (Corollary 8)}~\cite{r22} obtained exponentially small failure probability in a fractional power of \(n\) using \(O(n)\) random bits and \(O(n \log n / \log \log n)\) bits of additive space overhead. In \href{https://arxiv.org/pdf/2209.06038\#page=2}{his formulation}~\cite{r22}, failure means that a specified operation exceeds its time bound.

\textbf{What counts as failure?} \href{https://arxiv.org/pdf/2111.00602\#page=8}{Bender et al.}~\cite{r16} allow a rare rebuild with fresh randomness that preserves correctness but may exceed the time or space bound. In §1.4 a crash ends the execution, and the attempted update still counts toward the time bound. A guarantee for a fixed sequence, a bound on the probability of a slow operation, and a bound on the probability of a crash conditional on reaching an update therefore require separate comparisons.

\subsection{Additional requirements on dictionaries}

\href{https://arxiv.org/pdf/cs/0512081\#page=3}{Demaine et al. (Theorem 4)}~\cite{r13} studied membership together with perfect hashing, where the hashcode assigned to a key must stay fixed while the key is present. Their bounds depend on the number of available hashcodes. Strong history independence imposes a different constraint on the distribution of representations of a given set. \href{https://arxiv.org/pdf/2310.20536\#page=3}{Li et al. (SODA 2024, Theorem 1.2)}~\cite{r18} give a separate optimal tradeoff for that problem over their stated redundancy range. Neither restriction is needed for the lower bounds here. Even when the dictionary can freely reorganize its representation, low redundancy alone suffices to eliminate the asymptotic advantage of randomization in the common time bound. The lookup comparison in Section~\ref{s:5} gives a different answer at \(R=n/\log n\).

\appendix

\clearpage
\startsec{The Replacement Experiment and Read Elimination}{Lower-bound experiments}
Section~\ref{ch:replacements} gives a single encoding argument for both uninterrupted and stopped executions. Its last estimate permits conditioning on any event that implies completion. Section~\ref{ch:survival} applies it when the exponent of the crash probability varies. In the appendices A denotes unconditional risk and B denotes conditional risk. Section~\ref{ch:determinism} proves Lemma~\ref{lem:read} by a separate deterministic experiment.
\subsection{What a replacement reveals}\label{ch:replacements}
We prove a common lower bound in a stronger model. Keep the physical memory, including the actual last fragment. Allow free computation, unbounded temporary storage and free access to all independent random objects and streams. Only reads and writes of aligned instance words cost probes. No private state survives a return. One RAM instruction needs boundedly many probes. Even a lookup may write, but the positive lookup in each replacement is a real, charged call.

A constant common rate is necessary. After a successful insertion ask for that key arbitrarily many times. Without a probe a hit would also be reported at empty with the same external choices. There is no free clock. Since the insertion can succeed with positive probability, this also tests expected total work against the mean attempted count.

\unithead{replacements-the-experiment}{The experiment}{The experiment}
Suppose \(n<U,\ U,V\le n^a,\ w\ge\log\max(U,V)\) and \(1\le R\le cn\) for any fixed \(c\ge1\). Put \[
 L=\log n,\qquad s=U-n,\qquad N=\min(n,s),
 \qquad H=\binom Un V^n .
\] Assume \(s\ge4L,\ s^2V\ge Un^{1+\sigma}\) for fixed \(\sigma>0\). Write \[
 \Phi(M,K)=\log^+(M/K)+
    (\log^*n-\log^*\max(1,K/M))_+ .
\] Under \hyperref[ch:main]{the twelve guarantees}, with fixed \(\gamma>1\) in the stopped cases, every common rate is \[
           \Omega_{a,\sigma}(1+(L/w)\Phi(N,R)).              \tag{1}
\] The proof will also allow \hyperref[ch:survival]{other exponents}.

Fill from empty in increasing key order with a uniform full map. Use any positive number of batches, each of M steps, for M any power of two in \([L,N/2]\). In each batch permute the current keys uniformly. Choose M distinct fresh keys in uniform order from the complement, with independent uniform values. In step i look up the ith old key, delete it by key and insert the ith fresh pair. The entire list is prescribed before the algorithm's choices. The \(n+M\) positions in one batch are a uniform ordered sample with independent values, by induction. Every step boundary has a uniform prescribed full map, even when the law among survivors is different.

Let \(\mathcal E\) be \textbf{any} event of probability \(p>0\) implying success through this prefix. Define \[
       r=B+R-\log H\in[R,R+2),\qquad K=r+\log(1/p).
\] The range of r follows because descending terms of the capacity sum have successive ratio at most \(n/((s+1)V)\le n^{-\sigma}\). The cost of restricting to \(\mathcal E\) will enter just once in each argument through K.

Fix arbitrary old bits. Couple all histories using the same public objects and one independent stream per call position. Fix the choices. At any boundary, successful images of different maps are disjoint. Try the next lookup on copies using a common next stream. Refusal is impossible on a query. Thus for a uniform full map F the number \(\nu(F)\) of possible successful images there satisfies \(\mathbb E\nu(F)\le2^r\). Count all legal surviving histories when defining these images. No test for past survival from the image is needed.

\unithead{replacements-prediction-and-an-encoding}{Prediction and an encoding}{Prediction and an encoding}
Fix a dyadic \(\beta>0\) with \(64\beta\le\min(1,\sigma)\) and \(2a\beta\le\sigma/4\). Consider a window of d rows of m steps each, d and m powers of two, with \[
 m\ge4,\quad 16/\beta\le\log d,\quad d\le L,\quad dm\le M,
 \qquad K\le\min(\beta m L,\ \beta dm\log d/64).             \tag{2}
\] A row is cheap if it takes at most \(k=\lfloor\beta mL\rfloor\) probes and touches at most \(b=\lfloor\beta m L/w\rfloor\) distinct cells also touched later in the window. Given \(\mathcal E\), with probability at least half at least \(d/4\) rows are not cheap.

To see this, disclose all earlier batches, the old map and its permutation, fresh pairs outside the window in this batch and, inside, the m unordered columns of fresh pairs. On an entering survival the starting image is determined. The prescribed final map is determined in all cases. Before filtering by \(\mathcal E\), reveal the first half row by row. In each column the remaining assignments are still independent uniform permutations across columns.

For a \emph{hypothetical} final image Z of the prescribed map, predict the next row's fresh list. From the present image try, on copies, all choices Q of one remaining pair per column, using the given old keys. Abstain if already stopped. Take the first choice in a fixed order succeeding within k probes with its result differing from Z on at most b of its probed cells. Abstain if none qualifies. For the actual Z a cheap row's true list A qualifies.

Score a prediction sharing at least \(\beta m\) keys with A. Each shared key must occur in its own column. For fixed Z the conditional score probability is at most \(2^m(2/d)^{\beta m}\le2^{-\beta m\log d/2}\). By successive conditioning, a union over subsets and all candidate images, then averaging the multiplicity, the unfiltered probability of window survival and at least \(d/4\) scores for the actual Z is at most \(2^{r+d/2-\beta dm\log d/8}\). We never conditioned the column law on the actual final image.

A cheap row with a miss would instead admit the following short encoding. Fix the row and a list of positions for Q in this and later rows, among at most \(d^m\) lists. Exactly \(g<\beta m\) of those positions lie in this row. Discard the disclosures. The tuple of entering map F, ordered deletion keys D and lists A,Q is uniform over at least \[
                   H(n/2)^m(sV/2)^{2m-g}
\] possibilities. Indeed F occupies n specified positions of the sample, D a specified sublist of those, and \(2m-g\le s/2\) further positions supply the fresh pairs.

For each such tuple admitting the miss fix a witnessing history. From its image I write \(S_A,S_Q\) for the probed sets, \(I_A,I_Q\) for the two resulting images. The latter disagree on at most \(2b\) cells of \(S_A\cap S_Q\), by comparison with Z. A fixed red-blue coloring of addresses makes \(S_Q\) red and \(S_A\setminus S_Q\) blue for at least a \(2^{-2k}\) fraction of these witnesses, by independent fair coloring.

\begin{itemize}
\item
Send Q and a \(B+R\)-bit image equal to I on \(S_Q\) and to \(I_A\) elsewhere. All red cells agree with I.

\item
Enumerate ordered guesses for D of m distinct keys outside Q. Simulate each guess with Q on a separate copy of this image. Reject on a refusal, before a blue probe or a probe beyond k, or before a deletion after a negative lookup. Up to rejection this reproduces execution from I, including the writes. Lookups are legal and positive answers justify deletion. Q was absent and each insertion has room. Thus the simulation needs termination only on legal calls. Passing guesses contain only keys of F. Send D by index among at most \(n^m\) choices. Its replay gives \(S_Q\), its final cells and the deleted values.

\item
On \(S_Q\) in address order give two k-bit masks for the intersection and the disagreements there. Use replayed contents on the intersection, corrected by at most \(2bw\) bits. Pad the description fields to these limits. This recovers \(I_A\).

\item
In the recovered map identify A by the ordered ranks of its keys, at most \(n^m\) choices. Read the values and undo the row to get F.

\end{itemize}
Including the coloring loss there are at most \((UV)^m n^{2m}2^{B+R+4k+2bw}\) witnessed tuples. Their logarithmic shortfall, even after subtracting \(\log(1/p)\), is at least \[
 m\log(s^2V/(Un))-g\log(sV)-3m-K-4k-2bw
 \ge 40\beta mL
\] eventually, by (2) and \(\log(sV)\le2aL\). Even \(b=0\) is valid. If fewer than \(d/4\) rows are noncheap then the first half has at least \(d/4\) scores or a cheap miss. Average the two unfiltered bounds over the external choices. They still upper bound the respective intersections with \(\mathcal E\). Now divide by p. The two conditional probabilities together are at most \(2^{K+d/2-\beta dm\log d/8}+d^{m+1}2^{-40\beta mL}<1/2\).

\unithead{replacements-one-tree-for-both-losses}{One tree for both losses}{One tree for both losses}
Starting with the M steps, split every current window of length z into d rows and recurse on those rows. Put \[
 h=\max(1,K/z),\qquad d=2^{\lceil64h/\beta\rceil}.
\] Stop \emph{before} the first split with \(z/d<4\) or \(hd>\beta L\). Every accepted split satisfies (2), with integral row lengths. Let J be the number of splits along a path.

While \(z\ge K\) the arity is constant. Thus \(J=\Omega_\beta(\log^+(M/K))-O_\beta(1)\). For the full tree let \(y=\max(1,K/M)M/z\). It starts at \(\max(1,K/M)\), dominates h and grows to \(yd\le 2^{C y}\) for a fixed C. After including the first discarded split this exceeds \(\min(\beta,1/4)L\), since \(M\ge L\). For large fixed A the rescaled variable \(Ay\) therefore grows by at most one exponentiation at each step, \(A2^{Cy}\le2^{Ay}\). Consequently \(J\ge\log^* n-\log^*\max(1,K/M)-O_\beta(1)\). Fixed factors change iterated logs by bounded amounts.

For P probes in a batch, rows exceeding k have total length at most \(P/(\beta L)\) per level. For each cell touched again later in a window, pair its last probe in the row with the next one in that window. They are consecutive probes of that cell, and the unique split separating their steps determines the row. Thus there are at most P pairs across all levels. Rows exceeding b have total length at most \(wP/(\beta L)\) across the tree. By the conditional prediction bound, averaging also over the algorithm's choices, \[
     MJ/8\le (J+w)\mathbb E[P\mid\mathcal E]/(\beta L)
          \le 2w\mathbb E[P\mid\mathcal E]/(\beta L).
\]

\unithead{replacements-from-events-to-rates}{From events to rates}{From events to rates}
Summing over h batches, with \(P_{\rm all}\) the probes after the fill, gives \[
   \mathbb E[P_{\rm all}\mid\mathcal E]
       \ge (L/w)hM\big(c_1\Phi(M,K)-c_2\big)                 \tag{3}
\] for positive constants depending only on a and \(\sigma\). The unfiltered counts, not a fresh uniformity assumption after survival, make (3) useful even for unlikely events.

For zero crash take p equal to one, M the largest allowed power and arbitrarily many batches. The initial fill and any finite additive credit disappear from the amortized comparison. For A with fixed \(\gamma>1\) take the same M and \(h=\lceil n/M\rceil\). Even after the fill the entire list has \(O(n)\) calls. Success through the list has probability \(p=1-o(1)\) by summing the unconditional first-crash bounds. Take this event in (3). The expected total through stop is at least p times the conditional postfill mean. It is at most a constant plus the expected amortized rate times the mean attempted count, at most \(O(n)\) calls. Average these statements over the prescribed lists, which are independent of the implementation.

In both cases \(M=\Theta(N),\ K=\Theta(R)\). This changes \(\Phi\) by at most a constant, absorbed using \(L\le w\) and the unit term. This proves (1) since every other guarantee with the same rate implies the expected amortized one in A. The experiment includes the lookup. It need not force any one update type to be expensive.

\subsection{How much survival suffices?}\label{ch:survival}
Use \hyperref[sec:replacements-the-experiment]{Replacements}, its notation and its hypotheses on the alphabets and product, now allowing variable positive \(\gamma\). Take \(s\ge c n\) at fixed \(c>0,\ w=O(L)\). Put \[
       f=\log^*n+\log(n/R),\qquad z=n^{1-\gamma},
       \qquad \Delta=(1-z)_+ .
\] At a specified position use the work bound on each list with that list's own arrival probability. Then average over lists.

Use one batch. Let p and \(\pi\) be the survival probabilities through the list and the fill respectively, averaged over prescribed lists. Write \(C_*=\mathbb E[P_{\rm all}\mid\text{survival}]\). A pathwise amortized cap gives \(C_*\le O(1)+(n+3M)W\). A conditional mean cap gives \(pC_*\le3M\pi W\) by summing over the postfill positions on each prescribed list with their own arrival probabilities. An expected amortized cap gives \(pC_*\le O(1)+W\mathbb E N_{\rm att}\), where \(N_{\rm att}\) counts attempted calls. These implications use upper rates normalized in probes, or a fixed-factor simulation from instructions.

Whenever \(M\ge c' n2^{-f/16}\) for fixed \(c'>0\) and \(p\ge2^{-\sqrt
n}\), \hyperref[sec:replacements-from-events-to-rates]{Replacements (3)} gives \(C_*=\Omega(M f)\). When \(\log(n/R)\ge f/2\) use \[
      \log(M/K)\ge\min\{\log(n/R),L/2\}-f/16-O(1)=\Omega(f).
\] Otherwise \(f<2\log^*n\) and the iterated logarithm in \(\Phi\) loses only \(\log^*(O(2^{f/16}))=o(f)\) iterations. If \(M=\Theta(n)\) this conclusion also holds at \(p\ge 2^{-O(n^{1-\eta})}\) for fixed \(0<\eta<1\). In this case replace \(L/2\) by \(\eta L\) and omit the \(f/16\) loss.

\unithead{survival-model-a}{Model A}{Model A}
For \(\Delta\ge 2^{-f/16}\) take M the largest power of two at most \(\Delta N/4\). Then \(\pi\ge\Delta,\ p\ge\pi-2M n^{-\gamma}\ge\pi/2\) and \(M=\Theta(\Delta n)\). Hence the conditional mean requires \(\Omega(f)\), the pathwise amortized cap \(\Omega(1+\Delta f)\), and the expected amortized cap \(\Omega(1+\Delta^2 f)\). The latter two lower bounds hold below the threshold as well by the unit bound. The expected amortized comparison uses \(\mathbb E N_{\rm att}\le4n\) and \(p C_*\to\infty\) in the nonconstant test.

\unithead{survival-model-b}{Model B}{Model B}
For every \(\gamma\ge\gamma_0>0\) take the largest allowed M. Then \(p\ge (1-n^{-\gamma})^{n+2M}\ge e^{-6 n^{1-\gamma}}\). Thus the pathwise amortized cap and the individual cap both require \(\Omega(f)\).

Let \(Z=\max(1,z)\). If \(z\le2^{f/16}\), take M the largest power of two at most \(N/(2Z)\). We have \(M=\Theta(n/Z)\). Every list makes \(l=n+2M\) updates if completed. Thus \(p\ge(1-n^{-\gamma})^l\ge
e^{-z-O(1)}\), since \(l n^{-\gamma}\le z+1\) and \(l
n^{-2\gamma}=o(1)\). Also \(p=\Omega(\pi)\) by the postfill risk alone. This forces \(\Omega(f)\) for the mean given reach. For \(z\ge1\), sum arrival probabilities backwards on each list from that list's survival probability. There is at most one intervening query between updates and none after the last, so \[
 \mathbb E N_{\rm att}\le
                2p\frac{(1-n^{-\gamma})^{-l}-1}{n^{-\gamma}}
                   =O(p e^z n/Z).
\] For \(z<1\) the last order follows from the whole length bound. For \(z\le\ln f\), \(p C_*\to\infty\). Hence the expected amortized lower is \(\Omega(1+e^{-z}f)\), valid also at larger z by the unit comparison.

If \(0<\gamma<1\) is fixed, instead take M the largest power of two at most \(n^\gamma\), admissible eventually. Again \(p=\Omega(\pi)\), and \(\log(1/p)=O(n^{1-\gamma})\). This gives \(\Omega(1+\Phi(n^\gamma,R+n^{1-\gamma}))\) for the conditional mean by the same event bound and the unit comparison.

\subsection{Proof of the Read Elimination Lemma}\label{ch:determinism}
We prove the general estimates used in Lemma~\ref{lem:read} in the \hyperref[ch:replacements]{stronger probe model} at \(U>n\), with a deterministic algorithm. Put \[
         L=\log n,\qquad \Lambda=\min(L,\log(U/n)).
\] For \(1\le R\le n\), even a deterministic amortized rate is at least \[
        \Omega\left(1+\log^+\frac{\Lambda}{\log(w+L)}\right).
\] The following second form treats each lookup sign separately. Suppose on every update-only history the probes are bounded by \(C+u m\) on m calls, for finite nonnegative C and u at fixed parameters. Then some lookup \textbf{of each sign} immediately after updates alone needs at least \[
      \Omega\left(1+\log^+
         \frac{\Lambda}{\log((w+L)(2+u))}\right)
\] initial reads. The histories for the two signs can differ. An initial read obtains a cell not previously accessed in this call. For read-only lookup the same lower applies to a separate amortized coefficient on that sign. Repeat the hard query arbitrarily many times. Every time it starts in the same state.

Both tests work from any given valid empty image, with any fixed environment for the implementation. They use one value, keeping the entire value-dependent memory of at most \(3n\) cells. Pad the last cell with fixed zeros for analysis. The constant term already follows from the need to distinguish answers at one key. A path with no initial read could not do so.

A lookup that reads few cells gives a short decision tree on the current memory. We plant bits on fresh keys, trying to defeat every such decoder. At a popular first address one can guess the entire word. At a diffuse first address one can try the contents from before planting the bits. If these two attempts both fail, many specific locations have changed. The proof turns them into a new set of popular addresses. The main difficulty is to do so before the final image is known, while keeping enough distinct keys for the next test.

\unithead{determinism-two-trees}{Two trees}{Two trees}
Take \(P=\lceil(w+L)^2\rceil\) for the common rate. For the second form take \(Y=\lceil8(1+u)\rceil\) and \(P=\lceil(w+L)^2Y^2\rceil\). Write \(x=\Lambda/\log P\) and consider \(x\to\infty\). Use \[
 \begin{gathered}
 d=\lfloor(\log x)/16\rfloor,\quad F=3^d,\qquad
 M=2^{\lceil\sqrt{\Lambda\log P}\rceil},\quad e_h=20\cdot7^h,\\
 A_*=\lfloor n/(16 F M^{e_d})\rfloor,\qquad
 m_1=A_*M^{e_d},\qquad H=F m_1 .
 \end{gathered}
\] Set \(Y=d\) for the common rate. In both cases put \(G=4FY\). We have \(w,F,G<P,\ G/P=o(1),\ 2^d=o(P)\), \(P^{O(F^2)}=M^{o(1)}\), \(A_*=n^{1-o(1)}\) and \(F\log(n/A_*)=o(\Lambda)\), since \(F\le x^{1/10},\ e_d\le20x^{1/5}\) and \(\log M\sim \sqrt{x}\log P\).

Designate n original keys and fill with H of them. A row of size m assigns bits to m distinct fresh keys outside the originals, retiring even the zero keys. For each one bit, delete a live original and insert the labeled key. There are H labels in total, so this is legal and all bits once assigned persist.

The F rows along one path are leaves, in order, of a ternary tree of \textbf{tests}. A test at height h takes a limit of A description bits, starting with \(A_*\) at height d. Its first row has size \(AM^{e_h}\). At height zero that is its only row. Otherwise give its three children the limits \[
          AM^{6e},\quad AM^{4e},\quad AM^{2e},
          \qquad e=e_{h-1}.
\] Their first sizes are \(AM^{7e},AM^{5e},AM^{3e}\). Each row size \(m_i\) is an integer multiple at least \(M^{20}\) of the next size, also across child boundaries by the preceding limit.

Run a tree of \textbf{trials} in preorder. A node at level i executes row i and has \(m_i/m_{i+1}\) children unless \(i=F\). Each level uses \(m_1\) labels. At a node resume the ancestral tests just before the new row. Intervening siblings have their own test data, but all their memory changes and retirements persist. Each child test begins when its first row is about to run.

At every terminal, on copies of the image try all next lookups. Serve repeated accesses and the effects of writes from scratch. Before initial read \(d+1\) truncate. Keep just the membership bit. Complete impossible branches arbitrarily.

\begin{itemize}
\item
For the common rate return absence upon truncation. This depth-d decoder is correct on negatives. If it misses a member, perform that actual lookup, paying at least \(d+1\), and retry from the resulting image.

\item
For the second form choose one sign. Suppose every lookup of that sign after updates alone takes at most d initial reads. Upon truncation return the opposite sign. The decoder is then correct on both signs. Perform no actual lookup.

\end{itemize}
Stop at the end of a replacement or actual lookup once the probes after the fill exceed \(HY\). In the first case there are at most H actual lookups. Every stop thus costs over \(Hd\) on at most \(3H\) calls there. In the second case it costs over \(HY\) on at most \(2H\) updates. Repeat such continuations without a refill, including the H current keys among the next n originals. In the first case the cost gives the claimed amortized lower even with any finite credit. In the second, enough repetitions violate the update limit, contradicting the assumption about the chosen sign. Here \(\log P=\Theta(\log((w+L)(2+u)))\).

Without a stop descend the trial tree by minimum subtree cost divided by row size. This ratio starts at most \(FY\) and cannot increase since child sizes sum to the parent size. Thus on this path the cost from entry of any row i to its terminal image X is at most \(Gm_i\). We call this property cheapness. We will contradict correctness of the terminal decoder on X. No row choice uses this future path or X.

\unithead{determinism-removing-a-read}{Removing a read}{Removing a read}
A test with preorder number t starting at one has density \(P^{-6t}\). Its input is a finite probability law on atoms z carrying a key and auxiliary records. Each of at most \(2^A\) descriptions g gives an active set of keys of at least this density and an h-read decoder on them. Start with uniform keys outside the originals, all active, and the truncated lookup. Even if indexed by the next position, all possible decoders fit, using a relative position among \(3H+1\). Children extend descriptions and restrict active sets. Empty families still execute their rows.

In a leaf row i of density \(\rho_i\), for each description \(\alpha\) choose an active subset \(T_\alpha\) of mass in \([\rho_i/2,\rho_i]\) before sampling the row. Our induction claim is that on every cheap path, each g has a witness among descendant rows i and extensions \(\alpha\). On row keys in \(T_\alpha\), \textbf{g on X} makes at least \[
                   b_h\rho_i m_i,\qquad b_h=2^{-h-3}             \tag{1}
\] errors. For height zero use random labels as detailed below.

At positive height pad with ignored reads as needed. For first address \(\pi_g(x')\) at key \(x'\), set \(s=GAM^{5e}\). An address receiving active mass above \(1/(sM^4)\) is heavy. The first and middle children inherit the law.

\begin{enumerate}
\item
If at least half the active mass is heavy, restrict to these keys and give the first child all guesses of the heavy words. The total description takes \(A+wsM^4\le AM^{6e}\) bits. For the true contents in X, induction proves (1).

\item
Otherwise restrict to the light active keys \(E_g\) and give the middle child the decoder using the first word frozen at its entrance. Both restrictions meet the child densities. If (1) fails for g, on the middle child's witness at least \(b_h\rho_i m_i\) first words, counting positions, have changed from that snapshot to X. Indeed the child's required error count is double and equal first words give equal continuations.

\item
At entry to the last child construct a new law and short sets \(H_g\) of addresses. Keep descriptions for which \[
                   x'\in E_g,\quad \pi_g(x')\in H_g            \tag{2}
   \] has the required new density. Use (2) as the active set and supply all guesses for these words. With the true ones induction gives (1).

\end{enumerate}
The remaining task is to keep every possibly failing g at step 3. The selection construction below works simultaneously for all g. It carries a tag on an atom whenever subsampling could concentrate an ancestor's formerly light first addresses.

\unithead{determinism-subsampling-with-tags}{Subsampling with tags}{Subsampling with tags}
Each passage to a last child starts with a preliminary mixture of middle-child row laws, specified below. For each row it increases atom weights by at most a factor \(P^{O(F)}\) before mixing and appends one symbol. This is blank, one address or a tag from a passage inside that middle child. The symbol names for g an empty list, that address or a list specified by the tag. A hit means the key lies in \(E_g\) and the symbol names its first address. We want to approximate all hit probabilities while keeping few symbols.

Use \(k=AM^{12}\le n\) components. At most F passages per path give at most \(N=8Fn\) possible symbols including all tag names. Lay preliminary atoms in intervals of their masses on \([0,1)\), grouped by symbol. Make \(J=k\lceil NM^4/k\rceil\) equal bins. Blank the symbol in any bin crossing a symbol boundary, losing at most \(N/J\le M^{-4}\) hit mass. Divide the bins into k equal groups and independently select one uniform bin per group. Mix the conditional laws in these k bins equally and use for \(H_g\) the union of the selected symbol lists.

Attach to each sampled atom a tag identifying this passage and its group. For \textbf{each enclosing middle child}, using that child's \(s,g,E_g\), let the tag name every y with \[
          \Pr[x'\in E_g,\ \pi_g(x')=y\mid\text{selected bin}]
                       > k/(sM^8).
\] Call an address explained on the atom if named by some tag it carries from inside the child. Each new list has at most \(sM^8/k\) entries. In particular a tag used to form \(H_g\) in the current passage was generated inside our middle child with at least \(AM^{4e+12}\) components. Its list has length at most \(GM^{e-4}\le M^{e-3}\). Thus even with raw addresses all guesses cost at most \(A+wkM^{e-3}\le AM^{2e}\) bits. The addresses are determined by past data.

For any enclosing middle child and g let \(\Phi_g\) be the largest total mass on at most s \textbf{unexplained} first addresses in \(E_g\), counting explanation per atom. We can preserve each hit probability within \(2M^{-3}\) and increase each \(\Phi_g\) by at most \(2M^{-3}\) compared with the preliminary law. Indeed the empirical hit mass has the blanked mean. For \(\Phi_g\) let \(v_j\) be the vector of unexplained masses in group j's chosen bin after adding the tag. Its sum is at most one, its maximum at most \(k/(sM^8)\). For their average \(\bar v\), independence gives \[
 \mathbb E\|\bar v-\mathbb E\bar v\|_2^2
       \le k^{-2}\sum_j\mathbb E\|v_j\|_2^2\le1/(sM^8).
\] The expected largest absolute sum of deviations on at most s coordinates is at most \(M^{-4}\) by Cauchy--Schwarz. The mean vector cannot exceed preliminary masses since explanation only removes mass.

Changing one bin changes each statistic by at most \(1/k\). For j independent choices each with influence at most u we use the tail \(2\exp(-v^2/(2ju^2))\) at deviation v. Indeed the successive conditional-mean increments lie in \([-u,u]\), have conditional mean zero and conditional exponential moment at t at most \(\cosh(tu)\le\exp(t^2u^2/2)\) by convexity and the series. Multiply by successive conditioning and use \(t=\pm v/(ju^2)\). At \(v=M^{-3}\) the sum of failure probabilities is at most \(2(d+1)2^A\exp(-AM^6/2)<1\), since ancestor limits are at most A. Fix a successful choice.

\unithead{determinism-choosing-rows-before-later-writes}{Choosing rows before later writes}{Choosing rows before later writes}
Initially \(\Phi_g\le M^{-4}\) by lightness. Preliminary mixing increases it by at most \(P^{O(F)}\) times the largest incoming value. Each subsampling also increases any key mass by at most \(J/k\) since selected bins are disjoint. Through at most F passages, \[
 \Phi_g\le M^{-3}P^{O(F^2)}\le M^{-2},\qquad
 \max_y\Pr[x'=y]\le p=
 \frac{P^{O(F^2)}(1+NM^4/A_*)^F}{U-n}
 \le n^{-1}2^{-\Lambda+o(\Lambda)} .                        \tag{3}
\] Indeed \(F^2\log P+F(\log F+\log M+\log(n/A_*))=o(\Lambda)\). As \(\rho_i^{-1}\le P^{9F}=M^{o(1)}\), add whole keys up to the first crossing of \(\rho_i/2\) to form each \(T_\alpha\).

Consider a leaf with limit \(A'\), size \(m=A'M^{20}\), density \(\rho\), law \(\nu\) and \(r=P^2/\rho\). For each enclosing middle child and g remove, among unexplained first addresses on \(E_g\), the s most probable and those written since that child's entrance. Take all if fewer exist and cap the write list at s distinct addresses, enough on cheap paths. Removed mass is at most \(2M^{-2}\) by (3), and each residual address has mass at most \(M^{-2}/s\).

For this child, each leaf description \(\alpha\) extending g defines \(f_\alpha(z)=\pi_g(x')\) just on residual atoms with \(x'\in
T_\alpha\). For every list of at most r such descriptions, possibly extending different g, let \(D(z)\) be the set of their defined outputs. For each g monitor the event \[
 x'\in E_g\quad\text{and}\quad
 \pi_g(x')\ \text{is explained or belongs to }D(z).             \tag{4}
\]

Draw m independent atoms and independent fair bits. Require the frequencies per m of removals, (4) and every leaf decoder's errors on \(T_\alpha\) within \(1/M\) of their means. The leaf reads no words, so its error mean there is at least \(\rho/4\), giving (1). For every list require also \[
 \sum_{j=1}^m |D(z_j)|-\left|\bigcup_{j=1}^mD(z_j)\right|
                         \le m/M.                             \tag{5}
\] The left side is at most the sum of pairwise intersection sizes. Each address occurs with probability at most \(rM^{-2}/s\) and these probabilities sum to at most r. Hence its expectation is at most \(m^2r^2M^{-2}/s=o(m/M)\) since \(m\le s\). Changing one draw costs at most \(2r\) in this statistic. The tail estimate above bounds total failure by \(\exp(-\Omega(m/(M^2r^2)))\), as there are \(2^{O((r+1)A')}\) tests and \(m/(M^2r^2)=A'M^{18}/r^2\gg(r+1)A'\). The chance all keys are fresh and distinct is at least \((1-np)^m\ge\exp(-2mnp)\), since at most n complement keys are excluded at each draw. This dominates failure by (3) and \(npM^2r^2=o(1)\). Fix such a row. Keep its original law.

\unithead{determinism-which-addresses-to-keep}{Which addresses to keep}{Which addresses to keep}
At the last child's entrance work with each row of its preceding middle child, using the leaf notation above. Let B' consist of addresses written since row entrance, capped at \(Gm\) distinct ones. Starting with the empty list, append any description \(\alpha\) for which \(f_\alpha(z)\in B'\setminus D(z)\) at least \(\rho m/P\) times, updating D after each choice. The process stops before r choices. Otherwise, by (5), at least \(r\rho m/P-m/M>Gm\) distinct addresses in B' would be required.

Take a g that would fail (1) on a cheap path. At its middle-child witness, among the changed positions found in step 2, at most \(3m/M\) were removed. Residual addresses were untouched between the snapshot and row entrance. Writes by this boundary escape the list on fewer than \(\rho m/P\) residual witness positions by the stopping rule. Later writes through X use at most \(GAM^{3e}\le m/M\) addresses by cheapness and the child sizes. They cover at most \(2m/M\) residual witness positions by (5) for the singleton description. Thus (4) has probability at least \(b_h\rho-\rho/P-6/M\ge\rho/P\) under \(\nu\).

Here is the preliminary law used in subsampling. In each row, for every atom z give mass \(\nu(z)/P^3\) to each symbol in \(D(z)\) and each tag carried from inside this middle child. This fits since \(\mathbb E|D(z)|\le r\rho=P^2\) by the restrictions to \(T_\alpha\), and there are at most F tags. Fill the balance by drawing from \(\nu\) with blank symbol. The atom marginal grows by at most \(1+r+F=P^{O(F)}\). Mix these augmented laws equally over the middle child's rows. For a failing g its witness row alone gives hit mass at least \(\rho/P^5\). After subsampling, (2) has mass at least \(\rho/P^5-2M^{-3}\), above the required density since the last child comes after this row in preorder.

These choices are chronological. The bounds (3) use only the growth estimate just proved for earlier passages. The definition of the lists and mixture uses only completed rows and writes, even though their retention property holds through X. This completes the induction and contradicts the correct terminal decoder. The required stops follow.

\clearpage
\startsec{Randomized Placement and the Las Vegas Dictionary}{Randomized placement}
The first two subsections give alternative representations for a small part of the universe. Section~\ref{ch:shapes} specifies the common admission interface of Lemma~\ref{admit} and how to set the parameters. The probability estimates of Section~\ref{ch:occupation} serve both this appendix and Appendix~\ref{s:C}. Only the last subsection uses a global conversion when too many records become exceptional. We use the packing operations of Appendix~\ref{s:D} and the compaction procedure of Section~\ref{ch:compaction}.
\subsection{Placement in a small part of the universe}\label{ch:placement}
A permutation divides the problem into small dictionaries called roots. We give the first of two local algorithms. We must exploit their \emph{total} allowance. Even a slightly oversized fixed reservation per key can use up all of R. Within a root we separate the high information used for searching from the digits containing the rest of the key and the value. A digit can go to any slot in the root. Short descriptions of the assignments allow local edits. Especially full roots will have a different representation. Whether a root passes the tests below depends only on the keys in it.

Take \(k=\lceil\log n\rceil,\ \lambda=\lceil\log k\rceil\) and \(t=\lceil n/R\rceil\le2k^{1/64}\). Throughout this construction \[
 n<U,\quad\max(U,V)\le2^w,\quad w\le a\log n.
\] Assume addressability of the combined allocation. In particular \(B+R+n^\zeta\le w2^w\) suffices at any fixed \(0<\zeta<1\) by choosing all internal exponents small enough. Even the strict convention will apply. For \(x=U/n\le1+1/V\) use the \hyperref[ch:packing]{dense representation} directly. Its strict allowance fits since \(R\ge n/(2k^{1/64})\). Henceforth \(x>1+1/V\).

\unithead{placement-coordinates}{Coordinates}{Coordinates}
Choose a large fixed integer C and then a sufficiently large fixed integer D. Set \[
\begin{gathered}
 K=(Dt)^4,\quad S=K\lceil\sqrt k/K\rceil,\quad
 M=S\lceil k^{12}/S\rceil,\quad
 g=\lceil\sqrt{n/M}\rceil,\quad G=g^2,\\
 P=\max(1,\lfloor x/(Ct)\rfloor),\quad
 H=\lceil Kx/P\rceil,\quad y=H/K,\quad z=yP,\quad X=GMz .
\end{gathered}
\] Then \(K=O(k^{1/16}),\ S\sim\sqrt k,\ M\sim k^{12}\), \(1<y\le 2Ct+1,\ H\le K^8,\ 0\le z-x<P/K\). When \(P>1\) we have \(y\ge Ct\). All counts below are integral. Use the first U names of the permuted universe of X positions, meaning we permute inputs \(0,\ldots,U-1\) in \([X]\). There are G roots with M ordinary slots each. A root has \(M/S\) clusters, each with \(S/K\) leaves of K slots. A position specifies root, cluster, leaf, a head in \([H]\) and a tail in \([P]\), in that order. The \(Sy\) possible pairs of leaf and head within a cluster index groups of occurrences. Give the first \(k^8\) clusters of each root one extra slot each. Denote cluster capacities by \(c_i\in\{S,S+1\}\). A slot holds a digit of radix PV, in use equal to the tail times V plus the value.

\unithead{placement-a-fixed-matching-for-short-prefixes}{A fixed matching for short prefixes}{A fixed matching for short prefixes}
Here is the small combinatorial device we need. Fix q ordered names and q slots. For each subset of names assign them to a prefix of the slots, bijectively and as a function of the subset. Toggling one name will change at most \(O(\log(q+1))\) common assignments. The same bound holds on changed occupants, including the boundary. Wiring can be found deterministically in \(2^{O(q\log(q+1))}\) work and at most that many bits, then evaluated in polynomial work and bits in q. The empty case is immediate.

Use a layered network on two sides, carrying the identities of present names and requested slots. Each layer uses disjoint pairs of wires. On one side we can move an occupant to a specified vacancy of the pair. Across sides we match and remove two occupants if present. Decisions use occupancy only. After toggling just one input bit, there is exactly one occupancy difference per layer. Indeed the gates preserve the difference of side populations and are monotone with name bits ordered upwards and slot bits downwards. At most one common endpoint first diverges in each layer, opposite the changed wire. Every lost match needs such a divergence or the toggled endpoint, since unchanged routes would meet again. Toggle the name and the boundary slot in succession. Even the intermediate unbalanced input has well-defined routes. Thus logarithmic depth suffices if all balanced inputs match completely.

Between two blocks of u wires take a constant sequence of perfect matchings. Put \(\eta=1/256\). For \(1\le j\le u\) forbid any \(s=\lfloor\eta j\rfloor+1\) wires of the second block with all partners confined to \(j-s\) wires of the first. With \(c=8/\eta^2\) independent uniform matchings the failure probability is at most \[
 \sum_{j=1}^u\binom{2u}j((j-s)/u)^{cs}
       \le \sum_{j\ge1}(2e^{-7})^j<1 .
\] Indeed sample partners without replacement and use \(j-s\le(1-\eta)j\) and \(\binom{2u}j\le(2eu/j)^j\). Finite search suffices within the stated cost for \(u=O(q)\). Moving from the second block to vacancies of the first leaves at most \(\eta j\) in the second when their total is \(j\le u\). Survivors only met positions that stay occupied. On opposite sides, matching and removing leaves at most \(\eta u\) survivors on at least one side, by the test with \(j=u\). This uses that opposite survivors never met.

On each side pad into bins of sizes \(2^i\) for \(0\le i\le\lceil\log q\rceil\). Repeat these two steps in constant depth per stage.

\begin{enumerate}
\item
For each positive i move inward from bin i to its predecessor, using the vacancy rule on the two halves in turn. Process even source indices together, then odd indices.

\item
Across sides use the removal rule on every band of bins \(i-8,\ldots,i\), omitting negative indices. Do bands together when their upper indices are equal modulo nine.

\end{enumerate}
With b occupants per side at the start of a stage let \(x_i\) count both sides in bin i and \(A=\sum_i2^i x_i\). If \(A\ge8b^2>0\), bins of size at least \(2b\) contribute at least \(A/2\). For such i, when its turn comes the source population has only increased, to p say, and its predecessor's has only decreased. Each half comparison on one side has total at most b. In the second half comparison the lower bin can include earlier arrivals, but together the inputs are still bounded by \(p+x_{i-1}\). Thus at least \((1-2\eta)x_i-2\eta x_{i-1}\) move inward. The sum of the weights before these moves is at least \((1-2\eta)A/2-4\eta A>A/3\). Each move halves the weight.

If \(A<8b^2\), after the moves bins larger than \(32b\) contain fewer than \(b/4\) occupants and bins smaller than \(b/8\) have capacity less than \(b/4\) per side. The middle fits in one band of fewer than \(64b\) wires per side, ending at the largest available size at most \(32b\). Its more than \(b/2\) occupants on each side must fall to fewer than \(b/4\) on one side by the end, allowing also for earlier removals. Thus b drops by at least a quarter. In either case \(A+b^2\), initially at most \(5q^2\), decreases by at least a \(1/25\) fraction until zero. Use \(128\lceil\log(2q)\rceil\) stages. The gate description and the checks of the fixed matchings have the asserted costs.

\unithead{placement-from-head-to-slot}{From head to slot}{From head to slot}
A cluster record includes the multiset of its groups. Number the occurrences of a group from one in maintained order. In this order store their shortest distinguishing prefixes of the \(\lceil\log P\rceil\)-bit tails. Use unary length then the bits, omitting singletons. If \(Z_i\) sums the lengths this costs at most \(3Z_i\) bits.

A query has at most one candidate. Check its \textbf{whole} tail in the assigned slot. Append to insert. If a prefix matches, read that digit and extend both prefixes just beyond the first difference. All other necessary differences are visible already. After deletion the surviving first differences determine the new lengths. Fill the gap with the last occurrence, possibly changing one surviving name's digit.

For leaf population m use clients numbered 1 through m. Take the first \(\min(m,2K)\) identities in order of (head, occurrence) and assign them to that long a prefix of clients by the fixed matching on \(2KH\) possible names. Store an arbitrary bijection of the remaining identities to the remaining clients by its permutation rank. On a unit edit the first set loses and gains at most one name each. The remainder appends one or fills one hole with its last, including any name changing sides at the cutoff. Thus \(O(1+\log K)\) clients change contents. Only the last client is created or destroyed.

Assign clients to slots by matching up a fixed tree of leaves in each cluster. Mass counts ordinary slots. At mass \(s>K\) put \(l=\lceil\log s\rceil\). Use all leaves as children if \(K\ge l^8\), otherwise take \(\lfloor s/(2l^8)\rfloor\) consecutive groups of leaves with counts differing by at most one. In the latter case \(s\ge16l^8\) by the choice of D and child masses are between \(l^8\) and \(5l^8\). In both cases child mass r satisfies \[
             r\le s/2,\qquad \log s\le r^{1/8}.
\] Two descents ending at a nonleaf reduce mass to at most \(\log s\) for sufficiently large D. Thus height is \(O(1+\log^* n)\).

A leaf matches the first \(\min(m,K)\) clients and slots by index. At each higher node match as many exposed clients and slots of the children as possible. Include any extra slot when matching at the top of a cluster. Do the same between clusters at the root. Only one side remains exposed at any node and all clients are served if the root population fits.

An added exposed item pairs if possible, otherwise it goes up. A disappearing unpaired item vanishes. When a paired item disappears, substitute an exposed item of the same side if possible, otherwise send the partner up. Thus at most one old and one new pair change at each level, with just one exposure change propagated. All decisions within a cluster use its record. For crossings store both endpoints in \textbf{both} records. Keep a doubly linked list of clusters having globally free slots. A new or displaced client at the root uses a slot from the first such cluster, identified by subtraction in its record. The final count test guarantees availability. Changing a crossing hence needs boundedly many records and list operations.

Save the old digits of every changed assignment and every client whose contents change before writing any destinations. This includes surviving clients with changed locations. We obtain \(O(1+\log K+\log^* n)\) digit accesses on a unit edit. Lookup or changing the value alone uses just a local record and at most one live digit.

\unithead{placement-what-the-records-cost}{What the records cost}{What the records cost}
Write \(m_i\) for a cluster population and \(m_u,s_u\) for population and mass at a tree node u. An internal pair uses two ordinals of \(\ell_u=\lceil\log(2+s_u+m_u)\rceil\) bits among the clients and slots of its node. Counts give the number of pairs. A crossing entry takes \(d_0=C_0\lambda\) bits for a sufficiently large fixed integer \(C_0\) at the population cap below. There are exactly \(2\sum_i(m_i-c_i)_+\) entries.

Our score for cluster i is \[
\begin{aligned}
 F_i={}&h_i+
       \sum_{v\ \mathrm{leaf}}\lceil\log(((m_v-2K)_+)!)\rceil\\
 &+2\sum_{u\ \mathrm{internal}}\ell_u
                      \sum_{v\ \mathrm{child\ of}\ u}(m_v-s_v)_+
       +2(d_0+\lceil\log H\rceil)(m_i-c_i)_+ .                  \end{aligned} \tag{1}
\] Every local internal pair uses an excess client of a child. The last term also pays for receiving data, so the domination of actual lengths by the scores will hold \textbf{in sum}, apart from \(O(\lambda)\) bits per cluster for identifier, counts and field delimiters. The scores are nondecreasing on adding keys.

For \(P>1\), take \[
        h_i=\left\lceil\log\binom{Sy+m_i-1}{m_i}\right\rceil
                +3Z_i .
\] Use the multiset rank. Given the count this determines heads and leaf populations, hence also the parsing of prefixes, permutation ranks and pairs. An extra tail cannot shorten any distinguishing prefix.

For \(P=1\) there are no repeated heads in a leaf. Put \(\phi(u)=u\log u-(u-1)\log(u-1)\) for \(u>1\) and \(\phi(1)=0\). Take the constant \[
 h_i=\lceil S\phi(y)\rceil+(S/K)\lceil\log(H+1)\rceil
                              +\lceil\log H\rceil+3 .
\] Store all leaf counts explicitly. Rank the subset of heads among \(A_i=\binom{Sy}{m_i}\) possibilities. The binomial probability at parameter \(1/y\) gives \[
       \log A_i\le S\phi(y)+(m_i-S)\log(y-1).
\] When \(y\ge2\), store this rank in the record. The positive correction is at most \(\lceil\log H\rceil((m_i-c_i)_++1)\).

For \(1<y<2\), \textbf{unused slots can hold the extra bits needed by a small population}. Let \(f_i\) count globally free slots here and \(a_i\) the slots assigned to clients of other clusters. The occupied mask is known before decoding the heads, by the leaf counts, internal pairs and incident crossings. Divide the rank by \(E_i=\min(A_i,V^{f_i})\). Store the quotient in \(\lceil\log\lceil A_i/E_i\rceil\rceil\) bits and the remainder in the free slots in order, as base V digits. Since \(y-1\) is at least both \(1/V\) and \(1/K\), and \((S-m_i)_+\le f_i+a_i\), the quotient costs at most \[
           S\phi(y)+\lceil\log K\rceil a_i+2
\] bits. Now \(\sum_i a_i=\sum_i(m_i-c_i)_+\), proving the total bound (1) for all matching histories. The incident count and fields needed before parsing the heads can go first.

\unithead{placement-admission-and-local-computation}{Admission and local computation}{Admission and local computation}
Set \(b_*=\phi(y)\) when \(P=1\), and \(b_*=\log(ey)\) otherwise. A root is good when its population is at most \(M+k^8\), every cluster satisfies \[
           m_i\le\theta k/\lambda,\qquad Z_i\le32\theta k,
\] and \[
                 \sum_i F_i\le W_*,
         \qquad W_*=M(b_*+1/(4t))+O(1)                         \tag{2}
\] with upward rounding. Here \(0<\theta\le1\) is fixed sufficiently small. All these tests pass on every subset of a passing set. Store the score sum, population and list head in \(O(\lambda)\) bits. Only the edited cluster's score changes even when other records change.

At a good root a record costs \(O(\theta k+\sqrt k\,\lambda)\) bits. Indeed each client or slot participates in at most one pair, the prefix cap is explicit, and individual names and counts cost \(O(\lambda)\). For \(P=1\) use also \(Sy=O(\sqrt k\,t)=o(k/\lambda)\). The constant can be uniform in \(\theta\). Under just the two cluster caps even the overestimate (1) is polynomial in k.

\textbf{Digit access.} Except in the free-slot case, use \(l=\max(0,\lfloor\log(PV/K)\rfloor)\) literal low bits per slot. Pack consecutive groups of K quotients in radix \(\lceil PV/2^l\rceil\le2K\), rounding once per group, shortening the last. A group of quotients has \(o(k)\) bits. This costs \(\log(PV)+O(1/K)\) per slot on average and at most one further bit per root, since rounding the radix increases it by factor at most \(1+1/K\). Use tabulated powers for bounded-time access. Preserve the current neighboring digits.

When \(P=1,\ y<2\), the remainder occupies at most \(2S\) bits as a scalar. For \(V\ge2^{2S}\), use just the first free slot when one exists, still with the preceding digit service. Otherwise pack all \(c_i\) digits as a single base V integer of \(O(S^2)=O(k)\) bits, rounded once per cluster. Powers suffice for individual access. For a supplied slot mask partition the digits into boundedly many consecutive blocks with at most \(\delta k/4\) bits of digit information per block, possible since \(\log V<2S=o(k)\). Here \(\delta>0\) is a sufficiently small fixed dyadic exponent. On a block and mask, tabulate the selected digits as a compact base V integer. For replacement add the new compact integer to the arguments and return the changed block. The masks have \(O(S)\) bits, hence each padded argument fits \(\lfloor\delta k\rfloor\) bits. Combine and split the compact pieces with precomputed powers. Never read an unused part past the digits actually allocated. Apply replacements to the \textbf{current} blocks.

Read the old unused piece before any changes and form its new version using the new mask. Do this also at other clusters whose masks change, a bounded set by the pair update rule. All live sources are saved first, and the new live and reserved destinations are disjoint. Writing a live digit at a far endpoint with an unchanged mask needs no change of its unused piece.

\textbf{Tables.} At a good root first read the selected record. Determine the mask for any split rank and finish the record interpretation. These stages require a bounded number of table accesses. For a prefix request use only the first \(\min(\lceil32\theta k\rceil,\lceil\log P\rceil)\) bits of the operand and any matching old tail as table arguments. Always test full equality on real digits outside the table. If insertion would require a longer distinguishing prefix than this truncation permits, it already fails a cap. On deletion no extension is needed. Neither lookup nor overwrite needs such a distinction.

After local testing of a unit edit, update the root totals tentatively. A failure requires no writing. On success compute the internal pairs from the one cluster record, then request any incident endpoint and donor cluster by identifier. Complete their masked reads as needed. The changed crossing and free-list information depend only on these data and a bounded number of list neighbors. For the client changes use a list of old and new slot names, including the change caused by filling a group gap. All partner positions of those clients are available from the local record and its incident pairs. Access the actual digits separately. No table needs all the values moved.

At each of this bounded number of stages the input, including needed earlier results, and the output each have size at most \[
       C_1\theta k+O((\sqrt k+\log K+\log^* n+1)\lambda).
\] This follows from the record bound and \(O(\lambda)\) bits per slot action. The program uses local names, no absolute root number. Choose \(\delta<\min(\epsilon,1/4,\zeta/4)\), or omit the last constraint with separate addressing, then \(\theta\) so \(C_1\theta<\delta/3\). Pad to \(\lfloor\delta k\rfloor\) bits. Each argument can be assembled and each output read in bounded time. Iterating the actual slot actions gives total work \(O(1+\log K+\log^* n)\) for insertion and deletion and bounded work for lookups and overwrites.

Generate the matching on at most \(2KH\le2K^9\) names once, in \(2^{O(K^9\log(K+1))}=2^{o(k)}\) work and bits. Every padded table argument can then be handled by a polynomial in k. Unrank subsets by counting completions at each position using binomials, multisets by the increasing subset after adding successive indices, and permutations by successive choices with factorial counts. The inverse routines add skipped counts. The largest fields have polynomially many bits in k. Cap loops and flag malformed inputs, never using an untested proposed size to request storage. For decisions with \(S\phi(y)\), its exact ceiling follows by integer comparisons since \(2^{S\phi(y)}=H^{SH/K}/(K^S(H-K)^{S(H-K)/K})\). For (2) take an upper rational estimate within one before rounding. Normalize to \([1,2]\) by powers of two and use the first \(O(k)\) terms of the log series in \((u-1)/(u+1)\), whose magnitude on that interval is at most \(1/3\), bounding the remaining geometric tail. This also works for \(\log e=1/\ln2\). All dimensions, powers, indices, masks and constants use polynomial work and bits in k in addition to the matching and the \(O(2^{\delta k}\operatorname{poly}(k))\) bound for all table construction and storage, including copies and padding.

\unithead{placement-reservation-per-root}{Reservation per root}{Reservation per root}
A fixed descriptor per cluster gives its record length, location and list links. Round each record to a positive multiple of \(\lambda\) bits. For each length use \(k^3\)-bit pages full up to whole records except the last page. Give pages stable numbers and maintain occupancies, a list per length and a free list. All local indices cost \(O(\lambda)\) bits. A full page wastes \(O(k)\) bits. There are \(O(k)\) sizes, so reserve \[
     W_*+O((M/S)\lambda+k^5+W_*/k^2)
\] bits including page and cluster descriptors. Indeed divide the total rounded charge by page length minus maximum record length, round up and allow one more page per size. Copy the affected records into charged scratch. Remove them using current locations, moving the last record of a size as necessary and redirecting its descriptor. Append all final records. The page count cannot exceed the larger endpoint during this order. An unrelated gap filler keeps its mask, digits and logical identity.

Adding the fixed slots, with all digit rounding at most \(n/(8t)+o(n/t)\) bits by choosing D large, gives across G equal reservations \[
 n(b_*+\log(PV))+3n/(8t)+o(n/t)\le B+n/(2t)+o(n/t).             \tag{3}
\] Here \(GM-n=O(\sqrt{nM}+M)\), and \(t(\lambda/\sqrt k+k^{-3}+\lambda/k^2)=o(1)\). For the final inequality take the binomial probability at parameter \(1/x\). Its mode at n has probability at least \(1/(U+1)\), so \(B\ge n(\phi(x)+\log V)-O_a(k)\). The function \(\phi\) is increasing and concave. For \(P=1\) \[
      \phi(y)-\phi(x)\le\phi(1+1/K)=O(\log K/K).
\] For \(P>1\), using \(x\ge2Ct\) and \(0\le\log(eu)-\phi(u)\le(\log e)/u\) for \(u>1\), \[
     \phi(z)\le\log(ez)
            \le\phi(x)+(\log e)(1/x+P/(Kx)).
\] The elementary bounds on \(\log(eu)-\phi(u)\) follow from \(v/(1+v)\le\ln(1+v)\le v\) at \(v=1/(u-1)\). Thus both \(b_*+\log P\) and \(\phi(z)\) are at most \(\phi(x)+1/(8t)\) for the chosen C then D.

The reservation includes room for every good root, even when the physical pair choices depend on the entire history. We next bound the cost of roots that fail. The \hyperref[ch:exceptions]{exception procedure} will pay for testing their return, for the possibility that there are many simultaneously and for actual installation from arbitrary bits.

\subsection{A root with unrestricted counts}\label{ch:roots}
One local code will do two jobs. First it will handle every possible set in a short interval of keys, using storage prefixes determined by the population. Second, given fixed space for a population cap, it will serve a randomized dictionary with no restrictions on the counts \emph{inside} the interval.

For the first job there is no distribution to justify a small local load. A very full subinterval needs its own directory. The saving in a subset rank there pays for it. At ordinary loads, where there can be much less slack, we round the number of chunks at each child up or down to \textbf{exactly} meet the parent's total. The assignment of long digits uses neither this rounding nor the directory status.

\unithead{roots-1-interface}{1. Interface}{1. Interface}
Take \(k=\lceil\log n\rceil,\ w=\Theta(k)\) and any fixed positive exponent for the shared data. For the local code use \[
 \lambda=\lceil\log k\rceil,\quad b=2^{\lceil(\log k)/16\rceil},
 \quad K=b^4,\quad q=K/1024,\quad T=\lfloor K/\lambda\rfloor,\quad
 D=2^q,\qquad S=D^4 .
\] Use sufficiently large n so q is integral. A root has \(W=Mz\) possible heads, \(M=Kb^d\) with d a sufficiently large fixed positive integer, \(W>M\) an integer, and \(W=\operatorname{poly}(k)\). A record consists of a distinct head, a short value in \([V_0]\) with \(V_0=\operatorname{poly}(k)\) and a long digit of radix \(Z\le
n^{O(1)}\). Put \(A=(z-1)V_0\ge1\), a rational number. All constants here may depend on the fixed powers, including that in \(w=O(k)\).

Use a complete b-ary tree on the W heads. Cut each level at the integer parts of equal subdivisions of W. Continue d levels to \textbf{blocks} with \(W_v=Kz+O(1)\) heads, then sufficiently many further fixed levels to get intervals of at most one head. Write j for depth \emph{below} the blocks. Then \(W_v=Kz/b^j+O(1)\) there. Each absolute rounding error is below one. Use the entire tree, including below blocks, for placing the long digits. Information about the heads and short values uses only parts of this tree. Each node has population m, changing by at most one along a single path on an edit.

Use \hyperref[ch:compaction]{interval compaction}. All matches here are from at most \(b+1\) labeled prefixes to one prefix. Give each possible input list its own fixed interval in a polynomial ground, even when empty. Thus the number of intervals is below \(k^{1/4}\) and their endpoints use \(O(b\log k)=o(k)\) bits altogether. A change in boundedly many endpoints by bounded distances changes only \(O(\lambda)\) edges. Besides the two directions, a complete such change list fits \(O(\lambda^2)\) bits and can be tabulated in the same \(2^{o(k)}\) preparation bounds by iterating over the changed edges in design. No table is indexed by all the payloads.

At every internal node match the b child lists of long digits to a prefix of length m. Use labels consisting of the child and ordinal within its own prefix. The bottom list length is zero or one. Physical long slots are supplied only at the root. Thus all decisions depend on populations alone. In addition, nodes will supply lists of q-bit chunks. They are routed independently of the long slots.

\unithead{roots-2-a-page-list-used-below-the-rounding-tree}{2. A page list used below the rounding tree}{2. A page list used below the rounding tree}
Here is the only order maintenance we need. A string of length \(L=O(bK)\) bits changes by replacing one substring by another, both of length \(O(K)\). Use q-bit pages, grouped into consecutive groups of between \(\lambda q\) and \(2\lambda q\) bits. A single group may be shorter. Empty strings can use zero groups. Pack each group from the start of its first page, rounding only its last. Use P pages in total, where \[
                        Pq\le L+L/\lambda+q .                     \tag{1}
\] Each group has its bit length and an ordered list of page identifiers. The identifiers form the prefix of length P in an arbitrary order. Store this directory in \(O(b\log k)\) bits. A substring of \(O(K)\) bits given by its endpoints uses a bounded number of pages identified by the directory alone.

A replacement uses a bounded number of consecutive groups. Include groups meeting the old string portion or its insertion point, and a neighbor when needed to reach the minimum length after editing. A group outside can always supply that minimum. If there is none, use the rule for the single group. Repartition the new string on the chosen groups into lengths in the stated range by integer division, or delete it if empty. This is possible for any total at least the minimum, and gives only boundedly many groups. Thus P changes by \(O(1)\), since the length difference is \(O(q)\) and only boundedly many last pages were rounded. Reassign identifiers on the chosen groups, renaming also the boundedly many outside identifiers cut off by a prefix shrink. Unchanged data on those outside pages are copied. Only \(O(\lambda)\) pages change. Even putting all the affected strings together uses \(O(\lambda K)=o(k)\) bits.

We may switch at a length of \(O(\lambda K)\) to a single fully packed short string with no groups. A switch needs \(O(\lambda)\) page operations. For the prefix length to change by \(O(1)\) at a switch we will check separately that any tail stored outside the short string has bounded length in pages.

\unithead{roots-3-heavy-intervals}{3. Heavy intervals}{3. Heavy intervals}
At j at least one, call an interval heavy if \(m>T\), light otherwise. A heavy interval is internal. A light child with r records at dimension \(W_i\) is represented by the rank of its set of heads with the short values in head order, of radix \[
                              B_i=\binom{W_i}r V_0^r .
\] It takes \(O(T\log k)=O(K)\) bits to store or read one such rank. Any child of a light interval is itself light.

A heavy node v at depth j has a prefix of \[
     r_j(m)=\lfloor m H_j/q\rfloor \quad\text{chunks},
     \qquad H_j=\log A-\tfrac j2\log b .
\] A heavy node implies \(Kz/b^j+1>T\), hence \(z\ge b^j/(2\lambda)\) eventually. In particular \(H_j\) is positive and \(O(\lambda)\). Use these chunks for

\begin{itemize}
\item
one directory chunk containing the child counts and the page directory from \S{}2,

\item
the prefixes of all its heavy children,

\item
one page list from \S{}2, storing in child order the ranks of all light children at their respective rounded lengths \(\lceil\log
  B_i\rceil\).

\end{itemize}
Given counts, rank lengths and offsets are public functions. No heavy child appears inside the page string. Its chunks are \textbf{independent labels}, with their own prefix. For the physical correspondence fix the directory at slot zero. Match the remaining two input types to a prefix of the remaining slots by interval compaction. The rest can be arbitrary. This way reading the directory requires only m, j and the path of ancestor maps, before child counts are known. The directory fits since \(b\log k=o(q)\).

To verify capacity let s count records in light children and h count those in heavy children. The latter use at most \(h(H_j-\tfrac12\log
b)\) bits. Set \(P_j=A/b^{j/2+1/4}\). The light string has length at most \[
 \begin{aligned}
 L&\le s\log P_j+ W_v\log(1+V_0/P_j)+b\\
  &\le s(H_j-\tfrac14\log b)+o(K).
 \end{aligned}                                                     \tag{2}
\] Indeed the product of the terms \(B_i/P_j^{m_i}\) is bounded by the binomial expansions. Since \(z\ge b^j/(2\lambda)\), the correction is \(O(K/b^{j/2-1/4}+b^{j/2+1/4}/(z-1)+b)=o(K)\), uniformly over the fixed depths. Also \(L=O(bK)\). By (1) the extra page cost is at most \(O(m)+o(K)+q\). Rounding down the prefix and paying for the directory use at most two more q. These fit because \[
                      (m/4)\log b\ \ge\ (1/64-o(1))K
\] and \(O(m)=o(m\log b)\). Thus the specified inputs fit even when counted as complete prefixes, including unused slots of children.

If a child changes heavy status, its entire old or new heavy length is \(O(1)\) chunks since the affected count is at most \(T+1\). The child moving to the heavy representation has only \(T+1\) records. The only possible further heavy children on that side contain \textbf{all} these records. The subtree can be obtained directly from the set with its short values. Conversely on collapse the affected heavy subtree can be read from its bounded list. No long digit is needed for either recoding. A stable heavy child changes length by at most one on a unit edit. There is only one edited child. The change in the light string has the form handled in \S{}2, and its directory decides which page labels to move. The matching therefore sees boundedly many toggled endpoints. This applies to a short-value edit too.

\unithead{roots-4-block-representation}{4. Block representation}{4. Block representation}
A block v with m records and \(W_v\) possible heads receives a prescribed output length F of its chunk list, either \[
                 \lfloor m\log A/q\rfloor
             \quad\text{or}\quad\lceil m\log A/q\rceil .
\] There is no prescribed choice at a block viewed in isolation. Put \[
       Z_v=(1+V_0/A)^{W_v},\qquad J_v=\lceil Z_v/S\rceil .
\] Use one fixed digit of radix \(J_v\). Its log is \(O(K\log k)\), with \(\log Z_v\ge (K-1)\log e\) by \(W_v\ge Kz-1\). The upper bound uses \(1/(z-1)\le M\). Besides the field and the F chunks, v passes up its count and an index among \(I_v(m,F)\) choices. Here is the assignment of indices.

Group by the vector of child populations. Heavy children supply H chunks altogether from \S{}3. Thus \(H\le F\). For each light child write \[
        g_i=\max(0,\lfloor\log B_i\rfloor-\lambda^2),\qquad
        E_i=\lceil B_i/2^{g_i}\rceil .
\] Use its \(g_i\) low bits in a literal string, concatenated in child order, and its radix-\(E_i\) quotient separately. Put \(L=\sum g_i,\
E=\prod E_i\), so \(\log E=O(b\lambda^2)=o(q)\). Write s for the population of light children together.

\textbf{Short string.} For \(s\le C_0 K\) with a sufficiently large fixed \(C_0\), put \[
                       e=(L-q(F-H))_+.
\] Store the first \(L-e\) bits in a packed list of pages, directly, without groups. The last e bits stay with the quotients. In fact \(e=O(K\log k)\), but we will also need \(e=O(K)\) near a change to the other format. For the latter it suffices to observe \[
 e\le\big(s\log A+W_v\log(1+V_0/A)-q(F-H)\big)_+
    \le \log Z_v+q .
\] If \(z\ge2\), \(\log Z_v=O(K)\). If \(z<2\), \(s<2K+1\) so there is no change to the other format for \(C_0>4\).

Within this vector allocate \(\lceil E2^e/J_v\rceil\) consecutive indices, encoding the quotients and tail by their product rank split between the fixed digit and the index. Sum these lengths over vectors, including the allocation below when applicable, to obtain \(I_v(m,F)\). Consequently the population vector is known from m, F and the index alone. A requested light child uses the field and index together with at most a bounded number of pages since \(g_i=O(K)\). Although not all pages need be read by a query, all \(O(\lambda)\) pages may be read or replaced in an update. Their count is \(\min(\lceil L/q\rceil,F-H)\). Its change is bounded when a single child changes by one or when F alone takes the other allowed value.

\textbf{Long string.} For \(s>C_0 K\) use the grouped format (1) on all L bits. There is no separate tail. Use one index for this vector. Store the quotients and the page directory in the fixed digit, possible by \(\log E+O(b\log k)=o(q)\). To check the free page count, note \(z>
C_0-o(1)\). The product of the light ranks is at most \(\binom{W_v}s
V_0^s\). Hence for some fixed \(C_1\) depending on the allowed powers, for all \(C_0\ge 5\), \[
       L\le s\log A-s\log(C_0/(4e_{\rm nat})),\qquad
       L\le C_1 s\lambda ,
\] where \(e_{\rm nat}=\exp(1)\). Use \(W_v\le Kz+1\) and \(V_0/A=1/(z-1)\). Choose \(C_0\) so \(\log(C_0/(4e_{\rm
nat}))>C_1+2\). Then \(Pq\le L+C_1s+q\le q(F-H)\) since \(Hq\le(m-s)\log A\). On a switch s is within \(T+1\) of \(C_0 K\). Thus both strings have \(O(K\lambda)\) bits, the tail on the short side has \(O(K)\) bits, and the switch in \S{}2 changes the number of page labels by \(O(1)\).

Match the heavy child prefixes and the page prefix to the same total number of positions at the start of the F chunk list. Unused positions count fully. As in \S{}3, page identifiers are stable except for the changes of \S{}2. A lookup can use the map after reading the fixed field and the index. An edit of one child, or a change of rounding, changes only boundedly many endpoint activations.

\textbf{Index bound.} For a fixed population vector the only nontrivial allocation beyond one index is in the short case with \(e>0\). For its unrounded part we have \[
       \frac{E\,2^e D^F}{J_v S A^m}
       \le \frac{(1+2^{-\lambda^2})^b}{Z_v}
               \prod_{\rm light}\frac{B_i}{A^{m_i}}
               \prod_{\rm heavy}\frac{D^{r_1(m_i)}}{A^{m_i}} .  \tag{3}
\] Use \(e+qF=L+qH\) and \(E_i2^{g_i}\le(1+2^{-\lambda^2})B_i\), including \(g_i=0\). The right side is independent of F. Every residual unit for each vector contributes at most \(D/S\) in the same normalization. There are \(2^{O(b\lambda)}\) vectors. In summing the right side of (3) over all vectors, use for each child the unrestricted binomial sum for its light terms, plus at most \[
            \operatorname{poly}(k)2^{-(T/2)\log b}
\] for its heavy terms. The binomial sums multiply to \(Z_v\). We conclude \[
              \sum_m\max_F\frac{I_v(m,F)D^F}{S A^m}
                           \le 1+k^{-\omega(1)} .             \tag{4}
\] The maximum is only over the one or two permitted lengths. In particular each index has \(O(q)\) bits, since \(D^F\ge A^m/D\).

\unithead{roots-5-balancing-the-roundings}{5. Balancing the roundings}{5. Balancing the roundings}
At every node above the blocks use the same two choices of F for its population. At a root take the floor. Given a parent count and F, for a vector of child counts choose child floors, then raise just enough eligible children to ceilings to sum to F, in the fixed order of the children. The sum of floors is at most the parent floor. The sum of ceilings is at least the parent ceiling. Only children with distinct choices are eligible.

Use \(J_v=S^{b-1}\) as fixed field radix. At a given m and F set \[
        I_v(m,F)=
        \left\lceil\frac{1}{J_v}
           \sum_{\sum m_i=m}\ \prod_i I_i(m_i,F_i)\right\rceil .
\] Only valid child counts occur. Split the rank of the vector and its tuple of indices into this index and the field. Thus a parent can read every child count and index together. Separately match the child prefixes of chunks to all F outgoing slots. Since \(\sum F_i=F\), the normalized unrounded sum in (4) is at most the product of the child bounds, even after maximizing over F at each m. The rounding loss is at most \(D/S\) per m. Polynomially many nodes preserve (4), including at the root. Every such field takes \(O(bq)=o(k)\) bits and its index takes \(O(q)\). At a root store m and its index explicitly in \(O(q+\lambda)\) bits.

For a unit edit on one path, or a pure change of F, the number of ceilings to select changes by \(O(1)\). Indeed \(\log A=O(\lambda)<q\), and only one child count can change. The ordered list of eligible children gains or loses at most one child. The selected prefix therefore changes at boundedly many children. At these children proceed recursively, including those off the original path. The depth is fixed, so only boundedly many nodes are affected. For a change of a short value alone the counts are unchanged, but the index and fields on its path may require replacement. Every affected matching has boundedly many endpoint toggles.

\unithead{roots-6-actual-access-and-preparation}{6. Actual access and preparation}{6. Actual access and preparation}
Read from the root down, keeping the descriptors of the matchings at the exposed nodes. At a block the fixed digit and index give counts, quotients, any short tail and any page directory. At a lower heavy node read its first slot through the ancestors. This gives its directory, hence its matching. In either case a light child can be recovered in bounded work from its designated portions. Its full set and short values are available, so within it the path of long-digit assignments can also be determined. Read the matching long digit if the key is present. This proves the read bound, including absence. In particular no probe of a child payload is needed to find a \textbf{parent} assignment. Empty intervals can simply give a negative answer.

For an edit, first read the required old states. Compute all new counts and rounding choices top down using the proposed key. Then compute new page operations, fields and indices bottom up. A short-to-long or reverse switch in \S{}4 reads and reconstructs \(O(\lambda)\) pages. At a change of heavy status, use \S{}3 and recover or build precisely the required light data. A new heavy chain has boundedly many chunks, so its page lists can begin with any legal grouping. Include in the calculation of the new parent index all unaffected child indices from the old parent state.

Here are details to bound physical changes. Take as sources all off-path lists at the boundary of the affected paths, and the logical data originating on those paths. For long digits include the whole ordinary key path \emph{through} light children, determined by their literal sets. The assignment at each node of this full tree is the same function before and after a recoding. Thus a recoding at the heavy threshold can cause no additional changes in the long matching. A pure overwrite does not change any of its edges. For chunks we can include every slot of an unchanged incoming prefix, used or unused, with stable labels. In a changed node, count each unmatched suffix of output slots as individual dummy sources with that node and output ordinal. Their set changes by bounded size since both input and output lengths do. An unused physical bit pattern has no effect on a rank or a future edit. A directory at slot zero is a local source. The changed page contents and reidentified pages are separately listed, \(O(\lambda)\) per affected node. When all chunks of a new or disappearing heavy branch are accounted explicitly their number is bounded.

The maps compose along paths. A surviving source with changed final slot has a first divergent edge. At most one source occupied an old edge, and each affected matching has \(O(\lambda)\) changed edges by interval compaction. Thus there are \(O(\lambda)\) actual payload changes in all, even when a new and old assignment share physical slots. The lists of changes can be supplied by tables on the affected descriptors, or by following the old and new assignments in both directions at each changed edge and removing duplicates by a table on the short endpoint list. Save surviving payloads and input fields before any possibly overwriting move. Use the new destinations with current neighboring fragments. Old logical addresses remain available until the relevant payloads have been saved.

All small descriptions in this procedure have \(o(k)\) bits. At an affected node one may include both versions of the counts, its index and field, all child indices above the blocks, the page directory, and \(O(\lambda)\) old and replacement pages. The total is \(O(bq+b\lambda^2+K\lambda)=o(k)\). Light sets accessed explicitly have \(O(K)\) bits as lists. Include boundedly many such descriptions and the changed endpoint lists using \(O(\lambda^2)\) bits. Do not include the payloads of routed long digits or of unchanged subtrees in a table argument. Common edges to be moved can be computed from the descriptions alone. A list of \(O(\lambda)\) changed short page contents also fits in this argument, while their actual scattered accesses are charged. Long digit transfers and retrieval cost bounded work per occurrence separately. All counts, floors, ranks and assignments can be tabulated in \(2^{o(k)}\) time and bits. Indeed b child counts or indices fit the description. Enumerate their tuples, using exact products of polynomial bit length in k, including to test powers with log thresholds by squaring rational quantities when needed for half exponents. Rank and unrank one light set by enumeration. Complete the tables on malformed arguments by defaults. The group lists of \S{}2 take \(O(b\log k)\) description bits even when all pages are used. The order of affected children at a level and resulting sets are functions of these same descriptions. The full static tree has only polynomially many nodes in k. All-zero populations and their fields can be encoded as a default root in this same allowance.

\textbf{Overwrite.} With the head unchanged, replace the short value and long digit in bounded time. No population, branch classification, length, directory or matching changes. The literal rank of only one light child can change. Its bit interval has length \(O(K)\), including any portion in a separate tail. Rewrite its bounded number of pages, then the appropriate fields and indices on the path. Write the long digit at its old address.

In total, given its root prefixes the code takes worst time \(O(1)\) to test a head and retrieve both its value parts if present, \(O(1)\) to overwrite and \(O(\log k)\) to insert or delete. It uses polynomially many bits in k of charged scratch. Use \hyperref[ch:packing]{Packing} for the bounded limb arithmetic. Multiply the fixed radices of \S{}\S{}4--5 within a root. The S factors cancel except for \(1/S\). All ceilings on fixed fields together lose \(o(1)\) bits, since each affected unrounded radix is exponentially large in K. Including the root count and index, the chain of fragments of Packing gives a fixed cost of \[
                     W\log(z/(z-1))+O(k).
\] There are only polynomially many runs in k within the root. An actual count m requires prefixes of m long slots and \(\lfloor m\log A/q\rfloor\) q-bit slots. The two applications differ in the way these prefixes are supplied.

\subsection{Two choices before the permutation}\label{ch:shapes}
We now give the common interface for randomized service, before deciding how to handle a failure of a local test. We want \(O(\log^*n+\log t)\) work on an edit and bounded work on lookup, where \[
 \begin{gathered}
 k=\lceil\log n\rceil,\quad \lambda=\lceil\log k\rceil,\quad
 1\le R\le n,\qquad t=\lceil n/R\rceil\le k^l,\\
         n<U,\qquad \max(U,V)\le2^w,\qquad w\le a\log n .
 \end{gathered}
\] Here a and the positive integer l are fixed. Increasing l covers any fixed logarithmic power, including fixed multiplicative constants. Use the addressability and table conditions of \hyperref[ch:placement]{Placement}. When \(x=U/n\le1+1/V\) use \hyperref[sec:packing-the-dense-range]{Packing} directly. Its strict surcharge fits. Below let \(x>1+1/V\).

\unithead{shapes-internal-names}{Internal names}{Internal names}
Each choice has \(G=g^2\) roots, \(g=\lceil\sqrt{n/M}\rceil\), with nominal population M. It gives integral W possible heads at a root, \(P\) tails per head and universe size \[
          X=GWP=GMz,\qquad y=W/M,\qquad z=yP\ge x .
\] Use the first U labels as inputs to a permutation of \([X]\). Read an output name as root, head and tail in this order. The roots are the \textbf{same size}. In particular the permutation can use a rectangle \(g\) by \(gWP\). Each side has size at least \(n^{2/5}\) eventually. One has \(GM=n+O(\sqrt{nM}+M),\ y\ge1+1/M,\ X\le n^{a+2}\).

A root passes or fails a test on the set of its names, independent of the values or physical assignments. Failure persists on supersets. A passing root has count at most \(c=M+\Delta\) with \(\Delta=\Theta(M^{2/3})\). A passing set supports a test of proposed addition before storing the new element, and can be edited within the stated time when the result passes. Within this service an isolated value change costs bounded work. A query checks the complete name before replying. This includes the case of several names with the same head when admitted.

\textbf{Clusters.} At \(t\le 2k^{1/64}\) use Placement, including its K, \(M\sim k^{12}\), \(\Delta=k^8\), \(W=My\), record tests and tail-times-value digits. The head here specifies the cluster, leaf and head field of Placement. Its update bound uses \(\log K=O(1+\log t)\). Use \(m_0=14\) below.

\textbf{Unrestricted internal counts.} At \(t>2k^{1/64}\) we can afford \(O(\log k)\) work. Take b and K of \hyperref[ch:roots]{Roots}. Choose a fixed d so \(M=Kb^d\ge k^{3l+36}\), and a fixed integer \(m_0>(4+d)/16+3\). Put \(\Delta=\lfloor M^{2/3}\rfloor\). For a large fixed integer \(C>l+5\) choose \[
 \begin{gathered}
  P=\max(1,\lfloor x/k^C\rfloor),\qquad
  W=\lceil M x/P\rceil,\qquad y=W/M,\\
  J=\max(1,\lfloor V/k^{m_0+l+5}\rfloor),\qquad
  V_0=\lceil V/J\rceil,\qquad Z=PJ .
 \end{gathered}
\] Thus \(1<y\le2k^C+1,\ x\le z<x+P/M\) and W and \(V_0\) are polynomial in k. Give the quotient of a value v by J to the short part, and use long digit \[
                      \text{tail}\cdot J+(v\bmod J).
\] Apply Roots with its local ratio \textbf{equal to y}. We need \(A=(y-1)V_0\ge1\). For \(P>1\) use \(y\ge k^C\). For \(J>1\) use \(y-1\ge1/M\) and \(V_0\ge k^{m_0+l+5}\). Otherwise use the density test.

Reject a repeated head and any count above c. There are no other tests. Reserve c long slots and \(\lfloor c\log A/q\rfloor\) q-bit slots in this root, packed as in Roots. If \(c>W\) the excess is harmless. Both actual prefixes fit. Inserting a different tail at an occupied head would fail, even though search on it gives absence. A value change preserves the tail.

\unithead{shapes-common-prices}{Common prices}{Common prices}
In both choices \(M<k^{m_0-1}\) eventually. Use the scales \[
       h_0=2^{m_0\lambda},\qquad
       E=\lfloor n/k^{2m_0+l+60}\rfloor .
\] Thus \(c<h_0,\ E<n,\ M(E+1+k\sqrt n)/n=o(1)\). Also \[
      (G+E)k+k^4 h_0^2 E+\operatorname{poly}(k)=o(n/t).
\] Choose all constants before the data. Write F for the number of bits reserved for one passing root, and use \(\phi(u)=u\log u-(u-1)\log(u-1)\). The two useful inequalities are \[
 \begin{aligned}
      GF&\le B+n/(2t)+o(n/t),\\
      GM(\phi(z)+\log V)+O_a(G(\Delta+1)k)
                      &\le B+n/(8t)+o(n/t).
 \end{aligned}                                                \tag{1}
\] For clusters these follow from \hyperref[sec:placement-reservation-per-root]{the reservation estimate}, including its calculation of \(\phi(z)\). In the second choice the fixed fields and two prefixes in Roots give \[
  F\le W\log(y/(y-1))+c\log(AZ)+O(k)
    =M(\phi(y)+\log(V_0 Z))+\Delta\log(AZ)+O(k).
\] When \(J=1\) there is no value rounding. Otherwise \(V_0J/V\le1+k^{-m_0-l-5}\). When \(P=1\), concavity gives \(\phi(y)-\phi(x)\le\phi(1+1/M)=o(k^{-l})\). For \(P>1\), use Placement's bounds on \(\log(eu)-\phi(u)\) to get \[
        \max(\phi(y)+\log P,\phi(z))-\phi(x)
                \le(\log e)(1/x+P/(Mx))=o(k^{-l}).
\] Since \(\log(AZ)=O_a(k)\) and \(k\Delta/M=o(k^{-l})\), use \(B\ge n(\phi(x)+\log V)-O_a(k)\) as in Placement. This proves (1). Radix lengths, powers and upper estimates within a bit are computed as there.

\unithead{shapes-if-all-records-are-supplied}{If all records are supplied}{If all records are supplied}
For any root with at most \(c+1\) records in scratch the tests, extraction from a passing representation and rebuilding on a passing set take a fixed polynomial in k of work and bits. In the cluster case compute the distinguishing prefixes, scores and assignments directly. In Roots compare actual heads and test the count. For extraction traverse children of positive count only. A light child gives its whole set and short values. At each of the boundedly many levels at most \(O(1+c)\) nodes with records need inspection and b child entries per such node suffice. Obtain the long digit of each head by lookup. In either algorithm start with the encoded empty template and rebuild by insertion in any order. Fixed images, including the empty template, have \(O_a(Mk)\) bits eventually and their layout and requested default words are available in bounded time from the design.

This keeps the exponent of the polynomial in the cost of an exceptional change \textbf{independent} of the head exponent C in the second case. The number of levels in Roots can depend on C but is constant. No scan of W or of the complete tree is needed in an operation. We can therefore ask for any sufficiently small inverse polynomial in k for the expected local failure cost before choosing C.

\subsection{Which root can be expensive?}\label{ch:occupation}
In \hyperref[ch:shapes]{either layout}, fix distinct inputs before choosing the permutation. Let \(N_u\) count names at root u, bad if its admission test fails. For any fixed positive integers A and \(H_0\) we can arrange both bounds \[
 \begin{aligned}
 \mathbb E[(1+N_{u_*}){\bf1}_{u_*\ {\rm bad}}]&=O(k^{-A}),\\
 \Pr\left[\sum_{u\ {\rm bad}}N_u^2\ge E/100\right]&\le n^{-H_0}/2 .
 \end{aligned}                                                   \tag{1}
\] In the first line use up to \(n+1\) inputs with one distinguished, whose root is \(u_*\). In the second use up to \(n+E+1\) inputs. These are two tests on a \textbf{fixed} set at a specified position. The first pays for local changes and the second even permits quadratic reservations at roots that fail. Here \(H_0\) is a tail exponent, separate from Placement's head count. With unrestricted internal counts the head exponent C may depend on A and \(H_0\).

\unithead{occupation-a-permutation-of-a-rectangle}{A permutation of a rectangle}{A permutation of a rectangle}
Use \(X=a_1a_2\) with \(a_1=g,\ a_2=gMz\). Both are at least \(n^{2/5}\) eventually and \(n(1+1/M)\le X\le n^{a+2}\). For any fixed d and J we use a permutation whose images of each ordered tuple of at most d distinct positions have total variation distance at most \(n^{-J}\) from uniform distinct sampling. The same holds separately in the inverse direction.

Choose m the least power of two at least \((\lceil a\rceil+5)k\). Build a field of dimension m over the binary field by quadratic extensions. At each stage maintain a binary linear functional that vanishes on all \(x^2+x\) and takes value one on some T. Start with the identity and one. Then \(Z^2+Z+T\) has no root. Adjoin a root r and on \(u+vr\) use the old functional on v, with witness \(Tr\). The coefficient of r in the new square plus the input is \(v^2+v\). This proves the invariant and gives polynomial-in-k algorithms for individual products in preparation.

Each translation uses a fresh polynomial of degree below d with d independent uniform coefficients. Pad the argument to m bits, evaluate, and reduce the result as an integer modulo the target side. On at most d distinct arguments these field outputs are uniform independent by interpolation. Each residue has variation error at most \(X/2^m\le n^{-3}\) by counting preimages.

Use blocks of three cyclic translations \[
 s=u+h_1(v)\pmod{a_1},\qquad
 b=v+h_2(s)\pmod{a_2},\qquad
 r=s+h_3(b)\pmod{a_1}
\] on \((u,v)\), returning \((r,b)\). Each block is exactly invertible on every draw. On a tuple as above, couple each translation's values on distinct arguments to independent uniform residues, reusing repeated arguments. This costs at most \(3dn^{-3}\) in error by stage independence. Now two first coordinates s collide with probability at most \(1/a_1\) since equal v preserves unequal u. Given distinct s, the second coordinates b are independent uniform. Given also distinct b, the final r are independent uniform. Couple to independent pairs by replacing the b's by fresh uniform samples if the first test failed, and replacing the r's if either failed. The chance of a replacement is at most \(\binom d2(1/a_1+1/a_2)\). Repeated full pairs under independent sampling cost at most \(\binom d2/X\). These bounds apply also to the inverse block by reversing and negating independent functions.

On tuples without repetition, the uniform law is stationary for a mixture of permutations. The distance between any two rows of the actual transition is therefore at most \(n^{-1/3}\) eventually, by the two individual bounds relative to uniform. Applying the transition multiplies any variation distance by at most this factor. Remove the common mass and use convexity on the remaining two mixtures of rows. Consequently \(b_0=\lceil3J\rceil+1\) independent blocks suffice, including with the true residue bias.

Exactly \(3b_0dm=O(k)\) independent fair bits suffice per sampled permutation. Count all of them again as kept bits in the separate space charge. Choose a small dyadic \(\gamma>0\), \(2\gamma<\delta\) for the table exponent in Placement. Split each field argument into boundedly many pieces of \(\lfloor\gamma k\rfloor\) bits, padding the last. For each pair of piece positions tabulate the product of the two embedded pieces. Bilinearity gives the whole product by exclusive or of these entries. Thus ordinary polynomial evaluation and its surrounding limb arithmetic take bounded time, forward or backward, without a field instruction. Together with all indices, constants, program data, copies and padding the cost for storage, preparation and temporary design bits is separately \(O(2^{2\gamma k}\operatorname{poly}(k))\). Evaluation requires no further draws. These costs can also be paid during updates when a new permutation is prepared.

\unithead{occupation-comparing-increasing-costs}{Comparing increasing costs}{Comparing increasing costs}
In the local test, fix the image e of the distinguished input. In the global test, distinguish none. In an auxiliary experiment force e occupied if specified and include every other position independently with probability \[
                p=(n+E+1+\lceil k\sqrt n\rceil)/X<1.
\] Use \(\mathbb E_e\) for this law, including the unforced case. The strict inequality follows from \(X\ge n(1+1/M)\) and the choice of E. Suppose F is nonnegative and increasing on sets containing the forced position if any. It may depend on e. Suppose a polynomial Q in position indicators bounds F above on all those sets. For fixed bounds on degree and polynomial-in-n absolute coefficient sum we may choose the tuple order d and accuracy exponent J sufficiently large to have \[
              \mathbb E[F\mid e]\le2\mathbb E_e Q+n^{-H_0-4}   \tag{2}
\] for the actual permutation. Omit the conditioning in the global test. Q need not be increasing.

Order the other inputs starting with the remaining tested ones, independently of setup. Include the first j, where j is an independent binomial with the number of unforced positions as its trial count and probability p. Its mean is at least \(n+E+1+\lceil k\sqrt n\rceil-1\), variance at most \(2n\). It covers the required list size with probability at least half. On that event Q on the enlarged set bounds F on the original one. It is otherwise still nonnegative. Thus twice its mean suffices.

For given j a monomial tests whether a bounded number of specified positions are hit. This and the conditioning event are predicates on the inverse permutation at at most \(\deg Q+1\le d\) distinct arguments. Numerator and denominator differ from uniform-permutation probabilities by at most \(n^{-J}\). The denominator is at least \(1/(2X)\) eventually, giving conditional error at most \(4Xn^{-J}\) per monomial. Sum against the absolute coefficients. Under a uniform permutation, mixing over j gives exactly the independent law. This proves (2), also when fixed permutations are composed on either side of the sampled permutation. In particular one independent intact factor in a product suffices, by fixing the other factors first.

\unithead{occupation-polynomials-for-the-placement-test}{Polynomials for the placement test}{Polynomials for the placement test}
All the following moment estimates use the independent experiment. Write \(\|Z\|_h=(\mathbb E_e|Z|^h)^{1/h}\). For mass r in one tree or in a whole root, the count m has mean \(\nu\le r+2\) since the number of positions is \(rz\), \(GM\ge n,\ r\le M\) and \(M(E+1+k\sqrt n)/n=o(1)\). For any fixed positive integer h, \[
             \|m-\nu\|_{2h}=O_h(\sqrt r),\qquad
             \|m\|_{2h}=O_h(r).                                \tag{3}
\] Indeed singleton indices vanish on expanding the centered moment. At each of at most h distinct random indices the absolute moment of order at least two is at most the occupation probability.

Only the next cluster argument and the first case below use \hyperref[ch:placement]{Placement}'s detailed notation, including H for the number of heads in a leaf. We construct a nonnegative polynomial \(D_i\) for each cluster, depending only on its positions, that dominates (1) of Placement. For every fixed positive integer h it satisfies \[
 \deg D_i\le4,\quad
 \mathbb E_e D_i\le S(b_*+1/(8t)),\quad
 \|D_i\|_h=O_h(S\lambda).                                    \tag{4}
\]

\textbf{Heads and prefixes.} If \(P=1\) use exactly the constant \(h_i\), with excess \(O(S\log(H+1)/K+\log(H+1))\) over \(S\phi(y)\). Otherwise bound the multiset length by \[
                m_i\log(1+y)+Sy\log(1+1/y)+1 .
\] Use the coefficient bound from \((1-u)^{-Sy}\) at \(u=1/(1+y)\). Its mean is at most \(S\log(ey)+O(S/y+\log(y+1)+1)\) and (3) gives the norm.

For distinct positions v and r in a common group put \(a_{vr}\) equal to one plus the binary common prefix length of their tails. For occupation indicators I, the polynomial \[
                J_i=6\sum_{\{v,r\}} a_{vr} I_v I_r
\] over these unordered pairs bounds \(3Z_i\). Each nonsingleton prefix length is the largest relevant weight. We have \[
                 \mathbb E_e J_i=O(S/y),\qquad
                 \|J_i\|_h=O_h(S).
\] In fact a uniform tail agrees in at least j initial bits with a fixed one with probability at most \(2^{1-j}\) up to its full length. Set the weight to zero for identical tails. Thus products of h weights on independent uniform vertex tails have bounded mean by Hölder, allowing repeated edges and one prescribed tail. In the expansion of \(J_i^h\) identify equal vertices. For a graph with v vertices and c connected components there are at most \((Sy)^c\) ways to choose groups. Sum weights over the tails by dropping distinctness, keeping the original factor \(p^v\) for distinct positions. Since \(Pp\le2/y\), the bound is \(O_h(S^c y^{c-v})\). If one vertex is e, fix its group and tail and remove one factor p, for \(O_h(S^{c-1}y^{c-v})\). There are boundedly many patterns, \(c\le h\) and \(v\ge2c\). For h equal to one use \(c=1,v=2\). This proves both estimates including the empty sum when \(P=1\).

\textbf{Assignments.} Use the following majorants, writing \(\nu_r\) for the actual mean at the indicated node of mass r.

\begin{itemize}
\item
At a leaf, \(64(m-\nu_K)^4/K^2\) covers the rounded permutation cost. Above \(2K\) we have \(m-\nu_K\ge m/4\) and the cost is at most \(m^2\). The total norm over leaves is \(O_h(S/K)\) by (3).

\item
At a child of mass r use \(A_r=4\sqrt r+(m-\nu_r)^2/\sqrt r\) for \((m-r)_+\). This has norm \(O_h(\sqrt r)\). At its parent of mass s bound the ordinal width by \(4(\log(2+s)+m_s/s)\). Include the factor two in the score. By Cauchy--Schwarz at moment order \(2h\) the product has h-norm \(O_h(\sqrt r\log(2+s))=O_h(r^{5/8})\). Distribute each cost over its r ordinary slots. Along a slot path masses at least double, giving total norm \(O_h(SK^{-3/8})\) by the triangle inequality.

\item
Use \(A_S\) for the crossing excess, including the coefficient in (1) of Placement. The norm contribution is \(O_h(\lambda\sqrt S)\).

\end{itemize}
The sum of the stated bounds defines \(D_i\). The degree and norm in (4) follow. For the mean use \(t/y\le1/C\) in the multiset case, \(H\le K^8\), \(t\lambda/\sqrt S=o(1)\) and \(t\log(K+1)/K+tK^{-3/8}\) uniformly small for large D. Choose C and then D using the first-moment estimates. They need no dependence on the moment order subsequently used.

\unithead{occupation-a-single-badness-test-in-each-layout}{A single badness test in each layout}{A single badness test in each layout}
We need a polynomial \(T_u\), nonnegative and at least one on every failure of the test at u. For each sufficiently large fixed B' we will have \[
                    \mathbb E_e[(1+N_u)^2 T_u]\le k^{-B'}
\] and polynomial-in-k bounds for all fixed moments. Here and in (1) the constants are uniform in the choice of e.

\textbf{Clusters.} Use a sufficiently large fixed positive integer j. At root u let \(\nu_u=\mathbb E_e N_u\) and put \[
 T_u=\left(\frac{N_u-\nu_u}{k^8/2}\right)^{2j}
    +\left(\frac{\sum_{i\in u}(D_i-\mathbb E_e D_i)}
                         {M/(8t)}\right)^{2j}
    +\sum_{i\in u}\left(\frac{\lambda(m_i+J_i)}
                                 {\theta k}\right)^{2j}.
\] This is nonnegative and at least one on every failure by (4), (2) of Placement and the two local caps. Use the same score formulas even outside the legally storable ranges.

From (3), independence between clusters, and the triangle inequality, \[
 \|T_u\|_h=O_{h,j,\theta}\left(
       k^{-4j}+\left(\frac{S\lambda^2 t^2}{M}\right)^j+
       \frac MS\left(\frac{S\lambda}{k}\right)^{2j}\right).
\] For the middle term expand the centered moment of order \(2hj\). Only products on at most hj clusters remain since singletons vanish. Each product has expectation bounded in absolute value by \(O_{h,j}((S\lambda)^{2hj})\). This gives the displayed term. The full bound is at most \(k^{12-j+o(1)}\) for large fixed j. Taking j sufficiently large gives the required bound by Cauchy--Schwarz.

\textbf{Unrestricted internal counts.} Let \(D_u\) count unordered pairs of names with equal head at u. Put \(\nu_u=\mathbb E_e N_u\) and \[
        T_u=D_u+\big(2(N_u-\nu_u)/\Delta\big)^{2j}.
\] Indeed, \(\nu_u\le M+2\) and \(\Delta=\Theta(M^{2/3})\). By (3) the second term has h-norm \(O_{h,j}(M^{-j/3})\). For \(P=1\) there are no pairs. For \(P>1\) the forced position costs at most one extra partner sum, so \[
      \mathbb E_e D_u=O(WP^2p^2+Pp)=O(M/y)=O(Mk^{-C}).
\] Here \(Pp\le2/y\) as above. Since \(D_u\le N_u^2\), \[
      \mathbb E_e[(1+N_u)^2D_u]
         \le(\mathbb E_e(1+N_u)^8\cdot\Pr_e(D_u>0))^{1/2}.
\] Choose C and j sufficiently large. All fixed moments of the weighted polynomial are again bounded by polynomials in k.

\unithead{occupation-from-one-root-to-all-roots}{From one root to all roots}{From one root to all roots}
Apply (2) to the increasing local cost with majorant \((1+N_{u_*})T_{u_*}\). Take \(B'>A+1\). Average over the distinguished image to prove the first bound of (1).

For the global test use the unforced law. Take B' also large enough that \(Y_u=N_u^2 T_u\) have means summing to at most \(E/200\). These variables are independent over the roots in this experiment. For \(h=H_0+4\), the polynomial \[
             \left(\frac{\sum_u(Y_u-\mathbb E_eY_u)}
                                    {E/200}\right)^{2h}
\] majorizes the overflow indicator. Its expectation is \(O(G^h\operatorname{poly}(k)/E^{2h})=n^{-h+o(1)}\)\kern-.04em, by vanishing singletons. The event is increasing, so (2) gives the second bound of (1).

Both majorants have bounded degree. The numbers of positions, pairs and tree nodes are polynomial in n. The scalars and reciprocal scales are bounded by fixed powers of n. Fixed-order products preserve polynomial bounds on the absolute coefficient sum. Centering at most doubles it. This justifies the choices of d and J in (2). No assertion conditions on an actual queue, placement history or previous costs.

\clearpage
\subsection{Exact operation even when many roots fail}\label{ch:exceptions}
Use a single permutation sampled at setup as in \hyperref[ch:occupation]{Occupation}. Under \hyperref[ch:shapes]{the two layouts} we obtain \(O(\log^*n+\log t)\) expected instructions at each position, constant expectation for read-only lookup and overwrite, and constant worst initialization. No operation can refuse. These bounds sum over any prescribed list. Charge even registers within \(B+R\) bits. Below \(x>1+1/V\), since the dense method handles the other case.

Let \(J=\sum_{u\ {\rm bad}}N_u\). This total and each badness test depend only on the current keys in their permuted positions. For a root at count at most \(c+1\) we may use \hyperref[sec:shapes-if-all-records-are-supplied]{extraction and rebuilding}, even on an edit taking a root across the admission boundary.

\unithead{exceptions-two-representations}{Two representations}{Two representations}
\begin{itemize}
\item
When \(J\le E\), keep G equal regions of F bits for the good-root algorithm. A bad root ignores its region and uses a linked list of actual positions and values, in position order, in a separate pool of \(E\) nodes. Use a strip of \(O(G)\) words for types, counts and ends. Maintain J and a pool cursor with a stack of recycled slots.

\item
When \(J>E\), keep all roots packed on one tape in order. The strip gives counts and lengths. Keep no active lists. Within a root use chunks of M through \(2M\) consecutive records, with a single shorter chunk allowed when necessary. An empty root has none. A chunk stores count, length and extreme positions in \(O_a(k)\) bits. Store the subset rank of its positions in their inclusive interval and all values in position order as one base V integer, rounding each field once.

\end{itemize}
All chunk arithmetic uses polynomial time and bits in k. For j positions among b with zero-based indices the number having first position below i is \(\binom bj-\binom{b-i}j\). Recurse after the chosen position, using binary search in \(O_a(k)\) trials per position for the inverse. Use falling products of length \(O(M)\) and exact divisions. Counts or endpoints in an enormous root still have \(O_a(k)\) bits. This procedure never needs the rank of that entire root at once.

\unithead{exceptions-the-peak-through-conversions}{The peak through conversions}{The peak through conversions}
For j records in u roots the product of chunk subset radices is at most \(\binom{uMz}j\), since their intervals are disjoint. Binomial probability at \(1/z\) gives \[
        \log\left(\binom{uMz}j V^j\right)
        \le uM(\phi(z)+\log V)+(j-uM)\log((z-1)V).
\] Here \(z\ge x>1+1/V\), so the last term is nonpositive for the whole tape since \(j\le n\le GM\). For a single root with \(j\le c\) it is at most \(O_a((\Delta+1)k)\). There are \(O(G+n/M)\) chunks in total, a bounded number in a root below this cap. By (1) of \hyperref[sec:shapes-common-prices]{the common prices}, both the global packed bound T and the total for G equal packed reservations of capacity c are at most \(B+n/(8t)+o(n/t)\). Use F equal to the larger of the good-root and single capped packed reservations. Since both are uniform, \[
                         \max(GF,T)\le B+n/(2t)+o(n/t).
\] The estimates use physical rounded lengths, with conservative integer thresholds from the logarithm procedure in Placement. Computing B is unnecessary.

A total length bound alone would not prove that conversion can be done in place. Let \(A_0=C_0 Ew\) bits for a sufficiently large fixed constant. For \textbf{any} chunking allowed above, every map with \(J\le E\) satisfies \[
       \text{packed length of first i roots}\ \le iF+A_0 .       \tag{1}
\] Indeed good roots fit F each and any nonempty root has packed length \(O_a(N_u w)\) including its chunk headers.

Use \(\max(A_0+GF,T)\) bits, starting the fixed regions at \(A_0\) but the tape at zero. The guard, strip, pool, controls, alignment and workspace together cost \(O_a((G+E)k)+\operatorname{poly}(k)=o(n/t)\). This includes charged copies of any root with at most \(c+1\) records, a bounded number of chunks, every arithmetic operand, register, transfer list and work array in use. Thus the strict ceiling holds since \(n/t\le R\). Align the read-only-call scratch separately and use the actual short end. Compute bit offsets by bounded limbs and divide before physical addressing. For example, the stated single-bank guard is automatic for \(U\ge(1+c')n\) at fixed positive \(c'\). When \(U\le4n\) use \(B\le U+nw+1\), otherwise \(B\le2nw+O(k)\).

Initialize mode, J, the pool cursor and free head directly. For the fixed regions and their strip use separate cuts as in \hyperref[ch:packing]{Packing}, with repeated public empty templates. Each template is polynomial in k and its requested word is available by division and indexing. The pool needs no clearing. Initialize the cuts and explicit ends in constant work. Always preserve current neighboring bits when writing a field. A full conversion can afford to materialize every block through the extra writes of Packing.

\unithead{exceptions-calls}{Calls}{Calls}
Permute the given key, keeping the exact full position. Lookup and overwrite find its digit in its actual representation without a mode change. In a list one may scan, and on the tape one may scan the lengths and decode the single candidate chunk. Queries do not write the dictionary.

In ordinary mode a unit edit first tests the target root and the new J. At a good root use its local code, which decides even a failed proposal before needing space for it. At a list root a proposed count above c suffices for failure. Otherwise it has at most \(c+1\) old records, so scan and test in scratch.

If J stays within the pool bound, change just that root.

\begin{itemize}
\item
If it remains good use the fast local operation.

\item
If it remains bad edit the sorted list. If it becomes bad, enumerate the former good root, perform the edit in scratch and install its list.

\item
On becoming good rebuild in a completely initialized region from the edited small set. Release its old list. No edit needs more than the larger endpoint number of pool nodes.

\end{itemize}
The time at a list or a change of type is bounded by \(O((1+N_u^{\rm old}+N_u^{\rm new})\operatorname{poly}(k))\). An unrestricted population need only be streamed.

If J would exceed the bound, first pack the \textbf{unchanged} map. Finish both cuts, then process roots from left to right. Save a good root in scratch and append its chunks to the packed prefix. Stream a list root in chunks from the separate pool, using its count to choose legal lengths. By (1) no output reaches an unprocessed fixed region. Reuse each strip entry only after consuming its old contents. Now do the edit once on the tape.

On a packed edit, decode the affected chunk and at most one neighbor. An insertion in a gap can use an adjacent chunk. Split on overflow and on underflow combine with the neighbor, splitting evenly again if needed. Allow the empty root or a lone short chunk. Save all replacements, move the suffix from its end on expansion and from its start on contraction, then publish the replacements and lengths. This uses at most the larger of the two total lengths plus the paid scratch.

To recompute J scan roots by their counts and test only roots at or below c in scratch. If \(J\le E\), reset the pool and expand from right to left. Save a good root's chunk data before installing its fixed image. By (1) this begins at or beyond the remaining packed prefix. Locate a bad root by its length from the right and stream its chunks left to right to the separate pool. Its fixed region can remain ignored. Fill the strip in processed indices. Restore both cuts at their fully materialized ends. These conversions and even full scans cost \(O(n\operatorname{poly}(k))\). They occur only if an actual endpoint has \(J>E\).

\unithead{exceptions-expectation-and-resources}{Expectation and resources}{Expectation and resources}
At a prescribed call take the union of both endpoint sets and the operand, distinguishing that operand. This is a fixed list of at most \(n+1\) distinct keys independent of the permutation. Badness is increasing, so on that list the two costs tested in \hyperref[ch:occupation]{Occupation (1)} dominate respectively the local population on a local exception, with one added, and the global overflow indicator at either endpoint. Indeed \(N_u\le N_u^2\) and we take \(H_0\ge10\). No actual slot history is conditioned upon. Consequently the global exception adds \(O(n^{-9}\operatorname{poly}(k))\) to the expectation and the local one adds \(o(1)\) by choosing A above the fixed exponent of the local procedure. This choice is made before fixing the degree and accuracy of the permutation. Also choose A before the head exponent of the second layout. These later choices do not increase the polynomial exponent of an exceptional change.

This gives the claimed rate since in clusters \(\log K=O(1+\log t)\). In the second layout \(\log k=O(\log t)\). The deterministic fallback on every unfavorable outcome is finite and exact. Sum the unconditional estimates directly to obtain the expected total, including startup. With the earlier choices of table exponents, the combined shared bits, total setup instructions and additional temporary design bits each cost \(o(n^{\min(\epsilon,1/4)})\), and also \(o(n^\zeta)\) if using that address guard. Include the empty templates, strips' initial data, flags, layouts and chunk parameters, all polynomial in k. The only random choice is the permutation, at \(O(k)\) independent fair bits total including all setup draws, with no online draws.

\clearpage
\startsec{Constant-Time Lookups and Fresh Random Bits}{Renewal and random bits}
We use the admission rules of Section~\ref{ch:shapes}. First we build a queue that supports both service in arrival order and direct search by name. We next prove a conditional crash bound for a deterministic schedule of draws. We then change when bits are requested while preserving the distribution of the data used on each attempt. Section~\ref{ch:drawdetails} gives quantitative lower bounds on the number of draws.
\subsection{A queue indexed by name}\label{ch:waiting}
We will retry one waiting record on each update. The oldest must be accessible directly. At the same time a lookup may ask for any waiting record, and a deletion may remove one in the middle. We can bound a \textbf{sum of squares} of waiting populations, even when we do not have a useful bound on the maximum. Use this to size local tables. A separate test, on possible names at the \emph{current} update, will pay for the small indices inside the tables.

Use the parameters of \hyperref[ch:shapes]{Shapes}. Put \(P_0=2^{10}h_0^2 E\). Keep a FIFO with capacity E containing distinct internal names and their values. Support read-only lookup by name, overwrite, deletion by name, first extraction and append. Attach one of two colors at each append. A record keeps its color until removal, including through changes of its index. A reappend gets a new assignment. Each live color supplies a fixed function giving a \(2k\)-bit string on any name in bounded time. Change a function only when its color is vacant.

All operations, including initialization from arbitrary old bits and a possible refusal of an edit, use constant worst time. The caller handles undo. The index needs no random input beyond the supplied functions. Take \(0<\alpha\le\min(\epsilon,1/4)\), decreased for addressability if necessary. The shared bits, design work and extra design bits will each be \(o(n^\alpha)\).

\unithead{waiting-bins}{Bins}{Bins}
Keep up to \(k^2\) records of one bin in stable local slots. A slot holds the full name and a pointer to its global record for the value. Use a local free stack and a next-unused counter. Compare names as integers at a common \(O_a(k)\)-bit width.

Let \(b=\lceil k^{1/4}\rceil\). A node contains up to \(2b+1\) increasing keys by reference to slots. Include relative child slots if internal. For each adjacent pair keep the length of their common binary prefix at the fixed key width. Include the count. A bounded number of these lists together use \(O_a(b\lambda)=o(k)\) bits. In any consecutive sublist of at least two keys the least adjacent length l occurs exactly once. All keys there agree in their first l bits, then the bit at \(l+1\) separates the zero side from the one side at that pair. Thus the lengths specify a binary tree without the skipped bits.

Given an operand x, take its indicated side at each split until reaching a key y. This maximizes the common prefix with x. If x differs before a split all keys then under consideration tie, and otherwise the chosen side agrees through the split while the other does not. Read y and compare for equality. If different, find their common length d with the leading bit service of \hyperref[ch:packing]{Packing}. All keys sharing that prefix form a consecutive group about y, extending exactly across adjacent lengths at least d. Every key in the group has y's next bit by maximality. Therefore x belongs immediately before or after the group among the listed keys, as decided by comparison with y. This gives both rank and inclusive predecessor, allowing a missing predecessor.

Use a sufficiently small fixed dyadic \(\eta>0\). For each of the boundedly many chunks of \(\lfloor\eta k\rfloor\) bits of x, tabulate on the node and that chunk the bits at requested split positions in it, with zero elsewhere in the vector indexed by adjacent pairs. Combine by Boolean or. A table on that vector and the node does the complete descent. After the one full comparison a table on the node, index and d gives the endpoints. Include singleton and empty cases. No table takes a complete record as argument.

Inserting, deleting or replacing one entry, splitting a list, or joining a bounded number of consecutive pieces preserves all internal adjacent lengths of the kept pieces. At each new junction read just the two boundary records to compute the missing length. Use tables on the packed lists, local indices and new lengths for these manipulations. Temporary lists of up to \(4b+2\) entries fit the same asymptotic argument. Allocate a bounded number of words per node and rewrite the whole descriptor. No child stores its parent's current address or its ordinal. At most \(\eta k+o(k)\) input bits and boundedly many words of output suffice. Choose \(2\eta<\alpha\) and smaller if needed. Enumerate all inputs in \(O(2^{2\eta
k}\operatorname{poly}(k))\) time and at most that many bits in either account. Use loops bounded by polynomials in k, returning defaults on malformed descriptions. At runtime all arithmetic and addresses use Packing.

\textbf{Height and changes.} Use a B-tree with all leaves at the same depth. Leaves list the references to records, each once. Each internal node lists the minimum record of each child together with the child slot. Nonroot nodes have b through \(2b\) entries. The root can be a leaf of size 1 through \(2b\) or have 2 through \(2b\) children. Height is \(O(1+\log_b(k^2))=O(1)\). Descend to the child at the inclusive predecessor or to the first if there is none. Save the visited path and local ordinals. At a leaf check the whole key.

Insert at the computed position. Split an overflow into b and \(b+1\) entries and replace the old child by two in its parent. On deletion at size \(b-1\) choose an adjacent sibling in the same parent. Borrow its bordering entry if it has more than b, otherwise merge to size \(2b-1\). Recompute the affected minima at every visited parent, even if its size did not change, using the first entry in each changed child's final descriptor. Changes to a parent concern at most two adjacent child entries. Use the same junction rule there and on the child lists. Include a split at the root creating a new root, collapse of a unary root and removal of the last record. No visit to all referenced children is made. During deletion hold the removed record until references on the path have been repaired. For insertion check the bin count first. This gives bounded full reads and writes per visited level including adjustments and all local copies.

\unithead{waiting-stable-positions-and-changing-indices}{Stable positions and changing indices}{Stable positions and changing indices}
Allow \(O(k^2)\) words per bin. Give nodes local slots too, from their own stack and counter. Settled trees use fewer than twice as many nodes as records by branching. A bounded number of extra slots covers all intermediate splits. Store no pointer from a child into its parent's list.

A direct array on a domain of size r is easy to start empty. Keep a dense active prefix of (index, data) pairs with its length, and a separate inverse index. Validate an inverse by testing range in the prefix and comparing the stored index. Append on activation and fill an erased position by the last pair, repairing its inverse. A stale inverse cannot certify a false entry. Set only the length at initialization.

Use E stable global record positions with previous and next links in global FIFO order. Use next-unused counters and stacks of freed positions. Use the direct array on G roots, with a handle for each nonempty root. Keep its record count s. The handle leads to one or two tables.

A table of scale m, a power of two between \(h_0\) and \(2^k\), has \(2m^2\) bins. Use the color and the first \(2\log m\) bits of that color's string. Each bin when nonempty has a sorted tree for at most \(k^2\) names as above. Its record slots are stable references by \textbf{local} number within the bin. Store in each occupied slot the full name and a pointer to the global FIFO record for the value. Thus node indices and adjacent common-prefix lengths use \(O(\lambda)\) bits each even when m is large. A lookup tests both available colors and both tables if present. For a bin insertion check its count before writing. Overflow can cause refusal. There is never an approximate answer.

Use a dense active prefix with validated inverse indices also for the bin directory of each table. Use the bin number itself to address a fixed separate tree area inside the table. On the first entry in a bin initialize the tree and allocator counts. The last removal invalidates the bin. One doubly linked list per table threads the global records currently indexed there. These list links are distinct from the FIFO links. Moving a record between tables unlinks it and relinks it using stable global positions, removes and reinserts its name in the two bins, and leaves its value and FIFO position unchanged. The old bin can be recovered by its name and color. Changes of s count FIFO insertions and deletions within this root only. A migration updates no other root. Testing a proposed insertion or moving a name uses a bounded number of tree edits. Initializing an empty table sets just counts and list ends, with no full clearing.

\unithead{waiting-size-changes-and-reservations}{Size changes and reservations}{Size changes and reservations}
For each scale m reserve \(\lfloor P_0/m^2\rfloor\) chunks of that scale, each for one complete table. Computing indices and offsets uses bounded-word arithmetic. If the requested pool is empty, refuse before using it. Include scales with zero capacity in this rule. Pools have next-unused counters and free lists. Their controls at the \(O(k)\) scale indices can themselves use an active prefix with checked inverse, initializing each control on first use. This needs a constant number of initial words written. The storage for the whole queue, controls, directories, lists, scratch and all real padding is \[
 O\big((G+E+k)k+kP_0k^3\big)=o(n/t)\ \text{bits}.
\] This uses the common price bounds of Shapes. Include scale offsets and bounds among the design data.

Allocate a first table at \(h_0\) for the first record in a root. Release the root on losing its last record. Otherwise, with one table at m, insert or delete in place. When the new count s reaches \(2m\), or reaches \(m/2\) for \(m>h_0\), request a new empty table at scale \(z=s\). Keep the old table too. All future new records go to the new table. Each \textbf{subsequent} unit count change edits the indicated table and moves up to four remaining old records, from the old list head to the new table. Release the old table on exhaustion. A color function remains fixed on all records still using it. No time is needed at the root on operations elsewhere. This rule applies to unit changes one at a time even within a tick.

Here z is a power of two between \(h_0\) and E if the count test passes, and divisible by four. At most \(z/4\) subsequent changes are needed. Throughout that job the count stays in \([3z/4,5z/4]\), including the last edit before its moves. It never hits a new trigger for z and never reaches zero. When settled the count stays strictly below twice the scale and above half of it unless the latter scale is \(h_0\). Thus with count s and any present table of scale m, \[
                     s\le 3m,\qquad m\le4\max(h_0,s).           \tag{1}
\] These bounds hold also with a prospective new table. With a removal of the very last record the old scale is \(h_0\). Using the requested count for the first insertion and including a just-emptied table pending release costs at most one extra minimum-scale table. No fresh allocation overlaps a still unreleased deletion at another root.

Write \(s_u\) for the present queue counts, including a prospective change. With \(\sum_u s_u^2\le E/2\) we cannot exceed E in total or exhaust any needed scale pool. Indeed summing the requested and held squared scales using (1) gives at most \[
              32\left(h_0^2 E+\sum_u s_u^2\right)+h_0^2<P_0.
\] The bound is by total weight, so the integer floors at each scale cause no loss. It is sufficient for the queue to check physical availability on each allocation, the total count before an append, and the local bin counts on insertion. It need not evaluate the sum of squares.

\unithead{waiting-testing-possible-names}{Testing possible names}{Testing possible names}
Use the fixed integer exponent \(H_0>1\) of \hyperref[ch:occupation]{Occupation}. Give each color in use an independent random function with the following marginal law, independent of the \textbf{main} permutation. The test does not assume independence of the functions from the particular records eventually in the queue.

Let \(L=4(H_0+10)\). Use the binary field construction and product tables of Occupation, with dimension b the least power of two at least \[
                  (\lceil a\rceil+4L+14)k .
\] Draw two uniform independent field elements \(\rho,\xi\), using exactly \(2b\) independent unbiased bits for the function. For a fixed nonzero binary linear functional l use at name x the bits \[
                  l(\xi\rho^{2kx+j}),\qquad 0\le j<2k,
\] including \(\rho^0=1\).

Any nonempty parity has absolute sign expectation at most \(\delta=2^{-(4L+8)k}\). Indeed the exponents are distinct and below \(2^{(\lceil a\rceil+4)k}\). Their monomials give a nonzero polynomial of degree below this bound. Outside its roots at \(\rho\), averaging over \(\xi\) makes the parity fair. The elementary polynomial root bound gives the assertion. For any q specified distinct bits the probability of any given pattern is at most \(2^{-q}+\delta\), by multiplying q factors of the form \((1\pm(-1)^{\text{bit}})/2\) and expanding.

For each root let a set of possible names be supplied, fixed independently of the color functions. For all roots and scales m such that this set at the root has size at most \(8m\), test that fewer than \(k^2\) of its elements have the same first \(2\log m\) bits in each of the two functions in use. With just one function test only that one. The probability of any exception is at most \(n^{-H_0}/2\) eventually. To see this, write \(d=\log m,\ r=\lceil Lk/d\rceil\). Then \(r\le
k^2\). At this root and scale for one function the probability of even r matches at some bin is at most \[
                 m^2(8m)^r(m^{-2r}+\delta).
\] The first summand is at most \(2^{(2-L/2)k}\) since \(d\ge6\). For the second use \(r(d+3)\le2(L+1)k\) and \(d\le k\). Union over at most \(2G(k+1)\) tests. This applies also conditional on a fixed main schedule at the operation in question. No conditional estimate given survival or a queue configuration is asserted.

For evaluation choose a positive dyadic \(\eta<\alpha/4\), with \(\lfloor\eta k\rfloor\)-bit chunks and zero padding. At each chunk position i of x precompute \(\rho^{2kv2^{i\lfloor\eta k\rfloor}}\) for each chunk value v by repeated squaring and multiplication. Their product is \(\rho^{2kx}\), including x or \(\rho\) zero. Multiply by \(\xi\). The linear map from this element y to the bits \(l(y\rho^j)\) in order is evaluated by tabulation on each embedded chunk of y and exclusive or. Products use the bilinear tables on pairs of chunks. The numbers of chunks and operations are bounded for each fixed design. Together with all indices, copies, seed bits and padding, the costs of storage, design work and extra temporary design storage are separately \(O(2^{2\eta k}\operatorname{poly}(k))=o(n^\alpha)\). Loops with fixed padded bounds can be resumed by storing the registers and control between elementary instructions. Any online copy, its scratch and kept bits are charged dynamically.

\subsection{Changing the permutation without conditioning on the queue}\label{ch:stopping}
Take the nondense service of \hyperref[ch:shapes]{Shapes}, with \(t\le k^l\) for any fixed positive integer l. For any fixed \(\gamma>0\) we now attain the Model B bound with \(O(\log^*n+\log t)\) worst time per attempted update, and bounded worst time per read-only lookup. Every reply is exact. There are two reasons the proof works on an arbitrarily long prescribed list.

\begin{itemize}
\item
To avoid a bad choice forever, change the permutation gradually. At every instant an independent full factor remains in use.

\item
For the first refusal at a given tick we can exhibit an event determined by the semantic list and just three recent generations, \textbf{even though} the index in memory can depend on much older choices. This allows a conditional guarantee from estimates for fixed sets alone.

\end{itemize}
\unithead{stopping-the-schedule}{The schedule}{The schedule}
A tick is an attempted update, including a requested overwrite even at \(V=1\). Queries neither advance time nor draw. Supply the first generation at setup. For a fixed positive integer p use cycles of Q ticks unless stopped, with integer choices \[
 \ell>a+p+\gamma+8,\qquad Q=2^{\ell k},\qquad
 H_0>2\ell+\gamma+12.
\] One generation supplies a product of two independent main permutations from \hyperref[ch:occupation]{Occupation} and an independent color function from \hyperref[ch:waiting]{the queue}, both subsections using this \(H_0\). Its bit length is \[
     b_0=2b_{\rm main}+2b=\Theta(k),
\] with \(b_{\rm main}\) the exact draw length of one main permutation and b the field dimension for the color. Use the same schedule even when the queue is empty.

\begin{enumerate}
\item
At the end of each of the first \(b_0\) ticks of this cycle that complete, use one new independent bit. Build the next generation deterministically over the following n ticks, with a bounded instruction allowance per tick and idle padding. Total build work is \(o(n^\alpha)\) with \(\alpha\) as in the queue. Never use a partly built result.

\item
On completing this build switch the color of \emph{future} appends, alternating between two. Replace the first main permutation, then the second. Replace their translations one by one. A translation adds an offset at each fixed complementary coordinate. Its replacement takes \(2X\) elementary steps spaced n ticks apart, even for equal offsets. Leave n ticks or more between steps in different stages or cycles and place the first step after tick n.

\item
Finish with idle ticks up to Q. There are boundedly many stages and \(nX=O(n^{a+3})=o(Q)\). A first-cycle flag, parity and position in the cycle suffice. All counters, lengths and products have \(O(k)\) bits, with bounded \hyperref[ch:packing]{Packing} arithmetic. There is no persistent unbounded cycle number.

\end{enumerate}
For one translation work at each complementary coordinate in order. Let s be the modulus and d the difference of its new and old offsets modulo s. After the old translation apply the two reflections \(z\mapsto -z,\
z\mapsto d-z\), in that order, modulo s. Together they add d. Give each reflection one step per digit, swapping only at the smaller endpoint of each nontrivial pair. Distinct pairs of one reflection are disjoint. At a partial coordinate a mate computation and comparison of the lesser endpoint with the cursor implement either direction in bounded time. Inversion reverses the finished and partial reflections before subtracting the old offset. Finished coordinates use the new translation, future ones the old one.

A swap transposes two outputs just after the corresponding translation. Apply the subsequent bijections to both endpoints to get the transposition of final internal names. All unaffected names remain valid. The position in the stage determines all tests, independently of occupancy.

At each fixed instant in the schedule extended through any failures, at most one of the two factors is changing. Its old and new choices are independent of the intact factor. Fixing them, the changing factor need only be a permutation. This suffices for the estimates of Occupation.

\unithead{stopping-exact-service}{Exact service}{Exact service}
Divide occupied internal names between the main placement and the queue, storing true values. Each main root passes on its own records. Try a new record there first. On rejection append it to the queue instead. For removal, lookup or a value change consult both parts as necessary, checking full names. Deletion preserves admission. Values do not affect the tests. Only a physical cap violation in the queue can cause refusal, including during a resize on deletion. Lookup first computes the current image and never writes persistent data.

On each tick perform these steps in order.

\begin{itemize}
\item
Pop the first waiting record if any and try adding it as above. Any reappend uses the current color.

\item
Execute the external update under the entering permutation.

\item
Perform any scheduled transposition. If both names are present, exchange their values, keeping each name in its own part. If just one is present, save its value, remove that record and add the other name with the saved value. For neither, nothing changes. This handles unused inputs beyond U and full load. No index needs a duplicate name.

\item
Complete the planned preparation or collection, if any, and advance the controls.

\end{itemize}
The transposition precisely compensates for the new permutation. Induction from empty proves exactness. Apply persistent stores serially. Until the last possible refusal save each address and its old word, including for repeated addresses, allocator and migration writes. On refusal undo in reverse and stop. Reads during a tick use current words. The stack and transfers use separately charged scratch needing no undo. Collect no bits on refusal.

\textbf{Retirement.} At a switch, each waiting record has at most \(E-1\) predecessors. Each subsequent service removes one predecessor or the record itself before appending anything. Deletion only accelerates this and swapping two values leaves names in place. After E more ticks all old entries have gone or been reappended in the new color. Local index moves preserve color and FIFO order. Keep both functions readable until then, omitting unavailable colors from lookup. Leave at least E ticks between a switch and reuse of the older bank, and between switches. The idle interval suffices. Use two alternating writable banks together with the initial read-only generation. No scan is needed.

\unithead{stopping-two-fixed-tests}{Two fixed tests}{Two fixed tests}
Consider the prescribed list ignoring failures, with independent strings supplied to each generation even if never used. For a specified tick use these tests, with the optional initial trie of \hyperref[ch:coins]{Coins} understood to be empty unless used there.

\textbf{Window.} Take this tick and its E preceding ticks, truncated at the start of service. The external keys in the semantic map anywhere in the window, including its entering set, all ends and any trie keys, form a fixed set of size at most \(n+E+1\). Use the main permutation at \textbf{window entry}. By (1) of Occupation the failing square sum on that image is below \(E/100\) except with probability \(n^{-H_0}/2\) or less. Include also both internal endpoints of the at most one transposition in the window, since \(E+1<n\). Write Z for this enlarged set. It contains all occupied or proposed internal names during this window. Off the exception the sum on Z is below \(E/2\). Previously failing counts grow at most threefold. At most two new roots fail and contribute at most \(2(c+2)^2=o(E)\). Taking subsets cannot increase the sum.

\textbf{Instant.} Take the regular external set, the semantic keys outside the optional trie, under the entering permutation of the \textbf{current tick}. Include the possible trie transfer, any new key proposed for regular storage and both internal endpoints of a scheduled swap even if vacant. There are at most four added names. At each root with at most \(8m\) such possible names, apply the last test of \hyperref[sec:waiting-testing-possible-names]{the queue} at scale m. Use every scale, whether allocated or not. Test both available colors according to the schedule. The regular external set and transfer are determined by the list alone. The permutation and endpoints depend only on main choices. Thus the sets tested are independent of all color functions and the probability of any exception is at most \(n^{-H_0}/2\).

Call either exception a flag. We show that the \textbf{first refusal} at this tick implies a flag.

\begin{enumerate}
\item
Every waiting record when service starts had its last append within the window, by the retirement argument and the empty initial queue. This remains true through all changes of the tick, including a proposed append. That last append required main rejection on a subset of Z, so its root fails on Z. Thus the sum of squared waiting counts, including any prospective allocation, is below \(E/2\) off the window exception. Neither a pool nor the total count can fail.

\item
For any table at scale m in use or requested during this tick the waiting count at that root at tick entry was at most \(3m+O(1)\) by (1) of the queue and the bounded number of unit changes. The entering main count was at most \(c<h_0\le m\). Thus the instant test includes this scale since there are at most \(8m\) possibilities. Even during migration every insertion in a bin uses one of these names, distinct from those already in the bin. Off the instant exception no bin overflows.

\end{enumerate}
In particular neither test makes any assumption about where a resize began or which records waited.

\unithead{stopping-risk-given-reach}{Risk given reach}{Risk given reach}
Number cycles starting at zero and label the setup generation by \(-1\). A flag in cycle i uses only generations \(i-2\) through i, omitting nonexistent ones. A window begins at earliest in the preceding cycle and older colors are retired on schedule. The flag is independent of survival strictly before cycle \(i-2\), taking the certain event for \(i\le2\).

Put \(\pi=n^{-H_0}\). Induct over ticks with conditional first refusal bound \(2\pi\). From this earlier survival event to the tick there are at most \(3Q\) preceding attempts at updates, so given that survival, arrival has probability at least \(1-6Q\pi\) by the previous bounds. Thus \[
 \Pr(\text{first refusal here}\mid\text{arrival})
        \le\frac{\pi}{1-6Q\pi}\le 2\pi\le n^{-\gamma}.
\] Here \(Q\le2^\ell n^\ell\). This proves the induction with positive arrival probability throughout. We have used no uniform lower bound on that probability over all horizons.

\unithead{stopping-physical-charges}{Physical charges}{Physical charges}
A tick uses boundedly many main tests and edits, queue operations, map evaluations and background steps. Include all pre-reads, preservation of adjacent bits, cut maintenance and undo, even on refusal. This proves the claimed times. Use the empty root templates of Shapes with the \hyperref[ch:packing]{reciprocal cut} for the fixed regions. Start the queue by its fixed controls and ignore unbuilt banks. Startup costs bounded worst time.

By (1) of Shapes, the main part uses at most \(B+n/(2t)+o(n/t)\) bits. The queue uses \(o(n/t)\) and the two writable generations including all partial seeds, builder arrays and saved state use \(o(n^\alpha)\). Include a polynomial in k for counters, registers, local and transfer lists, undo and alignment. A stack of \(O(k)\) old words with addresses covers all \(O(\log^*n+\log t)\) stores. Place scratch separately aligned, including for read-only calls. Clip the last physical word to its actual length. All extra charges total \(o(n/t)\), so even the strict peak fits by \(n/t\le R\). Combine every table including the initial generation at setup, code, all kept draws, constants, copies, indices, defaults and padding. Selecting the internal exponents sufficiently small from the start gives \(o(n^\alpha)\) separately in all three design accounts.

\textbf{Bits drawn.} Pay \(b_0\) at setup. With r completed updates in a prefix having j attempted updates the online count is \[
       b_0\lfloor r/Q\rfloor+\min\{b_0,r\bmod Q\}
                     =O(k+j/n^p),
\] since \(b_0/Q\le n^{-p}\) eventually. For its expectation sum the completion probabilities at the indicated collection positions. The next subsection spreads the collection to bound the mean at each position too.

\subsection{When to draw}\label{ch:coins}
Keep \hyperref[ch:stopping]{the stopped service} with \(b_0=\Theta(k)\) independent fair bits per generation. We can change several aspects of this price separately. We give first a zero-setup option, then a sparse mean per reached update, then a small mean even over an arbitrary lifetime. Only the last of these uses voluntary refusal. We finish with a finite supply for A. Throughout, count every requested bit including discards.

\unithead{coins-1-a-deterministic-start}{1. A deterministic start}{1. A deterministic start}
One may set the number of setup draws to zero. Use only deterministic design data. Take \(h=2^{\lceil k/3\rceil}\), where \(k=\lceil\log
n\rceil\). Use a direct sparse trie with digits of \(\lfloor
k/4\rfloor\) bits on actual external keys to handle the first h completed updates. Save values and link live leaves in a list. The depth is bounded. Allocate a fixed pool of \(O_a(h)\) nodes. Each has a full active-pair array, dense inverse validated against the active count and digit, and degree. Append or fill a deleted position with the last active pair, repairing its inverse. Allocate a node at degree zero, recycling empty nodes on the upward path. Initialize the root degree, pool controls and list ends directly. The total cost including registers, links and free stacks is \(O_a(h2^{k/4}k)=o(n/t)\) actual bits. No node requires clearing. Each such attempt takes bounded work and queries are read-only.

Draw one fresh bit at the end of each of the first \(b_0\) updates, then build the first generation during the remaining growth ticks. Since \(b_0=o(h)\) and the construction takes \(o(n^{1/4})\) instructions, padded bounded work per tick suffices. Save all registers and arrays, charging the builder, kept results and indices to dynamic space. There are no refusals during growth. The first completed generation replaces the setup bank. Even a separate writable copy for this bank adds only \(o(n^{1/4})=o(n/t)\) bits. The FIFO and fixed placement start empty as before, including any empty-template controls.

In lookup check both the trie and regular data once service begins. After h ticks start the normal cycles, with their own tick zero just past the initial h. Serve one FIFO record as before at each tick. Next move the first remaining trie record, if any, out of the trie into the regular data under the current permutation, using the same procedure as a new main addition including a possible queue append. Execute the external operation, testing the trie too, then finish the usual tick including background work. Direct new insertions to regular storage. An overwrite or deletion of a key still in the trie edits it there. There is only one live copy. Each successful tick reduces the old trie count if positive, and no transposition need occur in these first h active ticks. Arrange the first movement step strictly after tick n of each cycle as in the preceding subsection. Even without that delay, the trie keys are external. A moved name belongs to the image of the entering set of keys. Undo through refusal includes all extra trie changes. All costs remain within the original asymptotic bounds.

For each fixed list take exactly the active windows in the preceding subsection. They include external keys everywhere in the semantic map, even in the initial trie. Their maximal union size is unchanged. The FIFO service precedes the extra transfer, so every survivor in it still had its last append in the window. The same flags therefore cover all first refusals, including during transfer. The law at entry to the first active window is exactly the law after preprocessing in the original proof. No truncation of the input list or conditioning on it surviving a random build occurs.

In this version let r be the number of completed updates of the whole prefix. Pay \(\min(r,b_0)\) fresh bits in growth. Add the exact count of the preceding subsection on \((r-h)_+\) completions. Equivalently sum the completion probabilities at these collection positions for the expectation. Thus with j attempted updates all extra draws fit \(O(b_0+j/n^p)\) pathwise, including the initial draw burst charged online.

\unithead{coins-2-sparse-conditional-mean-without-voluntary-refusal}{2. Sparse conditional mean without voluntary refusal}{2. Sparse conditional mean without voluntary refusal}
Another version starts with the first generation at setup. It can have at each specified update, given reach, expected fresh draws at most \(n^{-p}\), for any fixed positive integer p, with at most one draw on any attempt. In the following take \(Q=2^{\ell k}\) with the integer \(\ell>a+p+\gamma+8\) fixed, and use the corresponding \(H_0\) from the preceding subsection. Treat each cycle as Q ticks, numbered from zero.

Choose an offset uniform in \([Q/8]\) for each cycle. Let \(l_0=\ell
k-3\) be its bit length. The initial offset is charged at setup. Collect \(m=b_0+l_0\) new bits, one per completion starting at tick \(Q/4+\text{offset}\), for the next data generation and next offset. These consecutive collection positions all lie before \(Q/2\). Build the generation starting at \(Q/2\) for n ticks, followed by the original deterministic movement steps. These take \(o(Q)\) ticks as before. Collection and migration need only the usual temporary arrays and bounded-word counters. This version uses \(b_0+l_0\) setup draws. The fully determined movements, including idle padding, are independent of offsets. Map use never races collection.

Preassign independent strings to each purpose and cycle. This gives the same joint law as requesting only the needed fresh independent bits, since at each real request the indicated position is unseen and the decision uses only previous draws. A full trajectory up to any given first refusal (including which tick and which update, but ignoring inessential bookkeeping of draw times) is determined by the semantic list and data generations alone. This follows by induction since a new generation is always ready before use. The original conditional proof therefore holds. Independently, the probability that a prescribed tick is selected for collection is at most \(8m/Q\), even given survival through it. This is at most \(n^{-p}\) eventually. A failed attempt collects nothing. For j attempted updates at most \(m(\lfloor
j/Q\rfloor+1)\) bits are drawn online. For a fixed prefix the exact expected count is the sum over prescribed updates of the completion probabilities times their respective offset inclusion probabilities.

\unithead{coins-3-a-uniformly-small-unconditional-lifetime-mean-for-fresh-bits}{3. A uniformly small unconditional lifetime mean for fresh bits}{3. A uniformly small unconditional lifetime mean for fresh bits}
Still start with setup coins. Include a separate decision to stop in each cycle using only its \textbf{first quarter}. Choose the engine's exponent \(\gamma+1\), so its own risk given reach is at most \(n^{-\gamma-1}\). Let \[
 H=2^{\lceil(\gamma+1)k\rceil},\qquad q=(p+3)k .
\] Use conservative integral exponents above \(\gamma+1\) if necessary, chosen before \(\ell\). The length \(qH=o(Q)\) fits the first quarter.

Use q independent bits, one for each consecutive block of H ticks. Select the first block whose bit is one. If all are zero, select none. Also draw \(\log H\) independent bits giving a uniform index in a block. Refuse immediately before serving the tick at that index in the selected block, if reached. These \(l_1=q+\log H\) bits are independent of the data and offsets. Initialize them at setup and include the next cycle's bits in the previous collection with \(m=b_0+l_0+l_1\). Count even unused index bits. The first selected block is computed in bounded time on \(O(k)\) bits by \hyperref[ch:packing]{Packing}, and stored with the index. Both the incoming controls and their conversion, actual counters, comparisons and assembly fit within the former strict margins. Setup, including all other initial random data, takes exactly m bits. Literal banks remain in their original charges.

To see the risk, ignore data refusals first. At any block entry conditional on reaching it under the new rule, the block is selected with probability \(1/2\), and the index is uniform. Given no voluntary refusal on its first \(i<H\) ticks, the probability of one on the next is \[
                         \frac{1/(2H)}{1-i/(2H)}\le1/H .
\] On a prescribed update the event of reaching the combined attempt is the intersection of separately reaching it in the original engine and in the voluntary rule, on independent streams. No effect of unused preassigned bits is visible to a reached computation. Hence the combined conditional risk is at most \(n^{-\gamma-1}+1/H\le
n^{-\gamma}\). Every successful answer is the same as in the original engine. Charging the selected attempt includes the actual check before stopping.

Arrival and completion still ignore offsets, so the conditional mean per tick, exact sum and pathwise bound in \S{}2 apply with the new m and actual completions. Moreover any collection in cycle i, counting from zero, requires bypassing the first quarters of all \(i+1\) cycles so far. Thus, uniformly on all prescribed prefixes, the \textbf{unconditional} expected number of online draws is at most \[
            \sum_{i\ge0} m\,2^{-q(i+1)}
                       = m/(2^q-1)\le n^{-p}
\] eventually. The same estimate holds on a fixed infinite list by monotone convergence. This changes the randomness charge. Every path is charged up to and including first refusal and the worst time does not change. The full first generation is still paid at setup. There is no uniform finite bound on bits along successful prefixes.

One can instead apply the start of \S{}1, using \(m\) in place of \(b_0\) in growth and the active-cycle rules of \S{}3 thereafter. This gives \textbf{zero} setup random bits, at most one draw on an update, total \(O(m+j/n^p)\) pathwise, and at most \(m+n^{-p}\) unconditional expected draws in all on any fixed prefix. The per-position bound of \S{}2 applies to active ticks only in this last version. No fresh draws are used on a query.

\unithead{coins-4-the-distinction-for-a}{4. The distinction for A}{4. The distinction for A}
For A alone, choose one uniform ordinal among the first H ticks using \(\log H\) setup bits. As in \S{}3 take the engine exponent \(\gamma+1\) and use its H, with \(Q/4>H\). Refuse before serving that tick if reached. Use the initial generation alone, with no future movements or collection. This agrees through H with the engine having postponed all next-generation steps until after H. At any update the unconditional first-refusal mass is at most \(n^{-\gamma-1}+1/H\). There is no arrival at a later update and queries in an arbitrarily long earlier suffix are served without further randomness. Thus \(b_0+\log H\) setup bits suffice with zero online draws for this A upper. The same work and strict peak hold. Reaching the last possible update can force a refusal, precluding this argument in B.

\clearpage
\subsection{Quantitative Bounds on Fresh Randomness}\label{ch:drawdetails}
Suppose an individual cap \(W<c\log\log n\), or a pathwise amortized bound with that coefficient, holds on every path through refusal, for \(c\) a sufficiently small positive constant. The following conclusions also hold without this small cap if one sign of lookup has bounded worst cost and updates have a pathwise polylogarithmic bound, individual or amortized on update-only continuations. In the amortized case allow any finite credit from the preceding prefix at fixed parameters.

Write \(\delta\) for the risk at one update. Recall the two assertions proved in Section~\ref{ch:draws}. Under B with \(\delta<1\), for each integer \(b\ge0\) some fixed list forces more than \(b\) bits on every successful path. Under A or B with \(\delta=n^{-\gamma}\), some list forces at least \(\lceil\gamma\log n\rceil\) bits even on paths that stop.

\unithead{draws-a-draw-at-a-specified-position}{A draw at a specified position}{A draw at a specified position}
Let S be an integer bound on initial bits on every path, counting discards. In B with \(\delta<1\), some fixed list and some specified update have \[
      \Pr(\text{reach the update and request a fresh bit there})\ge2^{-S}.
\] Use the first assertion at b equal to S. On a successful path take the first update making a request. Every extension of its initial string follows that execution up to this request. This cylinder has probability at least \(2^{-S}\). The same lower applies to the draw probability given reach, and to unconditional expected fresh bits on that list. The lower bound is one with no initial draws. With logarithmic initial bits neither cost can be uniformly superpolynomially small in a single design family. Under either law with \(\delta=n^{-\gamma}\), the second assertion gives also a fixed list requiring at least \((\lceil\gamma\log n\rceil-S)_+\) fresh bits on every path. In expectation subtract just the mean initial cost from the total lower bound.

More generally in B let q bound the probability of fresh draws at each update given reach. Every atom of the settled configuration including public data at every fixed prefix, \textbf{conditional on success through that prefix}, has mass at most \(\max(q,\delta)\). Apply the forcing argument to one such atom. Throughout the forcing suffix until the first draw request or refusal every path in this atom follows exactly the same execution. Its contribution given arrival at that update is therefore at least the old atom mass. The choice of suffix uses a hypothetical state in the known distribution before sampling.

\unithead{draws-finite-prefixes}{Finite prefixes}{Finite prefixes}
For B and the individual time cap there is a list of at most j calls for each integer \(j\ge0\) requiring \[
                       \left\lfloor\log(1+j/(2n))\right\rfloor
\] bits from setup and updates on \textbf{every successful path}. A zero bound is immediate. Otherwise use one less as b in the selection bound. Thus a uniform allowance \(s+\nu j\) for the total on each successful prefix or in mean conditional on reaching a subsequent query, with integer \(s\ge0,\nu\ge0\), requires \[
                       \nu\ge\frac1{2n(2^{s+2}-1)}
\] by taking \(b=s+1\). This applies also to a bound in terms of update count since there are at most j updates. With a logarithmic additive allowance a single superpolynomial saving in the slope is excluded. There is no assertion about best constants inside the logarithmic term.

\unithead{draws-one-repeated-list}{One repeated list}{One repeated list}
In B we can force draws on \textbf{all} surviving paths of a single periodic continuation. Let P count possible settled public configurations, at most \(2^S\) by the prefix-free property of the initial strings at fixed arbitrary old contents. At each fixed configuration, distinct maps have disjoint reachable settled images. A differing query on identical states would return the same answer. Thus over all maps at most \(P2^{B+R}\) reachable pairs of public configuration and settled image occur. More than \(2^{B-1}\) maps exist, all reachable with positive probability by B. Choose a map having fewer than \(P2^{R+1}\) pairs.

Begin a block at this map with all its pairs as candidates. Pick one and append a suffix forcing the next draw or refusal as above. Delete all keys from the resulting prescribed map and insert the chosen map again in fixed order. For every candidate keep just the resulting pair if it made it through with no new draw and no refusal. The evolution up to a draw is deterministic so the count decreases by at least one. Continue until no candidates remain. Every chosen pair is reachable. For amortization one may use any witnessing prefix to force the event, since some finite forcing suffix exists and execution until the event depends only on the settled pair.

Build the map once and prescribe the same block repeatedly. Every surviving path requires a new update bit in each whole block. All choices were made before sampling and each finite repetition count admits positive survival. With the individual cap the block has length at most \(4nP2^{R+1}\) since the forcing suffix and restoration each take at most \(2n\) calls. With pathwise amortization we use only finiteness. This is conditional growth on one infinite prescription in the sense of its finite prefixes. Its unconditional expected number of draws may still be finite. The block bound alone gives no polynomial lower on the slope for large R.

\clearpage
\startsec{Packing and Initialization on the Word RAM}{Word RAM primitives}
\subsection{Bits, words and a single rounding}\label{ch:packing}
The constructions below specify integer digits and literal bit strings. The price of a digit is the logarithm of its radix. We convert many such prices into \textbf{one} physical length. This lets a local proof use a strict fractional-bit estimate without allocating a word, or even a whole bit, at every endpoint.

\unithead{packing-arithmetic}{Arithmetic}{Arithmetic}
Write \(k=\lceil\log n\rceil,\ N=2^k\). For now \(d\log n\le w\le a\log n\) with fixed \(a\ge d>0\). A quantity of \(O(k)\) bits, including a signed difference, \(2^w\) or an endpoint of a polynomial range, fits boundedly many words. Use base \(2^{\lfloor w/4\rfloor}\) limbs for schoolbook products with carries. For division normalize the leading divisor limb to at least half the base. Divide the top two current dividend limbs by it and cap at base minus one. This overestimates the next quotient digit by at most three. In leading-place units the ignored part of the divisor is below one and the quotient digit below the base. Check by product comparison and decrease. Shift and mask partial limbs with a separate whole-word case. Multiplication or division of a long integer by a bounded-word one takes linear limb time. A full bit offset can be divided by w before addressing the actual word. Pre-read affected fragments and preserve their \textbf{current} neighbors on every store, clipping at the true end.

Choose a dyadic chunk fraction \[
         0<\beta<\min(d/8,1/8,\epsilon/2).
\] Decrease it to meet any indicated smaller design exponent. A table of bit lengths on \(\lfloor\beta k\rfloor\)-bit chunks suffices to find the leading bit in constant time. Isolate a lowest set bit by intersecting with the two's complement. A public ordered set of \(\operatorname{poly}(k)\) keys of \(O(k)\) bits admits predecessor and equal-range search in constant time. Use chunks from the high end, tables at actual prefixes only and, for a missing child, the last smaller rank among all keys. Store both ranks at a repeated key. These services cost \(O(2^{\beta k}\operatorname{poly}(k))\) shared bits, construction instructions and additional construction bits separately, including addresses, strides and padding.

\unithead{packing-a-chain-of-fragments}{A chain of fragments}{A chain of fragments}
Consider \(O(N)\) digits of \(O(k)\) bits in \(\operatorname{poly}(k)\) runs of equal public radix per run. Access specifies a run and position. Drop radix-one fields. Within each run group until the product reaches \(N^{30}\). Take all leftovers in run order and group by the same rule, merging a last insufficient group into a complete one. If the whole product is small, use its single rounded length. One can prescribe a first group of bounded width above the threshold, including selected factors, and merge a leftover there. Use division by group length on the repeated portions. The leftover occurrences, the designated group and all group strides and powers have polynomial-size descriptions in k. Access or replace one factor by quotient and remainder on the current group.

For the r resulting radices \(f_i\ge N^{30}\) define \[
               H_i=\prod_{j=1}^i(1+N^{-3}) f_j .
\] Evaluate a normalized downward approximation \(m_i 2^{b_i}\) with \(1\le m_i<2\) on grid \(N^{-20}\). Normalize the exact product of the two input significands before rounding down. For each run base tabulate its contribution from every chunk of the exponent, by repeated squaring and binary multiplication. In design compute the complete prefixes at run boundaries in order. For a partial run start there and multiply its selected entries in the same fixed chunk order. Include that order at the complete boundary so the two ways to request it agree. All exponents have \(O(k)\) bits. Evaluating any one prefix takes bounded work with the arithmetic and table bounds above. Expanding powers into a tree, including repeated uses, costs \(O(N+\operatorname{poly}(k))\) rounding factors each at least \(1-N^{-20}\). Thus \[
              1-N^{-17}\le m_i2^{b_i}/H_i\le1.
\] No exact evaluation of the integral part of a real logarithm is required.

Put \[
 a_i=b_i-8k,\quad J_i=\lfloor 2^{8k}m_i\rfloor,\quad
 a_0=0,\quad J_0=1,\quad
 T_i=\left\lfloor 2^{a_i-a_{i-1}}/J_{i-1}\right\rfloor .
\] The widths \(a_i-a_{i-1}\) are positive and \(O(k)\). Since \((1-2N^{-8})H_i\le J_i2^{a_i}\le H_i\), \[
      T_iJ_i\ge(1-2N^{-8})(1+N^{-3})f_i-J_i\ge f_i .
\] For group value \(y_i\) let \(q_i=\lfloor y_i/T_i\rfloor<J_i\), \(q_0=0\). In bits \([a_{i-1},a_i)\) put \[
                  (y_i\bmod T_i)J_{i-1}+q_{i-1}.             \tag{1}
\] Append \(q_r\) in \(8k+1\) bits, where all ones is unused. Digit i is recovered from its own fragment by division and the following one by a remainder, using the explicit quotient at the end. A replacement changes only these contributions. Multiple changes to the same physical word use the latest value. The exact length is \[
             b_r+1\le\sum_i\log f_i+1+O(N^{-2}).             \tag{2}
\] An empty product needs no bits. Consecutive literal arrays add only their actual widths. All-zero bits represent zero, so one can subtract a prescribed default modulo each radix at the interface and use XOR on literals. Computing each requested bias is a separate obligation.

\unithead{packing-starting-on-arbitrary-bits}{Starting on arbitrary bits}{Starting on arbitrary bits}
Suppose the dictionary must initially read as a public pattern whose requested blocks cost constant work. Keep a cut h among M blocks. Each block consists of two equal halves of a fixed number of words, long enough for a pointer in \([M+1]\). Store any residual bits explicitly. Across the cut, with h blocks on the left, \textbf{reciprocal} first-half pointers form links. Range-check before following a pointer.

\begin{itemize}
\item
An unlinked left block holds its actual contents.

\item
A linked right block holds its contents in the two second halves of the pair.

\item
All others read as the public pattern.

\end{itemize}
Exactly h blocks are explicit. Start or reset by setting \(h=0\) and initializing the residual. There are then no links. Reads use only the tests above. To write an implicit block, save that block, block \(h+1\) and their old partners, including logical contents. Increase h and materialize just the requested block. In that bounded set pair the remaining implicit left blocks with explicit right blocks. The two counts agree since outside links balance and the new number of explicit blocks is h. Install partners and contents, zeroing free right pointers in the set. Whenever direct left data would create a false reciprocal link, also on later replacements, clear the free right pointer. An intended right partner points to its actual mate and unchanged outside blocks cannot newly pair. Address tests and updates take constant time per block. A partially updated physical word can contain a neighboring block or an explicit field. Preserve all unrelated bits.

To make progress even when no new position was written, materialize a block with its default. Block \(h+1\) is implicit unless paired, in which case its left partner is implicit. The h field and any necessary startup data are charged. If a field in the first product group supplies h, keep whole words through both of that group's fragments explicit, or the whole chain if shorter. A final control update then cannot itself move the cut. The following application places the cut inside the representation without enlarging (2).

\unithead{packing-the-dense-range}{The dense range}{The dense range}
Assume \(U\le cn\) with a fixed c and \(1\le R\le n\). Set \(F=V+1,\ D=U\log F\). Use a radix-F digit at each key, zero for absence and \(v+1\) for value v, including \(V=2^w\). No count is needed under the legal operation promises. For \(B+R\ge D+n^{-3/2}\) this gives constant time under all twelve criteria in the primary convention.

Use the least g with \(F^g\ge N^{30}\). If \(U<g\), store the whole vector as one base-F integer in \(\lceil D\rceil\) bits, initialized explicitly. Otherwise use groups of g keys, including the possible remainder in the last group, then (1). The exact integer cost L is respectively \(\lceil D\rceil\) or \(b_r+1\). It is at most \(D+1+O_c(n^{-2})<B+R+1\), hence at most \(B+R\). More precisely \(L\le B+R\) alone suffices. The actual combined allocations must be addressable. For instance \(D+n^\zeta\le
w2^w\) for fixed \(0<\zeta<1\) suffices by choosing \(\beta<\zeta/4\), including word padding, code, all preprocessing data and work.

Apply the cut to the first \(a_r\) bits, with \(s=2+\lceil(8k+1)/w\rceil\) words per half. The block count \(M=\lfloor a_r/(2sw)\rfloor\) fits one word, since \(D\le U(w+1)\) and \(U\le2^w\). Use just the first word of each first half for link tests. For \(h<M\) the last block is on the right. The unused space after its pointer holds h and \(q_r\), even when linked. Mark the explicit final field with all ones. For \(h=M\) use the true quotient there and every block directly. The final field therefore determines where to read both controls.

Start with zero cut, zero residual and zero quotient. For \(M=0\) this is entirely explicit. Hold the controls in registers during changes. Direct left writes can clear a false link by changing only the right pointer word. After all moves, including a relink of the last block, restore the hidden controls if \(h<M\). If the cut reaches M, write the true quotient in the explicit field and leave the last block as direct data. Lookups make no writes.

For an explicit primary register bound take \(H=2^{12}\lceil1+a+d^{-1}+\beta^{-1}\rceil^2\), \(C_{\rm dense}=2^{20}H^2\). The group uses at most \(60k+2w+2\) bits, fragment widths differ from group logs by at most \(8k+O(1)\), and every scalar fits H words. Unroll buffers of \(16H\) limbs with fixed selectors. Use 64 buffers for operands, handles, digits, fragments and controls, 64 for powers and prefixes, 128 for current normalized arithmetic including products and division, and 128 for the four affected blocks, before and after, pointer corrections and stores. Reuse the arithmetic buffers on successive chunks. Even doubling these counts and including selectors and counters fits the bound, also on initialization. In strict space add \(C_{\rm dense}w\) to L. For example \(B+R\ge D+2+C_{\rm dense}w\) suffices.

In particular every primary R suffices at \(UV/(V+1)\le n\). For \(U\le n\) the entire array alphabet is legal. Otherwise \(m=U-n\le U/(V+1)\le U/2\). The fraction of legal arrays is the probability of at least m absences in U independent trials at probability \(1/(V+1)\), at least that at probability \(m/U\) by coupling. For the latter binomial masses \(p_i\) let \(s=U-m\). Pair \(p_{m+j}\) with \(p_{m-1-j}\) for \(0\le j<m\). The first ratio is \((s+1)/s\), and successive ratios increase by a factor \[
          \frac{(s+1)^2-(j+1)^2}{m^2-(j+1)^2}\frac{m^2}{s^2}
                       \ge 1 \qquad (j+1<m).
\] Thus the fraction is at least \((s+1)/(2s+1)\) and \(B\ge D-1+\Omega(1/n)\). The \hyperref[ch:replacements]{unit lower bound} proves optimality on all the stated sufficient ranges.

\clearpage
\startsec{Other Universes, Risk Exponents and Word Sizes}{Extensions}
The main theorems assume a polynomial gap between \(U\) and \(n\), logarithmic words and a fixed \(\gamma>1\). Here we collect extensions with their individual address and space conditions. In particular, when the universe is sufficiently small the deterministic lookup lower bound changes. We first give a construction for that case, then specify the parameter ranges. The last subsections concern implementations and lower comparisons at larger word sizes.
\subsection{Deterministic lookup on short intervals}\label{ch:ratio}
Let \(k=\lceil\log n\rceil\), assume combined addressability and take fixed positive \(a,l\). Consider \[
 n<U\le nk^a,\quad \max(U,V)\le 2^w,\quad w=O(k),
 \quad 1\le R\le n,\quad n/R\le k^l .
\] Then \hyperref[ch:roots]{Roots} gives deterministic worst time \(O(1)\) for lookup of either sign and for overwrite even at capacity. It takes \(O(\log k)\) to insert or delete by key. This includes actual value retrieval. The start, strict peak and precomputed space and time are as in Section~\ref{s:2}, with no draws. Together with \hyperref[ch:determinism]{the sign test}, this gives the following criterion under the stated address and width conditions. At \(n/R\le k^l\) and \(U>n\), deterministic constant worst-case lookup with \(O(\log\log n)\) worst-case updates is possible precisely for \(U/n\le(\log n)^{O(1)}\). Indeed \(\log((w+\log n)(2+u))=O(\log k)\) for any polylogarithmic update coefficient u at this width.

Use \hyperref[sec:packing-the-dense-range]{Packing} when \(U/n\le1+1/V\). The strict surcharge fits because \(R\ge n/k^l\). Otherwise use the notation of Roots and set \[
 \begin{gathered}
        p=\lceil l\rceil+4,\qquad x=U/n,\qquad
        W=\big\lceil M\max(x,1+k^{-p})\big\rceil,\quad z=W/M,\\
        G=\lceil n/M\rceil,\qquad
        Z=\max(1,\lfloor V/k^{2p}\rfloor),\qquad V_0=\lceil V/Z\rceil .
 \end{gathered}
\] Use G roots, ordered intervals of length W with the last ones truncated or unused. For code purposes keep their whole alphabets. Divide a value by Z into a short quotient and the long remainder. One has \(1<z\le
2k^a\) eventually and \(V_0\le2k^{2p}+1\). Also \(V_0Z\le
V(1+k^{-2p})\). For \(Z=1\) use the density test, and for \(Z>1\) use \(V_0\ge k^{2p}\), to get \(A\ge1\). Choose an integer \(r>a+p+6\) and fix d so \(M\ge k^{r+p+5}\) eventually. One may increase all bounding exponents to fixed integers for the resource choices.

\unithead{ratio-giving-each-root-its-two-prefixes}{Giving each root its two prefixes}{Giving each root its two prefixes}
Use the fixed fields of Roots. Pack each separately bounded root image to its own length with the one rounding of Packing, including any last residual. Use one reciprocal cut on the concatenated fixed images for the arbitrary-old start. Their identical empty pattern can be tabulated with every required fragment address by arithmetic on the root stride. The root with no active records needs neither kind of outgoing slot.

There are at most n live long digits and at most \(\lfloor n\log
A/q\rfloor\) root chunks by the floor choice and nonnegativity. Use a separate pool per kind. Give each root its current prefix of slots in pages of \(g=k^r\) slots each, with only the last possibly incomplete. Use a directory at each root for every possible such page, indexed by the ordinal divided by g. Entries specify stable pool identifiers. The lengths read from the fixed image and the parameters tell which entries are valid. Thus no directory entry requires eager initialization. There are at most \(O(G(1+W/g))\) entries in total, because \(\log A\le q\). The charge including their word rounding is \(o(n/k^l)\). In each pool take the ceiling of the total slot bound divided by g, plus \(G+2\) pages. A dense counter for never-used pages and an initially empty array stack of returned identifiers suffice. Their initialization takes constant time. Contiguous ordinal prefixes need at most one page acquired or released per change per kind, without simultaneous doubling. Read any required old fields before releasing their page. The cost of these controls, identifiers and the last partial pages is \[
                O((1+G+n/g)k+(G+3)gk)=o(n/k^l).
\]

Chunk pages need only literal bits. For long digits of radix greater than one use a chain per physical page, with \(O(1)\) rounding loss per page. A new page need not be encoded by a scan. For example attach the reciprocal initialization of Packing to \textbf{each} page, with a separate \(O(k)\)-bit cut and bounded residual, and initialize these explicitly on acquisition. Use valid all-zero defaults. A page formerly used by another root is then fresh. Within an existing page a reused digit already belongs to a valid code and can be overwritten regardless of its value. Omit implicit radix-one pages. Literal inactive slots can be arbitrary. Adjacent physical words are masked on every partial store, including on the short last word. Entire root and page strides, powers and selected digit offsets in their chains have polynomial descriptions in k. Use Packing for all addressing and arithmetic.

These choices give the combined dynamic price, including preparations for startup and \(\operatorname{poly}(k)\) call scratch charged at strict peak, \[
 \begin{aligned}
   & GW\log(z/(z-1)) + n\log(AZ)+o(n/k^l)\\
   &\hspace{1cm}\le n\big(\phi(x)+\log V\big)+o(n/k^l),
       \qquad \phi(x)=x\log x-(x-1)\log(x-1).
 \end{aligned}                                                    \tag{1}
\] Indeed \(GM=n+O(M)\), and \(0\le z-x\le k^{-p}+1/M\). The increase of \(\phi\) is at most its increase over that distance from 1 by concavity, \(O(k^{-p}\log k)\). The remaining polynomial in k and value-rounding terms fit the error. Since \(\log\binom Un\ge
n\phi(x)-\log(U+1)\), using the mode at n of the binomial law with probability \(n/U\), the peak in (1) fits \(B+R\). The finitely many start counters and residuals, table-driven computations, lists of moves, register buffers and all simultaneously live operands fit polynomially many bits in k. Keep scratch separate from persistent state, use the physical tail convention of Packing, and exclude zero registers under either convention. No query modifies any persistent bits.

All small tables, defaults, identifiers for design data, program and advice use \(2^{o(k)}\) work and bits except for the standard arithmetic tables of Packing whose exponent we choose strictly below \(\min(\epsilon,1/4)\). Include all real padding. All costs are simultaneous with the claimed strict dynamic bound. At addressable parameters an actual word index fits after division of a multiword bit offset.

\subsection{Matching the orders}\label{ch:ranges}
\unithead{ranges-putting-the-bounds-together}{Putting the bounds together}{Putting the bounds together}
Use the parameters of Section~2. For the comparisons in this subsection write \(k=\lceil\log n\rceil,\ t=\lceil n/R\rceil\) and
\[
 D=\log\log n+\log(n/R),\qquad F=\log^*n+\log(n/R).
\]
The letters \(D,F\) in the local encoding calculations below have their original local meanings. \hyperref[ch:cost]{Accounting} proves the deterministic individual time \(D\) up to constants. For randomized time \(F\) choose any fixed positive integer l. The following is one choice of algorithm per row of this list.

\par\smallskip\begingroup\small\setlength{\tabcolsep}{5pt}
\renewcommand{\arraystretch}{1.3}\noindent\begin{tabular}{@{}I{0.200\linewidth}I{0.200\linewidth}I{0.230\linewidth}I{0.290\linewidth}@{}}\toprule
{\sffamily\bfseries Algorithm} & {\sffamily\bfseries Updates} & {\sffamily\bfseries Read-only lookup} & {\sffamily\bfseries Setup and online draws} \\
\midrule
\rowcolor{faint}
\hyperref[ch:exceptions]{Las Vegas} & Mean \(O(F)\) & Mean \(O(1)\) & \(O(k)\), zero \\
\hyperref[ch:coins]{Stopped A} & Worst \(O(F)\) & Worst \(O(1)\) & \(O(k)\), zero \\
\rowcolor{faint}
\hyperref[ch:stopping]{Stopped B} & Worst \(O(F)\) & Worst \(O(1)\) & \(O(k)\), sparse \\
\bottomrule\end{tabular}\par\endgroup\smallskip
Use the table at \(t\le k^l\), with the two layouts of \hyperref[ch:shapes]{Shapes}. Lookup covers both signs with exact value retrieval. Las Vegas means apply at each position. They also give constant mean overwrite. In the stopped rows overwrite is an update subject to service and risk. \hyperref[ch:coins]{When to draw} gives the sparse counts and variants. For either stopped \emph{mean} one may just take Las Vegas with no refusals. Taking the respective stopped algorithm instead gives the worst lookup bounds in Section~2. The pathwise and conditional comparisons there include all refused attempts.

At \(t>k^l\) use the deterministic continuation. Then \(\log(n/R)=\Omega(\log k)\), so \(D=O(F)\). Use no draws here. If only common rates matter, one could even make this switch at \(t>2k^{1/64}\) and omit the second layout. For the stated bounded lookup refinements increase the fixed l as necessary before setup. This covers ceilings and any fixed factors. The integer tests use only parameters.

Charge only the chosen design. Each algorithm meets all three precomputation bounds at once, including its stored draws. The table uses strict space, including all working registers. So does the deterministic many-block mode. In the exact mode use the \hyperref[sec:cost-work-storage-in-the-exact-algorithm]{fixed register bound} under the primary convention or pay for it at logarithmic redundancy as stated. Include initialization in each case. The implications of Section~2 now yield all the upper bounds. See also the \hyperref[ch:limits]{limits of these lookups}.

For necessity apply \hyperref[ch:replacements]{Replacements}. Here \(U-n\ge U/2\ge n\) eventually and \((U-n)^2 V\ge U n^{1+\sigma/2}\). Since \(w=\Theta(\log n)\), even the weakest expected amortized work has the full iterated-logarithm and redundancy terms. Also \[
       \min(\log n,\log(U/n))=\Theta(\log n).
\] Hence \hyperref[ch:determinism]{Determinism} forces \(\Omega(\log\log n)\) under deterministic amortization. Its memory bound applies since \(B+R\le 2nw+\log(n+1)+1+n\) uses at most \(3n\) words eventually. The maximum of two nonnegative lower bounds dominates half their sum. This proves all twelve lower bounds using the implications in Section~2. The proof concerns common rates over the complete interface, even though its tests need only a subset of that interface. The second form of Determinism forces the same doubly logarithmic lower for either sign even with polylogarithmic updates. For the separation by random supply use \hyperref[ch:draws]{Draws} at \(\log(n/R)=o(\log\log n)\), where \(F=o(\log\log n)\).

\unithead{ranges-smaller-universes}{Smaller universes}{Smaller universes}
Here are additional ranges. Keep the requirements of Section~2 except that \(d\log n\le w\le a\log n\) for any fixed \(0<d\le a\), and remove the lower bound on U while keeping both alphabets word-sized. Use only addressable allocations.

\begin{enumerate}
\item
The \hyperref[sec:packing-the-dense-range]{dense code} gives constant time in all twelve entries at \(U=O(n)\) whenever its actual length fits the allowance, adding the stated register charge in strict space. For instance \(B+R\ge U\log(V+1)+n^{-3/2}\) suffices in primary space. This includes all primary R if \(UV/(V+1)\le n\).

\item
For \(U>n\) and \(t\le k^l\) the table still gives all ten randomized upper bounds, in strict space. \hyperref[ch:placement]{Placement} and \hyperref[ch:shapes]{Shapes} give the address condition and cover \(P=1\) as well. At any fixed positive risk exponent both stopped rows remain valid.

\item
Fix \(c>0\) with \(U\ge(1+c)n\). The deterministic upper bounds still hold, strictly, in \hyperref[sec:geometry-local-problem]{the wide range} \[
               H\le\lfloor k/J_{\rm g}\rfloor
   \] with \hyperref[sec:cost-many-blocks]{the price test (3)}. Use the exact same \(Q=D=z\lceil UV/(nz)\rceil\). Increase \(J_{\rm g}\) so \(mz=o(n)\) and \(mD<UV\) eventually. In this use the local reference \(x=2^{16k_{\rm loc}}\), with \(k_{\rm loc}=12H\), remains unchanged, even when \(U/n\) is bounded. Local short descriptions rank the ordered high coordinates with repetition, with occurrences ordered by the remainder. Neither that rank, the optional record overlay nor the displacement and prefix algorithms require a large alphabet \textbf{beyond} the factor z in D. Any remaining cofactor, even one, uses the \hyperref[sec:records-wide-pairs]{grouped storage}. The \hyperref[sec:generations-searching-with-no-value]{projected names} are unambiguous since \(D\ge V\).

\end{enumerate}
In the last case, if \(U\le4n\), then \(B\le U+nw+1\) by counting subsets first. Thus the combined allocation uses at most \(n+o(n)<U\) words. Otherwise use the \(3n\)-word bound, also allowing the sublinear design. This checks actual word addresses in these ranges. A full \textbf{bit} offset can require several limbs, so divide before addressing. The same argument gives addressability in item 2 under \(U\ge(1+c)n\).

There is a separate deterministic option whenever \(n/R\le k^l,\ U\le n k^b\) with fixed positive l and b. For \(U>n\) use \hyperref[ch:ratio]{short intervals}, with constant worst lookup and overwrite and \(O(\log k)\) worst insertion and deletion. This needs no test (3) of Accounting. At \(U\le n\) use item 1. In both cases the strict surcharge fits. Conversely, bounded deterministic lookup even of one specified sign with polylogarithmic updates forces a key ratio at most a fixed power of k by Determinism. This is a query threshold. It does not assert that the insertion or deletion time here is necessary.

Here is a simpler sufficient price for item 3. Write \(t_*=2^H,\ z=t_*^{C_z}\) in the wide algorithm and now put \(u=U/n\). For fixed \(0<\delta<1\) it is enough to have \[
  n\int_0^1-\log(1-y/u)\,dy+
       n\log\frac{nD}{UV}\le (1-\delta)R.                    \tag{1}
\] Use monotonicity for the left-endpoint sum in \(\log\binom Un\) and the factorial bound as in Accounting. The remaining \(O(\log n)\) fits by a decrease of \(\delta\). A sufficient pair of tests is \[
              UV/n\ge t_*^{C_z+2},\qquad R\ge 2n^2/U .
\] Indeed the rounding term in (1) is then \(O(n/t_*^2)\) and the integral is at most \((\log e)/u\) by convexity in \(1/u\). Thus it is also enough, at \(UV/n\ge n^\sigma\) for any fixed \(\sigma>0\), to have \(R\ge\max(2n^2/U,n^{1-\tau})\) for sufficiently small fixed positive \(\tau\). This ensures the H test as well.

\unithead{ranges-which-comparisons-still-match}{Which comparisons still match}{Which comparisons still match}
The dense result matches the unit bound. For \(U\ge(1+c)n,\ UV/n\ge n^\sigma\) the lower proof from Replacements still has full strength. Indeed \(U-n=\Omega(U)\) and \(\min(n,U-n)=\Theta(n)\). Thus both Las Vegas and all eight stopped comparisons match when item 2 applies, at fixed \(\gamma>1\) for the stopped entries. They match also on item 3, using item 2 or the deterministic continuation according to the same integer test.

In these product and universe ranges the deterministic rate of item 3 is optimal if either \[
         \log(U/n)\ge(\log n)^\theta
      \quad\text{or}\quad
         \log(n/R)\ge\theta\log\log n
\] for fixed \(\theta>0\). Use Determinism in the first case and the common lower alone in the second. More generally keep the precise hypotheses and expressions of the two lower proofs. An upper price test is not a necessary condition. For example, the integral correction in (1) is a cost of using the wide reference law even at bounded key ratio. And the exact algorithm uses both a fixed positive lower exponent in \(Q/V\) for the short binary tape and polynomial growth of \(U/n\) for the local mass errors. No extrapolation of those estimates to a vanishing exponent is made.

\unithead{ranges-other-stopping-risks}{Other stopping risks}{Other stopping risks}
On the alphabet and word range of Section~2 we can combine \hyperref[ch:survival]{Survival} with the same upper choices.

\begin{itemize}
\item
Model B keeps order \(\log^*n+\log(n/R)\) for the two pathwise guarantees at every fixed \(\gamma>0\), and for all four at fixed \(\gamma\ge1\). For \(1/2<\gamma<1\) fixed, even the mean given arrival has this order at \(R\le n^{\gamma-\eta}\) for any fixed \(\eta>0\). In the final bound of Survival the logarithmic term is then \(\Omega(\log n)\). Keep the separate expected amortized inequality.

\item
Model A at fixed \(0<\gamma<1\) instead has constant time for all four guarantees. Take fixed \(0<\xi\le1-\gamma\) and choose a uniform update ordinal among \(h=2^{\lceil(1-\xi)k\rceil}\) using \(\log h\) setup bits. Stop before serving that update if reached. Each first-refusal probability is at most \(1/h\). There are fewer than h live records throughout. Use the direct trie of \hyperref[ch:coins]{When to draw} with \(\lfloor\xi k/2\rfloor\) bits per digit, explicit values and the same constant-time initialization. Depth is bounded and the actual dynamic cost with registers, all addresses, pool, counters and scratch is \(O_{a,\xi}(n^{1-\xi/2}k)=o(B)\). There are no fresh bits. The conditional refusal risk at the last possible ordinal can be one.

\end{itemize}
At the A boundary \(\gamma=1\), the remaining small-exponent B means and moving risks, use the individual applicable inequalities. We do not claim a full match there.

\clearpage
\subsection{Why the short lookup arguments stop}\label{ch:limits}
At logarithmic width the \hyperref[ch:determinism]{sign lower bound} already excludes a uniform constant deterministic lookup on the main alphabet range, at every R, with polylogarithmic updates. It also has \hyperref[ch:draws]{consequences for draws}. For the remaining possibilities it helps to separate the price of reserving space from the steps needed to reach a value. We describe difficulties with these particular implementations when \(\lceil n/R\rceil\) exceeds every fixed power of \(k=\lceil\log n\rceil\).

\unithead{limits-a-stream-with-a-random-order-of-keys}{A stream with a random order of keys}{A stream with a random order of keys}
The \hyperref[sec:generations-searching-with-no-value]{wide search} uses an ordered index on starts at doubly logarithmic cost. It also decodes a \hyperref[ch:vectors]{vector} by successive \hyperref[ch:short]{rank subtractions} at local scale \(12\max(\lceil\log k\rceil,\lceil\log(n/R)\rceil)\). The exact algorithm streams in descending order. Consider making the relevant leaf free to locate and randomly relabeling the keys before running that same stream.

Let \(n=2^k,\ U=n^8,\ w=8k,\ V=1,n\) or \(n^8\). Use the exact branch at any of its allowable bounds, in particular one primary bit. Take a uniform full set, fixed values and a uniform member, or a uniform nonmember. Insert the set in a fixed order on its external labels. Conditional on any beforehand bijection of the real universe, these data remain a uniform set and distinguished key of the given sign after relabeling. Let s be the nominal size of the leaf at this image of the key. By \hyperref[ch:geometry]{Geometry} \(s=\Theta(k)\), and the interval contains exactly \(sU/n\) real positions since \(U/n\) is integral. There are no dummies in the full set. Conditional on the leaf, its count m is a sample-without-replacement count with the distinguished position forced in or out. Its mean is \(s+O(1)\), its variance \(O(s)\). Thus with probability \(1-o(1)\) it is between \(s/2\) and \(2s\), within the chosen short cutoff.

Conditional on this m and the leaf, internal positions have the uniform law with a distinguished member or nonmember. The mean number strictly above it is \((m-1)/2\) or \(m/2\) respectively. The short rank uses \(\Theta(k2^d)\) full first digits with \(d=\Omega(k)\) and at most one partial digit. A union bound gives \(O((m+1)^2/(k2^d))=o(1)\) chance of a partial or repeated first digit among the records and query, counting a hit once. Removing this event loses \(o(k)\) in the mean. The specified iterator comparing in decreasing order until it decides must make a separate residual step for every such larger full digit. Consequently for any input-independent law of bijections some fixed list for each sign costs \(\Omega(k)\) in mean with this method. We have averaged first over the list and fixed bijection, then over the latter. The proof requires this particular iterator. It imposes no restriction on a different decoding of the same bits.

\unithead{limits-fixed-reservations}{Fixed reservations}{Fixed reservations}
In \hyperref[ch:shapes]{Shapes} try keeping the second layout with all powers fixed. Use the main polynomial key gap. Write the variables of that layout and \hyperref[ch:roots]{Roots}, substituting y for the local ratio there. Already the product of the unrounded fixed field radices, the reserved chunk slots and c long digits has log at least \[
          M(\phi(y)+\log(V_0 Z))+\Delta\log(AZ)-\log S-q .
\] Indeed the S factors cancel except for \(1/S\), the root floor costs at most q, and we dropped the count and index. The actual storage here packs those independent fields. We have \(yP\ge U/n,\ JV_0\ge V,\ \log(AZ)=\Omega(k)\) and \(\phi(y)\ge\log(ey)-(\log e)/y\) with \(e=\exp(1)\). Compare with \(B\le n\log(eUV/n)+O(k)\), by the count at n times \(n+1\), and \(GM\ge n\). Choose the head exponent C large enough that \(1/y\le k^{-C}=o(k\Delta/M)\). Since \(\log S=4q=o(k)\), the reservations exceed B by at least \(\Omega(n k\Delta/M)\). This dominates R on the stated subsequence, even before paying for a queue.

With the \hyperref[ch:ratio]{free allocation} use instead fixed \(U/n>1\) and \(V=n\). Write z for its local ratio. Here the independent fixed fields and the full long and chunk pools alone have log product at least \[
     GW\log(z/(z-1))+n\log(AZ)-G\log S-q
            \ \ge\ B-O(k+G\log S+q).
\] Use \(z\ge U/n,\ GM\ge n,\ V_0Z\ge V\) and the binomial upper bound at n times \(n+1\). The long radix now has \(\Theta(k)\) bits and the implementation reserves at least one word of page addresses at every root. Since \(\log S=o(k)\), even ignoring page slack we have an excess \(\Omega(Gk)\). Raising any fixed powers would still reach only fixed powers of k in \(n/R\). Growing the tree depth instead loses the bounded descent.

These calculations leave open, in particular, whether the randomized lookup bounds at the common optimal update times can be carried all the way to a single bit.

\subsection{What changes on wider words}\label{ch:width}
Let \(1\le U,V\le n^a\), with fixed integer \(a\ge2\). Write \(L=\lceil\log n\rceil\) and take \[
                       w_0=(a+4)L\le w\le n .
\] The results of \hyperref[ch:ranges]{Ranges} use two distinct comparisons. The upper algorithms extend by packing. The lower proofs allow \textbf{actual} width w and need their own estimates. In particular a larger physical word can change the information received per access.

\unithead{width-a-virtual-word}{A virtual word}{A virtual word}
Choose the upper algorithm at \(w_0\), increasing the fixed width coefficient to \(a+5\). Every virtual address fits. Use each stated parameter test at its virtual design including the exact extent test for the dense case. We keep all primary upper times, startup and history guarantees. Use both alphabets and the same R. We give the strict conditions below.

Pack each tape in bit order, subject to one permutation described below. No padding of the dynamic tail is allowed. A virtual access meets at most two actual words. Index by quotient and remainder at w, use the valid fragments only and preserve their current neighbors on every store. Even two independent virtual stores touching a common word use this order. Use masks to obtain virtual arithmetic on the nonnegative representatives, including when the modulus is the full virtual range. Shift endpoints are handled separately. Thus one instruction has bounded cost. Generate only the prescribed number of bits by prefix draws, charging even discarded bits. Simulate the prescribed bits exactly, including those drawn online on the stopped branches. For a fixed list the joint law of outcomes, drawn bits, arrival and first refusal is unchanged. The work bounds transfer with constant overhead also after conditioning on reach and in total up to first refusal. Log rollback entries at virtual word size and reverse virtual stores using the same current-neighbor rule.

The preparation algorithm has constant simulation overhead per step. In particular it is polynomial. Concatenate public allocations with one physical end and charge a bounded number of real words for widths, addresses, constants and simulation variables. Including every rounded word, all virtual tables, program data, defaults, indices, seeds and inverse data, both resident precomputed bits and additional preparation bits are bounded separately by \[
                   o(n^{\min(\epsilon,1/4)})+O(w).
\] Thus \(w=o(n)\) suffices for sublinear shared data, \(w=O(n^\epsilon)\) for that particular exponent, and \(w=n^{o(1)}\) for both bounds at every fixed positive exponent.

\unithead{width-a-lookup-never-writes-its-neighbors}{A lookup never writes its neighbors}{A lookup never writes its neighbors}
At all times, including during updates, transpose the \hyperref[sec:arena-rows]{direct rows} of the exact construction. Place their two final virtual words per row in one prefix, then the remaining words of each row in order. These are all whole virtual words. Other areas keep their virtual positions. Apply the permutation by division at actual memory access, after all computations of virtual addresses, including tests, maps and block moves.

At a high-supply lookup that entire initial prefix is scratch. Use all its full physical words as such. If a fragment remains, direct the scratch part of this last mixed word to one shadow register starting at zero on each lookup. Leave the physical word itself unchanged during the call. Its neighbors can be read normally. Scratch never carries state across calls and its original allocation stays fully charged. A low-supply lookup makes no scratch store there. On a write use the real layout even during a bank switch, since a word in the prefix can now contain a genuine digit.

For many blocks, both layouts of \hyperref[ch:shapes]{Shapes}, \hyperref[ch:ratio]{short intervals} and the \hyperref[ch:coins]{initial trie} put the temporary arena first and use the same single shadow. Even another allocation of the work bits in \hyperref[sec:cost-many-blocks]{Accounting (2)} or of the polynomial-in-L working bits in \hyperref[ch:exceptions]{Exceptions} fits as \(o(R)\) in those cases. Include all permanent queue, undo and online preparation dependencies in the kept part when placing the call arena. The subcritical A trie in Ranges likewise has only a bounded number of working words at virtual width and uses \(o(B)\) bits in total. Keep every kept job and table outside the temporary arena. These algorithms can place all virtual working registers in the charged arena with bounded work per virtual register access. The dense algorithm needs only its named registers.

For the exact and dense implementations take \(C_v\) to be the register count given in \hyperref[sec:cost-work-storage-in-the-exact-algorithm]{Accounting} and \hyperref[sec:packing-the-dense-range]{Packing} respectively, evaluated for the virtual machine. Otherwise take zero. Use at most \(C_v+1024\) erased physical registers simultaneously, including startup. Use one per excluded virtual register. Implement one elementary operation at a time with at most two input names and one output name, expanding a bounded instruction if necessary. Allow 64 further words for interface, control, operands and shadow, 64 for widths, offsets, lengths and masks, 32 per fragment and four more groups of 32 for intermediate results and store order. Even several copies of this scalar workspace fit. There is no recursion within the simulation of one access.

In strict space \(R\ge Cw\) suffices for a sufficiently large fixed C in Section~2, Section~\ref{ch:shapes}, short intervals and the many-block upper in Ranges. Indeed exact uses \(B+1\) at most, the wide test keeps a fixed fraction of R free by (2)--(3) of Accounting, and each large-allowance layout keeps at least \(R/2-o(R)\) free, also in its dense case. When using the separate dense criterion add \(Cw\) to its virtual length, for example requiring \(B+R\ge U\log(V+1)+2+Cw\).

\unithead{width-actual-lower-comparisons}{Actual lower comparisons}{Actual lower comparisons}
With \(U>n\), \hyperref[ch:determinism]{Determinism} forces \[
   \Omega\left(1+\log^+\frac{\min(\log n,\log(U/n))}
                              {\log(w+\log n)}\right)
\] even under amortization. The proof uses the full reply to a popular-address request and sets both tree parameters using the actual word width. If \(U\ge n^{1+\sigma}\) with fixed \(\sigma>0\) and \(w\le 2^{(\log n)^\rho}\) at fixed \(0<\rho<1\), this is \(\Omega_\rho(\log\log n)\). Thus e.g. \(R\ge n/(\log n)^b\) at fixed \(b\ge0\) gives a deterministic match under both table bounds even in strict space.

\hyperref[sec:replacements-the-experiment]{Replacements (1)} keeps its exact dependence on the complement and product. On the polynomial-gap range just used but without the upper test on w, this gives \[
         \Omega\left(1+\frac{\log n}{w}
                       (\log(n/R)+\log^*n)\right)
\] under all twelve guarantees, with fixed \(\gamma>1\) for the stopped cases. A zero intersection threshold is allowed. The width loss is a limitation of this comparison. \hyperref[ch:trace]{A trace calculation} tests the strength of its row counts. The next \hyperref[ch:branches]{construction} uses the larger width in the upper algorithm itself.

\subsection{Consecutive probes in all replacement windows}\label{ch:trace}
The charge for reusing cells in \hyperref[ch:replacements]{Replacements} loses a factor of order \(w/\log n\). We isolate the inequalities on the probes left after counting cheap rows. Even their simultaneous form, for all admissible shifted windows, admits traces at the predicted cost. Use the notation of that proof.

Let \(U\ge n^{1+\sigma},\ U,V\le n^a,\ \log\max(U,V)\le w\le n,\
1\le R\le n\) at fixed \(a,\sigma>0\), with large n. Here \(N=n,\ L=\log n\). Use the same small dyadic \(\beta\) (with gap exponent \(\sigma/2\) in Replacements), \(r\in[R,R+2)\) and a power-of-two batch length \(M=\Theta(n)\) as there. Use (2) with \(K=r\), the full family of windows without filtering. A rarer event could remove windows from this test. Consider a batch of M probe lists on the physical tape, one per replacement step. In \textbf{each} window of d rows of m steps satisfying (2) of Replacements, even with a shifted first step, require at least \(d/4\) rows that either

\begin{itemize}
\item
use more than \(\lfloor\beta mL\rfloor\) probes, or

\item
touch more than \(\lfloor\beta m L/w\rfloor\) distinct cells also touched in a later row of that window.

\end{itemize}
Simultaneous deterministic satisfaction is stronger than the original marginal test. The minimum, over these abstract traces, of one plus the maximum probes per step is \[
       \Theta_{a,\sigma}\left(1+\frac Lw(\log(n/R)+\log^*n)\right).       \tag{1}
\] The same order holds for one plus the minimum average. Indeed the lower bound is the final tree calculation of Replacements verbatim, since its selected windows have the required fraction of noncheap rows. That calculation uses no data or function of any cell after the row count is known.

\unithead{trace-a-covering-by-periods}{A covering by periods}{A covering by periods}
Put \(s_0=2^{\lfloor\log(w/L)\rfloor}\) and \(D=2^{16/\beta}\). Start at \(X=M\). While \(X\ge1\) take the power of two \[
        p=2^{\lceil\log X-\max\{16/\beta,64r/(\beta X)\}\rceil}.
\] Any admissible window of length \(z=dm\le X\) has \(m\le z2^{-\max\{16/\beta,64r/(\beta z)\}}\le p\), by that same condition. If \(p<s_0\), stop. Otherwise keep this p and replace X by \(2p\). This covers all admissible lengths. At an iteration the windows of length at least \(2p\) and at most X have \(m\le p\le
z/2\). The smaller windows are included at the next iteration. If a period is too small to keep, all remaining m are below \(s_0\).

As \(p\le2X/D\), the periods have sum at most \(4M/D\). The initial geometric decrease takes \(O(1+\log^+(M/r))\) iterations to reach \(X\le r\) or terminate. Subsequently \(r/X\ge1\) increases to at least \[
 \frac{r}{4X}2^{64r/(\beta X)}\ge 2^{r/X}
\] at each kept step. By the time this ratio exceeds \(r\le n+2\) we are done, giving \(O(1+\log(n/R)+\log^*n)\) kept periods in all.

\unithead{trace-a-trace-of-the-predicted-cost}{A trace of the predicted cost}{A trace of the predicted cost}
Use one hot word at every step. For the ith kept period p, counting from zero, use a separate circular list of \(p/s_0\) addresses. Touch its next word on exactly the steps congruent to i modulo \(s_0\). The sum of the numbers of addresses is at most \[
                  1+4M/(Ds_0)\le 1+8nL/(Dw).
\] It fits even using only full cells. Indeed \(B\ge
n\log(U/n)\ge\sigma nL\) by the product formula, \(\sigma\ge64\beta\), and \(nL/w\to\infty\). Reads and writes can both be charged at each touch. The residue classes balance the visits, costing at most a constant times one plus the number of periods divided by \(s_0\) on every step. This is (1).

If \(m<s_0\), a single hot word meets the strict second test in each first-half row. Otherwise take the covering period with \(m\le p\le z/2\). Each first-half row touches at least \[
          \lfloor m/s_0\rfloor\ge m/(2s_0)>\beta mL/w
\] distinct addresses of that list. They repeat exactly p steps later, after the row but inside the same window. The very next touch of each such address can serve as the paired probe. This works at all shifts and all scales on the same trace.

Thus counting more windows, using bounded per-step work, or requiring the indicated pair incidences on a single short tape cannot remove the \(L/w\) loss using these inequalities alone. In particular constant step cost passes them at \(w=\lceil
L^2\rceil\), both for \(R=1\) and for \(R=\lfloor\sqrt
n\rfloor\). The trace carries no information. Additional restrictions on data, causal use or the distribution of admissible probes could change the answer. The result does not test the separate deterministic trial experiment.

\subsection{Branching on physical words}\label{ch:branches}
In this section even a whole directory of variable lengths can fit in a word. The useful separation is between two scales. We rank the high parts on a short page by a table. A leaf has many pages and is much too large to index such a table. On it we use parallel sums, comparisons and a few \textbf{fixed} bit permutations, all implemented by the instructions of Section~\ref{s:2}.

\unithead{branches-1-statement}{1. Statement}{1. Statement}
Use binary logarithms, \(L=\lceil\log n\rceil\), and the actual short last cell. Fix an integer \(a\ge2\). For all sufficiently large integers n take \[
 nL\le U\le n^a,\quad 1\le V\le n^a,\quad
 2\le w\le n,\qquad
             C_a\,n(\log L)^2/\log w\le R\le n.                 \tag{1}
\] The dictionary uses at most \(B+R\) dynamic bits at peak, where \(B=\lceil\log\sum_{j=0}^n\binom Uj V^j\rceil\). A sufficiently large fixed \(C_a\) works. In strict add \(C_a w\) to the lower endpoint of R. Deterministic time per operation is \[
                         O_a(1+\min(L,\log(U/n))/\log w).       \tag{2}
\] The operations are read-only lookup of either sign, insertion of an absent key with room, deletion of a present key by key alone, and overwrite of a present value including at full load. Empty initialization takes constant time on arbitrary old bits. The price implies \(\log w\ge C_a(\log L)^2\). In particular both alphabets fit eventually and \(L^{O(1)}=w^{o(1)}\). We will use this throughout.

This deterministic design uses no random bits. A separate Las Vegas option attains \textbf{constant expectation per operation} on any prescribed list, with \(O_a(L)\) independent fair bits at setup, no online draws, and (2) even on the worst draw. The corresponding amortized bounds follow by summation.

All shared data and their padding take \(O_a(w)\) bits. Preparation takes \(O_a(\sqrt w)\) instructions and \(O_a(w)\) additional temporary bits. Thus one gets sublinear shared space for \(w=o(n)\), and the \(O(n^\epsilon)\) allowance at \(w=O(n^\epsilon)\) for that particular exponent. For \(w=n^{o(1)}\) both stages apply simultaneously for every fixed positive exponent.

\unithead{branches-2-pages}{2. Pages}{2. Pages}
Write each record as \(y=uV+v\), with \(u\in[0,U)\), \(v\in[0,V)\). Order by y. A lookup seeks a record in \([uV,(u+1)V)\) by a lower bound search and tests the quotient by V. This allows a value range for one key to cross any number of page boundaries. Use \[
 p=\left\lfloor\log\frac{UV}{nL}\right\rfloor,\quad
 H=\left\lceil UV/2^p\right\rceil,\quad
 G=L^6,\quad h=\lceil\log(G+2)\rceil,\quad
 g=\left\lfloor\frac{\lfloor\log w\rfloor}{64h}\right\rfloor .
\] Separate the p low bits of y. The high parts belong to \([0,H)\) with \(nL\le H\le 2nL\). A segment consists of G consecutive possible high parts, starting at a multiple of G and truncated at the end. Segments are a definition, with no directory indexed by the universe.

A page holds consecutive records of one segment. The size j is from g through \(2g\), except that a segment of fewer than g records has just one shorter page if nonempty. A group of pages forming a tree leaf below also stays inside one segment. Let d be the last high part minus the first on a page. Store

\begin{itemize}
\item
in a fixed-size directory entry, j, the first high part relative to the segment, d, and the bit length \(\ell=\lceil\log\binom{d+j}j\rceil\), using \(O(h)\) bits in all,

\item
in \(\ell\) bits, the rank of the weakly increasing list of j high parts after subtracting the first, among lists with entries in \([0,d]\),

\item
the ordered list of p-bit lows.

\end{itemize}
The count follows by adding the positions \(0,\ldots,j-1\) to get a subset of size j in \([0,d+j)\). Equal high parts cause no ambiguity. A singleton choice of list needs no bits. Empty fields, including a possible \(p=0\), are skipped.

At population m the sum of the differences d across all pages is at most \(H-1\), by ordering. Choosing the corresponding subsets in disjoint consecutive intervals proves \[
 \sum_{\rm pages}\log\binom{d+j}{j}+mp
               \le \log\binom{H+m}{m}+mp
               \le n\big(p+\log(e(H+n)/n)\big).                 \tag{3}
\] The right side is at most \(B+O(n/L)\). Indeed use \(\binom Un\ge(U-n+1)^n/n!\), \(\log n!\le n\log(n/e)+O(L)\) by integral comparison, and \[
 \frac{(H+n)2^p}{(U-n+1)V}
 \le\frac{U}{U-n+1}\left(1+\frac{n+1}{nL}\right)=1+O(1/L).
\] There are at most \(n/g+\lceil H/G\rceil\) pages. All their directories and individual roundings therefore add \(O(n(\log
L)^2/\log w)\) bits.

For a leaf put \(b=L^3\). It has b through \(2b\) pages unless the whole nonempty segment has fewer than b pages, in which case it has one leaf. Empty segments have no leaf. Within each leaf concatenate the uniform directory entries, the rank strings and the low strings in three separate arrays, all in page order. Store segment number, count of entries and lengths, and a stable leaf identifier in \(O_a(L)\) further bits. Each leaf uses at most \(T=L^6\) bits for large n by \(g\le L\), and there are at most \(n/(bg)+\lceil H/G\rceil=O(n/L^3)\) leaves. These bounds allow a constant number of additional changing leaves.

\unithead{branches-3-operations-on-a-leaf}{3. Operations on a leaf}{3. Operations on a leaf}
We detail how operations on these strings take constant time. We implement the permutations and selections explicitly.

\textbf{Fixed wiring.} From an r-bit scalar select any prescribed list of s of its bits, allowing repetitions. For polynomial-in-L lengths use one multiplication to replicate the input into s lanes of width \(A=4(r+s+1)\). With a fixed mask keep just position \(p_i\in[0,r)\) of lane i, for \(0\le i<s\), and multiply by \[
              \sum_{i=0}^{s-1}2^{(s-1-i)A+r-p_i+i}.
\] In lane \(s-1\) starting at bit r are exactly the requested s bits. The terms in that lane have distinct output positions. In every lane the within-lane exponents are between zero and \(2r+s\) and there are at most \(s^2\) products, so there is no carry to the next lane. The products fit a physical word because \(O(s(r+s+1))\) is polynomial in L. Masking can insert prescribed zeros. The number of distinct wirings in this construction is bounded independently of the parameters. Each uses a constant number of stored scalars. All lengths for wiring are fixed maxima chosen at preparation, using zeros or ignoring inactive outputs at runtime.

\textbf{Lookup.} For each of the \(2b\) potential entries in a leaf compute the inclusive prefix totals of j and of \(\ell\) in parallel. In either array use fixed wiring into lanes of \(O_a(L)\) bits and multiply by the sum of all lane units, keeping the original number of lanes. Even a full sum fits one lane. Unused entries are masked out. To supply each active page with its last low, form all pairs of a page slot and a potential record position \(1,\ldots,4bg\) by fixed repetition and reordering of fields. Select the low in a pair by equality of that position with the inclusive count. Sum within each page by the same prefix operation after appropriate fixed wiring, with a gap of zero lanes between blocks and a multiplier spanning just one block. Only the last position of each block is needed and at most one selected low contributes. This uses a constant number of operations on polynomial-in-L strings. To read a shorter actual stream, zero-extend its known length.

Use the relative first high, d and the leaf's segment number with these lows to form the last y of every page. All arithmetic is on lanes wide enough for the composite numbers and their sums. Compare with the repeated search argument. In general, comparing packed unsigned fields with a spare high bit uses subtraction with that high bit set on each minuend and clear on each subtrahend. The resulting high bits give the weak inequalities with no borrows across lanes. Two comparisons give equality, and shifting a flag to the low end and subtracting it from a lane guard gives a full low mask on a match. Count an initial interval of strictly smaller maxima by prefix summation on flags and taking the final sum. This finds the first qualifying page, or reports exhaustion. Compute both its starts from the two prefix arrays by scalar extraction. In particular a page can be located by its true maximum even if all pages have the same high part.

\textbf{One selected page.} Use a table for each direction of the high-part ranking, with j, d and a padded list or rank as input. The list uses h bits per entry. Both inputs fit \((2g+3)h\) bits since a rank fits \(jh\) bits. Allow invalid inputs and use fixed output fields including \(\ell\). Both tables together fit \(2^{(2g+3)h}\operatorname{poly}(L)=o(w^{1/4})\) bits. Each table is packed in a word. Multiply the index by the stride, shift and mask. To build them loop over j,d and all padded lists, using just one padding, and count admissible lists in numerical order within each fixed pair. This gives both ranks and inverses. A second pass with totals supplies exact lengths. Every test and increment costs at most \(\operatorname{poly}(L)\) instructions per input. There is no need to compute a factorial.

Now expand the selected page's high relative offsets and p-bit low fields to a list of y by fixed wiring, broadcast addition and shifts. Compare in parallel as above to do a lower-bound search inside that one page. To reverse this calculation on any consecutive sublist of size at most \(2g\) in the same segment, isolate it by shifts and masks, take the first and last high parts, subtract the first in all lanes, and gather by fixed wiring to use the forward table. Every addition, subtraction, splitting and joining of strings here uses known fixed field widths or constant many substring boundaries given by scalar arithmetic.

\textbf{Local edits.} Insert into the selected page, or append at the end of the segment when appropriate. If its size reaches \(2g+1\) split into g and \(g+1\). After deletion leaving fewer than g, combine with a neighbor in the same leaf if there is one, and if needed split evenly into two valid pages. A leaf of just one page is the sole leaf of its segment. Shrink or remove it when needed. All temporary lists here use at most \(4g+1\) records. The inverse table acts only on valid old pages and the forward table only on valid new ones. Replace the affected substrings in the three arrays by masks and shifts.

A page count change affects just one leaf. On overflow split the leaf after b pages. On underflow combine with an adjacent leaf in its segment if available, and split evenly if there are more than \(2b\) pages. For the sole leaf allow a smaller count or remove it when empty. Splitting and concatenating the \textbf{three arrays} separately uses the prefix calculations and a bounded number of scalar cuts. There is no pointer or reverse location to update for each individual page.

\unithead{branches-4-groups-of-segments}{4. Groups of segments}{4. Groups of segments}
Put \(f=2^{\lfloor(\log w)/8\rfloor}\). Give each sequence of f consecutive segments, aligned from zero and truncated at the end, its own ordered tree on the nonempty leaves, with all leaves at equal depth. The group number is the quotient of y by \(fG2^p\). A search for u concerns at most two groups since \(2^p>UV/(2nL)\ge V/2\) and \(fG>2\). Search the intersection with each group separately. No successor outside them is needed.

\textbf{Nodes.} A bottom entry consists of the maximum y of a leaf and its stable identifier. An entry above that level consists of a subtree maximum and a stable node address. Each internal node other than the root has f through \(2f\) entries. A nonbottom root has at least two. The bottom root permits zero through \(2f\).

Each node occupies one fixed slot of \(O_a(fL)\) bits. Use uniform \(O_a(L)\)-bit lanes for the separate keys and addresses, with a guard bit and enough room also for the sum of \(2f+1\) flags. Use the following operations directly on these large nodes. Broadcast a search value by multiplying by the lane-unit sum. Mask unused lanes. Compare and count the initial smaller maxima as above, using the lane-unit multiplier again. The products fit since \(fL=o(w)\). Retrieve the chosen address by one variable shift and mask. Follow the first child meeting the search threshold or report exhaustion. A neighboring leaf is obtainable by ascending a saved path to the first available sibling and descending to the appropriate extreme, in either direction. The height is \(O(1+L/\log w)\).

The first leaf whose maximum is at least the argument contains the lower bound whenever such a record exists. For insertion, use that leaf if in the target segment, otherwise append to the preceding leaf if in that segment. Include the case beyond the group maximum. If neither is in the segment, create a new leaf with one page. Each nontrivial edit can first prepare its constant number of replacement leaves, then delete all affected old entries by their old maxima and add the new entries by their new maxima. The temporary omissions and reordered edits are private to the call. Each intermediate list of stored entries is ordered with distinct maxima.

Update each tree entry by descending and then ascending. For insertion add a bottom entry in order, choosing the last path on exhaustion, and on \(2f+1\) split into f and \(f+1\), replacing one entry by two above. Split the root by creating a new root. For deletion remove the entry, and on a nonroot deficit combine with an adjacent sibling of the same parent. Make one node if the result fits and two balanced nodes otherwise. Replace the corresponding entries above. Suppress a nonbottom root of degree one. Recompute changed maxima from final entries along this path. At each level handle a constant number of slots by cuts and joins. Children do not have parent pointers. Store indices and node addresses on a charged path of \(O_a(L^2)\) bits and use a new descent after each tree edit. Thus a local rebalance needs no global fix of child pointers. Overwrite may use deletion followed by insertion, after finding the old record by key alone, possibly changing groups.

Let N be the total population at entry of the groups for this key. Each visit takes \(O_a(1+\log(1+N)/\log w)\) time since every leaf is nonempty, all fanouts off the root are at least f and entry counts change by at most a bounded additive amount during these edits. There are boundedly many visits. Each group has at most \(2+fG2^p/V\le2+fL^5U/n\) possible keys, and \(N\le n\). This proves (2).

\unithead{branches-5-physical-allocation-and-peak}{5. Physical allocation and peak}{5. Physical allocation and peak}
The following are bit ranges in one fixed arena. All bounds are for simultaneous storage.

\begin{itemize}
\item
Allow \(D=\lceil 8n/L^3\rceil+32\) stable leaf descriptors of \(O_a(L)\) bits each. These contain a location and length, and can also implement the list of free identifiers. The count in \S{}2 fits even with temporarily detached entries. At most \(O(1+D/f)\) nonroot nodes are needed. In fact each successive nonroot level uses at most \(D/f,D/f^2,\ldots\) slots in total across all groups. During a single tree edit there need be only a constant number more. Perform one split or combination at a time, keeping only the affected parent entries for the step above. A capacity \(\lceil
  4D/f\rceil+32\) suffices. This costs \(O_a(n/L^2+fL)\) bits excluding group roots. Both pools use stable slots, a cursor and a stack of free names linked through freed slots.

\item
Reserve one direct root slot per group, copying the bounded-word root at split and contraction. The cost is \(O_a((1+n/(fL^5))fL)=O_a(fL+n/L^4)=o(n/L)\). Include a packed active prefix of group numbers and inverse indices with the same charge. Test range and compare the number in the prefix to validate presence. Until activation a tree is empty. Activate on first insertion, never on lookup. Once active a group can stay so with an empty bottom root and no children.

\item
Allocate each leaf string by exact integer bit length \(1\le
  z\le T\). Allow one class head per length with null meaning empty. Use a pool of slabs of \(S=L^{20}\) bits each. After an \(O_a(L)\)-bit header, a slab in a class holds as many disjoint z-bit slots as fit. Its header holds a link to the previous slab in that class and the occupied count. All but the head are full and the head is filled from slot zero. Insertions use the next slot or push a new slab. When removing an arbitrary slot, move the class's last string into the hole unless it is already last. Read the moved identifier from the string to redirect its descriptor. Pop an empty slab. A subsequent removal or edit uses the current descriptor. Tree pointers address only stable descriptors or nodes. Allocate and return whole slabs with a cursor and free stack as above.

\item
Allocate for (3), all page and leaf overheads, and the slab waste. Explicitly, the active leaf lengths sum to at most (3) plus a fixed multiple of \(h(n/g+\lceil H/G\rceil)+LD\), and \(O(T)\) extra bits during edits. The latter suffices even if allocating replacement strings while the old strings are still live. Each full slab has fewer than \(T+O_a(L)\) bits outside active strings, and at most T other slabs need S bits each. Thus if X is the rounded upper bound on active lengths, a sufficient number of slabs is \[
                 T+1+\left\lceil X/(S-2T)\right\rceil .
\] Rounding and waste cost \(O(TS+XT/S+S)=o(n/L)\) bits, since \(X=O_a(nL)\). Class heads cost \(O_a(TL)\) bits.

\item
All lengths above are computable at preparation. For (3) use an upper rational approximation within \(1/L\) of \(\log(e(H+n)/n)\), then round up the entire bound. Normalize the rational factor to \([1,2]\) by powers of two. Use \(\ln x=2\sum_{j\ge0}((x-1)/(x+1))^{2j+1}/(2j+1)\) for it and for 2, with L terms and a geometric upper tail of at most \(3(1/3)^{2L+1}\). The resulting quotient bounds have exponentially small error. These computations take polynomial-in-L bit lengths and work. Choose fixed overestimates for field multiples, for example \(16(a+2)L\) bits per address or composite lane, \(16h\) per page entry, and \(512(a+2)L\) per leaf header, slab header or descriptor. All addresses and sizes have \(O_a(L)\) bits. Neither the evaluation of B nor testing (1) by the running dictionary is required.

\end{itemize}
Every working bit string above has length at most \(\sqrt w\) for all sufficiently large n. This includes double-length products for the multiply operations, since they use either polynomially many bits in L, \(O_a(fL)\) bits, or the short tables of \S{}3. Reserve an extra charged call arena of \(2^{16}\lceil\sqrt w\rceil\) bits for copies, arrays and spills including paths. Here is one explicit simultaneous convention. Use at most 32 slots of \(\lceil\sqrt w\rceil\) bits for paths, leaf images, strings being transferred and local working nodes, reloading ancestors. Use 64 more for the input and output lists and all their bounded number of parallel representations (the two prefix arrays, paired comparisons, low selections, maxima, masks and counts). Process one such operation at a time. Each step of wiring, prefix summation, scalar cutting, slot management or address calculation can reuse the same bank of 64 more slots for operands, results, saved boundaries, masks and strides. Inputs, outputs and cursor controls need fewer than another 64. Every loop is iterative, including tree descent and ascent. These bounds leave room for separate copies at the different interfaces.

In primary use at most 512 simultaneous excluded w-bit registers including initialization. For example execute the operations on these charged slots by loading at most two scalar arguments and writing one result at a time. Use 32 temporary names for control, inputs, outputs and handles, 32 for offsets, lengths and masks, and 32 for each of the two loads and one store, including old physical words, fragment selection and concatenation. This also suffices for direct use of public scalars. Allow 256 of the 512 for this computation. Reserve 32 operands and results for each of three extra translation stages below and 64 more for group checks, offsets and interface. Physical access to a short string uses at most two aligned words, dividing its bit address by w. Mask and preserve the current neighbors on each store. Clip the final word to its actual extent. Branch on empty fragments and on full-width shifts. Initialization resets just the active length, cursors, free heads and the vector of T null class heads, all in a constant number of such operations. A query need only descend and compute on the selected leaf. It can hold the bounded scalar lists of that computation directly in registers. To use the same charged slots instead, place the call arena at bit zero. Since its total length is less than w eventually, use one shadow register for it on a query, within the first 256. Simulate its stores there, loading actual dictionary bits from the unchanged neighboring region. This gives no writes to a dictionary word, no saved scratch across calls, and no reliance on arbitrary old contents.

All additional work storage in primary is \(o(n/L)\), including the physical implementation of the path and transient strings. The strict convention adds at most \(512w\) bits. Summing with (3) proves (1) for a sufficiently large fixed constant. No rounding to full words of individual dynamic regions is assumed. Uniform header constants and the total reserved length may be chosen in advance. Addressability follows even for bit addresses.

The bounded number of tables, lengths, products, masks, offsets and parameters together occupy \(O_a(w)\) physical bits after padding. The loops in \S{}3 can produce and insert one field at a time. All other generation, including each fixed wiring and the repeated multipliers for f-way search, takes \(\operatorname{poly}(L)(1+f)\) instructions by direct enumeration. With the table bound this is \(O_a(\sqrt w)\) and \(O_a(w)\) extra temporary bits even including full register costs at preparation. There are no other resident defaults, indices or advice to add in the deterministic case.

\unithead{branches-6-a-short-random-relabeling}{6. A short random relabeling}{6. A short random relabeling}
Round U up to \(X=AB\) with \(A=2^{\lfloor(\log U)/2\rfloor}\), \(B=\lceil U/A\rceil\), using B just locally for the second side. The sides have bounded ratio. Use the layout of \S{}\S{}2--5 at X instead of U, with the first U labels used \textbf{before} permutation. Here \(X-U=O(\sqrt
U)\), \(X\le n^{a+1}\) eventually. In the price relative to the original entropy the change is \(O(1+n/\sqrt U)=o(n/L)\). Indeed the ratio of the larger to smaller binomial coefficients at each count is at most \((1+(X-U)/(U-n+1))^n\). The modified p, H and all address calculations use X. Images are injective, so only equality in this permuted order and the actual attached value are needed. This rounding is the only increase in universe size.

On \([A]\times[B]\) use three translations, first adding a function of the second coordinate to the first modulo A, then the reverse modulo B, then the first kind again using the updated arguments. Write the three outputs in order as S,T,D. The final integer is \(DB+T\). Each function mapping \([d]\) to \([r]\), with \(dr=X\), uses a separate uniform J-bit multiplier z, \(J=\lceil\log U\rceil+4\), and returns \[
                  h(i)=\left\lfloor r\,((zi)\bmod 2^J)/2^J\right\rfloor .
\] Use exactly \(3J\) independent fair bits, no rejection and no online randomness. All products take \(O_a(L)\) bits. For distinct inputs the difference of outputs modulo r has probability \(O(1/r)\) at each residue. In fact \(z(i-i')/2^J\bmod 1\) is uniform on a grid of at least \(2^J/d\ge 8r\) points for large n. The two floors change the scaled difference by less than one in absolute value before modular reduction. This argument allows fixed offsets on either output.

For any two distinct prescribed labels and any integer \(m\ge1\), \[
          \Pr[\,|DB+T-D'B-T'|\le m\,]=O(m/X).                 \tag{4}
\] The high differences allowed modulo A number \(O(1+m/B)\), and the low differences allowed modulo B number \(O(\min(B,m))\).

\begin{itemize}
\item
If \(S=S'\), an event of probability \(O(1/A)\) or zero, then \(T\ne
  T'\). The final translation gives conditional probability \(O((1+m/B)/A)\) for the high test. The product is \(O(m/X)\).

\item
Given \(S\ne S'\) and those two first outputs, the low test costs probability \(O(\min(1,m/B))\). When \(T\ne T'\), conditioned through the second translation the high test has the same bound as before. Their product is \(O(m/X)\).

\item
For unequal first outputs the event \(T=T'\) has probability \(O(1/B)\). On this event the high outputs differ, so distance at least B is necessary. If \(m\ge B\) then \(1/B=O(m/X)\).

\end{itemize}
Fix the requested key and all live keys just before a call in the prescribed list. The two possible groups containing coordinates of this key have all their keys within \(m=\lceil fG2^p/V\rceil+2=O(fL^5 X/n)\) positions of it. Apply (4) to each other key. The mean of N from \S{}4 is \(O(1+f L^5)\). Thus \(\mathbb E\log(1+N)=O(\log w)\) by concavity. The visit bound gives the mean time even for a changing value split between the two groups. Initialization and all dictionary operations still meet the deterministic peak and worst service bounds on every permutation. The additional draw instructions, seed, constants and scratch meet the separate preparation and resident bills of \S{}1.

\unithead{branches-7-comparisons}{7. Comparisons}{7. Comparisons}
Use the appropriate physical width and design guards of \S{}1. At (1) constant mean per operation is optimal in every mean entry by the \hyperref[ch:replacements]{unit bound}. This witness has zero risk. For \(U/n\le w^{O(1)}\), including polynomial w, the deterministic time is also constant and optimal in all twelve entries. Conversely, the \hyperref[ch:determinism]{sign test} excludes bounded deterministic lookup even on one sign with polylogarithmic updates if no fixed power suffices along the family. Here polynomial U makes the numerator of that test comparable to \(\log(U/n)\) and the price forces \(\log w\gg\log L\).

With \(U\ge n^{1+\sigma}\) for fixed \(\sigma>0\), put \(q=L/\log w\). \hyperref[sec:width-actual-lower-comparisons]{Actual width} forces \(\Omega(1+\log q)\) under deterministic amortization. Use the better of (2) and the virtual algorithm, for worst time \[
       O\!\left(\min\{1+q,\log L+\log(n/R)\}\right).
\] Compare powers of two within constant factors by bit lengths and pay the design cost of the chosen implementation. For \(w=\lceil2^{L/\sqrt{\log L}}\rceil,\ R=n\), this gives \(O(\sqrt{\log L})\) deterministically, including strict charging and both table bounds. The two bounds can differ for growing q. In the stopped pathwise entries both worst upper algorithms apply, but the deterministic lower test need not apply.

The charge of the page directories is present even if the search tree is shallow. Also the estimate in (3) uses \(U\ge nL\). Neither guard automatically extends to the smaller virtual bounds or key ratios. Conversely virtual execution alone does not accelerate a serial rank decoder. Thus, for instance, these upper arguments give no constant expected lookup on the entire \hyperref[ch:limits]{one-bit range}.

\clearpage
\startsec{Notes on the Proofs}{Proof credits}
\subsection{Sources of the arguments}\label{ch:credits}
The proofs use several earlier techniques. We identify the parts used here and the changes needed for the space, time and randomness guarantees.
\unithead{credits-lower-bounds}{Lower bounds}{Lower bounds}
\begin{itemize}
\item
The full-map replacement experiment and the use of one memory image for two executions draw on Tianxiao Li, Jingxun Liang, Huacheng Yu and Renfei Zhou, \emph{Tight Cell-Probe Lower Bounds for Dynamic Succinct Dictionaries} (arXiv 2306.02253v3, Distribution 1 and Section 5.1)~\cite{r17}. For capping the trials used in a counting argument, compare Ian D'Ambrosio, \emph{Always-Correct Succinct Dynamic Fusion Nodes Are Impossible} (arXiv 2609.27945v1, Section 5)~\cite{r23}.

\item
The tree with three children and repeated elimination of a read builds on Yang Hu, John Kuszmaul, William Kuszmaul and Jingxun Liang, \emph{Nearly Tight Bounds for Deterministic Dynamic Dictionaries} (arXiv 2612.29784v1, Appendix B, especially B.2, B.3 and B.8)~\cite{r10}. In this manuscript a single law for the last child must serve all descriptions under consideration.

\end{itemize}
The prefix argument here uses the fixed-list guarantee. It separates bits used over a whole execution in expectation from bits used on its surviving paths.

\unithead{credits-upper-bounds}{Upper bounds}{Upper bounds}
\begin{itemize}
\item
The array initialization by pairing positions on opposite sides of a cut follows Takashi Katoh and Keisuke Goto, \emph{In-Place Initializable Arrays} (arXiv 1709.08900v5, Section 3)~\cite{r24}.

\item
The matching for short prefixes uses the separator idea of Ajtai, Komlós and Szemerédi (DOI 10.1007/BF02579338)~\cite{r25}. The proof tracks vacancies and the survival of pairs.

\item
For recursion on shrinking buckets see Li, Liang, Yu and Zhou, \emph{Dynamic Dictionary with Subconstant Wasted Bits per Key} (arXiv 2310.20536v1, Section 5)~\cite{r18}. The randomized construction here charges local failures and conversions of the whole image separately.

\item
For the ordered index, compare shortening the keys, scheduling by a maximum and changing the boundaries in Hu, Kuszmaul, Kuszmaul and Liang~\cite[Sections 5 and 7]{r10}. Our use of this index is for permanent interval starts within one generation. Stable references, the cost of computing an address and the installation of an empty image all enter its contract.

\item
In the conditional-risk argument the same permutation estimate covers two local layouts, and the queue uses separate tests for reservations and for the current index. All new banks, index changes and draws are charged.

\end{itemize}

\subsection*{Use of generative AI}
OpenAI Codex assisted with exploring constructions and lower bounds, developing and checking proof arguments, reviewing related work, drafting and editing the text, and preparing the figures and \LaTeX{} source. Nonstop Prover also assisted with parts of the research. The author personally supervised the writing of the abstract and introduction. The author is responsible for the content of this paper. The author also thanks Tibo for the Christmas reset.

\clearpage\def\runname{References}\def\partnamehere{Dynamic dictionaries}\phantomsection\label{bib}\addcontentsline{toc}{part}{References}\begingroup\fontsize{9.7}{11.25}\selectfont\endgroup


\begin{thebibliography}{99}
\item[]\hspace*{-\leftmargin}\parbox{\textwidth}{\small\emph{Version note.} Titles link to published versions where available. Theorem, section and page numbers follow the versions linked in the text.}\par
\setlength{\itemsep}{1.6pt}\setlength{\parsep}{0pt}
\bibitem{r0} W. W. Peterson. \href{https://doi.org/10.1147/rd.12.0130}{\emph{Addressing for Random-Access Storage}}. IBM Journal of Research and Development 1(2), 130--146, 1957.
\bibitem{r1} J. L. Carter and M. N. Wegman. \href{https://doi.org/10.1016/0022-0000(79)90044-8}{\emph{Universal Classes of Hash Functions}}. Journal of Computer and System Sciences 18(2), 143--154, 1979.
\bibitem{r2} T. Hagerup, P. B. Miltersen, and R. Pagh. \href{https://doi.org/10.1006/jagm.2001.1171}{\emph{Deterministic Dictionaries}}. Journal of Algorithms 41(1), 69--85, 2001.
\bibitem{r3} R. Pagh and F. F. Rodler. \href{https://doi.org/10.1016/j.jalgor.2003.12.002}{\emph{Cuckoo Hashing}}. Journal of Algorithms 51(2), 122--144, 2004.
\bibitem{r4} A. Andersson and M. Thorup. \href{https://doi.org/10.1145/1236457.1236460}{\emph{Dynamic Ordered Sets with Exponential Search Trees}}. Journal of the ACM 54(3), Article 13, 2007.
\bibitem{r5} M. L. Fredman, J. Komlós, and E. Szemerédi. \href{https://doi.org/10.1145/828.1884}{\emph{Storing a Sparse Table with \(O(1)\) Worst Case Access Time}}. Journal of the ACM 31(3), 538--544, 1984.
\bibitem{r6} M. Dietzfelbinger, A. Karlin, K. Mehlhorn, F. Meyer auf der Heide, H. Rohnert, and R. E. Tarjan. \href{https://doi.org/10.1137/S0097539791194094}{\emph{Dynamic Perfect Hashing: Upper and Lower Bounds}}. SIAM Journal on Computing 23(4), 738--761, 1994.
\bibitem{r7} K. Mehlhorn, S. Näher, and M. Rauch. \href{https://doi.org/10.1137/0219062}{\emph{On the Complexity of a Game Related to the Dictionary Problem}}. SIAM Journal on Computing 19(5), 902--906, 1990.
\bibitem{r8} M. Thorup. \href{https://bulletin.eatcs.org/index.php/beatcs/article/download/22/17}{\emph{Mihai Pătraşcu: Obituary and Open Problems}}. Bulletin of the EATCS 109, 2013.
\bibitem{r9} S. Yingchareonthawornchai and G. Zuzic. \href{https://arxiv.org/pdf/2612.15100}{\emph{Constant-Time Dynamic Dictionaries Need Randomness}}. arXiv:2612.15100, 2026.
\bibitem{r10} Y. Hu, J. Kuszmaul, W. Kuszmaul, and J. Liang. \href{https://arxiv.org/pdf/2612.29784}{\emph{Nearly Tight Bounds for Deterministic Dynamic Dictionaries}}. arXiv:2612.29784, 2026.
\bibitem{r11} R. Pagh. \href{https://doi.org/10.1137/S0097539700369909}{\emph{Low Redundancy in Static Dictionaries with Constant Query Time}}. SIAM Journal on Computing 31(2), 353--363, 2001.
\bibitem{r12} R. Raman and S. S. Rao. \href{https://doi.org/10.1007/3-540-45061-0\_30}{\emph{Succinct Dynamic Dictionaries and Trees}}. ICALP, 357--368, 2003.
\bibitem{r13} E. D. Demaine, F. Meyer auf der Heide, R. Pagh, and M. Pătraşcu. \href{https://doi.org/10.1007/11682462\_34}{\emph{De Dictionariis Dynamicis Pauco Spatio Utentibus (On Dynamic Dictionaries Using Little Space)}}. LATIN, 349--361, 2006.
\bibitem{r14} Y. Arbitman, M. Naor, and G. Segev. \href{https://doi.org/10.1109/FOCS.2010.80}{\emph{Backyard Cuckoo Hashing: Constant Worst-Case Operations with a Succinct Representation}}. FOCS, 787--796, 2010.
\bibitem{r15} M. A. Bender, A. Conway, M. Farach-Colton, W. Kuszmaul, and G. Tagliavini. \href{https://doi.org/10.1145/3625817}{\emph{Iceberg Hashing: Optimizing Many Hash-Table Criteria at Once}}. Journal of the ACM 70(6), Article 40, 2023.
\bibitem{r16} M. A. Bender, M. Farach-Colton, J. Kuszmaul, W. Kuszmaul, and M. Liu. \href{https://doi.org/10.1145/3519935.3519969}{\emph{On the Optimal Time/Space Tradeoff for Hash Tables}}. STOC, 1284--1297, 2022.
\bibitem{r17} T. Li, J. Liang, H. Yu, and R. Zhou. \href{https://doi.org/10.1109/FOCS57990.2023.00112}{\emph{Tight Cell-Probe Lower Bounds for Dynamic Succinct Dictionaries}}. FOCS, 1842--1862, 2023.
\bibitem{r18} T. Li, J. Liang, H. Yu, and R. Zhou. \href{https://doi.org/10.1137/1.9781611977912.9}{\emph{Dynamic Dictionary with Subconstant Wasted Bits per Key}}. SODA, 171--207, 2024.
\bibitem{r19} M. Dietzfelbinger and F. Meyer auf der Heide. \href{https://doi.org/10.1007/978-3-322-95233-2\_7}{\emph{Dynamic Hashing in Real Time}}. Informatik, Teubner, 95--119, 1992.
\bibitem{r20} Y. Arbitman, M. Naor, and G. Segev. \href{https://doi.org/10.1007/978-3-642-02927-1\_11}{\emph{De-amortized Cuckoo Hashing: Provable Worst-Case Performance and Experimental Results}}. ICALP, 107--118, 2009.
\bibitem{r21} M. T. Goodrich, D. S. Hirschberg, M. Mitzenmacher, and J. Thaler. \href{https://doi.org/10.1007/978-3-642-34862-4\_15}{\emph{Cache-Oblivious Dictionaries and Multimaps with Negligible Failure Probability}}. MedAlg, 203--218, 2012.
\bibitem{r22} W. Kuszmaul. \href{https://doi.org/10.1109/FOCS54457.2022.00097}{\emph{A Hash Table Without Hash Functions, and How to Get the Most Out of Your Random Bits}}. FOCS, 991--1001, 2022.
\bibitem{r23} I. D'Ambrosio. \href{https://arxiv.org/abs/2609.27945v1}{\emph{Always-Correct Succinct Dynamic Fusion Nodes Are Impossible: A Cell-Probe Lower Bound in the Small-Set, Large-Universe Regime}}. arXiv:2609.27945v1, 2026.
\bibitem{r24} T. Katoh and K. Goto. \href{https://doi.org/10.1016/j.tcs.2022.03.004}{\emph{In-Place Initializable Arrays}}. Theoretical Computer Science 916, 62--69, 2022.
\bibitem{r25} M. Ajtai, J. Komlós, and E. Szemerédi. \href{https://doi.org/10.1145/800061.808726}{\emph{An \(O(n\log n)\) Sorting Network}}. STOC, 1--9, 1983.
\end{thebibliography}
\end{document}